%% file: main.tex
\documentclass[11pt]{amsart}
\usepackage[T1]{fontenc}
\usepackage[margin=1.1in]{geometry}
\usepackage{graphicx}
\usepackage{amsmath,amssymb,amsthm,mathtools,mathrsfs}
\usepackage{enumitem}
\usepackage{booktabs}
\usepackage{array}
\usepackage{longtable}
\usepackage{tikz}
\usetikzlibrary{arrows.meta,positioning,fit,backgrounds}
\usepackage{xcolor}
\usepackage{xurl}
\usepackage{CJKutf8}
\usepackage[colorlinks=true,linkcolor=blue!50!black,citecolor=green!40!black,urlcolor=blue!60!black]{hyperref}

\newtheorem{theorem}{Theorem}[section]
\newtheorem{lemma}[theorem]{Lemma}
\newtheorem{proposition}[theorem]{Proposition}
\newtheorem{corollary}[theorem]{Corollary}

\newcounter{mainthm}
\newtheorem{innermain}{Theorem}

\newenvironment{maintheorem}[1]{%
  \stepcounter{mainthm}%
  \renewcommand\theinnermain{#1}%
  \innermain
}{\endinnermain}

\theoremstyle{definition}
\newtheorem{definition}[theorem]{Definition}
\newtheorem{remark}[theorem]{Remark}
\newtheorem{certificateM}{Certificate}

\newcommand{\T}{\mathbb{T}}
\newcommand{\Z}{\mathbb{Z}}
\newcommand{\R}{\mathbb{R}}
\newcommand{\C}{\mathbb{C}}
\newcommand{\PM}{\Omega}
\newcommand{\Moves}{\mathcal{M}}
\newcommand{\Lgen}{\mathcal{L}}
\newcommand{\Pf}{\operatorname{Pf}}
\newcommand{\Var}{\operatorname{Var}}
\newcommand{\gap}{\operatorname{gap}}
\newcommand{\dist}{\operatorname{dist}}

\newcommand{\1}{\mathbf{1}}
\newcommand{\osc}{\operatorname{osc}}
\newcommand{\Ree}{\operatorname{Re}}
\newcommand{\sgn}{\operatorname{sgn}}
\newcommand{\Tr}{\operatorname{Tr}}
\newcommand{\TV}{\operatorname{TV}}

\newcommand{\EE}{\mathcal{E}}
\newcommand{\av}[1]{\left\langle #1 \right\rangle}
\newcommand{\anc}[1]{\nolinkurl{#1}}

\begin{document}

\title[Triangular-lattice quantum dimer models and anisotropic interpolation]{Spectral gap, stability, and $\mathbb{Z}_2$ topological order for isotropic and anisotropic triangular-lattice quantum dimer models}
\author{Yuanda Xu}
\thanks{Correspondence to yuanda@math.princeton.edu}

\begin{abstract}
At the Rokhsar--Kivelson point $V=t$ of the triangular-lattice quantum dimer model, a frozen covering and a resonating liquid can have the same energy. A finite frozen island can relax only from its boundary. On large even-area tori, lozenge flips connect all nonfrozen coverings in each winding-parity sector. When the aspect ratio is bounded, we prove that frozen islands do not close the liquid spectral gap, and that lowering $V$ slightly below $t$ selects a gapped four-state $\Z_2$ liquid, as conjectured by Moessner and Sondhi.

The proof begins with a reference model that also allows six- and eight-edge flips. Cutting out a region exposes a chiral mode of the auxiliary Kasteleyn operator; its long-range contribution has rank one across a strip and cancels from dimer correlations. This yields a uniform spectral gap at arbitrary aspect ratio, open-ball stability under general local perturbations on polynomial-volume tori, and a complete classification of cone-localized $\Z_2$ anyons on the plane, ruling out double-semion order. Six-edge flips repair locally. To dispense with eight-edge flips, we use lozenge flips to send a defect into a frozen island; the defect can leave copies behind, distinguishing the routes taken and spreading the load among them. One-sided stability then joins the $V<t$ liquid to the reference model along a gapped path, transferring this topological order.

On even square tori with diagonal bond fugacity $0<z\le 1$, both liquid gaps and off-RK stability persist uniformly away from $z=0$, keeping both models in the $z=1$ gapped phase. In the thermodynamic limit followed by $z\downarrow 0$, a trial observable insensitive to isolated diagonal pairs gives an $O(z^4\log(1/z))$ gap upper bound for lozenge flips alone, whereas the bare staggered observable gives $O(z^2)$ for the reference process.
\end{abstract}

\maketitle
\setcounter{tocdepth}{2}
\tableofcontents
\input{sec1_intro}
\input{sec2_model}

\part{The \texorpdfstring{$\{4,6,8\}$}{\{4,6,8\}} Reference Liquid: Spectral Gap and LTQO}\label{part:gap}
\input{sec3_irred}
\input{sec4_kasteleyn}
\input{sec5_pfaffian}
\input{sec6_edge}
\input{sec7_block}
\input{sec8_torus}

\part{Stability and \texorpdfstring{$\Z_2$}{Z2} Topological Order of the Reference Liquid}\label{part:stability}
\input{sec9_stability}
\input{sec10_toporder}

\part{The Standard Moessner--Sondhi Model}\label{part:ms}
\input{sec11_ms_branches}
\input{sec12_ms_gap}
\input{sec13_ms_liquid}

\part{Anisotropic Interpolation \texorpdfstring{$(1,1,z)$}{(1,1,z)} and the Square-Lattice Limit}\label{part:aniso}
\input{sec14_aniso_endpoint}
\input{sec15_aniso_kr}
\input{sec16_aniso_pure}
\input{sec17_aniso_offrk}

\addtocontents{toc}{\protect\medskip}
\input{sec14_open}
\addtocontents{toc}{\protect\medskip}
\appendix
\input{appF_combinatorial}
\input{appA_analytic_edge}
\input{appE_stability}
\input{appH_ms_branches}
\input{appI_ms_gap}

\input{appJ_ms_liquid}
\input{appL_aniso}
\input{appK_ms_certificates}
\input{appB_constants}
\input{appD_certificates}

\section*{Code and data availability}
The archive \anc{anc/anc.zip} contains the finite combinatorial certificates M1--M4 and their exact verification programs for Appendix~\ref{app:ms-cert}, together with optional Part~III cross-checks, selected Appendix~\ref{app:cert} finite-size diagnostics, and the Part~\ref{part:aniso} figure-generation script. After extracting \anc{anc/anc.zip} and entering \anc{anc/}, running \anc{python3 -B verify_all.py} verifies the unified \anc{SHA256SUMS} manifest and all mandatory certificates M1--M4 using only Python~$\ge 3.10$ and its standard library; see the enclosed \anc{anc/README.md} for full details and optional diagnostic suites. The earlier quantitative supplement to \href{https://arxiv.org/abs/2612.02204v3}{arXiv:2612.02204v3} is independent of the verification requirements of the present manuscript.

\input{biblio}
\end{document}

%% file: sec1_intro.tex
\section{Introduction}\label{sec:intro}

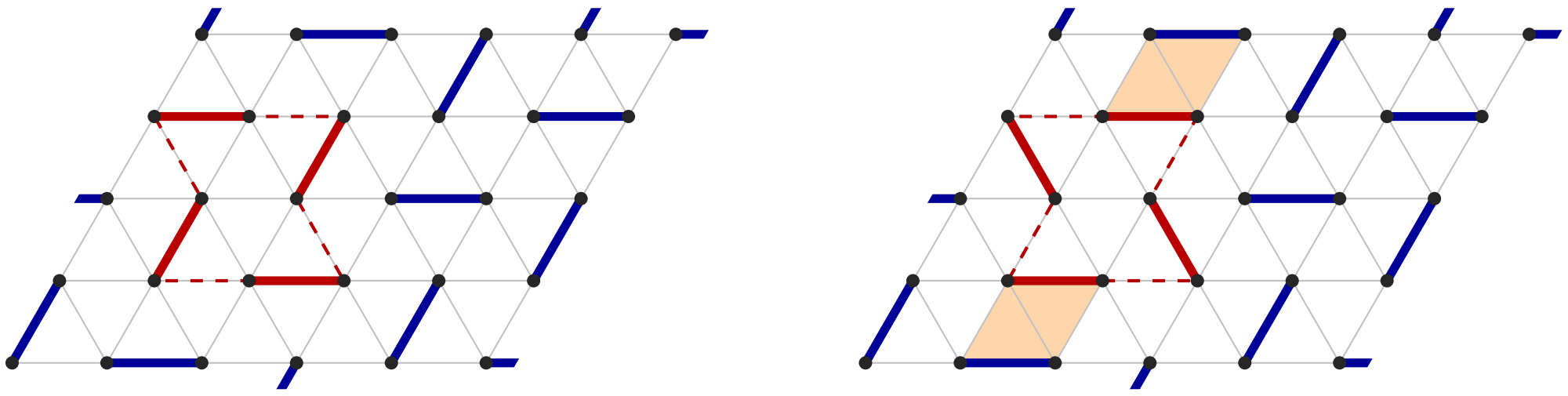
\begin{figure}[!htb]
\centering
\begin{tikzpicture}[x={(0.80cm,0cm)},y={(0.40cm,0.69282cm)}]
  \foreach \panel/\offset in {0/0,1/7.2}{
    \begin{scope}[xshift=\offset cm]
      \begin{scope}
        \clip (-0.32,-0.32)--(5.32,-0.32)--(5.32,4.32)--(-0.32,4.32)--cycle;
        \ifnum\panel=1\relax
          \foreach \j in {0,3}{
            \fill[orange!33] (1,\j)--(2,\j)--(2,\j+1)--(1,\j+1)--cycle;
          }
        \fi
        \foreach \i in {0,...,5}{\draw[black!24,thin] (\i,0)--(\i,4);}
        \foreach \j in {0,...,4}{\draw[black!24,thin] (0,\j)--(5,\j);}
        \foreach \i in {0,...,4}{\foreach \j in {0,...,3}{
          \draw[black!24,thin] (\i,\j+1)--(\i+1,\j);
        }}
        \draw[red!70!black,dashed,thick]
          (2,1)--(3,1)--(2,2)--(2,3)--(1,3)--(0,3)--(1,2)--(1,1)--cycle;
        \foreach \a/\b/\c/\d in {
          -1/2/0/2, 0/0/0/1, 0/4/0/5, 1/0/2/0, 1/4/2/4, 3/-1/3/0, 3/2/4/2,
          3/3/3/4, 4/0/4/1, 4/3/5/3, 4/4/4/5, 5/0/6/0, 5/1/5/2, 5/4/6/4%
        }{
          \draw[blue!60!black,line width=2.1pt,line cap=round] (\a,\b)--(\c,\d);
        }
        \ifnum\panel=0\relax
          \def\oncycle{0/3/1/3,1/1/1/2,2/1/3/1,2/2/2/3}
        \else
          \def\oncycle{0/3/1/2,1/1/2/1,1/3/2/3,2/2/3/1}
        \fi
        \foreach \a/\b/\c/\d in \oncycle{
          \draw[red!72!black,line width=2.1pt,line cap=round] (\a,\b)--(\c,\d);
        }
      \end{scope}
      \foreach \i in {0,...,5}{\foreach \j in {0,...,4}{
        \fill[black!85] (\i,\j) circle[radius=1.6pt];
      }}
      \node[font=\small,anchor=north] at (3.85,-0.7)
        {\ifnum\panel=0\relax (a) Frozen covering $F$\else (b) Two flippable lozenges in $F^b$\fi};
    \end{scope}
  }
\end{tikzpicture}
\caption{Four dimers exchange places with the four dashed bonds on the butterfly $b$. The blue dimers stay fixed. Shading marks the newly flippable lozenges.}
\label{fig:ms-frozen-defect}
\end{figure}

Figure~\ref{fig:ms-frozen-defect} shows the same patch of two dimer coverings---each vertex touching exactly one dimer---that differ on only eight edges. Under the Moessner--Sondhi Hamiltonian, which rotates a pair of parallel dimers across a unit lozenge, no lozenge can flip on the left, whereas two can on the right.

The Hamiltonian has no butterfly flip. Nor can any sequence of lozenge flips lead back to $F$: reversing the last step would give a move out of $F$.

Now suppose the frozen pattern fills only an island. Its center must wait for activity to arrive from the boundary. \emph{Can a single frozen island make the relaxation time of the whole liquid diverge as the system grows?}

\subsection{The liquid at the Rokhsar--Kivelson point}\label{sec:intro-bg}\label{sec:intro-ms}\label{sec:intro-results}

Rokhsar and Kivelson~\cite{RK88} introduced quantum dimer models to capture the physics of a short-range resonating-valence-bond liquid. A flippable lozenge contributes potential energy $V$ and a tunneling matrix element $-t$ between its two orientations. At $V=t$ the two contributions cancel on an equal-amplitude superposition. We thus know a ground state as soon as we know which coverings communicate.

On the square lattice this cancellation occurs at a critical point. The height field has long-wavelength fluctuations, and local flips relax them slowly~\cite{Hen97}. Far on the negative-$V$ side, the dimers order into columns~\cite{GL15}. On the triangular lattice the height description breaks down and static dimer correlations decay exponentially~\cite{FMS02,IIF02}. Moessner and Sondhi~\cite{MS01} proposed that the liquid here is gapped and persists over an interval of $V/t$. Numerical studies traced its excitations and the onset of crystalline order~\cite{RFBIM05,RFBIM06,RFBIM07,LCA08,MM08}. In particular, Ivanov~\cite{Iva04} estimated a minimum single-vison energy of $0.089(1)\,t$ by classical Monte Carlo.

At the Rokhsar--Kivelson (RK) point the Hamiltonian divided by $t$ is the negative generator of a classical process in which each flippable lozenge flips at rate one~\cite{Hen04,CCMP05}. On a nontrivial connected component the inverse gap is the longest relaxation time. A large frozen island at a given location is exponentially rare in its area. Yet a normalized trial wave function can concentrate almost all its weight on coverings containing that island. The gap depends on how readily the dynamics can leave this set.

Write $\T_{L_1,L_2}$ for a triangular torus with $N=L_1L_2$ vertices and $L=\min(L_1,L_2)$. The parities of the dimer counts across two noncontractible cuts label four sectors $\PM_s$, $s\in\Z_2^2$. Let $\mu_s$ be the uniform law on $\PM_s$ and $\psi_s$ the corresponding normalized equal-amplitude vector. For a cycle $\gamma$, $\Pi_\gamma$ projects onto coverings with alternating dimers on $\gamma$, and $F_\gamma$ flips those coverings and vanishes on the rest. With $A=\sum_\lozenge\Pi_\lozenge$ and $H^{(4)}=\sum_\lozenge(\Pi_\lozenge-F_\lozenge)$, the Hamiltonian is
\begin{equation}\label{eq:intro-ms}
 H_{\rm MS}(t,V)=\sum_\lozenge(V\Pi_\lozenge-tF_\lozenge)
 =t(H^{(4)}-\lambda A),\qquad \lambda=\frac{t-V}{t}.
\end{equation}
We will compare it with $H^{(4,6,8)}$, obtained at $V=t$ by also allowing the six-edge triangle and eight-edge butterfly flips of Kenyon and R\'emila~\cite{KR96}. At $V=t$ we ask for the first excitation \emph{within the liquid}. At $V<t$ we ask for the gap \emph{above the lowest four levels}, counting frozen coverings among the competing states.

\begin{maintheorem}{A}[The Moessner--Sondhi $\Z_2$ liquid]\label{thm:intro-ms}
Fix $t>0$ and $\kappa_0\ge1$. On every sufficiently large even-area torus with $\max(L_1,L_2)/L\le\kappa_0$:
\begin{enumerate}[label=(\alph*)]
\item The nonfrozen coverings in each $\PM_s$ form a single component $C_s$ under lozenge flips, with $\mu_s(C_s)\ge1-Ce^{-cN}$. All remaining components are isolated period-$4$ staggered coverings. Their total number is $12$ if both sides are divisible by four, $4$ if one is divisible by four and the other is $2\bmod 4$, and zero otherwise.
\item At $V=t$ the unit-rate lozenge process on each $C_s$ has a volume-independent gap $\gap(\Lgen_{4,C_s})\ge g_*>0$.
\item There exist $\delta,a,g,c,C>0$ such that for $0<\lambda<\delta$ the four liquid ground states are the four lowest eigenstates of $H_{\rm MS}(t,V)$, with
\[
 E_4-E_1\le Ct\,e^{-cL},\qquad E_5-E_4\ge t\min\{g,\,a\lambda N\}.
\]
For fixed $0<\lambda<\delta$ and sufficiently large $L$, a uniformly gapped quasi-local path joins $H_{\rm MS}(t,V)$ to $H^{(4,6,8)}$. The infinite-plane liquid carries $\operatorname{Rep}D(\Z_2)$ braiding on the transported net. The four sectors $\{1,e,m,em\}$ exhaust the irreducible representations satisfying the strict cone criterion on the geometric net.
\end{enumerate}
\end{maintheorem}

\noindent\emph{RK gap:} \S\ref{sec:model} $\to$ Thms.~\ref{thm:fat}, \ref{thm:main} (inputs) $\to$ \S\S\ref{sec:ms-branches}--\ref{sec:ms-gap}.\quad
\emph{$V<t$:} add Lemmas~\ref{lem:thick-buffer}, \ref{lem:gaussian-transport} $\to$ \S\ref{sec:ms-liquid}.

On a torus that admits $F$, the fifth level initially stays at zero as $V$ decreases below $t$. The frozen covering gains no energy, while the liquid has a positive density of flippable lozenges and gains an amount proportional to $(t-V)N$. At a detuning $\lambda$ of order $1/N$ the first liquid excitation crosses the frozen level. This is the origin of the two scales in the lower bound on $E_5-E_4$.

On the plane, a charge can be localized in a cone: the strict cone criterion requires its representation outside any chosen cone to be unitarily equivalent to the vacuum representation. While the geometric net assigns observables to their original lattice regions, the transported net follows them as the Hamiltonian evolves along a gapped path.

\subsection{How activity reaches the center of an island}\label{sec:intro-mechanisms}

Allow the butterfly in Figure~\ref{fig:ms-frozen-defect} to flip, and activity can start deep inside the island. Including the triangle flips as well connects all coverings within each sector and within each fillable planar block with fixed exterior dimers. Both Hamiltonians annihilate $\psi_s$, yet the extra moves strictly increase the Dirichlet form, so a lower bound on the reference gap alone gives no lower bound on the lozenge gap.

To remove the extra moves, try to reproduce each one by lozenge flips. A triangle can always borrow a few nearby dimers and return them after the flip. For a butterfly, failure of a short repair reveals the surrounding pattern: one endpoint of the proposed transition agrees with a staggered covering out to a distance proportional to the repair budget. The longer a repair must be, the more we know about the region through which it must pass.

At the first place where the covering departs from the frozen pattern, a few lozenge flips can send a butterfly defect into the island. The difficulty is getting it to the center without routing too many configurations through the same intermediate flip. This is the congestion problem in path comparison~\cite{DSC93}.

The defect can leave a record of its passage. At each of $J$ separated locations it can deposit a copy or move on. The copies distinguish the $2^J$ possible outcomes and let us reconstruct earlier choices from an intermediate configuration. Sharing the load among these paths pays for bringing activity into the island.

If the island fills the entire observation window, there is no route in from a visible boundary. But there is also no fluctuation within the window: its lozenge orbit consists of one covering. Enlarging the window then costs a \emph{difference} of variances. These differences telescope as the window grows. Related distinctions between a blocked region and a blocked system arise in kinetically constrained spin models~\cite{FA84,CMRT08}.

The resulting estimate rules out a slow mode by comparing two powers of the window size. For a test function of Dirichlet energy $E$, the sum of the local orbit variances over all translates of a side-$n$ window is at most $n^{2+o(1)}E$. An eigenfunction with eigenvalue at most $n^{-2}$ would instead require at least $cn^4E$, by a localization argument related to finite-size gap criteria~\cite{Kna88,GM16,LM19,Ans20}. A single sufficiently large $n$, fixed before the thermodynamic limit, separates these powers.

The island also explains why stability is one-sided. Increasing $V$ favors $F$; decreasing $V$ raises its energy \emph{relative to the liquid}. A two-sided perturbation estimate would try to bound this increase by the local RK energy, which is zero on $F$. For a lower bound we need only control the negative part. We average the reward for flippable lozenges with a nonnegative time kernel and subtract its liquid expectation. On a locally frozen filling the truncated average vanishes, leaving a nonnegative scalar. Its negative part is exactly zero.

\subsection{The reference liquid and its boundary}\label{sec:intro-related}

For bipartite tilings, rapid relaxation can be proved by coupling two configurations through the partial order on their height functions~\cite{LRS01,RT00,Wil04,LT15,LT23,AT26}. Without a height function on the triangular lattice, we instead quantify how strongly the dimer pattern on one side of a strip can influence the other: weak dependence lets us resample overlapping blocks and resolve those updates into microscopic flips~\cite{MO94a,MO94b,MOS94,Mar99,Ces01,CP21}.

Cutting out a block exposes a boundary where the auxiliary Kasteleyn operator $iK$, whose bulk spectrum is gapped with band Chern number $\pm1$~\cite{NO17}, supports a chiral Majorana edge mode even though the dimer liquid itself is time-reversal invariant. As a result, individual entries of $K^{-1}$ can stay of order one between distant boundary sites, bringing edge-mode propagation familiar from quantum Hall systems~\cite{FGW00} into a classical probability estimate.

Because each dimer occupies two endpoints, the connected part of a two-dimer Pfaffian involves the determinant of the $2\times2$ cross block between them, where a single chiral channel produces proportional rows and drops out identically. The same cancellation extends to arbitrary boundary configurations, allowing the largest singular value of the cross block to stay large as long as the second singular value decays exponentially.

The reference Hamiltonian is $H^{(4,6,8)}=t\sum_{\gamma\in\mathcal K}(\Pi_\gamma-F_\gamma)$, where $\mathcal K$ is the family of lozenges, triangles and butterflies. To allow perturbations that violate the matching constraint, put a qubit on each edge and charge $U>0$ at each vertex whose occupation number $N_v$ differs from one. Write $\widetilde H_{0,\boldsymbol r}$ for this extension with flip rates $\boldsymbol r$.

\begin{maintheorem}{B}[The reference liquid]\label{thm:intro-kr}
Take uniform flip rate $t>0$, or any bounded flip-rate field $\boldsymbol r$ on $\mathcal K$ (optionally augmented by finite-range contractible even cycles $\mathcal A_+$) with uniform lower bound $r_-:=\inf_{\gamma\in\mathcal K}r_\gamma>0$ (see~\eqref{eq:intro-rates}), replacing $t$ by $r_-$ in the gap bounds.
\begin{enumerate}[label=(\alph*)]
\item On sufficiently large even-area tori of arbitrary aspect ratio, the ground space is $\operatorname{span}\{\psi_s:s\in\Z_2^2\}$, the gap is at least $ct>0$, and the four states satisfy exponential local topological quantum order (LTQO). A uniform gap lower bound also holds on large parallelograms of aspect ratio in $[1/2,2]$ with any admissible boundary condition and on every extremal infinite-volume uniform dimer Gibbs measure.
\item For fixed $U,a>0$ and $N\le C_{\rm vol}L^k$, every self-adjoint perturbation of $\widetilde H_{0,\boldsymbol r}$ with exponential interaction norm $\|\Phi\|_a<J_*$ leaves a uniform gap above the four lowest states, with $E_4-E_1\le Ce^{-c'L}$.
\item The infinite-plane frustration-free state $\omega$ is unique, pure and translation-invariant. The monomer and vison generate four invertible sectors $\{1,e,m,em\}$ with braided category equivalent to $\operatorname{Rep}D(\Z_2)$. They exhaust the irreducible representations satisfying the strict cone criterion. This classification transfers along thermodynamically consistent spectral flows in the stability ball. No uniformly gapped smooth local path connects a Hamiltonian in this ball to the double-semion code~\cite{DOVM19}.
\end{enumerate}
\end{maintheorem}

In exactly solvable dimer liquids on the kagome lattice~\cite{MSP02} and on certain nonplanar lattices~\cite{WNIS26}, the local projectors commute. Here the projectors overlap and generally fail to commute. To apply frustration-free stability theory~\cite{BHM10,MZ13,NSY22,NSY24}, we use the same boundary estimates to show that the effect of changing the boundary filling on a probe deep inside a box is exponentially small.

Fourfold degeneracy by itself would leave the double-semion phase as a possibility. One can tell the phases apart by asking which operations on the four states can be performed in a narrow band winding around the torus. In the dimer liquid, the same complex conjugation fixes every minimal projector for each of the three winding directions. The double-semion ribbon algebras admit no such conjugation.

On the plane a vison is the endpoint of a string of signs. Making a monomer is harder: flipping the occupations along a prescribed path can leave defects all along it. Instead we create pairs of monomers in disjoint boxes and annihilate neighboring partners in a second layer of boxes. As the last partner recedes to infinity, only one monomer remains near the origin. The nonzero long-distance monomer correlation~\cite{FMS02,BE07,BB17} enters the construction of these local operations. To decide whether another charge could have escaped this construction, we study a square annulus. A gap bound independent of its outer radius lets us send that radius to infinity while keeping the charge inside a finite core.

\subsection{Approaching the square lattice}\label{sec:intro-aniso}

Varying the bond weights can drive a topological transition in a dimer liquid~\cite{SSLABG26,SSSG26,FMBL26}. Here we assign weight $z$ to each diagonal dimer and weight one to the remaining bonds, so that heat-bath updates for either move set are reversible for $\pi_z(D)\propto z^{n_d(D)}$, where $n_d(D)$ counts the diagonal dimers in $D$. As $z\downarrow0$ the equilibrium measure approaches the critical square-lattice dimer model~\cite{FMS02,SI11}, where a staggered dimer density becomes conserved under square plaquette flips and relaxes only through moves that create or break diagonal pairs.

A lozenge can create a pair of adjacent diagonal dimers and erase it on the very next flip, so an observable corrected to ignore isolated pairs changes only when another diagonal dimer already sits nearby. Its Dirichlet energy therefore multiplies the pair-creation rate, of order $z^2$, by the dilute diagonal density, of order $z^2\log(1/z)$, whereas a triangle flip can slide one dimer of the pair along the diagonal and separate it in a single move.

\begin{maintheorem}{C}[Diagonal fugacity and the square-lattice limit]\label{thm:intro-aniso}
Use unit-clock heat-bath rates for $\pi_z$ on even square tori $\T_{L,L}$. Write $H_{\rm KR}(z)$ for the reference Hamiltonian and $H_4(z)$ for its lozenge terms.
\begin{enumerate}[label=(\alph*)]
\item On every compact $I=[z_0,1]\subset(0,1]$ and all sufficiently large tori, $H_{\rm KR}(z)$ and the restrictions of $H_4(z)$ to the liquid branches $C_s$ (with branch gaps denoted $\gap_4(C_s)$) have uniform gaps $g_I,g_I^{\rm pure}>0$. The four reference sector states $\psi_s(z)$ and the four liquid branch states $\phi_s(z)$ satisfy exponential torus LTQO. The edge-qubit reference model has an open neighborhood of stable perturbations uniform on $I$. For $H_4(z)-\lambda A$ with $0<\lambda<\delta_I$, the four liquid ground states are the lowest four states and
\[
 E_4-E_1\le Ce^{-cL},\qquad E_5-E_4\ge\min\{g,a_I\lambda N\}.
\]
When $a_I\lambda N\ge g$, a uniformly gapped quasi-local path joins this Hamiltonian to $H_{\rm KR}(1)=\frac12 H^{(4,6,8)}|_{t=1}$.
\item In the iterated limit $L\to\infty$ through even sizes followed by $z\downarrow0$, the variational upper bounds are
\begin{align*}
 \limsup_{z\downarrow0}\frac{\limsup_{L\to\infty}\gap(H_{\rm KR}(z))}{z^2}
 &\le 8\pi,\\
 \limsup_{z\downarrow0}\frac{\limsup_{L\to\infty}\max_{s\in\Z_2^2}\gap_4(C_s)}{z^4\log(1/z)}
 &\le 8(1-\pi^{-1})^2 .
\end{align*}
Restoring triangle flips raises the Dirichlet energy density of the corrected lozenge observable to $\Theta(z^2)$.
\end{enumerate}
\end{maintheorem}

For the lower bound at fixed $z>0$, the useful choice is where to cut the lattice. A boundary parallel to the weak bonds leaves both inward bond directions strong, so the boundary estimate survives at every positive fugacity. Whether the two dynamics approach criticality on different time scales remains open.

\begin{table}[!htbp]
\centering\scriptsize
\setlength{\tabcolsep}{3.0pt}
\renewcommand{\arraystretch}{1.05}
\begin{tabular}{>{\raggedright\arraybackslash}p{3.0cm}>{\raggedright\arraybackslash}p{3.0cm}>{\raggedright\arraybackslash}p{4.3cm}>{\raggedright\arraybackslash}p{3.0cm}}
\toprule
Model / Hamiltonian & Rates \& equilibrium law & Torus geometry ($L=\min(L_1,L_2)$) & Result \& location \\
\midrule
Reference $H^{(4,6,8)}$ ($\widetilde H_{0,\boldsymbol r}$ on qubits) & Unit-rate / general $\boldsymbol r$, uniform $\mu_s$ & Arbitrary aspect ratio (RK gap, LTQO); $N\le C_{\rm vol}L^k$ (open-ball stability) & Theorem~\ref{thm:intro-kr}, Parts~\ref{part:gap}--\ref{part:stability} \\
Standard MS $H_{\rm MS}(t,V)$ ($V\le t$) & Unit-rate lozenge flips; uniform on $C_s$ at $V=t$ & Arbitrary aspect ratio (branches, RK LTQO); bounded $\max(L_1,L_2)/L\le\kappa_0$ (gap, $V<t$) & Theorem~\ref{thm:intro-ms}, Part~\ref{part:ms} \\
Anisotropic KR $H_{\rm KR}(z)$ ($H_0(z)$) & Heat-bath $\{4,6,8\}$, Gibbs $\pi_z\propto z^{n_d}$ & Even square $\T_{L,L}$ (gap, stability, $z^2$ bound); arbitrary even$\times$even (LTQO) & Theorem~\ref{thm:intro-aniso}, Part~\ref{part:aniso} (\S\S\ref{sec:aniso-endpoint}--\ref{sec:aniso-kr}, \ref{sec:aniso-offrk}) \\
Anisotropic lozenge $H_4(z)-\lambda A$ & Heat-bath lozenges; Gibbs $\pi_z$ on $C_s$ at $\lambda=0$ & Even square $\T_{L,L}$ (gap, $V<t$ phase, $z^4\log(1/z)$ bound) & Theorem~\ref{thm:intro-aniso}, Part~\ref{part:aniso} (\S\S\ref{sec:aniso-endpoint}, \ref{sec:aniso-pure}--\ref{sec:aniso-offrk}) \\
\bottomrule
\end{tabular}
\vspace{4pt}
\caption{Summary of the four models, rate normalizations, equilibrium weights, and torus geometry assumptions across Main Theorems~\ref{thm:intro-ms}--\ref{thm:intro-aniso}.}
\label{tab:models-overview}
\end{table}

The extra flips let us resample a box with its exterior held fixed, which is why the proof begins with the reference liquid (Theorem~\ref{thm:intro-kr}, Parts~\ref{part:gap} and~\ref{part:stability}). Part~\ref{part:ms} removes the extra flips and proves Theorem~\ref{thm:intro-ms}. Part~\ref{part:aniso} then varies the equilibrium weights for both dynamics (Theorem~\ref{thm:intro-aniso}).

%% file: sec2_model.tex
\section{Dimer flips and the RK--Markov correspondence}\label{sec:model}

\subsection{Lattice, moves, and the general-weight RK Hamiltonian}\label{sec:model-lattice}
We realize the triangular lattice $\T$ on vertex set $\Z^2$, with edges $\{v,v+e\}$ for $e\in\{e_1,e_2,e_3\}$, where
\[
 e_1=(1,0),\qquad e_2=(0,1),\qquad e_3=(1,-1).
\]
In the isoradial embedding, $e_1$ and $e_2$ are unit vectors at angle $\pi/3$. The bounded faces are the \emph{up triangles} $\{v,v+e_1,v+e_2\}$ and the \emph{down triangles} $\{v+e_1,v+e_2,v+e_1+e_2\}$. For a finite graph $G$, we write $\PM(G)$ for the set of dimer coverings (perfect matchings) of $G$, and $Z(G):=|\PM(G)|$. The torus $\T_{L_1,L_2}$ is the quotient of $\T$ by $L_1\Z\times L_2\Z$.

An \emph{elementary Kenyon--R\'emila (KR) cycle} is the boundary cycle of one of the following unions of triangular faces, in any lattice translate and any rotation by a multiple of $\pi/3$:
\begin{itemize}
\item $L$ (\emph{lozenge}, length $4$): two triangles sharing an edge (three orientations);
\item $T$ (\emph{triangle}, length $6$): the four triangles forming a triangle of side two (two orientations);
\item $B$ (\emph{butterfly}, length $8$): a lozenge together with the four triangles adjacent to its four boundary edges (three orientations).
\end{itemize}
Let $\mathcal K$ denote the family of all elementary KR cycles on $\T$, and let $\mathcal A_+$ be an optional (possibly empty) finite-range family of simple, contractible even cycles of uniformly bounded diameter $R_0<\infty$ ($R_0:=0$ when $\mathcal A_+=\emptyset$) with uniformly bounded incidence per edge. For a finite subgraph or torus $G$ (assuming $\min(L_1,L_2)\ge\max(4,2R_0+1)$ on $\T_{L_1,L_2}$ so that every cycle in $\mathcal K\cup\mathcal A_+$ is simple and contractible), write $\Moves(G)$ for the cycles of $\mathcal K$ contained in $G$, and $\Moves_+(G)$ for those of $\mathcal K\cup\mathcal A_+$.

Given $\sigma\in\PM(G)$, a cycle $\gamma\in\Moves_+(G)$ is \emph{active} at $\sigma$ if every second edge of $\gamma$ belongs to $\sigma$. In that case the symmetric difference $\sigma^\gamma:=\sigma\triangle\gamma$ is again in $\PM(G)$; passing from $\sigma$ to $\sigma^\gamma$ is the \emph{move} along $\gamma$. Activity is symmetric: $\gamma$ is active at $\sigma^\gamma$ and $(\sigma^\gamma)^\gamma=\sigma$. The \emph{KR flip graph} of $G$ has vertex set $\PM(G)$ and edges $\{\sigma,\sigma^\gamma\}$ for active moves $\gamma\in\Moves(G)$. Given a rate field $\boldsymbol r$ satisfying~\eqref{eq:intro-rates} below, the \emph{positive-rate flip graph} of $(G,\boldsymbol r)$ has vertex set $\PM(G)$ and edges $\{\sigma,\sigma^\gamma\}$ for active moves $\gamma\in\Moves_+^{\boldsymbol r}(G):=\{\gamma\in\Moves_+(G):r_\gamma>0\}$.

Let $\mathcal H_G=\ell^2(\PM(G))$ with orthonormal basis $\{|\sigma\rangle:\sigma\in\PM(G)\}$. For each cycle $\gamma\in\Moves_+(G)$, define the diagonal projection and flip operator
\[
 \Pi_\gamma=\sum_{\sigma:\,\gamma\text{ active}}|\sigma\rangle\langle\sigma|,\qquad
 F_\gamma=\sum_{\sigma:\,\gamma\text{ active}}|\sigma^\gamma\rangle\langle\sigma|.
\]
For any positive bounded flip-rate field $\boldsymbol r=(r_\gamma)_{\gamma\in\mathcal K\cup\mathcal A_+}$ satisfying
\begin{equation}\label{eq:intro-rates}
 r_-:=\inf_{\gamma\in\mathcal K}r_\gamma>0,\qquad
 r_\gamma\ge 0\ \ (\gamma\in\mathcal A_+),\qquad
 r_+:=\sup_{\gamma\in\mathcal K\cup\mathcal A_+}r_\gamma<\infty,
\end{equation}
the \emph{weighted KR quantum dimer Hamiltonian} along the RK cone ($v_\gamma=t_\gamma=r_\gamma$) is
\begin{equation}\label{eq:rkform}
 H_{\boldsymbol r,G}=\sum_{\gamma\in\Moves_+(G)}r_\gamma\bigl(\Pi_\gamma-F_\gamma\bigr)
    =\frac{1}{2}\sum_{\gamma\in\Moves_+(G)}r_\gamma\sum_{\sigma:\,\gamma\text{ active}}\bigl(|\sigma\rangle-|\sigma^\gamma\rangle\bigr)\bigl(\langle\sigma|-\langle\sigma^\gamma|\bigr)\ \ge\ 0.
\end{equation}
Here $\Pi_\gamma-F_\gamma=2p_\gamma$, where $p_\gamma=\frac12(|a_\gamma\rangle-|b_\gamma\rangle)(\langle a_\gamma|-\langle b_\gamma|)$ projects onto the antisymmetric combination of the two alternating matchings. The rates may depend on the shape, orientation and position of a cycle. With $\mathcal A_+=\emptyset$ and $r_\gamma=t>0$ on $\mathcal K$ we obtain $H^{(4,6,8)}=tH_{\boldsymbol 1,G}$; keeping only the lozenges gives $tH^{(4)}$.

\subsection{The RK--Markov correspondence and reduction to unit rates}\label{sec:model-rk}
Let $\Lgen_{\boldsymbol r,G}$ be the generator of the continuous-time Markov chain on $\PM(G)$ that switches each active cycle $\gamma\in\Moves_+(G)$ at rate $r_\gamma$:
\[
 (\Lgen_{\boldsymbol r,G} f)(\sigma)=\sum_{\gamma\in\Moves_+(G):\,\gamma\text{ active at }\sigma}r_\gamma\bigl(f(\sigma^\gamma)-f(\sigma)\bigr).
\]
Because the forward and backward flip rates on each active pair $\{\sigma,\sigma^\gamma\}$ agree, the uniform measure $\mu_G$ on $\PM(G)$ is reversible for $\Lgen_{\boldsymbol r,G}$, with Dirichlet form
\[
 \mathcal E_{\boldsymbol r,G}(f)=\langle f,(-\Lgen_{\boldsymbol r,G})f\rangle_{L^2(\mu_G)}=\frac{1}{2}\sum_{\gamma\in\Moves_+(G)}r_\gamma\sum_{\sigma:\,\gamma\text{ active}}\mu_G(\sigma)\bigl|f(\sigma^\gamma)-f(\sigma)\bigr|^2.
\]
We allow complex-valued functions and use $\Var_\mu(f):=\mu(|f-\mu(f)|^2)$ throughout.
We write $\Lgen_G:=\Lgen_{\boldsymbol 1,G}$ and $\mathcal E_G:=\mathcal E_{\boldsymbol 1,G}$ for the unit-rate generator and Dirichlet form on $\Moves(G)$ ($r_\gamma\equiv 1$, $\mathcal A_+=\emptyset$).

\begin{proposition}[RK--Markov equivalence]\label{prop:rkmarkov}
At the RK cone $v_\gamma=t_\gamma=r_\gamma$, the matrices of $H_{\boldsymbol r,G}$ and $-\Lgen_{\boldsymbol r,G}$ coincide in the basis $\{|\sigma\rangle\}$. Consequently:
\begin{enumerate}[label=(\alph*)]
\item $\ker H_{\boldsymbol r,G}$ is spanned by the indicator vectors $\1_C$ of the connected components $C$ of the positive-rate flip graph of $(G,\boldsymbol r)$ (these coincide with the connected components of the KR flip graph whenever every KR component is invariant under $\Moves_+^{\boldsymbol r}(G)$---in particular on every block, cylinder, and large torus of Section~\ref{sec:irred});
\item on a connected component $C$ of the positive-rate flip graph with at least two coverings, the smallest nonzero eigenvalue of $H_{\boldsymbol r,G}|_{\ell^2(C)}$ equals $\gap(\Lgen_{\boldsymbol r,C})$, where
\[
 \gap(\Lgen_{\boldsymbol r,C})=\inf\Bigl\{\frac{\mathcal E_{\boldsymbol r,C}(f)}{\Var_{\mu_C}(f)}:f\not\equiv\mathrm{const}\Bigr\}
\]
and $\mu_C$ is the uniform measure on $C$. Thus $\gap(\Lgen_{\boldsymbol r,C})$ denotes the smallest positive eigenvalue of $-\Lgen_{\boldsymbol r,C}$; for a singleton the variational infimum is $+\infty$.
\end{enumerate}
\end{proposition}

\begin{proof}
Each unordered active pair $\{\sigma,\sigma^\gamma\}$ contributes the same graph Laplacian block
$r_\gamma\left(\begin{smallmatrix}1&-1\\-1&1\end{smallmatrix}\right)$ to both operators. The Dirichlet form vanishes exactly when $f$ is constant on each positive-rate component, proving (a). On $C$, both the energy and the squared norm of a mean-zero function acquire the same factor $|C|$ on passing from $L^2(\mu_C)$ to $\ell^2(C)$. The Rayleigh quotient therefore gives (b)~\cite{Hen04,CCMP05}.
\end{proof}

The following elementary comparison lemma reduces all spectral-gap lower bounds in Part~\ref{part:gap} to unit rates.

\begin{lemma}[Dirichlet-form reduction to unit rates]\label{lem:rate-comparison}
For any rate field $\boldsymbol r$ satisfying~\eqref{eq:intro-rates}, any finite graph $G$, and any function $f$ on $\PM(G)$,
\[
 \mathcal E_{\boldsymbol r,G}(f)\ge r_-\,\mathcal E_G(f).
\]
Consequently, on any connected component $C$ of the KR flip graph that is invariant under all positive-rate cycles in $\mathcal A_+$ (in particular, every full block fiber or torus sector), $C$ is also a connected component of the positive-rate flip graph of $(G,\boldsymbol r)$ and
\[
 \gap(\Lgen_{\boldsymbol r,C})\ge r_-\,\gap(\Lgen_C).
\]
\end{lemma}

\begin{proof}
Since $r_\gamma\ge r_-$ for every $\gamma\in\Moves(G)$ and $r_\gamma\ge 0$ for every $\gamma\in\mathcal A_+$, dropping the nonnegative $\mathcal A_+$ terms and replacing $r_\gamma$ by $r_-$ on $\Moves(G)$ gives $\mathcal E_{\boldsymbol r,G}(f)\ge r_-\,\mathcal E_G(f)$ pointwise. Dividing by $\Var_{\mu_C}(f)$ yields the gap inequality by Markov-chain comparison~\cite{DSC93}.
\end{proof}

We can therefore set all KR rates to one and omit the extra cycles until Section~\ref{sec:torus-rates}. Removing a KR move is a different matter: it can change the kernel, as Figure~\ref{fig:ms-frozen-defect} illustrates.

\subsection{Topological sectors and the staggered frozen obstruction}\label{sec:model-sectors}
Fix the two non-contractible cuts $\Gamma_1=\{x=L_1-\frac12\}$ and $\Gamma_2=\{y=L_2-\frac12\}$ of $\T_{L_1,L_2}$. For $\sigma\in\PM(\T_{L_1,L_2})$, let $s_i(\sigma)\in\Z_2$ be the parity of the number of dimers of $\sigma$ crossing $\Gamma_i$. Every move in $\mathcal K\cup\mathcal A_+$ switches a contractible cycle, which crosses each cut an even number of times, and hence preserves $s(\sigma)=(s_1(\sigma),s_2(\sigma))$. The flip graph therefore decomposes into four invariant \emph{topological sectors} $\PM_s:=\{\sigma\in\PM(\T_{L_1,L_2}):s(\sigma)=s\}$, $s\in\Z_2^2$, with cardinalities $Z_s:=|\PM_s|$. For any horizontal cut, the parity of crossing dimers equals $s_2(\sigma)$ up to the deterministic shift $L_1\cdot(\text{number of rows below})\bmod 2$.

\begin{remark}[Staggered frozen states under pure $4$-cycle moves]\label{rem:frozen}
The two coverings in Figure~\ref{fig:ms-frozen-defect} have the same crossing parities whenever the staggered pattern fits on the torus: the butterfly bounds a disk. They belong to different components under lozenge flips~\cite{MS01,RZ23}. Thus fixing the sector need not fix the component on which to compute the gap.
\end{remark}

\subsection{Rate and energy conventions}\label{sec:architecture}\label{sec:notation}
The rates $r_\gamma$ change the clocks of the flips but leave the equilibrium weights uniform. The fugacity $z$ changes the equilibrium weights themselves. The distinction matters even at $z=1$: a unit-rate flip always switches an active cycle, whereas a heat-bath update chooses either alternating pattern with probability $1/2$.

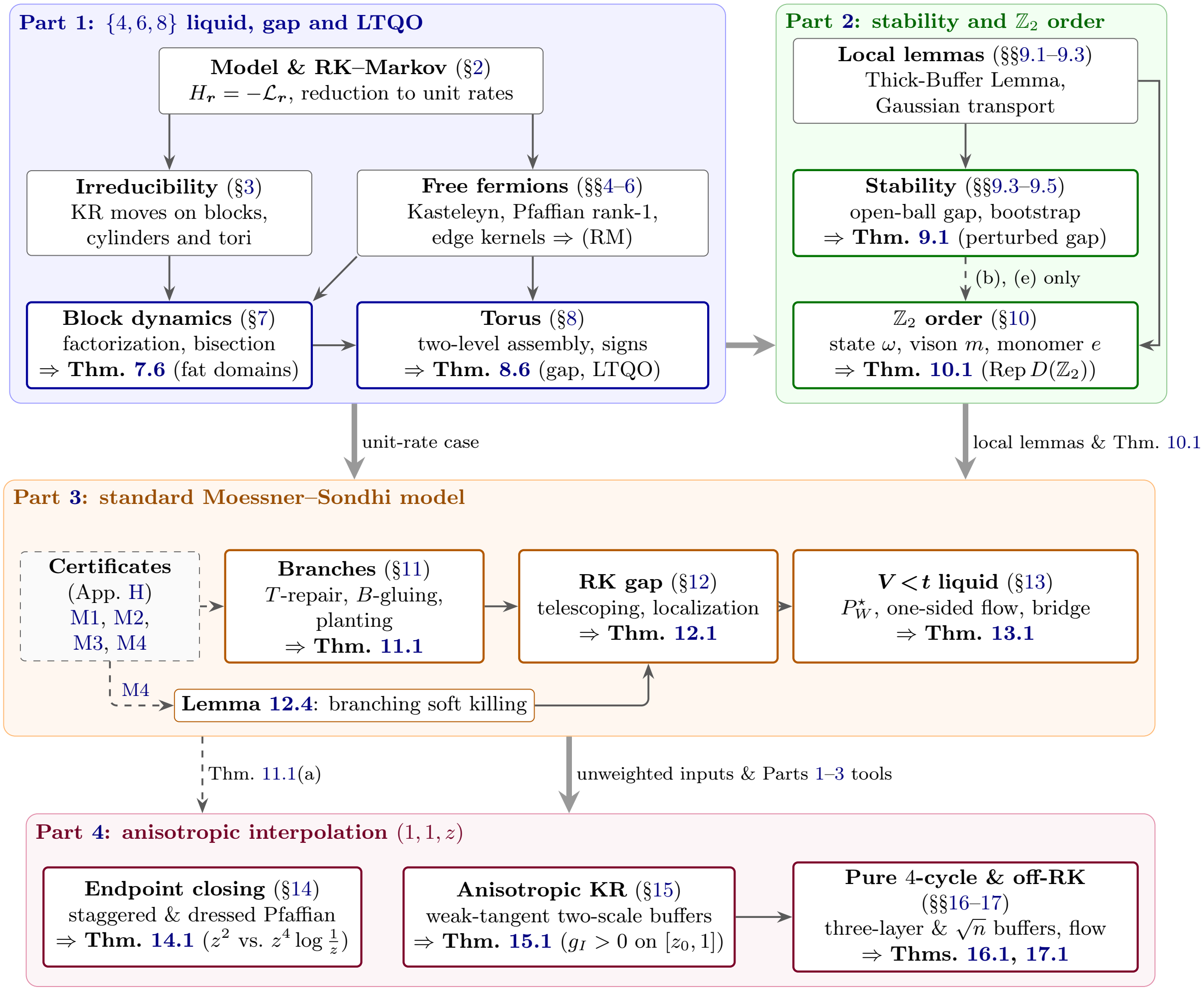
\begin{figure}[tbp]
\centering
\resizebox{\textwidth}{!}{%
\begin{tikzpicture}[
  >=Stealth,
  box/.style={draw=black!60, rounded corners=2pt, fill=white,
    align=flush center, font=\footnotesize, inner sep=3pt, minimum height=10mm},
  thmI/.style={box, draw=blue!60!black, line width=0.9pt},
  thmII/.style={box, draw=green!45!black, line width=0.9pt},
  thmIII/.style={box, draw=orange!70!black, line width=0.9pt, minimum height=17mm},
  thmIV/.style={box, draw=purple!65!black, line width=0.9pt, minimum height=15mm},
  crt/.style={box, dashed, fill=black!2},
  arr/.style={->, thick, draw=black!65},
  bus/.style={-{Stealth[length=3.4mm,width=3.2mm]}, line width=2.4pt, draw=black!40},
  buslbl/.style={font=\scriptsize, align=left, inner sep=2pt},
  part/.style={rounded corners=5pt, inner xsep=7pt, inner ysep=6pt},
  plbl/.style={font=\footnotesize\bfseries, anchor=north west, inner sep=4pt}
]
\node[box, text width=5.6cm] (model) at (4.95,0)
  {\textbf{Model \& RK--Markov} (\S\ref{sec:model})\\ $H_{\boldsymbol r}=-\Lgen_{\boldsymbol r}$, reduction to unit rates};
\node[box, text width=4.1cm] (irred) at (2.2,-2.0)
  {\textbf{Irreducibility} (\S\ref{sec:irred})\\ KR moves on blocks,\\ cylinders and tori};
\node[box, text width=5.1cm] (ff) at (7.7,-2.0)
  {\textbf{Free fermions} (\S\S\ref{sec:kasteleyn}--\ref{sec:edge})\\ Kasteleyn, Pfaffian rank-1,\\ edge kernels $\Rightarrow$ (RM)};
\node[thmI, text width=4.1cm] (c2) at (2.2,-4.0)
  {\textbf{Block dynamics} (\S\ref{sec:block})\\ factorization, bisection\\ $\Rightarrow$ \textbf{Thm.~\ref{thm:fat}} (fat domains)};
\node[thmI, text width=5.1cm] (c1) at (7.7,-4.0)
  {\textbf{Torus} (\S\ref{sec:torus})\\ two-level assembly, signs\\ $\Rightarrow$ \textbf{Thm.~\ref{thm:main}} (gap, LTQO)};
\draw[arr] (model.south -| irred.north) -- (irred.north);
\draw[arr] (model.south -| ff.north) -- (ff.north);
\draw[arr] (irred) -- (c2);
\draw[arr] (ff.south west) -- (c2.north east);
\draw[arr] (ff) -- (c1);
\draw[arr] (c2) -- (c1);
\coordinate (top1) at (4.95,0.95);

\node[box, text width=5.0cm] (tb) at (14.25,0)
  {\textbf{Local lemmas} (\S\S\ref{sec:stab-setup}--\ref{sec:stab-gap})\\ Thick-Buffer Lemma,\\ Gaussian transport};
\node[thmII, text width=5.0cm] (d1) at (14.25,-2.0)
  {\textbf{Stability} (\S\S\ref{sec:stab-gap}--\ref{sec:stab-counterexample})\\ open-ball gap, bootstrap\\ $\Rightarrow$ \textbf{Thm.~\ref{thm:stability}} (perturbed gap)};
\node[thmII, text width=5.0cm] (d2) at (14.25,-4.0)
  {\textbf{$\Z_2$ order} (\S\ref{sec:toporder})\\ state $\omega$, vison $m$, monomer $e$\\ $\Rightarrow$ \textbf{Thm.~\ref{thm:toporder}} ($\operatorname{Rep}D(\Z_2)$)};
\draw[arr] (tb) -- (d1);
\draw[arr, dashed] (d1) -- node[right, font=\scriptsize] {(b), (e) only} (d2);
\draw[arr] (tb.east) -- ++(0.32,0) |- (d2.east);
\coordinate (top2) at (14.25,0.95);
\coordinate (right2) at (17.05,-2.0);

\node[crt, text width=2.5cm] (cert) at (1.3,-7.95)
  {\textbf{Certificates}\\ (App.~\ref{app:ms-cert})\\ \ref{cert:ms-m1}, \ref{cert:ms-lock},\\ \ref{cert:ms-lock-gluing}, \ref{cert:ms-branching}};
\node[thmIII, text width=3.7cm] (a1) at (5.0,-7.95)
  {\textbf{Branches} (\S\ref{sec:ms-branches})\\ $T$-repair, $B$-gluing, planting\\ $\Rightarrow$ \textbf{Thm.~\ref{thm:ms-branches}}};
\node[thmIII, text width=3.7cm] (a2) at (9.45,-7.95)
  {\textbf{RK gap} (\S\ref{sec:ms-gap})\\ telescoping, localization\\ $\Rightarrow$ \textbf{Thm.~\ref{thm:ms-gap}}};
\node[box, draw=orange!70!black, minimum height=0pt] (kill) at (5.0,-9.45)
  {\textbf{Lemma~\ref{lem:ms-local-decomp}}: branching soft killing};
\node[thmIII, text width=5.0cm] (b) at (14.25,-7.95)
  {$\boldsymbol{V\!<\!t}$ \textbf{liquid} (\S\ref{sec:ms-liquid})\\ $P_W^\star$, one-sided flow, bridge\\ $\Rightarrow$ \textbf{Thm.~\ref{thm:ms-liquid-phase}}};
\draw[arr, dashed] (cert) -- (a1);
\draw[arr, dashed, rounded corners=3pt] (cert.south) |- node[pos=.7, above, font=\scriptsize] {\ref{cert:ms-branching}} (kill.west);
\draw[arr, rounded corners=3pt] (kill.east) -| (a2.south);
\draw[arr] (a1) -- (a2);
\draw[arr] (a2) -- (b);
\coordinate (top3) at (5.0,-6.25);

\node[thmIV, text width=4.6cm] (e2) at (2.7,-12.65)
  {\textbf{Endpoint closing} (\S\ref{sec:aniso-endpoint})\\ staggered \& dressed Pfaffian\\ $\Rightarrow$ \textbf{Thm.~\ref{thm:aniso-closing}} ($z^2$ vs.\ $z^4\log\frac1z$)};
\node[thmIV, text width=4.8cm] (e1) at (8.25,-12.65)
  {\textbf{Anisotropic KR} (\S\ref{sec:aniso-kr})\\ weak-tangent two-scale buffers\\ $\Rightarrow$ \textbf{Thm.~\ref{thm:aniso-kr}} ($g_I>0$ on $[z_0,1]$)};
\node[thmIV, text width=5.0cm] (f12) at (14.25,-12.65)
  {\textbf{Pure $4$-cycle \& off-RK} (\S\S\ref{sec:aniso-pure}--\ref{sec:aniso-offrk})\\ three-layer \& $\sqrt{n}$ buffers, flow\\ $\Rightarrow$ \textbf{Thms.~\ref{thm:aniso-pure}, \ref{thm:aniso-offrk}}};
\draw[arr] (e1) -- (f12);
\coordinate (top4) at (8.25,-11.30);

\begin{scope}[on background layer]
  \node[part, fill=blue!5, draw=blue!40, fit=(top1)(model)(irred)(ff)(c2)(c1)] (P1) {};
  \node[part, fill=green!5, draw=green!50!black!45, fit=(top2)(tb)(d1)(d2)(right2)] (P2) {};
  \node[part, fill=orange!6, draw=orange!55, fit=(top3)(cert)(a1)(kill)(a2)(b)] (P3) {};
  \node[part, fill=purple!4, draw=purple!45, fit=(top4)(e2)(e1)(f12)] (P4) {};
\end{scope}
\node[plbl, text=blue!55!black] at (P1.north west) {Part~\ref{part:gap}: $\{4,6,8\}$ liquid, gap and LTQO};
\node[plbl, text=green!40!black] at (P2.north west) {Part~\ref{part:stability}: stability and $\Z_2$ order};
\node[plbl, text=orange!60!black] at (P3.north west) {Part~\ref{part:ms}: standard Moessner--Sondhi model};
\node[plbl, text=purple!60!black] at (P4.north west) {Part~\ref{part:aniso}: anisotropic interpolation $(1,1,z)$};

\draw[bus] (P1.east |- c1) -- (P2.west |- c1);
\draw[bus] (P1.south -| a1.north) -- node[buslbl, right] {unit-rate case} (P3.north -| a1.north);
\draw[bus] (P2.south -| b.north) -- node[buslbl, right] {local lemmas \& Thm.~\ref{thm:toporder}} (P3.north -| b.north);
\draw[arr, dashed] (P3.south -| e2.north) -- node[buslbl, right] {Thm.~\ref{thm:ms-branches}(a)} (P4.north -| e2.north);
\draw[bus] (P3.south -| e1.north) -- node[buslbl, right] {unweighted inputs \& Parts~\ref{part:gap}--\ref{part:ms} tools} (P4.north -| e1.north);
\end{tikzpicture}%
}
\caption{Dependencies among the proofs. The pure-lozenge argument uses the unit-rate reference model; Theorem~\ref{thm:aniso-closing}(b) uses Theorem~\ref{thm:ms-branches}(a) and the domino bound of Appendix~\ref{app:aniso-offrk}. Table~\ref{tab:dependencies} lists the individual inputs.}
\label{fig:roadmap}
\end{figure}

At unit fugacity the normalizations are
\[
 H^{(4,6,8)}=tH_{\boldsymbol 1},\qquad
 H_{\rm MS}(t,t)=tH^{(4)},\qquad
 H_{\rm KR}(1)=\tfrac12 H_{\boldsymbol 1},\qquad H_4(1)=\tfrac12 H^{(4)}.
\]
Figure~\ref{fig:roadmap} shows how the two dynamics enter the proof. Table~\ref{tab:notation} lists notation shared across the paper; Appendix~\ref{app:constants} collects the remaining symbols and constants.

\begin{table}[htbp]
\centering\scriptsize
\setlength{\tabcolsep}{2.6pt}
\renewcommand{\arraystretch}{0.88}
\begin{tabular}{>{\raggedright\arraybackslash}p{2.9cm}>{\raggedright\arraybackslash}p{9.5cm}>{\raggedright\arraybackslash}p{1.3cm}}
\toprule
Symbol & Meaning & Defined \\
\midrule
$\T$, $\T_{L_1,L_2}$, $N$, $L$ & Triangular lattice on $\Z^2$, torus $\Z_{L_1}\times\Z_{L_2}$, volume $N=L_1L_2$, $L=\min(L_1,L_2)$ & \S\ref{sec:model-lattice} \\
$e_1,e_2,e_3$ & Lattice bond vectors $(1,0)$, $(0,1)$, $(1,-1)$ & \S\ref{sec:model-lattice} \\
$\PM(G)$, $Z(G)$ & Set of dimer coverings (perfect matchings) of $G$ and its size $|\PM(G)|$ & \S\ref{sec:model-lattice} \\
$L, T, B$, $\mathcal K$, $\mathcal A_+$ & Elementary $\{4,6,8\}$-cycles $\mathcal K$ (lozenge, triangle, butterfly) and optional $\mathcal A_+$ & \S\ref{sec:model-lattice} \\
$\boldsymbol r, r_-, r_+$ & Flip-rate field, $r_-=\inf_{\gamma\in\mathcal K}r_\gamma>0$, $r_+=\sup_{\gamma\in\mathcal K\cup\mathcal A_+}r_\gamma<\infty$ & \S\ref{sec:model-lattice} \\
$H_{\boldsymbol r}$, $H^{(4,6,8)}$, $\widetilde H_{0,\boldsymbol r}$ & Weighted KR RK Hamiltonian, uniform case ($r_\gamma\equiv t$), edge-qubit embedding & \S\ref{sec:model-lattice}, \S\ref{sec:stab-setup} \\
$H^{(4)}$, $A$, $H_{\rm MS}(t,V)$ & Pure-lozenge RK Hamiltonian $-\Lgen_4$, active-lozenge count, $t(H^{(4)}-\lambda A)$ & \S\ref{sec:intro-ms}, \S\ref{sec:ms-branches} \\
$H_{\rm KR}(z)$, $H_4(z)$, $\pi_z$ & Anisotropic $(1,1,z)$ heat-bath KR and pure-$4$-cycle RK Hamiltonians, Gibbs law & \S\ref{sec:aniso-setup} \\
$\Lgen_{\boldsymbol r,G}$, $\mathcal E_{\boldsymbol r,G}$, $\mu_G$ & Weighted KR Markov generator, Dirichlet form, uniform measure on $\PM(G)$ & \S\ref{sec:model-rk} \\
$\Gamma_1,\Gamma_2$, $s$, $\PM_s$, $\psi_s$ & Non-contractible torus cuts, topological sector $s\in\Z_2^2$, sector coverings and state & \S\ref{sec:model-sectors}, \S\ref{sec:torus-ltqo} \\
$\gap(\cdot)$, $\gamma(Q)$ & Spectral gap of $-\Lgen$ and minimum local gap of block $Q$ over all BCs & \S\ref{sec:model-rk}, \S\ref{sec:irred-local} \\
\bottomrule
\end{tabular}
\caption{Core global notation (part-specific notation is summarized in Table~\ref{tab:notation-parts}, Appendix~\ref{app:constants}).}
\label{tab:notation}
\end{table}

%% file: sec3_irred.tex
\section{Irreducibility on blocks, cylinders, and tori}\label{sec:irred}

To compare block resampling with microscopic flips, the local moves must connect every filling of a box consistent with its fixed exterior. The KR move set satisfies this local irreducibility on every planar block, while on a cylinder or torus the moves connect all coverings sharing the same winding parities. This contrast is what lets us assemble the torus gap from planar blocks.

\subsection{Blocks, boundary conditions, and local irreducibility}\label{sec:irred-local}
A \emph{block} is a finite union $Q$ of closed triangular faces of $\T$ homeomorphic to a closed disc, identified with its graph of vertices and edges. A \emph{boundary condition} on $Q$ is a subset $S$ of outer-face vertices (sites matched to the exterior), called \emph{admissible} if $\PM(Q\setminus S)\neq\emptyset$. Conditioning the uniform dimer measure on the exterior of $Q$ yields the uniform measure $\mu_Q^S$ on $\PM(Q\setminus S)$ (the DLR property).

\begin{theorem}[{\cite{KR96}; see also~\cite{RZ23,HLT24}}]\label{thm:KR}
Let $D$ be a simply connected region of $\T$, meaning a closed lattice disc bounded by a simple cycle of $\T$. Any two perfect matchings of $D$ are connected by a finite sequence of moves along elementary cycles of types $L$, $T$, and $B$ contained in $D$.
\end{theorem}

\begin{theorem}[Local irreducibility]\label{thm:localirred}
Let $G$ be a finite subgraph of $\T$ all of whose bounded faces, in the planar embedding, are unit triangles of $\T$, with $\PM(G)\neq\emptyset$. Then the flip graph of $\PM(G)$ under KR moves is connected. In particular, for every block $Q$ and every admissible boundary condition $S$, the KR moves inside $Q\setminus S$ connect $\PM(Q\setminus S)$.
\end{theorem}

\begin{proof}
Deleting outer-face vertices $u\in S$ merges incident faces with the unbounded face and creates no new bounded face, so every bounded face of $Q\setminus S$ is a unit triangle. For $\sigma_1,\sigma_2\in\PM(G)$, any outermost alternating cycle $\gamma$ of $\sigma_1\triangle\sigma_2$ bounds a simply connected union of triangles $D_\gamma\subset G$ on which both matchings restrict to perfect matchings; Theorem~\ref{thm:KR} converts $\sigma_1|_{D_\gamma}$ into $\sigma_2|_{D_\gamma}$ without modifying the exterior. Applying this to every outermost cycle connects $\sigma_1$ to $\sigma_2$.
\end{proof}

\begin{corollary}[Local Poincar\'e constants]\label{cor:localgap}
For every block $Q$,
\[
 \gamma(Q):=\min_{S\text{ admissible}}\gap(\Lgen_{Q\setminus S})>0.
\]
With $\operatorname{diam}_S$ the flip-graph diameter, Mohar's bound~\cite{Moh91} gives $\gamma(Q)\ge\min_{S:\,|\PM(Q\setminus S)|\ge2}4/(|\PM(Q\setminus S)|\,\operatorname{diam}_S)$.
\end{corollary}

\begin{remark}[Corner and neck traps under pure $4$-cycle moves]\label{rem:needed}
Take a triangle of side two. Its three corners must each pair with a different side midpoint. This leaves just the two alternating matchings of the perimeter, neither of which contains a flippable lozenge. A triangle flip connects them. A different obstruction occurs when boundary deletions create a narrow neck: already on a $3\times4$ parallelogram some fillings require a butterfly flip (Table~\ref{tab:localirred}; cf.~\cite{HLT24}).
\end{remark}

\subsection{Cylinders, nonempty sectors, and tori}\label{sec:irred-cyl}
A \emph{band} (or \emph{strip}) of height $H$ and circumference $W$ is the annulus $\Sigma=\Z_W\times\{0,\dots,H-1\}$; a \emph{straight boundary condition} deletes an arbitrary subset $S$ from the bottom row $\{y=0\}$ and top row $\{y=H-1\}$. The parity of dimers crossing one fixed vertical cut is a conserved \emph{seam parity} $c\in\Z_2$ that determines the crossing parity at every vertical cut.

To pass from simply connected domains to bands and tori we use two explicit matching-construction lemmas proved in Appendix~\ref{app:irred}: a ribbon decomposition that produces fillings of both seam parities, and a four-column zigzag router that normalizes the crossing state across a vertical cut.

\begin{lemma}[Ribbon support]\label{lem:ribbon}
Let $H\ge 4$ and $W\ge 3$, and delete an arbitrary subset of vertices from the first and last rows of the band $\Sigma=\Z_W\times\{0,\dots,H-1\}$. If an even number of vertices remains, then the remaining graph admits perfect matchings of both seam parities.
\end{lemma}

\begin{lemma}[Nonempty sectors]\label{lem:nonempty}
If $L_1,L_2\ge 3$ and $L_1L_2$ is even, then every topological sector $\PM_s(\T_{L_1,L_2})$, $s\in\Z_2^2$, is nonempty.
\end{lemma}

\begin{lemma}[Four-column routing]\label{lem:routing}
Let $H\ge 6$, and consider a planar rectangle of four consecutive columns $A,B,A',B'$ and rows $0,\dots,H-1$. Allow arbitrary deletions in column $A$, and deletions only in rows $0$ and $H-1$ in columns $B,A',B'$. Assume the non-isolation condition
\[
 \mathrm{(NC)}\qquad A_0\text{ present and }B_0\text{ absent}\ \Longrightarrow\ A_1\text{ present},
\]
and fix a row index $j\in[3,H-3]$. If the number of retained vertices is even, the retained subgraph has a perfect matching. If the number of retained vertices is odd, the retained subgraph minus $B'_j$ has a perfect matching.
\end{lemma}

\begin{proposition}[Irreducibility on pinned cylinders]\label{prop:cylconn}
Let $H\ge 6$ and $W\ge 9$, and delete an arbitrary subset of vertices from the first and last rows of the band $\Sigma=\Z_W\times\{0,\dots,H-1\}$. Then any two perfect matchings of the remaining graph with the same seam parity are connected by KR moves.
\end{proposition}

\begin{proposition}[Sector irreducibility on tori]\label{prop:torusirred}
Let $W\ge 9$ and $H\ge 8$ with $WH$ even. Then each of the four topological sectors of $\PM(\T_{W,H})$ is nonempty and connected under KR moves. By the lattice automorphism $(x,y)\mapsto(y,x)$, the same holds for $\T_{H,W}$, and in particular for every even-area torus $\T_{L_1,L_2}$ with $\min(L_1,L_2)\ge 9$.
\end{proposition}

Cutting a cylinder open gives a rectangle, but two matchings of the same parity may place quite different dimers across the cut. We first make the crossings agree. In a window of four columns on each side, the zigzag paths of Lemma~\ref{lem:routing} reduce the crossing set to the empty set or to one prescribed dimer. Planar irreducibility then connects the two fillings of the rectangle. On a torus a second, parallel cut lets us carry out the same construction one band at a time. The ribbon fillings supply either seam parity in each band (Appendix~\ref{app:irred}).

%% file: sec4_kasteleyn.tex
\section{Kasteleyn theory, the bulk gap, and the chiral edge mode}\label{sec:kasteleyn}

The same matrix that counts coverings also describes an auxiliary hopping problem. Kasteleyn's signs make the partition function a Pfaffian, and its minors express dimer probabilities through $K^{-1}$. In the bulk the spectrum of $iK$ stays away from zero, so these inverse entries decay exponentially. Cutting out a box changes the picture: the lower band has nonzero Chern number, and a boundary can carry a mode at zero energy.

\subsection{Planar Kasteleyn orientation and Pfaffian probabilities}\label{sec:kasteleyn-planar}
Orient the edges of $\T$ as follows:
\begin{itemize}
\item orient every $e_1$-edge from $v$ to $v+e_1$;
\item orient every $e_2$-edge $\{v,v+e_2\}$ with $v=(x,y)$ from $v$ to $v+e_2$ if $x$ is even, and from $v+e_2$ to $v$ if $x$ is odd.
\end{itemize}
This is Kasteleyn's orientation of $\Z^2$, in which every unit square $\{v,v+e_1,v+e_2,v+e_1+e_2\}$ has an odd number of clockwise-oriented edges. Each unit square is split by its $e_3$-diagonal into an up triangle and a down triangle. Letting $c(\cdot)$ count clockwise edges around a face, we have $c(\text{up})+c(\text{down})=c(\text{square})+1\equiv 0\pmod 2$. There is therefore a unique orientation of each $e_3$-edge making its up triangle clockwise odd, and the adjacent down triangle is then automatically clockwise odd as well. For instance, on the unit square with $v=(0,0)$, the edges $(0,0)\!\to\!(1,0)$, $(0,1)\!\to\!(1,1)$, $(0,0)\!\to\!(0,1)$, and $(1,1)\!\to\!(1,0)$ give $c(\text{square})=3$; orienting the diagonal $(1,0)\!\to\!(0,1)$ makes the up triangle $\{(0,0),(1,0),(0,1)\}$ have $c=1$ and the down triangle $\{(1,0),(1,1),(0,1)\}$ have $c=3$ (both odd).

This defines a Kasteleyn orientation of $\T$ that is invariant under translations by $(2,0)$ and $(0,1)$. Let $K$ be its real antisymmetric adjacency matrix: $K(u,v)=+1$ if the edge $\{u,v\}$ is oriented from $u$ to $v$, $K(u,v)=-1$ if from $v$ to $u$, and $K(u,v)=0$ if $u$ and $v$ are not adjacent. For any finite subgraph $G\subset\T$, let $K_G$ denote the edge-restriction of $K$ to $G$ ($K_G(u,v)=K(u,v)$ if $\{u,v\}\in E(G)$ and $0$ otherwise; when $G$ is an induced subgraph, $K_G$ coincides with the principal submatrix of $K$ on $V(G)$).

\begin{proposition}[Kasteleyn~\cite{Kas61,Kas63}; Kenyon~\cite{Ken97}]\label{prop:kast}
Let $G$ be a finite subgraph of $\T$ all of whose bounded faces are unit triangles of $\T$ (for example, $Q\setminus S$ for a block $Q$ and an admissible boundary condition $S$). Then:
\begin{enumerate}[label=(\alph*)]
\item $|\Pf K_G|=|\PM(G)|$;
\item if $\PM(G)\ne\emptyset$, then for pairwise disjoint edges $e_1=\{u_1,v_1\},\dots,e_k=\{u_k,v_k\}$ of $G$,
\[
 \mu_G(e_1,\dots,e_k\in\sigma)=\bigl|\Pf\bigl((K_G^{-1})_V\bigr)\bigr|,\qquad V=\{u_1,v_1,\dots,u_k,v_k\},
\]
since $|K(u_i,v_i)|=1$ for every edge;
\item if $\PM(G)\ne\emptyset$ and $u,v$ lie on the outer face of $G$, then $|\PM(G\setminus\{u,v\})|/|\PM(G)|=|K_G^{-1}(u,v)|$.
\end{enumerate}
\end{proposition}

\begin{proof}
Part (a) is Kasteleyn's theorem~\cite{Kas63}: every bounded face of $G$ is a face of $\T$, so the orientation restricts to a Kasteleyn orientation of $G$. For (b) and (c), recall Kasteleyn's cycle parity rule: in a planar graph whose bounded faces are all clockwise odd, every simple cycle $C$ satisfies $\#\{\text{clockwise edges of }C\}\equiv 1+\#\{\text{vertices strictly inside }C\}\pmod 2$. Deleting the vertex set $V$ of pairwise disjoint edges merges bounded faces around connected clusters of deleted edges. Each cluster contains an even number of vertices, so by the cycle rule every newly formed bounded face of $G\setminus V$ remains clockwise odd. Thus $K_{G\setminus V}$ is still Kasteleyn, giving $|\Pf K_{G\setminus V}|=|\PM(G\setminus V)|$. Jacobi's complementary-minor identity $\Pf(K_{G\setminus V})=\pm\Pf(K_G)\Pf((K_G^{-1})_V)$ then yields (b)~\cite{Ken97}. For (c), removing two vertices of the outer face creates no new bounded face, and the same identity with $V=\{u,v\}$ applies.
\end{proof}

In Section~\ref{sec:pfaffian}, formula (b) is used through exact algebraic identities between Pfaffian minors of $M=K_G^{-1}$.

When $L_1$ is even, the $(2,0)$- and $(0,1)$-periodic orientation descends to $\T_{L_1,L_2}$. Non-contractible alternating cycles in $\sigma\triangle\sigma'$ do not bound discs, so matchings in different topological sectors $s\in\Z_2^2$ enter $\Pf K$ with sector-dependent signs governed by a discrete spin structure (a quadratic refinement $q:\Z_2^2\to\Z_2$ of the mod-$2$ intersection form). Introducing four boundary twists $\theta=(\theta_1,\theta_2)\in\{0,1\}^2$ (multiplying edges crossing $\Gamma_i$ by $(-1)^{\theta_i}$) multiplies every matching in sector $s$ by $(-1)^{\theta\cdot s}$. By Kasteleyn's genus-one theorem~\cite{Kas63,GL99,Tes00,CR07}, the four signs $\epsilon_{\theta,s}\in\{\pm 1\}$ form an invertible $4\times 4$ Hadamard matrix such that
\begin{equation}\label{eq:4pf}
 \Pf K_\theta=\sum_{s\in\Z_2^2}\epsilon_{\theta,s}\,Z_s,\qquad Z_s:=|\PM_s(\T_{L_1,L_2})|.
\end{equation}
On even--even tori $\T_{L_1,L_2}$ ($L_1,L_2\ge 4$), Lemma~\ref{lem:signs}(b) shows that the signed matrix $(\epsilon_{\theta,s})$ has odd-spin row $(1,-1,-1,-1)$ at $\theta=(0,0)$ and even-spin rows with three $+1$s and one $-1$ for $\theta\neq(0,0)$, while $\Pf K_{(0,0)}<0<\Pf K_\theta$ ($\theta\neq(0,0)$). In terms of the moduli $|\Pf K_\theta|$, the inverse formula takes the form $Z_s=\frac14\sum_\theta|\Pf K_\theta|-\frac12|\Pf K_{(s_2,s_1)}|$ (derived analytically in Section~\ref{sec:torus-signs}; explicit counts on $\T_{6,6}$ are listed in Appendix~\ref{app:cert}).

\subsection{The bulk Bloch symbol, twisted inverses, and free energy}\label{sec:kasteleyn-bulk}
Take the two-site unit cell $\{(0,0),(1,0)\}$ with translation vectors $(2,0)$ and $(0,1)$, and let $k=(k_1,k_2)\in\T^2=(\R/2\pi\Z)^2$ be the dual Bloch momentum. Let $\hat K(k)$ be the $2\times 2$ Bloch symbol of $K$, and set $H(k):=i\hat K(k)$, which is Hermitian for real $k$.

\begin{theorem}[Bulk symbol]\label{thm:symbol}
With the orientation of Section~\ref{sec:kasteleyn-planar},
\[
 H(k)=\begin{pmatrix}-2\sin k_2 & h(k)\\ \overline{h(k)} & 2\sin k_2\end{pmatrix},\qquad
 h(k)=i\bigl(1-e^{-ik_1}-e^{-ik_2}-e^{i(k_2-k_1)}\bigr).
\]
Consequently $H(k)^2=E(k)^2 I$, where
\[
 E(k)^2=4\sin^2 k_2+|h(k)|^2=4+4\sin^2 k_2+4\sin k_2\sin(k_1-k_2)\ \ge\ 3.
\]
Equality holds if and only if $|\sin k_2|=\frac12$ and $\sin k_2\sin(k_1-k_2)=-|\sin k_2|$.
\end{theorem}

\begin{proof}
The matrix $H(k)$ follows directly from the Fourier transform of the oriented bonds of Section~\ref{sec:kasteleyn-planar}. Because $H(k)$ is traceless and Hermitian, $H(k)^2=(4\sin^2 k_2+|h(k)|^2)I$. Expanding $|h(k)|^2$ gives the displayed formula for $E(k)^2$. Writing $s=|\sin k_2|$, we obtain $E(k)^2\ge 4+4s^2-4s=3+(2s-1)^2\ge 3$, with the stated equality condition.
\end{proof}

\begin{corollary}[Twisted torus and full-plane inverses]\label{cor:twisted}
For every even $L_1$, every $L_2$, and every twist $\theta\in\{0,1\}^2$, the singular values of $K_\theta$ are the values $E(k)$ over the allowed twisted momenta; in particular $\|K_\theta^{-1}\|\le 1/\sqrt{3}$. Moreover, with $d(u,v)$ the graph distance on $\T_{L_1,L_2}$,
\[
 |K_\theta^{-1}(u,v)|\le\frac{2}{\sqrt{3}}\,e^{-\mu\,d(u,v)},\qquad \mu=\log\Bigl(1+\frac{\sqrt{3}}{12}\Bigr).
\]
On the full plane $K_\infty$ is invertible on $\ell^2(\T)$, with $\|K_\infty^{-1}\|\le1/\sqrt3$ and the same entry bound in the full-plane graph distance.
\end{corollary}

\begin{proof}
The Bloch transform block-diagonalizes $K_\theta$ into $2\times 2$ blocks $\hat K(k)=-iH(k)$ over the $\theta$-shifted momentum lattice, each with singular values $E(k)\ge\sqrt{3}$; on the full plane, the same blocks appear as a direct integral over continuous momentum $k\in\T^2$. For the Combes--Thomas estimate~\cite{CT73}, fix $v$ and $L>0$, introduce the bounded weight $\phi(u):=\min(d(u,v),L)$, and set $K_\mu:=e^{\mu\phi}Ke^{-\mu\phi}$ in either space. Every row and column of $|K_\mu-K|$ sums to at most $6(e^\mu-1)=\sqrt{3}/2$. The Schur test and a Neumann series therefore give $\|K_\mu^{-1}\|\le 2/\sqrt{3}$, and taking $L\ge d(u,v)$ yields the stated entry bound.
\end{proof}

\begin{corollary}[Uniform free energy]\label{cor:freeenergy}
There exists $c>0$ such that for all even $L_1$, all $L_2$, and all twists $\theta\in\{0,1\}^2$,
\[
 \log|\Pf K_\theta|=\frac{L_1L_2}{2}\iint_{\T^2}\log E(k)\,\frac{dk_1\,dk_2}{(2\pi)^2}+O\bigl(L_1L_2\,e^{-c\min(L_1,L_2)}\bigr).
\]
\end{corollary}

\begin{proof}
We have $\log|\Pf K_\theta|=\sum_k\log E(k)$ over the $\theta$-shifted momentum lattice. Because $E(k)^2\ge 3$ everywhere on $\T^2$ (Theorem~\ref{thm:symbol}), $\log E(k)^2$ is real-analytic and $2\pi$-periodic in each variable and extends analytically to a complex strip around $\R^2$. By Poisson summation, Riemann sums of such functions over shifted grids converge exponentially fast to the integral.
\end{proof}

\subsection{Nonzero Chern number and the chiral edge mode}\label{sec:kasteleyn-edge}
The gapped Bloch bundle of $H(k)$ is topologically nontrivial.

\begin{proposition}[Chern number]\label{prop:chern}
Write $H(k)=d(k)\cdot\sigma$ in terms of the Pauli matrices, with $d(k)=(\operatorname{Re}h(k),-\operatorname{Im}h(k),-2\sin k_2)$. The unit-vector map $\hat d=d/E:\T^2\to S^2$ has degree $-1$. Hence the lower band of $H$ has Chern number of modulus one~\cite{QWZ06}.
\end{proposition}

\begin{proof}
Since $E(k)\ge\sqrt{3}$, $\hat d$ is smooth. Writing $a=e^{-ik_1}$ and $b=e^{-ik_2}$, the equation $h(k)=0$ becomes $a(1+b)=b(1-b)$. For $|a|=|b|=1$, this forces $|1-b|=|1+b|$, hence $b=\pm i$ and $a=1$. Thus $h$ vanishes only at $(k_1,k_2)=(0,\mp\frac{\pi}{2})$, where $d_3=\pm 2$. The north pole $(0,0,1)$ has the unique preimage $(0,-\frac{\pi}{2})$. At that point the Jacobian of $(k_1,k_2)\mapsto(d_1,d_2)$ is $\begin{pmatrix}-1&0\\-1&2\end{pmatrix}$, which has determinant $-2$. Therefore the north pole is a regular value with a single preimage of local degree $-1$.
\end{proof}

\begin{remark}[The auxiliary chiral edge mode]\label{rem:edgemode}
The chiral channel belongs to the auxiliary Majorana operator $iK$. On the clean half-plane its boundary Green function satisfies $|G(u,v)|\to1/4$ as the separation along the boundary tends to infinity (Section~\ref{sec:edge-halfplane}). On a finite matchable region of Proposition~\ref{prop:kast}, $|\Pf K_G|=Z(G)>0$ excludes an exact zero mode, but the inverse can still grow with the size of the region.

Because the boundary mode propagates only a single amplitude while every dimer samples the Green function at two endpoints, its leading contribution drops out of dimer correlations.
\end{remark}

%% file: sec5_pfaffian.tex
\section{Pfaffian identities and edge-mode cancellation}\label{sec:pfaffian}

Boundary entries of $M=K_G^{-1}$ need not decay with separation. How can dimers still lose memory of a distant boundary? For two disjoint dimers, the cross terms in the four-point Pfaffian are, up to sign,
\[
 M_{13}M_{24}-M_{14}M_{23}.
\]
If the two rows of this cross block are proportional, the expression vanishes however large the entries are. This is why the relevant estimate concerns the \emph{second} singular value. We first extend the cancellation to arbitrary partial matchings, then derive the flux identity used to estimate that singular value across a strip.

Throughout, $G$ is a finite matchable planar graph with Kasteleyn matrix $K_G$ and real antisymmetric inverse $M:=K_G^{-1}$; we write $M_V:=M[V,V]$, $M_{V,V'}:=M[V,V']$, operator norm $\|\cdot\|$, and trace norm $\|\cdot\|_1$. For $Y\subset G$, $K_Y$ denotes the inherited principal submatrix of $K_G$.

\subsection{Influence as an antisymmetric form}\label{sec:pfaffian-influence}
We begin by isolating the cancellation on a single boundary dimer. If $W=V(m)$ is the endpoint set of a fixed partial matching $m$ with matchable complement $Y=G\setminus W$, then extending each matching of $Y$ by $m$ multiplies every Pfaffian term by the same permutation and edge sign, so $|\Pf K_Y|=|\PM(Y)|>0$.

\begin{proposition}[Influence identity]\label{prop:influence}
Let $W$ be the endpoint set of a fixed partial matching with matchable complement $Y=G\setminus W$, and let $a,b\in Y$. Then $M_W$ is invertible, $A:=(M_W)^{-1}$ is real antisymmetric, and with $x:=M_{W,a}$ and $y:=M_{W,b}$,
\[
 K_Y^{-1}(a,b)-M(a,b)=x^{\mathsf T}Ay=\frac12(x+y)^{\mathsf T}A(y-x).
\]
\end{proposition}

\begin{proof}
Since $|\Pf K_Y|=|\PM(Y)|>0$, we have $\det K_Y\ne0$. Jacobi's complementary-minor identity gives $\det M_W=\det K_Y/\det K_G\ne0$, so $A=(M_W)^{-1}$ exists and is antisymmetric. By Schur complementation, $K_Y^{-1}=M_{YY}-M_{YW}A M_{WY}$. Taking the $(a,b)$ entry and using $M_{a,W}=-(M_{W,a})^{\mathsf T}$ gives the claim, since $x^{\mathsf T}Ax=y^{\mathsf T}Ay=0$.
\end{proof}

\begin{remark}[Inherited minors and partial matchings]\label{rem:inherited-minor}
When $W=V(m)$, any surviving simple cycle encloses either both endpoints or neither endpoint of each edge of $m$. Its enclosed vertex count therefore changes by an even number. Matchability of the \emph{complement} alone does not suffice: deleting the center of a wheel of six triangles leaves a matchable hexagon, but its two matchings cancel in the inherited Pfaffian.
\end{remark}

\begin{corollary}[Cancellation of common rank-one parts]\label{cor:influence}
In Proposition~\ref{prop:influence}, suppose $x=\alpha s+p$ and $y=\beta s+q$ for a common vector $s\in\R^W$ and scalars $\alpha,\beta\in\R$. Then
\[
 \bigl|K_Y^{-1}(a,b)-M(a,b)\bigr|=|\alpha s^{\mathsf T}Aq-\beta s^{\mathsf T}Ap+p^{\mathsf T}Aq|\le\|A\|\bigl(|\alpha|\|s\|\|q\|+|\beta|\|s\|\|p\|+\|p\|\|q\|\bigr).
\]
In particular, the $s\otimes s$ term vanishes.
\end{corollary}

When $a$ and $b$ are adjacent vertices on the outer face, Proposition~\ref{prop:kast}(c) identifies $|M(a,b)|$ and $|K_Y^{-1}(a,b)|$ with the probability that $\{a,b\}$ is occupied by a dimer before and after removing $W$. Even though the chiral edge mode keeps $M(u,a)$ of order one for distant boundary sites $u\in W$, its leading term shares a common profile $s$ for $a$ and $b$ and therefore drops out at leading order.

\subsection{Block Pfaffians and the likelihood ratio}\label{sec:pfaffian-ratio}
\begin{proposition}[Pfaffian likelihood ratio and rank-one cancellation]\label{prop:ratio}\label{prop:rankone}
Let $m_A,m_B$ be vertex-disjoint partial matchings of $G$ with endpoint sets $V_A,V_B$ and positive marginal probabilities. Put $C:=M_{V_A,V_B}$ and $X:=M_{V_A}^{-1}C M_{V_B}^{-1}C^{\mathsf T}$. Then
\[
 \frac{\mu_G(m_A\cup m_B\subset\sigma)}{\mu_G(m_A\subset\sigma)\,\mu_G(m_B\subset\sigma)}=\det(I+X)^{1/2},
\]
with the nonnegative square root. If $\operatorname{rank}C\le 1$, then $X=0$ and the two events are independent.
\end{proposition}

\begin{proof}
Write $N_A=M_{V_A}$ and $N_B=M_{V_B}$. By Proposition~\ref{prop:kast}(b), the positive marginals are $|\Pf N_A|$ and $|\Pf N_B|$, so both blocks are invertible. Squaring the likelihood ratio and taking the Schur complement of $N_B$ gives
\[
 \frac{\det\begin{pmatrix}N_A&C\\-C^{\mathsf T}&N_B\end{pmatrix}}{\det N_A\det N_B}
 =\frac{\det(N_A+C N_B^{-1}C^{\mathsf T})}{\det N_A}
 =\det(I+X).
\]
For $C=xy^{\mathsf T}$ the correction $C N_B^{-1}C^{\mathsf T}=x(y^{\mathsf T}N_B^{-1}y)x^{\mathsf T}$ vanishes by antisymmetry.
\end{proof}

In the block-dynamics criterion of Section~\ref{sec:block}, every positive-probability atom $\{\sigma\cap E(X)=\zeta\}$ coincides with the cylinder event $\{\zeta\subset\sigma\}$, so Proposition~\ref{prop:ratio} applies directly without inclusion--exclusion.

\begin{corollary}[Perturbation around rank one]\label{cor:ratiopert}
In the setting of Proposition~\ref{prop:ratio}, decompose $C=C_1+R$ with $\operatorname{rank}C_1\le 1$. Then
\[
 \|X\|_1\le\|M_{V_A}^{-1}\|\,\|M_{V_B}^{-1}\|\,\bigl(2\|C_1\|+\|R\|\bigr)\|R\|_1.
\]
If in addition $\|X\|<1$, then $|\log\det(I+X)|\le\|X\|_1/(1-\|X\|)$.
\end{corollary}

\begin{proof}
Because $N=M_{V_B}^{-1}$ is antisymmetric, $C_1M_{V_B}^{-1}C_1^{\mathsf T}=0$, so
\[
 CM_{V_B}^{-1}C^{\mathsf T}=C_1M_{V_B}^{-1}R^{\mathsf T}+RM_{V_B}^{-1}C_1^{\mathsf T}+RM_{V_B}^{-1}R^{\mathsf T}.
\]
Bounding $R$ in trace norm and all other factors in operator norm yields the bound on $\|X\|_1$. If $\|X\|<1$, the eigenvalues $\lambda_i$ of $X$ satisfy $|\lambda_i|\le\|X\|<1$, so $|\log\det(I+X)|\le\sum_i|\log(1+\lambda_i)|\le\sum_i|\lambda_i|/(1-|\lambda_i|)\le\|X\|_1/(1-\|X\|)$ by Weyl's inequality $\sum_i|\lambda_i|\le\|X\|_1$.
\end{proof}

\subsection{Jacobi recombination and the skew-Green flux identity}\label{sec:pfaffian-flux}
Corollary~\ref{cor:ratiopert} requires bounds on $\|M_{V_A}^{-1}\|$, $\|M_{V_B}^{-1}\|$, and the remainder $R$ beyond rank one. The next two lemmas supply both.

\begin{lemma}[Jacobi recombination]\label{lem:jacobi}
Let $V$ be the endpoint set of a fixed partial matching with matchable complement $G\setminus V$ in a positively weighted Kasteleyn graph (more generally, let the inherited submatrix $K_{G\setminus V}$ be invertible). Then
\[
 (M_V)^{-1}=K_V-K_{V,G\setminus V}\,K_{G\setminus V}^{-1}\,K_{G\setminus V,V}.
\]
If in addition the absolute row and column sums of $K_G$ are bounded by $D$, then $\|(M_V)^{-1}\|\le D+D^2\,\|K_{G\setminus V}^{-1}\|$; in particular, on any subgraph of $\T$ with positive edge weights in $(0,1]$ ($D=6$), $\|(M_V)^{-1}\|\le 6+36\,\|K_{G\setminus V}^{-1}\|$.
\end{lemma}

\begin{proof}
Writing $K_G=\begin{pmatrix}K_V & K_{V,W}\\ K_{W,V} & K_W\end{pmatrix}$ with $W=G\setminus V$, the upper-left block of $K_G^{-1}$ is $M_V=(K_V-K_{V,W}K_W^{-1}K_{W,V})^{-1}$, giving the identity. By the Schur test, $\|K_V\|,\|K_{V,W}\|,\|K_{W,V}\|\le D$, and every vertex of $\T$ has degree at most $6$.
\end{proof}

In our central block splits, $V_A$ consists of one exclusive half together with the exterior partners of its boundary vertices, so both complements $G\setminus V_A$ and $G\setminus V_B$ remain fat parallelograms.

\begin{remark}[One chiral channel and non-interlaced arcs]\label{rem:onechannel}
For a single chiral Majorana mode of velocity $v$ on an antiperiodic circle, the zero-energy propagator is $\frac{i}{2v}\operatorname{sgn}_{\mathrm{cut}}(s-s')$. When the boundary sets $A$ and $B$ occupy two non-interlaced arcs (Figure~\ref{fig:chiral-arcs}(a)), placing the antiperiodic cut in a gap between them makes $\operatorname{sgn}_{\mathrm{cut}}(s-s')$ constant on $A\times B$, so the cross block has rank one and cancels from every Pfaffian likelihood ratio by Proposition~\ref{prop:ratio}. If instead the two sets alternate around the boundary in the order $A,B,A,B$ (Figure~\ref{fig:chiral-arcs}(b)), no single cut separates them and the sign matrix attains rank two, leaving an $O(1)$ chiral correlation. This geometric distinction dictates the ordering of boundary arcs in our block splits.
\end{remark}

\begin{figure}[htbp]
\centering
\begin{tikzpicture}[scale=0.90, >=Stealth, every node/.style={font=\footnotesize}]
  \begin{scope}[xshift=0cm]
    \draw[black!30, thick] (0,0) circle (1.65cm);
    \draw[->, black!55, thick] (76:1.93cm) arc[start angle=76, end angle=104, radius=1.93cm];
    \node[black!60, font=\scriptsize] at (90:2.18cm) {chiral mode};
    \draw[blue!70!black, line width=3pt, line cap=round] (125:1.65cm) arc[start angle=125, end angle=235, radius=1.65cm];
    \node[blue!70!black, left=4pt] at (180:1.68cm) {$A$};
    \draw[red!70!black, line width=3pt, line cap=round] (-55:1.65cm) arc[start angle=-55, end angle=55, radius=1.65cm];
    \node[red!70!black, right=4pt] at (0:1.68cm) {$B$};
    \draw[green!50!black, very thick, dashed] (90:1.35cm) -- (90:1.90cm);
    \node[green!45!black, font=\scriptsize, below=1pt] at (90:1.35cm) {cut};
    \node[align=center, font=\scriptsize] at (0,-0.22) {$\operatorname{sgn}_{\rm cut}(s-s')\equiv -1$\\[2pt] on $A\times B$};
    \node[anchor=north, align=center] at (0,-2.02) {(a) Non-interlaced arcs\\ $\operatorname{rank}C_{\rm edge}=1$ (cancels)};
  \end{scope}

  \begin{scope}[xshift=7.4cm]
    \draw[black!30, thick] (0,0) circle (1.65cm);
    \draw[->, black!55, thick] (76:1.93cm) arc[start angle=76, end angle=104, radius=1.93cm];
    \node[black!60, font=\scriptsize] at (90:2.18cm) {chiral mode};
    \draw[blue!70!black, line width=3pt, line cap=round] (115:1.65cm) arc[start angle=115, end angle=165, radius=1.65cm];
    \node[blue!70!black] at (140:2.02cm) {$A_1$};
    \draw[blue!70!black, line width=3pt, line cap=round] (-65:1.65cm) arc[start angle=-65, end angle=-15, radius=1.65cm];
    \node[blue!70!black] at (-40:2.04cm) {$A_2$};
    \draw[red!70!black, line width=3pt, line cap=round] (195:1.65cm) arc[start angle=195, end angle=245, radius=1.65cm];
    \node[red!70!black] at (220:2.04cm) {$B_1$};
    \draw[red!70!black, line width=3pt, line cap=round] (15:1.65cm) arc[start angle=15, end angle=65, radius=1.65cm];
    \node[red!70!black] at (40:2.02cm) {$B_2$};
    \draw[green!50!black, very thick, dashed] (90:1.35cm) -- (90:1.90cm);
    \node[green!45!black, font=\scriptsize, below=1pt] at (90:1.35cm) {cut};
    \node[align=center, font=\scriptsize] at (0,-0.25) {$\operatorname{sgn}_{\rm cut}$ on $A\times B$:\\[3pt] $\begin{pmatrix}- & -\\ + & -\end{pmatrix}$};
    \node[anchor=north, align=center] at (0,-2.02) {(b) Interlaced $A,B,A,B$\\ $\operatorname{rank}C_{\rm edge}=2$ (survives)};
  \end{scope}
\end{tikzpicture}
\caption{Chiral zero-mode propagator on an antiperiodic boundary loop. Placing the cut in a gap between two disjoint arcs yields a constant sign on $A\times B$, so the edge contribution has rank one and drops out of the Pfaffian ratio of Proposition~\ref{prop:ratio}. Interlaced arcs force a rank-two sign block.}
\label{fig:chiral-arcs}
\end{figure}

\begin{lemma}[Skew-Green flux identity]\label{lem:flux}
Let $G$ be a finite graph with an invertible real antisymmetric matrix $K=K_G$, set $M:=K^{-1}$, and let $\chi$ be the indicator function of a vertex subset $X\subset V(G)$ (viewed as a diagonal matrix). Define
\[
 J:=[\chi,K]=\chi K-K\chi,\qquad J(u,v)=\bigl(\chi(u)-\chi(v)\bigr)K(u,v).
\]
Then $J$ is real symmetric, supported on edges joining $X$ to $V(G)\setminus X$, and
\begin{equation}\label{eq:flux}
 MJM=[M,\chi].
\end{equation}
Writing $\Delta:=\{u\in V(G):J(u,\cdot)\neq 0\}$ and $m_w:=M[\Delta,w]\in\R^{\Delta}$ for $w\in V(G)$, we have:
\begin{enumerate}[label=(\roman*)]
\item $m_a^{\mathsf T}Jm_{a'}=0$ for all $a,a'\notin X$, and $m_b^{\mathsf T}Jm_{b'}=0$ for all $b,b'\in X$;
\item $M(a,b)=-m_a^{\mathsf T}Jm_b$ for all $a\notin X$ and $b\in X$.
\end{enumerate}
Moreover, if $\psi,\varphi$ satisfy $K\psi=K\varphi=0$ on a set $Y\supset\Delta$, then the symmetric bilinear form $J(\psi,\varphi):=\psi^{\mathsf T}J\varphi$ is unchanged when $X$ is replaced by any $X'$ with $X\triangle X'\subset Y$ (conservation of flux).
\end{lemma}

\begin{proof}
Since $K^{\mathsf T}=-K$ and $\chi^{\mathsf T}=\chi$, we have $J^{\mathsf T}=K^{\mathsf T}\chi-\chi K^{\mathsf T}=-K\chi+\chi K=J$. Next, $MJM=M(\chi K-K\chi)M=M\chi-\chi M=[M,\chi]$ because $KM=MK=I$. Evaluating \eqref{eq:flux} at $(a,a')$ with $\chi(a)=\chi(a')=0$ gives $(MJM)(a,a')=0$; using $M(a,u)=-M(u,a)$ and the support of $J$ yields $-m_a^{\mathsf T}Jm_{a'}=0$. The case $b,b'\in X$ is identical. Evaluating \eqref{eq:flux} at $(a,b)$ with $\chi(a)=0$ and $\chi(b)=1$ gives $-m_a^{\mathsf T}Jm_b=(MJM)(a,b)=M(a,b)$, proving~(ii).

For flux conservation, write $\chi'=\1_{X'}$ and
$\chi'-\chi=\1_{X'\setminus X}-\1_{X\setminus X'}$. For either difference set $Z\subset Y$, antisymmetry of $K$ gives
\[
 \psi^{\mathsf T}[\1_Z,K]\varphi=\sum_{u\in Z}\bigl(\psi(u)(K\varphi)(u)+\varphi(u)(K\psi)(u)\bigr)=0
\]
since $K\psi=K\varphi=0$ on $Y$. Subtracting the two identities gives $\psi^{\mathsf T}[\chi',K]\varphi=\psi^{\mathsf T}[\chi,K]\varphi$.
\end{proof}

\begin{remark}[How flux signature forces rank one]\label{rem:flux-sig}
In the ideal two-channel picture the edge modes carry opposite fluxes. On their span the flux form has signature $(1,1)$, and a family of vectors with zero pairwise flux lies on a single null line. Thus the data arriving from either side of a cut have only one independent amplitude. For a finite strip the data also have a small component outside this span. The exterior-square argument in Theorem~\ref{thm:crossblock} controls its effect using only the dimension of the span and the exact zero-flux identities.
\end{remark}

%% file: sec6_edge.tex
\section{Inverse Kasteleyn estimates and spatial ratio mixing}\label{sec:edge}

Fixing the exterior dimers of a block removes the sites paired to the exterior. Even a perfectly straight side can acquire an irregular row of missing sites. We need to know how many independent signals can travel along such a boundary, and how much the corners can amplify the remaining error.

We answer the first question on a half-plane and then on a cylinder with two opposite edges. For the second, we keep the dimers in the core fixed and count the ways of filling a narrow collar around it. Section~\ref{sec:edge-cross} combines the two estimates using the Pfaffian cancellation of Section~\ref{sec:pfaffian}. The analytic details are in Appendix~\ref{app:analytic-edge}.

\subsection{The decorated half-plane}\label{sec:edge-halfplane}
Let $\mathbb H$ be a half-plane of $\T$ bounded by a lattice line, with an arbitrary depth-one deletion word $S$ on its boundary row, normal distance $d(u)\ge 0$, and tangential coordinate $t(u)\in\Z$. Our main boundary object is the rescaled clean half-plane boundary Green function $F(k)$, whose pole at $z=e^{ik}=1$ captures the chiral edge mode and whose regular part $E(k)$ decays exponentially in real space. Concretely, Fourier transforming along the tangential coordinate with complex momentum $k=\theta+iy$ ($z=e^{ik}$, $s=\sin k$, $c=\cos k$, $u=s^2$, and principal square root $D=\sqrt{1+u+u^2}$), the clean half-plane boundary Green function $g(k)=\frac{1}{2is}(1-\frac{1-c}{1+u+D})$ yields
\[
 F(k):=-4g(k)=\frac{2i}{s}\Bigl(1-\frac{1-c}{1+u+D}\Bigr)=\frac{1+z}{1-z}+E(k)
\]
and the normal decay factors $r_+=-izq_k$, $r_-=iz^{-1}q_k$ with $q_k:=s/(1+u+D)$. Set $h_*:=\log(33/20)>\frac12$. Schur elimination on arbitrary boundary deletion words relies on the following accretivity and decay estimate (proved in Appendix~\ref{app:halfplaneproof} by rational Bernstein bisection and the maximum principle).

\begin{lemma}[Analytic symbol bounds]\label{lem:symbol}
\begin{enumerate}[label=(\alph*)]
\item On the strip $|\operatorname{Im}k|\le h_*$, $\operatorname{Re}(1+u+u^2)\ge\frac34$. Hence $D$ is holomorphic there, $\operatorname{Re}D\ge\sqrt{3}/2$, $\operatorname{Re}(1+u+D)>\frac75$, and $|1/(4D)|<\frac{3}{10}$. The only pole of $F$ in this strip is at $z=1$, and $E$ is holomorphic there.
\item On the shifted line $\operatorname{Im}k=\frac12$, $\operatorname{Re}F\ge\frac18$, $|F|\le\frac{21}{5}$, and $|E|\le\frac{21}{20}$. Consequently $|E_{ij}|\le 1.05\,e^{-|i-j|/2}$ in real space.
\item On the strip $|\operatorname{Im}k|\le\frac12$, $|q_k|<\frac{4}{11}$ and $|r_\pm|<\frac35$.
\end{enumerate}
\end{lemma}

\begin{theorem}[Decorated half-plane]\label{thm:halfplane}
There exist explicit absolute constants $m_0>0$ and $C_q,C_R,C_G,C_\infty<\infty$ with the following property. For every boundary deletion word $S$, the principal-value prescription of Appendix~\ref{app:halfplaneproof} gives the unique bounded-entry antisymmetric two-sided Green kernel for $K$ on $\mathbb H\setminus S$. In canonical tangential orientation it is
\[
 G(u,v)=-\frac14\,q(u)q(v)\operatorname{sgn}(t_v-t_u)+R(u,v),\qquad Kq=0,
\]
where the real \emph{edge profile} $q$ satisfies $|q(u)|\le C_q\,e^{-d(u)/4}$ everywhere and $q(u)^2\ge m_0$ on every retained site of the boundary row, and the remainder satisfies
\[
 |R(u,v)|\le C_R\,e^{-|d(u)-d(v)|/4-|t(u)-t(v)|/2}.
\]
Thus $G:\ell^1\to\ell^\infty$ is bounded with $\|G\|_{1\to\infty}\le C_G$, and $KGf=GKf=f$ for $f\in\ell^1$, in particular for finitely supported $f$. For $s=\pm 1$ put $G_s=G+s\,qq^{\mathsf T}/4$ and $W_{s,\eta}(u)=e^{-s\eta t_u}$. For $0<\eta\le 1/4$, $W_{s,\eta}G_sW_{s,\eta}^{-1}$ has absolute row and column sums at most $C/\eta$ and is a two-sided inverse of $W_{s,\eta}KW_{s,\eta}^{-1}$ on both $\ell^\infty$ and $\ell^2$. In a common coordinate with opposite chirality one exchanges the two completions.

The full-plane inverse obeys $|G_\infty(u,v)e^{\eta(t_v-t_u)}|\le C_\infty\,e^{-|d(u)-d(v)|/4}$ for all $|\eta|\le\frac12$. If $S$ is periodic of period $P$, then $q$ is quasi-periodic, $q(u+P)=\chi q(u)$ with $\chi=(-1)^{\#\text{deletions per period}}$, and its conserved chiral flux across transverse cuts is $\pm 2$.
\end{theorem}

\begin{proof}[Proof sketch]
Writing $(x,y)=(d(u),t(u))$ for the normal and tangential coordinates, set $\mathcal F=-4G^{(0)}$ for the clean principal-value kernel and complete it to $\mathcal D=\mathcal F+\1_{x=0}\1_{x=0}^{\mathsf T}$. After weighting by $W=\operatorname{diag}(e^{y/2})$, its boundary block is a Toeplitz operator on $\ell^2(\Z)$ with symbol $F$ on $\operatorname{Im}k=1/2$. Lemma~\ref{lem:symbol} yields uniform accretivity $\operatorname{Re}F\ge\frac18>m_0:=3/25$ and norm bounds for all principal compressions of this block. For any even finite deletion set $S$, the weighted Schur complement has unweighted form $\mathcal F/\mathcal F_{SS}+qq^{\mathsf T}$. Normal resolvent estimates control the bulk layers, and strong convergence of the weighted boundary finite sections extends the construction to arbitrary infinite words. Because $q$ satisfies $Kq=0$ with $q^2\ge m_0$ on the boundary row, $G$ itself maps $\ell^1\to\ell^\infty$ boundedly while obeying $KGf=GKf=f$ on finitely supported fields; adding $s\,qq^{\mathsf T}/4$ ($s=\pm 1$) collapses $\operatorname{sgn}(t_v-t_u)-s$ onto a single half-line so that conjugating by $W_{s,\eta}$ yields Schur-bounded two-sided inverses on both $\ell^\infty$ and $\ell^2$ (Appendix~\ref{app:halfplaneproof}).
\end{proof}

\subsection{Cylinders: annular spin, two-edge parametrix, and transverse mixing}\label{sec:edge-cyl}
Consider a band $G$ of height $N_{\rm cyl}\ge 2$ and circumference $P\ge 2$ (retaining the two parallel periodic bonds separately when $P=2$), with straight boundary words deleting $a$ vertices on the bottom row $\{x=0\}$ and $b$ vertices on the top row $\{x=N_{\rm cyl}-1\}$, such that $N_{\rm cyl}P-a-b$ is even.

\emph{Coordinate and Kasteleyn gauge convention.} Throughout this section and Appendix~\ref{app:analytic-edge}, we use coordinates $(x,y)$ with $x\in\{0,\dots,N_{\rm cyl}-1\}$ normal and $y\in\Z_P$ tangential, together with the Kasteleyn gauge carrying signs $1$, $(-1)^x$, $-(-1)^x$ on the forward edges $(1,0)$, $(0,1)$, $(1,-1)$, respectively. This gauge agrees with the orientation of Section~\ref{sec:kasteleyn} in the same coordinates and has no staggering along the periodic coordinate $y$, so odd circumferences $P$ create no gauge seam. Let $K(\pm 1)$ be the Kasteleyn matrix obtained by multiplying all edges crossing one fixed radial seam by $\pm 1$.

Viewing the cylinder as a planar annulus, reversing one radial seam flips a single edge of the inner hole face to make it clockwise-odd. Each deleted vertex on the inner hole shifts the enclosed-vertex parity of every winding cycle by~$1$, so adding a further seam factor $\chi=(-1)^a$ aligns all perfect matchings to the same sign ($\tau_K=-\chi$), while the opposite sign $-\tau_K$ weights each matching by $(-1)^{\text{seam parity}}$.

\begin{lemma}[Annular spin rule]\label{lem:annularspin}
Let $Z_0$ and $Z_1$ be the numbers of perfect matchings of $G$ with an even and an odd number of dimers crossing the radial seam, and set $\chi:=(-1)^a$. Then
\[
 \det K(-\chi)=(Z_0+Z_1)^2,\qquad \det K(\chi)=(Z_0-Z_1)^2.
\]
Hence the physical spin sign is $\tau_K:=-(-1)^a$ for every $P\ge 2$ (even or odd) and every $N_{\rm cyl}\ge 2$.
\end{lemma}

The proof of Lemma~\ref{lem:annularspin} is given in Appendix~\ref{app:cyl-proofs}.

For a $P$-periodic boundary word, the half-plane edge profile has character $\chi=(-1)^a$, so folding $G(u,v+jP)$ with the physical spin $\tau_K=-\chi$ gives $(\tau_K\chi)^j=(-1)^j$: opposite tangential translates of the non-decaying sign tail cancel in symmetric partial sums, yielding a bounded half-cylinder inverse. Gluing the bottom half-cylinder kernel (for sources in the lower half) to the top kernel (for sources in the upper half) produces a finite-band parametrix $T$ whose defect $KT-I$ sits only at the opposite boundary (distance $\ge N_{\rm cyl}/2-2$, norm $<1/2$); a finite-dimensional Neumann series then gives the two-edge decomposition below (Appendix~\ref{app:cyl-proofs}).

\begin{theorem}[Two-edge parametrix on cylinders]\label{thm:twoedge}
There exist explicit absolute constants $N_*$, $C_{\rm def}$, $C_a=C_q/2$, $C_{\rm cyl}$, $C_{\rm cyl}'$, and $C_I$ with the following property. Let $G$ be a band of height $N_{\rm cyl}\ge N_*$ and circumference $4\le P\le 2N_{\rm cyl}$ (more generally, $C_{\rm def}\,N_{\rm cyl}P\,e^{-N_{\rm cyl}/8}<1$) with physical spin $\tau_K$. Then
\begin{align*}
 K_G^{-1}&=\Phi_{\rm bot}+\Phi_{\rm top}+R,\qquad
 \Phi_c(u,v)=-\sigma_c\,a_c(u)a_c(v)\operatorname{sgn}(y_v-y_u),\\
 a_c&:=q_c/2,\qquad |a_c(u)|\le C_a\,e^{-\dist(u,c)/4},
\end{align*}
where $y_u,y_v\in\{0,\dots,P-1\}$ denote periodic representatives cut at the radial seam ($\operatorname{sgn}(0)=0$), $\sigma_{\rm bot}:=+1$, $\sigma_{\rm top}:=-1$, and $q_c$ is the boundary profile on circle $c\in\{\mathrm{bot},\mathrm{top}\}$, while
\[
 |R(u,v)|\le\bigl(C_{\rm cyl}+C_{\rm cyl}'(N_{\rm cyl}P)^2\bigr)\exp\Bigl(-\frac{|\Delta x|+\dist_P(y_u,y_v)}{16}\Bigr).
\]
Under the more general small-defect hypothesis alone, replace $|\Delta x|+\dist_P(y_u,y_v)$ in the last display by its minimum with $2N_{\rm cyl}$ (no change for $P\le 2N_{\rm cyl}$). In both ranges $\|K_G^{-1}\|\le C_I\,N_{\rm cyl}P$.
\end{theorem}

Next we control the global seam-parity constraint. For $z\in\C^\times$, let $K^{(z)}$ be $K_G$ with forward radial-seam edges multiplied by $z$ and backward seam edges by $z^{-1}$, and set $f(z):=\det K^{(z)}$.

\begin{theorem}[Twisted Pfaffian ratio]\label{thm:tr}
There exist absolute constants $C_0$ and $N_0$, depending only on the constants of Theorem~\ref{thm:halfplane}, such that for every band $G$ of height $N_{\rm cyl}\ge N_0$ and circumference $P\ge 2$ (even or odd) and all straight boundary words,
\[
 |\Pf K_G(-\tau_K)|\le\min\Bigl\{1,\ \tanh\bigl(\tfrac12 C_0 P e^{-N_{\rm cyl}/16}\bigr)\,e^{6N_{\rm cyl}e^{-P/4}}\Bigr\}\,|\Pf K_G(\tau_K)|.
\]
In particular, $|\Pf K_G(-\tau_K)|\le\min(1,C_0Pe^{-N_{\rm cyl}/17})\,|\Pf K_G(\tau_K)|$ for all $P\ge 48$. Whenever $\PM(G)\neq\emptyset$, the ratio $\rho_G:=\Pf K_G(-\tau_K)/\Pf K_G(\tau_K)$ equals $\pm\mathbb E_{\mu_G}[(-1)^{\text{class}}]$, and the two seam classes carry weights $\frac12(1\pm\rho_G)$.
\end{theorem}

The exponential decay of $\rho_G$ follows from counting the roots of the Laurent determinant $f(z)=f(1/z)$. It has at most $2N_{\rm cyl}$ nonzero roots $\mu_j$, and $|\rho_G|^2=f(-\tau_K)/f(\tau_K)$ factors as the Cayley product $\prod_j|(1+\tau_K\mu_j)/(1-\tau_K\mu_j)|$. Gluing the weighted half-plane inverses $W_{s,\eta}G_sW_{s,\eta}^{-1}$ of Theorem~\ref{thm:halfplane} on the periodic cover shows that $K^{(z)}$ stays invertible across the annular shells $\eta_c P<|\log|z||\le P/4$ ($\eta_c=C_0 e^{-N_{\rm cyl}/16}$), separating the roots into outer roots ($|\log|\mu_j||>P/4$) and central roots ($|\log|\mu_j||\le\eta_c P$). Subtracting the two outer-contour inverses at $\log|z|=\pm P/4$ cancels the bulk remainder and projects directly onto the bottom and top chiral edge modes, whose nonzero conserved fluxes pin the central root count to exactly $c=2$; substituting these two central roots and the outer roots into the Cayley product yields Theorem~\ref{thm:tr} (Appendix~\ref{app:cyl-proofs}).

Combining Theorems~\ref{thm:twoedge} and~\ref{thm:tr} yields transverse ratio mixing on bands whose overlap width grows logarithmically with circumference (proved in Appendix~\ref{app:cyl-proofs}).

\begin{theorem}[Transverse ratio mixing on bands]\label{thm:edgecyl}
There exist absolute constants $C,p,w_0$ with the following property. Let $\Sigma$ be a band of circumference $P\ge 48$ and height $h$, with straight boundary words and a fixed seam class $c\in\Z_2$. Split $\Sigma$ by a central transverse cut into $A=\{\text{rows}<a+w\}$ and $B=\{\text{rows}\ge a\}$, with $a\ge h/4$ and $h-a-w\ge h/4$. Then for all atoms $\zeta$ of $\mathcal F_{\text{rows}<a}$ and $\eta,\eta'$ of $\mathcal F_{\text{rows}\ge a+w}$ having positive probability under $\mu_c$,
\[
 \Bigl|\frac{\mu_c(\zeta\mid\eta)}{\mu_c(\zeta\mid\eta')}-1\Bigr|\le C(hP)^p\,e^{-w/40}\qquad\text{whenever }w\ge w_0+40\log(hP).
\]
\end{theorem}

\begin{corollary}[Torus-scale band mixing]\label{cor:cyltorus}
There exist absolute constants $P_0,C_w,w_1$ such that for every $P\ge P_0$, with $w:=\lceil C_w\log P\rceil+w_1$, and every band $\Sigma$ of circumference $P$ and height $N_{\rm cyl}\in[P/3,3P]$ with a central transverse cut of width $w$, the left-hand side of Theorem~\ref{thm:edgecyl} is strictly less than $0.01$.
\end{corollary}

\subsection{Polynomial inverse bounds on parallelograms via a logarithmic collar}\label{sec:collar}
\begin{figure}[htbp]
\centering
\begin{tikzpicture}[scale=0.68, >=Stealth]
  \draw[thick] (0,0) rectangle (8.4,3.4);
  \fill[black!5] (1.1,0.85) rectangle (7.3,2.55);
  \draw[thick, dashed] (1.1,0.85) rectangle (7.3,2.55);
  \node[font=\footnotesize, align=flush center] at (4.2,1.7) {fixed core $Q_{\rm core}$\\ (long side $M-2h$)};
  \foreach \x/\y in {0/0, 7.3/0, 0/2.55, 7.3/2.55} {
    \fill[blue!14] (\x,\y) rectangle ++(1.1,0.85);
    \draw[blue!65!black] (\x,\y) rectangle ++(1.1,0.85);
  }
  \node[font=\scriptsize, blue!65!black] at (0.55,3.0) {joint};
  \node[font=\scriptsize, blue!65!black] at (7.85,3.0) {joint};
  \node[font=\scriptsize, blue!65!black] at (0.55,0.42) {joint};
  \node[font=\scriptsize, blue!65!black] at (7.85,0.42) {joint};
  \fill[red!18] (3.1,2.55) rectangle (4.0,3.4);
  \draw[red!70!black, thick] (3.1,2.55) rectangle (4.0,3.4);
  \fill[red!70!black] (3.55,3.34) circle (2.2pt);
  \node[font=\scriptsize, red!70!black, above=1pt] at (3.55,3.4) {$u$ (marked box)};
  \fill[red!18] (5.3,0) rectangle (6.2,0.85);
  \draw[red!70!black, thick] (5.3,0) rectangle (6.2,0.85);
  \fill[red!70!black] (5.75,0.06) circle (2.2pt);
  \node[font=\scriptsize, red!70!black, below=1pt] at (5.75,0) {$v$ (marked box)};
  \node[font=\scriptsize] at (2.1,2.98) {bridge};
  \node[font=\scriptsize] at (5.65,2.98) {bridge ($\ge L_{\rm br}$)};
  \node[font=\scriptsize] at (3.2,0.42) {bridge ($\ge L_{\rm br}$)};
  \draw[<->] (-0.35,0) -- (-0.35,0.85) node[midway, left, font=\scriptsize] {$h$};
  \draw[<->] (0,3.82) -- (1.1,3.82) node[midway, above, font=\scriptsize] {$h$};
\end{tikzpicture}
\caption{Fixing the dimers incident to $Q_{\rm core}$ leaves a collar of width $h\in[D\log M,2D\log M]$. The marked sites $u,v$ have outer depth at most one. Each red box spans the collar but has tangential length $O(1)$. The four corner joints have size $h\times h$ and the remaining bridges have length at least $L_{\rm br}$.}
\label{fig:collar-geom}
\end{figure}
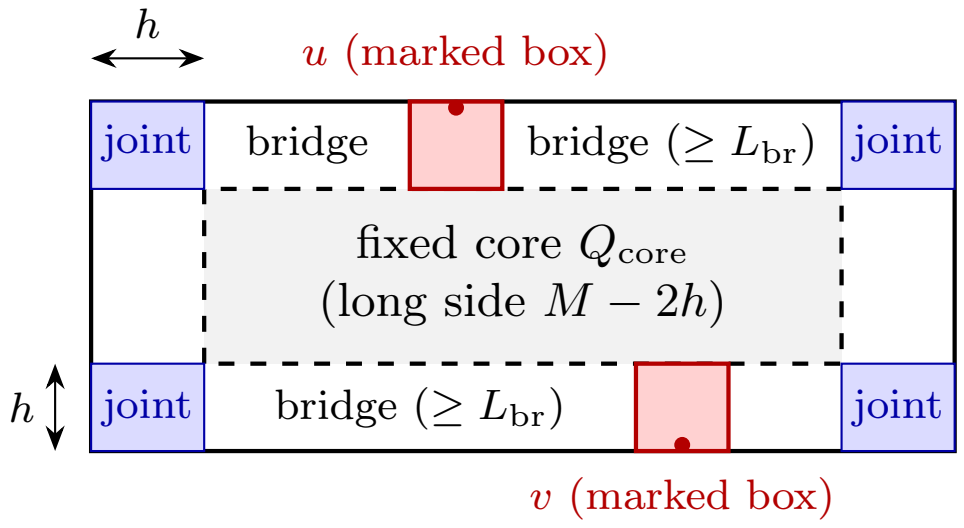

To establish planar ratio mixing analytically, we prove a polynomial upper bound on $\|K_{Q\setminus S}^{-1}\|$ for every $6$-fat parallelogram $Q$ and every admissible outer-layer deletion word $S$, using only straight-band sector balance (Theorem~\ref{thm:tr}) and elementary dimer matchings inside a collar of logarithmic width (Figure~\ref{fig:collar-geom}). Here $r_0$, $L_{\rm br}$, and $h_{\rm br}$ are explicit absolute size thresholds, and full proofs of the five results below appear in Appendix~\ref{app:collar-proofs}.

\begin{lemma}[Filling a decorated rectangle]\label{lem:collar-fill}
Let $R$ be a coordinate rectangle of $\T$ with both side lengths at least $r_0$, and delete an arbitrary subset of its boundary vertices. The remaining graph admits a perfect matching if and only if it has an even number of vertices and neither retained acute corner tip is isolated.
\end{lemma}

\begin{lemma}[Surface cost]\label{lem:collar-surface}
Let $D$ be an $a\times b$ rectangle with $a,b\ge r_0$. Suppose $D_t$ is obtained from $D$ by outer-layer deletions, has even order, and has no isolated acute tip. Then for any subgraph $D_s$ obtained from $D$ by deleting sites at coordinate boundary depth at most one,
\[
 Z(D_s)\le\exp\bigl(C(a+b)\bigr)\,Z(D_t)
\]
for an absolute constant $C$.
\end{lemma}

\begin{lemma}[Sector comparison on an open bridge]\label{lem:collar-bridge}
Consider an $L\times h$ rectangular bridge with $L\ge L_{\rm br}$ and $h\ge h_{\rm br}$, with fixed top and bottom deletion words. Allow arbitrary additional end-face deletions in a source graph (partition function $Z_s$), and at most the optional deletion of the midpoint site of each end face in a target graph of even order (partition function $Z_t$). If the two seam-class counts on every straight cylinder of height $h$, even circumference in $\{L+r_0,L+r_0+1\}$, and even order agree within a factor of $3$, then $Z_s\le 3\exp(Ch)\,Z_t$ for an absolute constant $C$.
\end{lemma}

\begin{theorem}[Polynomial inverse bound on parallelograms]\label{thm:collar-polyinv}
There exist absolute constants $C,p>0$ such that
\[
 \|K_{Q\setminus S}^{-1}\|\le C M^p
\]
for every $6$-fat coordinate parallelogram $Q$ of longest side $M$ and every admissible outer-layer deletion word $S$.
\end{theorem}

\begin{proof}[Proof sketch]
Fix two sites $u,v$ of outer depth at most one in $G=Q\setminus S$. Choose $h\in[D\log M,2D\log M]$ so neither site is close to a joint boundary. Keep the dimers touching the $h$-times-inset core fixed. The surrounding collar consists of four $h\times h$ joints, at most two marked boxes of bounded tangential length, and straight bridges (Figure~\ref{fig:collar-geom}).

Only bridges of length at least $h$ require a cylinder comparison. For large $M$ their closure periods satisfy $48\le h\le P\le2M$. Theorem~\ref{thm:tr} gives $|\rho|\le2C_0 M e^{-h/17}<1/2$ for $D>17$, so the seam counts agree within a factor of three. Shorter bridges and joints cost $e^{O(h)}$ by Lemma~\ref{lem:collar-surface}, as do the marked boxes by area. Summing over the $2^{O(h)}$ interbox patterns and applying Lemma~\ref{lem:collar-bridge} to the long bridges gives
\[
 |K_G^{-1}(u,v)|\le\frac{Z(G\setminus\{u,v\})}{Z(G)}\le\exp(Ch)\le M^{C'}
\]
by Cramer's rule and $|\Pf K_{G\setminus\{u,v\}}|\le Z(G\setminus\{u,v\})$. In the identity $M_G=H+BH+BM_GB^*$ of Appendix~\ref{app:collar-proofs}, $H$ is the compressed bulk inverse and only the columns of $B$ indexed by the depth-one shell can be nonzero. The shell estimate therefore gives $\|K_G^{-1}\|\le CM^p$.
\end{proof}

\begin{corollary}[Obtuse-wedge nonresonance]\label{cor:obtuse-nonres}
For any deletion word on the two boundary rays of a $120^\circ$ wedge $W$ and any vector $f$ supported within coordinate radius $r$ of the tip, $\|K_Wf\|_2\ge c(1+r)^{-p}\|f\|_2$. In particular, $K_W$ admits no nonzero zero-energy eigenfunction with superpolynomially decaying norm tails.
\end{corollary}

\subsection{Cross blocks and planar ratio mixing (RM)}\label{sec:edge-cross}
We now combine the two-edge parametrix (Theorem~\ref{thm:twoedge}) with the skew-Green flux identity (Lemma~\ref{lem:flux}) to show that cross blocks across a corner-free overlap strip are rank one up to an exponentially small error. Write $s_2(A)$ for the second largest singular value of a matrix $A$.

\begin{theorem}[Cross blocks from inverse norm]\label{thm:crossblock}
Let $G$ be a finite planar region with invertible $K_G$ and a corner-free strip of $w$ consecutive tangential columns $c,\dots,c+w-1$. The strip meets $\partial G$ only along two opposite straight sides at normal width $N_{\rm cyl}\ge N_*$, with $10\le w\le N_{\rm cyl}$. Let $A,B$ lie outside the interior columns $c+1,\dots,c+w-2$, allowing $A$ to meet column $c$ and $B$ to meet column $c+w-1$. Assume the middle cut separates $A$ from $B$ in $G$: for $j=c+\lfloor w/2\rfloor$ there is a set $Y$ containing $B$ and disjoint from $A$ such that every edge from $Y$ to its complement crosses between columns $j-1$ and $j$ of the strip. Then, with an absolute constant $C_{\rm cb}$ independent of the boundary words and of the shape outside the strip,
\[
 s_2\bigl((K_G^{-1})_{AB}\bigr)\le C_{\rm cb}\,N_{\rm cyl}^6\,e^{-(w-2)/32}\,\|K_G^{-1}\|^2.
\]
\end{theorem}

\begin{proof}[Proof sketch]
Extend the two boundary words across the overlap to a reference cylinder of period $2N_{\rm cyl}$. By Theorem~\ref{thm:twoedge}, for any solution $f$ of $Kf=0$ in the overlap, its values on a two-column middle cut $X$ lie within distance $d\|f\|$, where $d=C_{\rm cut}\,N_{\rm cyl}^6 e^{-(w-2)/32}$, of the two-dimensional subspace $U$ spanned by the bottom and top chiral edge profiles. Applying Lemma~\ref{lem:flux} to $F=(K_G^{-1})_{X,A}$ and $H=(K_G^{-1})_{X,B}$ gives $F^{\mathsf T}JF=H^{\mathsf T}JH=0$ and $F^{\mathsf T}JH=\pm(K_G^{-1})_{AB}$. Because $\dim(\wedge^2 U)=1$, the two-dimensional exterior-square identity $\|\wedge^2(Y^{\mathsf T}LZ)\|^2=\|\wedge^2(Y^{\mathsf T}LY)\|\,\|\wedge^2(Z^{\mathsf T}LZ)\|$ bounds $s_2((K_G^{-1})_{AB})$ directly by the self-flux error $O(d\|K_G^{-1}\|^2)$ (details in Appendix~\ref{app:cyl-proofs}).
\end{proof}

We now formalize the planar ratio-mixing property used by the block-dynamics recursion of Section~\ref{sec:block}. A \emph{parallelogram} is $Q=x_0+\{(i,j):0\le i<a,\,0\le j<b\}$; its \emph{columns} are the sets $\{i=\text{const}\}$. It is \emph{$6$-fat} if $a/b\in[\frac16,6]$. Since the lattice reflection $(x,y)\mapsto(y,x)$ exchanges $e_1$ and $e_2$ and maps $e_3\mapsto -e_3$, splits parallel to either coordinate axis are equivalent. For a $6$-fat parallelogram $Q$ with $a$ columns $0,\dots,a-1$ and integers $c,w\ge 1$, set $A:=\{\text{columns}<c+w\}$ and $B:=\{\text{columns}\ge c\}$. The split $Q=A\cup B$ is \emph{central} if $\min(c,a-c-w)\ge\max(a,b)/6$. For any $X\subset Q$, let $E(X)$ be the set of edges incident to $X$ and $\mathcal F_X$ the $\sigma$-algebra generated by $\sigma\cap E(X)$. Put $U:=Q\setminus B\subset A$, and for atoms $\zeta$ of $\mathcal F_U$ and $\eta$ of $\mathcal F_{Q\setminus A}$ having positive probability under $\mu=\mu_Q^\tau$, define the likelihood ratio and its maximal deviation
\begin{equation}\label{eq:psi-def}
 R(\zeta,\eta):=\frac{\mu(\zeta\cap\eta)}{\mu(\zeta)\mu(\eta)},\qquad
 \psi:=\sup_{\zeta,\eta}\bigl|R(\zeta,\eta)-1\bigr|.
\end{equation}

\begin{definition}[Ratio mixing (RM)]\label{def:rm}
The dimer model satisfies \emph{ratio mixing} (RM) at scales $\ge\ell_0$ with constants $(C,p,\xi,w_0)$ if, for every $6$-fat parallelogram $Q$ with all sides $\ge\ell_0$ and maximal side $M$, every admissible boundary condition $\tau$, and every central split $Q=A\cup B$ with $w_0\le w\le\min(a,b)$,
\[
 \psi\le C\,M^p\,e^{-w/\xi}\qquad\text{whenever }C\,M^p\,e^{-w/\xi}\le\frac13.
\]
\end{definition}

\begin{theorem}[Planar ratio mixing]\label{thm:rmproved}
Let $p$ be the exponent of Theorem~\ref{thm:collar-polyinv}. There exist absolute constants $\ell_0$ and $C_3$ such that for every $6$-fat parallelogram $Q$ with all sides $\ge\ell_0$ and maximal side $M$, every admissible boundary condition $\tau$, and every central split with $10\le w\le\min(a,b)$, the matrix $X$ of Proposition~\ref{prop:ratio} satisfies
\[
 \|X\|_1\le C_3\,M^{8+5p}\,e^{-w/32}.
\]
Consequently, (RM) holds at scales $\ge\ell_0$ with constants $(2C_3,\,8+5p,\,32,\,10)$.
\end{theorem}

To establish Theorem~\ref{thm:rmproved} (Appendix~\ref{app:collar-proofs}), Theorem~\ref{thm:collar-polyinv} supplies polynomial inverse bounds $\|K_{G'}^{-1}\|\le C_0M^p$ on $G$ and its two fat complements $G\setminus V_A,G\setminus V_B$, which Jacobi recombination (Lemma~\ref{lem:jacobi}) turns into bounds on $\|M_{V_A}^{-1}\|$ and $\|M_{V_B}^{-1}\|$. Theorem~\ref{thm:crossblock} then bounds the second singular value $s_2(C)$ of the cross block exponentially across the overlap strip, and Corollary~\ref{cor:ratiopert} cancels the rank-one edge term to yield $\|X\|_1\le C_3 M^{8+5p}e^{-w/32}$.

%% file: sec7_block.tex
\section{Block dynamics, fat parallelograms, and the operator square}\label{sec:block}

Resample the left part of a box and then the right, with a strip of overlap. After both updates the new configuration can remember the old right boundary only through the left strip that the second update leaves untouched. The ratio bound of Theorem~\ref{thm:rmproved} controls this dependence. Following Martinelli, Olivieri and Cesi~\cite{MO94a,MO94b,Mar99,Ces01}, we average over the position of the overlap so that the cost of counting its flips twice stays summable.

\subsection{Two-block factorization and pointwise boundary control}\label{sec:block-var}
For a parallelogram $Q$ and an admissible boundary condition $\tau$ (Section~\ref{sec:irred-local}), recall that $\mu_Q^\tau$ is the uniform measure on $\PM(Q\setminus S(\tau))$, $\mathcal E_Q^\tau$ is the Dirichlet form of the unit-rate KR dynamics restricted to moves contained in $Q$, and $\gap(Q,\tau)$ is its spectral gap. For any class $\mathcal C$ of parallelograms, set
\[
 \gamma(\mathcal C):=\inf\bigl\{\gap(Q,\tau):Q\in\mathcal C,\ \tau\text{ admissible}\bigr\}.
\]

\begin{lemma}[Two-block variance factorization]\label{lem:twoblock}
Let $(\Omega,\mu)$ be a finite probability space with sub-$\sigma$-algebras $\mathcal F_1,\mathcal F_2$, conditional expectations $P_i=\mu(\cdot\mid\mathcal F_i)$, and unconditional expectation $P_\mu=\mu(\cdot)$. If $\|P_1P_2-P_\mu\|_{L^2(\mu)}\le\varepsilon<1$, then for every $f\in L^2(\mu)$,
\[
 \Var_\mu(f)\le(1-\varepsilon)^{-1}\Bigl(\mu\bigl[\Var(f\mid\mathcal F_1)\bigr]+\mu\bigl[\Var(f\mid\mathcal F_2)\bigr]\Bigr).
\]
\end{lemma}

\begin{proof}
Restricted to the mean-zero subspace $L^2_0(\mu)$, $P_1$ and $P_2$ are orthogonal projections satisfying $\|P_1P_2\|\le\varepsilon$. Let $g\in L^2_0(\mu)$ be an eigenvector of $P_1+P_2$ with eigenvalue $\lambda>0$. Then
\begin{align*}
 \lambda^2\|g\|^2=\|(P_1+P_2)g\|^2&=\lambda\|g\|^2+2\operatorname{Re}\langle P_1g,P_1P_2P_2g\rangle\\
 &\le\lambda\|g\|^2+\varepsilon\bigl(\|P_1g\|^2+\|P_2g\|^2\bigr)=\lambda(1+\varepsilon)\|g\|^2.
\end{align*}
Hence $\|P_1+P_2\|_{L^2_0(\mu)}\le 1+\varepsilon$. Setting $g=f-\mu f$, we obtain
\[
 \sum_{i=1}^2\mu\bigl[\Var(f\mid\mathcal F_i)\bigr]=\sum_{i=1}^2\|(1-P_i)g\|^2=2\|g\|^2-\langle g,(P_1+P_2)g\rangle\ge(1-\varepsilon)\|g\|^2=(1-\varepsilon)\Var_\mu(f). \qedhere
\]
\end{proof}

\begin{lemma}[Ratio mixing controls the overlap norm]\label{lem:ratiomix}
Let $Q=A\cup B$, $\mu=\mu_Q^\tau$, $\mathcal F_1=\mathcal F_{Q\setminus A}$, $\mathcal F_2=\mathcal F_{Q\setminus B}$, and $U=Q\setminus B\subset A$. Define $R(\zeta,\eta)$ and $\psi=\sup_{\zeta,\eta}|R(\zeta,\eta)-1|$ as in~\eqref{eq:psi-def}. If $\psi\le\frac13$, then $\|P_1P_2-P_\mu\|_{L^2(\mu)}\le\frac{3}{\sqrt{2}}\,\psi$.
\end{lemma}

\begin{proof}
Write $\mu_A^\eta(\zeta):=\mu(\zeta\mid\eta)=\mu(\zeta)R(\zeta,\eta)$. For any two positive-probability atoms $\eta,\eta'$ of $\mathcal F_{Q\setminus A}$ and any atom $\zeta$ of $\mathcal F_U$,
\[
 \delta:=\sup_{\eta,\eta'}\max_\zeta\Bigl|\frac{\mu_A^\eta(\zeta)}{\mu_A^{\eta'}(\zeta)}-1\Bigr|\le\frac{1+\psi}{1-\psi}-1=\frac{2\psi}{1-\psi}\le 3\psi.
\]
Set $g:=P_2f-\mu f$, which is $\mathcal F_U$-measurable, and put $h(\eta):=\mu_A^\eta(g)$. For any $\eta,\eta'$, we may write $h(\eta)-h(\eta')=\mu_A^{\eta'}(g(\rho-1))$ with a density $\rho$ obeying $|\rho-1|\le\delta$, so Cauchy--Schwarz gives $|h(\eta)-h(\eta')|^2\le\delta^2\mu_A^{\eta'}(|g|^2)$. Taking $\eta,\eta'$ independent with law $\mu$ yields
\[
 \Var_\mu(h)=\tfrac12\mathbb E\bigl|h(\eta)-h(\eta')\bigr|^2
 \le\tfrac12\delta^2\|g\|_{L^2(\mu)}^2\le\tfrac12\delta^2\|f\|_{L^2(\mu)}^2.
\]
Since $(P_1P_2-P_\mu)f=h-\mu h$, we get $\|P_1P_2-P_\mu\|\le\delta/\sqrt{2}\le\frac{3}{\sqrt{2}}\psi$.
\end{proof}

The following localization applies on each atom of the full exterior.

\begin{proposition}[Localization on exterior atoms]\label{prop:pointwise}
Let $\mu$ be a probability measure on configurations of a torus $D=\T_{L_1,L_2}$, let $A=A_1\cup A_2\subset D$, and suppose that
\[
 \mu\bigl[\Var(f\mid\mathcal F_{D\setminus A})\bigr]\le C\sum_{i=1}^2\mu\bigl[\Var(f\mid\mathcal F_{D\setminus A_i})\bigr]
\]
for all $f$. For each atom $\eta$ of $\mathcal F_{D\setminus A}$ with $\mu(\eta)>0$, put $\mu_\eta=\mu(\cdot\mid\eta)$. Then every function $g$ on this fiber satisfies
\[
 \Var_{\mu_\eta}(g)\le C\sum_{i=1}^2\mu_\eta\bigl[\Var_{\mu_\eta}(g\mid\mathcal F_{A\setminus A_i})\bigr].
\]
\end{proposition}

\begin{proof}
Extend $g$ by zero off $\eta$ and apply the hypothesis to this extension. Its conditional variance given $\mathcal F_{D\setminus A}$ is $\1_\eta\Var_{\mu_\eta}(g)$. Since $\mathcal F_{D\setminus A_i}=\mathcal F_{D\setminus A}\vee\mathcal F_{A\setminus A_i}$, the conditional variance given $\mathcal F_{D\setminus A_i}$ vanishes off $\eta$ and restricts on $\eta$ to $\Var_{\mu_\eta}(g\mid\mathcal F_{A\setminus A_i})$. Integrate and divide by $\mu(\eta)$.
\end{proof}

Every boundary condition induced on a planar block by freezing its exterior is admissible, so the uniform bounds of Section~\ref{sec:edge} apply at every step of the recursion.

\subsection{Recursive bisection and the unit-rate fat-parallelogram gap}\label{sec:block-fat}
Fix a base length $L_0$, and define the geometric scale sequence
\[
 \ell_k^{(1)}:=L_0\Bigl(\frac32\Bigr)^{\lceil k/2\rceil},\qquad
 \ell_k^{(2)}:=L_0\Bigl(\frac32\Bigr)^{\lfloor k/2\rfloor}\qquad (k\ge 0).
\]
Let $\mathcal C_k$ be the class of parallelograms with side lengths $a\in[\ell_k^{(1)}/4,\ell_k^{(1)}]$ and $b\in[\ell_k^{(2)}/4,\ell_k^{(2)}]$. Since $\ell_k^{(1)}/\ell_k^{(2)}\in\{1,\frac32\}$, every parallelogram in $\mathcal C_k$ is $6$-fat. Moreover, every parallelogram with sides $a,b\ge L_0$ and aspect ratio $a/b\in[\frac12,2]$ belongs to some $\mathcal C_k$: choosing $j_a$ minimal with $L_0(\frac32)^{j_a}\ge a$ and $j_b$ similarly, we have $|j_a-j_b|\le 2$ and $(\frac32)^2<4$, so $k=2\max(j_a,j_b)$ works.

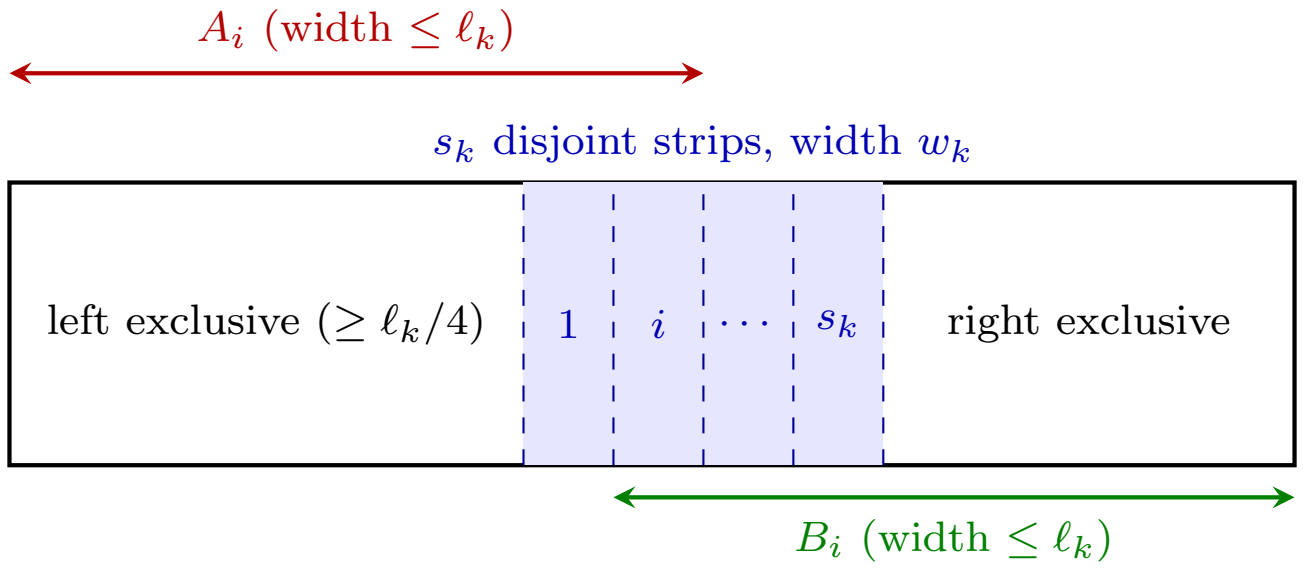
\begin{figure}[htbp]
\centering
\begin{tikzpicture}[scale=0.85, >=stealth]
  \draw[thick] (0,0) rectangle (10,2.2);
  \fill[blue!10] (4.0,0) rectangle (4.7,2.2);
  \fill[blue!10] (4.7,0) rectangle (5.4,2.2);
  \fill[blue!10] (5.4,0) rectangle (6.1,2.2);
  \fill[blue!10] (6.1,0) rectangle (6.8,2.2);
  \foreach \x in {4.0,4.7,5.4,6.1,6.8} {
    \draw[dashed,blue!60!black] (\x,0) -- (\x,2.2);
  }
  \draw[<->,thick,red!70!black] (0,3.05) -- (5.4,3.05) node[midway,above,font=\scriptsize] {$A_i$ (width $\le\ell_k$)};
  \draw[<->,thick,green!50!black] (4.7,-0.25) -- (10,-0.25) node[midway,below,font=\scriptsize] {$B_i$ (width $\le\ell_k$)};
  \node[font=\scriptsize,blue!70!black] at (4.35,1.1) {$1$};
  \node[font=\scriptsize,blue!70!black] at (5.05,1.1) {$i$};
  \node[font=\scriptsize,blue!70!black] at (5.75,1.1) {$\cdots$};
  \node[font=\scriptsize,blue!70!black] at (6.45,1.1) {$s_k$};
  \node[font=\scriptsize] at (2.0,1.1) {left exclusive ($\ge\ell_k/4$)};
  \node[font=\scriptsize] at (8.4,1.1) {right exclusive};
  \node[font=\scriptsize,blue!70!black] at (5.4,2.5) {$s_k$ disjoint strips, width $w_k$};
\end{tikzpicture}
\caption{One of the $s_k$ splits in Theorem~\ref{thm:bisection}. The arrows overlap on strip $i$. All strips fit between $\ell_k/2$ and $3\ell_k/4$ along the split axis, leaving at least $\ell_k/4$ on either side.}
\label{fig:bisection-budget}
\end{figure}

\emph{Averaging over disjoint overlap strips.} A flip inside $A\cap B$ is charged twice. Losing a factor of two at each scale would turn a constant gap into a polynomially small bound. Instead we slide the overlap through a window of width $\ell_k/4$, where $\ell_k$ is the previous scale in the direction of the split. We can fit $s_k\asymp\ell_k/\log\ell_k$ disjoint strips there (Figure~\ref{fig:bisection-budget}). A given flip is charged twice for at most one choice, so the average cost is at most $1+1/s_k$. Both the excess $1/s_k$ and the mixing error are summable over scales.

\begin{theorem}[Recursive bisection]\label{thm:bisection}
Assume (RM) holds at scales $\ge\ell_0$ with constants $(C,p,\xi,w_0)$ (Definition~\ref{def:rm}). Then for every sufficiently large $L_0\ge 4\ell_0$,
\[
 \gamma_*:=\inf_{k\ge 0}\gamma(\mathcal C_k)>0.
\]
In particular, $\gap(Q,\tau)\ge\gamma_*$ for every parallelogram $Q$ with sides $\ge L_0$ and aspect ratio in $[\frac12,2]$, and every admissible boundary condition $\tau$.
\end{theorem}

\begin{proof}
Suppose $k$ is even (the odd case exchanges the roles of the two sides), so $\mathcal C_{k+1}$ extends $\mathcal C_k$ in the first side, with $\ell_k:=\ell_k^{(1)}$. Put
\[
 M_k:=\frac32\ell_k,\qquad w_k:=\lceil(p+2)\xi\log M_k\rceil+w_0,\qquad s_k:=\Bigl\lfloor\frac{\ell_k/4-w_k}{w_k}\Bigr\rfloor,
\]
and $\varepsilon_k:=\frac{3}{\sqrt{2}}C M_k^p e^{-w_k/\xi}\le\frac{3}{\sqrt{2}}CM_k^{-2}$. Choose $L_0\ge 4\ell_0$ large enough that $s_k\ge 1$, $w_k\ge 4$, $w_k\le\ell_k/16$, and $\varepsilon_k\le 1/\sqrt{2}$ (which ensures $\psi\le\frac13$) for all $k\ge 0$. Every shape below has sides at least $\ell_k/4\ge L_0/4\ge\ell_0$, so (RM) applies.

Let $Q\in\mathcal C_{k+1}\setminus\mathcal C_k$ have sides $a\in(\ell_k,\frac32\ell_k]$ and $b\in[\ell_k^{(2)}/4,\ell_k^{(2)}]$. For $i=1,\dots,s_k$, set $c_i:=\lceil\ell_k/2\rceil+(i-1)w_k$, $A_i:=\{\text{columns}<c_i+w_k\}$, and $B_i:=\{\text{columns}\ge c_i\}$. Every $c_i$ lies in $[\ell_k/2,\frac34\ell_k-w_k]$, so both $A_i$ and $B_i$ have widths in $[\ell_k/4,\ell_k]$ and thus belong to $\mathcal C_k$. Since $\max(a,b)\le\frac32\ell_k$, both $c_i$ and $a-c_i-w_k$ are at least $\ell_k/4\ge\max(a,b)/6$, so each split $Q=A_i\cup B_i$ is central. The overlap strips $A_i\cap B_i$ are pairwise disjoint and each has width $w_k$.

Every elementary KR cycle spans at most four consecutive columns ($2$--$3$ for $L$, $3$ for $T$, $3$--$4$ for $B$). Because $w_k\ge 4$, every move in $Q$ lies in $A_i$ or in $B_i$. Fix an occurring exterior atom of $\mathcal F_{Q\setminus A_i}$. Each filling of the remaining vertices of $A_i$ extends by the same frozen dimers to one covering of $Q$ with boundary condition $\tau$. Hence the conditional law under $\mu_Q^\tau$ is exactly $\mu_{A_i}^{\tau'}$ for the induced internally fillable condition $\tau'$; the same holds for $B_i$. Applying Lemmas~\ref{lem:twoblock} and~\ref{lem:ratiomix} together with (RM) gives, for each $i=1,\dots,s_k$,
\[
 \Var_{\mu_Q^\tau}(f)\le(1-\varepsilon_k)^{-1}\gamma(\mathcal C_k)^{-1}\Bigl(\mu_Q^\tau\bigl[\mathcal E_{A_i}(f)\bigr]+\mu_Q^\tau\bigl[\mathcal E_{B_i}(f)\bigr]\Bigr),
\]
where $\mathcal E_X$ is the Dirichlet form restricted to moves inside $X$. A move occupying columns $m,\dots,m'$ lies in $A_i$ if and only if $m'<c_i+w_k$, and in $B_i$ if and only if $m\ge c_i$. Since the $c_i$ are spaced by $w_k\ge m'-m+1$, each move belongs to at most $s_k+1$ of the $2s_k$ blocks $\{A_i,B_i\}_{i=1}^{s_k}$. Averaging over $i=1,\dots,s_k$ yields
\[
 \gamma(\mathcal C_{k+1})\ge\gamma(\mathcal C_k)\,\frac{1-\varepsilon_k}{1+1/s_k}.
\]
Because $M_k$ grows geometrically in $k$, both $\sum_{k\ge 0}\varepsilon_k$ and $\sum_{k\ge 0}1/s_k$ converge, so $\prod_{k\ge 0}(1-\varepsilon_k)/(1+1/s_k)>0$. Finally, $\mathcal C_0$ contains only finitely many shapes, so $\gamma(\mathcal C_0)>0$ by Corollary~\ref{cor:localgap}.
\end{proof}

\begin{corollary}[Infinite-volume Gibbs measures]\label{cor:infvol}
Assume (RM) at scales $\ge\ell_0$, and let $\gamma_*>0$ be the constant of Theorem~\ref{thm:bisection}. For every Gibbs measure $\mu$ of the uniform dimer model on $\T$ (a probability measure on coverings of $\T$ satisfying the DLR equations), let $\Lgen_\mu$ be the Markov generator of the infinite-volume unit-rate KR dynamics on $L^2(\mu)$, so that $-\Lgen_\mu$ is nonnegative and self-adjoint. Then
\[
 \operatorname{spec}(-\Lgen_\mu)\subset\{0\}\cup[\gamma_*,\infty)\qquad\text{and}\qquad \ker\Lgen_\mu=L^2(\mathcal T),
\]
where $\mathcal T$ is the tail $\sigma$-algebra. In particular, for every extremal Gibbs measure $\mu$, the spectral gap of $-\Lgen_\mu$ is at least $\gamma_*$.
\end{corollary}

\begin{proof}
Because KR moves have finite range and bounded rates, the dynamics defines a Feller process whose generator has the local functions as a core~\cite[Ch.~I, Thm.~3.9]{Lig85}. Every Gibbs measure $\mu$ is reversible, and $-\Lgen_\mu$ is the self-adjoint operator associated with the closure of the Dirichlet form $\mathcal E_\mu$ on local functions. Let $Q_n\uparrow\T$ be increasing squares with sides $\ge L_0$, and let $f$ be a local function. By the DLR equations, $\mu(\cdot\mid\mathcal F_{Q_n^c})=\mu_{Q_n}^\tau$ for the induced boundary condition $\tau$, so Theorem~\ref{thm:bisection} gives
\[
 \Var_\mu(f)-\Var_\mu\bigl(\mu(f\mid\mathcal F_{Q_n^c})\bigr)=\mu\bigl[\Var_{\mu_{Q_n}^\tau}(f)\bigr]\le\gamma_*^{-1}\mu\bigl[\mathcal E_{Q_n}^\tau(f)\bigr]\le\gamma_*^{-1}\mathcal E_\mu(f).
\]
By backward martingale convergence, $\mu(f\mid\mathcal F_{Q_n^c})\to\Pi f:=\mu(f\mid\mathcal T)$ in $L^2(\mu)$, giving $\|f-\Pi f\|_2^2\le\gamma_*^{-1}\mathcal E_\mu(f)$. The inequality extends by closure to the form domain.

Conversely, take $g\in L^2(\mathcal T)$. For every local $f$ the sum in $\Lgen_\mu f$ has only finitely many nonzero terms. In each term the active flip preserves $\mu$ and fixes $g$ almost surely, so changing variables gives $\langle g,\Lgen_\mu f\rangle=0$. Since the local functions are an operator core, $g\in\ker\Lgen_\mu^*=\ker\Lgen_\mu$. Thus the kernel is exactly $L^2(\mathcal T)$, and the form bound on its orthogonal complement proves the spectral inclusion. Extremal Gibbs measures are precisely those trivial on $\mathcal T$~\cite[Thm.~7.7]{Geo11}.
\end{proof}

Combining Theorem~\ref{thm:rmproved}, Theorem~\ref{thm:bisection}, and Corollary~\ref{cor:infvol} with the Dirichlet-form rate comparison of Lemma~\ref{lem:rate-comparison} yields our general-rate spectral-gap theorem on fat parallelograms and infinite-volume Gibbs measures (concluded in Section~\ref{sec:torus-rates}):

\begin{theorem}[Fat parallelograms and infinite-volume Gibbs measures]\label{thm:fat}
There exist absolute constants $\gamma_*>0$ and $L_0$ such that for every rate field $\boldsymbol r$ satisfying~\eqref{eq:intro-rates}:
\begin{enumerate}[label=(\alph*)]
\item on every parallelogram with sides at least $L_0$, aspect ratio in $[\frac12,2]$, and any admissible boundary condition, the weighted KR Markov chain has spectral gap at least $r_-\gamma_*$;
\item for any consistent infinite-lattice rate field satisfying~\eqref{eq:intro-rates} and every uniform dimer Gibbs measure $\mu$ on $\T$, the generator $\Lgen_{\boldsymbol r,\mu}$ on $L^2(\mu)$ has local functions as a core and satisfies $\operatorname{spec}(-\Lgen_{\boldsymbol r,\mu})\subset\{0\}\cup[r_-\gamma_*,\infty)$; in particular, every extremal Gibbs measure has spectral gap at least $r_-\gamma_*$.
\end{enumerate}
\end{theorem}

For the axial torus step in Section~\ref{sec:torus}, two further central splits extend the aspect-ratio range from $[\frac12,2]$ to $[\frac14,4]$.

\begin{corollary}[Aspect ratio up to four]\label{cor:fat4}
Let $\gamma_{\rm fat}$ be the infimum of $\gap(Q,\tau)$ over all parallelograms $Q$ with sides $\ge 4L_0$ and aspect ratio in $[\frac14,4]$, and all admissible boundary conditions $\tau$. Then $\gamma_{\rm fat}\ge\gamma_*/16>0$.
\end{corollary}

\begin{proof}
Suppose $Q$ has aspect ratio $a/b\in(2,4]$ with longest side $M=a$. Increasing $L_0$ if needed so that $w:=\lceil(p+2)\xi\log(4M)\rceil+w_0\le b/8$ and $\frac{3}{\sqrt{2}}CM^p e^{-w/\xi}\le\frac12$, split $Q$ centrally across its long side with overlap $w$; both halves have aspect ratio at most $2+(w+1)/b$. If either half still has aspect ratio $>2$, split it once more in the same way. Every resulting piece has sides $\ge L_0$ and aspect ratio in $[\frac12,2]$, so its gap is at least $\gamma_*$ by Theorems~\ref{thm:rmproved} and~\ref{thm:bisection}. At each of the at most two split levels, Lemmas~\ref{lem:twoblock} and~\ref{lem:ratiomix} with Theorem~\ref{thm:rmproved} yield $\varepsilon\le\frac12$, and each move lies in at most two pieces, so each split loses at most a factor $\frac14$.
\end{proof}

\subsection{The operator-square criterion and commuting resamplings}\label{sec:block-opsq}
On a torus or circular band, blocks arranged in a cycle have degree two rather than two blocks total. The operator-square criterion below reduces cyclic block covers to pairwise Friedrichs cosines between adjacent blocks.

\begin{lemma}[Two projections]\label{lem:twoproj}
Let $P,P'$ be orthogonal projections on a finite-dimensional Hilbert space, set $D:=1-P$ and $D':=1-P'$, and put $c:=\|PP'-P_\wedge\|$, where $P_\wedge$ is the orthogonal projection onto $\operatorname{ran}P\cap\operatorname{ran}P'$. Then $DD'+D'D\ge -c\,(D+D')$.
\end{lemma}

\begin{proof}
The constant $c$ is the cosine of the Friedrichs angle between $\operatorname{ran}P$ and $\operatorname{ran}P'$, which equals the Friedrichs cosine between their orthogonal complements $\operatorname{ran}D$ and $\operatorname{ran}D'$~\cite{Deu01}. In Halmos' two-subspace decomposition~\cite{Hal69} for $(D,D')$, the anticommutator $DD'+D'D$ vanishes on $\operatorname{ran}D\cap\ker D'$, $\ker D\cap\operatorname{ran}D'$, and $\ker D\cap\ker D'$, equals $2$ on $\operatorname{ran}D\cap\operatorname{ran}D'$, and on each generic two-dimensional block has $D=uu^*$, $D'=vv^*$ with $\langle u,v\rangle=\cos\theta\in[0,c]$. On each such block,
\[
 \langle x,\bigl(c(D+D')+DD'+D'D\bigr)x\rangle=c\bigl(|\langle u,x\rangle|^2+|\langle v,x\rangle|^2\bigr)+2\cos\theta\operatorname{Re}\bigl(\langle x,u\rangle\langle v,x\rangle\bigr)\ge 0,
\]
since $\cos\theta\le c$.
\end{proof}

\begin{theorem}[Operator-square criterion]\label{thm:opsquare}
Let $\mu$ be a probability measure on a finite set, let $P_1,\dots,P_m$ be conditional expectations onto sub-$\sigma$-algebras of $L^2(\mu)$, and set $D_i:=1-P_i$. Suppose there is a graph on $\{1,\dots,m\}$ of maximal degree at most $2$ such that $P_iP_j=P_jP_i$ whenever $i\neq j$ are non-adjacent, and $\|P_iP_j-P_{i\wedge j}\|_{L^2(\mu)}\le a$ whenever $i,j$ are adjacent (where $P_{i\wedge j}$ projects onto $\operatorname{ran}P_i\cap\operatorname{ran}P_j$). Then
\[
 \Bigl(\sum_{i=1}^m D_i\Bigr)^2\ge(1-2a)\sum_{i=1}^m D_i.
\]
Consequently, if $a<\frac12$, then $\sum_{i=1}^m D_i\ge 1-2a$ on the orthogonal complement of $\bigcap_{i=1}^m\operatorname{ran}P_i$.
\end{theorem}

\begin{proof}
Expanding the square gives
\[
 \Bigl(\sum_{i=1}^m D_i\Bigr)^2=\sum_{i=1}^m D_i+\sum_{i<j}(D_iD_j+D_jD_i).
\]
For non-adjacent pairs $i\neq j$, the projections $D_i,D_j$ commute, so $D_iD_j+D_jD_i=2D_iD_j\ge 0$. For adjacent pairs, Lemma~\ref{lem:twoproj} gives $D_iD_j+D_jD_i\ge -a(D_i+D_j)$. Because each vertex $i$ has at most two neighbours and $D_i\ge 0$, summing over all pairs yields $\sum_{i<j}(D_iD_j+D_jD_i)\ge -2a\sum_{i=1}^m D_i$. Finally, any self-adjoint operator $X\ge 0$ satisfying $X^2\ge(1-2a)X$ has no spectrum in $(0,1-2a)$.
\end{proof}

\begin{lemma}[Commuting resamplings]\label{lem:bandcommute}
Let $\mu$ be the uniform measure on dimer coverings of a torus in a fixed topological sector, or of a band with straight boundary words in a fixed seam class. Let $X,Y$ be disjoint vertex sets, each being either a full circular sub-band or a contractible disc (containing no non-contractible loop), and let $P_X:=\mu(\cdot\mid\mathcal F_{X^c})$ and $P_Y:=\mu(\cdot\mid\mathcal F_{Y^c})$. Then $P_XP_Y=P_YP_X$.
\end{lemma}

\begin{proof}
Condition on $\mathcal F_{(X\cup Y)^c}$ and on the set $e$ of dimers connecting $X$ to $Y$; both are measurable with respect to $\mathcal F_{X^c}$ and $\mathcal F_{Y^c}$. The remaining randomness is a pair of fillings $(\sigma_X,\sigma_Y)$ drawn uniformly subject to the induced boundary conditions and at most one linear constraint $c_X+c_Y=\mathrm{const}$ on their seam classes (a contractible disc has no class, because the symmetric difference of any two fillings with fixed exterior is contractible and thus has identical crossing parities). For the uniform measure on $\{(x,y):c(x)+c(y)=b\}$, direct calculation shows that both $P_XP_Y$ and $P_YP_X$ equal the conditional expectation given $c(x)$; when no class constraint is present, both equal the full product average.
\end{proof}

%% file: sec8_torus.tex
\section{Torus assembly, topological degeneracy, LTQO, and general flip rates}\label{sec:torus}

\subsection{Two-level assembly of the torus spectral gap}\label{sec:torus-gap}

On a very long torus we need many bands, but each band meets only its two neighbors. The operator-square estimate depends on this number of neighbors, not on the number of bands. We wind each band around the short direction and cover it in turn by three overlapping rectangles.

\begin{theorem}[Uniform gap on torus sectors]\label{thm:torus-gap}
There exists an absolute constant $P_0\ge 9$ such that for all integers $L_1,L_2$ with $L_1L_2$ even and $P:=\min(L_1,L_2)\ge P_0$, every topological sector $s\in\Z_2^2$ satisfies
\[
 \gap(\mu_s)\ge\frac{\gamma_{\rm fat}}{16},
\]
where $\gamma_{\rm fat}>0$ is the constant of Corollary~\ref{cor:fat4}.
\end{theorem}

\begin{proof}
Let $L_v:=\max(L_1,L_2)$, orient the torus so that the side of length $P$ (even or odd) is the periodic circumference of the bands, and set $w:=\lceil C_w\log P\rceil+w_1$ with absolute constants $C_w,w_1$ chosen below so that $w+1<P/100$ for all $P\ge P_0$.

\emph{Level 1: Transverse cover by circular bands.} Divide the long cycle into $m=\max(3,\lceil L_v/P\rceil)$ consecutive tiles whose heights $b_i$ differ by at most one. Each height lies in $[P/3-1,P+1]$. Let $B_i$ be tile $i$ together with the first $w$ rows of tile $i+1$, cyclically. For $w\ge4$ each KR move lies in one or two bands. Non-neighboring bands are disjoint, so their resamplings $P_i=\mu_s(\cdot\mid\mathcal F_{B_i^c})$ commute by Lemma~\ref{lem:bandcommute}.

Fix the exterior of $D=B_i\cup B_{i+1}$. A cut across the long direction can be placed outside $D$, so only the seam parity around the short direction remains to be imposed. Subtracting the frozen dimers' contribution fixes that bit. The conditional law is a band law with straight boundary words, height $h=b_i+b_{i+1}+w\in[P/3,3P]$, and exclusive widths $b_i,b_{i+1}$. Both widths are at least $h/4$ since $|b_i-b_{i+1}|\le1$ and $w+1<P/100$.

On each exterior fiber, Corollary~\ref{cor:cyltorus} and the argument of Lemma~\ref{lem:ratiomix} bound the product of the two projections on mean-zero functions by $0.01/\sqrt2$. In particular their common range on that fiber consists only of constants. Taking the direct sum over fibers gives an adjacent Friedrichs cosine $a_y<1/4$. A function in all the ranges is invariant under every KR move, hence constant on the sector by Proposition~\ref{prop:torusirred}. Theorem~\ref{thm:opsquare} and the twofold counting bound now give
\[
 \gap(\mu_s)\ge\frac{1-2a_y}{2}\,\gamma_{\rm band}\ge\frac14\,\gamma_{\rm band},
\]
where $\gamma_{\rm band}$ is the smallest spectral gap over all circular bands $\Sigma$ of circumference $P$ and height $b\in[P/3-1+w,P+1+w]$, all straight boundary words, and both seam classes.

\emph{Level 2: Axial cover of a band by three fat discs.} Fix such a band $\Sigma$ with straight boundary words and seam class $c$. Divide its circumference $\Z_P$ into three consecutive tiles of balanced widths $\approx P/3$, and let $Q_j$ ($j=1,2,3$) be tile $j$ together with the first $w$ columns of tile $j+1$ (indices modulo $3$). Each $Q_j$ is a full-height parallelogram with sides $\ge P/3\ge 4L_0$ (for $P_0\ge 12L_0$) and aspect ratio in $[\frac14,4]$. Because $Q_j$ is contractible, conditioning on $\mathcal F_{Q_j^c}$ produces the plain planar uniform dimer measure on $Q_j$ with an admissible boundary condition and no class constraint; its spectral gap is therefore at least $\gamma_{\rm fat}$ by Corollary~\ref{cor:fat4}.

Apply Theorem~\ref{thm:opsquare} to the three projections $P_j:=\mu_{\Sigma,S,c}(\cdot\mid\mathcal F_{Q_j^c})$ on the $3$-cycle (every vertex has degree $2$). For any pair $Q_j,Q_{j+1}$, the union $D=Q_j\cup Q_{j+1}$ omits the interior of the third tile, which contains a full-height transverse segment fixing the seam class, so every alternating cycle inside $D$ is contractible. Conditioned on $\mathcal F_{D^c}$, the law on $D$ is the plain planar dimer measure on a $6$-fat parallelogram with an admissible boundary condition; its boundary is a single loop meeting the two exclusive parts in two non-interlaced arcs, and the overlap strip of width $w$ is a central split. By Lemma~\ref{lem:ratiomix} and Theorem~\ref{thm:rmproved}, the Friedrichs cosine between $P_j$ and $P_{j+1}$ is at most
\[
 \frac{3}{\sqrt{2}}\cdot 2C_3(3P)^{8+5p}\,e^{-w/32}<10^{-3}
\]
once $C_w>32(8+5p)$ and $P\ge P_0$. A function in $\bigcap_{j=1}^3\operatorname{ran}P_j$ is invariant under every KR move inside $\Sigma$ and is therefore constant by Proposition~\ref{prop:cylconn} (band irreducibility). Counting each move at most twice gives $\gamma_{\rm band}\ge\frac14\gamma_{\rm fat}$, and hence $\gap(\mu_s)\ge\gamma_{\rm fat}/16$.
\end{proof}

\subsection{Twisted torus Pfaffian signs and sector weights}\label{sec:torus-signs}
Throughout Sections~\ref{sec:torus-signs} and~\ref{sec:torus-ltqo}, assume $L_1$ is even. (If $L_1$ is odd and $L_2$ is even, apply the lattice automorphism $(x,y)\mapsto(y,x)$, which exchanges $e_1\leftrightarrow e_2$ and sends $e_3\mapsto -e_3$; if both sides are odd, no coverings exist.) Order the vertices of $\T_{L_1,L_2}$ by $(x,y)\mapsto x+L_1y$, index sectors by $s=s_1+2s_2\in\{0,1,2,3\}$ (corresponding to $(0,0),(1,0),(0,1),(1,1)$), and label twists by $\theta=(\theta_1,\theta_2)\in\{0,1\}^2$.

\emph{Spin structures, quadratic refinements, and the Arf invariant.} On $H_1(\T_{L_1,L_2};\Z_2)\cong\Z_2^2$, a quadratic refinement of the mod-$2$ intersection pairing $[a,b]=a_1b_2+a_2b_1$ is a function $q:\Z_2^2\to\Z_2$ satisfying $q(a+b)=q(a)+q(b)+[a,b]\pmod 2$. There are four such functions, corresponding to the four spin structures (twisted Kasteleyn matrices $K_\theta$): three are \emph{even} (Arf invariant $0$, taking value $0$ on three classes and $1$ on one class) and one is \emph{odd} (Arf invariant $1$, taking value $0$ on $(0,0)$ and $1$ on all three nonzero classes; for our orientation on even--even tori, this is $q(s_1,s_2)=s_1+s_2+s_1s_2$ at $\theta=(0,0)$). Shifting $q$ by the four linear functionals $\theta\cdot s$ sweeps out all four spin structures, producing the $4\times 4$ Hadamard sign matrix $(\epsilon_{\theta,s})$ below.

\begin{lemma}[Sign structure of twisted torus Pfaffians]\label{lem:signs}
\begin{enumerate}[label=(\alph*)]
\item \cite{Kas63,GL99,Tes00,CR07} Fix a reference covering $\sigma_0$ of sector $s_0$. For each twist $\theta\in\{0,1\}^2$, there exist a sign $\varsigma_\theta\in\{\pm 1\}$ and a quadratic form $q_\theta:\Z_2^2\to\Z_2$ refining the intersection form such that
\[
 \Pf K_\theta=\varsigma_\theta\sum_{s\in\Z_2^2}(-1)^{q_\theta(s-s_0)}\,Z_s.
\]
The four forms $q_\theta$ are distinct, $q_\theta-q_{\theta'}$ is linear, and exactly one of them has Arf invariant $1$ (is odd). Thus~\eqref{eq:4pf} holds with $\epsilon_{\theta,s}=\varsigma_\theta(-1)^{q_\theta(s-s_0)}$.
\item If $L_1,L_2\ge 4$ are both even, then with $s_0=(0,0)$ the sign matrix is
\[
 (\epsilon_{\theta,s})=\begin{pmatrix}1&-1&-1&-1\\ 1&-1&1&1\\ 1&1&-1&1\\ 1&1&1&-1\end{pmatrix}
 \qquad\bigl(\text{rows }\theta=(0,0),(0,1),(1,0),(1,1)\bigr),
\]
that is, $\epsilon_{\theta,s}=(-1)^{q(s)+\theta\cdot s}$ with $q(s_1,s_2)=s_1+s_2+s_1s_2$. Moreover,
\[
 \Pf K_\theta=-(-1)^{[\theta\neq 0]}\prod_{k\in\mathrm{BZ}_\theta}E(k),
\]
so $\Pf K_{(0,0)}<0<\Pf K_\theta$ for all $\theta\neq(0,0)$. Consequently $Z=\frac12\sum_\theta|\Pf K_\theta|$ and
\[
 Z_s=\frac14\sum_\theta|\Pf K_\theta|-\frac12\,|\Pf K_{(s_2,s_1)}|\qquad\bigl(s=(s_1,s_2)\bigr).
\]
\end{enumerate}
\end{lemma}

\begin{proof}[Proof sketch]
Part~(a) is Kasteleyn's genus-one Pfaffian theorem in the spin-structure formulation of~\cite{CR07} (see also~\cite{GL99,Tes00}): twisting by $\theta\in H^1(\T_{L_1,L_2};\Z_2)$ shifts the quadratic refinement $q$ by the linear functional $\theta\cdot s$, sweeping out the three even and one odd spin structures. For part~(b), a real orthogonal Bloch basis block-diagonalizes $K_\theta$ into $2\times 2$ blocks at self-conjugate momenta ($2k\equiv 0\pmod{2\pi}$) and $4\times 4$ conjugate-pair blocks of Pfaffian $E(k)^2>0$; comparing against the intracell reference matching fixes $\det(O_\theta)=1$, and direct evaluation gives $\kappa(0,0)=-2$ while $\kappa(k)=+2$ at all other self-conjugate momenta, yielding $\Pf K_{(0,0)}<0<\Pf K_\theta$ ($\theta\neq(0,0)$). Evaluating single-row and single-column shifts of horizontal and vertical reference matchings then determines $q(1,0)=q(0,1)=1$, hence $q(1,1)=1$, and inverting the resulting Hadamard matrix yields the formulas for $Z$ and $Z_s$ (full details in Appendix~\ref{app:torus-proofs}).
\end{proof}

Because $(\epsilon_{\theta,s})$ is a Hadamard matrix, $Z_s=\frac14\sum_\theta\epsilon_{\theta,s}\Pf K_\theta$ holds for all even $L_1$ (see the $\T_{6,6}$ example in Appendix~\ref{app:cert}). Combining this with Corollary~\ref{cor:freeenergy} yields the asymptotic sector weights.

\begin{proposition}[Sector weights]\label{prop:weights}
Let $L:=\min(L_1,L_2)$ and $W:=\max(L_1,L_2)$, with $L_1L_2$ even. Then $Z_s/Z=\frac14+O(LW e^{-cL})$ for every sector $s\in\Z_2^2$. Moreover, when both $L_1$ and $L_2$ are even,
\[
 \frac{Z_s}{Z}=\frac12-\frac{|\Pf K_{(s_2,s_1)}|}{\sum_\theta|\Pf K_\theta|}<\frac12.
\]
\end{proposition}

\begin{proof}
For even sides the exact formula and strict inequality follow from Lemma~\ref{lem:signs}(b) and invertibility. Put $\delta=LW e^{-cL}$. For $\delta\ge1$ the estimate $|Z_s/Z-1/4|\le\delta$ is immediate. Otherwise Corollary~\ref{cor:freeenergy} bounds the differences of the four log moduli by $O(\delta)$, so the moduli have ratios $1+O(\delta)$. This gives the estimate for even sides by the exact formula.

If $L_1$ is even and $L_2$ odd, translation by $e_1$ interchanges $(0,s_2)$ and $(1,s_2)$. Both pairs of sectors are nonempty, hence $x_a:=Z_{s_0+a}/Z<1/2$ for every $a$. By Lemma~\ref{lem:signs}(a), the four numbers $|\Pf K_\theta|/Z$ are precisely $1-2x_a$ in some order: the odd quadratic form contributes $|2x_0-1|$. They sum to two and have ratios $1+O(\delta)$, so each is $1/2+O(\delta)$. This gives $x_a=1/4+O(\delta)$. The other orientation follows by reflection.
\end{proof}

\subsection{Fourfold degeneracy and local topological quantum order}\label{sec:torus-ltqo}
\begin{proposition}[Fourfold ground-state degeneracy]\label{prop:deg}
If every topological sector of $\T_{L_1,L_2}$ is nonempty and connected under KR moves (in particular, whenever $L_1L_2$ is even and $\min(L_1,L_2)\ge\max(9,2R_0+1)$), then for every rate field $\boldsymbol r$ satisfying~\eqref{eq:intro-rates}, $\ker H_{\boldsymbol r}$ on $\T_{L_1,L_2}$ is spanned by the four rate-independent sector states
\[
 \psi_s:=Z_s^{-1/2}\sum_{\sigma\in\PM_s}|\sigma\rangle,\qquad s\in\Z_2^2,
\]
and is exactly four-dimensional.
\end{proposition}

\begin{proof}
This follows from Proposition~\ref{prop:rkmarkov}(a), Lemma~\ref{lem:nonempty}, and Proposition~\ref{prop:torusirred}, since every contractible cycle in $\mathcal A_+$ preserves all four sectors $\PM_s$.
\end{proof}

Let $\omega_\infty$ denote the translation-invariant Gibbs measure of the uniform dimer model on $\T$, that is, the Pfaffian point process with kernel $K_\infty^{-1}$ (which is bounded with exponentially decaying matrix elements by Corollary~\ref{cor:twisted}).

\emph{Locality convention.} An operator $O$ on $\mathcal H_{\T_{L_1,L_2}}$ is supported in $\Lambda$ if it is the compression of an operator on the occupations of $E(\Lambda)$, the edges incident to $\Lambda$. Because fixing the exterior prescribes the partial degree at every endpoint in $\Lambda$, and any local filling with those degrees extends identically outside, $O$ acts block-diagonally across realizable degree vectors; setting unrepresented blocks to zero yields a local representative of norm $\|O\|$. Write $\hat O(\sigma)$ for the column sum in the block of the local pattern of $\sigma$. For $L\ge7$ and $r<L/4$ every plane pattern on $E(B_r)$ occurs on the torus, as shown below.

\begin{proposition}[Local topological quantum order]\label{prop:ltqo}
There exist constants $C,\mu>0$ such that for every even-area torus $\T_{L_1,L_2}$ ($L_1,L_2\ge 4$), every operator $O$ supported in a ball of radius $r<\min(L_1,L_2)/4$, and all sectors $s,s'\in\Z_2^2$,
\[
 \langle\psi_{s'},O\psi_s\rangle=0\quad (s\neq s'),\qquad
 \bigl|\langle\psi_s,O\psi_s\rangle-\omega_\infty(\hat O)\bigr|\le C\|O\|\,e^{Cr-\mu\min(L_1,L_2)}.
\]
\end{proposition}

\begin{proof}[Proof sketch]
Because $2\lfloor r\rfloor+2<L$, representatives of both generating cuts avoid every edge incident to $B_r$, so $O$ preserves each sector and off-diagonal elements vanish. Enclosing $B_r$ in $D=B_{\lfloor r\rfloor+1}$ with crossing edges $\Gamma_D$ ($|\Gamma_D|=O(r+1)$) reduces $|\langle\psi_s,O\psi_s\rangle-\omega_\infty(\hat O)|$ to $\|O\|\sum_z|p_s(z)-p_\infty(z)|$, and inclusion--exclusion over $\Gamma_D$ reduces this in turn to edge-inclusion events $E$ via the signed twisted minors $F_\theta(E)$.

To keep the estimate uniform at \emph{arbitrary} aspect ratio ($W=\max(L_1,L_2)\gg L=\min(L_1,L_2)$, where the four moduli $|\Pf K_\theta|$ can diverge by $\exp(O(LWe^{-\lambda L}))$), we pair each twist $\theta$ with $\theta\oplus e_j$ along the \emph{long} axis $j$ ($L_j=W$). Flipping $\theta_j$ cancels all Poisson alias harmonics except odd windings in direction $j$, so paired moduli agree up to $1+O(LWe^{-\lambda W})$ and paired minors agree up to $O((b+1)^2e^{-\lambda W})$. Since each sector $s$ has exactly one negative term among $\epsilon_{\theta,s}\Pf K_\theta$, the opposite-sign pair cancels at rate $e^{-\lambda W}$ while the equal-sign positive pair dominates both numerator and denominator, yielding $|\mu_s(E)-\omega_\infty(E)|\le C(b+1)^2e^{-\lambda L/2}$ uniformly in $W$. Summing the $3^b$ inclusion--exclusion terms and verifying pattern realizability via Lemma~\ref{lem:ribbon} completes the proof (Appendix~\ref{app:torus-proofs}).
\end{proof}

\subsection{Extension to general positive flip rates \texorpdfstring{$\boldsymbol r$}{r} and \texorpdfstring{$\mathcal A_+$}{A+}}\label{sec:torus-rates}
Changing the rates alters the cost of a fluctuation but leaves the four sector states unchanged.

\begin{theorem}[Torus: uniform spectral gap, fourfold degeneracy, and LTQO]\label{thm:main}
There exist absolute constants $P_0\ge 9$ and $c>0$ such that for every rate field $\boldsymbol r$ satisfying~\eqref{eq:intro-rates} and all even-area tori $\T_{L_1,L_2}$ with $L=\min(L_1,L_2)\ge\max(P_0,2R_0+1)$, at arbitrary aspect ratio:
\begin{enumerate}[label=(\alph*)]
\item in each topological sector $s\in\Z_2^2$, $H_{\boldsymbol r}$ has a unique ground state $\psi_s$ and spectral gap $\Delta_s(\boldsymbol r)\ge r_-\,\Delta_s(\mathcal K,1)\ge c\,r_->0$;
\item $\ker H_{\boldsymbol r}=\operatorname{span}\{\psi_s:s\in\Z_2^2\}$ is four-dimensional;
\item there exist absolute constants $C,\mu>0$ such that for every operator $O$ supported in a ball of radius $r<L/4$ and all $s,s'\in\Z_2^2$,
\[
 \bigl|\langle\psi_s,O\psi_{s'}\rangle-\delta_{ss'}\,\omega_\infty(\hat O)\bigr|\le C\|O\|\,e^{Cr-\mu L}.
\]
\end{enumerate}
\end{theorem}

\begin{proof}[Proof of Theorems~\ref{thm:main} and~\ref{thm:fat}]
The cycles in $\mathcal K\cup\mathcal A_+$ have diameter at most $\max(4,R_0)$. Each allowed flip preserves the dimer constraint and fixed boundary words. On the tori in the theorem the cycles are contractible, so every flip also preserves both winding parities. Within each block fiber or torus sector the KR moves already connect all matchings. Reversibility then gives the same uniform vectors and the same torus LTQO estimate as at unit rates.

Lemma~\ref{lem:rate-comparison} gives $H_{\boldsymbol r}\ge r_-H_{\boldsymbol 1}$ in finite volume and $\mathcal E_{\boldsymbol r,\mu}\ge r_-\mathcal E_\mu$ on the core of local functions in infinite volume~\cite[Ch.~I, Thm.~3.9]{Lig85}. Theorem~\ref{thm:bisection} therefore gives the box gap $r_-\gamma_*$, and in the proof of Corollary~\ref{cor:infvol} the same comparison yields the lower bound $r_-\gamma_*$ on the orthogonal complement of the tail functions, which are invariant under all finite moves. This establishes Theorem~\ref{thm:fat}, while combining Theorem~\ref{thm:torus-gap} ($\Delta_s(\boldsymbol r)\ge r_-\gap(\mu_s)\ge r_-\gamma_{\rm fat}/16$) with Propositions~\ref{prop:deg} and~\ref{prop:ltqo} completes Theorem~\ref{thm:main}.
\end{proof}

Detuning the potential from the tunneling amplitude changes the states themselves. The comparison of flip rates then gives way to a question about the stability of the four-dimensional low-energy space.

%% file: sec9_stability.tex
\section{Stability of the weighted RK ground space}\label{sec:stability}

To see why a weak local perturbation cannot split the four winding sectors, fix a local probe and switch on the perturbation in two stages. Turning on the terms near the probe modifies it inside a contractible region, where the four sectors remain indistinguishable; turning on the remaining distant terms then transports the low-energy band by a unitary that commutes with the probe up to an exponentially small tail.

Both stages rely on a uniform spectral gap. To accommodate perturbations that violate the hard-core matching constraint, we embed the model into edge qubits and build comparison boxes that retain the full vertex constraint along their boundaries. Controlling the difference between local and extensive errors also explains the role of geometry: on arbitrarily elongated tori, an exponentially small difference in sector densities can accumulate along the long direction (Section~\ref{sec:stab-counterexample}).

\emph{Notation in Part~\ref{part:stability} and Appendix~\ref{app:stability}.} Write $t_0>0$ for a uniform RK coupling scale, $\Omega_{\mathrm{vac}}$ for the GNS vacuum vector of $\omega$, and $v_w$ for normalized box fiber ground states; $C,c,p>0$ denote constants depending only on fixed model parameters unless subscripted.

\subsection{Edge-qubit embedding, general weights, and star-preserving comparison boxes}\label{sec:stab-setup}

\emph{Edge-qubit embedding and general positive flip rates.} Let $\T_{L_1,L_2}$ be an even-area torus with $N:=L_1L_2$ vertices, $3N$ edges, and shorter side $L:=\min(L_1,L_2)$ satisfying the polynomial volume bound
\begin{equation}\label{eq:poly-vol}
 N\le C_{\rm vol}\,L^k
\end{equation}
for fixed constants $C_{\rm vol},k>0$ (including square and bounded-aspect-ratio tori). Attach to each edge $e$ an occupation qubit $\C^2$ with occupation number $n_e\in\{0,1\}$, and define the vertex degree $N_v:=\sum_{e\ni v}n_e$ and defect projector $D_v:=1-\1_{\{1\}}(N_v)$. For each cycle $\gamma\in\Moves_+(\T_{L_1,L_2})$ (i.e.\ $\gamma\in\mathcal K\cup\mathcal A_+$, assuming $L\ge\max(4,2R_0+1)$ so every cycle is simple and contractible), let $|a_\gamma\rangle,|b_\gamma\rangle$ be the two alternating occupation strings on the edges of $\gamma$, and define the rank-one projector
\begin{equation}\label{eq:embed-H0}
 p_\gamma:=\frac12\bigl(|a_\gamma\rangle-|b_\gamma\rangle\bigr)\bigl(\langle a_\gamma|-\langle b_\gamma|\bigr),\qquad
 \widetilde H_0:=U\sum_v D_v+2t_0\sum_{\gamma\in\mathcal K} p_\gamma,
\end{equation}
acting as the identity on all edges outside $\gamma$, with fixed penalty $U>0$. For an arbitrary rate field $\boldsymbol r=(r_\gamma)_{\gamma\in\mathcal K\cup\mathcal A_+}$ obeying
\begin{equation}\label{eq:rate-bounds}
 r_-:=\inf_{\gamma\in\mathcal K}r_\gamma>0,\qquad
 r_\gamma\ge 0\quad(\gamma\in\mathcal A_+),\qquad
 r_+:=\sup_{\gamma\in\mathcal K\cup\mathcal A_+}r_\gamma<\infty,
\end{equation}
the weighted RK Hamiltonian~\eqref{eq:rkform} and its edge-qubit embedding are
\begin{equation}\label{eq:weighted-rk}
 H_{\boldsymbol r}:=\sum_{\gamma\in\mathcal K\cup\mathcal A_+}r_\gamma\bigl(\Pi_\gamma-F_\gamma\bigr)=2\sum_{\gamma\in\mathcal K\cup\mathcal A_+}r_\gamma p_\gamma,
 \qquad
 \widetilde H_{0,\boldsymbol r}:=U\sum_v D_v+2\sum_{\gamma\in\mathcal K\cup\mathcal A_+}r_\gamma p_\gamma,
\end{equation}
so $\widetilde H_0$ is the uniform-rate special case ($r_\gamma\equiv t_0$ on $\mathcal K$, $\mathcal A_+=\emptyset$). Since both $a_\gamma$ and $b_\gamma$ cover every vertex of $\gamma$ exactly once, $[p_\gamma,N_v]=0$ for every vertex $v$. On the defect-free subspace $\{N_v=1\ \forall v\}$, $\widetilde H_{0,\boldsymbol r}$ coincides with $H_{\boldsymbol r}=-\Lgen_{\boldsymbol r}$ (Proposition~\ref{prop:rkmarkov}), while every sector with at least one defect has energy at least $U$. By Theorem~\ref{thm:torus-gap}, Proposition~\ref{prop:deg}, and Lemma~\ref{lem:rate-comparison} (Theorem~\ref{thm:main}(a,b)), for $L\ge\max(P_0,2R_0+1)$ the kernel of $\widetilde H_{0,\boldsymbol r}$ is spanned by the four rate-independent RK states $\psi_s$ ($s\in\Z_2^2$), and the torus spectral gap obeys
\begin{equation}\label{eq:g0-bound}
 g_0(\boldsymbol r):=\min\bigl(U,\,r_-\gamma_{\rm fat}/16\bigr)>0,
\end{equation}
reducing at uniform rates to $g_0=\min(U,t_0\gamma_{\rm fat}/16)$. Group the three edges $\{v,v+e_i\}$, $i=1,2,3$, at each vertex $v$, independently of the Kasteleyn arrows. Each edge occurs once. This gives an $8$-dimensional on-site Hilbert space and a finite-range spin Hamiltonian with Lieb--Robinson velocity $O(M)$, where $M=\max(U,r_+)$.

\emph{Perturbation norm.} A perturbation $V_\Phi=\sum_X\Phi_X$ consists of self-adjoint operators $\Phi_X$ supported on finite edge subsets $X$, modulo scalars, measured for fixed $a>0$ by the interaction norm
\begin{equation}\label{eq:int-norm}
 J:=\|\Phi\|_a:=\sup_e\sum_{X\ni e}|X|\,e^{a\operatorname{diam}(X)}\|\Phi_X\|,
\end{equation}
where $\operatorname{diam}$ is measured in the line-graph distance (any equivalent lattice metric changes only constants). For families indexed by torus size, $\|\Phi\|_a$ is understood as the supremum over the family. For fixed interaction range,~\eqref{eq:int-norm} reduces to the per-edge interaction strength.

\emph{Star-preserving comparison boxes and local gap.} Fix a center vertex $x$ and a radius $n\le L/10$, so that the coordinate parallelogram $Q_n:=x+[-n,n]^2$ does not wrap around the torus. Working first at uniform rate $t_0$, define the comparison Hamiltonian and its zero-energy projector
\begin{equation}\label{eq:comp-ham}
 h_{x,n}:=U\sum_{v\in Q_n}D_v+2t_0\sum_{\gamma:\,V(\gamma)\subset Q_n}p_\gamma,\qquad
 P_{x,n}:=\1_{\{0\}}(h_{x,n}).
\end{equation}
The box keeps every edge touching $Q_n$, including those that cross its boundary. Thus a boundary vertex still sees its full star, even though only cycles wholly inside the box can flip. At general rates the cycle sum runs over $\mathcal K\cup\mathcal A_+$ with coefficients $2r_\gamma$.

Fix the crossing word $w$. In the defect-free block the remaining degrees of freedom are precisely the matchings of $Q_n\setminus S(w)$. Theorem~\ref{thm:fat}(a) handles large boxes, and Corollary~\ref{cor:localgap} handles the finitely many smaller sizes, so $\gamma_B=\inf_{n\ge1}\gamma(Q_n)>0$. A defect costs at least $U$. With $\gamma_{\rm loc}=\min(U,t_0\gamma_B)$, or $\min(U,r_-\gamma_B)$ at general rates, this gives (Appendix~\ref{app:stab-buffer})
\begin{equation}\label{eq:local-comp-gap}
 h_{x,n}\ge\gamma_{\rm loc}(1-P_{x,n}),\qquad
 \Pi_0\le P_{x,n+1}\le P_{x,n},\qquad
 \sum_x h_{x,n}\le C(n+1)^2\widetilde H_0,
\end{equation}
where $\Pi_0:=\1_{\{0\}}(\widetilde H_{0,\boldsymbol r})$ is the four-dimensional RK ground-state projector.

\begin{theorem}[Open-ball stability on polynomial-volume tori]\label{thm:stability}
Fix $U,a,C_{\rm vol},k>0$, $\mathcal K\cup\mathcal A_+$, and any rate field $\boldsymbol r$ satisfying~\eqref{eq:intro-rates}. There exist a stability radius $J_*>0$, a threshold $P_1\ge\max(P_0,2R_0+1)$, and constants $C,c',\kappa>0$ such that on every even-area torus $\T_{L_1,L_2}$ with $L\ge P_1$ and $N\le C_{\rm vol}L^k$, every self-adjoint interaction $\Phi$ with $\|\Phi\|_a<J_*$ and all $s\in[0,1]$ give $H(s):=\widetilde H_{0,\boldsymbol r}+sV_\Phi$ with:
\begin{enumerate}[label=(\alph*)]
\item $E_5(s)-E_4(s)\ge g_0(\boldsymbol r)/2$;
\item $E_4(s)-E_1(s)\le Ce^{-c'L}$;
\item lowest-four spectral projection $P(s)$ (with $P(0)=\Pi_0$) connected to $\Pi_0$ by quasi-adiabatic spectral flow~\cite{BMNS12} and obeying $\inf_{z\in\C}\|P(s)AP(s)-zP(s)\|\le C\|A\|e^{-c'L}$ for every $A$ supported in a ball of radius $\kappa L$.
\end{enumerate}
The explicit dependence of $J_*$ on the rate contrast is recorded in Proposition~\ref{prop:weighted-rk}. For constraint-preserving perturbations, including independent detuning of $(v_\gamma,t_\gamma)$ around $r_\gamma$, parts (a)--(c) hold inside the physical dimer subspace, and any two admissible positive-rate stability balls are joined by a uniformly gapped smooth local path.
\end{theorem}

\subsection{Thick-buffer local indistinguishability}\label{sec:stab-buffer}

The probe in the stability argument grows as we improve the accuracy of the spectral flow. A bound for a fixed probe would therefore be insufficient. In a box of radius $n$ the boundary influence decays exponentially with the distance to the probe, while specifying the crossing dimers around a probe of radius $r$ costs $e^{O(r)}$. This perimeter cost allows $r$ to grow as a small fixed fraction of $n$ (cf.~\cite{BHM10,BH11,MZ13,NSY22,DKLOR25}).

\begin{lemma}[Thick-buffer local indistinguishability]\label{lem:thick-buffer}
There exist constants $\eta,c,C>0$ such that for every $n\le L/10$, every center $x$, and every operator $A$ on the full edge-qubit space supported within radius $\eta n$ of $x$, there is a scalar $m(A)$ (depending only on $A$ and the infinite-plane Gibbs measure) satisfying
\begin{equation}\label{eq:thick-buffer}
 \bigl\|P_{x,n}AP_{x,n}-m(A)P_{x,n}\bigr\|\le C\|A\|\,e^{-cn}.
\end{equation}
In particular, applying~\eqref{eq:thick-buffer} to $A^*A$ and using $\Pi_0\le P_{x,n}$ gives
\begin{equation}\label{eq:thick-buffer-cor}
 \|AP_{x,n}\|\le \|A\Pi_0\|+C\|A\|\,e^{-cn/2}.
\end{equation}
\end{lemma}

\begin{proof}[Proof sketch]
Enclose $\operatorname{supp}(A)$ in an inner box $D$ with $O(r+1)$ boundary-crossing edges ($r\le\eta n$). Because $A$ is supported strictly inside $Q_n$, it preserves the outer crossing word $w$ of $Q_n$, so $P_{x,n}AP_{x,n}$ is block-diagonal across boundary fibers $w$. Within fiber $w$, $v_w$ is the uniform superposition over $\PM(Q_n\setminus S(w))$; conditioning on the inner crossing word $z$ of $D$ gives $\langle v_w, A v_w\rangle=\sum_z p_w(z)\,a_z$, where $a_z$ depends only on $(A,z)$ with $|a_z|\le\|A\|$, and $p_w(z)$ is the marginal probability of $z$ in $\PM(Q_n\setminus S(w))$.

Comparing $M:=K_{Q_n\setminus S(w)}^{-1}$ against the full-plane inverse $G_\infty:=K_\infty^{-1}$ via the resolvent identity $M-TG_\infty T^*=MTK_\infty(1-\pi)G_\infty T^*$ isolates the difference on $\partial Q_n$, at distance $\ge n-C_1(r+1)$ from the endpoints $I$ of $\partial D$. Combining the polynomial collar bound $\|M\|\le C(n+1)^p$ (Theorem~\ref{thm:collar-polyinv}) with the exponential decay of $G_\infty$ (Corollary~\ref{cor:twisted}) bounds $\|M_{I,I}-(G_\infty)_{I,I}\|\le C(n+1)^b e^{-\lambda(n-C_1(r+1))}$. Converting inverse entries to marginal probabilities by Kenyon's Pfaffian formula (Proposition~\ref{prop:kast}) and inclusion--exclusion over the $2^{O(r+1)}$ words $z$ multiplies the error by $e^{C_2(r+1)}$. Picking $\eta>0$ so that $C_2\eta<\lambda/2$ gives $\sum_z|p_w(z)-p_\infty(z)|\le Ce^{-cn}$ uniformly in $w$ (Appendix~\ref{app:stab-buffer}).
\end{proof}

\subsection{Open-ball gap, relative form bootstrap, and Gaussian local transport}\label{sec:stab-gap}

At uniform rate $t_0$ we need two different accuracies. A summable error in the local terms suffices to keep the gap open (Proposition~\ref{prop:open-ball-gap}). Resolving the splitting within the band requires an error exponentially small in $L$ (Proposition~\ref{prop:exp-bandwidth}). Proposition~\ref{prop:weighted-rk} tracks the cost of unequal rates.

\begin{proposition}[Uniform gap on an open ball]\label{prop:open-ball-gap}
Under~\eqref{eq:poly-vol}, there exist constants $J_*>0$ and $P_1\ge P_0$ (depending only on $t_0,U,a,C_{\rm vol},k$) and a superpolynomially decaying function $F_3$ such that for all $L\ge P_1$, all perturbations $\Phi$ with $\|\Phi\|_a<J_*$, and all $0\le s\le 1$, the Hamiltonian $H(s):=\widetilde H_0+sV_\Phi$ satisfies
\[
 E_5(s)-E_4(s)\ge\frac{g_0}{2},\qquad
 E_4(s)-E_1(s)\le C\,N\,F_3(\lfloor L/10\rfloor),
\]
where eigenvalues are counted with multiplicity. Moreover, the same constants apply when any subset of terms $\Phi_X$ is scaled independently by factors in $[0,1]$.
\end{proposition}

\begin{proof}[Proof sketch]
Normalize $\Psi:=\Phi/J$ and let $[0,\lambda_{\max}]\subset[0,J]$ be the maximal initial interval on which $E_5(\lambda)-E_4(\lambda)\ge g_0/2$ and $E_4(\lambda)-E_1(\lambda)\le g_0/4$. On $[0,\lambda_{\max}]$, the quasi-local spectral flow $\alpha_\lambda$ of~\cite[Section~4]{NSY22} maps $\alpha_\lambda(H(\lambda))=\widetilde H_0+\sum_x X_x$, where $[X_x,\Pi_0]=0$, $\|X_x\|\le C\lambda$, and the local approximations $X_x^{[m]}$ supported in $B_m(x)$ converge superpolynomially in $m$. Subtracting $c_x:=\frac14\operatorname{Tr}(\Pi_0 X_x)$, torus LTQO bounds $\|(X_x-c_x)\Pi_0\|\le C\lambda F_1(L)$. On $(1-\Pi_0)\mathcal H$, we telescope $Y_{x,n}:=(1-P_{x,n})(X_x^{[\lfloor\eta' n\rfloor]}-c_x)(1-P_{x,n})$ across $1\le n\le n_*:=\lfloor L/10\rfloor$. Applying~\eqref{eq:thick-buffer-cor} to each increment $\Delta X_{x,n}$ of radius $\eta' n<\eta n$ splits $\sum_x(X_x-c_x)=W+R$, with $W\Pi_0=0$ and $\|R\|=O(\lambda NF_3(n_*))$. Sandwiched by $1-P_{x,n}\le\gamma_{\rm loc}^{-1}h_{x,n}$ and summed via $\sum_x h_{x,n}\le C(n+1)^2\widetilde H_0$, this produces the volume-independent relative form bound $-b\lambda\widetilde H_0\le W\le b\lambda\widetilde H_0$. For $bJ_*<1/8$ and $L\ge P_1$, min--max improves both bounds to $E_5(\lambda)-E_4(\lambda)>3g_0/4$ and $E_4(\lambda)-E_1(\lambda)<g_0/8$ throughout $[0,\lambda_{\max}]$, so eigenvalue continuity forces $\lambda_{\max}=J$ (Appendix~\ref{app:stab-gap}).
\end{proof}

Proposition~\ref{prop:open-ball-gap} separates the four states from the rest of the spectrum. To resolve the much smaller energy differences among them, we replace the exact spectral filter by Gaussian-filtered local transport~\cite{DRS15,BDFW25}. This improves the superpolynomial bandwidth estimate to $Ce^{-cL}$.

\begin{lemma}[Local approximate transport]\label{lem:gaussian-transport}
Let $H(u)$ ($0\le u\le 1$) be a smooth path of spin Hamiltonians on $\T_{L_1,L_2}$ with uniform exponential Lieb--Robinson parameters. Let $P(u)$ be a continuously chosen spectral projection of rank $p=4$ whose band is separated from the rest of the spectrum by at least $g>0$ for all $u$. Fix $C,\kappa_1>0$. There exist $c>0$ and a polynomial $\operatorname{poly}(N,L)$ (depending only on $g,C,\kappa_1$ and the Lieb--Robinson parameters) such that for any subset $S$ with $\dot H(u)=\sum_{X\subset S}B_X(u)$ and $\sum_X|X|\,\|B_X(u)\|\le CN$, and any $\ell\ge\kappa_1 L$, there is a unitary $T$ supported in the $\ell$-neighbourhood $S(\ell)$ of $S$ satisfying
\begin{equation}\label{eq:gauss-transport}
 \|P(1)-TP(0)T^*\|\le\operatorname{poly}(N,L)\,e^{-cL}.
\end{equation}
\end{lemma}

\begin{proposition}[Exponential ground-state splitting]\label{prop:exp-bandwidth}
Under the hypotheses of Proposition~\ref{prop:open-ball-gap}, there exist constants $C,c>0$ such that for all $L\ge P_1$, $\|\Phi\|_a<J_*$, and $0\le s\le 1$,
\[
 E_4(s)-E_1(s)\le C\,e^{-cL}.
\]
\end{proposition}

\begin{proof}[Proof sketch]
Use the odd kernel $w_q(t)=\frac12\operatorname{sgn}(t)\operatorname{erfc}(|t|/(2\sqrt q))$ with $q=L$ in fixed energy units. Its inverse-Liouvillian error across the gap is at most $g^{-1}e^{-qg^2}$, and the time tail beyond the Lieb--Robinson cutoff at distance $\ell\asymp L$ is exponentially small in $L$.

Discarding terms of diameter $>d:=\lfloor\kappa L\rfloor$ costs $O(NJe^{-ad})$. For $A$ supported in $B_d(x)$, switching on terms anchored within $3d$ of $x$ gives a transport unitary $T_{\rm near}$ in $B_{5d}(x)$. The remaining terms admit transport outside $B_d(x)$. Pulling $A$ back through both steps therefore leaves $T_{\rm near}^*AT_{\rm near}$ up to error $\operatorname{poly}(N,L)e^{-cL}\|A\|$. Its compression to $\Pi_0$ is exponentially close to a scalar by Proposition~\ref{prop:ltqo}. Summing over local terms gives the bandwidth bound (Appendix~\ref{app:stab-gap}).
\end{proof}

\emph{Physical dimer perturbations vs.\ general spin perturbations.} Propositions~\ref{prop:open-ball-gap} and~\ref{prop:exp-bandwidth}, combined with the quasi-adiabatic spectral flow of Bachmann, Michalakis, Nachtergaele, and Sims~\cite{BMNS12}, establish Theorem~\ref{thm:stability} at uniform rates, and Proposition~\ref{prop:weighted-rk} extends it to general rates $\boldsymbol r$. Any operator defined on the physical dimer subspace as the compression of a local edge operator $B_X$ admits a constraint-preserving extension on the same support $X$ with identical operator norm (obtained by keeping blocks diagonal in the partial vertex degrees inside $X$ that extend to the exterior; Appendix~\ref{app:stab-buffer}). Along any constraint-preserving path, the four-dimensional low-energy band stays inside the physical dimer subspace; in particular, detuning $(v_\gamma,t_\gamma)$ independently across $L,T,B$ on either side of $v_\gamma=t_\gamma=r_\gamma$ has interaction norm $O(\max_\gamma(|v_\gamma-r_\gamma|+|t_\gamma-r_\gamma|))$. Perturbations that break the dimer constraint instead dress the four-state band inside $(\C^2)^{\otimes E}$, and thermodynamically consistent interaction families induce an infinite-volume quasi-local BMNS automorphism.

\subsection{General positive flip rates and the singular lozenge boundary}\label{sec:stab-weights}

For any positive bounded rate field $\boldsymbol r=(r_\gamma)_{\gamma\in\mathcal K\cup\mathcal A_+}$ satisfying~\eqref{eq:rate-bounds}, every cycle in $\mathcal K\cup\mathcal A_+$ is contractible and preserves vertex degrees, so the uniform RK ground states $\psi_s$, finite-box fibers, LTQO, and infinite-plane state $\omega$ are rate-independent, while all KR spectral-gap lower bounds scale linearly with $r_-$ via Lemma~\ref{lem:rate-comparison}. Rescaling energies by $m:=\min(U,r_-)$ and tracking the rate contrast $B:=M/m$ ($M:=\max(U,r_+)$) through the Lieb--Robinson velocity and relative form bootstrap (Proposition~\ref{prop:weighted-rk} in Appendix~\ref{app:stab-weights}) yields an explicit stability radius
\[
 \|\Phi\|_a < J_*(\boldsymbol r):=c_*\,m\,B^{-(2q+11)},\qquad q:=\max\bigl(6,\,\lceil k\rceil+4\bigr),
\]
together with convex path connectivity between the stability balls of any two admissible positive-rate fields (for constraint-preserving perturbations, choosing the auxiliary penalty $U=r_-$ gives $m=r_-$ and $B=r_+/r_-$).

\begin{remark}[The pure-lozenge limit $r_6,r_8\downarrow 0$]\label{rem:singular-ms}
As $r_6,r_8\downarrow 0$ at fixed $r_4>0$ ($\mathcal A_+=\emptyset$), the minimum rate $r_-$ vanishes and $B\to\infty$. On tori with $4\mid L_1,L_2$, the descending staggered zero modes of $H^{(4)}$ force $0\le E_5(H_{\boldsymbol r})\le CN(r_6+r_8)$ (Appendix~\ref{app:stab-weights}), so any uniform fifth-eigenvalue stability ball around $H_{\boldsymbol r}$ shrinks to zero with $r_6+r_8$. Reaching $H^{(4)}$ and its $V<t$ liquid phase therefore requires isolating the liquid branches directly, which is developed in Part~\ref{part:ms}.
\end{remark}

\subsection{Off-RK instability on elongated tori}\label{sec:stab-counterexample}

The unperturbed gap is independent of the long period $W$ (Theorem~\ref{thm:main}). A perturbation, however, can detect a small difference in sector densities at each of $W$ translates of a short cut. Polynomial volume growth lets the exponential decay in $L$ absorb this factor in Theorem~\ref{thm:stability}. Holding $L$ fixed and sending $W$ to infinity exposes the difference.

\begin{proposition}[Arbitrary-aspect-ratio obstructions]\label{prop:aspect-counterexample}
\begin{enumerate}[label=(\alph*)]
\item \emph{Exponentially local perturbation.} For $b$ sufficiently large in terms of~\eqref{eq:int-norm} and every $\varepsilon>0$, set $V=\varepsilon e^{-bL}\sum_{j=1}^W Z_j$ on even-side tori $\T_{W,L}$, where $Z_j:=\prod_{e\pitchfork\{x=j+1/2\}}\allowbreak(-1)^{n_e}$. The interaction norm tends to zero uniformly in $W\ge L$. Along the sequence $W\sim(g_0/10)\varepsilon^{-1}e^{bL}$ the four lowest states remain isolated for all sufficiently large $L$, yet $E_4-E_1\to g_0/5>0$.
\item \emph{Strictly finite-range field.} Consider the translation-invariant, single-edge, constraint-preserving perturbation $V=\sum_{e\parallel e_2}n_e$ on even-side tori $\T_{W,L}$. There do not exist constants $P_2,\lambda_*,g,C,c>0$ such that for all even $L\ge P_2$, all even $W\ge L$, and all $\lambda\in[0,\lambda_*]$, the Hamiltonian $\widetilde H_0+\lambda V$ has both $E_5(\lambda)-E_4(\lambda)\ge g$ and $E_4(\lambda)-E_1(\lambda)\le Ce^{-cL}$.
\end{enumerate}
\end{proposition}

%% file: sec10_toporder.tex
\section{\texorpdfstring{$\Z_2$}{Z2} topological order, anyons, and cone completeness}\label{sec:toporder}

Kitaev's toric code~\cite{Kit03} and the double-semion code~\cite{DOVM19} both exhibit fourfold degeneracy on a torus; they separate once we inspect which logical operations can be implemented inside narrow bands winding around the three homology directions.

On the infinite plane, constructing a vison and a monomer produces four invertible sectors, while ruling out any further charge requires isolating an arbitrary cone-localized excitation inside a finite core. We surround that core by a square annulus and prove a spectral gap uniform in its outer radius, so the exterior can be sent to infinity with the core fixed.

\begin{theorem}[$\Z_2$ topological order and completeness on the infinite plane]\label{thm:toporder}
Let $\mathcal A$ be the quasi-local $C^*$-algebra of edge qubits on $\T$, and let $\boldsymbol r$ satisfy~\eqref{eq:intro-rates}.
\begin{enumerate}[label=(\alph*)]
\item There is a unique frustration-free state $\omega$ for $\widetilde H_{0,\boldsymbol r}$ on $\mathcal A$; it is rate-independent, translation-invariant, and pure, and coincides with every weak-$*$ limit of $\psi_s$. Half-infinite dual vison strings generate a nontrivial cone-localized invertible bosonic sector $m$ ($m^2=1$, $q(m)=+1$; Propositions~\ref{prop:pure-rk} and~\ref{prop:vison}).
\item Neither $\widetilde H_{0,\boldsymbol r}$ nor any Hamiltonian in the stability ball of Theorem~\ref{thm:stability} can be connected by a uniformly gapped smooth local Hamiltonian path (even after adding product ancillas and fixed-scale coarse-graining) to the double-semion code~\cite{DOVM19} (Theorem~\ref{thm:no-ds}).
\item Punctured Kasteleyn operators construct a pure single-monomer state $\omega_x$ and a real cone-localized circuit automorphism realizing an invertible sector $e:=[\pi_{\omega_x}]$ with $e^2=1$, double braiding $-1$ with $m$, and $q(e)\in\{+1,-1\}$, so $\{1,e,m,em\}$ generates a unitary braided fusion subcategory equivalent to $\operatorname{Rep}D(\Z_2)$ (Theorem~\ref{thm:monomer-subcat}).
\item Every irreducible representation $\sigma$ of $\mathcal A$ satisfying the strict cone criterion $\sigma|_{\mathcal A(\Lambda^c)}\simeq\pi_\omega|_{\mathcal A(\Lambda^c)}$ for all open cones $\Lambda\subset\T$ is unitarily equivalent to a unique element of $\{1,e,m,em\}$, whose finite direct sums form $\operatorname{Rep}D(\Z_2)$ (Theorem~\ref{thm:completeness}).
\item For a thermodynamically consistent path in the stability ball of Theorem~\ref{thm:stability}, the infinite-volume spectral-flow automorphism $\alpha$~\cite{BMNS12} transports $\operatorname{Rep}D(\Z_2)$ onto the conjugated net $X\mapsto\alpha^{-1}(\mathcal A(X))$ and preserves four-sector cone completeness on the geometric net relative to $\omega\circ\alpha$ (Proposition~\ref{prop:flow-transfer} and Theorem~\ref{thm:completeness}).
\end{enumerate}
\end{theorem}

\subsection{Pure infinite-plane state, bosonic vison, and exclusion of double semion}\label{sec:stab-vison}

Let $\mathcal A$ be the quasi-local $C^*$-algebra of edge qubits on the infinite triangular lattice $\T$, with local subalgebras $\mathcal A(X)$ for finite edge sets $X$ and $\mathcal A(S)$ the norm closure of $\bigcup_{X\subset S}\mathcal A(X)$ for infinite regions $S$. A state $\varphi$ on $\mathcal A$ is \emph{frustration-free} for $\widetilde H_{0,\boldsymbol r}$ if $\varphi(D_v)=\varphi(p_\gamma)=0$ for every vertex $v$ and every $\gamma\in\mathcal K\cup\mathcal A_+$ (equivalently, every $\gamma\in\mathcal K$, by Proposition~\ref{prop:weighted-rk}(a)).

\begin{proposition}[Unique pure infinite-plane RK state]\label{prop:pure-rk}
There is a unique frustration-free state $\omega$ for $\widetilde H_{0,\boldsymbol r}$ on $\mathcal A$. It is rate-independent, translation-invariant, and pure, and coincides with every weak-$*$ limit of the torus ground states $\psi_s$.
\end{proposition}

The proof (Appendix~\ref{app:stab-vison}) follows directly from Lemma~\ref{lem:thick-buffer} by letting $n\to\infty$ on any fixed local observable. Let $(\pi_\omega,\mathcal H_\omega,\Omega_{\mathrm{vac}})$ be the GNS representation of $\omega$.

\emph{Closed vison string identity and bosonic vison sector $m$.} Write $Z_e:=(-1)^{n_e}$, and for a path $\gamma$ on the dual honeycomb lattice define $M_\gamma:=\prod_{e\pitchfork\gamma}Z_e$. Whenever $\partial R$ is a contractible dual loop enclosing a finite primal vertex set $R$, every edge with both endpoints in $R$ appears twice in the product of vertex stars $\prod_{v\in R}(-1)^{N_v}$ and cancels, leaving only the boundary edges crossed by $\partial R$ and giving the exact operator identity
\begin{equation}\label{eq:closed-vison}
 M_{\partial R}=\prod_{v\in R}(-1)^{N_v}
\end{equation}
on the full edge-qubit space. On perfect matchings ($N_v=1$), $M_{\partial R}=(-1)^{|R|}$; in the presence of a fixed set $D$ of monomers ($N_v=0$ on $D$, $N_v=1$ elsewhere), $M_{\partial R}$ acquires the exact relative factor $(-1)^{|D\cap R|}$. Note that a vison sits at a dual vertex (a primal triangular face), whereas the minimal dual loop enclosing a single primal vertex is a hexagon of six dual edges (hence $\pi$ flux per primal vertex, not per triangle). For an open dual string $\gamma$, $M_\gamma$ commutes with every $D_v$ and every cycle projector $p_\delta$ whose cycle $\delta$ does not enclose a single endpoint of $\gamma$, so $M_\gamma\psi_s$ has bounded energy $O(r_+)$ localized at the two endpoints. Similarly, for two pinned monomers at $x,y$ whose removal leaves a matchable graph, the uniform superposition over $\PM(\T_{L_1,L_2}\setminus\{x,y\})$ has energy $2U$ in $\widetilde H_{0,\boldsymbol r}$.

\begin{proposition}[Nontrivial transportable bosonic vison $m$]\label{prop:vison}
For any dual vertex $a$ and non-backtracking dual ray $\gamma_a$ inside an open cone $\Lambda$,
\begin{equation}\label{eq:vison-aut}
 \rho_a(A):=\lim_{n\to\infty}\operatorname{Ad}(M_{\gamma_a[0,n]})(A)
\end{equation}
defines an order-two automorphism of $\mathcal A$ strictly localized in $\Lambda$ (acting as the identity on $\mathcal A(\Lambda^c)$). Different rays and basepoints yield unitarily equivalent representations $\pi_\omega\circ\rho_a\simeq\pi_\omega\circ\rho_b$ via self-adjoint unitary transport operators $U_{ab}=\operatorname{s-lim}\pm\pi_\omega(M_{\eta_n})$. The resulting superselection sector $m:=[\pi_\omega\circ\rho_a]$ is nontrivial ($m\not\simeq\pi_\omega$), invertible ($m^2=1$), and bosonic (DHR self-exchange statistic $q(m)=+1$).
\end{proposition}

\begin{proof}[Proof sketch]
Joining finite prefixes of $\gamma_a$ and $\gamma_b$ at infinity and normalizing by a fixed short path $\sigma_{ab}$ using~\eqref{eq:closed-vison} gives strong convergence of $U_n=\pm\pi_\omega(M_{\eta_n})$ on the dense domain $\pi_\omega(\mathcal A_{\rm loc})\Omega_{\mathrm{vac}}$ to a unitary intertwiner $U_{ab}$. Since all $M_{\eta_n}$ are diagonal in the $Z$-basis, $\rho_a(M_{\eta_n})=M_{\eta_n}$, giving $U_{ab}^*\bar\rho_a(U_{ab})=+1$ on disjoint cones and hence $q(m)=+1$. Nontriviality follows from projective translation symmetry: the lifted translations $S_i^m:=U_{a,a+e_i}S_i$ have commutator equal to the product of the four infinite-ray transport unitaries around an elementary plaquette. This product commutes with every local observable (the rays cancel in pairs) and is therefore scalar by irreducibility of $\pi_\omega$; evaluating it on $\Omega_{\mathrm{vac}}$ reduces it to the four short paths enclosing one primal vertex, which yields $-1$ by~\eqref{eq:closed-vison}. Thus $S_1^m S_2^m=-S_2^m S_1^m$, ruling out equivalence to the commuting translations of $\pi_\omega$ (Appendix~\ref{app:stab-vison}).
\end{proof}

\emph{Exclusion of double semion.} Fourfold torus degeneracy and LTQO do not distinguish $\Z_2$ toric-code order from double-semion (DS) order, since both have $\mathcal D=2$~\cite{QGY15,Has16,SGR20,BKM23}. Physically, the triangular dimer model is the $N_v=1$ limit of an odd Ising gauge theory~\cite{MSF02} with positive loop amplitudes (compare~\cite{WCS17}). Theorem~\ref{thm:tr} lifts this positivity into a finite-torus obstruction against any gapped path to the double-semion lattice code of~\cite{DOVM19} (and hence to any Hamiltonian in its gapped phase). On $\T_{L,L}$ ($L$ even), label the four real positive basis states $|\psi_s\rangle$ by homology classes $s\in H_1(\T_{L,L};\mathbb F_2)$ with mod-$2$ intersection pairing $[u,s]$, and identify $e_1,e_2,e_3$ with the three nonzero classes $u\in\mathbb F_2^2\setminus\{0\}$. Each band of height $\lfloor\sqrt{L}\rfloor$ along $u$ realizes the maximal commuting logical algebra
\begin{equation}\label{eq:three-band-alg}
 X_u|\psi_s\rangle=|\psi_{s+u}\rangle,\qquad
 Z_u|\psi_s\rangle=(-1)^{[u,s]}|\psi_s\rangle,\qquad
 p_{u,\alpha,\beta}:=\tfrac14(I+\alpha Z_u)(I+\beta X_u)\ \ (\alpha,\beta=\pm 1)
\end{equation}
up to a vanishing code-space error. A dual cut realizes $Z_u$ exactly, while a real seam-swapping unitary realizes $X_u$ with error $O(Le^{-\lfloor\sqrt L\rfloor/17})$. The same complex conjugation fixes all twelve logical projectors $p_{u,\alpha,\beta}$. No antiunitary fixes all twelve projectors of the three DS ribbon algebras ($XX,ZZ,YY$ on two logical qubits). Quasi-adiabatic spectral flow preserves this distinction (Appendix~\ref{app:stab-vison}).

Here a uniformly gapped smooth local path is a family on a common parameter interval $[0,1]$ with a positive, size-independent gap above the lowest four states. The interactions and their parameter derivatives have uniformly bounded exponential interaction norms for some fixed decay rate. These bounds give a common locality estimate for spectral flow, including after fixed-scale coarse-graining.

\begin{theorem}[Exclusion of uniformly gapped paths to the double-semion phase]\label{thm:no-ds}
Even after adjoining finite-dimensional product ancillas and fixed-scale coarse-graining, there is no uniformly gapped, smooth local Hamiltonian path connecting either $\widetilde H_{0,\boldsymbol r}$ or any Hamiltonian in the stability ball of Theorem~\ref{thm:stability} to the double-semion code~\cite{DOVM19}.
\end{theorem}

\subsection{Punctured Kasteleyn operators and the cone-localized monomer sector}\label{sec:stab-monomer}

Whereas a vison string merely flips signs, a primal string $\prod_{e\in\lambda}X_e$ toggles edge occupations: at every internal vertex of a simple path it flips two incident edges, creating a degree-$3$ defect whenever neither edge carried a dimer, while dropping the degree to zero only at an endpoint. An alternating path avoids interior defects, yet which paths alternate depends on the covering.

To build a covering-independent monomer creation operator inside a cone $\Lambda$, we instead create monomer pairs in disjoint boxes $B_{2k}$ and annihilate neighboring partners in a second layer of disjoint boxes $B_{2k+1}$, leaving a single monomer at $x_0$ as the far partner recedes to infinity (Figure~\ref{fig:staircase-circuit}). Choosing step lengths $\ell_k\asymp\varepsilon\dist(x_k,\text{apex})$ that grow geometrically gives each gate enough buffer for a local unitary switch with summable error.

\begin{figure}[htbp]
\centering
\resizebox{0.96\textwidth}{!}{%
\begin{tikzpicture}[scale=0.80, >=Stealth, every node/.style={font=\footnotesize}]
  \fill[blue!3] (-1.2,1.5) -- (11.2,4.95) -- (11.2,-1.95) -- cycle;
  \draw[blue!55!black, thick] (-1.2,1.5) -- (11.2,4.95);
  \draw[blue!55!black, thick] (-1.2,1.5) -- (11.2,-1.95);
  \node[blue!55!black] at (0.05,2.30) {$\Lambda$};
  \fill[blue!55!black] (-1.2,1.5) circle (1.8pt) node[left=2pt, font=\scriptsize] {apex};

  \fill[blue!14, opacity=0.75] (1.65,1.08) rectangle (3.20,2.04);
  \draw[blue!65!black, thick] (1.65,1.08) rectangle (3.20,2.04);
  \node[blue!65!black, font=\scriptsize] at (2.42,2.28) {$B_0$};

  \fill[blue!14, opacity=0.75] (4.45,0.82) rectangle (6.95,2.22);
  \draw[blue!65!black, thick] (4.45,0.82) rectangle (6.95,2.22);
  \node[blue!65!black, font=\scriptsize] at (5.70,2.50) {$B_2$};

  \fill[orange!18, opacity=0.65] (2.65,0.92) rectangle (5.05,2.08);
  \draw[orange!75!black, thick, dashed] (2.65,0.92) rectangle (5.05,2.08);
  \node[orange!75!black, font=\scriptsize] at (3.85,0.62) {$B_1$};

  \fill[orange!18, opacity=0.65] (6.25,0.48) rectangle (9.85,2.56);
  \draw[orange!75!black, thick, dashed] (6.25,0.48) rectangle (9.85,2.56);
  \node[orange!75!black, font=\scriptsize] at (8.05,0.14) {$B_3$};

  \draw[black!55, thin] (1.96,1.46) -- (2.92,1.58) -- (4.76,1.40) -- (6.60,1.66) -- (9.35,1.38) -- (10.75,1.55);
  \foreach \x/\y/\pos/\lbl in {2.92/1.58/below/$x_1$, 4.76/1.40/above/$x_2$, 6.60/1.66/below/$x_3$, 9.35/1.38/above/$x_4$}{
    \fill[white] (\x,\y) circle (3.0pt);
    \draw[black!75, thick] (\x,\y) circle (3.0pt);
    \node[font=\scriptsize, \pos=3pt] at (\x,\y) {\lbl};
  }
  \fill[red!75!black] (1.96,1.46) circle (3.4pt);
  \node[font=\scriptsize, red!75!black, above=3pt] at (1.96,1.46) {$x_0$};
  \node[font=\footnotesize] at (10.55,1.88) {$\cdots$};

  \node[anchor=north, align=center, font=\scriptsize] at (5.0,-2.08)
    {\textbf{Layer 1} (solid blue, disjoint $B_{2k}$): create monomer pairs $(x_{2k},x_{2k+1})$.\\
     \textbf{Layer 2} (dashed orange, disjoint $B_{2k+1}$): annihilate intermediate pairs $(x_{2k+1},x_{2k+2})$, leaving $x_0$.};
\end{tikzpicture}%
}
\caption{Two-layer staircase cone circuit $\rho_\Lambda$: geometrically growing buffer boxes keep the per-gate switching error $O(e^{-c\ell_k})$ summable while acting as the identity on $\mathcal A(\Lambda^c)$.}
\label{fig:staircase-circuit}
\end{figure}

To make the gate errors $O(e^{-c\ell_k})$ summable, we need uniform control of punctured dimer partition functions and inverse Kasteleyn kernels on boxes of growing size. We obtain this in three steps: punctured infinite-plane invertibility (Lemma~\ref{lem:punctured-inv}), a punctured polynomial collar bound (Lemma~\ref{lem:punctured-collar}), and uniform local monomer-pair switching (Lemma~\ref{lem:monomer-prep}).

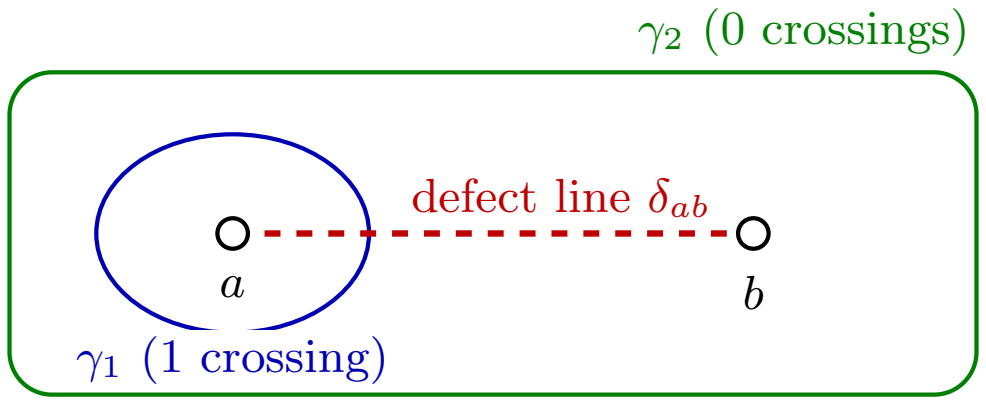
\begin{figure}[htbp]
\centering
\begin{tikzpicture}[scale=0.82, every node/.style={font=\footnotesize}]
  \draw[green!50!black, thick, rounded corners=8pt] (0.6,0.4) rectangle (8.4,3.0);
  \node[green!50!black, anchor=south east, fill=white, inner sep=1pt] at (8.4,3.08) {$\gamma_2$ ($0$ crossings)};
  \draw[blue!70!black, thick] (2.4,1.7) ellipse (1.1 and 0.8);
  \node[blue!70!black, fill=white, inner sep=1pt] at (2.4,0.68) {$\gamma_1$ ($1$ crossing)};
  \draw[red!75!black, very thick, dashed] (2.4,1.7) -- (6.6,1.7);
  \node[red!75!black, above, fill=white, inner sep=1pt] at (5.05,1.78) {defect line $\delta_{ab}$};
  \fill[white] (2.4,1.7) circle (3.5pt);
  \draw[thick] (2.4,1.7) circle (3.5pt) node[below=4pt] {$a$};
  \fill[white] (6.6,1.7) circle (3.5pt);
  \draw[thick] (6.6,1.7) circle (3.5pt) node[below=4pt] {$b$};
\end{tikzpicture}
\caption{Punctured Kasteleyn orientation on $Q\setminus\{a,b\}$: negating primal edges crossed by the dual defect line $\delta_{ab}$ restores Kasteleyn parity for every cycle $\gamma_1$ enclosing one hole (odd crossings) while leaving cycles $\gamma_2$ enclosing both holes unchanged (even crossings).}
\label{fig:punctured-defect}
\end{figure}

\emph{Punctured Kasteleyn orientation and defect (branch-cut) lines.} On a planar graph $Q$, Kasteleyn's orientation gives every simple cycle $\gamma$ enclosing $n_{\rm in}(\gamma)$ vertices the sign $(-1)^{n_{\rm in}(\gamma)+1}$, so deleting two interior vertices $a,b$ drops $n_{\rm in}(\gamma)$ by $1$ whenever $\gamma$ encloses exactly one of $a,b$ and prevents $|K_Q^{-1}(a,b)|$ from counting monomer-pair coverings $Z_{ab}=|\PM(Q\setminus\{a,b\})|$. Following~\cite[Section~IV.B, eq.~(21)]{FMS02}, we restore the Kasteleyn sign condition on $Q\setminus\{a,b\}$ by drawing a dual \emph{defect line} (branch cut) $\delta_{ab}$ from $a$ to $b$, negating all edges crossed by $\delta_{ab}$, and deleting rows/columns $a,b$ (Figure~\ref{fig:punctured-defect}). Every cycle enclosing one of $\{a,b\}$ crosses $\delta_{ab}$ an odd number of times, restoring its sign, so the resulting skew-symmetric matrix $D_{ab}$ satisfies $Z_{ab}=|\Pf D_{ab}|$ exactly; deforming $\delta_{ab}$ across a vertex $v\notin\{a,b\}$ is a diagonal $\pm 1$ gauge transformation. For a single hole $a$, $\delta_a$ runs to the exterior, giving $D_a$. For adjacent rows $a=(0,0)$ and $b_j=(j,1)$ ($j\ge 0$), Basor and Ehrhardt~\cite[eqs.~(5)--(6), Section~6]{BE07} (see also~\cite{BB17}) proved $p_j:=(Z_{ab_j}/Z)_{\rm plane}\to p_*=\sin(\pi/12)/\sqrt{3}>0$ as $j\to\infty$.

Combining the uniform positivity $\inf_{j\ge 0}p_j>0$ with a Chebyshev trace comparison between $D_{ab_j,L}^*D_{ab_j,L}\oplus I_{\{a,b_j\}}$ and $K_L^*K_L$---whose local diagonal trace densities agree away from $\{a,b_j\}$ because deforming the branch cut acts locally as a diagonal $\pm 1$ gauge transformation---yields a uniform spectral gap at $0$ for the punctured plane Kasteleyn operators:

\begin{lemma}[Punctured plane inverse kernel]\label{lem:punctured-inv}
On the infinite triangular lattice $\T$, the single-hole operator $D_a$ and the adjacent-row two-hole operators $D_{ab_j}$ ($j\ge 0$) have uniformly bounded two-sided $\ell^2$ inverses on the retained vertices, with exponentially decaying matrix elements
\[
 |D_a^{-1}(u,v)|\le C e^{-c|u-v|},\qquad
 |D_{ab_j}^{-1}(u,v)|\le C e^{-c|u-v|},
\]
uniformly in $j\ge 0$ (in the defect-line gauge).
\end{lemma}

Keeping interior punctures inside the frozen core extends the logarithmic-collar proof of Theorem~\ref{thm:collar-polyinv} directly to punctured boxes:

\begin{lemma}[Punctured collar inverse bound]\label{lem:punctured-collar}
Let $Q$ be a straight fat coordinate parallelogram of longest side $r$ with an arbitrary outer-layer deletion word, punctured either at a single interior site $a$ or at an adjacent-row pair $\{a,b_j\}$ at distance at least $\kappa r$ from $\partial Q$ ($\kappa>0$ fixed). Whenever the punctured graph is matchable, the physical punctured Kasteleyn matrix $D_Q$ satisfies $\|D_Q^{-1}\|\le C_\kappa(1+r)^p$, and on any fixed-size probe at distance at least $\kappa r$ from $\partial Q$ its inverse agrees with the corresponding infinite-plane punctured inverse $D^{-1}$ (in a common local gauge) up to $C_\kappa(1+r)^{p'}e^{-c\kappa r}$.
\end{lemma}

Telescoping one-step common-neighbour ratios via Lemma~\ref{lem:punctured-collar} then yields both the unique pure single-monomer state $\omega_x$ and the exponentially accurate box-switching unitaries $V_{ab_j}$ feeding the staircase circuit of Figure~\ref{fig:staircase-circuit}:

\begin{lemma}[Pure monomer state and uniform local preparation]\label{lem:monomer-prep}
\begin{enumerate}[label=(\alph*)]
\item Fix a vertex $x\in\T$. As the second hole $y$ and the boundary of a finite planar box (or torus) escape every compact set, the uniform positive-amplitude two-monomer states converge in the weak-$*$ topology to a unique real pure state $\omega_x$ on $\mathcal A$. Its GNS representation $\pi_{\omega_x}$ is inequivalent to $\pi_\omega$ and $\pi_\omega\circ\rho_m$: the normalized vison loops $L_R:=(-1)^{|R|}M_{\partial R}$ converge strongly to $+I$ in $\pi_\omega$ and $\pi_\omega\circ\rho_m$, and to $-I$ in $\pi_{\omega_x}$, as $R\uparrow\T$.
\item Set $h=r_0+8$ with $r_0$ from Lemma~\ref{lem:collar-fill}, and $r_*(\kappa)=\lceil64h/\kappa\rceil$. In a straight box $Q$ of longest side $r\ge r_*(\kappa)$ containing the adjacent-row segment $[a,b_j]$ at distance at least $\kappa r$ from $\partial Q$, every crossing word $w$ feasible in either graph is feasible in both, and
\begin{equation}\label{eq:monomer-ratio}
 \frac{Z_{w,ab_j}}{Z_w}=p_j\bigl(1+O_\kappa(e^{-c_\kappa r})\bigr).
\end{equation}
Consequently, the real self-adjoint box unitary $V_{ab_j}$ swapping these two uniform fiber vectors (identity on the orthogonal complement) switches the global normalized states within vector norm $O_\kappa(e^{-c_\kappa r})$, uniformly in the exterior volume and other holes outside $Q$. The same large-box estimate holds for a single-hole step. An infinite-plane state with any fixed pair of holes is a normal vector state in $\pi_\omega$.
\end{enumerate}
\end{lemma}

Choose the starting distance large enough that the gate errors $O(e^{-c\ell_k})$ sum to $\delta<1/100$. The state $\omega\circ\rho_\Lambda$ then lies within norm distance $2\delta$ of $\omega_{x_0}$. Since both states are pure and $2\delta<2$, their representations are equivalent. The margin also allows us to combine two staircases in the fusion argument (Appendix~\ref{app:stab-monomer}).

\begin{theorem}[Cone-localized monomer sector and $\operatorname{Rep}D(\Z_2)$ subcategory]\label{thm:monomer-subcat}
\begin{enumerate}[label=(\alph*)]
\item For every open cone $\Lambda\subset\T$, there exists a real automorphism $\rho_\Lambda$ of $\mathcal A$, strictly localized in $\Lambda$ (built as a two-layer circuit of disjoint box-switching unitaries of geometrically growing scale along a staircase path in $\Lambda$), such that $\pi_\omega\circ\rho_\Lambda\simeq\pi_{\omega_{x_0}}$ for a basepoint $x_0\in\Lambda$. All basepoints $x\in\T$ define the same irreducible representation class $e:=[\pi_{\omega_x}]$, satisfying $\pi_e|_{\mathcal A(\Lambda^c)}\simeq\pi_\omega|_{\mathcal A(\Lambda^c)}$ for every open cone $\Lambda$.
\item The monomer sector satisfies $e^2=1$. If the circuit cones $C_1,C_2$ lie in an enveloping cone $C$ with positive angular margin, a unitary in $\pi_\omega(\mathcal A(C))''$ intertwines their representatives. For fusion, choose disjoint circuit cones with positive angular separation inside such a $C$. Then $\pi_\omega\circ\rho_1\circ\rho_2$ is unitarily equivalent to $\pi_\omega$ by an intertwiner in the same algebra.
\item Using the auxiliary algebra $\mathcal A^{\Lambda_{\rm forb}}$ for a fixed forbidden cone $\Lambda_{\rm forb}$ (following the DHR construction of~\cite[Section~4]{Naa11}), the four pairwise inequivalent invertible simple objects $\{1,e,m,em\}$ generate a non-degenerate unitary braided fusion subcategory with double braiding $-I$ between $e$ and $m$, bosonic vison spin $q(m)=+1$, and real-structure monomer spin $q(e)\in\{+1,-1\}$ (whence $q(em)=-q(e)$). In either case of $q(e)$, this braided fusion subcategory is equivalent to $\operatorname{Rep}D(\Z_2)$.
\end{enumerate}
\end{theorem}

\begin{proof}[Proof sketch]
Part~(a) follows from the two-layer staircase circuit above. For~(b), cancelling the two distant holes of disjoint circuits at scale $R$ yields a state within norm $4\delta<2$ of the normal two-hole state, proving $e^2=1$; finite-volume intertwiners $T_n=\pi_\omega(W_{2,n}^*J_nW_{1,n})\in\pi_\omega(\mathcal A(C))''$ maintain uniformly positive real inner product with a local witness vector, so normalized weak limit points supply localized unitary intertwiners. For~(c), the auxiliary-algebra extension of~\cite[Section~4]{Naa11} defines DHR braiding. Comparing two far closures $M_n^\pm$ of a vison transporter on opposite sides of the $e$-cone gives $M_n^+M_n^-=L_{R_n}\to -I$ in $\pi_\omega\circ\rho_e$, hence $\bar\rho_e(T)=-T$ and double braiding $-I$. Finally, edgewise complex conjugation fixes both $\omega$ and the real circuit $\rho_\Lambda$, inducing an antiunitary that preserves cone ordering and conjugates scalars, forcing $q(e)=\overline{q(e)}\in\{\pm 1\}$~\cite[eqs.~(69)--(73)]{BBCW19} (Appendix~\ref{app:stab-monomer}).
\end{proof}

The finite-torus estimates allow the rates to vary with the system size. To speak of one limiting dynamics we need a common local limit. We call a path \emph{thermodynamically consistent} if, after lifting around a fixed origin, the interaction and its parameter derivative on each fixed finite support converge in norm uniformly along the path, with the uniform range or exponential bounds above. For a linear perturbation this applies to both the reference rates and the perturbation.

\begin{proposition}[Transfer along thermodynamically consistent spectral flows]\label{prop:flow-transfer}
Let $\widetilde H_{0,\boldsymbol r}+sV_\Phi$, $0\le s\le1$, be a thermodynamically consistent path in the stability ball of Theorem~\ref{thm:stability}. Write $\alpha$ for its infinite-volume spectral-flow automorphism and set $\omega'=\omega\circ\alpha$. Then $\omega'$ is a pure ground state of the perturbed dynamics on $\mathcal A$ and is the weak-$*$ limit of the perturbed finite-torus ground states on bounded-aspect-ratio tori. Moreover:
\begin{enumerate}[label=(\alph*)]
\item On the conjugated local net $X\mapsto\alpha^{-1}(\mathcal A(X))$, conjugating the automorphisms and intertwiners of Theorem~\ref{thm:monomer-subcat} yields an identical $\operatorname{Rep}D(\Z_2)$ braided fusion subcategory for $\omega'$.
\item On the original geometric net $X\mapsto\mathcal A(X)$, the transported representations $\sigma=\pi_{\omega'}\circ(\alpha^{-1}\circ\rho\circ\alpha)$ ($\rho\in\{1,e,m,em\}$) remain transportable and almost cone localized. For every open cone $\Lambda$, their restrictions to $\mathcal A(\Lambda^c)$ are unitarily equivalent to that of $\pi_{\omega'}$.
\end{enumerate}
\end{proposition}

The key point is that the flow outside a cone factors, up to a unitary, through the exterior of a narrower cone. Appendix~\ref{app:stab-monomer} uses this factorization to transport the exterior intertwiner itself.

\subsection{Detecting all charges on an annulus}\label{sec:stab-complete}

Far from the charge, a closed vison string measures the parity of the enclosed defects. A loop made by creating, transporting and annihilating monomers detects the vison. These two measurements distinguish the four charges already constructed. Completeness requires a further step: showing that the exterior of any charge satisfying the cone criterion is accounted for by these four sectors.

\begin{theorem}[Cone completeness]\label{thm:completeness}
Let $\sigma$ be an irreducible representation of the edge-qubit quasi-local algebra $\mathcal A$ such that, for every open cone $\Lambda\subset\T$,
\begin{equation}\label{eq:strict-cone}
 \sigma|_{\mathcal A(\Lambda^c)}\simeq\pi_\omega|_{\mathcal A(\Lambda^c)}.
\end{equation}
Then $\sigma$ is unitarily equivalent to a unique representation among $\{1,e,m,em\}$. The finite direct sums and subobjects of these irreducible sectors form the unitary braided fusion category $\mathcal C\simeq\operatorname{Rep}D(\Z_2)$, with $\sum_i d_i^2=4$, $\mathcal D=2$, and M\"uger center $\mathcal C'=\operatorname{Vec}$~\cite{Mue03}.

Moreover, for any thermodynamically consistent spectral-flow automorphism $\alpha$ as in Proposition~\ref{prop:flow-transfer}, every irreducible representation $\sigma'$ of $\mathcal A$ satisfying $\sigma'|_{\mathcal A(\Lambda^c)}\simeq\pi_{\omega\circ\alpha}|_{\mathcal A(\Lambda^c)}$ for all open cones $\Lambda$ is unitarily equivalent to one of the four transported representations of Proposition~\ref{prop:flow-transfer}(b).
\end{theorem}

Write $D_{r,t}=Q_t\setminus Q_r$ with $Q_s=[-s,s]^2$. The inner square will contain the charge. We can afford a gap that shrinks polynomially in $r$ because we choose $r$ once, but we must let $t$ tend to infinity at that fixed $r$.

Cutting the annulus into rectangles creates new corners. To compare different crossing matchings at a cut, we add two columns that accommodate all crossing patterns of a given parity in the same rectangle.

\begin{lemma}[Canonical planar caps]\label{lem:caps}
Attach to one end of a bridge two columns $A$ (interface) and $B$ (outer), indexed so that $A_j\sim B_j$, $B_j\sim A_{j+1}$, and $B_j\sim B_{j+1}$. For any crossing matching $X$, delete its endpoints on $A$ from the path $A_0,B_0,A_1,B_1,\dots,A_{h-1},B_{h-1}$, delete $B_{h-1}$ if $|X|$ is odd, and pair consecutive remaining vertices. This matches all unused cap vertices; the resulting capped graph depends only on $|X|\bmod 2$, and prescribing these cap dimers gives a bijection with bridge completions.
\end{lemma}

\begin{proof}
Deleting any $A_j$ is bypassed by the edge $B_{j-1}\sim B_j$, leaving a single path through all unused cap vertices whose length is even after the parity-dependent deletion of $B_{h-1}$. The opposite end is handled by a $180^\circ$ rotation (and vertical bridges by swapping coordinates $(x,y)\mapsto(y,x)$), and deleting or reinstating the prescribed cap dimers gives inverse bijections.
\end{proof}

Let $h_{r,t}$ be the comparison Hamiltonian on $D_{r,t}=Q_t\setminus Q_r$ defined as in~\eqref{eq:comp-ham} by summing $UD_v$ over all $v\in D_{r,t}$ and $2t_0 p_\gamma$ over all KR cycles with $V(\gamma)\subset D_{r,t}$, and let $P_{r,t}:=\1_{\{0\}}(h_{r,t})$. For $r\ge 4$ and $t-r\ge 6$, an eight-column north-strip routing argument using Lemma~\ref{lem:routing} and the disc proof of Theorem~\ref{thm:localirred} (Appendix~\ref{app:stab-complete}) shows that in each defect-free fiber fixed by inner and outer boundary words $(w,u)$, each nonempty radial-cut parity class $p\in\{0,1\}$ is ergodic under KR moves, so the fiber zero space is spanned by at most two positive-amplitude vectors $v_{w,u,0},v_{w,u,1}$. Furthermore, placing four rotated copies of the adjacent-row monomer swap $V_{ab}$ along a closed parallelogram loop of scale $s\asymp t$ inside $D_{r,t}$ defines a two-layer loop unitary $E_s$ that flips $p\leftrightarrow 1-p$, proves $Z_{w,u,1-p}/Z_{w,u,p}=1+O(e^{-cs})$ (so each parity class has weight at least $1/3$ for $t\gg r$), and together with $L_R$ distinguishes the four sectors $\{1,e,m,em\}$ on disjoint sub-annuli.

\begin{lemma}[Outer-radius-uniform square-annulus gap]\label{lem:annulus-gap}
There exist constants $C_0,c,p,r_{\rm ann}>0$ such that for all integers $r\ge r_{\rm ann}$ and $t\ge C_0 r$,
\begin{equation}\label{eq:annulus-gap}
 h_{r,t}\ge c\,(1+r)^{-p}\,(1-P_{r,t}).
\end{equation}
\end{lemma}

\begin{lemma}[Strict finite-core vector extraction]\label{lem:finite-core}
Let $\sigma$ be an irreducible representation of $\mathcal A$ satisfying~\eqref{eq:strict-cone}. Then there exist a finite radius $r\ge r_{\rm ann}$ and a unit vector $\zeta$ in the Hilbert space of $\sigma$ that is strictly annihilated by $\sigma(D_v)$ for all $v\notin Q_r$ and by $\sigma(p_\gamma)$ for all KR cycles with $V(\gamma)\subset\T\setminus Q_r$.
\end{lemma}

\begin{proof}[Proof sketch for Lemmas~\ref{lem:annulus-gap}--\ref{lem:finite-core} and Theorem~\ref{thm:completeness}]
\emph{1. Localizing the charge.} At $t\asymp r$, Lemma~\ref{lem:caps} puts each straight bridge in a rectangle where the cross-block estimates of Theorems~\ref{thm:collar-polyinv} and~\ref{thm:crossblock} apply. Bisection down to bounded size costs at most a polynomial in $r$. For $t\gg r$, peeling off shells at geometric scales $s$ costs factors $1+O(e^{-cs})$ with bounded product. This gives the annulus gap of Lemma~\ref{lem:annulus-gap}.

Use~\eqref{eq:strict-cone} on two opposite cones and project onto the frustration-free space of a half-plane. The detectability lemma~\cite{AAV16} bounds the residual energy of the resulting nonzero vector $\chi$ along the cut outside $Q_r$ by $C_\chi e^{-cr}$. Dividing by the annulus gap gives
\[
 \sup_{t\ge C_0r}\|(I-\sigma(P_{r,t}))\chi\|^2
 \le C'_\chi(1+r)^p e^{-cr}.
\]
Choose $r$ so the right side is less than $\|\chi\|^2/2$. The decreasing projections then retain a nonzero vector as $t\to\infty$. Normalizing it gives $\zeta$ in Lemma~\ref{lem:finite-core} (Appendix~\ref{app:stab-complete}).

\emph{2. Exterior positive-functional dominance.} Fix $R>2r+100$ and compare $\varphi:=\langle\zeta,\sigma(\cdot)\zeta\rangle$ against the four reference states $\nu_{0,+}=\omega$, $\nu_{1,+}=\omega_x$ ($x\in Q_r$), and $\nu_{q,-}=\nu_{q,+}\circ\rho_m$ on the exterior algebra $\mathcal A_{\rm out}$ outside $E(Q_R)$. On any large annulus $D_{R,t}$, conditioning on the inner and outer crossing words $(w,u)$ leaves at most a two-dimensional frustration-free fiber spanned by the two radial-seam parity states. Each compatible inner word $w$ occurs with uniform positive probability $\ge a_R>0$ in the matching hole-parity reference state $q(w)$, the loop unitary $E_s$ at scale $s\asymp t$ gives both seam parities weight at least $1/3$, and averaging over the two vison signs $\nu_{q,\pm}$ cancels their off-diagonal cross terms identically. Letting $t\to\infty$ (uniformly in $u$ via Lemmas~\ref{lem:thick-buffer} and~\ref{lem:punctured-collar}) yields
\begin{equation}\label{eq:ext-dom}
 \varphi(A)\le c_R\sum_{q\in\{0,1\},\,\pm}\nu_{q,\pm}(A)\qquad\text{for all }0\le A\in\mathcal A_{\rm out}.
\end{equation}

\emph{3. Representation equivalence.} Splitting off the finite core $E(Q_R)$ writes $\sigma=\operatorname{id}_{M_d}\otimes\sigma_{\rm out}$ and $\pi_i=\operatorname{id}_{M_d}\otimes\tau_i$ for the four reference sectors. Combining a Schmidt decomposition of $\zeta$ with Radon--Nikodym~\cite[Theorem~2.3.19]{BR87} embeds $\sigma_{\rm out}$ into $\bigoplus_i\tau_i^{\oplus d}$; a nonzero component intertwines two irreducibles, so Schur's lemma gives $\sigma_{\rm out}\simeq\tau_i$ and hence $\sigma\simeq\pi_i$. Applying the same cone factorization to the inverse spectral flow $\alpha^{-1}$ yields the transported classification.
\end{proof}

%% file: sec11_ms_branches.tex
\section{Exact branch classification, frozen-region rigidity, and butterfly planting}\label{sec:ms-branches}

Turning off the triangle and butterfly moves in Figure~\ref{fig:ms-frozen-defect} turns the frozen covering $F$ into an isolated vertex of the flip graph. Removing $F$ could split the liquid itself if two different butterfly flips out of $F$ landed in distinct lozenge components; we show that every such neighbor reaches every other by lozenge flips alone, leaving a single liquid branch in each sector.

\begin{theorem}[Standard MS model: exact branch classification and RK-state transfer]\label{thm:ms-branches}
There exist absolute constants $C,c,C',c'>0$ and $L_{\rm br}^{\rm MS}=32$ such that on every even-area torus $\T_{L_1,L_2}$ with $\min(L_1,L_2)\ge L_{\rm br}^{\rm MS}$ (at arbitrary aspect ratio):
\begin{enumerate}[label=(\alph*)]
\item Each topological sector $\PM_s$ ($s\in\Z_2^2$) consists of a unique non-frozen pure-lozenge connected component $C_s$ (the \emph{liquid branch}) together with isolated singletons given by the planar period-$4$ staggered frozen templates descending to $\T_{L_1,L_2}$. Thus $\dim\ker H^{(4)}=4+\#F_{\rm descend}$, where $\#F_{\rm descend}=12$ if $4\mid L_1,L_2$, $4$ if one side is $\equiv 0$ and the other $\equiv 2\pmod 4$, and $0$ otherwise.
\item Every liquid branch carries exponentially full uniform measure: $\mu_s(C_s)=1-f_s/Z_s\ge 1-Ce^{-cN}$ with $0\le f_s\le 12$.
\item The four liquid RK states $\psi_s^{(4)}:=|C_s|^{-1/2}\sum_{\sigma\in C_s}|\sigma\rangle$ (projector $\Pi_{\rm MS}$) satisfy $\|\psi_s^{(4)}-\psi_s\|_{\ell^2}\le C'e^{-c'N}$ and $\|\Pi_{\rm MS}-\Pi_{\rm KR}\|\le C'e^{-c'N}$ relative to the full-sector states $\psi_s$ (projector $\Pi_{\rm KR}$). Consequently, torus LTQO transfers to $\{\psi_s^{(4)}\}$ up to $O(\|O\|e^{-c'N})$, and every weak-$*$ limit of $\psi_s^{(4)}$ coincides with the unique pure RK state $\omega$ of Theorem~\ref{thm:toporder}, inheriting $\operatorname{Rep}D(\Z_2)$ and cone completeness.
\end{enumerate}
\end{theorem}

\subsection{Frozen templates and butterfly catalysis}\label{sec:ms-frozen-examples}\label{sec:ms-map}

\paragraph{Period-$4$ staggered frozen templates.}
A dimer covering $F$ of the infinite triangular lattice $\T$ is \emph{staggered frozen} if no lozenge in $\T$ is active at $F$. Every such covering consists of parallel herringbone staircases of dimers (Figure~\ref{fig:ms-frozen-defect}(a)), tilting alternately along two bond directions so that no lozenge carries two opposite parallel dimers. Under $60^\circ$ rotations and translations, there are exactly $12$ distinct planar staggered templates forming a single $D_6\ltimes\Z^2$-orbit, split into three orientation classes with index-$4$ period lattices $\langle(1,2),4\Z^2\rangle$, $\langle(2,1),4\Z^2\rangle$, and $\langle(1,1),4\Z^2\rangle$. A template $F$ descends to $\T_{L_1,L_2}$ precisely when $(L_1,0)$ and $(0,L_2)$ lie in its period lattice (Appendix~\ref{app:ms-giant-proof}). Even when no template descends globally, all $12$ planar templates appear locally inside finite subregions of $\T_{L_1,L_2}$.

\paragraph{Single-butterfly defects $F^b$ as mobile catalysts.}
Every staggered template $F$ carries a periodic array of active butterflies but no active lozenge or triangle. Write $F^b=F\triangle b$ for the covering in Figure~\ref{fig:ms-frozen-defect}(b). The two shaded lozenges give the defect a way to move. Short sequences of lozenge flips can transport it to another butterfly or make a second copy while retaining the first (Certificate~\ref{cert:ms-m1}). The first operation connects the neighbors of $F$; the second lets us distribute the cost of entering a frozen island.

\subsection{Universal \texorpdfstring{$T$}{T}-repair, \texorpdfstring{$B$}{B}-rigidity, butterfly planting, and frontier seeding}\label{sec:ms-giant}

For an active KR cycle $t$ at $\sigma$, define its \emph{pure-lozenge repair cost} $v_t(\sigma)$ as the minimum number of distinct vertices touched by a sequence of lozenge flips from $\sigma$ to $\sigma^t$, with value $+\infty$ if no such sequence exists. Write $v_t^{W^+}(\sigma)$ for the same minimum when the touched vertices and their incident stars must stay strictly inside a contractible window $W^+$. A lozenge costs exactly four vertices whenever its direct flip is allowed. The question is how far a repair of a triangle or butterfly must reach beyond the target cycle.

\begin{proposition}[Universal $T$-repair]\label{prop:ms-t-repair}
There exist absolute constants $R_T=10$, $K_T=27$, and $C_T>0$ such that on every even-area torus $\T_{L_1,L_2}$ with $\min(L_1,L_2)>2R_T$, every active side-two triangle $t$ of type $T$ in $\sigma\in\PM(\T_{L_1,L_2})$ admits a pure-lozenge path from $\sigma$ to $\sigma^t$ of length $\le K_T$ inside $B_{R_T}(t)$ ($v_t(\sigma)\le 24$). In particular, $T$-moves preserve every pure-lozenge component, and
\begin{equation}\label{eq:ms-t-dirichlet}
 \mathcal E_T(f)\le C_T\,\mathcal E_4(f)\qquad\text{for all } f\in L^2(\PM(\T_{L_1,L_2})).
\end{equation}
\end{proposition}

The mechanism is exterior catalysis: any pure-lozenge word outside $V(t)$ commutes with flipping $t$, so conjugating the exterior to a nearby catalyst (such as a single parallel ear dimer, which repairs $t$ in $5$ flips) flips $t$ and restores the exterior. Finite exhaustion over compatible exteriors (Certificate~\ref{cert:ms-lock}(i)) covers every configuration within radius $R_T$, yielding~\eqref{eq:ms-t-dirichlet} by comparison~\cite{DSC93} (Appendix~\ref{app:ms-lock-proof}).

By Proposition~\ref{prop:ms-t-repair}, only $8$-cycle butterflies $B$ can resist bounded-range pure-lozenge repair. Let $C_1(b)$ be the graph-distance-one collar around a butterfly $b$.

\begin{proposition}[First-shell $B$-rigidity and finite-budget shell propagation]\label{prop:ms-b-rigid}
There exist explicit absolute constants $R_B\ge 1$ and $c_B,C_B>0$ such that for every even-area torus $\T_{L_1,L_2}$ with $\min(L_1,L_2)\ge R_B/c_B$, every covering $\sigma\in\PM(\T_{L_1,L_2})$, every active butterfly $b$ at $\sigma$, and every integer $M$ with $R_B\le M\le c_B\min(L_1,L_2)$,
\[
 v_b(\sigma) > M \;\Longrightarrow\;
 \exists\text{ planar template } F \text{ with } \sigma|_{B_{c_B M}(b)} \in \bigl\{F|_{B_{c_B M}(b)},\, F^b|_{B_{c_B M}(b)}\bigr\},
\]
where restriction records the full vertex star at every site of $B_{c_B M}(b)$. On any torus with $\min(L_1,L_2)\ge 32$, the same implication holds locally inside any contractible window $W^+$ whenever $R_B\le M$, $B_{C_B M}(b)\subset W^+$, and $v_b^{W^+}(\sigma)>M$.
\end{proposition}

\begin{figure}[htbp]
\centering
\resizebox{0.94\textwidth}{!}{%
\begin{tikzpicture}[>=Stealth, every node/.style={font=\footnotesize}]
  \begin{scope}[xshift=0cm]
    \draw[blue!60!black, fill=blue!7, rounded corners=8pt, thick] (-1.35,-1.05) rectangle (1.35,1.05);
    \draw[orange!80!black, fill=orange!20, thick] (-0.58,-0.32) rectangle (0.58,0.32);
    \node[orange!70!black, font=\scriptsize\bfseries] at (0,0) {$b_0$};
    \node[blue!65!black, font=\scriptsize] at (0,0.72) {locked $C_1(b_0)\subset F$};
    \node[font=\scriptsize] at (0,-0.74) {$v_{b_0}>V_B$};
    \node[anchor=north, align=center] at (0,-1.22) {(1) First-shell lock\\ fixes template $F$};
  \end{scope}

  \draw[->, very thick, black!70] (1.62,0) -- (3.38,0)
    node[midway, above=2pt, font=\scriptsize, align=center] {$w_1,w_2,w_3$\\ ($\le 16$ sites)};

  \begin{scope}[xshift=5.25cm]
    \draw[blue!45!black, dashed, fill=blue!4, rounded corners=8pt] (-1.65,-1.05) rectangle (0.55,1.05);
    \draw[green!50!black, fill=green!10, rounded corners=8pt, thick, opacity=0.85] (-0.45,-1.05) rectangle (1.65,1.05);
    \draw[orange!80!black, fill=orange!20, thick] (0.18,-0.32) rectangle (1.18,0.32);
    \node[orange!70!black, font=\scriptsize\bfseries] at (0.68,0) {$b_1$};
    \node[blue!55!black, font=\scriptsize] at (-1.05,0.72) {$C_1(b_0)$};
    \node[green!45!black, font=\scriptsize] at (0.68,0.72) {$C_1(b_1)$};
    \draw[red!75!black, line width=2.2pt, line cap=round] (-0.25,-0.32) -- (0.09,-0.32);
    \node[red!75!black, font=\scriptsize, align=center, below=2pt] at (0.04,-0.32) {conflict\\[-2pt]dimer};
    \node[anchor=north, align=center] at (0,-1.22) {(2) No short repair at $b_1$\\ untouched dimer pins same $F$};
  \end{scope}

  \draw[->, very thick, black!70] (7.15,0) -- (8.85,0)
    node[midway, above=2pt, font=\scriptsize, align=center] {$k\le 4s+18$\\ steps};

  \begin{scope}[xshift=10.55cm]
    \draw[blue!60!black, fill=blue!8, thick] (0,0) circle (1.15cm);
    \draw[orange!80!black, fill=orange!22, thick] (-0.28,-0.16) rectangle (0.28,0.16);
    \node[orange!70!black, font=\scriptsize\bfseries] at (0,0) {$b_0$};
    \draw[<->, thick, blue!70!black] (0.28,0.18) -- (0.84,0.78) node[midway, left=1pt, font=\scriptsize] {$c_BM$};
    \node[blue!65!black, font=\scriptsize] at (0,-0.68) {$F$ or $F^{b_0}$};
    \node[anchor=north, align=center] at (0,-1.22) {(3) Linear budget $16k+46\le M$\\ locks $B_{c_B M}(b_0)$};
  \end{scope}
\end{tikzpicture}%
}
\caption{Collar-walk propagation in Proposition~\ref{prop:ms-b-rigid}. Failing a first-shell repair (more than $V_B=46$ touched vertices) locks $C_1(b_0)$ to a template $F$; transporting the butterfly along equivariant arcs $w_1,w_2,w_3$ preserves an untouched conflict dimer that prevents switching to the opposite template at $b_1$, locking the entire disk $B_{c_B M}(b_0)$.}
\label{fig:ms-b-prop}
\end{figure}
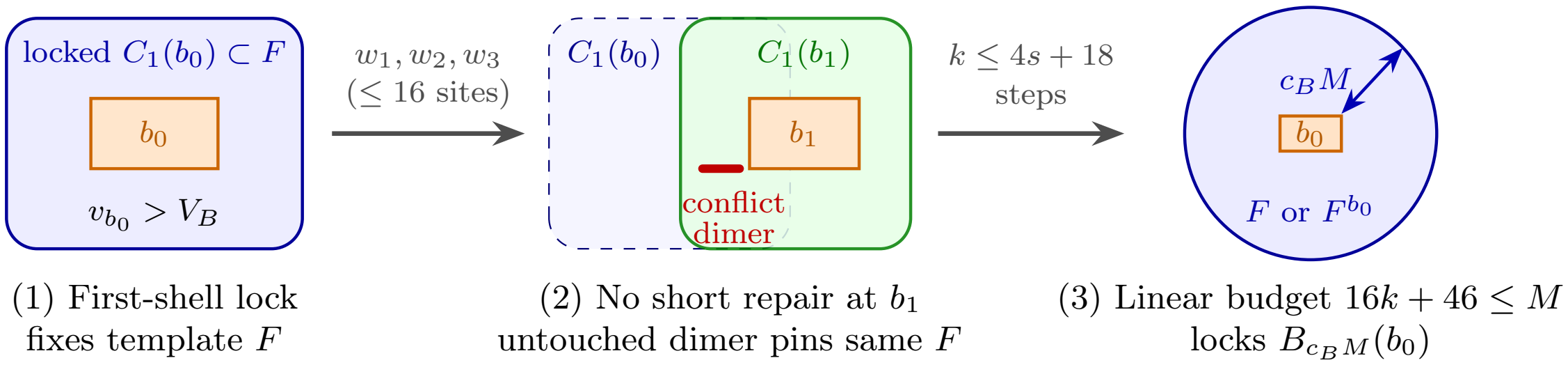

The first shell fixes a candidate template $F$ at one endpoint of the butterfly flip (Certificates~\ref{cert:ms-lock}(ii) and~\ref{cert:ms-lock-gluing}). Moving the defect to a neighboring butterfly via one of the three elementary routes $w_1,w_2,w_3$ (Appendix~\ref{app:ms-lock-proof}, each touching at most $16$ sites) forces the new shell to lock as well, because any short repair at the neighbor would combine with the move to repair the original butterfly; one untouched dimer rules out switching to the opposite template (Figure~\ref{fig:ms-b-prop}). This linear per-step cost turns a repair budget $M$ into a locked disk of radius $c_B M$.

Rigidity also makes a frozen patch easy to recognize statistically. Whatever the exterior, a fillable $17\times17$ square has a positive chance of containing a flippable lozenge.

\begin{proposition}[Butterfly-flip planting]\label{prop:ms-planting}
Let $Q=[-8,8]^2$, and fix any fillable exterior boundary word $w$ on $\partial Q$ ($\Omega_Q^w\neq\emptyset$). Let $\mathcal A_Q\subset\Omega_Q^w$ be the set of interior fillings containing at least one active lozenge wholly inside $Q$. Then $\mathcal A_Q\neq\emptyset$, $|\Omega_Q^w|\ge 2$, and under the anisotropic Gibbs measure $\pi_z(\sigma)\propto z^{n_d(\sigma)}$ for any $z\in[z_0,1]$ ($z_0>0$),
\[
 \pi_z\bigl(\mathcal A_Q\mid w\bigr)\ge p_*(z_0):=\frac{z_0^4}{12+z_0^4}\qquad\Bigl(\text{in particular }\ge\frac{1}{13}\text{ at }z=1\Bigr).
\]
\end{proposition}

Indeed, every lozenge-inactive filling in $Q$ locks analytically onto one of the $12$ templates $F_m$ on the central $5\times 5$ core (Proposition~\ref{prop:ms-frozen-rigidity}, Appendix~\ref{app:ms-giant-proof}); flipping a canonical core butterfly $b_{F_m}\subset[-2,2]^2$ activates an interior lozenge via an at-most-$12$-to-$1$ map while shifting $n_d$ by at most $2$ (hence at most $4$).

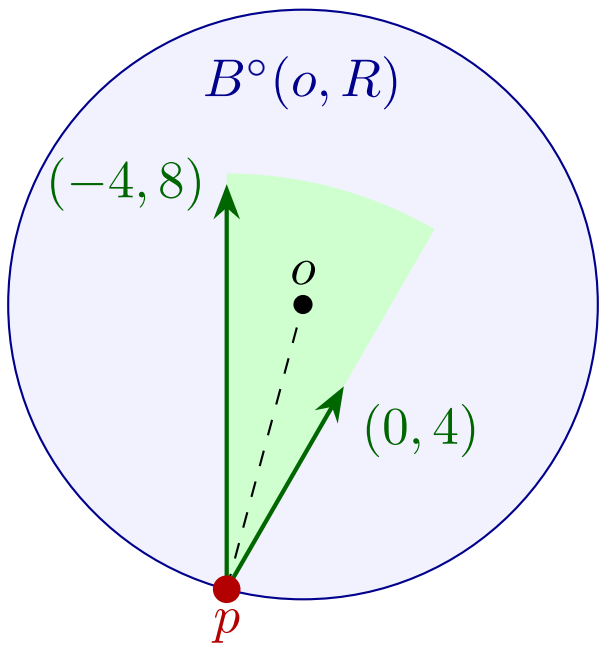
\begin{figure}[htbp]
\centering
\begin{tikzpicture}[>=Stealth,font=\small]
  \coordinate (p) at (0,0);
  \coordinate (o) at (75:1.95);
  \filldraw[fill=blue!5,draw=blue!55!black] (o) circle[radius=1.95cm];
  \fill[green!19] (p)--(60:2.75) arc[start angle=60,end angle=90,radius=2.75cm]--cycle;
  \draw[->,thick,green!40!black] (p)--(90:2.68) node[left] {$(-4,8)$};
  \draw[->,thick,green!40!black] (p)--(60:1.55) node[below right=-1pt] {$(0,4)$};
  \draw[dashed] (p)--(o);
  \fill (o) circle[radius=1.8pt] node[above] {$o$};
  \fill[red!70!black] (p) circle[radius=2.6pt] node[below] {$p$};
  \node[blue!55!black] at (0.5,3.35) {$B^\circ(o,R)$};
\end{tikzpicture}
\caption{A frozen disk and its nearest mismatch $p$, together with the two inward transport vectors $(0,4)$ (at $60^\circ$, length $4$) and $(-4,8)$ (at $90^\circ$, length $4\sqrt3$) drawn to scale. Lozenge flips carry the seeded defect throughout the shaded cone (Certificates~\ref{cert:ms-lock}(iii) and~\ref{cert:ms-branching}).}
\label{fig:ms-seeding}
\end{figure}

To send a mobile defect into a frozen island, we expand a disk about $o$ until the covering first departs from $F$ at a boundary site $p$. Borrowing and restoring a bounded set of dimers just outside the disk seeds a butterfly defect inside the disk, which can then be transported further inward along the two lattice directions shown in Figure~\ref{fig:ms-seeding}.

\begin{proposition}[Frontier angular cone seeding]\label{prop:ms-seeding}
There exist explicit absolute constants $R_{\rm seed},C_{\rm seed}>0$ with the following property on the lifted plane (and inside any contractible window containing the working neighborhood). Suppose $\sigma$ agrees with a planar template $F$ on every full vertex star strictly inside the open Euclidean disk $B^\circ(o,R)$ ($o\in\R^2$, $R>R_{\rm seed}$) and $p\in\partial B(o,R)$ is a nearest anomaly, rotated into local $D_6$ coordinates so the inward unit normal $\hat u=(o-p)/|o-p|$ lies in $[60^\circ,90^\circ]$. Then:
\begin{enumerate}[label=(\alph*),itemsep=1pt,topsep=2pt]
\item a bounded-length pure-lozenge sequence in $B^\circ(o,R)\cup B_{C_{\rm seed}}(p)$ alters in net only stars in $\{w:\hat u\cdot(w-p)>0\}\cap B^\circ(o,R)$ and places a mobile butterfly seed inside a protected inward sector of $B^\circ(o,R)$;
\item that seed admits pure-lozenge periodic translations along the two independent vectors $(0,4)$ and $(-4,8)$ (Figure~\ref{fig:ms-seeding}), initializing the branching defect-writing flow of Section~\ref{sec:ms-gap}.
\end{enumerate}
\end{proposition}

\subsection{Exact branch classification and RK-state transfer: proof of Theorem~\ref{thm:ms-branches}}\label{sec:ms-branch-proof}

We can now answer the question about the neighbors of $F$ in Figure~\ref{fig:ms-frozen-defect}. In the graph obtained by contracting each lozenge component to a vertex, all the edges out of $F$ lead to the same vertex.

\begin{proof}[Proof of Theorem~\ref{thm:ms-branches}]
Set $L_{\rm br}^{\rm MS}:=32$, and fix an even-area torus $\T_{L_1,L_2}$ with $\min(L_1,L_2)\ge 32$ and a topological sector $s\in\Z_2^2$. By Proposition~\ref{prop:torusirred}, $\PM_s$ is nonempty and connected under the KR move set $\{L,T,B\}$, and every local $T/B$ repair and collar-walk window embeds injectively in $\T_{L_1,L_2}$ once $\min(L_1,L_2)\ge 32$.

\emph{(a) Exact component classification.} By finite-path induction on the universal cover using Propositions~\ref{prop:ms-t-repair}--\ref{prop:ms-b-rigid} (Appendix~\ref{app:ms-branch-proof}), two structural properties hold on $\PM_s$:
\begin{enumerate}[label=(\roman*)]
\item Every KR edge crossing between two distinct pure-lozenge components of $\PM_s$ joins a descending period-$4$ frozen singleton $F$ to a single-butterfly neighbour $F^b$.
\item Every descending frozen singleton $F\in\PM_s$ has no active lozenge and no active triangle $T$, admits at least one active butterfly $b$, every neighbour $F^b$ is non-frozen, and all KR neighbours $\{F^b\}$ of $F$ lie in a single pure-lozenge component.
\end{enumerate}
Suppress loops and parallel edges after the contraction. By (i) every remaining edge meets a frozen vertex, and by (ii) every frozen vertex is a leaf with a nonfrozen neighbor. The quotient is connected and has at least one nonfrozen vertex. If it had two, a simple path between them would have a frozen leaf as an interior vertex, which is impossible. This proves uniqueness of $C_s$. The descent count in Appendix~\ref{app:ms-giant-proof} and Proposition~\ref{prop:rkmarkov}(a) give $\dim\ker H^{(4)}=4+\#F_{\rm descend}$.

\emph{(b) Exponentially full liquid branch.} With $f_s:=|\PM_s\setminus C_s|\le 12$, we have $\mu_s(C_s)=1-f_s/Z_s$. On every translate $Q_z:=z+[-8,8]^2$ ($|Q_z|=289$, embedded without wrap-around for $\min(L_1,L_2)\ge 32$), Proposition~\ref{prop:ms-planting} gives $|\Omega_{Q_z}^w|\ge 2$ on every fillable fiber. Letting $X=(X_v)_{v\in\T_{L_1,L_2}}$ denote the dimer partner direction at each vertex under $\mu_s$ ($H(X)=\log Z_s$), conditional uniformity gives $H(X_{Q_z}\mid X_{Q_z^c})\ge\log 2$, while the Shannon chain rule along a fixed vertex order gives $\sum_z H(X_{Q_z}\mid X_{Q_z^c})\le 289\,H(X)=289\log Z_s$. Hence $Z_s\ge 2^{N/289}$ and $\mu_s(C_s)\ge 1-12\cdot 2^{-N/289}$.

\emph{(c) RK-state transfer.} Since $\langle\psi_s,\psi_s^{(4)}\rangle=\sqrt{1-f_s/Z_s}$, sector orthogonality gives $\|\psi_s^{(4)}-\psi_s\|_{\ell^2}\le\sqrt{2f_s/Z_s}\le C'e^{-c'N}$ and
\begin{equation}\label{eq:ms-PQ-diff}
 \|\Pi_{\rm MS}-\Pi_{\rm KR}\|=\max_{s\in\Z_2^2}\sqrt{\frac{f_s}{Z_s}}\le C'e^{-c'N}.
\end{equation}
For any local $O$ supported in $B_r$ ($r<L/4$), $|\langle\psi_s^{(4)},O\psi_{s'}^{(4)}\rangle-\langle\psi_s,O\psi_{s'}\rangle|\le 2\|O\|\max_u\|\psi_u^{(4)}-\psi_u\|_{\ell^2}$, transferring torus LTQO from Theorem~\ref{thm:main}(c) up to $O(\|O\|e^{-c'N})$. As $L\to\infty$, every weak-$*$ limit of $\psi_s^{(4)}$ equals $\omega$ of Theorem~\ref{thm:toporder}, inheriting $\operatorname{Rep}D(\Z_2)$ and cone completeness.
\end{proof}

As a convenient reference for Sections~\ref{sec:ms-gap}--\ref{sec:ms-liquid}:

\begin{corollary}[Liquid-branch mass bound]\label{prop:ms-giant}
For $\min(L_1,L_2)\ge 32$, $C_s$ consists of $\PM_s$ minus the descending frozen singletons in $\PM_s$, and $\mu_s(C_s)=1-f_s/Z_s\ge 1 - 12\cdot 2^{-N/289}$ ($0\le f_s\le 12$).
\end{corollary}

Whenever a frozen covering survives on the torus, a local measurement distinguishes it from the liquid. A $17\times17$ square contains a flippable lozenge with probability at least $1/13$ in the liquid RK state by Proposition~\ref{prop:ms-planting}, and with probability zero in a frozen covering. The full zero-energy space then fails LTQO. The gap we prove next is above this entire space; only on lowering $V$ does a band of four liquid states separate from the frozen levels.

%% file: sec12_ms_gap.tex
\section{Uniform liquid spectral gap at the Rokhsar--Kivelson point}\label{sec:ms-gap}

\begin{theorem}[Standard MS model: uniform liquid spectral gap at the RK point]\label{thm:ms-gap}
There exists an absolute constant $g_*>0$ such that for every $\kappa_0\ge 1$, there is a threshold $L_{\rm MS}(\kappa_0)$ for which on every even-area torus $\T_{L_1,L_2}$ with $\max(L_1,L_2)/\min(L_1,L_2)\le\kappa_0$ and $\min(L_1,L_2)\ge L_{\rm MS}(\kappa_0)$, the unit-rate pure-lozenge Markov chain on each liquid branch $C_s$ satisfies
\[
 \gap(\Lgen_{4,C_s})\ge g_*>0.
\]
Equivalently, the smallest positive eigenvalue of $H^{(4)}$ on $\mathcal H_{\T_{L_1,L_2}}$ is at least $g_*$.
\end{theorem}

\subsection{Overcoming the \texorpdfstring{$\sqrt{\log N}$}{sqrt(log N)} barrier: soft killing and scale telescoping}\label{sec:ms-barrier}

Although a large frozen disk is exponentially rare in its area, a slow eigenfunction can concentrate almost all of its $L^2$ norm inside that rare event, where no interior lozenge can flip until activity arrives from the boundary across a distance of order the radius $R$. Unlike a thermodynamically stable droplet at a first-order phase transition, however, a frozen island has an entropically unstable boundary: mobile butterfly defects can be seeded at any mismatch along its perimeter and walked freely into the interior, much as rare mobile vacancies relax blocked clusters in kinetically constrained spin models~\cite{FA84,CMRT08}. Routing all repairs through a single narrow corridor would charge the same intermediate lozenge flips exponentially often, whereas allowing the invading defect to deposit separated copies across $J$ interior slots turns that single tunnel into $2^J$ distinguishable, reversibly decodable routes.

At any fixed center, successive conditioning on disjoint $17\times17$ squares via Proposition~\ref{prop:ms-planting} bounds the probability of a frozen disk of radius $R$ by $Ce^{-cR^2}$, setting the natural global cutoff at $R\asymp\sqrt{\log N}$ across $N$ possible centers. Counting connected repair sets up to this scale in a direct path comparison~\cite{DSC93} still incurs a super-constant factor $e^{C\sqrt{\log N}}$, which would ruin a uniform gap.

Watching a smaller square $W_{z,n}=z+[0,n-1]^2$ with $n\ll L$ replaces $N$ by $O(n^2)$ possible defect sites in the window and its logarithmic collar, lowering the repair budget to $m=\lceil K\sqrt{\log n}\rceil$. The trade-off is that the window may capture only part of an island: when its boundary is visible we inject activity along the branching routes, and when the entire window is frozen there is no local fluctuation to estimate until the window is enlarged.

To distinguish these cases, fix the exterior of $W$. Let $J_W$ average over the lozenge orbit of the current filling, while $P_W^o$ averages over \emph{all} fillings with that exterior. Both are orthogonal projections in $L^2(\mu_s)$. A larger window permits more flips, and subtracting a function constant along those flips leaves their energy unchanged. Thus
\begin{equation}\label{eq:ms-JW-order}
 P_W^o \le J_W,\qquad J_{W^+}\le J_W\;\;(W\subset W^+),\qquad \mathcal E_{4,W^+}(u)=\mathcal E_{4,W^+}(f)\;\;\text{for } u=(I-J_{W^+})f,
\end{equation}
where $\mathcal E_{4,W^+}(f):=\frac12\sum_{\lozenge\subset W^+}\mathbb E_{\mu_s}[\Pi_\lozenge(\sigma)|f(\sigma^\lozenge)-f(\sigma)|^2]$, taking $\sigma^\lozenge=\sigma$ for an inactive lozenge.

The quantity that detects a slow mode is the sum of the local variances over translates:
\[
 \mathcal V(n):=\sum_z\|(I-J_{W_{z,n}})f\|_{L^2(\mu_s)}^2,\qquad
 E:=\mathcal E_{4,s}(f)=\langle f,H^{(4)}f\rangle_{L^2(\mu_s)}.
\]
Extending a function on $C_s$ by zero multiplies both quantities by $\mu_s(C_s)$. We will show $\mathcal V(n)\le n^{2+o(1)}E$. An eigenfunction of sufficiently small positive eigenvalue would instead require $\mathcal V(n)\gtrsim n^4 E$. We need these estimates at just one large scale, chosen before sending the torus size to infinity.

\subsection{Coarse polynomial gap and collar comparison}\label{sec:ms-coarse}

We first record the coarse global gap needed to absorb the terminal scale $n\asymp L/5$, and then establish the boundary-borrowing comparison inequality on a concentric pair $W\subset W^+$.

\begin{proposition}[Coarse lower bound on the liquid spectral gap]\label{prop:ms-coarse}
Fix an aspect-ratio bound $\kappa_0\ge 1$. There exist constants $L_{\rm c}(\kappa_0), c_{\rm c}>0$ such that on every even-area torus $\T_{L_1,L_2}$ with $\max(L_1,L_2)/\min(L_1,L_2)\le\kappa_0$, $\min(L_1,L_2)\ge L_{\rm c}(\kappa_0)$, and every topological sector $s\in\Z_2^2$,
\[
 \gap(\Lgen_{4,C_s})\ge \frac{c_{\rm c}}{N}.
\]
\end{proposition}

To prove Proposition~\ref{prop:ms-coarse} (Appendix~\ref{app:ms-coarse}), extend a mean-zero $f\in L^2(C_s)$ by $0$ on $\PM_s\setminus C_s$, invoke the uniform torus KR gap of Theorem~\ref{thm:main}, and split active KR moves at cutoff $M=A\sqrt{\log N}$: cheap targets ($v_t\le M$) repair via lattice-animal paths at congestion $e^{C_1 M}\mathcal E_{4,C_s}(f)$, while bad targets ($v_t>M$, forced inside deep frozen disks by Propositions~\ref{prop:ms-t-repair}--\ref{prop:ms-b-rigid}) are suppressed by a global branching flow seeded via Proposition~\ref{prop:ms-seeding}.

The index $z$ is the lower-left corner of $W_{z,n}$. To borrow dimers on all four sides, put
\begin{equation*}
 d_n=\lceil D\log n\rceil,\quad n'=n+2d_n,\quad
 W=W_{z,n},\qquad W^+=W_z^+:=W_{z-d_n(1,1),n'}.
\end{equation*}
Thus $W_z^+=z+[-d_n,n-1+d_n]^2$ in the lift. Take $n\le L/5$, $n'<L/4$, and a repair budget $m\ge1$ with $C_1m\le d_n$, choosing $C_1$ large enough for the working neighborhoods of Proposition~\ref{prop:ms-b-rigid} and their incident stars. Define the local bad event
\begin{equation}\label{eq:ms-bad-set}
 U_{W,m}:=\bigl\{\sigma\in\PM_s:\text{there exists an active } t\in\Moves(W) \text{ at }\sigma \text{ with } v_t^{W^+}(\sigma)>m\bigr\}.
\end{equation}

\begin{lemma}[Collar comparison via commuting color orbits]\label{lem:ms-borrow}
There exist absolute constants $C_1,C_2>0$ such that for every contractible concentric pair $W\subset W^+$ with collar width $\ge C_1 m$ and every $f\in L^2(\PM_s)$, setting $u:=(I-J_{W^+})f$,
\begin{equation}\label{eq:ms-borrow}
 \|(I-J_W)f\|_{L^2(\mu_s)}^2 \le C_2\Bigl(e^{C_2 m}\,\mathcal E_{4,W^+}(f) + m^2\,\mathbb E_{\mu_s}\bigl[\1_{U_{W,m}}|u|^2\bigr]\Bigr).
\end{equation}
\end{lemma}

The danger is counting the same configuration once for each hard butterfly it contains. By~\eqref{eq:ms-JW-order}, $\|(I-J_W)f\|^2\le\|(I-P_W^o)u\|^2$. A direct bound by the KR Dirichlet form would count up to $O(n^2)$ targets. Instead, group disjoint cycles into a bounded number of colors $c$. Their projections $Q_t=(\Pi_t-F_t)/2$ commute within each color. The projection $I-\prod_{t\in c}(I-Q_t)$ tests whether any mode in the color is excited and costs at most one, regardless of how many are excited.

Refine each color into $O((m+1)^2)$ subcolors with spacing greater than $4m+20$. A connected repair touching at most $m$ vertices cannot reach another target of the same subcolor. Thus either the entire orbit lies in $U_{W,m}$, in which case we charge its squared norm once, or each active target admits a cheap repair. Appendix~\ref{app:ms-borrow-proof} proves the projection comparison and bounds the cost of the latter repairs by $e^{C_2m}\mathcal E_{4,W^+}(f)$.

\subsection{Local decomposition and branching soft killing inside \texorpdfstring{$W^+$}{W+}}\label{sec:ms-softkill}

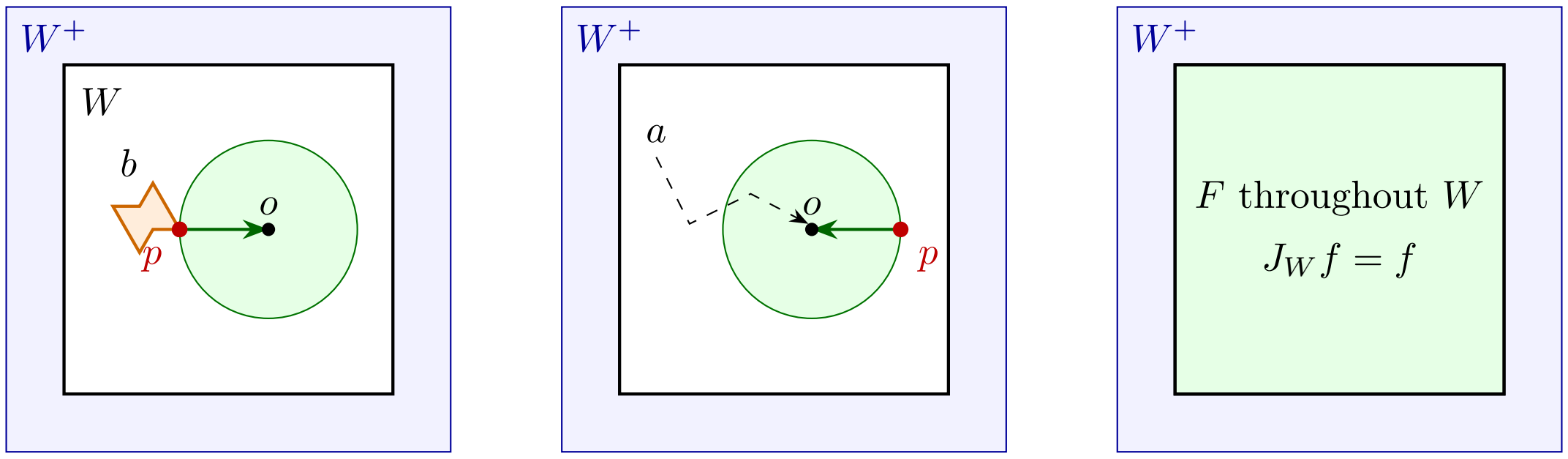
\begin{figure}[htbp]
\centering
\resizebox{0.88\textwidth}{!}{%
\begin{tikzpicture}[>=Stealth,font=\small]
\foreach \x/\name in {0/{(A) Single butterfly},5/{(B) First mismatch},10/{(C) Frozen window}}{
  \begin{scope}[xshift=\x cm]
    \draw[blue!60!black,fill=blue!5] (-2,-2) rectangle (2,2);
    \draw[thick,fill=white] (-1.48,-1.48) rectangle (1.48,1.48);
    \node[blue!60!black] at (-1.57,1.74) {$W^+$};
    \node at (0,-2.36) {\name};
  \end{scope}
}
\foreach \x/\p in {0.36/-0.44,5.25/6.05}{
  \draw[green!45!black,fill=green!10] (\x,0) circle (0.8cm);
  \draw[->,green!40!black,thick] (\p,0)--(\x,0);
  \fill (\x,0) circle (1.7pt) node[above] {$o$};
  \fill[red!75!black] (\p,0) circle (2pt);
}
\node[red!75!black,below left=1pt] at (-0.44,0) {$p$};
\node[red!75!black,below right=1pt] at (6.05,0) {$p$};
\node at (-1.14,1.15) {$W$};
\draw[orange!80!black,thick,fill=orange!14]
  (-0.92,0)--(-0.80,-0.208)--(-0.68,0)--(-0.44,0)--
  (-0.56,0.208)--(-0.68,0.416)--(-0.80,0.208)--(-1.04,0.208)--cycle;
\fill[red!75!black] (-0.44,0) circle (2pt);
\node at (-0.90,0.60) {$b$};
\draw[dashed,->] (3.85,0.65) node[above] {$a$} -- (4.15,0.05)--(4.7,0.32)--(5.22,0.05);
\draw[thick,fill=green!10] (8.52,-1.48) rectangle (11.48,1.48);
\node[align=center] at (10,0) {$F$ throughout $W$\\[4pt] $J_Wf=f$};
\end{tikzpicture}%
}
\caption{Three ways a costly repair can arise in $W\subset W^+$ (schematic). In (A) the mismatch $p$ lies on the butterfly; in (B) a walk from $a$ locates a disk with a first mismatch on its boundary. Both give inward transport from $p$. In (C) the sum of the restricted squared norms is at most $\mathcal V(n')-\mathcal V(n)$.}
\label{fig:ms-telescoping}
\end{figure}

To estimate $\mathbb E_{\mu_s}[\1_{U_{W,m}}|u|^2]$ in~\eqref{eq:ms-borrow}, note that for $m\ge R_B$, any active target $t\in\Moves(W)$ with $v_t^{W^+}(\sigma)>m$ must be a butterfly $b$ (Proposition~\ref{prop:ms-t-repair}); picking $a\in b\cap W$ and $r:=\lfloor c_1 m\rfloor$ ($16 c_1\le c_B$), Proposition~\ref{prop:ms-b-rigid} pins $\sigma$ to some planar template $F$ or $F^b$ on all full stars of $B_{16r}(a)\subset W^+$. This partitions $U_{W,m}$ into three exhaustive geometric cases (Figure~\ref{fig:ms-telescoping}):
\begin{itemize}[itemsep=1pt,topsep=2pt]
\item \textbf{Case~(A) (Single-$B$ frozen core in $W^+$):} $\sigma$ agrees with $F^b$ on $B_{16r}(a)\subset W^+$. Shifting to $o:=a+3re_1$ gives a nearest non-$F$ star $p\in b$ at distance $R:=|p-o|\in[3r-\operatorname{diam}(b),3r]$ with $B^\circ(o,R)$ purely $F$.
\item \textbf{Case~(B) (Empty $F$-disk, $W$ not wholly frozen):} $\sigma$ agrees with $F$ on $B_{16r}(a)$, while some vertex $y\in W$ differs from $F$. Walking along a $1$-Lipschitz path in $W$ from $a$ to $y$ locates a first vertex $o\in W$ whose distance $R=|p-o|$ to the nearest non-$F$ star $p$ drops into $[2r,2r+1)$, keeping $B^\circ(o,R)\cup B_{C_{\rm seed}}(p)\subset W^+$.
\item \textbf{Case~(C) (Wholly frozen inner window $D_W$):} Every vertex of $W$ has its full star matching a single planar template $F$.
\end{itemize}

\begin{lemma}[Branching soft killing of Cases~(A) and~(B)]\label{lem:ms-local-decomp}
There exist absolute constants $C_3, c_3>0$ such that for all sufficiently large $n\le L/5$, $m=\lceil K\sqrt{\log n}\rceil$ (with $C_1 m\le\lceil D\log n\rceil$), and every $f\in L^2(\PM_s)$, letting $u:=(I-J_{W^+})f$ and letting $D_W$ be the event of Case~(C),
\begin{equation}\label{eq:ms-softkill}
 \mathbb E_{\mu_s}\bigl[\1_{U_{W,m}}|u|^2\bigr]
 \le C_3\,\mathcal E_{4,W^+}(f)
   + C_3 n^2 e^{-c_3 m^2}\|u\|_{L^2(\mu_s)}^2
   + \mathbb E_{\mu_s}\bigl[\1_{D_W}|(J_W-J_{W^+})f|^2\bigr].
\end{equation}
\end{lemma}

In Case~(C), $J_W f=f$ pointwise, which gives the last term of~\eqref{eq:ms-softkill}. In Cases~(A) and~(B), start at the mismatch $p$ and create an interior butterfly source. There is room for $J\asymp r^2$ disjoint slots in the disk. At each slot a fair coin decides whether to route a copy there or leave it empty. Each route restores the source and the intervening corridor (Proposition~\ref{prop:ms-seeding} and Certificate~\ref{cert:ms-branching}).

Why does this help at an \emph{intermediate} flip? Given the root, a bounded local code and the step within stage $j$, we can reverse the current stage and read the earlier choices from the occupied slots (Figure~\ref{fig:ms-branching}). Thus a flip that writes the $j$th bit carries the probability $2^{-j}$ of one prefix, rather than the sum over all prefixes. The possible roots and steps, together with the path length, cost only $O((j+1)^2)$. Cauchy--Schwarz with weights $2^{-j/3}$ leaves a summable load $O((j+1)^2 2^{-2j/3})$. At the leaves, $O(n^2)$ possible roots and the factor $2^{-J}$ give the second term of~\eqref{eq:ms-softkill} (Appendix~\ref{app:ms-softkill-proof}).

\begin{figure}[htbp]
\centering
\resizebox{0.97\textwidth}{!}{%
\begin{tikzpicture}[>=Stealth, every node/.style={font=\footnotesize}]
  \begin{scope}[xshift=0cm]
    \draw[green!45!black, fill=green!6, thick] (2.35,2.0) circle (2.25cm);
    \node[green!40!black, font=\scriptsize] at (2.35,4.48) {$B^\circ(o,R)$};
    \fill[red!75!black] (0.50,0.73) circle (2.8pt) node[below left=1pt, font=\scriptsize] {$p$};
    \draw[->, thick, red!70!black] (0.57,0.79) -- (1.10,1.18);
    \fill[orange!85!black] (1.16,1.22) circle (3.0pt);
    \node[orange!70!black, font=\scriptsize, below right=-1pt] at (1.14,1.14) {source};
    \draw[blue!65!black, very thick] (1.16,1.22) -- (1.16,3.22);
    \node[blue!65!black, font=\scriptsize, rotate=90, above=1pt] at (1.09,2.28) {main ($H{=}0$)};
    \foreach \y in {1.62, 2.32, 3.02}{
      \draw[blue!55!black, thick, dashed] (1.16,\y) -- (3.46,\y);
    }
    \foreach \x/\y/\state in {
      1.75/1.89/one, 2.45/1.89/zero, 3.15/1.89/future,
      1.75/2.59/zero, 2.45/2.59/active, 3.15/2.59/future,
      1.75/3.29/future, 2.45/3.29/future, 3.15/3.29/future}{
      \def\sone{one}\def\szero{zero}\def\sact{active}
      \ifx\state\sone
        \draw[orange!80!black, fill=orange!35, thick] (\x-0.15,\y-0.11) rectangle (\x+0.15,\y+0.11);
        \node[font=\tiny\bfseries, orange!60!black] at (\x,\y) {$1$};
      \else\ifx\state\sact
        \draw[orange!85!black, fill=orange!45, very thick] (\x-0.15,\y-0.11) rectangle (\x+0.15,\y+0.11);
        \node[font=\tiny\bfseries, orange!55!black] at (\x,\y) {$1$};
      \else\ifx\state\szero
        \draw[black!55, fill=white, dashed] (\x-0.15,\y-0.11) rectangle (\x+0.15,\y+0.11);
        \node[font=\tiny, black!60] at (\x,\y) {$0$};
      \else
        \draw[black!28, fill=black!3, dotted] (\x-0.15,\y-0.11) rectangle (\x+0.15,\y+0.11);
      \fi\fi\fi
    }
    \draw[->, very thick, orange!80!black] (1.16,2.32) -- (2.45,2.32) -- (2.45,2.47);
    \draw[<->, thin, black!65] (3.46,1.89) -- (3.46,2.59) node[midway, right=1pt, font=\tiny] {$P_{\rm grid}$};
    \draw[<->, thin, blue!65!black] (3.46,2.70) -- (3.46,3.02) node[midway, right=1pt, font=\tiny] {$\Delta_{\rm clear}$};
    \node[anchor=north, align=center] at (2.35,-0.52) {(a) $J=\ell^2\asymp r^2$ offset slots\\ inside $B^\circ(o,R)$ (shell order; dotted = future)};
  \end{scope}

  \begin{scope}[xshift=6.0cm]
    \node[draw=orange!75!black, fill=orange!12, rounded corners=3pt, thick, align=center, minimum width=3.1cm, minimum height=0.85cm] (edge) at (1.95,3.45)
      {Stage-$j$ flip $e=(\tau,\tau^\lozenge)$\\ {\scriptsize $+\,(p,\text{frame},\text{seed},\text{step})$}};
    \node[draw=blue!65!black, fill=blue!8, rounded corners=3pt, thick, align=center, minimum width=3.1cm, minimum height=0.78cm] (prev) at (1.95,2.00)
      {Reverse stage-$j$ prefix\\ $\Longrightarrow\ \sigma_{j-1}(\omega)$};
    \node[draw=green!50!black, fill=green!10, rounded corners=3pt, thick, align=center, minimum width=3.5cm, minimum height=0.88cm] (read) at (1.95,0.50)
      {Read untouched slots $1,\dots,j{-}1$\\ $\Longrightarrow$ unique $(\omega_1,\dots,\omega_{j-1})$ \& $\sigma$};
    \draw[->, very thick, black!70] (edge) -- (prev);
    \draw[->, very thick, black!70] (prev) -- (read);
    \node[draw=red!60!black, fill=red!6, rounded corners=3pt, align=center, font=\scriptsize, inner sep=5pt] (wt) at (6.05,2.00)
      {Stage-$j$ flip ($\omega_j{=}1$):\\ prefix prob.\ $2^{-j}$\\ $\times\,O((j+1)^2)$ codes\\ $\times\,a_j^{-1}=2^{j/3}$\\[3pt] $\sum_j (j+1)^2 2^{-2j/3}<\infty$};
    \draw[->, thick, red!60!black, dashed] (read.east) -| (wt.south);
    \node[anchor=north, align=center] at (3.75,-0.52) {(b) Unique decoding from intermediate flips\\ shares load across $2^J$ leaf paths};
  \end{scope}
\end{tikzpicture}%
}
\caption{Branching defect-writing protocol (Lemma~\ref{lem:ms-local-decomp}). (a) From the nearest mismatch $p$, an interior butterfly source routes copies along main and row corridors into $J=\ell^2$ offset slots (pitch $P_{\rm grid}$, corridor-to-slot clearance $\ge\Delta_{\rm clear}$) in square-shell order according to independent coins $\omega\in\{0,1\}^J$; dotted boxes mark later shells not yet visited while writing $(2,2)$. (b) At any stage-$j$ flip ($\omega_j=1$), reversing the current prefix exposes the earlier written slots, uniquely recovering $(\omega_1,\dots,\omega_{j-1})$ and the source $\sigma$ with full prefix weight $2^{-j}$.}
\label{fig:ms-branching}
\end{figure}

\subsection{Deterministic telescoping, sine-bell lower bound, and proof of Theorem~\ref{thm:ms-gap}}\label{sec:ms-stopping}

For each translate, $J_{W_z^+}\le J_{W_{z,n}}$ gives an orthogonal decomposition. Summing it and reindexing the outer windows by the torus translation $z\mapsto z-d_n(1,1)$ gives
\[
 \sum_z\|(J_{W_{z,n}}-J_{W_z^+})f\|^2
 =\sum_z\left(\|(I-J_{W_z^+})f\|^2-\|(I-J_{W_{z,n}})f\|^2\right)
 = \mathcal V(n')-\mathcal V(n).
\]
Each lozenge lies in at most $(n')^2\le4n^2$ enlarged windows. Combining Lemmas~\ref{lem:ms-borrow} and~\ref{lem:ms-local-decomp} and summing over translations therefore gives
\begin{equation}\label{eq:ms-onestep}
 \mathcal V(n) \le B_n E + b_n\bigl(\mathcal V(n')-\mathcal V(n)\bigr) + h_n \mathcal V(n'),
\end{equation}
where $B_n:=C_4(K) n^2 e^{C_4(K)\sqrt{\log n}}$, $b_n:=C_0 K^2\log n$, and $h_n:=C_0 K^2 n^2(\log n)e^{-c_4 K^2\log n}$ for absolute constants $C_0,c_4>0$.

Choosing $K$ large enough that $c_4 K^2>4$ makes $h_n=o(n^{-1})$ for all $n\ge n_*(K)$. Rearranging~\eqref{eq:ms-onestep} gives
\[
 \mathcal V(n)\le \frac{B_n}{1+b_n}E + (1-\eta_n)\mathcal V(n'),\qquad
 \eta_n:=\frac{1-h_n}{1+b_n}\asymp\frac{1}{\log n}.
\]
Because the step growth $\frac{n'}{n}-1=O(\frac{\log n}{n})$ is strictly smaller than the contraction rate $\eta_n$, the explicit super-solution $G_n:=C_5 n^2 e^{C_6\sqrt{\log n}}$ obeys $G_{n'}/G_n\le 1+\eta_n/4$ and $B_n/(1+b_n)\le\frac12\eta_n G_n$ for all $n\ge n_*$. Subtracting $G_n E$ therefore contracts the excess at every step:
\begin{equation}\label{eq:ms-contract}
 \mathcal V(n) - G_n E \le (1-\eta_n)\bigl(\mathcal V(n') - G_{n'} E\bigr).
\end{equation}
At this point the coarse gap has just one job: after subtracting the kernel component of $f$, it bounds the terminal variance by $O(N^2 E)$. Starting at $n\le L/8$, the contraction accumulated on the way to $L/5$ makes this contribution negligible. To see why this rules out a slow mode, we next localize the energy of an eigenfunction with a smooth weight that vanishes at the window boundary.

\begin{lemma}[Sine-bell low-scale local variance bound]\label{lem:ms-lower-Fn}
Let $H^{(4)}=-\Lgen_4=\sum_\lozenge h_\lozenge$ with $h_\lozenge:=\Pi_\lozenge-F_\lozenge$ ($h_\lozenge^2=2h_\lozenge$), and write $E:=\langle f,H^{(4)}f\rangle$. For every integer $n\ge 4$ with $4(n+4)<\min(L_1,L_2)$ and every nonzero $f\in\ell^2(\PM_s)$ with $E>0$, setting $\mathcal V(n+2)=\sum_z\|(I-J_{W_{z,n+2}})f\|^2$,
\begin{equation}\label{eq:ms-sine-bell}
 \frac{\mathcal V(n+2)}{(n+2)^2} \ge \frac{\kappa_n E^2}{\|H^{(4)}f\|^2 + \beta_n E},\qquad
 \kappa_n:=\frac{64}{\pi^4}\frac{n^2}{(n+2)^2},\qquad
 \beta_n:=\frac{19\pi^2}{2n^2}.
\end{equation}
In particular, if $H^{(4)}f=\gamma_4 f$ with $0<\gamma_4\le n^{-2}$, then $\mathcal V(n+2)\ge c_0(n+2)^4 E$ for an absolute constant $c_0>0$.
\end{lemma}

Weighting $h_\lozenge$ inside $W_z$ by the sine-bell profile $\varphi(x,y)=\sin(\pi x/n)\sin(\pi y/n)$ gives $D_z J_{W_z}=0$ and $\int D_z\,dz=(4n^2/\pi^2)H^{(4)}$. In the expansion of $\int D_z^2\,dz$ only the eight neighbors whose common vertex set with the lozenge is exactly the two endpoints of one edge can contribute a negative anticommutator. The resulting localization cost is at most $\beta_n H^{(4)}$ (Appendix~\ref{app:ms-stopping-proof}).

\begin{proposition}[Fixed-scale deterministic telescoping bound]\label{prop:ms-det-telescope}
There exist absolute constants $C_7,C_8>0$ such that for every aspect-ratio bound $\kappa_0\ge1$ there is a threshold $L_{\rm MS}(\kappa_0)$ with the following property. On every even-area torus with $\max(L_1,L_2)/L\le\kappa_0$ and $L\ge L_{\rm MS}(\kappa_0)$, for every $f\in\ell^2(\PM(\T_{L_1,L_2}))$ and every integer $1\le n\le L/8$,
\begin{equation}\label{eq:ms-det-telescope}
 \sum_{z\in\T_{L_1,L_2}}\bigl\|(I-J_{W_{z,n}})f\bigr\|_{\ell^2}^2
 \le C_7\,n^2 e^{C_8\sqrt{\log(2+n)}}\langle f, H^{(4)} f\rangle_{\ell^2}.
\end{equation}
\end{proposition}

\begin{proof}[Proof of Proposition~\ref{prop:ms-det-telescope} and Theorem~\ref{thm:ms-gap}]
Every sector $\PM_s$ is invariant under $H^{(4)}$ and $J_{W_{z,n}}$, and by Theorem~\ref{thm:ms-branches}(a) every vector in $\ker H^{(4)}$ (the four liquid uniform states $\psi_s^{(4)}$ and every descending frozen singleton) is annihilated by $I-J_{W_{z,n}}$. Subtracting the orthogonal projection onto $\ker H^{(4)}$ and splitting $f$ into real and imaginary parts on each sector reduces~\eqref{eq:ms-det-telescope} to real-valued $f\in L^2(C_s)$ with $\mathbb E_{\mu_s}[f]=0$ (zero on $\PM_s\setminus C_s$).

Let $n_*$ be large enough that~\eqref{eq:ms-contract} holds for all $n\ge n_*$ with $n'\le L/4$. For any $n\in[n_*,L/8]$, iterating~\eqref{eq:ms-contract} along $n_0=n$, $n_{k+1}=n_k+2\lceil D\log n_k\rceil$ until the first index $K_*$ with $n_{K_*}\ge L/5$ (still $<L/4$ for large $L$) yields
\[
 \mathcal V(n) - G_n E \le \Bigl(\prod_{k=0}^{K_*-1}(1-\eta_{n_k})\Bigr)\bigl(\mathcal V(n_{K_*})-G_{n_{K_*}}E\bigr)
 \le \exp\Bigl(-c'\frac{L}{\log^2 L}\Bigr) \mathcal V(n_{K_*}).
\]
By Proposition~\ref{prop:ms-coarse} and bounded aspect ratio ($N\le\kappa_0 L^2$), $\mathcal V(n_{K_*})\le N\|f\|_{L^2(\mu_s)}^2\le c_{\rm c}^{-1}N^2 E\le c_{\rm c}^{-1}\kappa_0^2 L^4 E$. For $L\ge L_{\rm MS}(\kappa_0)$, $c_{\rm c}^{-1}\kappa_0^2 L^4\exp(-c'L/\log^2 L)\le 1$, so $\mathcal V(n)\le (G_n+1)E$, proving~\eqref{eq:ms-det-telescope} for $n_*\le n\le L/8$. For $1\le n<n_*$, nesting $I-J_{W_{z,n}}\le I-J_{W_{z,n_*}}$ yields~\eqref{eq:ms-det-telescope} after adjusting $C_7$.

Only the threshold on $L$ in the terminal estimate depends on $\kappa_0$: $K,D,n_*$ and the constants in $G_n$ were fixed by the local inequalities. Thus $C_7,C_8$ are absolute. Choose $n^\dagger\ge n_*+2$ independently of $\kappa_0$ so that $(n^\dagger)^2>(C_7/c_0)e^{C_8\sqrt{\log(2+n^\dagger)}}$, then increase $L_{\rm MS}(\kappa_0)$ to at least $8n^\dagger$. This ensures both $n^\dagger\le L/8$ and $4(n^\dagger+2)<L$. By Lemma~\ref{lem:ms-lower-Fn} at parameter $n^\dagger-2$, an eigenfunction on $C_s$ with positive eigenvalue at most $(n^\dagger-2)^{-2}$ would obey
\[
 \mathcal V(n^\dagger) \ge c_0 (n^\dagger)^4 E.
\]
This contradicts~\eqref{eq:ms-det-telescope}. Thus $g_*=(n^\dagger-2)^{-2}$ works in every liquid branch. The remaining components are frozen singletons by Theorem~\ref{thm:ms-branches}(a), so they add only zero eigenvalues.
\end{proof}

For the continuous-time dynamics on $C_s$, this also bounds the time to mix from any initial liquid covering. The $L^2$ contraction and Cauchy--Schwarz give total variation distance at most $\frac12\sqrt{|C_s|-1}\,e^{-g_*t}$ at time $t$. Since $|C_s|\le6^N$, the mixing time at fixed accuracy is $O(N)$. The same argument applies to the reference process on a whole sector by Theorem~\ref{thm:main}.

%% file: sec13_ms_liquid.tex
\section{The liquid phase for \texorpdfstring{$V<t$}{V < t}}\label{sec:ms-liquid}

A frozen covering has energy zero for every $V$. For $V>t$ each active lozenge costs energy, so a frozen covering is a ground state whenever it fits on the torus. For $V<t$ the liquid gains energy on a positive density of lozenges. Even a detuning of order $1/N$ can therefore move a liquid excitation past the frozen level.

The harder question is whether the gap \emph{within} the liquid survives an extensive perturbation. A locally frozen region has zero RK energy, so this energy cannot control the magnitude of its shift relative to the liquid. But the shift is upward. A lower bound on the gap need only control the part of the perturbation that lowers energies.

\begin{theorem}[Standard MS model: $\Z_2$ liquid phase for $V<t$]\label{thm:ms-liquid-phase}
Fix $\kappa_0\ge 1$ and $t>0$. There exist constants $\delta,a,g,c,C>0$ and $L_*$ (depending only on $\kappa_0$) such that for every even-area torus $\T_{L_1,L_2}$ with $\max(L_1,L_2)/\min(L_1,L_2)\le\kappa_0$, $L\ge L_*$, and every $0<\lambda=(t-V)/t<\delta$:
\begin{enumerate}[label=(\alph*)]
\item Each topological sector has a unique liquid ground state; these four states form the lowest four eigenstates of $H_{\rm MS}(t,V)$ and satisfy
\[
 E_4-E_1\le C t\,e^{-cL},\qquad E_5-E_4\ge t\min\bigl\{g,\,a\lambda N\bigr\},
\]
so $E_5-E_4\ge tg$ whenever $\#F_{\rm descend}=0$ or $N\ge g/(a\lambda)$.
\item For fixed $0<\lambda<\delta$ and sufficiently large $L$, a two-segment uniformly gapped quasi-local Hamiltonian path joins $H_{\rm MS}(t,V)$ to $H^{(4,6,8)}=tH_{\boldsymbol 1}$. The infinite-plane liquid ground state carries $\operatorname{Rep}D(\Z_2)$ braiding on the transported net, and its irreducible representations satisfying the strict cone criterion on the geometric net are exhausted by the four sectors $\{1,e,m,em\}$.
\item Embedding $H_{\rm MS}(t,V)$ into the edge-qubit space $(\C^2)^{\otimes E}$ via $+U\sum_v\1_{\{N_v\neq 1\}}$ for any fixed $U>0$ preserves (a)--(b) for $0<\lambda<\delta_U$ and $L\ge L_{*,U}$, with fifth-eigenvalue gap at least $\min\{tg,\,ta\lambda N,\,U/2\}$. Moreover, the uniform liquid branch gap and exponential splitting extend to every non-positive lozenge profile $D=-\sum_\lozenge a_\lozenge\Pi_\lozenge$ with $0\le a_\lozenge\le 1$.
\end{enumerate}
\end{theorem}

\subsection{Frozen-region energy cost and the finite-size crossover}\label{sec:ms-liquid-frozen}

Measure energies in units of $t$, so $H(\lambda)=H^{(4)}-\lambda A$. Each of the $N/2$ dimers belongs to at most two active lozenges and each active lozenge uses two dimers, hence $0\le A\le N/2$. Both terms preserve each liquid branch and annihilate every frozen covering. For $\lambda>0$ the unperturbed liquid state $\psi_s^{(4)}$ gives the variational bound
\begin{equation}\label{eq:ms-liquid-var}
 e_s(\lambda):=\inf\operatorname{spec}\bigl(H(\lambda)|_{\ell^2(C_s)}\bigr)
 \le -\lambda\,\langle\psi_s^{(4)}, A\psi_s^{(4)}\rangle
 \le -a\lambda N,
\end{equation}
with $a=\frac{1}{3757}>0$ (Appendix~\ref{app:ms-liquid-frozen}: averaging Proposition~\ref{prop:ms-planting} over $17\times 17$ windows $Q_u$ gives $\langle\psi_s,A\psi_s\rangle\ge aN$, and removing the $f_s\le 12$ frozen states with $A=0$ only increases the mean).

\begin{remark}[Finite-size crossover between staggered singletons and liquid excitations]\label{rem:ms-finite-check}
Consider sufficiently large tori of bounded aspect ratio supporting frozen singletons. Write $D_s$ and $M_s$ for the degree and adjacency matrices of the liquid flip graph. Congruence by $D_s^{-1/2}$ preserves the number of negative eigenvalues and gives
\[
 D_s^{-1/2}H(\lambda)|_{C_s}D_s^{-1/2}
 =I-D_s^{-1/2}M_sD_s^{-1/2}-\lambda I.
\]
Thus $E_5=0$ for $0<\lambda\le\lambda_\times:=\min_s\lambda_2(I-D_s^{-1/2}M_sD_s^{-1/2})$, and $E_5<0$ above this threshold. Theorem~\ref{thm:ms-gap} and $d_{\max}\le N/2$ give $\lambda_\times\ge2g_*/N$.

For the reverse bound, let $\pi$ be uniform on $C_s$ and $\nu=d\pi/\pi(d)$ its degree-biased law. Both periods are even, so translations preserve the sector. The three directional edge densities under $\nu$ sum to $1/2$. An edge in the most occupied direction therefore has occupation probability in $[1/6,1/2]$ and variance at least $5/36$. Its indicator has unit-rate Dirichlet energy at most two, while $\pi(d)\ge aN$ by~\eqref{eq:ms-liquid-var}. The normalized Rayleigh quotient is at most $2/(\pi(d)\,5/36)$, giving $\lambda_\times=\Theta(N^{-1})$. Figure~\ref{fig:aniso-ltqo-vt}(b) illustrates the analogous crossing with heat-bath rates.
\end{remark}

The same energy competition takes place inside a large island. Keep the dimers crossing its boundary fixed and replace the interior by the uniform RK state. The energy gain from activity scales with the area, whereas only terms meeting the boundary can oppose the replacement. Appendix~\ref{app:ms-liquid-frozen} turns this comparison into an amplitude bound by a weighted Sylvester equation.

Write $E_s(\lambda)=\inf\operatorname{spec}(H(\lambda)|_{\ell^2(\PM_s)})=e_s(\lambda)$ for $\lambda>0$. For a contractible box $\Lambda_0$ set $H^{(4)}_{\rm in}=\sum_{\lozenge\subset\Lambda_0}h_\lozenge$ and $a_{\Lambda_0}=\sum_{\lozenge\subset\Lambda_0}\Pi_\lozenge$.

\begin{proposition}[Suppression of macroscopic low-activity islands]\label{prop:ms-frozen-penalty}
For $0<\lambda\le1$ and every contractible box $\Lambda_0$ with $C|\partial\Lambda_0|\le\frac14 a\lambda|\Lambda_0|$, low-energy sector states in $Q_{\Lambda_0}:=\1_{(-\infty,E_s(\lambda)+a\lambda|\Lambda_0|/8]}(H(\lambda)|_{\ell^2(\PM_s)})$ satisfy
\[
 H(\lambda)|_{\ell^2(\PM_s)}-E_s(\lambda)\ge H^{(4)}_{\rm in}-\lambda a_{\Lambda_0} + a\lambda|\Lambda_0| - C|\partial\Lambda_0|,\qquad
 \bigl\|\1_{\{a_{\Lambda_0}\le a|\Lambda_0|/4\}}Q_{\Lambda_0}\bigr\|\le C\lambda^{-1}e^{-c\sqrt{\lambda}\,|\Lambda_0|}.
\]
\end{proposition}

\subsection{One-sided quantum stability}\label{sec:ms-liquid-bootstrap}

Consider any spatially inhomogeneous non-positive lozenge profile
\[
 H(u):=H^{(4)} + u D,\qquad D=\sum_p d_p,\qquad d_p:=-a_p\Pi_p\le 0,\quad 0\le a_p\le 1,
\]
where $p$ ranges over lozenges and $0\le u\le\delta$.

We need a lower bound relative to the liquid energy. Because a locally frozen filling can cost energy relative to the liquid even though its RK energy vanishes, we retain such fillings in a frozen-augmented comparison projector $P_W^\star$ and estimate only the part of the perturbation that can lower the energy.

For any contractible square $W=W_{z,n}$ and any admissible exterior crossing word $w$, let $\Omega_W^w$ be the ordinary matching fiber with uniform vector $v_w$, and let $\mathcal F(W,w)\subset\Omega_W^w$ be the set of fillings whose full vertex star at every vertex of $W$ agrees with a single planar period-$4$ staggered template $F$ compatible with $w$ ($|\mathcal F(W,w)|\le 12$). Define
\begin{equation}\label{eq:ms-Pstar-def}
 P_W^\star(w):=\operatorname{proj}\operatorname{span}\bigl\{v_w,\ |d\rangle:\ d\in\mathcal F(W,w)\bigr\},\qquad
 P_W^\star:=\bigoplus_w P_W^\star(w).
\end{equation}
Because every filling in $\mathcal F(W,w)$ is a pure-lozenge singleton in $W$, we have $P_W^o\le P_W^\star\le J_W$, reverse nesting $P_{W^+}^\star\le P_W^\star$ ($W\subset W^+$), and every vector in $\ker H^{(4)}$ lies in $\operatorname{ran}P_W^\star$ (each $\psi_s^{(4)}$ is a linear combination of $\psi_s\in\operatorname{ran}P_W^o$ and descending frozen singletons in $\operatorname{ran}P_W^\star$).

\begin{lemma}[Translation-summed quadratic-form bound for $P_W^\star$]\label{lem:ms-pstar-form}
Fix $\kappa_0\ge 1$. On every large bounded-aspect-ratio even-area torus $\T_{L_1,L_2}$ and every $1\le n\le L/8$, the operator inequality
\begin{equation}\label{eq:ms-pstar-form}
 \sum_{z\in\T_{L_1,L_2}}\bigl(I-P_{W_{z,n}}^\star\bigr)
 \le C\,n^2 e^{C\sqrt{\log(2+n)}}\,H^{(4)}
\end{equation}
holds on the full dimer Hilbert space $\mathcal H_{\T_{L_1,L_2}}$.
\end{lemma}

The order $P_W^\star\le J_W$ goes the wrong way for deducing this bound from Proposition~\ref{prop:ms-det-telescope}. Instead we return to its proof. For $u=(I-P_{W^+}^\star)f$, nesting and $P_W^o\le P_W^\star$ give $\|(I-P_W^\star)f\|\le\|(I-P_W^o)u\|$, while $P_{W^+}^\star\le J_{W^+}$ gives $\mathcal E_{4,W^+}(u)=\mathcal E_{4,W^+}(f)$. These are the only projection estimates needed for the repairs and branching paths. On a wholly frozen window $P_W^\star f=f$ pointwise, so the remaining contribution is bounded by $\mathcal V^\star(n')-\mathcal V^\star(n)$ as before (Appendix~\ref{app:ms-liquid-pstar}).

Having isolated locally frozen fillings in $P_W^\star$, we rotate the perturbed ground space by a sign-preserving spectral flow. Let $[0,u_{\max}]\subset[0,\delta]$ be the maximal initial interval on which each liquid branch $C_s$ has a simple ground state with gap at least $g_*/2$, initialized at $u=0$ by Theorem~\ref{thm:ms-gap}. Write $\Pi_{{\rm MS},s}(u)$ for the branch ground projection and $\Pi_{{\rm MS},s}:=\Pi_{{\rm MS},s}(0)$; since each $d_p$ acts block-diagonally on every branch, the flow decouples across branches and frozen singletons. To remove transitions across the branch gap while preserving the sign of $d_p$, we average with an even nonnegative Gevrey filter satisfying
\begin{equation}\label{eq:ms-gevrey-w}
 0\le w(t)\le Ce^{-c\sqrt{|t|}},\qquad \int_\R w(t)\,dt=1,\qquad
 \operatorname{supp}\widehat w\subset(-\gamma,\gamma),\quad \gamma<g_*/2.
\end{equation}
Appendix~\ref{app:ms-liquid-flow} constructs this filter and the quasi-local flow $\mathcal U_u$~\cite{BMNS12,NSY22}, which transports $\Pi_{{\rm MS},s}$ to $\Pi_{{\rm MS},s}(u)$ and gives
\begin{equation}\label{eq:ms-flow-Xp}
 \mathcal U_u^* H(u) \mathcal U_u = H^{(4)} + \sum_p X_p(u),\qquad
 -ua_p I\le X_p(u)\le 0,\qquad [X_p(u),\Pi_{{\rm MS},s}]=0.
\end{equation}
To preserve exact inactivity on a frozen patch, construct $X_{p,R}$ by running the same flow with only the bare terms contained in $B_R(p)$, rather than truncating the dressed operator afterwards. Every retained term annihilates a locally frozen filling, so $X_{p,R}$ does too, and
\begin{equation}\label{eq:ms-openball-err}
 \|X_p(u)-X_{p,R}\|\le C u a_p F(R),\qquad F(R)=e^{-c\sqrt{R}}.
\end{equation}

To isolate the one-sided energy drop relative to the liquid, subtract the common liquid mean $c_p:=\frac14\Tr(\Pi_{\rm MS}X_p)\le0$ before taking either negative part:
\[
 Z_p:=(X_p-c_pI)_-,\qquad Z_{p,R}:=(X_{p,R}-c_pI)_-.
\]
On a frozen filling the centered local term has eigenvalue $-c_p\ge0$, so $Z_{p,R}$ vanishes there---this is precisely where the sign of the detuning enters. Taking the negative part weakens the decay in~\eqref{eq:ms-openball-err} to $\sqrt{F(R)}$ while preserving the linear factor $ua_p$ (Appendix~\ref{app:ms-liquid-boot}).

Center $\widetilde W=\widetilde W_{p,n}$ of side $2n+1$ at an anchor vertex of $p$, with $1\le n\le\lfloor L/18\rfloor$ and $R=\lfloor\eta'n\rfloor$ for small $\eta'>0$. Torus LTQO on the liquid states (Theorem~\ref{thm:ms-branches}(c)), their closeness to the reference states, and Lemma~\ref{lem:thick-buffer} control $Z_{p,R}$ on $P_{\widetilde W}^o$. Adding the frozen directions costs at most $\sqrt{13}$: in a fiber with $k\le12$ frozen templates and at least one other filling, the uniform vector has squared mass at least $1/(k+1)$ outside their span, whereas if there is no other filling, $Z_{p,R}$ vanishes on the whole fiber. Thus
\begin{equation}\label{eq:ms-gram13}
 \|Z_{p,R}P_{\widetilde W}^\star\|\le\sqrt{13}\,\|Z_{p,R}P_{\widetilde W}^o\|
 \le Cua_p F_1(n),\qquad F_1(n)=O(e^{-c\sqrt n}).
\end{equation}

Telescoping the compressions of $Z_{p,R}$ to the complement of $P_{\widetilde W}^\star$ across scales $n$ closes the bootstrap. By nesting, each increment annihilates the comparison space of the larger square, and by~\eqref{eq:ms-gram13} and the truncation bound its norm decays fast enough to sum against the cost in Lemma~\ref{lem:ms-pstar-form}. Appendix~\ref{app:ms-liquid-boot} obtains
\begin{equation}\label{eq:ms-rel-form}
 0\le \sum_p Z_p \le b_0 u\,H^{(4)} + r I,\qquad r=O(uN e^{-c\sqrt L}).
\end{equation}
After subtracting $\sum_p c_p$, the rotated Hamiltonian is therefore at least $(1-b_0u)H^{(4)}-rI$, while each liquid ground energy is within $O(uN e^{-c\sqrt L})$ of zero by torus LTQO. Taking $b_0\delta\le1/4$ and $L\ge L_*$ large improves the assumed branch gap from $g_*/2$ to more than $5g_*/8$. Continuity gives $u_{\max}=\delta$ uniformly over the profiles.

The uniformity in the profile lets us switch on the perturbation first near a probe and then far away, as in Proposition~\ref{prop:exp-bandwidth}. Since $\dot H$ never couples different branches or couples a branch to a frozen state, the branchwise version of Lemma~\ref{lem:gaussian-transport} (Lemma~\ref{lem:ms-branch-gaussian}) sharpens the liquid splitting to $E_4^{\rm liq}-E_1^{\rm liq}\le Ct e^{-cL}$ after restoring $t$.

In a block with defect set $S$ we set $P_W^\star=0$ whenever $W$ meets $S$. Only $O(n^2|S|)$ enlarged windows meet a defect, and the penalty $U|S|$ pays for them. Appendix~\ref{app:ms-liquid-star} shows that for sufficiently small detuning at fixed $U>0$ this leaves at least $U/2$ above $E_4^{\rm liq}$ in every defect block.

\subsection{Two-segment quasi-local path to \texorpdfstring{$H^{(4,6,8)}$}{H(4,6,8)} and proof of Theorem~\ref{thm:ms-liquid-phase}}\label{sec:ms-liquid-path}

To join $H_{\rm MS}(t,V)$ to $H^{(4,6,8)}$ without crossing the degenerate kernel of $H^{(4)}$, we first conjugate isospectrally by the Gevrey flow $\mathcal U_r$ ($0\le r\le\lambda$) to rotate the perturbed ground projection onto $\Pi_{\rm MS}$; because $\|\Pi_{\rm MS}-\Pi_{\rm KR}\|=O(e^{-c'N})$, linear interpolation to $H^{(4,6,8)}$ then preserves a uniform fifth-eigenvalue gap.

\begin{proof}[Proof of Theorem~\ref{thm:ms-liquid-phase}]
Fix $\kappa_0\ge 1$, $t>0$, and take $\delta, L_*$ from Section~\ref{sec:ms-liquid-bootstrap}.
(a) For $0<\lambda<\delta$ take $a_p\equiv1$ and restore the energy scale $t$. Each liquid branch has a unique ground state and gap $>5tg_*/8$. For $L\ge L_*$ the four liquid ground energies have spread at most $Ct\,e^{-cL}<tg_*/8$, so every liquid excitation lies at least $tg$ above the highest of these energies, with $g=g_*/2$. By~\eqref{eq:ms-liquid-var},
\[
 E_4^{\rm liq}=t\max_s e_s(\lambda)\le -ta\lambda N<0.
\]
Every descending frozen singleton has energy zero. The four liquid ground states are thus the lowest four states of $H_{\rm MS}(t,V)$, with $E_5-E_4\ge t\min\{g,a\lambda N\}$. This gap is at least $tg$ if there are no frozen coverings or $N\ge g/(a\lambda)$.

(b) Fix $0<\lambda<\delta$ and take $L$ large so $a\lambda N\ge g$, setting $w_L:=E_4-E_1\le Ct\,e^{-cL}$ and $g':=E_5-E_4\ge tg>0$.
\emph{Segment~1:} For $0\le r\le\lambda$, the isospectral conjugation $K(r):=\mathcal U_r^* H_{\rm MS}(t,V) \mathcal U_r$ via~\eqref{eq:ms-gevrey-w}--\eqref{eq:ms-flow-Xp} preserves the gap $g'$, carries uniformly stretched-exponentially decaying quasi-local interactions (Appendix~\ref{app:ms-liquid-flow}), and reaches $K:=K(\lambda)$ with four-state projection $\Pi_{\rm MS}$.
\emph{Segment~2:} Interpolate by $(1-\theta)K+\theta H^{(4,6,8)}$ for $0\le\theta\le1$. For the gap estimate alone subtract $(1-\theta)E_1(K)I$ and call the resulting positive operator $B_\theta$. The reference Hamiltonian has gap $g_{\rm KR}>0$, ground projection $\Pi_{\rm KR}$ and norm at most $C_0 N$. Put $d_N=\|\Pi_{\rm MS}-\Pi_{\rm KR}\|\le C'e^{-c'N}$ by~\eqref{eq:ms-PQ-diff}. Every unit $v\in\operatorname{ran}(I-\Pi_{\rm MS})$ has $\|\Pi_{\rm KR}v\|\le d_N$, while $\|(I-\Pi_{\rm KR})\Pi_{\rm MS}\|\le d_N$. Hence
\begin{align*}
 \langle v,B_\theta v\rangle&\ge(1-\theta)(g'+w_L)+\theta g_{\rm KR}(1-d_N^2),\\
 \|\Pi_{\rm MS} B_\theta\Pi_{\rm MS}\|&\le(1-\theta)w_L+\theta C_0 N d_N^2 .
\end{align*}
By min--max,
\[
 E_5(B_\theta)-E_4(B_\theta)\ge (1-\theta)g' + \theta\bigl[g_{\rm KR}-(g_{\rm KR}+C_0 N)d_N^2\bigr]
 \ge \frac12\min(g',g_{\rm KR})>0
\]
for large $L$ (as $N d_N^2\to 0$), with $E_4(B_\theta)-E_1(B_\theta)\le 2Ct\,e^{-cL}$. Concatenating Segments~1 and~2 joins $H_{\rm MS}(t,V)$ to $H^{(4,6,8)}$ by a uniformly gapped quasi-local path.

At fixed $\lambda$ the Gevrey flow $\alpha_L(A)=\mathcal U_{\lambda,L}^*A\mathcal U_{\lambda,L}$ has a uniform stretched-exponential generator tail. The local-limit argument of Proposition~\ref{prop:flow-transfer} gives an infinite-plane automorphism $\alpha$. Pulling each liquid state back gives its RK state up to phase, and the latter differs from $\psi_{s,L}$ by $O(e^{-c'N})$. Thus the limiting liquid state is $\omega\circ\alpha$ (Appendix~\ref{app:ms-liquid-star}). The cone factorization and exterior unitary in Appendix~\ref{app:stab-monomer} apply to the same decay bound. The state inherits $\operatorname{Rep}D(\Z_2)$ braiding on the transported net and the four strict-cone sectors on the geometric net.

(c) The fixed-$U>0$ full edge-qubit extension (interpolating between the transported penalized endpoint $K_{\rm full}=\mathcal U_\lambda^* H_{\rm full}(\lambda) \mathcal U_\lambda$ and $\widetilde H^{(4,6,8)}=H^{(4,6,8)}+U\sum_v\1_{\{N_v\neq 1\}}$ in Segment~2) and spatially inhomogeneous profiles $D=-\sum_p a_p\Pi_p$ ($0\le a_p\le 1$) are proved in Appendix~\ref{app:ms-liquid-star}.
\end{proof}

\begin{remark}[Strictly finite-range inhomogeneous bare-coupling path]\label{rem:ms-finite-range-path}
If one allows spatially inhomogeneous lozenge potentials (breaking translation invariance on a single fixed patch), Theorem~\ref{thm:ms-liquid-phase}(c) combines with the local-selector mechanism of Corollary~\ref{cor:aniso-selector} to connect $H_{\rm MS}(t,V)$ to $H^{(4,6,8)}$ using only bare elementary KR terms. Working at $t=1$, fix $0<\lambda<\delta$ and write $H:=H^{(4)}$, $K:=H_{\boldsymbol 1}$ (gap $\ge g_{\rm KR}>0$), and $R:=K-H\ge 0$. On the fixed $17\times 17$ square $Q=[-8,8]^2$, set $B:=\sum_{\lozenge\subset Q}\Pi_\lozenge$ ($M=736$ lozenges, $0\le B\le MI$). Proposition~\ref{prop:ms-planting} gives $\langle\psi_s,B\psi_s\rangle\ge\frac{1}{13}$ (and hence $\langle\psi_s^{(4)},B\psi_s^{(4)}\rangle\ge\frac{1}{13}$). Fix $0<\eta\le\lambda$ independent of $L$ with $\eta M<\frac12\min(g_*,g_{\rm KR})$, and concatenate three segments ($s\in[0,1]$, smoothly reparametrized at the junctions):
\[
 \text{(I)}\;H-(1-s)\lambda A-s\eta B,\qquad
 \text{(II)}\;H+sR-\eta B,\qquad
 \text{(III)}\;K-(1-s)\eta B.
\]
Along~(I), every lozenge coefficient lies in $[0,\lambda]\subset[0,\delta)$, so Theorem~\ref{thm:ms-liquid-phase}(c) gives a uniform branch gap $>5g_*/8$ and $E_4^{\rm liq}-E_1^{\rm liq}\le Ce^{-cL}$, while testing on $\psi_s^{(4)}$ bounds each branch ground energy by $-(1-s)a\lambda N-s\eta/13\le-\eta/13$ once $a\lambda N\ge\eta/13$, giving $E_5-E_4\ge\min(g_*/2,\eta/13)$. Along~(II), at $s=0$ every sector has its second eigenvalue $\ge 0$ (liquid excitations lie $\ge g_*-\eta M>0$ and frozen states at $0$), which adding $sR\ge 0$ preserves by min--max, while testing on the full-sector state $\psi_s$ (annihilated by $H$ and $R$) bounds each sector ground energy by $-\eta/13$, yielding $E_5-E_4\ge\eta/13$. Along~(III), $E_4\le 0$ and $E_5\ge g_{\rm KR}-\eta M>g_{\rm KR}/2$. Pulling local terms back to $K$ along the reverse of~(III) and~(II) by BMNS spectral flow (as in Corollary~\ref{cor:aniso-selector}) also yields $E_4-E_1=O_k(L^{-k})$ for every fixed $k$. On $(\C^2)^{\otimes E}$ at fixed $U>0$, taking $\lambda<\delta_U$ and $\eta M<U/2$ keeps every defect block above $U/2$ on~(I) and $\ge U-\eta M$ on~(II)--(III). Whether a \emph{translation-invariant} size-independent bare-coupling path exists remains open (Section~\ref{sec:open-problems}, Problem~(4)).
\end{remark}

%% file: sec14_aniso_endpoint.tex
\section{Anisotropic \texorpdfstring{$(1,1,z)$}{(1,1,z)} models and endpoint gap closing as \texorpdfstring{$z\downarrow 0$}{z -> 0}}\label{sec:aniso-endpoint}

At small diagonal fugacity $z$, a lozenge flip creates an adjacent pair of diagonal dimers at rate $z^2/(1+z^2)$ and erases it on the reverse step at rate $1/(1+z^2)$. A naive trial observable that registers every such excursion spends most of its Dirichlet energy on isolated creation--annihilation pairs; subtracting a local correction that ignores isolated pairs suppresses the lozenge Dirichlet energy to $O(z^4\log(1/z))$, whereas a triangle flip can pull a pair apart in a single move and, for the same observable, restores a Dirichlet energy density of order $z^2$.

Throughout Part~\ref{part:aniso} we work on even square tori $\T_{L,L}$ ($N=L^2$), so the change of basis in Section~\ref{sec:aniso-kr} preserves periodicity. The torus LTQO estimate in Theorem~\ref{thm:aniso-offrk}(a) also holds at arbitrary even-by-even aspect ratios.

\subsection{Anisotropic Gibbs weights and reversible RK dynamics}\label{sec:aniso-setup}

Endow $\T_{L,L}$ with the forward bond directions $e_1=(1,0)$, $e_2=(0,1)$, and $e_3=(1,-1)$ (using the Kasteleyn orientation of Section~\ref{sec:kasteleyn-planar}), carrying positive bond weights $w(e_1)=1$, $w(e_2)=1$, and $w(e_3)=z\in(0,1]$. For $D\in\PM(\T_{L,L})$, let $n_d(D)$ count occupied diagonal ($e_3$) dimers, and define the anisotropic Gibbs law and sector conditionals
\begin{equation}\label{eq:aniso-gibbs}
 \pi_z(D):=\frac{z^{n_d(D)}}{Z_L(z)},\qquad Z_L(z):=\sum_{D\in\PM(\T_{L,L})}z^{n_d(D)},\qquad
 \pi_{z,s}(\cdot):=\pi_z(\cdot\mid \PM_s)\quad (s\in\Z_2^2).
\end{equation}

Because cycle flips at $z<1$ change $n_d(D)$, we adopt unit-clock heat-bath rates: for each elementary cycle $\gamma\in\mathcal K$ active at $D$,
\begin{equation}\label{eq:aniso-hb-rate}
 q_\gamma(D,D^\gamma):=\frac{\pi_z(D^\gamma)}{\pi_z(D)+\pi_z(D^\gamma)}=\frac{t_\gamma(D)}{1+t_\gamma(D)},
 \qquad t_\gamma(D):=z^{n_d(D^\gamma)-n_d(D)}.
\end{equation}
This defines the reversible Markov generator $\Lgen_{L,z}$, Dirichlet form
\[
 \EE_z(f,f):=\frac12\sum_{D,\,\gamma\text{ active}}\pi_z(D)q_\gamma(D,D^\gamma)\bigl|f(D^\gamma)-f(D)\bigr|^2,
\]
sector restrictions $\Lgen_{L,z,s}$, and the unitarily equivalent frustration-free RK Hamiltonian
\begin{equation}\label{eq:aniso-rk-ham}
 H_{\rm KR}(z):=-D_{\pi_z}^{1/2}\Lgen_{L,z}D_{\pi_z}^{-1/2}=\sum_{\gamma\in\mathcal K} h_\gamma(z),
 \qquad h_\gamma(z)\big|_{\{D,D^\gamma\}}=\frac{1}{1+t}\begin{pmatrix}t & -\sqrt{t}\\ -\sqrt{t} & 1\end{pmatrix}.
\end{equation}
At $z=1$ every active heat-bath rate equals $\frac12$, so $H_{\rm KR}(1)=\frac12 H_{\boldsymbol 1}$ and $H_4(1)=\frac12 H^{(4)}$. Because every sector $\PM_s$ is nonempty and KR-connected for large even $L$ (Proposition~\ref{prop:torusirred}) and all active rates~\eqref{eq:aniso-hb-rate} are strictly positive for $z>0$, $\ker H_{\rm KR}(z)=\operatorname{span}\{\psi_s(z):=\sqrt{\pi_{z,s}}:s\in\Z_2^2\}$ is four-dimensional, with gap $\Delta_L(z):=E_5(L,z)-E_4(L,z)=\min_{s\in\Z_2^2}\gap(-\Lgen_{L,z,s})$. Embedding into $(\C^2)^{\otimes E}$ via vertex-defect penalty $U>0$ gives $H_0(z):=U\sum_v(\1-\1_{\{1\}}(N_v))+H_{\rm KR}(z)$.

Restricting~\eqref{eq:aniso-rk-ham} to lozenges alone defines the anisotropic pure-lozenge RK Hamiltonian $H_4(z)=\sum_{\lozenge}h_\lozenge(z)$ and generator $\Lgen_{4,z}$ (Dirichlet form $\EE_4$). Since the set of legal lozenge flips is unchanged for all $z>0$, Theorem~\ref{thm:ms-branches}(a) splits each $\PM_s$ into the same unique giant liquid branch $C_s$ plus at most $12$ isolated staggered frozen singletons, with branch gap $\gap_4(C_s):=\gap(-\Lgen_{4,z}|_{L^2(\pi_{z,s}(\cdot\mid C_s))})$.

The remainder of this section establishes separated variational gap-closing upper bounds as $z\downarrow 0$:

\begin{theorem}[Asymptotic endpoint gap closing as $z\downarrow 0$]\label{thm:aniso-closing}
On even square tori $\T_{L,L}$, in the iterated limit $L\to\infty$ followed by $z\downarrow 0$:
\begin{enumerate}[label=(\alph*)]
\item for the unit-clock KR $(4,6,8)$ RK Hamiltonian,
\[
 \limsup_{z\downarrow 0}\,\frac{\limsup_{L\to\infty,\; L\text{ even}}\bigl(E_5(L,z)-E_4(L,z)\bigr)}{z^2}\le 8\pi;
\]
\item across the four pure $4$-cycle liquid branches $C_s$ ($s\in\Z_2^2$),
\[
 \limsup_{z\downarrow 0}\,\frac{\limsup_{L\to\infty,\; L\text{ even}}\max_{s\in\Z_2^2}\gap_4(C_s)}{z^4\log(1/z)}\le 8\bigl(1-\pi^{-1}\bigr)^2,
\]
whereas for the compact-pair-dressed observable $\widetilde F$ defined in Section~\ref{sec:aniso-pure-z4} witnessing this bound, restoring $6$-cycle triangle flips returns the Dirichlet energy density to $\Theta(z^2)$.
\end{enumerate}
\end{theorem}

\subsection{Staggered observable and \texorpdfstring{$O(z^2)$}{quadratic} closing for KR \texorpdfstring{$(4,6,8)$}{(4,6,8)}}\label{sec:aniso-kr-close}

At $z=0$ the Gibbs law is supported on square-lattice coverings. On this support the plaquette flips conserve the staggered observable $F$ below. At $z>0$ only moves creating or removing a pair of diagonal dimers change $F$. Throughout this section $0\leftrightarrow2$ denotes the diagonal count \emph{on the flipped cycle}. By detailed balance we can count each unordered transition from the creation side, where its heat-bath rate is $z^2/(1+z^2)$. This gives the quadratic numerator in the KR bound. The denominator is the susceptibility in the order of limits $L\to\infty$ followed by $z\downarrow0$.

For each vertex $v=(x,y)\in\T_{L,L}$, let $n_{v,1},n_{v,2}\in\{0,1\}$ indicate occupancy of the forward horizontal edge $\{v,v+e_1\}$ and forward vertical edge $\{v,v+e_2\}$, and define the staggered non-diagonal observable (writing $F(D)$ for this observable throughout Section~\ref{sec:aniso-endpoint})
\begin{equation}\label{eq:aniso-staggered-F}
 F(D):=\sum_{(x,y)\in\T_{L,L}}(-1)^{x+y}\bigl(n_{v,1}(D)+n_{v,2}(D)\bigr).
\end{equation}

\begin{proposition}[Staggered susceptibility and quadratic KR closing]\label{prop:aniso-staggered}
On even square tori $\T_{L,L}$ ($z\in(0,1]$), $\mathbb E_{\pi_{z,s}}[F]=0$ for every $s\in\Z_2^2$, the KR Dirichlet energy obeys
\begin{equation}\label{eq:aniso-local-energies}
 \frac{\EE_4(F,F)}{N}\le\frac{8z^2}{1+z^2},\qquad
 \EE_6(F,F)=0,\qquad
 \frac{\EE_8(F,F)}{N}\le\frac{8z^2}{1+z^2},
\end{equation}
and the staggered susceptibility satisfies
\begin{equation}\label{eq:aniso-chi-z}
 \chi(z):=\lim_{L\to\infty,\;L\text{ even}}N^{-1}\Var_{\pi_z}(F)
 =\av{\frac{D-\sin^2(q-p)}{D^2}}\xrightarrow[\;z\downarrow 0\;]{}\frac{2}{\pi},
\end{equation}
where $\av{f}:=\pi^{-2}\int_{[-\pi/2,\pi/2)^2} f(p,q)\,dp\,dq$ and $D:=\sin^2 p+\sin^2 q+z^2\cos^2(q-p)$.
\end{proposition}

\begin{proof}[Proof of Proposition~\ref{prop:aniso-staggered} and Theorem~\ref{thm:aniso-closing}(a)]
Translating $D$ horizontally by one step ($x\mapsto x+1$) negates $F(D)$ while leaving horizontal seam crossings unchanged and shifting vertical seam crossings modulo~$2$ by the even column length $L$. Thus every sector $\PM_s$ is preserved, $\mathbb E_{\pi_{z,s}}[F]=0$, and $F\sqrt{\pi_z}\perp\ker H_{\rm KR}(z)$, giving the Rayleigh--Ritz bound
\begin{equation}\label{eq:aniso-rayleigh}
 \Delta_L(z)\le\frac{\EE_z(F,F)}{\Var_{\pi_z}(F)}.
\end{equation}
Lift each elementary cycle $\gamma$ to the plane before computing $t(v)=x+y$. A different lift shifts $t$ by an even integer. Diagonal edges lie at constant $t$ and contribute zero to $F$; a forward $e_1$ or $e_2$ edge $\{u,w\}$ contributes $(-1)^{\min(t(u),t(w))}$. Write $n_{d,\gamma}$ for the diagonal count on $\gamma$:
\begin{itemize}[itemsep=1pt,topsep=2pt]
\item \emph{$6$-cycles ($T$):} the two alternating matchings each contain one diagonal edge ($(n_d^{\rm even},n_d^{\rm odd})=(1,1)$) and yield the same value of $F$, so $\EE_6(F,F)=0$;
\item \emph{$4$-cycles ($L$) and $8$-cycles ($B$):} the square plaquette has counts $(0,0)$ and the diagonal-conserving butterfly has counts $(2,2)$; both preserve $F$. For either shape the two remaining orientations switch $n_{d,\gamma}$ between $0$ and $2$ and have $|\delta F|=2$.
\end{itemize}
Evaluating each unordered active pair from its creation side ($n_d:0\to 2$) at rate $z^2/(1+z^2)$ with $|\delta F|^2=4$ across two changing orientations per vertex proves~\eqref{eq:aniso-local-energies}, so $\EE_z(F,F)/N\le 16z^2/(1+z^2)$.

To evaluate $\chi(z)$, multiply each forward $e_1,e_2$ edge out of $(x,y)$ by $\exp(h(-1)^{x+y})$ in the real Kasteleyn orientation of Section~\ref{sec:kasteleyn-planar}, so $\Var_{\pi_z}(F)=\partial_h^2\log Z_L(h)\big|_{h=0}$. On $Q=[-\pi/2,\pi/2)^2$, set $A:=\sin^2 p+\sin^2 q$, $m:=z\cos(q-p)$, and $D:=A+m^2$. In the $2\times 2$ cell indexed by $x$-parity ($\sigma$) and row-momentum pairs $(q,q+\pi)$ ($\tau$), absorbing the horizontal half-cell phase into the odd column gives the four-band tilted Kasteleyn symbol
\[
 \frac{K_h(p,q)}{2i}=a\sigma_x+c\sigma_z\tau_z-m\sigma_y\tau_z+b\sigma_y\tau_x-d\tau_y,
\]
where $a=\sin p\cosh h$, $b=\cos p\sinh h$, $c=\sin q\cosh h$, $d=\cos q\sinh h$. Squaring yields $(K_h/(2i))^2=(D+2\sinh^2 h)I+2(bc-ad)\sigma_x\tau_y$ with $bc-ad=\sinh h\cosh h\sin(q-p)$, whence
\begin{equation}\label{eq:aniso-det-Kh}
 \det K_h(p,q)=16\Bigl[(D+2\sinh^2 h)^2-4\sinh^2 h\cosh^2 h\sin^2(q-p)\Bigr].
\end{equation}

For fixed $z>0$, $D$ is strictly positive on $Q$. For each torus twist $\theta\in\{0,1\}^2$, $N^{-1}\log|\Pf K_\theta(h)|$ is the grid average of $\frac18\log\det K_h$; by~\eqref{eq:aniso-det-Kh}, its first $h$-derivative vanishes at $h=0$ and its second converges as $L\to\infty$ to $\av{[D-\sin^2(q-p)]/D^2}$. In $Z_L(h)=\frac12\sum_\theta\epsilon_\theta\Pf K_\theta(h)$, the weights $w_\theta:=\epsilon_\theta\Pf K_\theta(0)/(2Z_L(0))$ are strictly positive by Lemma~\ref{lem:signs}(b) and satisfy $\sum_\theta w_\theta=1$; since all first derivatives vanish at $h=0$, $\partial_h^2\log Z_L(0)=\sum_\theta w_\theta\,\partial_h^2\log|\Pf K_\theta|(0)$, giving the integral formula in~\eqref{eq:aniso-chi-z}.

Write $s:=\sin p\sin q$ and $c_0:=\cos p\cos q$, so the numerator of~\eqref{eq:aniso-chi-z} is $m^2+2s^2+2sc_0$:
\begin{enumerate}[label=(\arabic*),itemsep=1pt,topsep=2pt]
\item Since $2|s|\le A\le D$, dominated convergence applies to $2s^2/D^2$; differentiating $\av{(a+\sin^2 q)^{-1}}_q=[a(a+1)]^{-1/2}$ at $a=\sin^2 p$ yields $\av{2a\sin^2 q/(a+\sin^2 q)^2}_q=\sqrt{a}/(1+a)^{3/2}$, whose $p$-integral is $(2/\pi)\int_0^1(2-u^2)^{-3/2}\,du=1/\pi$.
\item Pairing $p$ with $-p$ puts $D_\pm=A+z^2(c_0\pm s)^2\asymp A+z^2$ on $Q\times(0,1]$; the paired integrand $sc_0(D_+^{-2}-D_-^{-2})$ is bounded by $Cz^2A^2/(A+z^2)^3$ and vanishes a.e.\ as $z\downarrow 0$, so its integral tends to $0$.
\item Rescaling $(p,q)=z(u,v)$ dominates $m^2/D^2$ by $C(1+u^2+v^2)^{-2}$ with pointwise limit $(1+u^2+v^2)^{-2}$, integrating to $\pi^{-2}\iint_{\R^2}(1+u^2+v^2)^{-2}\,du\,dv=1/\pi$.
\end{enumerate}
Summing gives $\lim_{z\downarrow 0}\chi(z)=2/\pi$. Combining~\eqref{eq:aniso-rayleigh} and~\eqref{eq:aniso-local-energies} yields
\[
 \limsup_{z\downarrow 0}\,z^{-2}\limsup_{L\to\infty,\; L\text{ even}}\Delta_L(z)\le\frac{16}{2/\pi}=8\pi,
\]
proving Theorem~\ref{thm:aniso-closing}(a).
\end{proof}

\subsection{Compact diagonal pairs and the \texorpdfstring{$O(z^4\log(1/z))$}{quartic-log} lozenge bound}\label{sec:aniso-pure-z4}

A newly created pair carries a definite staggered sign. We can read it off the present covering without knowing which flip created the pair. Write $\ell_z=\log(1/z)$, $\epsilon_u=(-1)^{u_x+u_y}$ and $h_u=\1_{\{\{u,u+e_3\}\in D\}}$. Subtract the signed contribution of every compact diagonal pair:
\begin{equation}\label{eq:aniso-F-dressed}
 \widetilde F(D):=F(D)-R(D),\qquad
 R(D):=\sum_{u\in\T_{L,L}}\sum_{a\in\{e_1,e_2\}}(-2\epsilon_u)\,h_u(D)h_{u+a}(D).
\end{equation}
On a square plaquette $\Delta\widetilde F=0$. On a lozenge anchored at $(u,a)$, changing the parallel pair $S_{u,a}=\{\{u,u+a\},\{u+e_3,u+e_3+a\}\}$ into two diagonal dimers shifts $F$ by $-2\epsilon_u$. The new term at $(u,a)$ in $R$ cancels this shift. The two adjacent diagonal sites $u+\bar a$ and $u+a-\bar a$ ($\bar a\neq a$) share vertices with $S_{u,a}$ and cannot be occupied, so the only possible spectators are
\[
 W_{u,a}=\{u-e_1,u-e_2,u+a+e_1,u+a+e_2\}.
\]
The four affected neighboring pairs are anchored at $u-e_1,u-e_2,u+a,u+a$, all carrying the same anchor sign $-\epsilon_u$, so $\Delta\widetilde F=-2\epsilon_u M_{u,a}$ with $M_{u,a}=\sum_{w\in W_{u,a}}h_w$. Counting each transition from the creation side gives the infinite-volume Dirichlet energy per vertex
\begin{equation}\label{eq:aniso-e4-dressed}
 e_4(z)=\frac{4z^2}{1+z^2}\sum_{a\in\{e_1,e_2\}}\mu_z\bigl[\1_{S_{0,a}}M_{0,a}^2\bigr].
\end{equation}

\begin{proposition}[Dressed Dirichlet asymptotics and $6$-cycle restoration]\label{prop:aniso-dressed}
As $z\downarrow 0$, the dressed observable $\widetilde F$ of~\eqref{eq:aniso-F-dressed} satisfies
\[
 e_4(z)\sim\frac{16}{\pi}\bigl(1-\pi^{-1}\bigr)^2 z^4\log(1/z),\qquad
 \lim_{L\to\infty,\; L\text{ even}}N^{-1}\Var_{\pi_z}(R)=O(z^2),
\]
yielding Theorem~\ref{thm:aniso-closing}(b) on every liquid branch $C_s$ ($s\in\Z_2^2$). By contrast, restoring $6$-cycle triangle moves raises the Dirichlet energy density of $\widetilde F$ back to quadratic order:
\[
 \lim_{z\downarrow 0}\,z^{-2}\lim_{L\to\infty,\; L\text{ even}}\frac{\EE_{6,z}(\widetilde F,\widetilde F)}{N}
 =\frac{\pi^3-3\pi^2+8}{\pi^4}>0.
\]
\end{proposition}

The logarithm in Proposition~\ref{prop:aniso-dressed} comes from a checkerboard imbalance. The two parallel dimers and a single spectator cover four sites of one color and two of the other. Every Pfaffian pairing must therefore use a same-color inverse entry. At odd--odd displacements this entry is of order $z\log(1/z)$, and the diagonal bond contributes another $z$. Two spectators already supply two explicit diagonal weights and contribute only $O(z^2)$ at fixed separation. Appendix~\ref{app:aniso-endpoint} evaluates the coefficient of the single-spectator term.

The correction changes the numerator of the Rayleigh quotient much more than its denominator. Since $N^{-1}\Var(R)$ tends to $O(z^2)$, the dressed susceptibility $v_{\widetilde F}(z):=\lim_{L\to\infty}N^{-1}\Var_{\pi_z}(\widetilde F)$ still tends to $2/\pi$. The frozen singletons have exponentially small mass (Appendix~\ref{app:aniso-offrk}), so the same limiting bound holds on each liquid branch.

\begin{figure}[htbp]
\centering
\includegraphics[width=\textwidth]{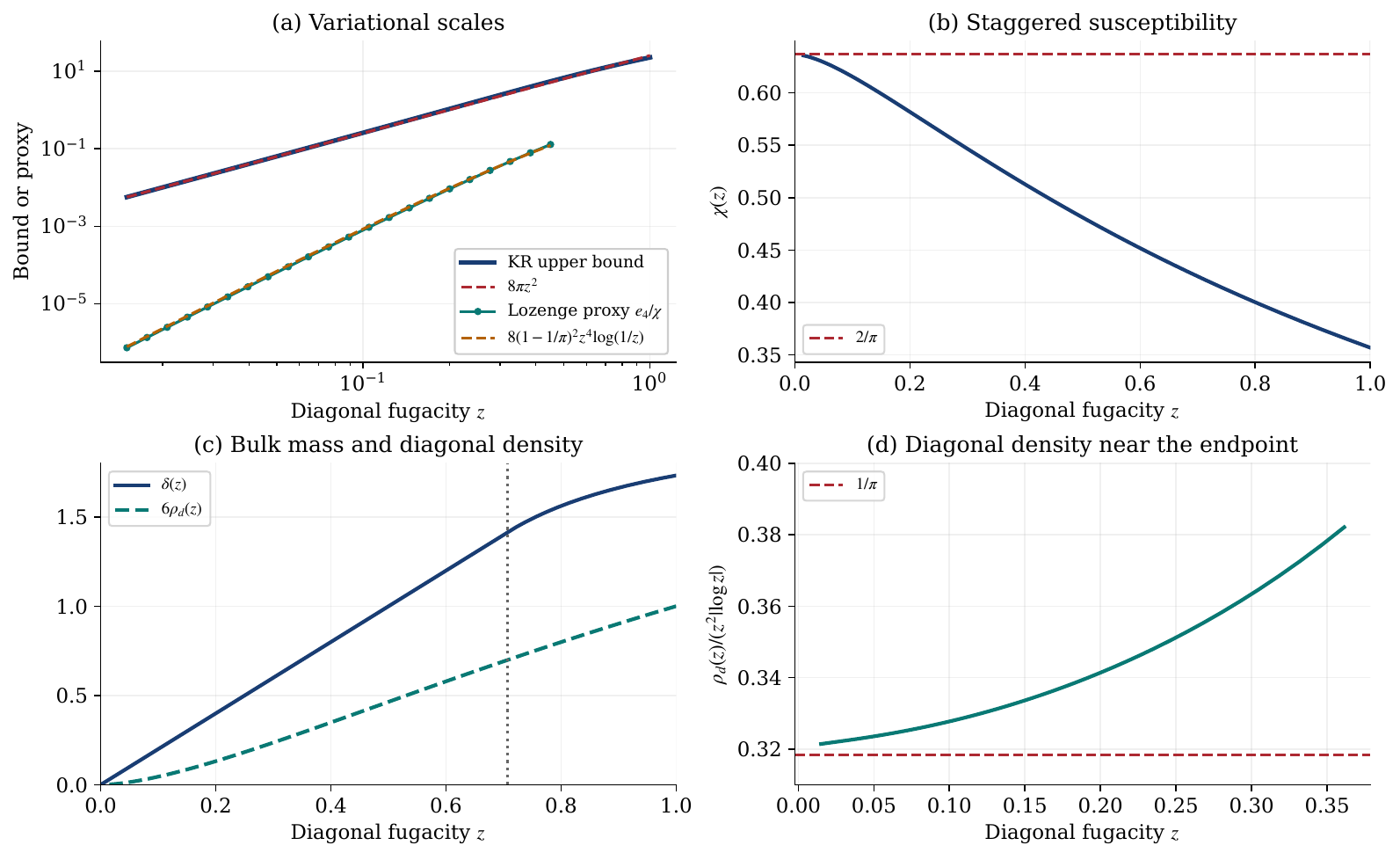}
\caption{(a) KR upper bound and the leading-denominator lozenge ratio $e_4/\chi$ (shown to $z=0.45$), which agrees asymptotically with the full Rayleigh quotient $e_4/v_{\widetilde F}$ as $z\downarrow0$. Dashed lines show the asymptotic expressions in Theorem~\ref{thm:aniso-closing}. (b) Staggered susceptibility. (c) Bulk mass~\eqref{eq:aniso-bulk-mass} and rescaled diagonal density. (d) The logarithmic enhancement of the density.}
\label{fig:aniso-endpoint}
\end{figure}

For Figure~\ref{fig:aniso-endpoint} we integrate~\eqref{eq:aniso-chi-z} first along $q-p=d$. With $a=1+z^2\cos^2 d$ and $R_d=a^2-\cos^2 d$, the averages of $D^{-1}$ and $D^{-2}$ over $p$ are $R_d^{-1/2}$ and $aR_d^{-3/2}$. Thus
\[
 \chi(z)=\frac2\pi\int_0^{\pi/2}\frac{z^2\cos^2d\,(a+\cos^2d)}{R_d^{3/2}}\,\mathrm{d}d,\qquad
 \rho_d(z)=\frac1\pi\int_0^{\pi/2}\frac{z^2\cos^2d}{\sqrt{R_d}}\,\mathrm{d}d .
\]

%% file: sec15_aniso_kr.tex
\section{Weak-tangent two-scale screening and uniform KR gap on \texorpdfstring{$(0,1]$}{(0,1]}}\label{sec:aniso-kr}

The slow observable of Section~\ref{sec:aniso-endpoint} gives an upper bound. A lower bound must control every observable. Here we can choose the orientation of the artificial boundary used for conditioning. A cut along strong bonds already loses scalar accretivity at $z=1/2$. Along weak bonds both inward directions have weight~$1$, and the boundary estimate survives down to every positive fugacity. Throughout Sections~\ref{sec:aniso-kr}--\ref{sec:aniso-offrk}, $I=[z_0,1]$ ($z_0>0$) is fixed and constants $C,c,C_I,c_I,b_I,d_I$ may depend on $I$.

\begin{theorem}[Uniform positive-fugacity gap for anisotropic KR $(4,6,8)$]\label{thm:aniso-kr}
Fix $I=[z_0,1]\subset(0,1]$. There exist constants $L_I<\infty$ and $g_I>0$ such that for all even $L\ge L_I$, all $z\in I$, and all $s\in\Z_2^2$,
\[
 \gap(-\Lgen_{L,z,s})\ge g_I>0,\qquad E_5(L,z)-E_4(L,z)\ge g_I>0,
\]
placing $H_0(z)$ in the same gapped $\Z_2$ liquid phase as $z=1$ throughout $z\in(0,1]$ (Corollary~\ref{cor:aniso-phase}).
\end{theorem}

\subsection{Boundary orientation and the weak-tangent basis}\label{sec:aniso-weak-basis}

\begin{figure}[htbp]
\centering
\includegraphics[width=\textwidth]{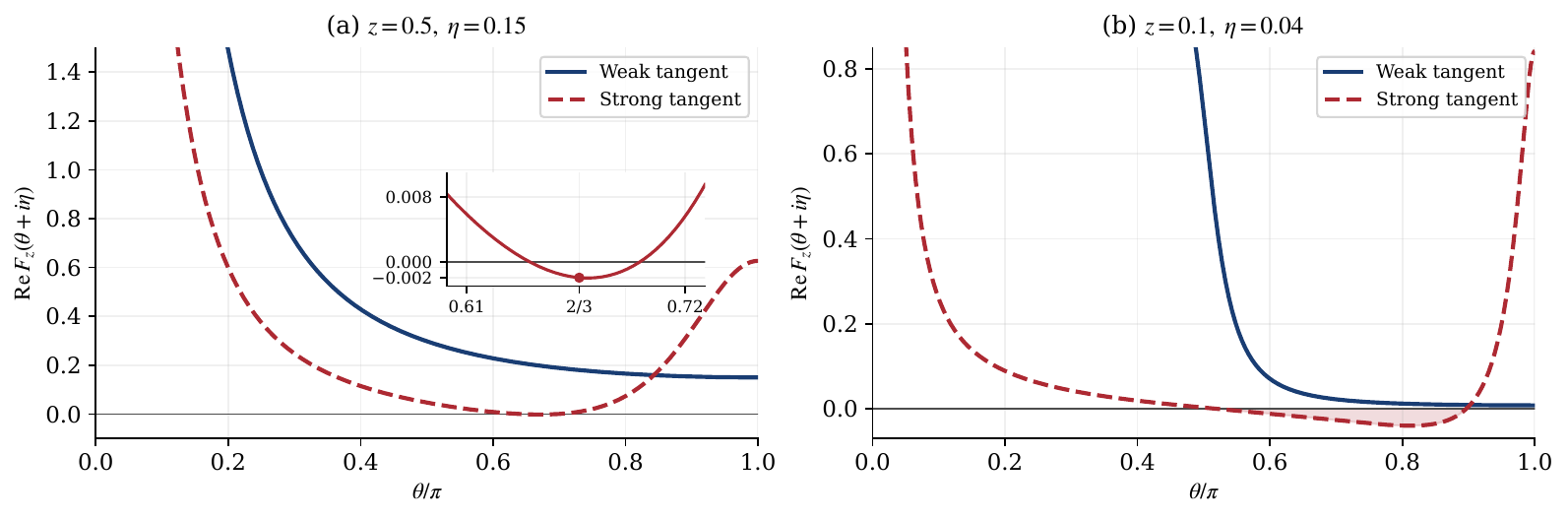}
\caption{Real parts of the shifted boundary symbols for two orientations of the cut. (a) At $z=1/2$ the inset resolves the negative value of the strong-tangent symbol at $\theta=2\pi/3$. (b) At $z=1/10$ the shaded interval marks negative values. The weak-tangent symbol remains positive in both panels.}
\label{fig:aniso-strong-edge}
\end{figure}

Consider first a straight half-plane boundary running along weight-$1$ (strong) bonds in the original $(1,1,z)$ coordinates. Along such a cut, each boundary vertex has two weight-$1$ tangential neighbors on the boundary row and only one weight-$1$ bond into the bulk, while its diagonal bond into the bulk carries weight $z$. Analytically, the clean half-plane boundary symbol is
\[
 F_z^{\rm str}(k)=\frac{4is}{\sqrt{z^2+u+u^2}+u-zc},\qquad s=\sin k,\ c=\cos k,\ u=s^2.
\]
Scalar accretivity fails well before $z=0$. At $z=1/2$, the square root continues from the real axis as $u+1/2$, giving $F_{1/2}^{\rm str}(k)=8is/[(1-c)(5+4c)]=\frac{8i}{9}\cot(k/2)+\frac{32i}{9}\frac{s}{5+4c}$. Although its nearest off-axis poles $\pi\pm i\log 2$ stay bounded away from the real axis, evaluating at $k=2\pi/3+i\eta$ with $C_\eta=\cosh\eta$ already gives
\[
 \Ree F_{1/2}^{\rm str}(k)=
 -\frac{8\sinh\eta\,(C_\eta-1)(2C_\eta+1)}{|(1-c)(5+4c)|^2}<0
 \qquad (0<\eta<\log 2).
\]
As $z\downarrow 0$, the branch points $\pi\pm iy_*(z)$ with $y_*(z)=\operatorname{arsinh}\sqrt{(1-\sqrt{1-4z^2})/2}\sim z$ approach $k=\pi$, and the limiting symbol reverses sign under $\theta\mapsto\theta+\pi$. Proposition~\ref{prop:aniso-obstruction} in Appendix~\ref{app:aniso-kr} shows that this even--odd block structure rules out every fixed-window quadratic separator along strong cuts as $z\downarrow 0$ (Figure~\ref{fig:aniso-strong-edge}).

Cutting parallel to the weak bonds reverses this boundary physics completely. On $\T_{L,L}$ we apply the unimodular lattice change of basis (Figure~\ref{fig:aniso-buffers}(a)):
\begin{equation}\label{eq:aniso-unimodular}
 e'_1=(1,0),\qquad e'_2=(1,-1),\qquad e'_1-e'_2=(0,1).
\end{equation}
This transformation is valid modulo $L$ in both directions and permutes winding sectors and KR cycles. In coordinates $(x,t)$ (normal layer $x$, periodic tangential coordinate $t$ along $e'_2$), the bond weights along $(e'_1,e'_2,e'_1-e'_2)$ become $(1,z,1)$. Every straight band face now runs along a diagonal of the underlying square lattice, where tangential dimers carry weight $z$ while \emph{both} inward directions into the bulk carry weight~$1$. In this orientation, global scalar accretivity of the shifted boundary symbol holds uniformly across every compact $[z_0,1]$.

\begin{lemma}[Global accretivity of the weak-tangent boundary symbol]\label{lem:aniso-weak-accretive}
In the $(1,z,1)$ clean half-plane ($x\ge 0$, tangential momentum $k$), set $s=\sin k$, $c=\cos k$, $u=s^2$, and $D=\sqrt{c^2+2z^2 u+z^4 u^2}$. The clean boundary symbol $F_z(k)=-4(K^{-1})_{00}$ is
\begin{equation}\label{eq:aniso-weak-F}
 F_z(k)=\frac{4izs}{D+z^2 u-c}.
\end{equation}
For every compact $I=[z_0,1]$, there exist $\eta,\delta_I>0$ such that $\Ree F_z(k+i\eta)\ge\delta_I$ for all $k\in\R$ and $z\in I$. Consequently, every finite principal compression of the shifted, pole-completed boundary convolution operator has inverse norm $\le 1/\delta_I$ for every finite deletion word.
\end{lemma}

\begin{proof}
The half-line stencil has diagonal $2izs(-1)^x$ and right-going entry $1-(-1)^x e^{-ik}$, yielding Schur recursions $g^{-1}=2izs+(2-2c)g'$ and $(g')^{-1}=-2izs+(2+2c)g$; selecting $\operatorname{Im}g<0$ on $(0,\pi)$ gives~\eqref{eq:aniso-weak-F}. Writing $F_z(k)=if_z(k)$ off $k=0$,
\[
 f'_z(k)=\frac{4z}{(D+z^2 u-c)^2}\left[c\left(\frac{1-z^4 u^2}{D}-z^2 u\right)-1\right]<0
\]
everywhere on $(0,2\pi)$ (for $c\ge 0$, $D\ge c$ and $1-z^4 u^2\le 1$; for $c<0$, $1-z^4 u^2\ge 0$ and $|c|z^2 u<1$; at $k=\pi$ the denominator is nonzero). Near $k=0$, $F_z(k)=2i/(zk)+O_I(k)$ has pole real part $2\eta/[z(k^2+\eta^2)]$ plus an $O_I(\eta)$ regular term. Combining a small arc near $0$ with $\Ree F_z(k+i\eta)=-\eta f'_z(k)+O_I(\eta^2)$ on the compact complement yields $\Ree F_z(k+i\eta)\ge\delta_I$ uniformly on $I$. Orthogonal compression preserves strict accretivity.
\end{proof}

\subsection{Decorated half-plane, two-edge cylinder, and short-period transverse mixing}\label{sec:aniso-halfplane}

With global scalar accretivity restored by Lemma~\ref{lem:aniso-weak-accretive}, the half-plane Schur elimination of Section~\ref{sec:edge-halfplane} carries over uniformly across $I=[z_0,1]$, producing a real chiral edge profile $q_Y$ with conserved tangential flux $z>0$:

\begin{proposition}[Weak-tangent decorated half-plane]\label{prop:aniso-halfplane}
There exist constants $c_0,C,m,\eta_*>0$ (depending only on $I=[z_0,1]$) such that for every boundary deletion set $Y\subset\{(0,t):t\in\Z\}$ on the $(1,z,1)$ half-plane $x\ge 0$ and every $z\in I$, the restricted Kasteleyn operator $K_Y$ admits a real profile $q_Y$ and a real antisymmetric Green kernel $G_Y$ with $K_Yq_Y=0$, $K_YG_Y=G_YK_Y=I$, and $a=1/z$ satisfying
\begin{align}
 |q_Y(x,t)|&\le C e^{-mx}, & |q_Y(0,t)|&\ge c_0\quad((0,t)\notin Y), \label{eq:aniso-hp-q}\\
 G_Y(u,v)&=-\frac{a}{4}q_Y(u)q_Y(v)\sgn(t_v-t_u)+R_Y(u,v), &
 |R_Y(u,v)|&\le C e^{-m|x_u-x_v|-\eta_*|t_u-t_v|}. \label{eq:aniso-hp-G}
\end{align}
Moreover, $q_Y$ carries conserved tangential current flux $\sum_{t_u\le l<t_v}q_Y(u)K_Y(u,v)q_Y(v)=z$, and for $P$-periodic $Y$, $q_Y(x,t+P)=\chi q_Y(x,t)$ with $\chi=(-1)^{|Y\cap[0,P)|}$.
\end{proposition}

Folding the bottom and top half-plane kernels of Proposition~\ref{prop:aniso-halfplane} onto a straight weak-tangent band of height $h$ and period $P$ yields the finite-band inverse, homotopy invariance of the two central Laurent roots, seam balance, and short-period transverse ratio mixing:

\begin{proposition}[Two-edge cylinder inverse, seam balance, and short-period transverse mixing]\label{prop:aniso-band}
Consider a $(1,z,1)$ straight band of height $h$, period $P$, volume $V=hP$, arbitrary periodic weak-tangent face words with $a_b,a_t$ deletions per period, and even remaining order $hP-a_b-a_t$, with physical spin $\tau=-(-1)^{a_b}$. Uniformly on $I=[z_0,1]$, there exist constants $h_0,P_0,C,c,b_I,d_I,d'_I,p_I>0$ such that:
\begin{enumerate}[label=(\arabic*),itemsep=1pt,topsep=2pt]
\item \emph{Physical parametrix.} Folding the two half-plane kernels of Proposition~\ref{prop:aniso-halfplane} with spin $\tau$ and choosing nearer-edge columns yields a parametrix $T$ with $\|K_z(\tau)T-I\|\le CVe^{-b_I h}$. When this is $<1/2$, $\|K_z(\tau)^{-1}\|\le CV$ and entries at transverse separation $w$ are $O_I(e^{-b_I w}+V^2 e^{-b_I h})$.
\item \emph{Two central roots and seam balance.} For $h\ge h_0$ on the infinite periodic cover, for $Ce^{-ch}<|\lambda|\le d_I$ ($d_I<\min(\eta_*/2,1/4)$), the $e^{\pm\lambda t}$-conjugated stencils have inverses with row/column sums $O_I(1/|\lambda|)$, and the Laurent determinant $f_z(v)=\det K_z(v)$ has exactly two roots (with multiplicity) in $|\log|v||\le Pd_I$, both obeying $|\log|v||\le CPe^{-ch}$. Hence for $h\ge h_0$, $P\ge P_0$, the two weighted seam-class partition functions $Z_0,Z_1$ obey
\begin{equation}\label{eq:aniso-seam-balance}
 |\xi|:=\frac{|Z_0-Z_1|}{Z_0+Z_1}\le\min\Bigl(1,\,CPe^{-c'h}\Bigr).
\end{equation}
\item \emph{Short-period transverse ratio mixing.} Let $P\ge P_0$ and fix a seam class. If two exclusive slabs separated by $w$ central rows each have width $\ge h/4$ and $w\ge\max\{h_0,C(1+\log V)\}$, then all exclusive full fillings $A,B$ of positive marginal probability obey
\begin{equation}\label{eq:aniso-short-transverse}
 \left|\frac{\mu(A,B)}{\mu(A)\mu(B)}-1\right|\le CV^{p_I}e^{-d'_I w}.
\end{equation}
\end{enumerate}
\end{proposition}

With global boundary accretivity restored by Lemma~\ref{lem:aniso-weak-accretive}, the half-plane and cylinder framework of Section~\ref{sec:edge} carries over uniformly across $I=[z_0,1]$ (Appendix~\ref{app:aniso-kr}). On finite even deletion sets $Y$, Schur elimination again separates the boundary pole $a\phi\phi^{\mathsf T}/(2ik)$ ($a=1/z$) into a real chiral zero mode $q_Y$ carrying conserved tangential flux $z>0$. On the periodic strip cover, gluing the $e^{\pm\lambda t}$-weighted half-plane inverses keeps $\det K_z(v)$ free of zeros on the circles $|v|=e^{\pm d_I P}$ throughout $z\in[z_0,1]$. By homotopy invariance from the isotropic point $z=1$ (Theorem~\ref{thm:tr}), the central root count remains identically~$2$, which in turn yields seam balance~\eqref{eq:aniso-seam-balance} and short-period transverse mixing~\eqref{eq:aniso-short-transverse}.

\begin{remark}[From polynomial to circumference-uniform torus gap]\label{rem:aniso-poly-gap}
Combining~\eqref{eq:aniso-short-transverse} with Proposition~\ref{prop:aniso-strip-gap} and Theorem~\ref{thm:opsquare} on full-circumference torus bands of thickness $d=\lceil K_I\log(2+L)\rceil$ ($V\asymp dL$) already yields a polynomial torus gap $\gap(-\Lgen_{L,z,s})\ge c_I L^{-\alpha_I}$. Removing the volume prefactor $V^{p_I}$ so that the slab width $w=w(I)$ stays independent of $L$ requires combining transverse mixing with \emph{longitudinal screening} along the band, which reduces the effective circumference from $L$ to $O(w^2)$.
\end{remark}

\subsection{Longitudinal screening: short segments forget their end states}\label{sec:aniso-longitudinal}

To keep the slab width $w=w(I)$ independent of the torus circumference $L$ (removing the $V^{p_I}$ volume prefactor in~\eqref{eq:aniso-short-transverse}), we screen longitudinal correlations along the periodic tangential coordinate $t$ (the spatial transfer-matrix direction). Slice a weak-tangent band of height $h$ across a transverse cut $t=\text{const}$, and call an admissible set of crossing dimers a \emph{cut state}: it must avoid boundary holes and satisfy the local acute-tip non-isolation test on both sides, while a fixed seam class pins its cardinality parity. For a positive transfer matrix $T$ mapping left cut states $a$ to right cut states $b$ across a corridor, define its Hilbert/Birkhoff log cross-ratio diameter
\[
 D(T):=\max_{a,a',b,b'}\left|\log\frac{T(a,b)T(a',b')}{T(a,b')T(a',b)}\right|.
\]
Two lengths compete. On a corridor of height $h$ the end conditions cost up to $e^{C_Ih}$ in the inverse norm. Across a length $N_{\rm seg}$ the bulk contribution decays as $e^{-c_I N_{\rm seg}}$. Choosing $N_{\rm seg}\asymp h^2$ makes this decay dominate without knowing the ratio $C_I/c_I$. Conversely, inside a box of side $n$ this choice leaves room for height $h\asymp\sqrt n$ (Section~\ref{sec:aniso-meso}).

The two opposite-edge modes need separate treatment. As in Theorem~\ref{thm:crossblock}, the flux identity reduces their contribution to a single large singular direction, which cancels from the Pfaffian ratios. For arbitrary weak face words and prescribed cut parity this gives
\begin{equation}\label{eq:aniso-long-buffer}
 D(T)\le e^{C_I h-c_I N_{\rm seg}}.
\end{equation}

\begin{lemma}[Common-skeleton guard and height-exponential inverse]\label{lem:aniso-planar-inv}
\begin{enumerate}[label=(\arabic*),itemsep=1pt,topsep=2pt]
\item \emph{Weak-tangent guard.} On a weak-tangent bridge of length $l\ge 64$ and height $h\ge\max(48,h_0)$ with fixed long-face deletions, let the source ($Z_s$) allow arbitrary end-face deletions and the target ($Z_t$) allow at most an optional midpoint deletion per end and have even order. If the closure cylinder of period $l+16$ or $l+17$ obeys $Z_0/Z_1\in[1/3,3]$, then $Z_s\le 3\cdot 6^{81h}z_0^{-81h/2}Z_t$.
\item \emph{Height-exponential inverse.} For any matchable weak-tangent rectangle of height $h$ and length $O(N_{\rm seg})$ ($N_{\rm seg}\asymp h^2$) with arbitrary outer-layer deletions, $\|K^{-1}\|\le e^{C_I h}$. The same holds after fixing and removing an end cap and its crossing dimers.
\end{enumerate}
\end{lemma}

To establish Lemma~\ref{lem:aniso-planar-inv} and~\eqref{eq:aniso-long-buffer} (Appendix~\ref{app:aniso-kr}), we freeze the middle $l-32$ columns of a bridge and close its $16$-column end guards into a short cylinder, reducing $Z_s/Z_t$ to seam balance~\eqref{eq:aniso-seam-balance} at surface cost $e^{O_I(h)}$ and bounding $\|K^{-1}\|\le e^{C_I h}$ on length-$O(h^2)$ capped rectangles by Cramer's rule. Inside the corridor, the contour difference $G_+-G_-$ of the $e^{\pm d_I t}$-weighted periodic-cover inverses captures only the two central roots of Proposition~\ref{prop:aniso-band}(2), confining homogeneous solutions on the central cut $X$ within $O_I(e^{-c_I N_{\rm seg}})$ to a two-dimensional subspace $U$. Because $\dim(\wedge^2 U)\le 1$, the skew-Green flux identity forces $s_2(M_{AB})\le Ce^{-c_I N_{\rm seg}}\|M\|^2\le e^{2C_I h-c_I N_{\rm seg}}$, and Pfaffian rank-one cancellation immediately gives~\eqref{eq:aniso-long-buffer}.

\subsection{From longitudinal buffers to circumference-uniform maximal correlation \texorpdfstring{$<1/4$}{< 1/4}}\label{sec:aniso-transverse}

\begin{figure}[htbp]
\centering
\includegraphics[width=\textwidth]{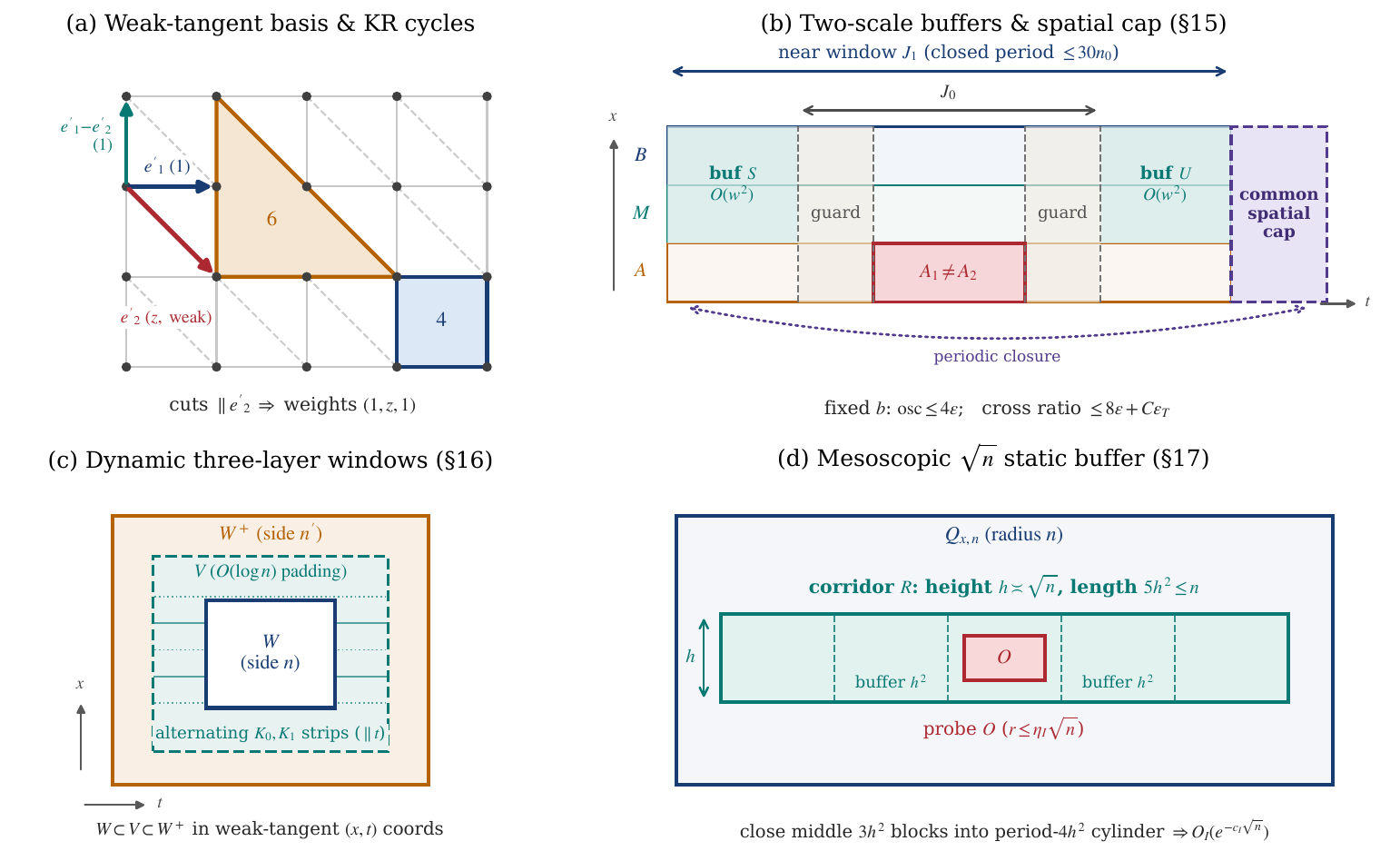}
\caption{(a) The weak-tangent basis $(e'_1,e'_2)$ permutes the bond weights to $(1,z,1)$. (b) Guard blocks ($J_0$) and buffers $S,U$ flank the localized edit $A_1\neq A_2$ along the periodic tangential coordinate $t$. Closing $J_1$ with a common spatial cap gives a short reference cylinder of period at most $30n_0$: fix the $A$- and $B$-cap matchings and sum over the $M$-cap fillings. (c) Dynamic three-layer windows $W\subset V\subset W^+$ in weak-tangent $(x,t)$ coordinates with horizontal $K_0,K_1$ strips (Section~\ref{sec:aniso-pure-buffered}, where $n$ is the side length of $W$). (d) Mesoscopic static corridor $R\subset Q_{x,n}$ around the probe $O$ (Section~\ref{sec:aniso-meso}, where $n$ is the box radius).}
\label{fig:aniso-buffers}
\end{figure}

Modifying the dimers along a short stretch of the bottom slab $A$ can be felt on the opposite slab $B$ only over a finite longitudinal range. Because the flanking buffers screen the distant part of the band, we can close the local neighborhood into a short reference cylinder of period $O(w^2)$, independent of $L$. Both alternatives must share the exact same closure cap so that the cap itself carries no information about which edit occurred (Figure~\ref{fig:aniso-buffers}(b)).

Let the three normal slabs $A,M,B$ have widths $w$ or $w+1$. A configuration on either exclusive slab includes all its crossings into $M$. Divide the periodic $t$-circle of length $L$ into at least $64$ longitudinal blocks of lengths in $[n_0,2n_0]$, where $n_0=\lceil w^2\rceil$. For an interval $J$ of blocks set
\[
 E_{\rm ext}(B,J)=E(B\setminus J)\cup\{e\in E(B):e\text{ crosses }\partial J\},
 \qquad \text{ext}_J=\sigma\cap E_{\rm ext}(B,J).
\]
This includes diagonal $B$--$M$ edges crossing $\partial J$. By~\eqref{eq:aniso-long-buffer} both $M\cup B$ and $M$ have buffer diameter at most $\epsilon=e^{C_I w-c_I w^2}$. Choose $w=w(I)$ large enough that $n_0\ge P_0$ and~\eqref{eq:aniso-short-transverse} applies for every reference period in $[n_0,30n_0]$, with error $\epsilon_T=C_I(wn_0)^{p_I}e^{-d'_I w}$. Both errors vanish as $w$ grows. For two $A$-configurations admitting realizations that agree except on edges wholly inside two consecutive blocks, we use the following coupling (Appendix~\ref{app:aniso-kr}).

\emph{Buffer algebra and far exteriors.}
By Birkhoff contraction~\cite{Bir57}, a product of $j$ compatible buffer transfer matrices has log cross-ratio diameter at most $\epsilon_j:=\epsilon(e^\epsilon-1)^{j-1}$. Whenever nonnegative nonzero matrices $H,H'$ are sandwiched between common positive buffers $S,U$ of diameter at most $\varepsilon$,
\begin{equation}\label{eq:aniso-buffer-osc}
 \osc_{s,t}\log\frac{(SHU)_{st}}{(SH'U)_{st}}\le 4\varepsilon,
\end{equation}
uniformly over all outer boundary states $s,t$. Surround the localized edit $A_1\neq A_2$ by fixed guard blocks and $j$ common buffer blocks per side to form $J_j$. Inside $J_j$, both $M$ and $B$ are unconditioned, so the $j$ flanking blocks act as common double-slab ($M\cup B$) buffers $S_j,U_j$ of diameter $\le\epsilon_j$. Applying~\eqref{eq:aniso-buffer-osc} shows that the conditional laws of $\text{ext}_{J_j}=\sigma\cap E_{\rm ext}(B,J_j)$ forget the edit geometrically in $j$ (with ratio $q_w:=e^\epsilon-1\to 0$ as $w\to\infty$), both marginally and given any shared coarser exterior $\text{ext}_{J_{j+1}}$:
\begin{equation}\label{eq:aniso-far-tv}
 \TV\bigl(\mu(\text{ext}_{J_j}\mid A_1),\,\mu(\text{ext}_{J_j}\mid A_2)\bigr)\le e^{4\epsilon_j}-1.
\end{equation}

\emph{Common spatial-cap closure and near-field odds.}
Fix a shared exterior $y=\text{ext}_{J_1}$, and for each interior $B$-filling $b$ let $Z_i(b)$ sum the weights of the remaining middle-slab completions given $(A_i,y,b)$. Because the conditional weight of $b$ equals its own bond weight times $Z_i(b)$, the bond weights cancel identically when we compare the odds of $b$ against $b'$ before and after the edit.

Writing $S_b,U_b$ for the middle-slab buffers flanking $J_0$ and $H_{i,b}$ for the core transfer across $J_0$, the exact and capped middle-slab partition functions take the parallel forms
\[
 Z_i(b)=\sum_{s,t} C_{\rm ext}(t,s)\,(S_b H_{i,b} U_b)_{s,t}
 \qquad\text{vs.}\qquad
 \widehat Z_i(b)=\sum_{s,t} C_{\rm cap}(t,s)\,(S_b H_{i,b} U_b)_{s,t}.
\]
The argument separates into two steps. First, for a \emph{fixed} $b$, the buffers $S_b,U_b$ are identical for $i=1,2$ (since $A_1=A_2$ outside $J_0$), so~\eqref{eq:aniso-buffer-osc} shows that replacing the unknown long exterior $C_{\rm ext}$ by the short closure cap $C_{\rm cap}$ shifts $\log[Z_1(b)/Z_2(b)]$ by at most $4\epsilon$, and likewise for $b'$. Second, although $S_b,U_b$ may change when $b$ is replaced by $b'$, the cap $C_{\rm cap}$ itself---obtained by fixing common $A$- and $B$-cap matchings, adjusting parity with at most one $A$--$M$ dimer, and summing over all $M$-cap fillings---is identical for \emph{all four} combinations $(i,b)$. The resulting four-term cross ratio of $\widehat Z_i(b)$ is therefore the exact likelihood cross ratio on a single short reference cylinder of circumference at most $30n_0$. Applying~\eqref{eq:aniso-short-transverse} in its fixed seam class yields
\begin{equation}\label{eq:aniso-near-odds}
 \left|\log\frac{Z_1(b)Z_2(b')}{Z_2(b)Z_1(b')}\right|\le 8\epsilon+C\epsilon_T,
\end{equation}
so the normalized likelihood ratio stays within $[e^{-\Delta},e^\Delta]$ for $\Delta=8\epsilon+C\epsilon_T$, bounding the conditional TV distance by $e^\Delta-1=O(\epsilon+\epsilon_T)$.

\emph{Nested coupling and maximal correlation.}
Equipping the $B$-slab space with the connected two-block edit graph metric $\dist_B$ and coupling the nested exteriors $\text{ext}_{J_M},\dots,\text{ext}_{J_1}$ sequentially from coarsest to finest via the conditional form of~\eqref{eq:aniso-far-tv} and~\eqref{eq:aniso-near-odds} yields
\begin{equation}\label{eq:aniso-angle}
 \mathbb E\,\dist_B(B_1,B_2)\le C(\epsilon+\epsilon_T)+C\sum_{j\ge 1}j(e^{4\epsilon_j}-1)\le C'(\epsilon+\epsilon_T)=:\alpha_w,
\end{equation}
uniformly in $L$. Endowing the $A$-slab with the analogous edit metric $\dist_A$, the coupling shows that $Hf(A)=\mathbb E[f(B)\mid A]$ contracts Lipschitz constants by $\mathrm{Lip}_A(Hf)\le\alpha_w\mathrm{Lip}_B(f)$, and rotating the band by $180^\circ$ gives the dual bound $\mathrm{Lip}_B(H^*g)\le\alpha_w\mathrm{Lip}_A(g)$. Testing these two inequalities on the eigenfunctions of $H^*H$ bounds the maximal correlation by $\alpha_w<1/4$ once $w=w(I)$ is chosen sufficiently large.

\subsection{Direct strip KR gap and closure of Theorem~\ref{thm:aniso-kr}}\label{sec:aniso-strip-kr}

Static spatial decay along a strip does not automatically yield a dynamical spectral gap for single-interface resampling. To obtain a circumference-uniform microscopic KR gap on decorated cylinders of fixed width $h$, we analyze the strip interface chain directly via finite-interval block coupling.

\begin{lemma}[One-dimensional ring gap and interface comparison]\label{lem:aniso-1d-ring}
\begin{enumerate}[label=(\arabic*),itemsep=1pt,topsep=2pt]
\item On a ring of $n\ge 3$ variables with alphabets of size $\le S$ and positive pair weights $T_i(a_i,a_{i+1})$ of max/min ratio $\le r$ per matrix, setting $\ell=\lceil 4r\rceil+2$, the unit-rate single-site heat-bath chain has spectral gap $\ge[2(\ell+1)Sr^6]^{-1}$.
\item Slicing a periodic strip of length $N\ge 3b$ into $n\ge 3$ slabs of lengths in $[b,2b-1]$ with cut variables $a_i$, if $\gamma$ bounds the single-interface gap and $D_i^1,D_i^2$ denote the mean conditional variances of resampling slab $i$ or the pair of slabs meeting cut $i$ (plus cut $i$), then $\Var f\le\sum_i D_i^1(f)+\gamma^{-1}\sum_i D_i^2(f)$.
\end{enumerate}
\end{lemma}

\begin{proposition}[Circumference-uniform KR gap on arbitrarily decorated cylinders]\label{prop:aniso-strip-gap}
There exist absolute constants $b,C<\infty$ such that on every width-$h$ cylinder ($h\ge b$, period $P\ge 9$) with arbitrary deletions on either bounding row and any $z\in(0,1]$, every nonempty seam sector satisfies
\begin{equation}\label{eq:aniso-strip-gap}
 \gap(-\Lgen_{{\rm cyl},z})\ge\exp\bigl[-Ch(1+|\log z|)\bigr].
\end{equation}
\end{proposition}

The proof of Lemma~\ref{lem:aniso-1d-ring} and Proposition~\ref{prop:aniso-strip-gap} (Appendix~\ref{app:aniso-kr}) runs by direct block coupling: resampling intervals of length $\ell\asymp r$ on a positive-weight ring erases a single-site disagreement at rate $1$ while propagating boundary disagreements inward with expected Hamming length $\le 2r/\ell\le 1/2$, giving an $O(1)$ block-chain gap that compares to single-site updates at bounded cost. Slicing a width-$h$ cylinder into length-$O(1)$ slabs makes adjacent cut states mutually fillable (Lemma~\ref{lem:collar-fill}) with weight ratio $r\le\exp[C_b h(1+|\log z|)]$, and local KR irreducibility on two-slab blocks (Theorem~\ref{thm:localirred}) produces~\eqref{eq:aniso-strip-gap}.

\begin{corollary}[Same gapped phase as the isotropic liquid]\label{cor:aniso-phase}
Along every compact $I=[z_0,1]$, $H_0(z)$ defines a smooth, uniformly gapped local Hamiltonian path with four exact zero modes, placing the anisotropic KR $(4,6,8)$ model in the same gapped $\Z_2$ topological liquid phase as $z=1$ throughout $z\in(0,1]$.
\end{corollary}

\begin{proof}[Proof of Theorem~\ref{thm:aniso-kr} and Corollary~\ref{cor:aniso-phase}]
In the weak-tangent basis~\eqref{eq:aniso-unimodular} with $w=w(I)$ fixed so $\alpha_w<1/4$ in~\eqref{eq:aniso-angle}, partition the normal circle of $\T_{L,L}$ into slabs of width $w$ or $w+1$ and resample adjacent double slabs at unit rate within sector $s$. Overlapping pairs form three-slab bands with maximal correlation $\le\alpha_w<1/4$, nonadjacent updates commute, and sector KR connectivity (Proposition~\ref{prop:torusirred}) makes common invariants constant. Theorem~\ref{thm:opsquare} yields block gap $\ge 1-2\alpha_w>1/2$. Each double slab is an arbitrarily decorated cylinder of width $\le 2w+2$, so Proposition~\ref{prop:aniso-strip-gap} yields microscopic KR gap $\gamma(I,w)>0$, and double-counting moves gives $\gap(-\Lgen_{L,z,s})\ge\frac{1-2\alpha_w}{2}\gamma(I,w)=:g_I>0$. Uniform smoothness of $h_\gamma(z)$ on $I$ yields Corollary~\ref{cor:aniso-phase}.
\end{proof}

%% file: sec16_aniso_pure.tex
\section{Pure-lozenge liquid gap and single-patch selection on \texorpdfstring{$(0,1]$}{(0,1]}}\label{sec:aniso-pure}

\begin{theorem}[Uniform positive-fugacity gap on the pure $4$-cycle liquid branch]\label{thm:aniso-pure}
Fix $I=[z_0,1]\subset(0,1]$. There exist $L_I^{\rm pure}<\infty$ and $g_I^{\rm pure}>0$ such that for all even $L\ge L_I^{\rm pure}$, all $z\in I$, and all $s\in\Z_2^2$, $\gap_4(C_s)\ge g_I^{\rm pure}>0$.
\end{theorem}

Every route into a frozen island remains legal for $z>0$, but the routes no longer carry equal weight. The choice to leave a copy of the defect should now depend on how many diagonal dimers it creates. We must also change the shape of the updates: instead of resampling an entire square, we alternate strips parallel to the weak bonds.

\emph{Conditional projections.} In this section all averages use the Gibbs weights. In $L^2(\pi_{z,s})$ let $P_W=P_{W,z}^o$ condition on the complete exterior of $W$, and let $J_W=J_{W,z}$ condition also on the pure-lozenge orbit in $W$. For an orbit $\mathcal O$ in a fixed exterior fiber,
\[
 (J_W f)(D)=\frac{\sum_{D'\in\mathcal O}z^{n_d(D')}f(D')}
                        {\sum_{D'\in\mathcal O}z^{n_d(D')}}\qquad(D\in\mathcal O).
\]
These are orthogonal projections, with $P_W\le J_W$ and $J_{W^+}\le J_W$ for $W\subset W^+$. We use the same symbols for their conjugates under $f\mapsto\sqrt{\pi_{z,s}}f$ in the dimer Hilbert space, where each orbit vector has amplitudes proportional to $z^{n_d(D)/2}$; by~\eqref{eq:aniso-rk-ham}, $h_\lozenge(z)J_W=0$ for every lozenge inside $W$, so $\EE_{4,W}((I-J_W)f)=\EE_{4,W}(f)$.

\subsection{Gibbs-weighted defect writing and coarse polynomial liquid gap}\label{sec:aniso-pure-writing}

In the branching defect-writing flow inside $W^+$ (Section~\ref{sec:ms-softkill}), writing a butterfly into slot $i\in\{1,\dots,J\}$ ($J\asymp m^2$) changes the diagonal dimer count $n_d$ by a deterministic integer $\delta_i\in\{-2,0,2\}\subset[-4,4]$ fixed by the local root encoding before any random bits are drawn. Under fair coin flips, the Gibbs factor $z^{\sum_i\omega_i\delta_i}$ would distort leaf probabilities by $z^{\pm O(m^2)}$. Biasing the coins instead to match the equilibrium weights by taking independent bits
\[
 \Pr(\omega_i=1)=\frac{z^{\delta_i}}{1+z^{\delta_i}},\qquad c_{I,{\rm wt}}:=\log(1+z_0^4)>0,
\]
cancels $z^{\omega_i\delta_i}$ slot by slot within any fixed exterior conditioning, so from source $\sigma$ through startup state $\xi$ to the state $\tau_k$ after $k$ completed slots:
\begin{equation}\label{eq:aniso-weighted-flow}
 \frac{\mu(\sigma)\Pr(\omega_1,\dots,\omega_k)}{\mu(\tau_k)}
 =\frac{\mu(\sigma)}{\mu(\xi)}\prod_{i=1}^k(1+z^{\delta_i})^{-1}\le C_I e^{-c_{I,{\rm wt}} k}.
\end{equation}
Because intermediate stage-$j$ routing uses only $O(1+\sqrt j)$ flips (subexponential weight distortion $\exp[C_I(1+\sqrt j)]$ against exponential decay $e^{-c_{I,{\rm wt}}j/2}$), weighted Cauchy--Schwarz telescoping yields both the Gibbs-weighted soft-killing bound on the rooted bad event $K$ and the coarse polynomial liquid gap (Appendix~\ref{app:aniso-pure}):
\begin{equation}\label{eq:aniso-soft-kill}
 \mu(\1_K|u|^2)\le C_I\EE_{4,W^+}(u)+C_I|W^+|e^{-c_I m^2}\|u\|^2,
\end{equation}
\begin{equation}\label{eq:aniso-coarse-pure}
 \gap_4(C_s)\ge\frac{c'_I}{N}.
\end{equation}

\subsection{Three-layer buffered relaxation and proof of Theorem~\ref{thm:aniso-pure}}\label{sec:aniso-pure-buffered}

Part~\ref{part:ms} bounded $\|(I-P_W^o)u\|^2$ using the uniform fat-parallelogram KR gap. To keep every conditioning boundary along weak bonds, we instead work in the weak-tangent coordinates~\eqref{eq:aniso-unimodular} on three nested squares centered up to lattice rounding (Figure~\ref{fig:aniso-buffers}(c)):
\[
 W\ (\text{side }n)\ \subset\ V\ (\text{side }n+O_I(\log n))\ \subset\ W^+\ (\text{side }n'=n+2\lceil D'_I\log n\rceil),
\]
and replace full-square resampling by alternating weak-tangent strips inside $V$. The three layers play distinct roles: $W$ is the target square whose local variance we estimate; the middle square $V$ provides logarithmic longitudinal padding so that open strip ends do not spoil exponential mixing on $W$; and the outer square $W^+$ furnishes the borrowing collar needed to repair or soft-kill hard butterflies inside $V$. Specifically, slice $V$ into normal strips of width $w=w(I)$ whose longitudinal ends clear $W$ by at least $D_I\log n$, and let $K_0,K_1$ resample the even- or odd-indexed width-$2w$ open strips given the complementary internal seams and $V^c$. Away from the ends of $V$, the longitudinal screening bounds~\eqref{eq:aniso-far-tv}--\eqref{eq:aniso-near-odds} show that each alternating layer contracts elementary seam edits by $\alpha<1/2$, so after $k$ layers the supremum oscillation $M_k(i)$ at longitudinal block $i$ (distance $d(i)$ from the nearer end of $V$) obeys
\[
 M_k(i)\le 2\alpha^k+\frac{C_0}{1-\alpha}e^{-\lambda_0 d(i)}.
\]
Because two configurations agreeing outside $W$ differ only on interior blocks at distance $d(i)\ge cD_I\log n-O(1)$ from the ends of $V$, taking $k=\lceil B_I\log n\rceil$ layers $T=K_{i_1}\cdots K_{i_{k+1}}$ drives $\|(I-P_W)T\|_{\infty\to\infty}\le n^{-2p}$, and Riesz--Thorin interpolation yields $\|(I-P_W)T\|_{2\to 2}\le\sqrt{2}\,n^{-p}$. Meanwhile, every open width-$2w$ strip enjoys a uniform microscopic KR gap by the open-strip analogue of Proposition~\ref{prop:aniso-strip-gap}. Telescoping $u-Tu$ across the $k+1=O_I(\log n)$ layers then supplies the buffered color-orbit comparison (Appendix~\ref{app:aniso-pure}):
\begin{equation}\label{eq:aniso-buffered-local}
 \|(I-P_W)u\|^2\le C_I(\log n)^2\sum_{i,c}\Bigl\|\Bigl(I-\prod_{t\in c_i}(I-Q_t)\Bigr)u\Bigr\|^2+4n^{-2p}\|u\|^2.
\end{equation}

\begin{proof}[Proof of Theorem~\ref{thm:aniso-pure}]
Set $u=(I-J_{W^+})f$, $\mathcal V(n)=\sum_W\|(I-J_W)f\|^2$ over all translates of a side-$n$ square, and $E=\EE_4(f)$. Nesting gives $\|(I-J_W)f\|\le\|(I-P_W)u\|$. Apply~\eqref{eq:aniso-buffered-local} with $p=3$ on each $V^c$ fiber and integrate. Refine each color into $O(m^2)$ subcolors at separation $>4m+20$, with $m=\lceil K_I\sqrt{\log n}\rceil$.

The projectors within a color commute. In their joint eigenbasis the saturated projection is the indicator that at least one eigenvalue equals one, so it is bounded above both by the sum of the subcolor indicators and by the identity. As in Appendix~\ref{app:ms-borrow-proof}, badness is constant along each sparse orbit. On cheap orbits the repair changes only $m$ sites, so the weight ratio between the source and any intermediate state is at most $z_0^{-m}$. Together with the lattice-animal count and the lower bound on the heat-bath rates, this costs at most $e^{C_I m}\EE_{4,W^+}(f)$, including both layers. On a bad orbit we pay its full squared norm only once per subcolor. Apply~\eqref{eq:aniso-soft-kill} unless $V$ agrees throughout with a frozen template. In the latter case $J_W f=f$ pointwise, and $u=(J_W-J_{W^+})f$ there. The enlarged squares are translates of the same side-$n'$ square, so summing this last cost over translations gives at most $\mathcal V(n')-\mathcal V(n)$. We obtain
\begin{equation}\label{eq:aniso-pure-rec}
 \mathcal V(n)\le B_n E+b_n\bigl[\mathcal V(n')-\mathcal V(n)\bigr]+h_n \mathcal V(n'),
\end{equation}
with $B_n=C_I n^2(\log n)^2 e^{C_I m}$, $b_n=C_I(\log n)^2 m^2$, and $h_n=C_I(\log n)^2 m^2 n^2 e^{-c_I m^2}+4n^{-6}$.

Subtract the projection onto $\ker H_4(z)$, which changes neither $\mathcal V$ nor $E$. Choose $K_I$ large so $h_n\le1/2$ for large $n$. Then $\eta_n=(1-h_n)/(1+b_n)\ge c_I/(\log n)^3$. For $G(n)=C'_I n^2(\log n)^2 e^{C'_I\sqrt{\log n}}\ge4B_n$, we have $G(n')/G(n)=1+O_I((\log n)/n)\le1+\eta_n/4$ beyond a fixed scale. Rearrangement gives $\mathcal V(n)-G(n)E\le(1-\eta_n)[\mathcal V(n')-G(n')E]$. From $n\le L/8$ to the first side $\ge L/5$ (still $<L/4$), this contracts the terminal bound $N\|f\|^2\le C_I N^2 E$ from~\eqref{eq:aniso-coarse-pure} by $\exp[-c_I L/(\log L)^4]$. Hence $\mathcal V(n)\le(G(n)+o_L(1))E$ uniformly above the fixed scale; nesting covers smaller squares after enlarging the constant.

Finally, each heat-bath projector $h_\lozenge(z)$ satisfies $h_\lozenge(z)^2=h_\lozenge(z)$ with the same $8$-neighbor commutator support as in Lemma~\ref{lem:ms-lower-Fn}, so any liquid eigenfunction with $0<\gamma_4\le k^{-2}$ obeys the sine-bell lower bound $\mathcal V(k+2)\ge ck^4 E$. Since $G(k+2)=o(k^4)$, fixing $k=k(I)$ sufficiently large forces $\gap_4(C_s)\ge g_I^{\rm pure}>0$.
\end{proof}

\subsection{Single-patch four-state isolation}\label{sec:aniso-selector}

Even a single local potential patch suffices to lift all descending frozen singletons above a gapped four-state band:

\begin{corollary}[Single-patch four-state band isolation]\label{cor:aniso-selector}
Let $D=H_2$ be the fixed graph-radius-$2$ hexagon centered at $o$ (containing every lozenge incident to $o$) and let $A_D$ indicate an active lozenge incident to $o$. Writing $g_{\rm KR}(1):=\gap(H_{\rm KR}(1))$ and setting $p_I^{\rm sel}:=\frac{4z_0^4}{289(12+z_0^4)}$ and $0<\lambda<\frac12\min(g_I^{\rm pure},g_{\rm KR}(1))$ ($\lambda<U/2$ on edge qubits), $H_{\rm sel}(z):=H_4(z)-\lambda A_D$ has one negative eigenvalue per sector, satisfies $E_5-E_4\ge\lambda p_I^{\rm sel}>0$ and internal splitting $E_4-E_1=O_k(L^{-k})$ for every fixed $k$ on all large even square tori and $z\in I$, and connects by a finite-range uniformly gapped four-state band path to $H_{\rm KR}(1)$.
\end{corollary}

\begin{proof}[Proof of Corollary~\ref{cor:aniso-selector}]
For each vertex $v\in\T_{L,L}$, let $I_v$ be the diagonal indicator that at least one of the $12$ lozenges incident to $v$ is active, so $A_D=I_o$. On the $17\times 17$ square $Q_0=o+[-8,8]^2$ ($|Q_0|=289$, embedded for $L\ge 18$), every active lozenge inside $Q_0$ is incident to four vertices of $Q_0$, giving $\sum_{v\in Q_0}I_v\ge 4\,\1_{\mathcal A_{Q_0}}$, where $\mathcal A_{Q_0}$ indicates at least one active lozenge inside $Q_0$. Conditioning on $Q_0^c$, Proposition~\ref{prop:ms-planting} gives $\langle\psi_s(z),\1_{\mathcal A_{Q_0}}\psi_s(z)\rangle\ge p_*(z_0):=\frac{z_0^4}{12+z_0^4}$. Because unit lattice translations on an even square torus $\T_{L,L}$ preserve each winding sector $\PM_s$ and the Gibbs weight $z^{n_d}$, $\langle\psi_s(z),I_v\psi_s(z)\rangle=\langle\psi_s(z),A_D\psi_s(z)\rangle$ for all $v$, whence $\langle\psi_s(z),A_D\psi_s(z)\rangle\ge\frac{4}{289}p_*(z_0)=p_I^{\rm sel}$ uniformly across $s\in\Z_2^2$ and $z\in I$.

Since $A_D$ is diagonal, it preserves $C_s$ and vanishes on every frozen singleton. By Theorem~\ref{thm:aniso-pure}, the second eigenvalue within $C_s$ is at least $g_I^{\rm pure}-\lambda>0$. Hence the second eigenvalue in the full sector is nonnegative. Adding $u[H_{\rm KR}(z)-H_4(z)]$ for $0\le u\le1$ can only raise it. The trial state $\psi_s(z)$ still has energy at most $-\lambda p_I^{\rm sel}$, since the added terms annihilate it. This gives one negative level per sector and a gap of at least $\lambda p_I^{\rm sel}$.

First vary the fugacity from $z$ to $1$ at fixed patch strength, then turn on the additional cycles at $z=1$. The preceding estimate holds on both segments. Finally remove the patch along $H_{\rm KR}(1)-v\lambda A_D$, $v$ decreasing from $1$ to $0$. Since $0\le A_D\le I$, min--max gives $E_4\le0$ and $E_5\ge g_{\rm KR}(1)-v\lambda\ge g_{\rm KR}(1)/2$. The latter has a volume-independent lower bound by Theorem~\ref{thm:aniso-kr}. On edge qubits the defect blocks stay above $U-\lambda>U/2$ on all three segments.

For fixed $\lambda$ the resulting three-segment path is finite range and uniformly gapped above the four states. Reparametrizing smoothly at the two segment corners, pull back each local term to the reference endpoint by spectral flow~\cite{BMNS12}, truncating at radius $\kappa L$ for small fixed $\kappa$. The truncation error decays faster than any power, and the compression of the truncated term is exponentially close to a scalar by Theorem~\ref{thm:main}(c). Summing over $O(L^2)$ terms bounds the internal splitting by $O_k(L^{-k})$ for every fixed $k$.
\end{proof}

%% file: sec17_aniso_offrk.tex
\section{Leaving the RK line on \texorpdfstring{$(0,1]$}{(0,1]}: LTQO, open tubes, and the \texorpdfstring{$V<t$}{V < t} liquid phase}\label{sec:aniso-offrk}

Inside a weak-tangent square $Q_{x,n}$ of side $2n+1$, longitudinal screening along a corridor of height $h$ requires length $5h^2\le n$, leaving a usable normal buffer of thickness $h\asymp\sqrt n$. Although the resulting boundary-insensitivity error $e^{-c_I\sqrt n}$ is stretched-exponential rather than exponential in $n$, it still decays fast enough to remain summable against the box-projector costs derived below, yielding both an open perturbation tube around $H_0(z)$ and a one-sided liquid phase for $H_4(z)-\lambda A$ (Appendix~\ref{app:aniso-offrk}).

\begin{theorem}[Off-RK stability across {$(0,1]$}: torus LTQO, open tubes, and the $V<t$ liquid phase]\label{thm:aniso-offrk}
Fix $I=[z_0,1]\subset(0,1]$:
\begin{enumerate}[label=(\alph*)]
\item There exist $C_I,\mu_I>0$ and, for each $z\in I$, a local infinite-plane functional $m_z$ such that on every even-by-even torus $\T_{L_1,L_2}$ ($L=\min(L_1,L_2)\ge 4$, arbitrary aspect ratio), for all $z\in I$, every $A$ supported in a ball of radius $r<L/4$, and all $s,s'\in\Z_2^2$, $\langle\psi_{s'}(z),A\psi_s(z)\rangle=0$ ($s'\neq s$) and $|\langle\psi_s(z),A\psi_s(z)\rangle-m_z(A)|\le C_I\|A\|\exp(C_I r-\mu_I L)$. On even square tori ($L\ge L_{\rm br}^{\rm MS}$), the same bound transfers to the four pure-lozenge liquid RK states $\phi_s(z):=\sqrt{\pi_{z,s}(\cdot\mid C_s)}$ up to $O(\|A\|e^{-0.145N})$ (Appendix~\ref{app:aniso-offrk}).
\item For every $U,a>0$, there exist $J_I,C'_I,c'_I>0$ and $L_I<\infty$ such that on even square tori ($L\ge L_I$), for all $z\in I$, $\|\Phi\|_a<J_I$, and $u\in[0,1]$, $H_0(z)+uV_\Phi$ satisfies $E_5-E_4\ge\frac12\min(U,g_I)$ and $E_4-E_1\le C'_I e^{-c'_I L}$.
\item For $H(\lambda)=H_4(z)-\lambda A$ ($A=\sum_\lozenge\Pi_\lozenge$) on $\mathcal H_{\T_{L,L}}$, there exist $\delta_I,g,a_I,c,C>0$ and $L_0(I)<\infty$ such that for all even $L\ge L_0(I)$, $z\in I$, and $0<\lambda<\delta_I$, $E_4-E_1\le Ce^{-cL}$ and $E_5-E_4\ge\min\{g,\,a_I\lambda N\}$, with a uniformly quasi-local gapped path to $H_{\rm KR}(1)$ once $a_I\lambda N\ge g$. For any fixed $U>0$, the same holds on $(\C^2)^{\otimes E}$ (with thresholds $\delta_{I,U}$ and $L_{0,U}(I)$) with fifth-eigenvalue gap $\ge\min\{g,\,a_I\lambda N,\,U/2\}$.
\end{enumerate}
\end{theorem}

\subsection{Torus LTQO across all positive fugacities: proof of Theorem~\ref{thm:aniso-offrk}(a)}\label{sec:aniso-ltqo}

Changing a twist can reverse the sign of a Green function across its seam, even for two adjacent sites. To compare local probabilities we move the seams away from the probe, keeping track of the signs in the sector sum.

\begin{proof}[Proof of Theorem~\ref{thm:aniso-offrk}(a)]
On an even-by-even torus $\T_{L_1,L_2}$ with $L=\min(L_1,L_2)\ge 4$, $W=\max(L_1,L_2)$, and arbitrary aspect ratio, weighting the Kasteleyn orientation of Section~\ref{sec:kasteleyn-planar} by $(1,1,z)$ and seam twists $(-1)^{\theta\cdot c(e)}$ ($\theta\in\{0,1\}^2$) yields two-site Bloch singular values $E_z(p,q)$ ($p=k_1/2$, $q=k_2$) satisfying
\begin{equation}\label{eq:aniso-bulk-mass}
 E_z^2=4\{\sin^2 p+\sin^2 q+z^2\cos^2(q-p)\},\qquad
 \delta(z):=\min E_z=\begin{cases}2z,& 0<z\le 1/\sqrt{2},\\ \sqrt{4-z^{-2}},& 1/\sqrt{2}\le z\le 1.\end{cases}
\end{equation}
The minimum here is over continuous momenta: at fixed $d=q-p$, minimizing $E_z^2/4$ over $p$ gives $1-|\cos d|+z^2\cos^2 d$. Each finite twisted grid inherits this lower bound. In the original seam convention the signs of the individual matching terms are independent of $z$. The Pfaffians themselves cannot change sign along $[z_0,1]$, since no twisted matrix becomes singular. Thus, with $\epsilon_{\theta,s}$ as in Lemma~\ref{lem:signs}(b),
\[
 P_\theta:=\Pf K_{\theta,z}=\sum_s\epsilon_{\theta,s}Z_s(z),\qquad
 4Z_s(z)=\sum_\theta\epsilon_{\theta,s}P_\theta,\qquad
 P_{00}<0<P_\theta\quad(\theta\ne00).
\]
Shifting the momenta to $|\operatorname{Im}k_j|\le\eta$ changes the symbol by at most $6(e^{2\eta}-1)$. For small $\eta=\eta(I)>0$ the inverse norm stays below $2/\delta(z_0)$, giving uniform exponential Fourier decay for the inverse symbol and $\log E_z$. In the sum of $\log E_z$ over a twisted grid, changing $\theta_j$ retains only odd winding harmonics in direction $j$ in the difference. Hence
$|\log|P_\theta|-\log|P_{\theta\oplus e_j}||\le C_I LWe^{-\nu_I L_j}$.

For $L$ sufficiently large, lift the patch and all endpoints of its crossing edges to a common fundamental rectangle, with coordinate spans at most $2r+4$ for $r<L/4$. For each twist let $S_\theta$ be the diagonal sign change moving both seams to the boundary of this rectangle and set $\widetilde K_{\theta,z}=S_\theta K_{\theta,z}S_\theta$. With $u,v$ denoting the lifted representatives, periodization gives
\[
 \widetilde K_{\theta,z}^{-1}(u,v)=
 \sum_{m\in\Z^2}(-1)^{\theta\cdot m}
 G_{\infty,z}\bigl(u,v+(m_1L_1,m_2L_2)\bigr).
\]
Indeed, the sum converges absolutely, has the prescribed twists and gives the unit source on applying the stencil, which is periodic since both sides are even. For $m\ne0$ the image distance is at least $\max_i|m_i|L_i-(2r+4)\ge\frac14\max_i|m_i|L_i$ for $L\ge16$. Subtracting the plane kernel removes $m=0$; changing the $j$th twist leaves only odd $m_j$. Summing the two geometric tails, decreasing $\nu_I$ if necessary, gives on this patch
\begin{equation}\label{eq:aniso-ltqo-images}
 \begin{aligned}
 \max_{u,v}|\widetilde K_{\theta,z}^{-1}(u,v)-G_{\infty,z}(u,v)|&\le C_I e^{-\nu_I L},\\
 \max_{u,v}|\widetilde K_{\theta,z}^{-1}(u,v)-\widetilde K_{\theta\oplus e_j,z}^{-1}(u,v)|&\le C_I e^{-\nu_I L_j}.
 \end{aligned}
\end{equation}
For disjoint edges $E=((u_1,v_1),\dots,(u_k,v_k))$ with endpoints $V$ in the indicated order, the complementary Pfaffian identity gives
\begin{equation}\label{eq:aniso-weighted-inclusion}
 F_\theta(E)=(-1)^k\prod_{i=1}^k K_{\theta,z}(u_i,v_i)\,\Pf\bigl((K_{\theta,z}^{-1})_{V,V}\bigr),\qquad
 \mu_{z,s}(E)=\frac{\sum_\theta\epsilon_{\theta,s}P_\theta F_\theta(E)}{\sum_\theta\epsilon_{\theta,s}P_\theta}.
\end{equation}
Each endpoint sign occurs twice in $F_\theta(E)$, once in the edge product and once in the inverse minor. Thus we may use $\widetilde K_{\theta,z}$ there while keeping $P_\theta$ and $\epsilon_{\theta,s}$ in the original gauge. The plane expression uses $G_{\infty,z}$.

For $D=B_{\lfloor r\rfloor+1}$ and $b=|\Gamma_D|=O(r+1)$, the Pfaffian cofactor argument of Proposition~\ref{prop:ltqo} costs at most $(b+1)^2\max(1,\delta(z_0)^{-1})^b$ for $k\le b$. Pairing twists along the long period $L_j=W$ as in that proposition and applying inclusion--exclusion over $\Gamma_D$ gives $\sum_w|p_s(w)-p_\infty(w)|\le C_I e^{C_I(r+1)-\nu_I L/2}$. Conditioning on $w$ leaves a normalized Gibbs vector $u_w$ independent of the exterior. This gives the claimed estimate with $m_z(A):=\sum_w p_\infty(w)\langle u_w,Au_w\rangle$ and $\mu_I=\nu_I/2$. For bounded $L$ the diagonal estimate follows by increasing $C_I$ and using the state norm bound. For every allowed $L$, cuts can avoid the edges incident to the support ball since $2\lfloor r\rfloor+2<L$; hence the off-sector matrix elements vanish.
\end{proof}

\subsection{Mesoscopic \texorpdfstring{$\sqrt{n}$}{sqrt(n)}-scale static buffer and summed projector cost}\label{sec:aniso-meso}

On $(\C^2)^{\otimes E}$, for a weak-tangent square $Q=Q_{x,n}=x+[-n,n]^2$, let $h_Q$ sum all vertex penalties $U(\1-\1_{\{1\}}(N_v))$ ($v\in Q$) and KR cycle projectors wholly inside $Q$, let $P_Q:=\1_{\{0\}}(h_Q)$, and put $\Pi:=\sum_s|\psi_s(z)\rangle\langle\psi_s(z)|$. Then $\Pi\le P_{Q_{x,n+1}}\le P_{Q_{x,n}}$ and $\sum_x h_{Q_{x,n}}\le C(n+1)^2 H_0(z)$ for $n\le L/C_0$.

\begin{lemma}[Mesoscopic $\sqrt{n}$-scale static buffer]\label{lem:aniso-meso-static}
Uniformly on $I=[z_0,1]$, for every weak-tangent square $Q=Q_{x,n}$ ($n\le L/C_0$) and every operator $A$ supported within distance $r\le\eta_I\sqrt{n}$ of $x$ ($\eta_I>0$ small),
\begin{equation}\label{eq:aniso-meso-static}
 \|P_Q A P_Q-m_z(A)P_Q\|\le C_I\|A\|e^{-c_I\sqrt{n}},\qquad
 \|A P_Q\|\le\|A\Pi\|+C_I\|A\|e^{-c_I\sqrt{n}/2}.
\end{equation}
\end{lemma}

Take a weak-tangent corridor $R\subset Q_{x,n}$ of normal height $h\asymp\sqrt n$ and length $5h^2\le n$, centered up to lattice rounding (Figure~\ref{fig:aniso-buffers}(d)). Condition on its exterior. The two buffers flanking the central block screen the open ends to accuracy $e^{C_I h-c_I h^2}$. We can therefore replace the two end blocks by one cap of the required parity. On the resulting period-$4h^2$ cylinder, seam balance~\eqref{eq:aniso-seam-balance} removes the class constraint, and normal decay from the weak faces gives $O_I(e^{-c_I\sqrt n})$ agreement with $m_z$ (Appendix~\ref{app:aniso-offrk}).

\begin{lemma}[Summed projector cost on even square tori]\label{lem:aniso-sum-proj}
On $(\C^2)^{\otimes E}$, $S_n:=\sum_x(\1-P_{Q_{x,n}})$ ($1\le n\le L/C_0$) satisfies
\begin{equation}\label{eq:aniso-sum-proj}
 S_n\le D_{I,U}(n+1)^2\log^2(n+2)\,H_0(z).
\end{equation}
\end{lemma}

\begin{proof}
Take $C_0\ge32$. For $n$ above a fixed threshold with $2n\le L/C_0$, the padded square $V$ for $Q=Q_{x,n}$ fits inside $Q'=Q_{x,2n}$. If $Q'$ contains a defect, $I-P_Q\le h_{Q'}/U$. Otherwise apply~\eqref{eq:aniso-buffered-local} at side $2n+1$ with $p=3$ on each matching fiber of $Q'$, using $u=(I-P_{Q'})f$. Nesting gives $(I-P_Q)u=(I-P_Q)f$. Each color projection is bounded by the sum of its cycle projections, which annihilate $P_{Q'}$. Each term occurs in at most two layers. Thus
\[
 I-P_Q\le C_{I,U}\log^2(n+2)\,h_{Q'}+C_I n^{-6}(I-P_{Q'}).
\]
After summing over $x$, put $a_n=(n+1)^2\log^2(n+2)$. Since $a_{2n}/a_n\le16$, we have
\[
 S_n/a_n\le A_{I,U}H_0(z)+16 C_I n^{-6} S_{2n}/a_{2n}.
\]
Choose the threshold $n_0$ so that $16C_I n_0^{-6}\le1/2$. For $L/(2C_0)<n\le L/C_0$, Theorem~\ref{thm:aniso-kr} gives $S_n\le L^2(I-\Pi)\le L^2 H_0(z)/\min(U,g_I)$. The geometric series down to $n_0$ is uniformly bounded; $S_n\le S_{n_0}$ covers smaller radii. For the finitely many smaller tori with $n_0>L/C_0$, use the positive finite-box gaps on the compact interval $I$ and the local incidence bound.
\end{proof}

\subsection{Open non-RK perturbation tubes and the extensive \texorpdfstring{$V<t$}{V < t} phase}\label{sec:aniso-vt}

Whereas the isotropic thick-buffer estimate allowed the probe radius to grow linearly with the box radius $n$, Lemma~\ref{lem:aniso-meso-static} accommodates probes up to $m(n)=\lfloor\eta'\sqrt n\rfloor$. Stability hinges on whether the spectral-flow truncation error at radius $m(n)$ remains summable against the summed cost of the box projections, which differs between the reference and pure-lozenge dynamics (Appendix~\ref{app:aniso-offrk}).

\paragraph{Open non-RK tubes around $H_0(z)$ (Theorem~\ref{thm:aniso-offrk}(b)).}
Setting $\lambda=u\|\Phi\|_a$, the spectral flow of~\cite{NSY22} maps $H_0(z)+uV_\Phi$ into $H_0(z)+\sum_x X_x$ with rapidly decreasing truncation error $\|X_x-X_x^{[r]}\|\le C\lambda F(r)$. Evaluated at $r=m(n)=\lfloor\eta'\sqrt n\rfloor$, this error still decays faster than every inverse power of $n$ and easily absorbs the $(n+1)^2\log^2(n+2)$ prefactor of Lemma~\ref{lem:aniso-sum-proj}. Telescoping as in Section~\ref{sec:stab-gap} therefore yields the relative form bound $\pm W_0\le b_I\lambda H_0(z)$, keeping the gap open, after which Gaussian transport (Lemma~\ref{lem:gaussian-transport}) establishes the exponential splitting $C'_I e^{-c'_I L}$.

\paragraph{Extensive $V<t$ pure-lozenge liquid phase (Theorem~\ref{thm:aniso-offrk}(c)).}
On centered weak-tangent squares $W_{x,n}:=Q_{x,n}$ ($1\le n\le L/10$), augmenting the weighted KR-fiber projection $P_W^o$ by all locally lozenge-inactive fillings yields the comparison projector $P_W^\star$ ($P_W^o\le P_W^\star\le J_W$, $P_{W^+}^\star\le P_W^\star$). Running the three-layer recursion~\eqref{eq:aniso-pure-rec} for $\mathcal V^\star(n)=\sum_x\|(\1-P_{W_{x,n}}^\star)f\|^2$ gives the quadratic-form bound
\begin{equation}\label{eq:aniso-frozen-form}
 \sum_x\bigl(\1-P_{W_{x,n}}^\star\bigr)\le G(n)\,H_4(z),\qquad
 G(n)=C_I(n+1)^2\log^2(2+n)\,e^{C_I\sqrt{\log(2+n)}},
\end{equation}
where $n$ denotes the box radius and the recursion tracks side length $2n+1$. For $n\ge8$, butterfly planting on the central $17\times17$ square guarantees conditional active-lozenge probability at least $p_I^{\rm core}:=z_0^4/(12+z_0^4)$ (Proposition~\ref{prop:ms-planting}), playing the role of the $12$-template count in~\eqref{eq:ms-gram13}. Any local operator $Z$ annihilating inactive fillings therefore satisfies
\begin{equation}\label{eq:aniso-weighted-gram}
 \|Z P_W^\star\|\le (p_I^{\rm core})^{-1/2}\|Z P_W^o\|.
\end{equation}
The nonnegative Gevrey filter of Section~\ref{sec:ms-liquid-bootstrap} produces a negative part $Z_{p,R}$ that annihilates all fillings inactive in $B_R(p)$, with truncation error $O(ua_p e^{-c n^{1/4}})$ at $R_n=\lfloor\eta\sqrt n\rfloor$---still stretched-exponential in $n$ and hence summable against $G(n)$ to close the one-sided bootstrap on every liquid branch. Meanwhile, square-lattice domino tilings provide the uniform lower bound $Z_s(z)\ge e^{0.29N}$ for all large even $L$ and $z\in[0,1]$, suppressing the frozen weight below $12e^{-0.29N}$ and transferring torus LTQO to the liquid RK projections.

\begin{figure}[htbp]
\centering
\includegraphics[width=\textwidth]{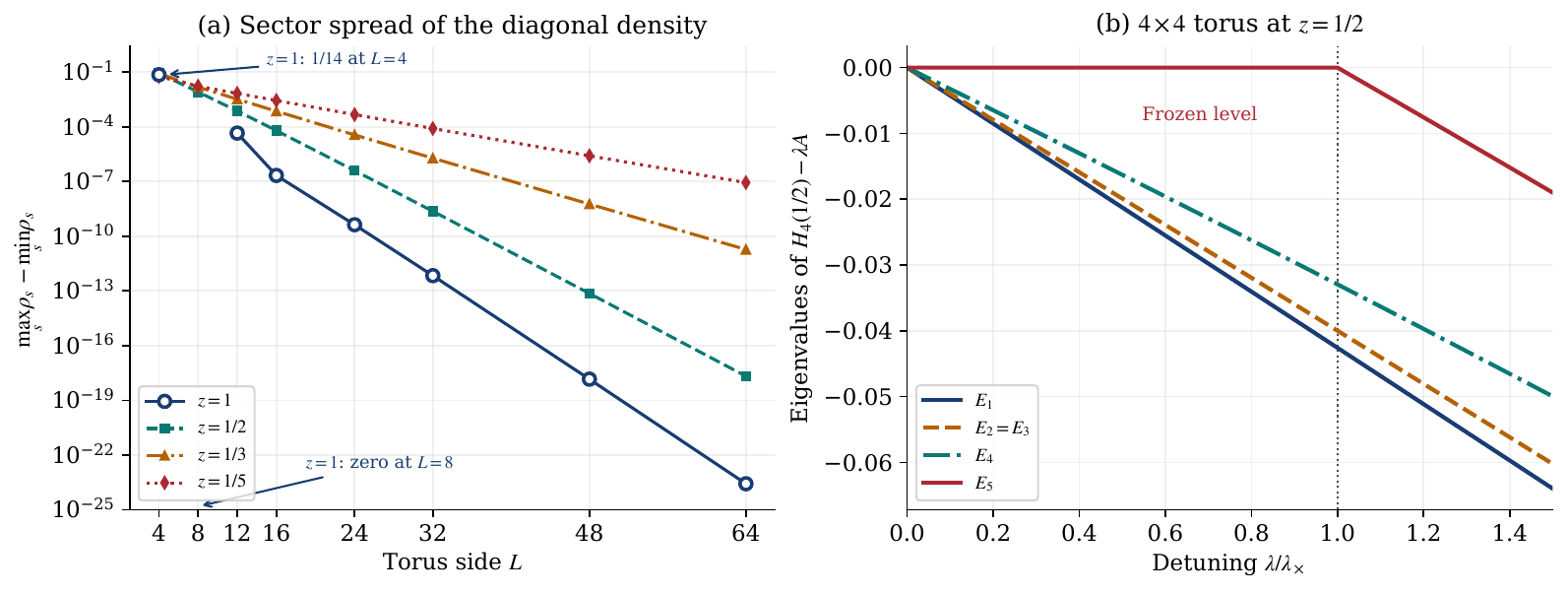}
\caption{(a) Sector spread of the diagonal dimer density at $L=4,8,12,16,24,32,48,64$. At $z=1$ the spread is $1/14$ at $L=4$, vanishes identically at $L=8$ (all four densities equal $1/6$, marked separately on the logarithmic plot), and decays exponentially for $L\ge 12$. (b) Lowest five levels of $H_4(1/2)-\lambda A$ on the $4\times4$ torus. The first liquid excitation crosses the frozen level at $\lambda_\times\simeq0.007813$ (Appendix~\ref{app:cert}).}
\label{fig:aniso-ltqo-vt}
\end{figure}

Branchwise Gaussian transport then yields $E_4-E_1\le Ce^{-cL}$ across $0<\lambda<\delta_I$. Once $a_I\lambda N\ge g$, every frozen covering lies at least $g$ above the four-state liquid band, and concatenating the two-segment path of Section~\ref{sec:ms-liquid-path} with Corollary~\ref{cor:aniso-phase} connects $H_4(z)-\lambda A$ to $H_{\rm KR}(1)=H_{\boldsymbol 1}/2$. Figure~\ref{fig:aniso-ltqo-vt} illustrates the sector spread of the diagonal dimer density and the finite-size crossing of the frozen level on a small torus.

%% file: sec14_open.tex
\section{Open problems}\label{sec:open-problems}

The two dynamics have the same equilibrium weights. A triangle flip, however, can separate a pair that a lozenge flip would simply remove. The most immediate open question is whether this microscopic difference changes the longest relaxation time near the square lattice.
\begin{enumerate}[label=(\arabic*)]
\item \emph{Sharpness of the $z\downarrow 0$ gap exponents and the $(V/t, z)$ phase diagram.} Are the variational upper bounds $O(z^2)$ for $H_{\rm KR}(z)$ and $O(z^4\log(1/z))$ for $H_4(z)$ in Theorem~\ref{thm:aniso-closing} saturated by lower bounds of the same order as $z\downarrow 0$, so that the slowest modes of the two dynamics indeed approach the square-lattice limit on different time scales? Away from $z\downarrow 0$, obtain quantitative bounds probing the full numerical RVB window $0.8\lesssim V/t<1$~\cite{MS01,RFBIM05} and the crystallization transition at smaller $V/t$.
\item \emph{Excitations above a pinned monomer and topological spin.} The RK terms conserve every $N_v$, so a bare monomer cannot hop. In the positive sum of local energies the single-monomer threshold is $U$: $\sum_{v\in R}D_v\ge(1-L_R)/2$ by~\eqref{eq:closed-vison}, $L_R\to-I$ strongly in $\pi_{\omega_x}$, and $\Omega_x$ has one defect and zero flip energy. Is there a gap above this energy with the monomer pinned at $x$? What dispersion results when translation-invariant hopping is allowed? Determine also whether the bare monomer has $q(e)=+1$ or $-1$.
\item \emph{Approximate Haag duality and almost-localized sectors.} Extend Theorem~\ref{thm:completeness} from the strict cone criterion~\eqref{eq:strict-cone} to general almost-localized superselection sectors by proving approximate Haag duality~\cite{Oga22,OPGR25}, the strong approximate split property~\cite{CNN20}, or a finite two-cone Kosaki--Longo index~\cite{Naa13} for the pure RK state $\omega$.
\item \emph{Microscopic gapped paths to Kitaev's toric code.} Construct a uniformly gapped, strictly finite-range Hamiltonian path on $(\C^2)^{\otimes E}$ joining $\widetilde H_{0,\boldsymbol r}$ (and $H_{\rm MS}(t,V)$ for $V<t$) to a commuting-projector toric-code Hamiltonian, and decide whether $H_{\rm MS}(t,V)$ connects to $H^{(4,6,8)}$ along a translation-invariant, strictly finite-range bare-coupling curve whose couplings are independent of the torus size (Remark~\ref{rem:ms-finite-range-path} gives an inhomogeneous finite-range bare-coupling path using a fixed $17\times 17$ patch).
\item \emph{Lattice-symmetric perturbations at arbitrary aspect ratios.} Proposition~\ref{prop:aspect-counterexample}(b) breaks rotational symmetry via a directional single-edge field. Does open-ball stability (in particular uniform RK detuning $v-t$) persist uniformly across all aspect ratios when the perturbation preserves the full triangular lattice symmetry, and does the pure-lozenge liquid gap of Theorem~\ref{thm:ms-gap} extend uniformly to arbitrary aspect ratios?
\end{enumerate}

%% file: appF_combinatorial.tex
\section{Combinatorial proofs of irreducibility}\label{app:irred}

Table~\ref{tab:localirred} records the boundary-condition disconnection counts discussed in Remark~\ref{rem:needed}, followed by the combinatorial proofs of Lemmas~\ref{lem:ribbon}--\ref{lem:routing} and Propositions~\ref{prop:cylconn}--\ref{prop:torusirred} from Section~\ref{sec:irred}.

\begin{table}[htbp]
\centering\small
\begin{tabular}{lrrrrr}
\toprule
Block & Admissible $S$ & $\{L\}$ & $\{L,T\}$ & $\{L,B\}$ & $\{L,T,B\}$ \\
\midrule
Parallelogram $3\times 4$ & $378$ & $30$ & $1$ & $26$ & $0$ \\
Parallelogram $4\times 4$ & $1{,}550$ & $260$ & $33$ & $142$ & $0$ \\
Parallelogram $4\times 5$ & $6{,}263$ & $1{,}441$ & $190$ & $636$ & $0$ \\
Hexagon, radius $2$ & $2{,}046$ & $592$ & $86$ & $214$ & $0$ \\
Parallelogram $5\times 5$ & $25{,}086$ & $6{,}948$ & $486$ & -- & $0$ \\
Parallelogram $4\times 6$ & $25{,}079$ & $7{,}175$ & -- & -- & $0$ \\
Parallelogram $6\times 6$ & $401{,}408$ & $79{,}421$ & -- & -- & $0$ \\
\bottomrule
\end{tabular}
\caption{Number of outer-face subsets $S$ for which the flip graph of $\PM(Q\setminus S)$ is disconnected, by move set (Appendix~\ref{app:cert}).}
\label{tab:localirred}
\end{table}

\begin{proof}[Proof of Lemma~\ref{lem:ribbon}]
Define a \emph{ribbon} to be a pair of adjacent rows, one full (inner) and one with arbitrary deletions (outer). Each horizontal bond in the inner row forms a triangle with a unique site of the outer row, and these sites exhaust the outer row. Traversing the inner row and replacing each bond by the two edges through its outer site whenever that site is retained produces a simple Hamiltonian cycle of the ribbon that winds once around the circumference. If the ribbon has an odd number of retained vertices, then an odd number of outer sites were deleted, so at least one inner horizontal bond $uv$ remains undiverted.

Partition the band into the bottom ribbon (rows $0,1$), the individual full middle rows $2,\dots,H-3$, and the top ribbon (rows $H-2,H-1$). This yields components $R_1,\dots,R_m$ ordered from bottom to top, each equipped with a once-winding Hamiltonian cycle. Define $\delta_i:=|R_1|+\dots+|R_i|\bmod 2$, so that $\delta_m=0$. Place a single vertical bridge edge between $R_i$ and $R_{i+1}$ if and only if $\delta_i=1$. Then each component $R_i$ contains $e_i=\delta_{i-1}+\delta_i\in\{0,1,2\}$ bridge endpoints (with $\delta_0=0$), and $|R_i|-e_i$ is even. Whenever $e_i=2$ (which happens only on full middle rows), we place the two endpoints at horizontally adjacent sites by routing the outgoing bridge from the horizontal neighbour of the incoming endpoint. Removing $0$, $1$, or $2$ adjacent vertices from a cycle leaves an even cycle or an even path, which can be matched by alternating edges. This constructs a perfect matching.

To obtain both seam parities, consider two cases. If some component $R_i$ carries no bridge endpoint, then its two alternating matchings differ along its once-winding Hamiltonian cycle and hence have opposite seam parities. Otherwise $\delta_1=1$, so the bottom ribbon $R_1$ has odd size and carries one bridge endpoint. Choose an undiverted inner horizontal bond $uv$ of $R_1$, and let $w$ be the common neighbour of $u$ and $v$ in the facing full row of $R_2$. Using either $uw$ or $vw$ as the bridge edge and completing $R_2,\dots,R_m$ identically from the fixed site $w$ gives two perfect matchings. Their restrictions to $R_1$ differ along the arc of $R_1$'s Hamiltonian cycle complementary to $uv$, so their global symmetric difference is that Hamiltonian cycle with $uv$ replaced by $uwv$, which still winds once around the cylinder. Thus the two matchings have opposite seam parities.
\end{proof}

\begin{proof}[Proof of Lemma~\ref{lem:nonempty}]
Since $L_1L_2$ is even and $L_1,L_2\ge 3$, we have $\max(L_1,L_2)\ge 4$. Using the lattice automorphism $(x,y)\mapsto(y,x)$ if necessary, assume $L_2\ge 4$. Fix a horizontal cut and prescribe across it either no dimer or a single fixed vertical dimer. Cutting $\T_{L_1,L_2}$ open along this cut and deleting the $0$ or $2$ prescribed endpoints produces a band of height $H=L_2\ge 4$ and circumference $W=L_1\ge 3$ with deletions only in its first and last rows and an even number of remaining vertices. By Lemma~\ref{lem:ribbon}, this band admits perfect matchings of both seam parities. Restoring the prescribed crossing realizes both values of the vertical-cut parity for each choice of the horizontal-cut parity, hence all four sectors.
\end{proof}

\begin{proof}[Proof of Lemma~\ref{lem:routing}]
\emph{Two-column Hamiltonian paths.} For a pair of adjacent columns $(A,B)$, list the vertices in the order
\[
 [A_0],[B_0],[A_1],B_1,[A_2],B_2,\dots,B_{H-2},[A_{H-1}],[B_{H-1}],
\]
omitting absent sites (square brackets mark sites that may be absent). Every pair of consecutive retained sites is adjacent: $B_{i-1}A_i$ is an $e_3$-edge, $A_iB_i$ is an $e_1$-edge, and $B_{i-1}B_i$ (an $e_2$-edge) bridges an absent $A_i$. In the exceptional case where $A_0$ is present and $B_0$ is absent, condition (NC) guarantees that $A_1$ is present; we first match $A_0A_1$ and drop both sites, leaving a Hamiltonian path on the rest. An even path is matched by consecutive pairs, while on an odd path any vertex at an odd position (counting from $1$) can be left unmatched while pairing the two even subpaths around it.

\emph{First pair $(A,B)$.} If $(A,B)$ has an even number of retained vertices, match it completely along its path. If it has an odd number, we leave one of $B_2,B_3,B_4$ unmatched by selecting one at an odd position along the path. If all three lie at even positions, then both $A_3$ and $A_4$ must be present between them, and replacing the subpath $B_2,A_3,B_3,A_4,B_4$ by $B_2,A_3,A_4,B_3,B_4$ (all four bonds $B_2A_3, A_3A_4, A_4B_3, B_3B_4$ exist in $\T$) places $B_3$ at an odd position. Let $y\in\{2,3,4\}$ be the row of the unmatched vertex $B_y$.

\emph{Second pair $(A',B')$.} If $(A,B)$ had odd size, connect $B_y$ to a vertex $A'_d$ with $d\in\{y,y-1\}$ (both edges $B_yA'_y$ and $B_yA'_{y-1}$ exist in $\T$) and delete $A'_d$ from $(A',B')$. If $y\neq j+1$, choose $d\ge 2$ with $d\notin\{j,j+1\}$: take $d=y$ if $y\neq j$, and $d=j-1$ if $y=j$. If $y=j+1$, keep the choice $d\in\{j,j+1\}$ free for now. In every case $A'_1$ remains present (since $y\ge 2$ and $j\ge 3$), so condition (NC) holds for $(A',B')$. Because each connecting edge covers two vertices, the residual vertex count of $(A',B')$ has the same parity as the total vertex count of the four columns.

If this residual count is even, pair $(A',B')$ along its path. If it is odd, we must ensure that $B'_j$ lies at an odd position on the path of $(A',B')$. Whenever $A'_j$ and $A'_{j+1}$ are both present (which holds whenever $y\neq j+1$ or $(A,B)$ was even), applying the transposition $B'_{j-1},A'_j,B'_j,A'_{j+1},B'_{j+1}\leftrightarrow B'_{j-1},A'_j,A'_{j+1},B'_j,B'_{j+1}$ toggles the parity of the position of $B'_j$. When $y=j+1$, choosing $d=j$ rather than $d=j+1$ shifts the position of $B'_j$ by one. Thus $B'_j$ can always be placed at an odd position and left unmatched, completing the proof.
\end{proof}

\begin{proof}[Proof of Proposition~\ref{prop:cylconn}]
Fix a vertical cut $J$ and let $p\in\Z_2$ be the common seam parity. Define the \emph{canonical crossing state} across $J$ to be empty if $p=0$, and to consist of one fixed dimer across $J$ if $p=1$: namely the sloping $e_3$-edge from row $3$ to row $2$ when $H=6$, and the horizontal $e_1$-edge in row $3$ when $H\ge 7$. In both cases the canonical crossing edge does not touch rows $0$ or $H-1$.

Given any matching $M$ of seam parity $p$, freeze all dimers outside the eight columns adjacent to $J$ (four on each side), together with the dimers leaving those eight columns. Because $W\ge 9$, these eight columns form a planar rectangle. In each four-column half, the outermost column carries the frozen endpoints from outside; condition (NC) of Lemma~\ref{lem:routing} holds because $M$ itself matches the retained vertices of that half without isolating $A_0$, and the number of unpinned vertices in each half has parity $p$ (since $p$ is the number of edges of $M$ crossing $J$ mod $2$). Apply Lemma~\ref{lem:routing} to the left half with $j=3$, and to the right half after a $180^\circ$ rotation (which preserves the three lattice bond directions) with $j=3$ if $H=6$ and $j=H-4$ if $H\ge 7$. When $p=1$, these choices leave uncovered precisely the two endpoints of the canonical crossing edge, which we then insert. The resulting matching $M'$ agrees with $M$ outside the eight-column rectangle and has the canonical crossing state at $J$. Since $M$ and $M'$ restrict to perfect matchings of the eight-column rectangle minus frozen endpoints (an induced planar subgraph whose bounded faces are triangles), Theorem~\ref{thm:localirred} connects $M$ to $M'$ by KR moves.

Finally, any two matchings sharing the canonical crossing state at $J$ restrict to perfect matchings of the band cut open along $J$ with the canonical crossing endpoints removed. This cut-open graph is a planar $W\times H$ rectangle with deletions only on its boundary (the outer face), so Theorem~\ref{thm:localirred} connects them by KR moves.
\end{proof}

\begin{proof}[Proof of Proposition~\ref{prop:torusirred}]
Nonemptiness of each sector is Lemma~\ref{lem:nonempty}. Take $J_0$ to be the horizontal cut defining the second sector bit and let $J_1$ cut off a band of $H_0=\lfloor H/2\rfloor$ rows. Both bands have height at least four. Given a matching $M$ in sector $s$, let $X_0$ and $X$ be its crossing sets at $J_0$ and $J_1$. Counting endpoints in the first band gives
\[
 WH_0=2\,\#\{\text{dimers of $M$ wholly in the band}\}+|X_0|+|X|.
\]
Thus the two parities differ by $WH_0\bmod2$. Fix $Y$ at $J_0$ to be empty if $|X_0|$ is even and a single prescribed vertical dimer otherwise; this choice is common to the sector. After inserting $X$ and $Y$, the first band has $WH_0-|X|-|Y|$ remaining vertices, an even number since $|Y|\equiv|X_0|\pmod2$. Counting in the other band gives the same conclusion with $H-H_0$ in place of $H_0$. Lemma~\ref{lem:ribbon} fills each band in either seam parity. Choose the two parities to sum, together with the crossings of the vertical cut by $X$ and $Y$, to the first bit of $s$. The resulting $M^*$ belongs to $s$ and has crossing sets $X$ at $J_1$ and $Y$ at $J_0$.

Cutting the torus open along $J_1$ and deleting the endpoints of $X$ yields a band of height $H\ge 8$ and circumference $W\ge 9$ in which $M$ and $M^*$ have the same seam parity; Proposition~\ref{prop:cylconn} connects $M$ to $M^*$ by KR moves. Likewise, any two matchings in sector $s$ having crossing set $Y$ at $J_0$ are connected by cutting open along $J_0$ and applying Proposition~\ref{prop:cylconn}. Thus every matching in sector $s$ is connected to a single connected class of matchings with crossing set $Y$ at $J_0$, proving that sector $s$ is connected.
\end{proof}

%% file: appA_analytic_edge.tex
\section{Analytic proofs for half-planes, cylinders, and the boundary collar}\label{app:analytic-edge}

Throughout this appendix we work in the gauge of Section~\ref{sec:edge-cyl}, with coordinates $(x,y)$ ($x\ge 0$ normal, $y$ tangential) and forward edge signs $1$, $(-1)^x$, $-(-1)^x$ on $(1,0)$, $(0,1)$, $(1,-1)$.

\subsection{Decorated half-plane: proofs of Lemma~\ref{lem:symbol} and Theorem~\ref{thm:halfplane}}\label{app:halfplaneproof}
Recall from Section~\ref{sec:edge-halfplane} the complex tangential momentum $k=\theta+iy$, $z=e^{ik}$, $s=\sin k$, $c=\cos k$, $u=s^2$, $D=\sqrt{1+u+u^2}$, the clean half-plane boundary Green function $g(k)=\frac{1}{2is}(1-\frac{1-c}{1+u+D})$ (whose simple pole at $k=0$ corresponds to the chiral edge mode with residue $\frac{1}{2i}$, matching the singular part $\cot(k/2)/(4i)$), the boundary symbol $F(k)=-4g(k)=\frac{1+z}{1-z}+E(k)$, the normal decay factors $r_+=-izq_k$, $r_-=iz^{-1}q_k$ with $q_k=s/(1+u+D)$, and $h_*=\log(33/20)>\frac12$.

\begin{proof}[Proof of Lemma~\ref{lem:symbol}]
(a) Write $w=\sin^2\theta\in[0,1]$ and $v=\sinh^2 y\le(689/1320)^2<\frac{11}{40}$. Then $|u|=w+v$, $\operatorname{Re}u=(1+2v)w-v$, and
\[
 \operatorname{Re}(1+u+u^2)=1-v+v^2+(1-4v-8v^2)w+\bigl(2(1+2v)^2-1\bigr)w^2.
\]
For $v\le\frac14$ the right-hand side is at least $\frac{13}{16}-\frac w2+w^2\ge\frac34$. For $\frac14\le v\le\frac{11}{40}$ it is at least $\frac45-\frac{71}{100}w+\frac72 w^2>\frac34$. The remaining bounds follow from $(\operatorname{Re}\sqrt\zeta)^2\ge\operatorname{Re}\zeta$ and $|D|^2\ge\frac34$, and the expression for $E(k)$ has a removable singularity at $s=0$.

(b) \emph{Quadratic relations.} Eliminating the opposite termination from the two scalar continued fractions yields $is(1+c)F^2+4(c-s^2)F+8is=0$. Setting $z=\alpha/\beta$, this becomes $aF^2+bF+c_0=0$ with
\[
 a=(\alpha-\beta)(\alpha+\beta)^3,\qquad
 b=4\bigl((\alpha^2-\beta^2)^2+2\alpha\beta(\alpha^2+\beta^2)\bigr),\qquad
 c_0=16\alpha\beta(\alpha^2-\beta^2).
\]
Likewise, $E$ satisfies $aE^2+b_EE+c_E=0$ with the same $a$ and $b_E=2(\alpha^4-10\alpha^2\beta^2+\beta^4)$, $c_E=-3(\alpha-\beta)^3(\alpha+\beta)$, verified by direct substitution.

\emph{Crossing polynomials.} Fix a circle $|z|=\rho=n/d$ and parametrize its upper semicircle by $\alpha=n(1+ix)$, $\beta=d(1-ix)$, $x=\tan(\theta/2)\in[0,\infty)$.
\begin{itemize}
\item At a point where $\operatorname{Re}F=\frac18$, write $F=\frac18+iY$ with $Y\in\R$. The quadratic relation becomes $AY^2+BY+C=0$ with $(A,B,C)=(-a,\,i(\frac a4+b),\,\frac a{64}+\frac b8+c_0)$. Its real and imaginary parts are two real quadratics sharing a root $Y$, so their resultant $P=[A,C]^2-[A,B][B,C]$ vanishes, where $[X,Y]:=\operatorname{Im}(\bar XY)$.
\item At a point where $|F|=L$, combining the quadratic relation with its conjugate using $\bar F=L^2/F$ gives a second quadratic whose resultant $P=(L^4|a|^2-|c_0|^2)^2-L^2|L^2a\bar b-b\bar c_0|^2$ vanishes. Take $L=\frac{21}{5}$, and for $E$ replace $(b,c_0)$ by $(b_E,c_E)$ with $L=\frac{21}{20}$.
\end{itemize}
In each case $P$ is an even polynomial of degree $16$ in $x$, vanishing at every equality point on either sheet of the quadratic. For the table below take $p_8(x^2)=P(x)$ in the real-part test and $p_8(x^2)=-P(x)$ in the two modulus tests, clearing denominators by positive factors. Write $p_8(t)=\sum_{j=0}^8 c_jt^j$.

\emph{Root counting via Bernstein bisection.} Substitute $t=x^2=h/(1-h)$ for $h\in[0,1]$. The Bernstein coefficients of $(1-h)^8 p_8(h/(1-h))$ are $c_j/\binom{8}{j}$, and de Casteljau's bisection rule uses only averages of adjacent coefficients. For both rational radii $\rho=\frac{20}{33}$ and $\rho=\frac{17}{28}$, the leaves of the bisection tree have the following sign patterns:
\begin{center}\small
\begin{tabular}{llll}
\toprule
Test & Leaves with all coeffs $<0$ & Leaves with all coeffs $>0$ & Remaining leaf (signs) \\
\midrule
$\operatorname{Re}F=\frac18$ & $L,RLL,RLRL,RLRR$ & -- & $RR$: $({-}{-}{-}{-}{-}{-}{-}{-}{+})$ \\
$|F|=\frac{21}{5}$ & -- & $RL,RRL,RRR$ & $L$: $({-}{-}{-}{-}{-}{-}{-}{+}{+})$ \\
$|E|=\frac{21}{20}$ & -- & $LL,LR,RL,RRL,RRR$ & -- \\
\bottomrule
\end{tabular}
\end{center}
A leaf whose Bernstein coefficients have constant sign has no zero in $(0,1)$, because the Bernstein basis is positive. A leaf with a single sign change has at most one zero, by Descartes' rule after substituting $v=h'/(1-h')$. Consequently, on each open upper semicircle there is at most one equality point for each of the first two tests, and none for the third (Sturm chains yield the same counts).

\emph{Endpoints and maximum principle.} At $z=\pm\rho$, set $S=(\rho^{-1}-\rho)/2\in(0.519,0.523)$ and $C=(\rho^{-1}+\rho)/2\in(1.126,1.129)$. Then $B=1-S^2+\sqrt{1-S^2+S^4}\in(1.61,1.64)$, and the physical values $F(\rho)=2(1+(C-1)/B)/S\in(4,4.18)$ and $F(-\rho)=2((C+1)/B-1)/S\in(1,1.25)$ satisfy all three inequalities strictly, as does $|E(\pm\rho)|<\frac{21}{20}$. Any violation along the open upper semicircle would force at least two equality points, contradicting the root count. Complex conjugation gives the lower semicircle. Since $\frac{20}{33}<e^{-1/2}<\frac{17}{28}$ and $F,E$ are holomorphic on the closed annulus $\frac{20}{33}\le|z|\le\frac{17}{28}$ by (a), the minimum principle for $\operatorname{Re}F$ and maximum principle for $|F|,|E|$ prove (b). Cauchy's estimate on $\operatorname{Im}k=\pm\frac12$ gives $|E_{ij}|\le 1.05\,e^{-|i-j|/2}$.

(c) One checks directly that $q_k+q_k^{-1}=2(s+s^{-1})$, which is equivalent to $u+D^2=(1+u)^2$. On $\operatorname{Im}k=h_*$, put $S=\frac{689}{1320}$, $C=\frac{1489}{1320}$, $v=S^2$, $w=\sin^2\theta$, $U=w+v$, and $q_0=\frac{4}{11}$. If $|q_k|=q_0$, then the Joukowski image $q_k+q_k^{-1}$ lies on an ellipse, yielding
\[
 \frac{4C^2w(1+U)^2}{(q_0+q_0^{-1})^2}+\frac{4v(1-w)(U-1)^2}{(q_0-q_0^{-1})^2}-U^2=0.
\]
The left-hand side is a cubic in $w$ whose coefficients exceed $0$, $\frac45$, $-\frac{3}{40}$, $\frac{1}{40}$ in decreasing order of degree, so it is strictly greater than $\frac45 w^2-\frac{3}{40}w+\frac{1}{40}>0$. At $\theta=0$, $|q_k|=S/(1-S^2+\sqrt{1-S^2+S^4})<\frac{4}{11}$. By continuity, conjugation, and the maximum principle on $|\operatorname{Im}k|\le h_*$, we obtain $|q_k|<\frac{4}{11}$ on the strip. Finally, $|r_\pm|\le e^{1/2}|q_k|<\frac{33}{20}\cdot\frac{4}{11}=\frac35$ for $|\operatorname{Im}k|\le\frac12$.
\end{proof}

\emph{Idea of proof of Theorem~\ref{thm:halfplane}.} Adding the rank-one matrix $aa^{\mathsf T}$ ($a=\1_{x=0}$) to $\mathcal F=-4G^{(0)}$ turns the clean boundary sign kernel into an upper-triangular Toeplitz operator whose shifted symbol $F$ is uniformly accretive ($\operatorname{Re}F\ge m_0$) on $\operatorname{Im}k=\tfrac12$ (Lemma~\ref{lem:symbol}). Schur elimination of any finite even deletion set $S$ preserves accretivity and splits the complement into $-4G=q q^{\mathsf T}\operatorname{sgn}+E_S$; passing to infinite $S$ by strong convergence of weighted finite-section inverses yields the $\ell^1\to\ell^\infty$ kernel $G$, while adding $\pm qq^{\mathsf T}/4$ zeroes out one triangle of the sign term so that exponential weights $e^{\mp\eta t}$ make $G_\pm$ true Schur-bounded $\ell^2/\ell^\infty$ inverses.

\begin{proof}[Proof of Theorem~\ref{thm:halfplane}]
\emph{Boundary Schur complement.} Let $G^{(0)}$ be the clean half-plane Green kernel: take the symmetric principal value of the boundary pole, i.e., average its two one-sided Fourier boundary values. Multiplication by the finite Laurent stencil $K$ commutes with taking these distributional boundary values of the fibre Green equation; thus $KG^{(0)}=I$ entrywise, and antisymmetry gives $G^{(0)}K=I$. Set $\mathcal F=-4G^{(0)}$, $a=\1_{x=0}$, $\mathcal D=\mathcal F+aa^{\mathsf T}$, and $W=\operatorname{diag}(e^{y/2})$. On the boundary row the sign kernel $\operatorname{sgn}(j-i)$ completed by $+1$ becomes upper triangular, with diagonal $1$ and upper entries $2$: the interior expansion of $(1+z)/(1-z)$. The \emph{boundary block} of $W\mathcal DW^{-1}$ is the Toeplitz operator on $\ell^2(\Z)$ with shifted symbol $F$. This block and every principal compression on $\ell^2(S)$ have norm at most $L_F:=21/5$ and real part at least $m_0:=3/25$ by Lemma~\ref{lem:symbol}(b) (since $\frac18>m_0$). The same lower bound holds for the adjoint, so their inverses have norm at most $1/m_0$.

For any even finite deletion set $S$ in the boundary row, $\det\mathcal D_{SS}=\det\mathcal F_{SS}$ (because the adjugate quadratic form of an even antisymmetric matrix vanishes) and $\mathcal D_{SS}^{-1}=\mathcal F_{SS}^{-1}+bb^{\mathsf T}$ with $b=\mathcal F_{SS}^{-1}\1_S$. Setting $q:=a-\mathcal F_{\cdot S}\mathcal F_{SS}^{-1}\1_S$, Schur elimination gives $\mathcal D/\mathcal D_{SS}=\mathcal F/\mathcal F_{SS}+qq^{\mathsf T}$. Its weighted norm is at most $B_{\rm sch}:=L_F+L_F^2/m_0=151.2$, and testing the accretive matrix on vectors extended by the eliminating solution preserves the lower bound $\operatorname{Re}\ge m_0$ on the real part. Reading off the diagonal gives $m_0\le q_i^2\le B_{\rm sch}$ on retained boundary sites.

\emph{Normal resolvent estimates.} The inverse of the two-column Laurent operator $-K_\infty^2$ has diagonal $1/(4D)$ and, at displacement $j$ in like-parity columns, the factor $r_+^j$ ($j\ge 0$) or $r_-^{-j}$ ($j<0$), verified by substitution into $4(1+s^2)-(1-z^{-2})w-(1-z^2)w^{-1}$. On $|\operatorname{Im}k|\le\frac12$, the diagonal and neighbouring-column coefficients of $K$ have modulus at most $2\cosh\frac12<2.26$ and $1+e^{1/2}<2.65$. Since $\sqrt{3/5}<e^{-1/4}$, applying $-K$ to the scalar kernel gives $|G_\infty(x,x')|\le C_\infty\,e^{-|x-x'|/4}$ with $C_\infty:=3$ (using $0.30\cdot 2.26<3$ and $0.30\cdot 2\cdot 2.65\,e^{1/4}<3$). Because the estimates hold across the strip $|\operatorname{Im}k|\le\frac12$, the same bound holds with tangential weight $e^{\eta(t_v-t_u)}$ for $|\eta|\le\frac12$.

On $\operatorname{Im}k=\pm\frac12$, put $g=-F/4$ and $d=2is$, so that $|g|\le 1.05$ and $|d|\ge 2\sinh\frac12>1.04$. The boundary column $P=G^{(0)}[\cdot,0]$ satisfies
\[
 P_{2j}=g\,r_+^j,\qquad P_{2j+1}=(-t_0^*+t_1r_+)\,g\,r_+^j/d,
\]
where $t_x=1-(-1)^xz^{-1}$ and $t_x^*=1-(-1)^xz$. The bound $1.05\cdot 2.65\cdot 1.6\,e^{1/4}/1.04<6$ yields $|P_x|\le 6e^{-x/4}$. By the column-deletion identity $G^{(0)}(x,x')=G_\infty(x,x')+P_xK_{0,-1}G_\infty(-1,x')$, the fibre modulus of $4G^{(0)}(x,x')$ is at most $4(3+6\cdot 2.65\cdot 3)e^{-|x-x'|/4}<204\,e^{-|x-x'|/4}$, while either mixed boundary block is bounded by $24e^{-x/4}$.

\emph{Decorated half-plane.} After Schur elimination of $S$, the weighted layer-to-layer bound is
\[
 204\,e^{-|x-x'|/4}+\frac{24^2}{m_0}\,e^{-(x+x')/4}\le 5004\,e^{-|x-x'|/4}.
\]
Removing the tangential weight yields the factor $e^{-|y_u-y_v|/2}$ for $y_u>y_v$. Subtract $qq^{\mathsf T}$ and apply antisymmetry to the opposite triangle (averaging the two orientations at a tie). Writing $F_S':=\mathcal F/\mathcal F_{SS}$, we obtain
\[
 F_S'(u,v)=q(u)q(v)\operatorname{sgn}(t_v-t_u)+E_S(u,v),
 \qquad G=-\tfrac14 F_S',\qquad R=-\tfrac14 E_S.
\]
The bound on $E_S$ gives $|R(u,v)|\le C_R\,e^{-|d(u)-d(v)|/4-|t(u)-t(v)|/2}$ with $C_R:=5004/4=1251$. The Schur profile $q$ satisfies $m_0\le q_i^2\le 151.2$ on retained boundary sites; on a bulk diagonal the clean completion vanishes, so $q_{x,y}^2\le 24^2 m_0^{-1}e^{-x/2}$ and hence $|q(u)|\le C_q\,e^{-d(u)/4}$ with $C_q:=70$. The Green identities after deletion follow by extending each column of $F_S'$ by zero on $S$ and applying the undecorated equation on retained rows. Likewise, $Kq=0$ on retained rows follows from the formula for $q$ and the clean half-plane identity $K^{(0)}a=0$ (where $K^{(0)}$ denotes the undecorated half-plane operator).

\emph{Finite sections and selection.} We now pass from even finite deletion sets to arbitrary infinite words $S$. Choose even finite words $S_j$ agreeing with $S$ on expanding intervals (adding one compensating deletion outside the interval if needed). On boundary $\ell^2$, put $P_j=\1_{S_j}$, $P=\1_S$, and let $D_b$ be the weighted clean boundary block. Then $A_j=P_jD_bP_j+I-P_j$ converges strongly to $A=PD_bP+I-P$. Each $A_j$ and $A$ is boundedly invertible by accretivity, and
\[
 (A_j^{-1}-A^{-1})h=A_j^{-1}(A-A_j)A^{-1}h\longrightarrow 0.
\]
These are strong limits of weighted finite-section inverses, extended by the identity. Hence every fixed pair of weighted layers in the Schur formula converges strongly (including the retained-site projections). Undoing the weights entrywise, the symmetric part retains the form $qq^{\mathsf T}$: its finite minors pass to the limit, so it remains positive semidefinite of rank at most one. Taking the antisymmetric part and multiplying by $-1/4$ yields a unique kernel $G$ across all approximant sequences. Finite range passes $KG=GK=I$ entrywise and $K(qq^{\mathsf T})=0$ to the limit. The entry bounds give $\|G\|_{1\to\infty}\le C_G:=C_q^2/4+C_R=1225+1251=2476$, so by density both identities hold on $\ell^1$.

\emph{The two weighted inverses ($G_\pm=G\pm qq^{\mathsf T}/4$).} Because $G(u,v)=-\tfrac14 q(u)q(v)\operatorname{sgn}(t_v-t_u)+R(u,v)$ has a non-decaying sign tail in both tangential directions, conjugating $G$ by $e^{\pm\eta t}$ blows up on one side. Adding $+qq^{\mathsf T}/4$ cancels the sign \emph{part} for $t_v>t_u$ (leaving only $R$ there), while the complementary triangle $t_v\le t_u$ is bounded by $|q_uq_v|/2$ and decays under conjugation by $W_{+,\eta}=e^{-\eta t}$; symmetrically, $G_-=G-qq^{\mathsf T}/4$ cancels $t_v<t_u$ and decays under $W_{-,\eta}=e^{+\eta t}$. The absolute row and column sums of the weighted residues are bounded by $2450/[(1-e^{-1/4})(1-e^{-\eta})]$, while the remainder is dominated by $1251\,e^{-|\Delta d|/4-|\Delta t|/4}$. This proves the claimed $C/\eta$ bounds. Since $Kq=0=q^{\mathsf T}K$, both compositions with the conjugated finite stencil equal the identity; absolute summability justifies these compositions on $\ell^\infty$, and the Schur test on $\ell^2$, where the weighted inverses are unique. Unweighting their entries and taking their half-sum recovers $G$. The finite-word weighted inverses also converge strongly on $\ell^2$ after extension by zero: entrywise convergence and the summable majorants above give convergence on finitely supported vectors, and uniform boundedness extends it by density.

Each weighted inverse can also be realized as a strong limit of finite-box normal-equation inverses. Fix a weight, set $A=W_{s,\eta}KW_{s,\eta}^{-1}$, and let $I_L$ be the inclusion of the retained sites of an expanding finite box into $\ell^2$. For datum $h$, define
\[
 v_L=I_L(I_L^*A^*AI_L)^{-1}I_L^*A^*h.
\]
The Gram matrix is positive definite since $\|Au\|\ge\|u\|/\|A^{-1}\|$, and its assembly requires only the box and its one-bond collar. Minimizing $\|Av_L-h\|_2$ yields $\|v_L-A^{-1}h\|_2\le\|A^{-1}\|\|A\|\inf_{v\in{\rm ran}\,I_L}\|v-A^{-1}h\|_2\to 0$. Thus both completions are strong finite-section limits in their respective weights; unweighting fixed entries and averaging recovers the principal value $G$.

\emph{Flux and the continuous-spectrum obstruction.} Interpolate the boundary kernel linearly from the pure sign kernel to $\mathcal F$. Weighted accretivity persists by convexity ($\tanh(1/4)>m_0$), so $q_i^2\ge m_0$ holds on retained boundary sites throughout the homotopy. For the pure sign kernel, elimination across each deleted site toggles the sign of the upper-triangular completion, giving $\operatorname{sign}(q_iq_j)=(-1)^{|S\cap(i,j)|}$ for retained boundary sites $i<j$. Translation invariance of $qq^{\mathsf T}$ then yields $q(u+P)=\chi q(u)$ for a $P$-periodic word (if the entire boundary row is deleted, the shifted clean termination carries the staggering $(-1)^t$ and $\chi=(-1)^P$). The discrete equation $Kq=0$ makes the chiral flux $j_t=2\sum_{t_u=t,\,t_v=t+1}K_{uv}q_uq_v$ constant in $t$, by summing $q_u(Kq)_u$ between cuts. For an even finite word the Schur correction to $q$ vanishes at a tangential end because its limiting factor contains $\1_S^{\mathsf T}\mathcal F_{SS}^{-1}\1_S=0$, so the clean flux $\pm 2$ persists; normal exponential decay passes it to arbitrary words by dominated convergence, ensuring $q\neq 0$. At each cut, the nonzero flux bounds the mass of $q$ on the two adjacent columns below by an absolute positive constant (using $2|q_uq_v|\le q_u^2+q_v^2$ and bounded degree). Truncating $q$ to $L$ consecutive tangential columns therefore gives $\ell^2$ norm $\gtrsim\sqrt{L}$ with residual norm $O(1)$ from the two end cuts, ruling out a bounded unweighted $\ell^2$ inverse.

\emph{Bounded solutions and uniqueness.} In fact, zero lies in the continuous spectrum of the self-adjoint operator $iK$, and every bounded solution $v$ of $Kv=0$ is a scalar multiple of $q$. Indeed, for any bounded (in particular, any $\ell^2$) solution $v$, the cut fields $\1_{t\ge 0}v$ and $(\1_{t\ge 0}-1)v$ are bounded in the weights $W_{+,\eta}$ and $W_{-,\eta}$, respectively, and share the two-column source $[K,\1_{t\ge 0}]v$. Applying the two weighted inverses and subtracting gives a kernel difference $qq^{\mathsf T}/2$ whose normal sum against the source converges absolutely, so $v$ is a multiple of $q$. Since $q\notin\ell^2$, there is no nonzero $\ell^2$ eigenfunction at zero. Finally, if two bounded-entry antisymmetric fundamental solutions existed, every column of their difference would be a multiple of $q$, taking the form $q(u)b(v)$. Picking a site $u_0$ with $q(u_0)\neq 0$, the zero diagonal forces $b(u_0)=0$, and antisymmetry then gives $q(u_0)b(v)=0$ for every $v$.
\end{proof}

\subsection{Cylinders and cross blocks: proofs of Lemma~\ref{lem:annularspin}, Theorems~\ref{thm:twoedge}, \ref{thm:tr}, \ref{thm:edgecyl}, \ref{thm:crossblock}, and Corollary~\ref{cor:cyltorus}}\label{app:cyl-proofs}

\begin{proof}[Proof of Lemma~\ref{lem:annularspin}]
Embed the band as a planar annulus with $x$ increasing radially outward and $y$ running counterclockwise. Checking the two triangles of one unit rhombus for each parity of $x$ confirms that every triangular face has an odd number of clockwise edges. Along the inner hole face ($x=0$), the positively signed $y$-edges give zero clockwise edges. Reversing the sign of all edges across one radial seam flips one edge of the hole face and zero or two edges of every triangle, producing a Kasteleyn orientation of all bounded faces (including the hole) for every $P$.

Remove the $a$ inner and $b$ outer vertices, and compare two perfect matchings of the remaining graph. Their symmetric difference is a disjoint union of even alternating cycles. For any such cycle $\gamma$, let $V_i,E_i,F_i$ be the numbers of strictly interior vertices, interior edges, and enclosed faces (including the hole face if enclosed) of the original annulus. Euler's formula gives $n_{\rm cw}(\gamma)\equiv F_i-E_i\equiv 1+V_i\pmod 2$, so switching along $\gamma$ multiplies the Pfaffian sign by $(-1)^{V_i}$. Retained interior vertices are matched among themselves and are therefore even in number. Every deleted inner vertex is joined to the hole face without crossing $\gamma$, and every deleted outer vertex to the unbounded face, so the number of deleted vertices enclosed by $\gamma$ is $0$ if $\gamma$ is contractible and $a$ if $\gamma$ winds around the annulus. Multiplying the seam by an additional factor $(-1)^a$ therefore gives all perfect matchings the same sign, so $\det K(-\chi)=(Z_0+Z_1)^2$. Reversing the seam once more multiplies each matching by its seam-crossing parity, giving $\det K(\chi)=(Z_0-Z_1)^2$. Because $N_{\rm cyl}P-a-b$ is even, $(-1)^{N_{\rm cyl}P+b}=\chi$.
\end{proof}

\begin{proof}[Proof of Theorem~\ref{thm:twoedge}]
The bottom profile has character $\chi=(-1)^a$ under translation by $P$. At the top use $x'=N_{\rm cyl}-1-x$, $y'=-y$ and the vertex gauge $(-1)^{x'+N_{\rm cyl}y'}$. Substitution on the three bond directions restores the bottom stencil in the primed coordinates. In the common gauge the top character is $(-1)^{b+N_{\rm cyl}P}=\chi$ by evenness, and the tangential orientation is reversed.

For either edge, first fold the kernel with an Abel factor:
\[
 G_\rho(u,v)=\sum_{j\in\Z}\rho^{|j|}\tau_K^jG(u,v+jP),\qquad 0<\rho<1.
\]
Take $0\le y_u,y_v<P$ with the seam at the cut. Since $\tau_K\chi=-1$, the sign terms for $j$ and $-j$ cancel for every $j\ge1$. The remainder is absolutely summable even at $\rho=1$. The limit therefore agrees with symmetric summation and has chiral term
$-\sigma_c a_c(u)a_c(v)\operatorname{sgn}(y_v-y_u)$, where $\sigma_{\rm bot}=1$, $\sigma_{\rm top}=-1$ and $a_c=q_c/2$.

To check the Green identities at the seam, shifting a representative by one period reindexes the Abel factors by one. The resulting error tends to zero: for the remainder this follows by dominated convergence, and for each alternating sign tail it follows from $(1-\rho)\sum_{j\ge0}(-\rho)^j=(1-\rho)/(1+\rho)$. Thus the limit has the prescribed twist in both arguments. Applying the finite stencil on the cover and taking the limit gives the folded unit source on either side. For fixed $P$ the folded kernel is bounded on $\ell^2$: the profile obeys $|a_c(u)|\le35e^{-\dist(u,c)/4}$ and the folded remainder is Schur summable.

Form the finite-band parametrix $T$ by restricting the folded bottom half-cylinder kernel to sources in the lower half and the top kernel to sources in the upper half. Summing remainder images ($P\ge 4$) bounds every entry of $T$ by $5000\,e^{-|\Delta x|/4}$. Every entry of the defect $D:=KT-I$ has modulus at most $C_{\rm def}\,e^{-N_{\rm cyl}/8}$ with $C_{\rm def}:=50{,}000$, since at most six missing boundary terms lie at normal distance $\ge N_{\rm cyl}/2-2$ from their source. Put $V:=N_{\rm cyl}P$ and $\delta:=C_{\rm def}\,V e^{-N_{\rm cyl}/8}$. On the primary range $N_{\rm cyl}\ge N_*:=192$, $P\le 2N_{\rm cyl}$, we have $\|D\|\le\delta<0.14$. More generally, whenever $\delta<1$, using that $D$ has at most $4P$ nonzero rows gives $\|D\|_F\le 2\delta/\sqrt{N_{\rm cyl}}<1/2$. In both regimes $\|T\|\le 5000\,V$ and $\|K_G^{-1}-T\|\le 2(5000\,V)\delta$. The unused opposite-edge profile contributes at most $1225\,e^{1/4-N_{\rm cyl}/8}$ per entry, while the folded remainder has prefactor at most $2502/(1-e^{-P/2})$. Combining these bounds yields the stated remainder with $C_{\rm cyl}:=4500$ and $C_{\rm cyl}':=5.1\cdot 10^8$, and $\|K_G^{-1}\|\le C_I V$ with $C_I:=10^4$ on $P\le 2N_{\rm cyl}$, together with the capped exponent $\min(|\Delta x|+\dist_P(y_u,y_v),2N_{\rm cyl})$ for general aspect ratios.
For transverse separation it is sharper to retain the two estimates before weakening the exponents. The bounds on $T(u,v)$ and $\|K_G^{-1}-T\|$ give directly, for every $\delta<1$,
\begin{equation}\label{eq:band-normal-raw}
 |K_G^{-1}(u,v)|\le 5000e^{-|\Delta x|/4}+5\cdot10^8 V^2 e^{-N_{\rm cyl}/8}.
\end{equation}
If $|\Delta x|\ge w-1$ and $N_{\rm cyl}\ge 2w$, the right-hand side is at most $C_{\rm cyl}'V^2e^{-w/4}$, since $5000e^{1/4}+5\cdot10^8<C_{\rm cyl}'$.
\end{proof}

\begin{proof}[Proof of Theorem~\ref{thm:tr}]
\emph{Step 0: Elementary bound.} Put $\tau:=\tau_K$. If there are no matchings, both Pfaffians vanish and the cross-multiplied assertion holds. Otherwise Lemma~\ref{lem:annularspin} gives $f(\tau)>0$ and $|\rho_G|=|\mathbb E_{\mu_G}[(-1)^C]|\le1$, where $C$ counts seam dimers. For $P=2$ the periodic quotient retains the parallel bonds separately; the same clockwise-face argument applies with a two-edge inner face. All subsequent root counts concern this regular Laurent matrix ($f\not\equiv0$).

\emph{Step 1: Cayley product.} Since $(K^{(z)})^{\mathsf T}=-K^{(1/z)}$ and $|V(G)|$ is even, $f(z)=\det K^{(z)}$ satisfies $f(z)=f(1/z)$. Its roots are therefore closed under $\mu\mapsto 1/\mu$ and $\mu\mapsto\bar\mu$, any roots at $\pm 1$ have even multiplicity, and the total number of roots (with multiplicity) is at most $2N_{\rm cyl}$. Writing $f(z)=a z^{-d/2}\prod_j(z-\mu_j)$ and using $\Pf^2=\det$ gives
\[
 |\rho_G|^2=\Bigl|\frac{f(-\tau)}{f(\tau)}\Bigr|=\prod_j\Bigl|\frac{1+\tau\mu_j}{1-\tau\mu_j}\Bigr|.
\]

\emph{Idea of the center-root count ($c=2$).} Two chiral edge modes (one on the bottom boundary $q_b$ and one on the top $q_h$) produce exactly two roots of $f(z)=\det K^{(z)}$ inside the central annulus $|\log|\mu||\le\eta_c P$. Step~2 inverts the lifted strip in distributed exponential weights $W_{\pm\lambda}=e^{\mp\lambda t}$ for $\eta_c<|\lambda|\le a=1/4$, excluding all roots from the intermediate collar; across a single two-column cut $X$, the unweighted difference $H_+-H_-$ of the two outer-contour inverses cancels the skew kernel $G$ and leaves the rank-two edge-mode jump $\tfrac12\sigma_b q_b q_b^{\mathsf T}+\tfrac12\sigma_h q_h q_h^{\mathsf T}+O(e^{-N_{\rm cyl}/8})$. Step~3(i) uses Cauchy's theorem and nonzero chiral flux to rule out $c=0$ (forcing even $c\ge 2$), while Step~3(ii) reconstructs any central Jordan solution from its cut source via $\psi=(H_+-H_-)g$, injecting the central space into $\C^2$ to force $c\le 2$.

\emph{Step 2: Weighted inverses on the periodic strip cover.}
We first exclude roots of $f(z)$ from the annulus $\eta_c P<|\log|\mu||\le P/4$ by inverting the lifted strip operator in a distributed exponential weight. Write $t\in\Z$ for the lifted tangential coordinate along the periodic cover of the strip and $K_{\rm cov}$ for the lifted stencil. Set $W_\lambda:=e^{-\lambda t}$ and $K_\lambda:=W_\lambda K_{\rm cov}W_\lambda^{-1}$ for $0<|\lambda|\le a:=1/4$. Working in this distributed weight avoids concentrating the factor $e^{\lambda P}$ on a single radial seam, which can be poorly conditioned. Let $b,h$ label the bottom and top half-planes, with opposite chiralities $\sigma_b=1$ and $\sigma_h=-1$ in the common coordinate $t$. In half-plane $l\in\{b,h\}$, use the weighted completion
\[
 W_\lambda\bigl(G_l+\operatorname{sgn}(\lambda)\sigma_l q_lq_l^{\mathsf T}/4\bigr)W_\lambda^{-1}
\]
from Theorem~\ref{thm:halfplane}. Define $T_\lambda$ by taking column $v$ from the nearer half-plane $l(v)$ (split at $x=N_{\rm cyl}/2$) and restricting rows to the strip. Between normal layers $x$ and $x'$, the tangential absolute row and column sums of $T_\lambda$ are bounded by $C|\lambda|^{-1}e^{-|x-x'|/4}$: the chiral residue is a one-sided geometric sum with normal factor $e^{-(d_l(u)+d_l(v))/4}$, and the remainder decays tangentially at rate at least $1/4$. Summing over normal layers bounds both full sums by $C/|\lambda|$. In the defect $B_\lambda:=K_\lambda T_\lambda-I$, only rows within two layers of the boundary opposite the source can be nonzero, so each missing stencil term has $|x-x'|\ge N_{\rm cyl}/2-2$. Summing the geometric series over source layers (or over the bounded number of defect layers for a fixed source) gives
\[
 \max\bigl(\|B_\lambda\|_{\infty\to\infty},\|B_\lambda\|_{1\to 1}\bigr)\le C|\lambda|^{-1}e^{-N_{\rm cyl}/8}
\]
for an absolute constant $C$. For $\eta_c:=C_0e^{-N_{\rm cyl}/16}<|\lambda|\le a$ and $N_{\rm cyl}\ge N_0$, this bound is less than $1/2$, so $T_\lambda(I+B_\lambda)^{-1}$ is a right inverse of $K_\lambda$. Transposing the construction at $-\lambda$ and using $K_{-\lambda}^{\mathsf T}=-K_\lambda$ yields a left inverse in the same Banach algebra of kernels with finite absolute row and column sums; hence the left and right inverses coincide. Any root $\mu$ of modulus $e^{\lambda P}$ would yield a nonzero bounded $W_\lambda$-weighted Bloch solution, which the left inverse rules out. This proves that $f$ has no root in the annulus $\eta_c P<|\log|\mu||\le aP$, including both outer circles $|z|=e^{\pm aP}$.

We now compare the unweighted kernels of the two outer-contour inverses across a single cut. At $\lambda=\pm a$, the weighted inverse differs from $T_\lambda$ by at most $Ce^{-N_{\rm cyl}/8}$ in absolute row-sum norm. Let $H_+$ and $H_-$ denote the kernels obtained by undoing the weights $W_{\pm a}$ \emph{entrywise}, and let $X$ consist of the two tangential columns $t=-1,0$. Undoing the weights on $X\times X$ costs at most $e^a$ per entry. Because the same physical kernel $G_{l(v)}(u,v)$ enters both contours, their difference cancels $G_{l(v)}$ and leaves
\begin{equation}\label{eq:center-jump}
 (H_+-H_-)(u,v)=\tfrac12\sigma_{l(v)}q_{l(v)}(u)q_{l(v)}(v)+E(u,v),\qquad |E(u,v)|\le Ce^{-N_{\rm cyl}/8}\quad (u,v\in X).
\end{equation}
Notice that this estimate involves only the two columns of $X$, not an entire period, so its error constant is independent of the circumference $P$.

\emph{Step 3(i): At least two central roots.}
We next show that the central region $|\log|\mu||\le\eta_c P$ contains $c\ge 2$ roots, counted with multiplicity. For representatives $u,v$ in one fundamental period and $j\in\Z$, Bloch Fourier inversion gives the Cauchy coefficient formula
\begin{equation}\label{eq:center-cauchy}
 H_\pm(u+jP,v)=\frac{1}{2\pi i}\oint_{|z|=e^{\pm aP}} z^{j-1}(K^{(z)})^{-1}_{uv}\,dz.
\end{equation}
Indeed, a Fourier mode of the distributed weighted stencil carries multiplier $e^{ij\theta}$ in the cell index $j$. Undoing $W_{\pm a}$ changes its multiplier to $z=e^{\pm aP+i\theta}$, and the diagonal weights on the representatives cancel those relating the distributed fibre to the seam-gauge fibre, leaving $z^j\,d\theta/(2\pi)$ (equivalently, apply the cell Fourier transform to a point source in cell zero). Explicitly, on $z=e^{\lambda P+i\theta}$ ($\lambda=\pm a$), let $D_\lambda:=\operatorname{diag}(e^{\lambda t_u})$ on the fundamental cell and set $K_{\lambda,\theta}:=D_\lambda^{-1}K^{(z)}D_\lambda$. The inverse of this distributed-gauge fibre is the unit-modulus Bloch sum of the summable weighted cover inverse, so its absolute row sums are uniformly bounded by Step~2, whereas $(K^{(z)})^{-1}_{uv}=e^{\lambda(t_u-t_v)}(K_{\lambda,\theta}^{-1})_{uv}$ need not have uniformly bounded row sums.

Suppose $c=0$. By Step~2, $(K^{(z)})^{-1}$ has no pole between the two circles $|z|=e^{\pm aP}$, so Cauchy's theorem in~\eqref{eq:center-cauchy} forces $H_+=H_-$ entrywise. Writing $G_{\rm cov}$ for this common kernel and choosing the sign of $\lambda=\pm a$ opposite to $t_u+jP-t_v$ yields the physical-displacement decay $|G_{\rm cov}(u+jP,v)|\le Ce^{-|t_u+jP-t_v|/4}$. However, $H_+=H_-$ already contradicts~\eqref{eq:center-jump} on the diagonal: the bottom half-plane profile $q_b$ carries chiral flux of magnitude $2$ across the cut $X$. By the normal profile bound $|q_b(u)|\le 70\,e^{-d(u)/4}$ and bounded degree, bonds with an endpoint at depth $>d_0$ contribute at most $C\sum_{d\ge d_0-1}e^{-d/2}$ to this flux; fix $d_0$ so that this tail is less than $1$. Among the remaining $O(d_0+1)$ crossing bonds, some endpoint $v\in X$ satisfies $|q_b(v)|\ge c_*>0$ uniformly. For $N_{\rm cyl}$ large enough we have $l(v)=b$, so~\eqref{eq:center-jump} gives $|(H_+-H_-)(v,v)|\ge c_*^2/2-Ce^{-N_{\rm cyl}/8}>0$, contradicting $H_+=H_-$. Because $f(z)=f(1/z)$ and roots at $\pm 1$ have even multiplicity (as $f(\pm e^w)$ is even in $w$), $c$ is even, and hence $c\ge 2$.

\emph{Step 3(ii): At most two central roots, including Jordan multiplicities.}
We now prove $c\le 2$ by injecting the central solution space into $\C^2$ through the single cut $X$. Group all sites of one period into a single vector and let $S\psi_j=\psi_{j+1}$ denote cell translation, so that the cover equation reads $K^{(S)}\psi=0$, a finite Laurent-matrix recurrence. Over the principal ideal domain $\C[z,z^{-1}]$, Smith normal form reduces $K^{(z)}$ by unimodular left and right matrices (invertible finite-range shift operators on two-sided sequences) to diagonal scalar factors whose product equals $f$ up to a unit. Each factor $(z-\mu)^m$ contributes the $m$ linearly independent solutions $j^k\mu^j$ ($0\le k<m$) via finite differences, and coprime factors split by B\'ezout's identity, so the central solution space has dimension $c$.

Suppose for contradiction that $c\ge 3$, and choose a three-dimensional shift-invariant subspace from initial segments of central Jordan chains. On a Jordan segment of length $m\le 3$, $(\mu I+B)^j=\mu^j\sum_{k=0}^{m-1}\binom{j}{k}\mu^{-k}B^k$ for all $j\in\Z$ (as $B^m=0$), so every field $\psi$ in this subspace obeys
\[
 \|\psi_j\|_\infty\le C_\psi(1+|j|)^2 e^{\eta_c P|j|}.
\]
The constant $C_\psi$ depends only on $\psi$ and $P$. Put $\chi:=\1_{t\ge 0}$ and $g:=[K_{\rm cov},\chi]\psi$. Then $g$ is supported on the two-column cut $X$ with $\|g\|_\infty\le 6\|\psi|_X\|_\infty$. Because $a>\eta_c$, the weighted cut fields $W_a\chi\psi$ and $W_{-a}(\chi-1)\psi$ are bounded (indeed square summable), as exponential decay on the relevant half-line absorbs the quadratic factor for each fixed $P$. Both unweighted fields satisfy the strip equation with the same finitely supported source $g$. Applying the two weighted strip inverses, undoing the weights (valid pointwise since $g$ has finite support), and subtracting yields the exact single-cut reconstruction
\begin{equation}\label{eq:center-reconstruct}
 \psi=(H_+-H_-)g.
\end{equation}
Evaluating~\eqref{eq:center-reconstruct} on $X$ via~\eqref{eq:center-jump} and defining the two linear functionals
\[
 A_l(\psi):=\tfrac12\sigma_l\sum_{\substack{v\in X\\ l(v)=l}}q_l(v)g(v),\qquad l\in\{b,h\},
\]
we obtain, since $|X|\le 2N_{\rm cyl}$ and $\|g\|_\infty\le 6\|\psi|_X\|_\infty$,
\[
 \bigl\|\psi|_X-A_b(\psi)q_b|_X-A_h(\psi)q_h|_X\bigr\|_\infty\le C N_{\rm cyl} e^{-N_{\rm cyl}/8}\|\psi|_X\|_\infty.
\]
If $A_b(\psi)=A_h(\psi)=0$, then $\psi|_X=0$ once $N_{\rm cyl}\ge N_0$; hence $g=0$, and~\eqref{eq:center-reconstruct} implies $\psi\equiv 0$. Thus $\psi\mapsto(A_b(\psi),A_h(\psi))$ injects the three-dimensional subspace into $\C^2$, a contradiction. Hence $c=2$ for every $P\ge 2$.

\emph{Step 4: Reality of the central roots.}
It remains to show that both central roots are real. With $c=2$, complex conjugation and reciprocity force any nonreal central pair to be a simple conjugate pair $e^{\pm i\alpha}$ with $0<\alpha<\pi$ (an off-circle nonreal root would generate four distinct roots). Then $f(1)$ and $f(-1)$ are both strictly positive squares of real Pfaffians. However, $f(e^{i\theta})$ is real-valued by reality and reciprocity of $f$, and a single simple zero on $(0,\pi)$ would force $f(1)$ and $f(-1)$ to have opposite signs, a contradiction. Hence the two central roots are $\sigma e^{\pm s}$ with $\sigma\in\{\pm 1\}$ and $0\le s\le\eta_c P$.

\emph{Step 5: Conclusion.} Every non-central root satisfies $|\log|\mu||>P/4$, so each non-central Cayley factor lies in $[e^{-3e^{-P/4}},e^{3e^{-P/4}}]$ for $P\ge 2$; there are at most $2N_{\rm cyl}$ such roots. If $\tau\sigma=-1$, the central pair contributes $\tanh^2(s/2)\le\tanh^2(\frac12\eta_c P)$, giving the stated inequality after taking square roots. If $\tau\sigma=+1$, the central pair contributes $\coth^2(s/2)$, so Step 0 ($|\rho_G|\le 1$) forces $\tanh(\frac12\eta_c P)\ge e^{-6N_{\rm cyl}e^{-P/4}}$, in which case the right-hand side of the bound is at least $1$ and holds trivially. Finally, for $P\ge 48$, $6N_{\rm cyl}e^{-P/4}\le N_{\rm cyl}/27000$ and $\tanh x\le x$ yield the simplified form $|\rho_G|\le\min(1,C_0Pe^{-N_{\rm cyl}/17})$.
\end{proof}

\begin{proof}[Proof of Theorem~\ref{thm:crossblock}]
Extend the straight boundary words to a reference band $\widehat G$ of height $N_{\rm cyl}$ and circumference $2N_{\rm cyl}$ with physical spin, and write $V=2N_{\rm cyl}^2$. Use $w_e=2\lfloor w/2\rfloor$ consecutive tangential columns of the overlap, numbered $0,\ldots,w_e-1$. Let $\phi$ be the indicator of columns $1,\ldots,w_e-2$ and let $X$ consist of columns $w_e/2-1,w_e/2$. For $Kf=0$ where $\phi=1$, extend $\phi f$ by zero to $\widehat G$. Then $\widehat K(\phi f)=[K,\phi]f=:g$. Each crossing bond of the cutoff contributes at both endpoints, so $g$ is supported on columns $0,1,w_e-2,w_e-1$, at distance at least $w_e/2-2$ from $X$. Since $w_e\le N_{\rm cyl}$, wrapping around the reference circle does not shorten this distance.

On each of the two source pairs the sign of the tangential displacement from $X$ is constant. The chiral part of $\widehat K^{-1}g$ on $X$ therefore lies in $U=\operatorname{span}(q_{\rm bot}|_X,q_{\rm top}|_X)$. By Theorem~\ref{thm:twoedge}, every entry of the remaining block from the four source columns to $X$ is bounded by $(C_{\rm cyl}+C'_{\rm cyl}V^2)e^{-(w_e-4)/32}$. Its Frobenius norm is at most $V$ times this bound, and $\|g\|\le6\|f\|$ by the row and column sums of $[K,\phi]$. As $w-w_e\le1$ and $6(C_{\rm cyl}+C'_{\rm cyl})e^{3/32}<10^{10}$, we obtain
\[
 \operatorname{dist}(f|_X,U)\le d\|f\|,\qquad
 d=10^{10}V^3e^{-(w-2)/32}=C_{\rm cut}N_{\rm cyl}^6e^{-(w-2)/32}.
\]

Now let $\chi$ be the indicator of the side of the cut containing $B$, let $M=K_G^{-1}$, and set $J=[\chi,K_G]$. By Lemma~\ref{lem:flux}, $MJM=[M,\chi]$. Letting $F:=M_{X,A}$ and $H:=M_{X,B}$, items (i) and (ii) of Lemma~\ref{lem:flux} read $F^{\mathsf T}JF=0$, $H^{\mathsf T}JH=0$, and $F^{\mathsf T}JH=\pm M_{AB}$. Decompose $F=F_0+E_F$ and $H=H_0+E_H$ by orthogonal projection onto $U$, so $\|E_F\|,\|E_H\|\le d\|M\|$. For matrices $Y,Z$ taking values in the two-dimensional space $U$ and any symmetric matrix $L=J|_U$, the exterior-square identity $\|\wedge^2(Y^{\mathsf T}LZ)\|^2=\|\wedge^2(Y^{\mathsf T}LY)\|\,\|\wedge^2(Z^{\mathsf T}LZ)\|$ holds because $\dim(\wedge^2 U)=1$. Since $F_0^{\mathsf T}JF_0=-F^{\mathsf T}JE_F-E_F^{\mathsf T}JF_0$ has norm $O(d\|M\|^2)$ (and similarly for $H_0^{\mathsf T}JH_0$), we obtain
\[
 s_2(F_0^{\mathsf T}JH_0)^2\le\|\wedge^2(F_0^{\mathsf T}JH_0)\|=\|\wedge^2(F_0^{\mathsf T}JF_0)\|^{1/2}\|\wedge^2(H_0^{\mathsf T}JH_0)\|^{1/2}\le\|F_0^{\mathsf T}JF_0\|\,\|H_0^{\mathsf T}JH_0\|.
\]
Inserting $s_2(F_0^{\mathsf T}JH_0)\le(\|F_0^{\mathsf T}JF_0\|\,\|H_0^{\mathsf T}JH_0\|)^{1/2}=O(d\|M\|^2)$ and adding the perturbation from $E_F$ and $E_H$ (using $\|J\|\le 6$) gives $s_2(M_{AB})\le 48d\|M\|^2=C_{\rm cb}\,N_{\rm cyl}^6 e^{-(w-2)/32}\|M\|^2$ with $C_{\rm cb}:=48\,C_{\rm cut}=3.84\cdot 10^{12}$.
\end{proof}

\begin{proof}[Proof of Theorem~\ref{thm:edgecyl}]
The atoms fix partial matchings with endpoint sets $V_A\subset\{\text{rows}\le a\}$ and $V_B,V'_B\subset\{\text{rows}\ge a+w-1\}$. For any one of these matchings or either union $m=\zeta\cup\eta,\zeta\cup\eta'$, put $G_m=\Sigma\setminus V(m)$ and let $d(m)$ be the parity of the dimers of $m$ crossing the fixed seam. The remaining band has even order, straight boundary words and height $N_m\ge w$. By Lemma~\ref{lem:ribbon} both seam classes occur for $w\ge4$. Write $\xi_m=(Z_0(G_m)-Z_1(G_m))/Z(G_m)$ and $F_m=1+(-1)^{c-d(m)}\xi_m$. Completing $m$ to class $c$ requires class $c-d(m)$ on $G_m$, so its number of completions is $Z(G_m)F_m/2$. Consequently
\[
 \frac{\mu_c(\zeta\mid\eta)}{\mu_c(\zeta\mid\eta')}
 =\frac{\mu(\zeta\mid\eta)}{\mu(\zeta\mid\eta')}
   \frac{F_{\zeta\cup\eta}F_{\eta'}}{F_\eta F_{\zeta\cup\eta'}},
 \qquad \mu=\text{uniform law on }\PM(\Sigma).
\]
Equip $\Sigma$ with its physical spin and set $M:=K_\Sigma^{-1}$ and $V:=hP$. Because adjoining the fixed partial matching $m$ bijectively yields the matchings of $\Sigma$ containing $m$, the inherited minor on each $G_m$ counts $\PM(G_m)$ with a single sign and is therefore nonsingular. Resetting the normal origin alters the canonical edge signs by at most a diagonal vertex gauge and a seam reversal; by Lemmas~\ref{lem:ribbon} and~\ref{lem:annularspin}, only the physical seam assigns the same sign to both classes, so the inherited minor agrees with the physical band matrix of $G_m$ up to vertex gauge. Lemma~\ref{lem:jacobi} and Theorem~\ref{thm:twoedge} therefore give
\[
 \max_{D=V_A,V_B,V'_B}\|M_D^{-1}\|\le(6+36C_I)V
 \qquad\text{whenever } C_{\rm def}V e^{-w/8}<1 .
\]
For $B_0:=M_{V_A,V_B}$ and $X:=M_{V_A}^{-1}B_0 M_{V_B}^{-1}B_0^{\mathsf T}$, the raw normal estimate~\eqref{eq:band-normal-raw} applies with $|\Delta x|\ge w-1$ and $h\ge 2w$, bounding every entry of $B_0$ in modulus by $C_{\rm cyl}'V^2 e^{-w/4}$. Using $\|AB\|_1\le\|A\|_F\|B\|_F$ and $|V_A||V_B|\le V^2$ gives, for both $X$ and the primed block $X'$,
\[
 \max(\|X\|_1,\|X'\|_1)\le K V^8e^{-w/2}=:b,\qquad
 K:=(6+36C_I)^2(C_{\rm cyl}')^2 .
\]
Theorem~\ref{thm:tr} gives $|\xi_m|\le d:=C_0P e^{-w/17}$. Choosing
\[
 w_0:=\max\{4,N_0,\,8\log(2C_{\rm def}),\,2\log(8K),\,17\log(8\max\{1,C_0\})\},
\]
we have $C_{\rm def}V e^{-w/8}<1$ and $b,d\le 1/8$ whenever $w\ge w_0+40\log V$. By Proposition~\ref{prop:ratio}, the unprojected conditional ratio equals $\sqrt{\det(I+X)/\det(I+X')}$, where each log determinant has modulus at most $b/(1-b)$ and each $\log F_m$ has modulus at most $d/(1-d)$. The full log ratio therefore has modulus at most $8(b+4d)/7<1$, and exponentiation yields an error at most $16(b+4d)/7$. Since $V^8e^{-w/2}\le V e^{-w/40}$ on this range, the claim holds with $p=1$ and $C=3(K+4C_0)$.
\end{proof}

\begin{proof}[Proof of Corollary~\ref{cor:cyltorus}]
Choose $C_w>80p$, and choose $P_0$ and $w_1$ large enough that $w\ge w_0+40\log(3P^2)$ and $C(3P^2)^p\,e^{-w/40}<0.01$ hold for all $P\ge P_0$.
\end{proof}

\subsection{Logarithmic boundary collar: proofs of Lemmas~\ref{lem:collar-fill}--\ref{lem:collar-bridge}, Theorem~\ref{thm:collar-polyinv}, and Corollary~\ref{cor:obtuse-nonres}}\label{app:collar-proofs}
Recall $Z(D)=|\PM(D)|$, bond directions $(1,0),(0,1),(1,-1)$, and the explicit thresholds $r_0=16$, $L_{\rm br}=64$, and $h_{\rm br}=48$ from Table~\ref{tab:constants}.

\begin{proof}[Proof of Lemma~\ref{lem:collar-fill}]
Necessity is immediate. In the rectangle $[0,a-1]\times[0,b-1]$, take the perimeter cycle of the once-inset rectangle $[1,a-2]\times[1,b-2]$ as a spine. Into each spine edge insert the unique outer-layer vertex adjacent to both of its endpoints whenever that outer vertex is retained. The outer vertices not assigned in this way are the corner tip $o$ and its two outer neighbours $b_1,b_2$ at each of the two acute ($60^\circ$) corners, and the single tip $o$ at each of the two obtuse ($120^\circ$) corners. Indeed, along the bottom and left sides of vertex length $L$, the inserted outer sites have indices $2,\dots,L-2$, whereas along the top and right sides they have indices $1,\dots,L-3$.

At each acute corner, $o,b_1,b_2$ form a triangle and both $b_1$ and $b_2$ are adjacent to the corresponding spine corner $d$. Match any even retained subset of $\{o,b_1,b_2\}$ internally. For an odd retained subset, match one of $b_1,b_2$ to $d$ and pair the remaining two vertices; the only configuration where this fails is when $o$ is retained and both $b_1,b_2$ are deleted, meaning $o$ is isolated. At each obtuse corner, match the tip $o$ to its spine corner $d$ if $o$ is retained. Removing all consumed spine corners $d$ and assigning each remaining $d$ to the start of its outgoing side splits the augmented spine into four disjoint side paths.

Pair every even side path consecutively. On an odd side path, pick an inner spine vertex $z$ near its midpoint. If $z$ lies at an odd index along the path (counting from $1$), leave $z$ unmatched and pair the two even halves on either side. If $z$ lies at an even index and at least one of its path neighbours is an inner spine site, leave that neighbour unmatched instead. Otherwise both path neighbours of $z$ are consecutive outer vertices along the straight side; their mutual boundary bond bypasses $z$, leaving an even path after removing $z$.

Insert each donated inner site $z$ (at most one per side) as a two-edge detour into an edge of the perimeter of the twice-inset rectangle $[2,a-3]\times[2,b-3]$; the edges used by different sides are disjoint. Tile the triply-inset clean rectangle $[3,a-4]\times[3,b-4]$ by rows or columns if its vertex count is even; if odd, reserve one corner (for instance $(3,3)$) and pair the rest along a Hamiltonian snake starting at that corner. Insert the reserved corner as an additional detour into a nearby edge of the twice-inset perimeter (for example between $(2,3)$ and $(2,4)$), disjoint from the midpoint detours; the lower bound $a,b\ge 16$ leaves ample room. By total evenness, the augmented twice-inset perimeter has even length and is matched by alternating edges.
\end{proof}

\begin{proof}[Proof of Lemma~\ref{lem:collar-surface}]
If $\min(a,b)<48$, bound $Z(D_s)\le 6^{ab}$ and use $Z(D_t)\ge 1$ from Lemma~\ref{lem:collar-fill}. Otherwise, freeze all dimers of a covering of $D_s$ having at least one endpoint in the $16$-times-inset core rectangle $[16,a-17]\times[16,b-17]$. Partition the surrounding width-$16$ collar into four $16\times 16$ corner boxes and four intervening width-$16$ side boxes. Across each of the eight cyclic interfaces between adjacent boxes, reserve a single axial edge at its midpoint. Let $m_i$ be the number of remaining vertices in target box $i$ after removing the frozen core skeleton. Choose cyclic bits $c_i\in\{0,1\}$ satisfying $c_{i-1}+c_i\equiv m_i\pmod 2$ for each $i$ (such bits exist because $\sum_i m_i$ is even), and include the reserved edge across interface $i$ if and only if $c_i=1$. The eight reserved edges are available and pairwise disjoint.

Every target box now has even order and only boundary deletions. At a side-box tip, the neighbour toward the middle of its transverse interface is untouched. In a corner box, the physical acute tip retains its actual neighbours in $D_t$, the two mixed tips retain neighbours toward their interface midpoints, and the frozen core can touch only the inward corner vertex itself, not its neighbours. Lemma~\ref{lem:collar-fill} therefore fills all eight boxes. Distinct frozen core skeletons produce disjoint sets of coverings of $D_t$, while each frozen skeleton admits at most $6^{32(a+b)}$ completions in the collar of $D_s$. Hence $Z(D_s)\le 6^{32(a+b)}Z(D_t)$.
\end{proof}

\begin{proof}[Proof of Lemma~\ref{lem:collar-bridge}]
Designate the first $16$ columns and last $16$ columns of the $L\times h$ bridge as the left and right \emph{guards}. Retain the same top and bottom words on the bridge, drop all end-face deletions, append a clean spacer of $16$ or $17$ columns to close the bridge into a straight cylinder of even circumference $P\in\{L+16,L+17\}$, and delete one top-row site in the middle of the spacer if needed so that the cylinder has even order. Call the complete set of dimers incident to the $L-32$ middle columns (between the two guards) a \emph{skeleton}. Its class label $p\in\Z_2$ is the parity of the number of skeleton dimers crossing into the left guard. In the source bridge, $p$ is fixed to a single value $p_s$ equal to the parity of the retained vertex count of the left source guard.

Every source skeleton extends to the cylinder: across each of the two guard--spacer interfaces, select zero or one axial midpoint edge so that each guard has even residual order; by total evenness, the spacer is then even as well. Any retained acute tip of a guard lying on its middle-facing boundary already had a matching edge inside the guard in the source covering, and nothing incident to that edge was altered. At the far end of each guard, the neighbour toward mid-height along the interface is available, and the spacer has no isolated acute tip. Lemma~\ref{lem:collar-fill} fills both guards and the spacer. Each source skeleton has at most $6^{32h}$ completions in the two source guards, so $Z_s\le 6^{32h}Z_{\rm cyl}(p_s)$.

Conversely, let $p_t\in\Z_2$ be the parity of the left target guard. Every cylinder skeleton of class $p_t$ leaves the left target guard even, and hence also the right target guard even by total evenness of the target bridge. Non-isolation of any retained middle-facing acute tip is witnessed by the cylinder covering, while at the far ends of the target bridge only optional midpoint deletions and the top/bottom words appear. Lemma~\ref{lem:collar-fill} fills both target guards, and each target skeleton arises from at most $6^{49h}$ cylinder fillings (both guards plus the spacer of width $\le 17$). Thus $Z_{\rm cyl}(p_t)\le 6^{49h}Z_t$. Comparing $Z_{\rm cyl}(p_s)\le 3Z_{\rm cyl}(p_t)$ gives $Z_s\le 3\cdot 6^{81h}Z_t$.
\end{proof}

\begin{proof}[Proof of Theorem~\ref{thm:collar-polyinv}]
Choose an integer collar width $h\in[D\log M,2D\log M]$ for a sufficiently large absolute constant $D$. For every straight cylinder of height $h$ and circumference $P\in[h,2M]$, Theorem~\ref{thm:tr} gives $|\rho|<\frac12$, so its two seam-class counts agree within a factor of $3$. Bounded values of $M$ contribute only a finite multiplicative constant.

Put $G:=Q\setminus S$. We first bound $Z(G\setminus\{u,v\})/Z(G)$ for any two distinct sites $u,v\in G$ of outer coordinate depth at most one. Freeze all dimers of a covering of $G\setminus\{u,v\}$ touching the $h$-times-inset central rectangle, and divide the surrounding width-$h$ collar into four $h\times h$ corner joints and four straight side strips, as in Lemma~\ref{lem:collar-surface}. To ensure that neither $u$ nor $v$ falls near a joint boundary, exclude values of $h$ within $41$ of any of the four coordinate distances of $u$ and $v$ to the sides of $Q$; this excludes at most $O(1)$ integers, leaving a valid $h\in[D\log M,2D\log M]$. Along each side strip containing $u$ or $v$, surround each marked tangential coordinate by an interval of length $33$, merge any two intervals separated by fewer than $64$ columns, and absorb any initial or final gap of length $<64$ into the adjacent marked interval. These marked side boxes have length $O(1)$, the remaining side pieces are bridges of length at least $64$, and the total number of collar pieces is bounded by an absolute constant.

For a fixed frozen core skeleton, sum over the set of dimers in $G\setminus\{u,v\}$ connecting two distinct collar pieces. Because all transverse seams have length $h$ and the junction diagonals are bounded in number, there are at most $2^{Ch}$ choices for these interbox dimers. Once they are fixed, the numerator count factors into a product over the individual pieces. On each bridge, the fixed long-face deletions come from $S$ and the core skeleton, while any extra deletions from interbox dimers lie on its end faces (including corner endpoints).

In the denominator $Z(G)$, keep the same frozen core skeleton and use only the single canonical midpoint edge across each cyclic seam, choosing the seam bits as in Lemma~\ref{lem:collar-surface} so that every collar piece has even order. Every piece passes the non-isolation check; in particular, at the physical acute tips of $Q$, non-isolation follows from the admissibility of $G$. Now compare source and target counts piece by piece:
\begin{itemize}
\item each $h\times h$ corner joint is bounded by $\exp(O(h))$ via Lemma~\ref{lem:collar-surface} (any monomer inside it still has boundary depth at most one relative to that joint);
\item each $O(1)$-length marked side box costs $\exp(O(h))$ by area and Lemma~\ref{lem:collar-fill};
\item each bridge of length $L\ge h$ costs at most $3\exp(Ch)$ by Lemma~\ref{lem:collar-bridge} (the closed cylinder has circumference $P\le M+17\le 2M$), and each bridge of length $L<h$ costs $\exp(O(h))$ by Lemma~\ref{lem:collar-surface}.
\end{itemize}
Because there are $O(1)$ pieces and distinct core skeletons give disjoint coverings of $G$, summing over interbox dimers and skeletons yields $Z(G\setminus\{u,v\})/Z(G)\le\exp(Ch)\le M^{C'}$. By Cramer's rule for Pfaffians, $K_G^{-1}(u,v)=\pm\Pf(K_{G\setminus\{u,v\}})/\Pf(K_G)$, and combining $|\Pf K_G|=Z(G)$ with the triangle inequality $|\Pf(K_{G\setminus\{u,v\}})|\le Z(G\setminus\{u,v\})$ gives $|K_G^{-1}(u,v)|\le M^{C'}$ for all $u,v$ in the depth-one shell.

To pass from the depth-one shell to the full operator norm, let $R$ be extension by zero from $G$ to $\T$, and set $H:=R^*K_\infty^{-1}R$ and $B:=R^*K_\infty^{-1}(I-RR^*)K_\infty R$. In the restricted planar gauge, $I=HK_G+B$. Setting $M_G:=K_G^{-1}$ and using skew-symmetry gives $M_G=H+BM_G=H+M_GB^*$, and substituting the first identity into the second yields
\[
 M_G=H+BH+BM_GB^*.
\]
By Theorem~\ref{thm:symbol}, $\|H\|\le 1/\sqrt{3}$ and $\|B\|\le 6/\sqrt{3}$. The columns of $B$ vanish outside the depth-one boundary shell of $G$, which has $O(M)$ vertices. Bounding the shell submatrix of $M_G$ by the Schur test using the entry bound $M^{C'}$ gives $\|M_G\|\le C M^p$.
\end{proof}

\begin{proof}[Proof of Corollary~\ref{cor:obtuse-nonres}]
Truncate the $120^\circ$ wedge $W$ to a coordinate square of side $4(r+16)$ sharing the same obtuse tip. Keep the actual boundary deletion words through coordinate radius $r+1$, and leave the remaining boundary clean except for at most one midpoint deletion on a far side to make the total vertex count even. Both artificial acute tips remain intact, so the square is admissible by Lemma~\ref{lem:collar-fill}. Theorem~\ref{thm:collar-polyinv} gives $\|K_{\text{sq}}^{-1}\|\le C(r+16)^p$, and the stencil of $K_{\text{sq}}$ agrees identically with $K_W$ on the support of $f$. For a zero-energy null vector of $K_W$, truncating at radius $r$ introduces a boundary commutator error of norm at most six times the $\ell^2$-norm of the omitted tail.
\end{proof}

\begin{proof}[Proof of Theorem~\ref{thm:rmproved}]
Set $G:=Q\setminus S(\tau)$ and $M_G:=K_G^{-1}$. Positive-probability atoms $\zeta$ of $\mathcal F_U$ and $\eta$ of $\mathcal F_{Q\setminus A}$ correspond to disjoint partial matchings covering vertex sets $V_A\subset\{\text{columns}\le c\}$ and $V_B\subset\{\text{columns}\ge c+w-1\}$. Each partial matching extends, so both inherited one-sided minors are nonsingular by the fixed-matching argument of Section~\ref{sec:pfaffian-influence}. The complement $G\setminus V_A$ is the parallelogram $\{\text{columns}\ge c\}$ minus $S(\tau)$ and minus the vertices of column $c$ matched into $U$; because the split is central, $G\setminus V_A$ is an outer-layer decoration of a $6$-fat parallelogram, and the same holds for $G\setminus V_B$.

Theorem~\ref{thm:collar-polyinv} gives $\|K_{G'}^{-1}\|\le C_0 M^p$ for all $G'\in\{G,G\setminus V_A,G\setminus V_B\}$. Apply the middle-cut estimate of Theorem~\ref{thm:crossblock} to the separated endpoint slabs $U_-=\{\text{columns}\le c\}$ and $U_+=\{\text{columns}\ge c+w-1\}$. Sources on the two end columns of the overlap are allowed because the cutoff in Appendix~\ref{app:cyl-proofs} vanishes there. For $\ell_0$ large enough the normal width is at least $N_*$, so
\[
 s_2\bigl((M_G)_{U_-,U_+}\bigr)\le C'M^6 e^{-w/32}\|M_G\|^2\le C''M^{6+2p}e^{-w/32}.
\]
By singular-value interlacing, the cross block $C:=(M_G)_{V_A,V_B}$ obeys $s_2(C)\le s_2((M_G)_{U_-,U_+})$. Write $C=C_1+R$ with $C_1$ a best rank-one approximation (from the singular-value decomposition). Then $\|C_1\|\le\|M_G\|\le C_0M^p$, and since $R$ has rank at most $|V_A|\le M^2$, we have $\|R\|_1\le M^2 s_2(C)\le C''M^{8+2p}e^{-w/32}$. Lemma~\ref{lem:jacobi} gives $\|M_{V_A}^{-1}\|,\|M_{V_B}^{-1}\|\le 6+36C_0M^p$. Applying Corollary~\ref{cor:ratiopert}, we obtain
\[
 \|X\|_1\le(6+36C_0M^p)^2\,(3C_0M^p)\,C''M^{8+2p}e^{-w/32}\le C_3 M^{8+5p}e^{-w/32}.
\]
Whenever $\|X\|\le\frac12$, Proposition~\ref{prop:ratio} and Corollary~\ref{cor:ratiopert} yield
\[
 R(\zeta,\eta)=\det(I+X)^{1/2}\in\bigl[e^{-\|X\|_1},\,e^{\|X\|_1}\bigr],
\]
so $|R(\zeta,\eta)-1|\le e^{\|X\|_1}-1\le 2\|X\|_1$ whenever $\|X\|_1\le\frac16$ (in particular, whenever $2C_3M^{8+5p}e^{-w/32}\le\frac13$).
\end{proof}

\subsection{Torus Pfaffian signs and arbitrary-aspect-ratio LTQO: proofs of Lemma~\ref{lem:signs} and Proposition~\ref{prop:ltqo}}\label{app:torus-proofs}

\begin{proof}[Proof of Lemma~\ref{lem:signs}]
(a) The matrix $K_\theta$ is the Kasteleyn orientation of Section~\ref{sec:kasteleyn-planar} twisted by the cohomology class $\theta\in H^1(\T_{L_1,L_2};\Z_2)$. By Cimasoni and Reshetikhin~\cite{CR07} (see also~\cite{GL99,Tes00}), a covering $\sigma$ contributes to $\Pf K_\theta$ with sign $\varsigma_\theta(-1)^{q_\theta([\sigma+\sigma_0])}$, where $q_\theta$ is the quadratic refinement of the $\Z_2$ intersection form associated with the spin structure of $K_\theta$, and $[\sigma+\sigma_0]\in H_1(\T_{L_1,L_2};\Z_2)$ is identified with $s(\sigma)-s(\sigma_0)$ via intersection numbers with $\Gamma_1,\Gamma_2$. Twisting by $\theta$ shifts $q$ by the linear functional $\theta$, sweeping out all four quadratic refinements on $\Z_2^2$, exactly one of which has Arf invariant $1$.

(b) \emph{Signs of the Pfaffians.} Label two-site unit cells by $(m,y)\in\Z_{L_1/2}\times\Z_{L_2}$ with sites $A=(2m,y)$, $B=(2m+1,y)$, and let
\[
 \mathrm{BZ}_\theta:=\Bigl\{k=(k_1,k_2):k_1\in\frac{4\pi}{L_1}\Bigl(\Z+\frac{\theta_1}{2}\Bigr),\ k_2\in\frac{2\pi}{L_2}\Bigl(\Z+\frac{\theta_2}{2}\Bigr)\Bigr\}.
\]
The quasi-periodic Bloch vectors $\varphi_{k,\alpha}$ ($\alpha\in\{A,B\}$) carry the exact boundary twist of $K_\theta$, and $K_\theta\varphi_{k,\beta}=\sum_\alpha\hat K_{\alpha\beta}(k)\varphi_{k,\alpha}$ with $\hat K_{AA}=2i\sin k_2=-\hat K_{BB}$, $\hat K_{AB}=(1-e^{-ik_1})-(e^{-ik_2}+e^{i(k_2-k_1)})$, $\hat K_{BA}=-\overline{\hat K_{AB}}$, so $\det\hat K(k)=E(k)^2$ (Theorem~\ref{thm:symbol}). Partition $\mathrm{BZ}_\theta$ into self-conjugate momenta ($2k\equiv 0\pmod{2\pi}$) and conjugate pairs $\{k,-k\}$. Let $O_\theta$ be the real orthogonal matrix whose columns are the real vectors $\varphi_{k,A},\varphi_{k,B}$ for self-conjugate $k$ and $\sqrt{2}\operatorname{Re}\varphi_{k,\alpha},\sqrt{2}\operatorname{Im}\varphi_{k,\alpha}$ for each pair $\{k,-k\}$. Then $O_\theta^{\mathsf T}K_\theta O_\theta$ is block diagonal: each self-conjugate momentum produces a $2\times 2$ block $\begin{pmatrix}0&\kappa(k)\\-\kappa(k)&0\end{pmatrix}$ with $\kappa(k)=\hat K_{AB}(k)\in\R$, and each conjugate pair produces a $4\times 4$ block $\begin{pmatrix}R&I\\-I&R\end{pmatrix}$ (where $\hat K(k)=R+iI$) of Pfaffian $\det\hat K(k)=E(k)^2>0$. Therefore
\[
 \Pf K_\theta=\det(O_\theta)\prod_{k\text{ s.c.}}\kappa(k)\prod_{\{k,-k\}}\det\hat K(k).
\]
Because $O_\theta$ does not depend on $K$, evaluating the same identity on the reference matrix containing only intracell bonds $(2m,y)\to(2m+1,y)$ (no seam bonds; every block has Pfaffian $+1$, and $\Pf=+1$ in the vertex order $x+L_1y$) yields $\det(O_\theta)=1$. Direct evaluation gives $\kappa(0,0)=-2$ and $\kappa(k)=+2$ at all other self-conjugate momenta; since $(0,0)\in\mathrm{BZ}_\theta$ if and only if $\theta=(0,0)$, and $|\kappa(k)|=E(k)$ at self-conjugate momenta while pairs contribute $E(k)E(-k)$, the product formula and signs follow.

\emph{Sign table.} Let $t_\theta(\sigma)$ be the sign of the term of $\sigma$ in $\Pf K_\theta$. Then $t_\theta(\sigma)=t_{00}(\sigma)(-1)^{\theta\cdot c(\sigma)}$, where $c(\sigma)$ counts crossings of $\Gamma_1,\Gamma_2$, and by (a) $t_{00}(\sigma)=\varsigma(-1)^{q(s(\sigma))}$. If $\sigma\triangle\sigma'$ is a single cycle $v_0v_1\dots v_{2r-1}$, then $t_{00}(\sigma')/t_{00}(\sigma)=-\prod_i K(v_i,v_{i+1})$. The horizontal reference covering $\sigma_0=\{\{(2i,y),(2i+1,y)\}\}$ has $s(\sigma_0)=(0,0)$ and $t_{00}(\sigma_0)=+1$, so $\varsigma=1$. Shifting $\sigma_0$ along row $0$ (all horizontal edges oriented $+1$) produces a covering in sector $(1,0)$ with relative sign $-1$, giving $q(1,0)=1$. Shifting the vertical reference covering $\{\{(x,2j),(x,2j+1)\}\}$ (sector $(0,0)$) along column $0$ (all vertical edges at $x=0$ oriented $+1$) gives $q(0,1)=1$. Because $q$ refines the intersection form, $q(1,1)=q(1,0)+q(0,1)+1\equiv 1\pmod 2$. This yields the stated Hadamard matrix $(\epsilon_{\theta,s})$; inverting it and substituting the Pfaffian signs gives the formulas for $Z$ and $Z_s$.
\end{proof}

\begin{proof}[Proof of Proposition~\ref{prop:ltqo}]
On an elongated torus ($W=\max(L_1,L_2)\gg L=\min(L_1,L_2)$), the four moduli $|\Pf K_\theta|$ can differ by $\exp(O(LWe^{-\lambda L}))\gg 1$ once $W$ grows exponentially in $L$; pairing each twist $\theta$ with $\theta\oplus e_j$ along the long axis $j$ ($L_j=W$) keeps paired moduli within $1+O(LWe^{-\lambda W})$ while cancelling the single negative signed term inside one pair.

\emph{Extending a local pattern.} Put $k=\lfloor r\rfloor$. For $L\ge7$ both periods are at least $2k+5$. Retain all dimers of a plane covering incident to $R=[-k,k]^2\supset B_r$. The remaining sites in the band of rows $-k,\dots,k$ form a rectangle of width $L_1-2k-1\ge4$, with deletions only in its first and last columns.

Pair the first two columns along the upward zigzag $[A_{-k}],B_{-k},\dots,[A_k],B_k$, omitting absent sites. The second column is full, so consecutive sites are adjacent. Pair a leftover top site vertically to $(k+2,k+1)$. Use the rotated path on the last two columns, pairing a leftover bottom site to $(L_1-k-2,-k-1)$. Pair each middle column upwards, taking its last partner from row $k+1$. All these exterior partners are distinct and untouched by the retained dimers. The remaining band has even order, height at least four, and deletions only on its first and last rows. Lemma~\ref{lem:ribbon} fills it.

Put $L:=\min(L_1,L_2)$ and $W:=\max(L_1,L_2)$. Since $2\lfloor r\rfloor+2<L$, representatives of both seam cuts avoid every edge incident to the support ball. Thus $O$ preserves the sector and $\langle\psi_{s'},O\psi_s\rangle=0$ for $s'\ne s$.

\emph{Reduction to crossing words.} For large $L$, take $D$ to be the concentric ball of radius $\lfloor r\rfloor+1$. Every edge on which $O$ acts now has both endpoints in $D$. Let $\Gamma_D$ be the set of edges with exactly one endpoint in $D$, and put $b=|\Gamma_D|=O(r+1)$. Fix the complete word $z=\sigma\cap\Gamma_D$, including the absence of all other crossings, and the exterior matching. The interior has the uniform vector $u_z$ on $\PM(D\setminus V_D(z))$, where $V_D(z)$ consists of the inner endpoints of $z$: replacing any interior matching leaves the crossing dimers, exterior and sector unchanged. Different exterior labels do not couple through $O$. Its conditional expectation is therefore $a_z=\langle u_z,O u_z\rangle$ with $|a_z|\le\|O\|$ (set $a_z=0$ for an unfillable interior). The plane DLR law gives the same $a_z$: averaging the column sum $\hat O$ over the uniform interior matching gives this matrix element. Writing $p_s,p_\infty$ for the crossing-word laws,
\[
 \bigl|\langle\psi_s,O\psi_s\rangle-\omega_\infty(\hat O)\bigr|
 \le\|O\|\sum_z|p_s(z)-p_\infty(z)|.
\]
By inclusion--exclusion, each word $z$ is a signed sum of events $\{F\subset\sigma\}$, $z\subseteq F\subseteq\Gamma_D$. There are $3^b$ pairs $(z,F)$ in total, and sets $F$ containing intersecting edges contribute zero. It suffices to bound the difference of the inclusion probabilities for each remaining event $E$.

\emph{Pairing of twists along the long direction.} Use a common lift of $D$ and the endpoints of $\Gamma_D$ and place both twist seams outside this patch; its coordinate spans are at most $2\lfloor r\rfloor+4$. Moving a seam is a diagonal sign gauge: the row sign of $\epsilon_{\theta,s}$ and the sign of $\Pf K_\theta$ change together. By~\eqref{eq:4pf} and Lemma~\ref{lem:signs},
\[
 \mu_s(E)=\frac{\sum_\theta\epsilon_{\theta,s}\Pf K_\theta\,F_\theta(E)}{\sum_\theta\epsilon_{\theta,s}\Pf K_\theta},
\]
where for an ordered list of $k\le b$ disjoint edges $(u_i,v_i)$ we use the signed minor
$F_\theta(E)=(-1)^k\prod_i K_\theta(u_i,v_i)\,\Pf((K_\theta^{-1})_{u_1,v_1,\ldots,u_k,v_k})$.
The same polynomial with $K_\infty$ gives $\omega_\infty(E)$. The local edge factors agree in the common gauge. By Corollary~\ref{cor:twisted}, the two inverses compressed to these same $2k$ endpoints, and every convex combination of the compressions, have norm at most $1/\sqrt3$. All principal Pfaffian cofactors thus have modulus at most one, so the change in the Pfaffian is at most $\binom{2k}{2}$ times the largest entrywise change. The image formula and Corollary~\ref{cor:twisted} give:
\begin{itemize}
\item $|F_\theta(E)-\omega_\infty(E)|\le C(b+1)^2 e^{-\lambda L}$ for every twist $\theta$;
\item flipping the twist $\theta\mapsto\theta\oplus e_j$ in direction $j$ changes $F_\theta(E)$ by $O((b+1)^2 e^{-\lambda L_j})$ (only images winding oddly in direction $j$ survive, at distance $\ge L_j-2\lfloor r\rfloor-4\ge L_j/2-4$; decrease $\lambda$ once), and changes $\log|\Pf K_\theta|$ by $O(LW e^{-\lambda L_j})$ (in the trapezoidal sum for $\sum\log E$, flipping $\theta_j$ cancels all Poisson alias terms except odd harmonics in direction $j$).
\end{itemize}

For each sector $s$, exactly one of the four signed terms $\epsilon_{\theta,s}\Pf K_\theta$ is negative. When both sides are even this follows directly from Lemma~\ref{lem:signs}(b). When one side is odd (say $L_2$ odd, $L_1$ even), translation symmetry gives $Z_{(0,s_2)}=Z_{(1,s_2)}$ and Lemma~\ref{lem:nonempty} gives $Z_s>0$ for all $s$, so every $x_s=Z_s/Z<\frac12$; hence $\varsigma_\theta\Pf K_\theta$ is strictly positive for the three even quadratic forms and strictly negative for the odd form, and $\epsilon_{\theta,s}\Pf K_\theta=(-1)^{q_\theta(s-s_0)}\varsigma_\theta\Pf K_\theta$ is again negative for exactly one twist $\theta$ per sector $s$.

Let $j\in\{1,2\}$ be the \emph{long} direction ($L_j=W$), and pair each twist $\theta$ with $\theta\oplus e_j$. Within each pair, the moduli $|\Pf K_\theta|$ agree up to a factor $1+O(d)$, where $d:=CLW e^{-\lambda W}$. One pair has equal signs (both positive) and contributes a sum $A>0$; the opposite-sign pair contributes a difference bounded by $dB$, where $B$ is the sum of its two moduli. Because $B/A\le\exp(CLW e^{-\lambda L})$ and $CL e^{-\lambda L}\le\lambda/4$ for large $L$, we obtain $(B/A)(d+e^{-\lambda W})\le C'e^{-\lambda W/2}$. Thus the denominator equals $A(1+O(e^{-\lambda W/2}))$, and subtracting $\omega_\infty(E)$ in the numerator yields
\[
 |\mu_s(E)-\omega_\infty(E)|\le C(b+1)^2 e^{-\lambda L/2}.
\]
Summing the $3^b$ terms gives $C\|O\|e^{Cr-\lambda L/2}$. For bounded $L$ the two state expectations have modulus at most $\|O\|$; increasing $C$ covers these sizes uniformly in $W$.
\end{proof}

%% file: appE_stability.tex
\section{Analytic proofs for stability and topological order}\label{app:stability}

\subsection{Local comparison gap, constraint-preserving extensions, and Lemma~\ref{lem:thick-buffer}}\label{app:stab-buffer}

\begin{proof}[Proof of~\eqref{eq:local-comp-gap} (local comparison gap)]
Fix a center vertex $x$ and $n\le L/10$, so $Q_n=x+[-n,n]^2$ does not wrap around $\T_{L_1,L_2}$. The comparison Hamiltonian $h_{x,n}$ in~\eqref{eq:comp-ham} acts on $E(Q_n)$ and commutes with $N_v$ for every $v\in Q_n$ and with $n_e$ for every boundary-crossing edge $e\in E(Q_n)\setminus E_{\rm int}(Q_n)$ (edges with one endpoint in $Q_n$ and one outside $Q_n$). We therefore block-decompose the Hilbert space of $E(Q_n)$ simultaneously by the interior vertex degrees $\{N_v\}_{v\in Q_n}$ and by the occupation string $w$ on the boundary-crossing edges.

On any block where $N_v\neq 1$ for at least one $v\in Q_n$, the penalty term $U\sum_{v\in Q_n}D_v$ is bounded below by $U>0$. On a defect-free block ($N_v=1$ for all $v\in Q_n$), each boundary vertex of $Q_n$ is incident to at most one occupied crossing edge of $w$; let $S(w)\subset\partial Q_n$ be the set of boundary vertices matched by $w$. For fixed $w$, the interior edge configurations satisfying $N_v=1$ for all $v\in Q_n$ are in bijection with $\PM(Q_n\setminus S(w))$, and the KR projectors $2t_0 p_\gamma$ ($V(\gamma)\subset Q_n$) coincide term by term with $H^{(4,6,8)}=t_0(-\Lgen)$ on $\PM(Q_n\setminus S(w))$ (Proposition~\ref{prop:rkmarkov}). Because admissibility of $S(w)$ in Section~\ref{sec:irred-local} requires only that $\PM(Q_n\setminus S(w))\neq\emptyset$, this bijection holds for every outer crossing word $w$, while empty fibers contribute no defect-free states.

By Proposition~\ref{prop:rkmarkov} and Theorem~\ref{thm:localirred}, every nonempty defect-free fiber $w$ is irreducible under the interior KR moves and therefore has a unique zero-energy ground state $v_w$ (the uniform superposition over $\PM(Q_n\setminus S(w))$). For $2n+1\ge L_0$, Theorem~\ref{thm:fat}(a) bounds the fiber spectral gap below by $t_0\gamma_*$. For the finitely many smaller sizes $2n+1<L_0$, Corollary~\ref{cor:localgap} provides a strictly positive minimum spectral gap over all nonempty non-singleton fibers. Tensoring with the identity on edges outside $E(Q_n)$ leaves the gap unchanged. Setting $\gamma_{\rm loc}:=\min(U,\,t_0\gamma_*,\,\min_{2n+1<L_0}t_0\gap_{\min}(Q_n))>0$ yields $h_{x,n}\ge\gamma_{\rm loc}(1-P_{x,n})$.

Because $h_{x,n}\le h_{x,n+1}\le\widetilde H_0$ as sums of positive semidefinite operators, their kernels satisfy $\Pi_0\le P_{x,n+1}\le P_{x,n}$. Finally, each vertex term $UD_v$ and each finite-range cycle term $2t_0 p_\gamma$ of $\widetilde H_0$ appears in $h_{x,n}$ only for centers $x$ within coordinate distance $n+O(1)$ of its support, i.e.\ at most $C(n+1)^2$ times; positivity gives $\sum_x h_{x,n}\le C(n+1)^2\widetilde H_0$.
\end{proof}

\emph{Norm-preserving constraint-preserving extensions.} Suppose an operator $O_X$ on $\mathcal H_{\T_{L_1,L_2}}$ is the compression of an operator $B_X$ supported on a finite edge set $X$ with incident vertices $V(X)$. Decompose $\mathcal H_X=\bigoplus_d \mathcal H_{X,d}$ by the partial degree vector $d_v:=\sum_{e\in X:\,e\ni v}n_e$ ($v\in V(X)$). Any exterior configuration outside $X$ fixes a unique required $d$, and whenever $d$ extends outside $X$, \emph{every} configuration in $\mathcal H_{X,d}$ combines with that exterior to form a global perfect matching. Hence the physical compression of $B_X$ acts independently on each extendable block $\mathcal H_{X,d}$. Keeping only these diagonal extendable blocks (zeroing off-diagonal and non-extendable blocks) defines $\widetilde B_X$ supported on $X$ with $[\widetilde B_X,N_v]=0$, the same compression $O_X$, and $\|\widetilde B_X\|=\|O_X\|$. Along any constraint-preserving path maintaining a rank-$4$ isolated spectral band, the dimension of the band's intersection with $\mathcal H_{\T_{L_1,L_2}}$ is continuous and integer-valued, hence identically $4$.

\begin{proof}[Proof of Lemma~\ref{lem:thick-buffer}]
We proceed in three steps, absorbing metric-conversion constants and bounded values of $n$ into $\eta$ and $C$.

\emph{Step 1: Reduction to classical boundary distributions.} For $A$ supported within radius $r\le\eta n$ of $x$, take an inner box $D\subset Q_n$ with $\operatorname{supp}(A)$ strictly inside $D$. Its crossing edges $C_D$ and their endpoint set $I$ have size $O(r+1)$. As in Proposition~\ref{prop:ltqo}, a crossing word records the occupancy of every crossing edge, including the exterior partner of each occupied site. The word $w$ on $\partial Q_n$ and the configuration outside $E(Q_n)$ are orthogonal labels preserved by $A$, so cross-fiber matrix elements vanish.

Fix an admissible fiber $w$ and decompose the normalized fiber ground state $v_w$ according to the crossing word $z$ on $C_D$ and the matching configuration $\sigma_{\rm ext}$ on $Q_n\setminus D$. Given $(z,\sigma_{\rm ext})$, the conditional interior state on $D$ is always the same normalized uniform superposition $|u_z\rangle$ over $\PM(D\setminus S(z))$, because every valid interior matching of $D\setminus S(z)$ pairs identically with every valid exterior completion of $z$. Hence
\[
 \langle v_w, A v_w\rangle=\sum_z p_w(z)\,a_z,\qquad
 a_z:=\langle u_z, A u_z\rangle,\qquad |a_z|\le\|A\|,
\]
where $p_w(z)$ is the marginal probability of the crossing word $z$ under the uniform dimer measure on $G:=Q_n\setminus S(w)$, and $a_z$ depends only on $A$ and $z$ (not on $w$). Setting $m(A):=\sum_z p_\infty(z)a_z$, where $p_\infty(z)$ is the marginal distribution of $z$ under the infinite-plane Gibbs measure $\omega_\infty$ (with $a_z:=0$ for infeasible $z$), we obtain
\[
 \bigl\|P_{x,n}AP_{x,n}-m(A)P_{x,n}\bigr\|
 =\sup_w\bigl|\langle v_w,Av_w\rangle-m(A)\bigr|
 \le\|A\|\sup_w\sum_z\bigl|p_w(z)-p_\infty(z)\bigr|.
\]

\emph{Step 2: Interior inverse-kernel comparison.} Put $M:=K_G^{-1}$ and $G_\infty:=K_\infty^{-1}$. Let $T:\ell^2(\T)\to\ell^2(G)$ be coordinate restriction and $\pi:=T^*T$. Since $K_G=TK_\infty T^*$, multiplying $K_G(M-TG_\infty T^*)=I_G-TK_\infty\pi G_\infty T^*=TK_\infty(1-\pi)G_\infty T^*$ on the left by $M$ yields the exact identity
\begin{equation}\label{eq:appE-resolvent}
 M-TG_\infty T^*=M\,T K_\infty(1-\pi)\,G_\infty T^*.
\end{equation}
Because $K_\infty$ is nearest-neighbour, the operator $TK_\infty(1-\pi)$ is supported strictly on pairs $(u,v)$ with $u\in G$ adjacent to a vertex $v\in\T\setminus G$; such vertices lie along the outer perimeter of $Q_n$ (including $S(w)$), so there are $O(n+1)$ of them, each at distance at least $n-C_1(r+1)$ from $I$. By Theorem~\ref{thm:collar-polyinv} (since $Q_n$ is a $1$-fat coordinate parallelogram with outer-layer deletion $S(w)$), $\|M\|\le C(n+1)^p$. By Corollary~\ref{cor:twisted}, $\|G_\infty\|\le 1/\sqrt{3}<1$ and $|G_\infty(u,v)|\le C e^{-\lambda|u-v|}$. Taking the $(I,I)$-compression of~\eqref{eq:appE-resolvent} and bounding the Hilbert--Schmidt norm of the boundary-to-$I$ block of $G_\infty$ gives
\begin{equation}\label{eq:appE-kernel-diff}
 \bigl\|(M-TG_\infty T^*)_{I,I}\bigr\|\le C(n+1)^b\,e^{-\lambda(n-C_1(r+1))}
\end{equation}
for absolute constants $C,b,C_1,\lambda>0$.

\emph{Step 3: From kernel difference to total variation.} For $r\le\eta n$ with $\eta<\lambda/(2C_1)$ and $n$ sufficiently large,~\eqref{eq:appE-kernel-diff} and $\|G_\infty\|\le 1/\sqrt{3}$ ensure that $M_{I,I}$, $(TG_\infty T^*)_{I,I}$, and every convex combination $M(s):=(1-s)(TG_\infty T^*)_{I,I}+sM_{I,I}$ ($s\in[0,1]$) have operator norm at most $1$. For any set $E=\{e_1,\dots,e_{k'}\}\subset C_D$ of $k'\le|C_D|$ vertex-disjoint crossing edges, Proposition~\ref{prop:kast} (and Corollary~\ref{cor:twisted} for $\omega_\infty$) expresses the inclusion probabilities $\mu_G(E)$ and $\omega_\infty(E)$ as $|\Pf(M_{V(E),V(E)})|$ and $|\Pf((G_\infty)_{V(E),V(E)})|$, respectively. Along the segment $M(s)$, the derivative of $\Pf(M(s)_{V(E),V(E)})$ is a sum of $\binom{2k'}{2}$ entries of $M_{I,I}-(G_\infty)_{I,I}$ multiplied by principal Pfaffian cofactors of $M(s)$, each of modulus at most $\|M(s)\|^{k'-1}\le 1$. Hence
\[
 |\mu_G(E)-\omega_\infty(E)|\le\binom{2k'}{2}\bigl\|(M-TG_\infty T^*)_{I,I}\bigr\|.
\]
(If two edges of $E$ share a vertex, both probabilities vanish.) Expanding each exact crossing word $z\in\{0,1\}^{C_D}$ by inclusion--exclusion and summing over all $z$, each edge of $C_D$ appears in three roles (forced in $z$ and in $E$, absent from $z$ and forced in $E$, or absent from $E$), contributing at most a factor $3^{|C_D|}$:
\[
 \sum_z|p_w(z)-p_\infty(z)|\le 3^{|C_D|}\binom{2|C_D|}{2}\bigl\|(M-TG_\infty T^*)_{I,I}\bigr\|
 \le C(n+1)^{b'}\exp\bigl[C'(r+1)-\lambda n\bigr].
\]
Choosing $\eta>0$ sufficiently small yields $\sum_z|p_w(z)-p_\infty(z)|\le Ce^{-cn}$ uniformly in $w$, proving~\eqref{eq:thick-buffer}. Applying~\eqref{eq:thick-buffer} to $A^*A$ gives $\|AP_{x,n}\|^2=\|P_{x,n}A^*AP_{x,n}\|\le m(A^*A)+C\|A\|^2e^{-cn}$, while $\Pi_0\le P_{x,n}$ implies $m(A^*A)\le\|\Pi_0A^*A\Pi_0\|+C\|A\|^2e^{-cn}=\|A\Pi_0\|^2+C\|A\|^2e^{-cn}$; taking square roots gives~\eqref{eq:thick-buffer-cor}.
\end{proof}

\subsection{Proofs of open-ball stability and aspect-ratio obstructions}\label{app:stab-gap}

\begin{proof}[Proof of Proposition~\ref{prop:open-ball-gap}]
If $J=\|\Phi\|_a=0$ there is nothing to prove; assume $0<J\le 1$ and set $\Psi:=\Phi/J$ so $\|\Psi\|_a=1$, and $H(\lambda):=\widetilde H_0+\lambda V_\Psi$ for $0\le\lambda\le J$. Fix a torus $\T_{L_1,L_2}$ satisfying~\eqref{eq:poly-vol} with $L\ge P_1\ge P_0$, and work on the maximal initial interval $[0,\lambda_0]\subset[0,J]$ on which $E_5(\lambda)-E_4(\lambda)\ge g_0/2$ and $E_4(\lambda)-E_1(\lambda)\le g_0/4$.

\emph{Step 1: Spectral-flow transformation via~\cite{NSY22}.} We verify~\cite[Assumption~4.1]{NSY22} on the $8$-dimensional vertex-grouped spin system. The unperturbed terms of $\widetilde H_0$ are uniformly finite-range and anchored at vertices. For $\Psi$, choose one anchor vertex $x(X)$ for each finite edge subset $X$ and group terms anchored at $x$ by ball radius $m$ around $x$. By~\eqref{eq:int-norm}, the summed norm of radius-$m$ terms anchored at $x$ is at most $Ce^{-am/C}$. The number of anchors whose radius-$m$ balls can cover two given sites, as well as the volume of every radius-$m$ ball on $\T_{L_1,L_2}$, is bounded by $C(m+1)^2$. Sacrificing a fraction of the exponential rate yields the weighted $F$-function bounds~\cite[eqs.~(4.13)--(4.14)]{NSY22} uniformly in torus size and direction $\Psi$. Because $\Psi$ is normalized, the coupling parameter in~\cite[eq.~(4.42)]{NSY22} is simply $\lambda$.

Applying~\cite[Section~4, Proposition~4.2, Theorem~4.8]{NSY22} with gap cutoff at most $g_0/2$ yields a quasi-local automorphism $\alpha_\lambda$ such that
\begin{equation}\label{eq:appE-nsy}
 \alpha_\lambda\bigl(H(\lambda)\bigr)=\widetilde H_0+\sum_x X_x,\qquad
 [X_x,\Pi_0]=0,\qquad
 \|X_x\|\le C\lambda,\qquad
 \bigl\|X_x-X_x^{[m]}\bigr\|\le C\lambda\,F(m),
\end{equation}
where each $X_x^{[m]}$ is self-adjoint and supported in the ball of radius $m$ around $x$, and $F(m)$ is non-increasing and decays faster than any inverse power of $m$, uniformly in $\lambda\in[0,\lambda_0]$, $\Psi$, and torus size.

\emph{Step 2: Local cancellation and relative form bound.} Set $n_*:=\lfloor L/10\rfloor$ and $c_x:=\frac14\operatorname{Tr}(\Pi_0 X_x)\in\R$. Truncating $X_x$ at radius $m=\lfloor\varepsilon L\rfloor$ with $\varepsilon>0$ small enough that $C\varepsilon<\mu/2$ in Proposition~\ref{prop:ltqo} (using that the physical compression of a full-space operator has norm at most its full-space norm, and recalling $\Pi_0$ projects onto the four physical states $\psi_s$),~\eqref{eq:appE-nsy} and Proposition~\ref{prop:ltqo} give $\|\Pi_0(X_x-c_x)\Pi_0\|\le C\lambda F_1(L)$. Because $[X_x,\Pi_0]=0$, this upgrades immediately to
\begin{equation}\label{eq:appE-X-P0}
 \bigl\|(X_x-c_x)\Pi_0\bigr\|\le C\lambda\,F_1(L).
\end{equation}
Here and below, $F_1,F_2,F_3,F_4$ denote fixed non-increasing superpolynomially decaying functions (absorbing fixed rescalings of the argument, exponential tails, and polynomial factors).

For each $1\le n\le n_*$, define $A_n:=X_x^{[\lfloor\eta' n\rfloor]}-c_x\1$, choosing $\eta'>0$ small enough that $\operatorname{supp}(A_n)$ lies within the thick-buffer radius $\eta n$ of Lemma~\ref{lem:thick-buffer} (for small $n$ where the ball is empty, set $A_n=-c_x\1$ and enlarge finitely many constants). By~\eqref{eq:thick-buffer-cor}, \eqref{eq:appE-nsy}, and~\eqref{eq:appE-X-P0},
\[
 \|A_n P_{x,n}\|\le \|A_n \Pi_0\|+C\|A_n\|e^{-cn/2}
 \le C\lambda\bigl[F_2(n)+F_1(L)\bigr].
\]
Since $n\le n_*=\lfloor L/10\rfloor$ and $F_1$ is non-increasing, $F_1(L)\le F_1(10n)$, so both terms combine into a volume-independent superpolynomially decaying bound in $n$. Now define
\[
 Y_{x,0}:=0,\qquad Y_{x,n}:=(1-P_{x,n})\,A_n\,(1-P_{x,n})\qquad (1\le n\le n_*).
\]
Each $Y_{x,n}$ is self-adjoint, supported on $E(Q_n)$, and satisfies $Y_{x,n}P_{x,n}=0$. Since $Y_{x,n}-A_n=-P_{x,n}A_n-A_nP_{x,n}+P_{x,n}A_nP_{x,n}$, self-adjointness of $A_n$ and~\eqref{eq:appE-nsy} give
\begin{equation}\label{eq:appE-Y-err}
 \bigl\|Y_{x,n}-(X_x-c_x)\bigr\|\le C\lambda\,F_3(n),\qquad 1\le n\le n_*.
\end{equation}
Set $D_{x,n}:=Y_{x,n}-Y_{x,n-1}$ for $1\le n\le n_*$. By the nesting $P_{x,n}\le P_{x,n-1}$ in~\eqref{eq:local-comp-gap}, we have $D_{x,n}P_{x,n}=P_{x,n}D_{x,n}=0$, while $\|D_{x,n}\|\le C\lambda F_4(n)$ (using $\|X_x-c_x\|\le 2C\lambda$ for $n=1$). Therefore $\pm D_{x,n}\le C\lambda F_4(n)(1-P_{x,n})$. Summing over $x$ and $1\le n\le n_*$ and invoking~\eqref{eq:local-comp-gap} yields
\begin{gather*}
 W:=\sum_{x}\sum_{n=1}^{n_*}D_{x,n},\qquad W\Pi_0=0,\\
 -b\lambda\widetilde H_0\le W\le b\lambda\widetilde H_0,\qquad
 b:=\frac{C}{\gamma_{\rm loc}}\sum_{n=1}^\infty (n+1)^2 F_4(n)<\infty.
\end{gather*}

\emph{Step 3: Min--max bootstrap.} Subtracting the scalar $\sum_x c_x$ from~\eqref{eq:appE-nsy} leaves
\[
 \alpha_\lambda\bigl(H(\lambda)\bigr)-\sum_x c_x=\widetilde H_0+W+R,\qquad
 R:=\sum_x\bigl((X_x-c_x)-Y_{x,n_*}\bigr),
\]
where $\|R\|\le C\lambda N F_3(n_*)$ by~\eqref{eq:appE-Y-err}. Choose $J_*\in(0,1]$ such that $bJ_*<1/8$. Since $F_3$ is superpolynomially decaying and $N\le C_{\rm vol}L^k$ by~\eqref{eq:poly-vol}, choose $P_1\ge P_0$ so that $2C N F_3(\lfloor L/10\rfloor)<g_0/8$ for all $L\ge P_1$. On $[0,\lambda_0]$, the operator $\widetilde H_0+W$ has the four RK states as exact zero modes (since $W\Pi_0=0$) and all other eigenvalues at least $(1-b\lambda)g_0\ge \frac78 g_0$. By Weyl's inequality, for all $\lambda\in[0,\lambda_0]$,
\[
 E_5(\lambda)-E_4(\lambda)\ge(1-b\lambda)g_0-2\|R\|>\frac34 g_0>\frac{g_0}{2},\qquad
 E_4(\lambda)-E_1(\lambda)\le 2\|R\|<\frac{g_0}{8}<\frac{g_0}{4},
\]
with $2\|R\|\le 2CN F_3(\lfloor L/10\rfloor)$. If $\lambda_0<J$, continuity of the eigenvalues would contradict maximality of $\lambda_0$. Hence $\lambda_0=J$, and the gap and bandwidth bounds hold on the entire interval $[0,J]$. Multiplying individual terms $\Phi_X$ by factors in $[0,1]$ does not increase $\|\Phi\|_a$, so the same constants apply to every scaled path.
\end{proof}

\begin{proof}[Proof of Lemma~\ref{lem:gaussian-transport}]
Near each $u$, continuity and the gap allow a fixed Riesz contour to enclose the chosen band. Thus $P(u)$ is smooth even at crossings within the band. It suffices to prove the claim for $\ell=\kappa_1 L$, since enlarging the neighbourhood preserves the support bound.

Set $q:=L$ (in fixed energy units) and define the Gaussian filter and approximate inverse Liouvillian~\cite{DRS15,BDFW25}:
\[
 w_q(t):=\frac12\operatorname{sgn}(t)\operatorname{erfc}\!\Bigl(\frac{|t|}{2\sqrt{q}}\Bigr),\qquad
 K_q(u):=\int_{\R}w_q(t)\,e^{itH(u)}\dot H(u)e^{-itH(u)}\,dt.
\]
With the convention $\widehat w_q(\omega)=\int_{\R}w_q(t)e^{i\omega t}\,dt$, direct integration gives $\widehat w_q(\omega)=i(1-e^{-q\omega^2})/\omega$. In an eigenbasis of $H(u)$, the off-diagonal matrix elements of $\dot P(u)$ between an in-band index $j$ and an out-of-band index $k$ satisfy $(\dot P)_{kj}=\dot H_{kj}/(E_j-E_k)$, while in-band and out-of-band diagonal blocks of both $\dot P$ and $i[K_q,P]$ vanish. Thus $\dot P-i[K_q,P]$ has only two off-diagonal blocks, whose $(k,j)$ entry equals $e^{-q(E_k-E_j)^2}\dot H_{kj}/(E_j-E_k)$. For each in-band index $j$, the column $\ell^2$ norm is at most $g^{-1}e^{-qg^2}\|\dot H\|$; summing over the $p=4$ in-band indices yields
\[
 \|\dot P-i[K_q,P]\|\le 2\sqrt{p}\,g^{-1}e^{-qg^2}\|\dot H\|.
\]

Let $\mathbb E_{S(\ell)}$ denote the normalized partial-trace conditional expectation onto operators supported in $S(\ell)$, and set $K_q^{\rm loc}(u):=\mathbb E_{S(\ell)}(K_q(u))$. Writing $\tau_t^u(B):=e^{itH(u)}Be^{-itH(u)}$, split the $t$-integral in $K_q-K_q^{\rm loc}$ at $t_*=\ell/(2v_{\rm LR})$, where $v_{\rm LR}$ is the uniform Lieb--Robinson velocity. For $|t|\le t_*$, averaging the exponential Lieb--Robinson bound over the Haar unitary group on the complement of $S(\ell)$ bounds $\|\tau_t^u(B_X)-\mathbb E_{S(\ell)}(\tau_t^u(B_X))\|\le C\operatorname{poly}(N)|X|\|B_X\|e^{-c\ell}$ for each $X\subset S$; integrating against $|w_q(t)|$ (which satisfies $\int_{\R}|w_q(t)|dt=O(\sqrt{q})$) contributes $\operatorname{poly}(N,L)e^{-c\ell}$. For $|t|>t_*$, using $\|\tau_t^u(B_X)-\mathbb E_{S(\ell)}(\tau_t^u(B_X))\|\le 2\|B_X\|$ and $\int_{|t|>t_*}|w_q(t)|dt\le C\sqrt{q}\,e^{-t_*^2/(4q)}$ contributes $\operatorname{poly}(N,L)e^{-c\ell^2/q}$. Since $\ell\asymp L$ and $q=L$, both terms yield $\|K_q(u)-K_q^{\rm loc}(u)\|\le\operatorname{poly}(N,L)e^{-cL}$ uniformly in $u\in[0,1]$.

Let $T(u)$ be the unitary solving $\dot T(u)=iK_q^{\rm loc}(u)T(u)$ with $T(0)=I$; by construction $T(u)$ is strictly supported in $S(\ell)$. Differentiating $T(u)^*P(u)T(u)$ gives
\[
 \frac{d}{du}\bigl(T(u)^*P(u)T(u)\bigr)=T(u)^*\bigl(\dot P(u)-i[K_q^{\rm loc}(u),P(u)]\bigr)T(u),
\]
whose norm is bounded by $\|\dot P-i[K_q,P]\|+2\|K_q-K_q^{\rm loc}\|\le\operatorname{poly}(N,L)e^{-cL}$ uniformly in $u\in[0,1]$. Integrating over $u\in[0,1]$ and conjugating by $T:=T(1)$ yields~\eqref{eq:gauss-transport}.
\end{proof}

\begin{proof}[Proof of Proposition~\ref{prop:exp-bandwidth} and Theorem~\ref{thm:stability}]
Fix $s\in[0,1]$ and set $\Phi':=s\Phi$, so $\|\Phi'\|_a<J_*$. Choose $\kappa>0$ small enough that $d:=\lfloor\kappa L\rfloor$ obeys the requirement that any ball of radius $6d+O(1)$ (accounting for vertex/edge metric conversion) satisfies $r<L/4$ and $Cr-\mu L\le -\mu L/2$ in Proposition~\ref{prop:ltqo}. Decompose $V_{\Phi'}=V_{\le d}+V_{>d}$ by retaining only terms $\Phi'_X$ with $\operatorname{diam}(X)\le d$. Because $\T_{L_1,L_2}$ has $3N$ edges, summing~\eqref{eq:int-norm} over all edges bounds the discarded tail by $\|V_{>d}\|\le 3NJ e^{-ad}$ (for fixed-range perturbations, $V_{>d}=0$ for large $L$).

Work first with the truncated Hamiltonian $H_{\rm tr}:=\widetilde H_0+V_{\le d}$, and let $P_{\rm all}$ be its four-dimensional low-energy spectral projection. Fix any operator $A$ supported in $B_d(x)$ for some center $x$. We connect $\widetilde H_0$ to $H_{\rm tr}$ via a two-segment path whose every point lies in the stability ball of Proposition~\ref{prop:open-ball-gap} (having gap $\ge g_0/2$):
\begin{enumerate}[label=\arabic*.]
\item \emph{Near segment:} interpolate linearly from $\widetilde H_0$ to $H_{\rm near}:=\widetilde H_0+V_{\rm near}$, where $V_{\rm near}$ sums all terms of $V_{\le d}$ whose anchor lies within distance $3d$ of $x$. Every term in $\dot H$ is supported inside $B_{4d}(x)$. Applying Lemma~\ref{lem:gaussian-transport} with $\ell=\lfloor d/2\rfloor$ gives a unitary $T_{\rm near}$ supported in $B_{5d}(x)$ with $\|P_{\rm near}-T_{\rm near}\Pi_0T_{\rm near}^*\|\le\operatorname{poly}(N,L)e^{-cL}$. Because $T_{\rm near}^*AT_{\rm near}$ is supported in $B_{5d}(x)$ and has norm $\|A\|$, Proposition~\ref{prop:ltqo} gives a scalar $c_A$ (with $|c_A|\le\|A\|$) such that $\|\Pi_0T_{\rm near}^*AT_{\rm near}\Pi_0-c_A\Pi_0\|\le C\|A\|e^{-cL}$, and hence $\|P_{\rm near}AP_{\rm near}-c_AP_{\rm near}\|\le\operatorname{poly}(N,L)e^{-cL}\|A\|$.
\item \emph{Far segment:} keeping $V_{\rm near}$ fixed, interpolate linearly from $H_{\rm near}$ to $H_{\rm tr}=H_{\rm near}+V_{\rm far}$. Every term in $V_{\rm far}$ has anchor at distance $>3d$ from $x$ and diameter $\le d$, hence is supported at distance $\ge 2d$ from $x$. Applying Lemma~\ref{lem:gaussian-transport} with $\ell=\lfloor d/2\rfloor$ produces a unitary $T_{\rm far}$ supported outside $B_{3d/2}(x)$, and therefore strictly commuting with $A$, such that $\|P_{\rm all}-T_{\rm far}P_{\rm near}T_{\rm far}^*\|\le\operatorname{poly}(N,L)e^{-cL}$.
\end{enumerate}
Combining the two estimates via the triangle inequality gives
\begin{equation}\label{eq:appE-local-band}
 \bigl\|P_{\rm all}AP_{\rm all}-c_AP_{\rm all}\bigr\|\le\operatorname{poly}(N,L)\,e^{-cL}\|A\|.
\end{equation}

Every local term of $H_{\rm tr}=\widetilde H_0+V_{\le d}$ is supported in some $B_d(x)$, and the sum of operator norms of all terms is $O(N)$. Applying~\eqref{eq:appE-local-band} term by term and summing yields a scalar $E_{\rm tr}$ with $\|P_{\rm all}H_{\rm tr}P_{\rm all}-E_{\rm tr}P_{\rm all}\|\le\operatorname{poly}(N,L)e^{-cL}$, so the lowest four eigenvalues of $H_{\rm tr}$ have spread at most $\operatorname{poly}(N,L)e^{-cL}$. Restoring $V_{>d}$ changes each eigenvalue by at most $3NJ e^{-ad}$ by Weyl's inequality, adding at most $6NJ e^{-ad}$ to the spread. By~\eqref{eq:poly-vol}, $\operatorname{poly}(N,L)$ is absorbed into a slightly smaller exponential rate, proving Proposition~\ref{prop:exp-bandwidth}.

For LTQO one must also restore the projection. Along $H_{\rm tr}+uV_{>d}$ the rank-four band stays isolated by $g=g_0/2$ (independent term scaling). Differentiating its projection, as in Lemma~\ref{lem:gaussian-transport} before filtering, bounds each of the four off-band columns by $\|V_{>d}\|/g$. Integration gives $\|P(s)-P_{\rm all}\|\le 2\sqrt{4}\,\|V_{>d}\|/g$. Thus replacing $P_{\rm all}$ by $P(s)$ in~\eqref{eq:appE-local-band} costs at most $3\|A\|\|P(s)-P_{\rm all}\|$, still exponentially small.

To complete Theorem~\ref{thm:stability}, the uniform gap $g:=g_0/2$ of Proposition~\ref{prop:open-ball-gap} supplies the exact quasi-adiabatic spectral flow of~\cite{BMNS12}, conjugating $\Pi_0$ strictly onto the four-dimensional spectral projection of $\widetilde H_0+sV_\Phi$ by a quasi-local unitary automorphism (which converges to an infinite-volume quasi-local automorphism for any thermodynamically consistent interaction family). By triangle inequality on~\eqref{eq:int-norm}, every point $\widetilde H_0+V_\Phi$ in the ball retains stability radius at least $J_*-\|\Phi\|_a$. The physical-subspace and $(v_\gamma,t_\gamma)$ corollaries follow from the norm-preserving extension established in Appendix~\ref{app:stab-buffer}.
\end{proof}

\begin{proof}[Proof of Proposition~\ref{prop:aspect-counterexample}]
(a) On $\T_{W,L}$ with $L$ even, the dual cuts $x=j+\frac12$ ($j=1,\dots,W$) cross pairwise disjoint edge sets of cardinality $O(L)$ and diameter $O(L)$. Because every vertex in the strip between cuts $j-\frac12$ and $j+\frac12$ has degree $1$ in a perfect matching, $Z_jZ_{j-1}=(-1)^L=1$ on $\mathcal H_{\T_{W,L}}$, so every $Z_j$ commutes with all $N_v$ and equals the sector parity $(-1)^{s_1}$ identically on $\mathcal H_{\T_{W,L}}$. Choosing $b$ larger than the constant needed in~\eqref{eq:int-norm} makes $\|\Phi\|_a=O(Le^{-(b-C)L})\to 0$. On the four RK states, $V$ takes exact eigenvalues $\pm W\varepsilon e^{-bL}$. Choosing integer $W$ with $W\varepsilon e^{-bL}\to g_0/10$ keeps $\|V\|\le g_0/10+o(1)$, so $E_5-E_4\ge\frac45 g_0+o(1)$ by~\eqref{eq:g0-bound}, whereas $E_4-E_1=2W\varepsilon e^{-bL}\to g_0/5>0$.

(b) Let $L_1=W$ and $L_2=L$ be even, $N=WL$, and $V=\sum_{e\parallel e_2}n_e$. We proceed in two steps.

\emph{Step 1: Nonzero cylinder density difference.} Weighting every $e_2$-edge by $e^z$ ($z\in\R$ small) multiplies the diagonal entries of the Bloch matrix $\hat K(k)$ of Theorem~\ref{thm:symbol} by $e^z$, yielding
\[
 E_z(k_1,k)^2=4\bigl[1+e^{2z}\sin^2 k+\sin k\sin(k_1-k)\bigr],
\]
which stays uniformly bounded away from zero for small $|z|$, and $\partial_z\log Z_s(z)|_{z=0}=\langle\psi_s,V\psi_s\rangle$. Putting $A_{ab}(z):=|\Pf K_{(a,b)}(z)|=\exp(\sum_{\mathrm{BZ}_{ab}}\log E_z)$, the signs of Lemma~\ref{lem:signs}(b) are constant for small real $z$, so with $i:=s_1$ we have
\[
 4Z_s(z)=A_{0,1-i}(z)+A_{1,1-i}(z)+A_{1-s_2,i}(z)-A_{s_2,i}(z).
\]
Both $\log E_z$ and $\partial_z\log E_z$ are analytic and uniformly bounded on a fixed complex strip around the real Brillouin zone. Comparing the two $W$-direction twists ($a=0,1$) in the trapezoidal sum retains only odd Fourier harmonics in the $W$-direction, so $\log A_{0,b}-\log A_{1,b}=O(N e^{-cW})$ and similarly for its $z$-derivative. Likewise, changing $b\in\{0,1\}$ shifts $\log A_{a,b}$ by at most $CN e^{-cL}$, so the ratio of moduli across opposite $b$-twists is at most $\exp(CLW e^{-cL})$. Fixing $L$ large enough that $CL e^{-cL}<c/4$ and letting $W\to\infty$, the opposite-sign pair $A_{1-s_2,i}-A_{s_2,i}$ and its $z$-derivative (via $A'=A(\log A)'$ and $|(\log A)'|=O(N)$) are $O(\operatorname{poly}(N)e^{-cW/2})$ relative to the equal-sign pair $A_{0,1-i}+A_{1,1-i}$. Integrating $\partial_z\log E_z|_{z=0}=4\sin^2 k/E_0(k_1,k)^2$ over $k_1$ via $\int_0^{2\pi}(A+B\sin u)^{-1}\frac{du}{2\pi}=(A^2-B^2)^{-1/2}$ (with a factor $1/2$ from two sites per unit cell) yields
\begin{equation}\label{eq:appE-cyl-dens}
 \lim_{W\to\infty\text{ even}}\frac{\langle\psi_s,V\psi_s\rangle}{N}
 =\frac{1}{2L}\sum_{j=0}^{L-1}h\!\left(\frac{2\pi}{L}\Bigl(j+\frac{1-i}{2}\Bigr)\right),\qquad
 h(k):=\frac{\sin^2 k}{\sqrt{1+\sin^2 k+\sin^4 k}}.
\end{equation}
Expand the even $\pi$-periodic real-analytic function $h(k)=\sum_{n\in\Z}a_n e^{2ink}$, where $a_n=a_{-n}$ decays exponentially in $|n|$. For $L=2m$, the difference between the $i=0$ and $i=1$ sums in~\eqref{eq:appE-cyl-dens} equals (up to sign) $d_m:=2\sum_{q\ge 1\text{ odd}}a_{qm}$. If $d_m=0$ for all sufficiently large $m$, then M\"obius inversion over odd integers gives $a_m=\frac12\sum_{r\ge 1\text{ odd}}\mu(r)\,d_{rm}=0$ for all sufficiently large $m$ (absolute convergence follows from exponential decay of $a_n$), forcing $h$ to be a trigonometric polynomial. This is impossible since $h(k)^2=y^2/(1+y+y^2)$ ($y=\sin^2 k$) has poles at finite complex $k$ where $1+y+y^2=0$. Hence $\delta_L:=|d_{L/2}|>0$ for infinitely many even $L$.

\emph{Step 2: Volume-uniform curvature bound.} Suppose for contradiction that uniform constants $P_2,\lambda_*,g,C,c>0$ exist for all even $L\ge P_2$, even $W\ge L$, and $\lambda\in[0,\lambda_*]$. Since $V$ preserves every topological sector, continuity of rank places exactly one of the four low-energy eigenstates in each sector $s$, with simple sector ground-state energy $e_s(\lambda)$ separated from all excitations in sector $s$ by at least $g$. By second-order perturbation theory inside sector $s$ and the double-commutator identity,
\begin{equation}\label{eq:appE-curv}
 |e_s''(\lambda)|=2\sum_{j\neq 0}\frac{|\langle j|V|0\rangle|^2}{E_j-e_s}
 \le g^{-2}\langle 0|\bigl[V,[H(\lambda),V]\bigr]|0\rangle
 =g^{-2}\langle 0|\bigl[V,[\widetilde H_0,V]\bigr]|0\rangle
 \le\frac{C_0 N}{g^2},
\end{equation}
because $[V,V]=0$ and each local term of $\widetilde H_0$ meets only $O(1)$ edges of $V$. Fix any even $L\ge P_2$ with $\delta_L>0$. By Step~1, for all sufficiently large even $W$ there exist sectors $s,s'$ with $e_s'(0)-e_{s'}'(0)\ge N\delta_L/2$. Choosing $\lambda_L:=\min(\lambda_*/2,\,\delta_L g^2/(4C_0))>0$, Taylor's theorem with $e_s(0)=e_{s'}(0)=0$ and~\eqref{eq:appE-curv} gives
\[
 e_s(\lambda_L)-e_{s'}(\lambda_L)\ge N\lambda_L\delta_L/2-C_0 N\lambda_L^2/g^2\ge N\lambda_L\delta_L/4.
\]
Letting $W\to\infty$ at this fixed $L$ contradicts $E_4(\lambda_L)-E_1(\lambda_L)\le Ce^{-cL}$.
\end{proof}

\subsection{Proofs for the pure RK state, bosonic vison, and double-semion exclusion}\label{app:stab-vison}

\begin{proof}[Proof of Proposition~\ref{prop:pure-rk}]
Any weak-$*$ limit point $\omega$ of the torus ground states $\psi_s$ as $L\to\infty$ annihilates every local positive operator $D_v$ and $p_\gamma$, and is therefore frustration-free for $\widetilde H_0$. Conversely, if $\varphi$ is any frustration-free state on $\mathcal A$, then $\varphi(h_{x,n})=0$ for every center $x$ and radius $n$, so the Cauchy--Schwarz inequality implies $\varphi(A)=\varphi(P_{x,n}AP_{x,n})$ for every $A\in\mathcal A$. For any fixed local observable $A$, Lemma~\ref{lem:thick-buffer} gives $|\varphi(A)-m(A)|\le C\|A\|e^{-cn}$ for all $n$ sufficiently large; letting $n\to\infty$ forces $\varphi(A)=m(A)$. By norm density, $\omega$ is the unique frustration-free state on $\mathcal A$. Because the collection of local frustration-free kernel conditions $\{\varphi(D_v)=0,\,\varphi(p_\gamma)=0\}$ is translation-invariant regardless of any spatial variation in the positive rates $\boldsymbol r$, uniqueness forces $\omega$ to be translation-invariant. Finally, if $\omega=\lambda\varphi_1+(1-\lambda)\varphi_2$ with $\lambda\in(0,1)$, then positivity of $D_v,p_\gamma$ forces $\varphi_1(D_v)=\varphi_1(p_\gamma)=\varphi_2(D_v)=\varphi_2(p_\gamma)=0$, so $\varphi_1=\varphi_2=\omega$ by uniqueness; hence $\omega$ is pure.
\end{proof}

\begin{proof}[Proof of Proposition~\ref{prop:vison}]
For any finite primal vertex set $R$ bounded by a contractible dual loop $\partial R$, every primal edge with both endpoints in $R$ is crossed an even number of times by $\partial R$, while every edge with one endpoint in $R$ and one outside is crossed once; taking the product of $Z_e=(-1)^{n_e}$ over $e\pitchfork\partial R$ yields~\eqref{eq:closed-vison} as an operator identity on the full edge-qubit Hilbert space.

Fix a dual vertex $a$ and a non-backtracking dual ray $\gamma_a$ in an open cone $\Lambda$. For any local operator $A\in\mathcal A_{\rm loc}$, $\operatorname{Ad}(M_{\gamma_a[0,n]})(A)$ stabilizes once $\gamma_a[n,\infty)$ is disjoint from $\operatorname{supp}(A)$. Since $\operatorname{Ad}(M_{\gamma_a[0,n]})$ is an involutive $*$-automorphism, the limit~\eqref{eq:vison-aut} extends by norm continuity to an order-two $*$-automorphism $\rho_a$ of $\mathcal A$ acting as the identity on $\mathcal A(\Lambda^c)$.

To prove transportability, let $\gamma_b$ be a second dual ray starting at $b$. For each $n$, connect the endpoints of $\gamma_a[0,n]$ and $\gamma_b[0,n]$ at infinity (so the connecting segment escapes every compact set as $n\to\infty$) to form a finite dual path $\eta_n$ from $a$ to $b$. Fix a short dual path $\sigma_{ab}$ from $a$ to $b$. Since $\eta_n\cup\sigma_{ab}$ is a closed dual loop enclosing a finite primal set $R_n$,~\eqref{eq:closed-vison} gives $M_{\eta_n}M_{\sigma_{ab}}=(-1)^{|R_n|}$ on all perfect matchings, hence in the vacuum $\Omega_{\mathrm{vac}}$. Setting $U_n:=(-1)^{|R_n|}\pi_\omega(M_{\eta_n})$ yields self-adjoint unitaries satisfying $U_n\Omega_{\mathrm{vac}}=\pi_\omega(M_{\sigma_{ab}})\Omega_{\mathrm{vac}}$ for all $n$. For every $A\in\mathcal A_{\rm loc}$, $\operatorname{Ad}(U_n)(\pi_\omega(A))$ is eventually constant and equal to $\pi_\omega(\rho_a\rho_b(A))$, so
\[
 U_n\pi_\omega(A)\Omega_{\mathrm{vac}}=\pi_\omega(\rho_a\rho_b(A))\pi_\omega(M_{\sigma_{ab}})\Omega_{\mathrm{vac}}
\]
for all sufficiently large $n$. Because $\pi_\omega(\mathcal A_{\rm loc})\Omega_{\mathrm{vac}}$ is dense and $\|U_n\|=1$, the sequence $U_n$ converges strongly to a self-adjoint unitary $U_{ab}$ satisfying $U_{ab}\pi_\omega(\rho_b(A))U_{ab}^*=\pi_\omega(\rho_a(A))$ for all $A\in\mathcal A$.

When the two rays lie in disjoint cones, take the connecting arcs in one allowed exterior as in Appendix~\ref{app:stab-monomer}. Every $M_{\eta_n}$ is diagonal and fixed by $\rho_a$; normality on that exterior sends their bounded strong limit (with the same signs) to itself. Hence $U_{ab}^*\bar\rho_a(U_{ab})=+I$ (bosonic self-exchange).

To show $\pi_\omega\circ\rho_a\not\simeq\pi_\omega$, let $S_1,S_2$ be the commuting unitary operators implementing the primitive lattice translations $e_1,e_2$ in the translation-invariant GNS representation $(\pi_\omega,\mathcal H_\omega,\Omega_{\mathrm{vac}})$. Choose parallel translated rays $\gamma_{a+k_1e_1+k_2e_2}=\gamma_a+k_1e_1+k_2e_2$ and translation-covariant short dual paths $\sigma_{x,x+e_i}=\sigma_{a,a+e_i}+(x-a)$ such that the four-step dual loop $\sigma_{a,a+e_1}\cup\sigma_{a+e_1,a+e_1+e_2}\cup\sigma_{a+e_1+e_2,a+e_2}\cup\sigma_{a+e_2,a}$ winds once around a single primal vertex (up to cancelling backtracking edges). Define $S_i^m:=U_{a,a+e_i}S_i$, which implements translation by $e_i$ in $\pi_\omega\circ\rho_a$. By construction, the transport unitaries $U_{x,y}$ are translation-covariant ($S_iU_{x,y}S_i^*=U_{x+e_i,y+e_i}$) and mutually commuting (all lie in the strong closure of $Z$-strings). Hence
\[
 S_1^m S_2^m (S_1^m)^{-1}(S_2^m)^{-1}
 =U_{a,a+e_1}\,U_{a+e_1,a+e_1+e_2}\,U_{a+e_1+e_2,a+e_2}\,U_{a+e_2,a}.
\]
This product acts trivially by conjugation on every local operator (each ray appears twice and cancels), so it is a scalar by irreducibility of $\pi_\omega$. Evaluating on $\Omega_{\mathrm{vac}}$ reduces it to the product of the four short paths $M_{\sigma}$ around a single primal vertex, which equals $-1$ by~\eqref{eq:closed-vison}. Thus $S_1^mS_2^m=-S_2^mS_1^m$. If a unitary $W$ intertwined $\pi_\omega\circ\rho_a$ with $\pi_\omega$, irreducibility would force $WS_i^mW^*=c_iS_i$ for scalars $c_i\in\C$, contradicting $S_1S_2=S_2S_1$.
\end{proof}

\begin{proof}[Proof of Theorem~\ref{thm:no-ds}]
\emph{Step 1: Three-band logical algebra in the KR model.} On $\T_{L,L}$ ($L$ even), fix a direction $u\in\{e_1,e_2,e_3\}$ and take a straight circular band $C$ parallel to $u$ of circumference $L$ and height $h:=\lfloor\sqrt{L}\rfloor$, with support on all interior and boundary-crossing edges of $C$. The operator $Z_u$ in~\eqref{eq:three-band-alg} is implemented exactly inside $C$ by a closed dual cut parallel to $u$, multiplied by the fixed reference parity sign.

To implement $X_u$ inside $C$, fix the crossing dimer word $w$ on both straight boundaries of $C$. On each matchable defect-free fiber $w$, partition the interior matchings by their radial-seam parity $j\in\{0,1\}$, with counts $z_{w,j}$ and normalized uniform vectors $v_{w,j}$. By Lemma~\ref{lem:ribbon}, Lemma~\ref{lem:annularspin}, and Theorem~\ref{thm:tr} (valid for $L\ge 48$ and $h\ge N_0$), uniformly over all admissible $w$,
\begin{equation}\label{eq:appE-band-bal}
 \frac{|z_{w,0}-z_{w,1}|}{z_{w,0}+z_{w,1}}\le C_0 L e^{-h/17}=:\delta_L=o(1).
\end{equation}
Define the real symmetric unitary $B_C$ supported in $C$ that swaps $v_{w,0}\leftrightarrow v_{w,1}$ on every admissible fiber $w$ (preserving $w$) and acts as the identity on the orthogonal complement. Given any exterior configuration $\sigma_{\rm ext}$ outside $C$ compatible with $|\psi_s\rangle$, the homology class $s$ fixes a unique seam parity $j=j(\sigma_{\rm ext},s)$, and switching $j\to 1-j$ adds the homology class $u$ of the band, mapping $s\mapsto s+u$. Both $|\psi_s\rangle$ and $|\psi_{s+u}\rangle$ have the same set of compatible exterior configurations, with amplitudes $\sqrt{z_{w,j}/Z_s}$ and $\sqrt{z_{w,1-j}/Z_{s+u}}$, respectively. By~\eqref{eq:appE-band-bal}, $z_{w,1-j}/z_{w,j}=1+O(\delta_L)$ pointwise and hence $Z_{s+u}/Z_s=1+O(\delta_L)$ upon summing over $\sigma_{\rm ext}$. Summing squared differences over orthogonal exterior configurations yields the vector-norm estimate
\begin{equation}\label{eq:appE-BC-err}
 \bigl\|B_C|\psi_s\rangle-|\psi_{s+u}\rangle\bigr\|\le C'\delta_L.
\end{equation}

Since $[u,u]=0$, the operators $Z_u$ and $X_u$ commute, and their four joint eigenprojectors $p_{u,\alpha,\beta}=\frac14(I+\alpha Z_u)(I+\beta X_u)$ ($\alpha,\beta=\pm 1$) are real rank-one projections implemented inside $C$ with operator norm at most $1$ and code-space error $O(\delta_L)$. All twelve projectors ($u\in\{e_1,e_2,e_3\}$, $\alpha,\beta=\pm 1$) are fixed individually by the \emph{same} antiunitary complex conjugation $K$ in the dimer basis $\{|\psi_s\rangle\}$. Moreover, any operator supported in a parallel copy of $C$ separated by macroscopic distance commutes with $C$, and~\eqref{eq:appE-BC-err} ensures its compression to the code space commutes asymptotically with $\{p_{u,\alpha,\beta}\}$.

\emph{Step 2: Antiunitary obstruction for the double-semion code.} We use the definite-chirality logical ribbons of~\cite[Theorem~2, Section~IV.A, Fig.~6]{DOVM19}. For each winding direction concatenate open segments, each without self-crossings or self-overlaps, joining their endpoints to close the ribbon. The endpoint excitations cancel, so the resulting unitaries preserve the code space. The concatenation matters: the crossing rule need not hold for an operator constructed from a single closed path. For the concatenated ribbons a single transverse crossing gives anticommutation for equal chiralities and commutation for opposite chiralities.

Denote the two chiralities in the first direction by $X_1,X_2$ and in the second by $Z_1,Z_2$, taking parallel representatives disjoint. On the code space,
\[
 [X_1,X_2]=[Z_1,Z_2]=0,\qquad X_i Z_j=(-1)^{\delta_{ij}}Z_j X_i .
\]
Starting with a joint eigenvector of $Z_1,Z_2$, acting by $I,X_1,X_2,X_1X_2$ produces four distinct joint eigenvalue pairs. These exhaust the four-dimensional space. Any operator commuting with all four ribbons is diagonal in this basis and constant on the four vectors. In particular the squares of the ribbons are scalar. Rephasing the ribbons to square to $I$ and choosing the starting eigenvalues to be $(1,1)$ gives the usual two-qubit Pauli matrices.

A ribbon in the third nonzero class crosses each of the first two once. Its $+$ operator has the same commutation signs with the four generators as $Y_1$, so their quotient is scalar; likewise the $-$ operator is proportional to $Y_2$. The same argument identifies disjoint parallel copies on the code space up to phase. Each of the three commuting pairs therefore generates the full diagonal algebra in its joint eigenbasis ($XX$, $ZZ$ or $YY$). An operator in a coarse band commutes with both ribbons in a disjoint parallel band. Since those ribbons preserve the code space, its compression also commutes with them and lies in that diagonal algebra.

No antiunitary operator on $\C^4$ fixes all twelve of these projectors individually: any antiunitary fixing the four $Z$-basis projectors has the form $DK_0$ with $D$ diagonal unitary and $K_0$ computational-basis conjugation; fixing $|++\rangle\langle++|$ in the $X$-basis forces $D$ to be scalar; yet $K_0Y_iK_0^{-1}=-Y_i$, which swaps rather than fixes the $YY$-basis projectors.

\emph{Step 3: Spectral-flow contradiction.} Suppose a smooth, uniformly gapped local Hamiltonian path connects either $\widetilde H_0$ or a point of the Theorem~\ref{thm:stability} ball (which itself connects smoothly to $\widetilde H_0$) to the DS code~\cite{DOVM19}, allowing product ancillas and fixed-scale coarse-graining. Coarse-graining induces at most an automorphism in $\operatorname{GL}_2(\mathbb F_2)\cong S_3$, permuting the three nonzero homology classes without changing the DS obstruction. The exact BMNS spectral flow~\cite{BMNS12} produces code-space unitaries $U_L$ between the two four-dimensional ground spaces. Transporting the twelve bounded band operators implementing $p_{u,\alpha,\beta}$ by the spectral flow and truncating each to the $L/20$-neighbourhood of its band incurs error $O(|C|\,F(L/20))=o(1)$ (since $|C|=O(L\sqrt{L})$ and the BMNS tail $F$ is superpolynomial), while leaving room for a disjoint parallel complementary band in DS. Hence each transported projector lies within $o(1)$ of the corresponding DS diagonal algebra. Identifying both code spaces with $\C^4$ via their fixed bases and extracting a convergent subsequence of $U_L\in U(4)$, the limit unitary $U_\infty$ maps each quartet $\{p_{u,\alpha,\beta}\}$ onto four orthogonal rank-one projectors in the corresponding DS diagonal algebra, hence onto all four minimal projectors; $U_\infty K U_\infty^*$ would then be an antiunitary fixing all twelve DS projectors individually, a contradiction.
\end{proof}

\subsection{Proofs for punctured inverses, monomer sector, and flow transfer}\label{app:stab-monomer}

\begin{proof}[Proof of Lemma~\ref{lem:punctured-inv}]
Fix $j\ge 0$ and place the adjacent-row pair $a=(0,0)$, $b_j=(j,1)$ on an even-side torus $\T_{L,L}$ with $L\gg j$, using a non-wrapping dual defect line between $a$ and $b_j$. Let $K_L$ be the torus Kasteleyn matrix for any fixed spin structure. By Corollary~\ref{cor:twisted}, $B_0:=K_L^*K_L\ge gI$ for an absolute constant $g>0$. Define
\begin{equation}\label{eq:appE-B0B1}
 B_1:=D_{ab_j,L}^*D_{ab_j,L}\oplus I_{\{a,b_j\}}.
\end{equation}
Both $B_0$ and $B_1$ are positive, uniformly bounded (say $\|B_0\|,\|B_1\|\le M$), and of range at most $2$. For any smooth function $f\in C^\infty([0,M])$, there is a constant $C_f$ depending only on $f$ and $M$ such that for all $L$ and $j$,
\begin{equation}\label{eq:appE-cheb-trace}
 \bigl|\operatorname{Tr}\bigl(f(B_1)-f(B_0)\bigr)\bigr|\le C_f.
\end{equation}
Indeed, expand $f=\sum_{k=0}^\infty c_k T_k$ in normalized Chebyshev polynomials on $[0,M]$ ($\|T_k(B_i)\|\le 1$, $|c_k|$ decaying superpolynomially). For every vertex $v$ at distance $>2k+2$ from $\{a,b_j\}$ such that the ball $B_{2k+2}(v)$ does not wrap around $\T_{L,L}$, the defect line crossing $B_{2k+2}(v)$ can be removed inside $B_{2k+2}(v)$ by a diagonal $\pm 1$ vertex gauge transformation, so $(T_k(B_1))_{vv}=(T_k(B_0))_{vv}$. The remaining vertices belong to the two endpoint neighbourhoods (at most $C(k+1)^2$ sites; if the ball wraps around, the entire torus has at most $C(k+1)^2$ sites), giving $|\operatorname{Tr}(T_k(B_1)-T_k(B_0))|\le 2C(k+1)^2$. Summing over $k$ proves~\eqref{eq:appE-cheb-trace}.

Next we show that for fixed $j$,
\begin{equation}\label{eq:appE-det-ratio}
 \lim_{L\to\infty}\frac{\det B_1}{\det B_0}=p_j^4,\qquad p_j:=(Z_{ab_j}/Z)_{\rm plane}.
\end{equation}
Keep $j$ fixed. Restore the two missing indices as a decoupled virtual dimer
$\left(\begin{smallmatrix}0&1\\-1&0\end{smallmatrix}\right)$, so the resulting matrix is $K_L+V_j$.
The support $S_j$ of $V_j$ includes the endpoint stars and both endpoints of every edge crossed by the defect line. Choose the torus seams outside this fixed patch, in a common planar gauge. By Sylvester's determinant identity,
\[
 \frac{\det B_1}{\det B_0}
 =\left|\det\bigl(I_{S_j}+(K_L^{-1})_{S_j,S_j}(V_j)_{S_j,S_j}\bigr)\right|^2 .
\]
For every spin structure the compressed inverse converges to $(K_\infty^{-1})_{S_j,S_j}$ by the signed image formula and Corollary~\ref{cor:twisted}.

To identify the limit, take the even-sided squares $R_n=[-n,n-1]^2\cap\Z^2$. Horizontal dimers tile $R_n$, and for large $n$ the entire patch $S_j$ lies deep inside. The resolvent identity~\eqref{eq:appE-resolvent}, the polynomial collar bound and bulk decay give
$\|(K_{R_n}^{-1}-K_\infty^{-1})_{S_j,S_j}\|\le C_j n^{p+2}e^{-cn}$
with both kernels restricted to the indicated sites. Thus the same finite determinant has the same limit on $R_n$. On these planar graphs the defect line restores the Kasteleyn face condition and the virtual dimer has Pfaffian of modulus one. Consequently
\[
 \left|\det(I+K_{R_n}^{-1}V_j)\right|^2
 =\left|\frac{\Pf(K_{R_n}+V_j)}{\Pf K_{R_n}}\right|^4
 =\left(\frac{Z(R_n\setminus\{a,b_j\})}{Z(R_n)}\right)^4 .
\]
Its limit is the fourth power of the planar adjacent-row monomer correlation $p_j$: the defect-line formula of~\cite[Section~IV.B]{FMS02} uses precisely this finite modification of the bulk inverse. This proves~\eqref{eq:appE-det-ratio} for each fixed $j$; uniformity in $j$ will come from the trace estimate and the lower bound on $p_j$.

Choose a smooth function $f\in C^\infty([0,M])$ with $f(x)\ge\log x$ for all $x>0$ and $f(x)=\log x$ on $[g/2,M]$. Since $\operatorname{spec}(B_0)\subset[g,M]$, $\operatorname{Tr}f(B_0)=\log\det B_0$. If $\lambda_{\min}(B_1)<g/2$, then factoring out the small eigenvalues gives
\begin{equation}\label{eq:appE-eig-lb}
 \frac{\det B_1}{\det B_0}
 =\exp\bigl(\operatorname{Tr}(f(B_1)-f(B_0))\bigr)\prod_{\lambda\in\operatorname{spec}(B_1)}\lambda e^{-f(\lambda)}
 \le C\,\lambda_{\min}(B_1).
\end{equation}
By Basor and Ehrhardt~\cite[eqs.~(5)--(6), Section~6]{BE07}, $p_j\to p_*=\sin(\pi/12)/\sqrt{3}>0$ as $j\to\infty$; for each fixed small $j$, $p_j>0$ by the two-row filling construction below (every admissible boundary word of a fixed box containing $\{a,b_j\}$ admits a punctured matching while the total unpunctured count in the box is finite). Hence $\inf_{j\ge 0}p_j>0$. Combining~\eqref{eq:appE-det-ratio} and~\eqref{eq:appE-eig-lb} gives a uniform lower bound $D_{ab_j,L}^*D_{ab_j,L}\ge g_* I$ for all $j\ge 0$ and $L\ge L(j)$. Letting $L\to\infty$ yields $D_{ab_j}^*D_{ab_j}\ge g_* I$ on $\ell^2(\T\setminus\{a,b_j\})$. Sending $b_j\to\infty$ while fixing the defect line on every finite set to stabilize to a ray from $a$ to infinity gives $\|D_a\psi\|_2^2\ge g_*\|\psi\|_2^2$ on finitely supported vectors, hence $D_a^*D_a\ge g_* I$. Because $iD_{ab_j}$ and $iD_a$ are self-adjoint and bounded below in modulus by $g_*^{1/2}$, they have two-sided bounded $\ell^2$ inverses of norm at most $g_*^{-1/2}$. Uniform exponential off-diagonal decay follows by standard exponentially convergent polynomial approximation of $1/x$ on $[g_*,M]$ applied to $D^*D$ (and multiplying by $D^*$). Different single-hole rays remain gauge equivalent by diagonal $\pm 1$ transformations.
\end{proof}

\emph{Two-row slit filling.} Set $h:=r_0+8$, and slice a coordinate rectangle horizontally between two marked rows containing at most four marked sites (holes and endpoints of prescribed disjoint dimers). Assume that each half has height at least $r_0$, that the width is at least $2h$, and that every marked site lies at least three columns from either end. Delete the marked sites together with the outer-word deletions. Whenever the total residual vertex count is even, the two halves share the same parity; if both are odd, we insert one vertical seam dimer in an interior column at least two columns from either end and distinct from all marked columns (which always exists since the width exceeds $2h$). Every original acute tip retains its neighbour from any feasible input matching, while each newly formed acute tip retains its horizontal neighbour along the fresh seam row. Lemma~\ref{lem:collar-fill} therefore fills both even halves. Because the parity and acute-tip conditions are symmetric under exchanging the two configurations, the construction applies in either direction of a monomer switch; inside a fixed patch $D$ it assigns conditional probability at least $6^{-|D|}$ to the prescribed dimers, which in particular establishes $p_j>0$ for every fixed $j$.

\begin{proof}[Proof of Lemma~\ref{lem:punctured-collar}]
The collar comparison uses unsigned matching counts. The defect line enters only in the Pfaffian formula. Let $H_{\rm punc}$ be $\{a\}$ or $\{a,b_j\}$ at distance at least $\kappa r$ from $\partial Q$, and set $G=Q\setminus(H_{\rm punc}\cup S)$ for the given outer word $S$. For bounded $r$, matchability gives $|\det D_Q|=Z(G)^2\ge1$, so $\|D_Q^{-1}\|\le6^{|V(G)|-1}$.

Take the collar constant $D>17$ as in Theorem~\ref{thm:collar-polyinv}. For $r$ large enough both sides exceed $4(2D\log r+64)$ and $2D\log r+64<\kappa r/2$. We close only bridges of length at least $h\in[D\log r,2D\log r]$. Their periods satisfy $48\le h\le P\le2r$, so Theorem~\ref{thm:tr} gives $|\rho|\le2C_0r^{1-D/17}<1/2$. The two seam counts thus agree within a factor of three.

\begin{enumerate}[label=\arabic*.]
\item \emph{Unsigned skeleton-by-skeleton shell bound.} Fix any two distinct vertices $u,v\in V(G)$ in the outer coordinate depth-one shell $S_1$ of $G$. Choose an integer collar width $h\in[D\log r,2D\log r]$ avoiding the $O(1)$ integers within $41$ of the four coordinate distances of $u$ and $v$ to the sides of $Q$. Since $h<\kappa r/2$, the $h$-times-inset core rectangle $Q_{\rm core}$ contains $H_{\rm punc}$ strictly in its interior and avoids $\{u,v\}$. If $Z(G\setminus\{u,v\})=0$, then $(D_Q)_{\widehat u\widehat v}$ has no perfect matchings and its Pfaffian vanishes. Otherwise, for each covering $\sigma\in\PM(G\setminus\{u,v\})$, freeze its \emph{core skeleton} $\Sigma_{\rm core}$, defined as the set of dimers of $\sigma$ having at least one endpoint in $Q_{\rm core}$ (matching all of $Q_{\rm core}\setminus H_{\rm punc}$). Partition the width-$h$ collar $Q\setminus Q_{\rm core}$ as in the proof of Theorem~\ref{thm:collar-polyinv} into four $h\times h$ corner joints, at most two $O(1)$-length marked side boxes containing $u$ and $v$, and $O(1)$ unmarked straight bridges of length in $[64,r]$. Summing over the interbox dimers of $\sigma$ across the $O(1)$ transverse collar seams of length $h$ (and boundedly many junction diagonals) gives at most $2^{Ch}$ choices, for each of which the numerator count factors across the $O(1)$ collar pieces.

In the denominator $Z(G)$, retain the identical core skeleton $\Sigma_{\rm core}$ (leaving the same punctures $H_{\rm punc}$ unmatched inside $Q_{\rm core}$ and fixing the same inner-collar endpoints). Restoring $u$ and $v$ adds two vertices to the collar, keeping the total residual collar vertex count even. Selecting $0$ or $1$ canonical axial midpoint dimer across each cyclic seam via cyclic parity bits as in Lemma~\ref{lem:collar-surface} makes every target collar piece even-order; outer $60^\circ$ acute tips of $Q$ are non-isolated in $G$ because $G$ is matchable, while inward-facing and midpoint-adjacent tips are non-isolated as in Lemmas~\ref{lem:collar-surface}--\ref{lem:collar-bridge}. Applying Lemma~\ref{lem:collar-surface} to each joint and short bridge, Lemma~\ref{lem:collar-fill} with trivial $6^{O(h)}$ counting to each marked box, and Lemma~\ref{lem:collar-bridge} to each bridge of length $\ge\max(h,64)$ (closed cylinder circumference $P\le r+17\le 2r$) bounds the completions of $\Sigma_{\rm core}$ in $G\setminus\{u,v\}$ by $\exp(Ch)$ times its completions in $G$. Summing over disjoint skeletons $\Sigma_{\rm core}$ yields the unsigned bound $Z(G\setminus\{u,v\})\le \exp(Ch)\,Z(G)\le r^{C'}Z(G)$.

In both the two-hole case ($\delta_{ab_j}$ inside $Q_{\rm core}$) and the single-hole case ($\delta_a$ running from $a\in Q_{\rm core}$ across the collar to the outer face of $Q$), the unsigned counts $Z(\cdot)$ are independent of edge signs, while the defect line restores the Kasteleyn face condition on every bounded face of $G$ (equivalently, every simple cycle $C$ of $G$ obeys $\#\{\text{clockwise edges of }C\}\equiv 1+\#\{\text{retained vertices of }G\text{ strictly inside }C\}\pmod 2$)~\cite{FMS02}, giving $|\Pf D_Q|=Z(G)\ge 1$. Since $|\Pf((D_Q)_{\widehat u\widehat v})|\le Z(G\setminus\{u,v\})$ by the triangle inequality over matchings, Pfaffian Cramer's rule gives $|D_Q^{-1}(u,v)|\le r^{C'}$ for all $u,v\in S_1$.

\item \emph{Identical-ray interior extension and probe error.} Define the infinite-plane punctured operator $D\in\{D_a,D_{ab_j}\}$ on $\T\setminus H_{\rm punc}$ using the \emph{same} dual defect line ($\delta_{ab_j}$, or a ray extending $\delta_a\cap Q$ across $\partial Q$ to infinity; any two infinite extensions of $\delta_a$ agree up to a diagonal $\pm 1$ vertex gauge). Let $T:\ell^2(\T\setminus H_{\rm punc})\to\ell^2(G)$ be coordinate restriction and $\pi:=T^*T$. Because $G$ and $\T\setminus H_{\rm punc}$ share the interior punctures $H_{\rm punc}$ and carry identical edge signs on all edges inside $G$, we have $D_Q=TDT^*$. Setting $H:=TD^{-1}T^*$ and $M_Q:=D_Q^{-1}$, the operator $B:=I_G-HD_Q=TD^{-1}(1-\pi)DT^*$ satisfies $\|B\|\le 6\|D^{-1}\|\le 6g_*^{-1/2}$ (Lemma~\ref{lem:punctured-inv}), and $(1-\pi)DT^*$ is supported solely on outer-boundary crossing edges with inner endpoint in $S_1$, so $B=B\1_{S_1}$. Skew-symmetry gives $M_Q=H+BM_Q=H+M_QB^*$ and hence $M_Q=H+BH+B\1_{S_1}(M_Q)_{S_1,S_1}\1_{S_1}B^*$. Since $|S_1|=O_\kappa(r)$, the Schur test gives $\|(M_Q)_{S_1,S_1}\|\le |S_1|\max_{u,v\in S_1}|M_Q(u,v)|\le C_\kappa r^{C'+1}$, proving $\|M_Q\|\le C_\kappa(1+r)^p$. Finally, for any fixed-size probe $I\subset G$ at distance $\ge\kappa r$ from $\partial Q$, substituting $\|M_Q\|\le C_\kappa(1+r)^p$ and the exponential decay $|D^{-1}(v,w)|\le Ce^{-c|v-w|}$ (Lemma~\ref{lem:punctured-inv}) into $(M_Q-H)_{I,I}=(M_QTD(1-\pi)D^{-1}T^*)_{I,I}$ yields $\|(M_Q-H)_{I,I}\|\le C_\kappa(1+r)^{p'}e^{-c\kappa r}$.
\end{enumerate}
\end{proof}

\begin{proof}[Proof of Lemma~\ref{lem:monomer-prep}]
(a) \emph{Existence, independence, and purity of $\omega_x$.} Fix a local observable $A$ and let $Q_r$ be a large box containing $\operatorname{supp}(A)$ and $x$ at distance $\ge r/4$ from $\partial Q_r$ and excluding the second hole $y$. Conditioning any larger finite-volume uniform two-hole state on the crossing word $w$ of $\partial Q_r$ yields the uniform single-hole vector on $Q_r\setminus(\{x\}\cup S(w))$. Proposition~\ref{prop:kast}(b) applies to the punctured graph because the defect line restores odd clockwise parity around the hole face~\cite{FMS02}. By Lemma~\ref{lem:punctured-inv} and Lemma~\ref{lem:punctured-collar}, for $r$ large enough the inverse kernel $D_{Q_r}^{-1}$ on the fixed probe endpoints $I$ and its linear interpolation to $D_x^{-1}$ have norm at most $g_*^{-1/2}+1$, so Pfaffian cofactors are bounded by $(g_*^{-1/2}+1)^{|I|}$ and finite inclusion--exclusion gives convergence of all local edge-inclusion probabilities (and hence, via Step~1 of Lemma~\ref{lem:thick-buffer}, of all local observables, including off-diagonal ones) uniformly in $w$, to a unique real state $\omega_x$.

To see that $\omega_x$ is pure, consider the face $\mathcal F_x$ of states on $\mathcal A$ that annihilate $N_x$, $D_v$ ($v\neq x$), and the positive RK projector $\frac12(|a_\gamma\rangle-|b_\gamma\rangle)(\langle a_\gamma|-\langle b_\gamma|)$ for every finite alternating even cycle $\gamma$ in $\T\setminus\{x\}$ (including cycles winding around $x$). On any finite box $Q_r$ with fixed crossing word $w$, the symmetric difference of any two matchings of $Q_r\setminus(\{x\}\cup S(w))$ decomposes into disjoint such alternating cycles, so the common zero space in fiber $w$ is one-dimensional (spanned by the uniform single-hole vector). Consequently, every state in $\mathcal F_x$ agrees with $\omega_x$ by the uniform convergence above; hence $\mathcal F_x=\{\omega_x\}$ is a singleton face, proving that $\omega_x$ is pure. On the cyclic vector $\Omega_x$ of $\pi_{\omega_x}$,~\eqref{eq:closed-vison} gives $\pi_{\omega_x}(L_R)\Omega_x=-\Omega_x$ whenever $x\in R$. Because $L_R$ eventually commutes with every local operator as $R\uparrow\T$, $L_R\to -I$ strongly in $\pi_{\omega_x}$, whereas $L_R\to +I$ strongly in $\pi_\omega$ and $\pi_\omega\circ\rho_m$ (since $\rho_m$ fixes every $Z$-string). Thus $\pi_{\omega_x}$ is inequivalent to both $\pi_\omega$ and $\pi_\omega\circ\rho_m$.

(b) \emph{Conditional ratio and switching unitaries.} Set $h:=r_0+8$ and let $Q,w$ be as in the statement. For $b_0=(0,1)$, conditioning on a centered square of radius $\asymp\kappa r$ and applying Lemma~\ref{lem:thick-buffer} gives $Z_{w,ab_0}/Z_w=\mu_{Q\setminus S(w)}(ab_0)=p_0+O_\kappa(e^{-c_\kappa r})$, with $p_0=1/6$ by symmetry. For $b_i=(i,1)$ and $c_i=(i+1,0)$, forcing the edge $b_{i+1}c_i$ in the $\{a,b_i\}$ fiber leaves the same residual graph as forcing $b_ic_i$ in the $\{a,b_{i+1}\}$ fiber, so
\[
 \frac{Z_{w,ab_{i+1}}}{Z_{w,ab_i}}=\frac{\mu_{w,ab_i}(b_{i+1}c_i)}{\mu_{w,ab_{i+1}}(b_ic_i)}.
\]
Every ratio is well defined for $r\ge r_*(\kappa)$: whenever $w$ is feasible in either graph, the two-row slit construction on $Q$ fills all intermediate pairs as well as the unpunctured graph. Take a coordinate square centered at $b_i$ of radius $8h$ if $i\le 4h$ (containing $a$ at depth $\ge 3h$) and of radius $2h$ otherwise (excluding $a$); both lie strictly inside $Q$ because the buffer is at least $64h$. Conditioning on the exterior of this square in either punctured fiber and applying the slit construction with the prescribed common-neighbour dimer shows that both step probabilities are at least $6^{-(16h+1)^2}$ uniformly in $i,j,r,w$; the same argument without a second hole applies to a single-hole step. Lemma~\ref{lem:punctured-collar} ($k'=1$) therefore gives relative and absolute error $O_\kappa(r^{p'}e^{-c\kappa r})$ against the infinite-plane ratio $p_{i+1}/p_i$. Multiplying $O(r)$ step factors and absorbing powers of $r$ yields~\eqref{eq:monomer-ratio}, and bounded remaining sizes are absorbed into the error constant. For a single-hole step, the limiting plane ratio equals $1$ by the lattice symmetry exchanging the two sites.

Define the real self-adjoint unitary $V_{ab_j}$ on $E(Q)$ swapping $|v_{w,0}\rangle\leftrightarrow|v_{w,ab_j}\rangle$ on every admissible fiber $w$ and acting as the identity on the orthogonal complement. By~\eqref{eq:monomer-ratio}, for any larger domain (carrying arbitrary pinned holes outside $Q$), conditioning on the exterior configuration gives amplitude ratio $\sqrt{(Z_{w,ab_j}/Z_w)/(Z_{\rm tot,ab_j}/Z_{\rm tot})}=1+O_\kappa(e^{-c_\kappa r})$, so summing squared norms over orthogonal exterior labels shows that $V_{ab_j}$ switches the global normalized zero-hole and two-hole states within vector norm $O_\kappa(e^{-c_\kappa r})$, just as in~\eqref{eq:appE-BC-err}. The single-hole step unitary satisfies the same bound.

Finally, for any fixed pair $\{a,b\}$, choose an even-sided square $Q$ containing both holes well in its interior. Every punctured crossing word $w$ admits an unpunctured filling by Lemma~\ref{lem:collar-fill} (even order and unchanged acute tips), so $F:=\sum_{w:Z_{w,ab}>0}\sqrt{Z_{w,ab}/Z_w}\,|v_{w,ab}\rangle\langle v_{w,0}|$ sends every larger uniform vacuum vector exactly to a multiple of the two-hole vector. To verify $\omega(F^*F)>0$ even when $a,b$ do not lie on adjacent rows, choose a lattice axis along which $a$ and $b$ occupy distinct parallel rows, and match each row separately (pairing the two half-rows on each punctured row outward toward $\partial Q$ so any leftover site lies on $\partial Q$, while even side length pairs every unpunctured row horizontally without touching any acute corner tip). Replacing the interior by an unpunctured filling with the same crossing word $w$ and applying the width-$16$ collar construction of Lemma~\ref{lem:collar-surface} yields a uniformly positive vacuum probability for $w$. Passing to the infinite-volume limit on $F^*AF$ identifies the two-hole state with the normalized vector state of $\pi_\omega(F)\Omega_{\rm vac}$.
\end{proof}

\begin{proof}[Proof of Theorem~\ref{thm:monomer-subcat}]
\emph{Cone conventions.} In the isoradial embedding an open cone consists of the rays from an apex with directions in an open angular interval; assign edge spins by their midpoints. We work inside narrower cones of opening less than $\pi$. This suffices for any larger cone since equivalence on the exterior of a smaller cone restricts to equivalence on the smaller exterior. Positive angular margin means that the closed interval of inner directions lies in the open interval of outer directions. At distance $R$ this gives clearance at least $cR-O(1)$, allowing for different fixed apices and the boundary-crossing edges of a gate. For the auxiliary algebra in (c) take a forbidden cone $\Lambda_{\rm forb}$ of opening less than $\pi$; allowed directions lie outside its closed angular interval, ordered along the complementary arc.

(a) \emph{Staircase cone circuit and sector equivalence.} Choose a direction strictly inside $\Lambda$ and strictly between two adjacent lattice directions. Write $R_k,d_k$ for the axial and signed transverse coordinates of $x_k$ relative to this ray. Start with $R_0$ large and $|d_0|\le 1$. Set $\ell_k=\lfloor\varepsilon R_k\rfloor$ and
\[
 x_{k+1}=x_k+\ell_k a_k+b_k,
\]
where $a_k$ is the bracketing direction pointing against the sign of $d_k$ (either at zero) and $b_k$ is its $60^\circ$ rotation. This is a rotated adjacent-row pair of Lemma~\ref{lem:monomer-prep}(b). For large enough $R_0$ the one-row offset cannot reverse the transverse direction of the step. Hence
\[
 \ell_k/2-1\le R_{k+1}-R_k\le\ell_k+1,\qquad
 |d_{k+1}|\le\max\{|d_k|,\ell_k+1\}.
\]
Thus $R_k$ grows geometrically and $|d_k|=O(\varepsilon R_k)$.

In the $(a_k,b_k)$ coordinates based at $x_k$, take the lattice points of
$[-0.04\ell_k,1.04\ell_k]\times[-0.09\ell_k,0.09\ell_k]$ as $B_k$. The segment has a buffer of at least $0.04\ell_k\sin(\pi/3)-O(1)$. The axial projection of the full gate support extends beyond $[R_k,R_{k+1}]$ by at most $0.13\ell_k+O(1)$ at either end. For small fixed $\varepsilon$ and large $R_0$, consecutive lengths have ratio at most $1+2\varepsilon$. The intervening step of axial length at least $\ell_{k+1}/2-1$ therefore separates $B_k$ from $B_{k+2}$ including their crossing edges, and no box contains a third endpoint. Choose $\varepsilon$ small enough for all boxes to lie in $\Lambda$, then $R_0$ large enough for the gate threshold $r_*(\kappa)$ and $\sum_k Ce^{-c\ell_k}<\delta<1/100$. In all later uses of the gates we likewise fix the buffer proportion before increasing the scale.

Write $V_k=V_{x_k,x_{k+1}}$ and set
\[
 W_n=\Bigl(\prod_{k=0}^{n-1}V_{2k+1}\Bigr)\Bigl(\prod_{k=0}^n V_{2k}\Bigr),
 \qquad \rho_\Lambda(A)=\lim_{n\to\infty}W_n^* A W_n .
\]
Each layer consists of disjoint finite gates and is locally finite. Only finitely many odd gates meet a fixed local observable, and only finitely many even gates meet the resulting support. Both this conjugation and the reverse conjugation therefore stabilize on local observables and define inverse real automorphisms acting trivially on $\mathcal A(\Lambda^c)$.
On vectors the even gates first prepare pairs $(x_{2k},x_{2k+1})$ and the odd gates then annihilate the intermediate pairs $(x_{2k+1},x_{2k+2})$. For fixed $n$ take an even-sided box containing all these gates and let $\psi_0$ be its normalized uniform vacuum vector. Telescoping against the ideal normalized states, Lemma~\ref{lem:monomer-prep}(b) bounds the distance from $W_n\psi_0$ to the two-hole vector at $\{x_0,x_{2n+1}\}$ by $\delta$, uniformly in the outer volume. Taking that volume to infinity first and then $n\to\infty$ gives
\begin{equation}\label{eq:appE-state-norm}
 \|\omega\circ\rho_\Lambda-\omega_{x_0}\|\le 2\delta<2
\end{equation}
in the full norm on $\mathcal A^*$ (bounding every local observable uniformly and taking the supremum over the unit ball). Because both states are pure, $\|\omega\circ\rho_\Lambda-\omega_{x_0}\|<2$ implies unitary equivalence $\pi_\omega\circ\rho_\Lambda\simeq\pi_{\omega_{x_0}}$. For any two vertices $x,z\in\T$, connecting $x$ to $z$ by a finite lattice path and applying single-hole swap unitaries from Lemma~\ref{lem:monomer-prep}(b) in sufficiently large fixed boxes gives a local unitary $U$ with $\|\omega_x\circ\operatorname{Ad}(U)-\omega_z\|<1/10<2$, so $\pi_{\omega_x}\simeq\pi_{\omega_z}$. Thus all cones and basepoints yield a single irreducible representation class $e$ satisfying $\pi_e|_{\mathcal A(\Lambda^c)}\simeq\pi_\omega|_{\mathcal A(\Lambda^c)}$ for every open cone $\Lambda$.

(b) \emph{Fusion $e^2=1$ and localized intertwiners.} Choose disjoint circuit cones with positively separated directions and with positive angular margin inside $C$. Truncations at comparable radii $\asymp R$ leave two fixed near holes $a,b$ and two far holes separated by at least $c_2R$. In the far annulus of $C$, move the latter by $O(R)$ single-hole steps to an adjacent-row pair of length $c_1R$ and annihilate it. The angular margins allow all step boxes of radius $c_0R$ and the annihilation box to fit in $C$ (take $c_0\ll c_1\ll c_2$ sufficiently small). Lemma~\ref{lem:monomer-prep}(b) gives total far-end error $O(Re^{-cR})$. Taking the outer volume and then $R$ to infinity puts $\omega\circ\rho_1\circ\rho_2$ within state norm $4\delta<2$ of the normal two-hole state at $\{a,b\}$, which exists for any fixed pair by the same lemma. Purity gives $[\pi_\omega\circ\rho_1\circ\rho_2]=[\pi_\omega]$. Since the disjoint circuits commute and $\pi_\omega\circ\rho_1\simeq\pi_\omega\circ\rho_2$, right composition with $\rho_1$ gives $[\pi_\omega\circ\rho_1^2]=[\pi_\omega]$.

Now let $C_1,C_2$ be two $e$-circuit cones contained inside a slightly wider enveloping cone $C$ with positive angular margin, and let $W_{1,n},W_{2,n}$ be their real unitary truncations ending at scale $R_n\to\infty$. Inside the far annulus of $C$, let $J_n$ be the real unitary moving the single far hole of $W_{1,n}$ to that of $W_{2,n}$ using step boxes of radius $cR_n$ (total error $O(R_ne^{-c'R_n})$). Set
\begin{equation}\label{eq:appE-intertwiner}
 T_n:=\pi_\omega(W_{2,n}^* J_n W_{1,n})\in\pi_\omega(\mathcal A(C))''.
\end{equation}
For each local $A$, the identities $W_{i,n}^*AW_{i,n}=\rho_i(A)$ and $[J_n,A]=0$ hold for all sufficiently large $n$. Thus $T_n\pi_\omega(\rho_1(A))=\pi_\omega(\rho_2(A))T_n$ eventually. Every weak-operator limit point $T$ is an intertwiner and remains in $\pi_\omega(\mathcal A(C))''$.

Weak convergence alone does not exclude $T=0$. The two near holes may occupy different sites, so the vacuum matrix element of $T_n$ need not witness a nonzero limit. Fix a local real unitary $D$ moving the first near hole to the second by finitely many single-hole steps of total error $<1/20$ (take $D=I$ for coincident sites). Its boxes are fixed before $n$ grows. For large $n$, $W_{1,n}\rho_1(D)=D W_{1,n}$, so
\[
 \langle\Omega_{\rm vac},T_n\pi_\omega(\rho_1(D))\Omega_{\rm vac}\rangle
 =\omega(W_{2,n}^*J_n D W_{1,n}).
\]
In a finite box containing all gates, $J_n D W_{1,n}\psi_0$ and $W_{2,n}\psi_0$ approximate the \emph{same} normalized two-hole vector with errors at most $\delta+1/20+O(R_ne^{-c'R_n})$ and $\delta$, respectively. Taking the outer volume to infinity at fixed $n$ bounds the real part of the display below by $1-2\delta-1/20-o(1)>1/2$. Both test vectors are independent of $n$, so $T\ne0$. Irreducibility makes $T^*T$ and $TT^*$ scalar, so $T/\|T\|$ is a unitary intertwiner in $\pi_\omega(\mathcal A(C))''$.

For the disjoint fusion representatives take $J_n$ to be the far-pair annihilation unitary constructed in $C$. A weak limit of $\pi_\omega(J_nW_{1,n}W_{2,n})$ intertwines the product with the vacuum since $J_n$ eventually commutes with each local $A$. Its matrix element between $\Omega_{\rm vac}$ and the normalized two-hole vector $\pi_\omega(F)\Omega_{\rm vac}/\|\pi_\omega(F)\Omega_{\rm vac}\|$ has strictly positive real part by the same error bound, with $F$ the local pair operator from Lemma~\ref{lem:monomer-prep}(b). Normalization thus gives a unitary fusion intertwiner in $\pi_\omega(\mathcal A(C))''$. The $m$ transporters lie in the same algebra by Proposition~\ref{prop:vison}.

(c) \emph{DHR braiding.} For a forbidden cone $\Lambda_{\rm forb}$, set $O_z:=(\Lambda_{\rm forb}+z)^c$, $\mathcal R_z:=\pi_\omega(\mathcal A(O_z))''$, and $\mathcal A^{\Lambda_{\rm forb}}:=\overline{\bigcup_z\mathcal R_z}^{\|\cdot\|}$. Consider first $\rho\in\{e,m\}$ whose gates or ray edges lie in a cone $C$ at positive angular clearance from $\Lambda_{\rm forb}$. Transporting $\rho$ into $\Lambda_{\rm forb}+z$ produces a unitary $U_z$ satisfying $\pi_\omega\circ\rho(A)=U_z\pi_\omega(A)U_z^*$ for all $A\in\mathcal A(O_z)$, and the resulting normal maps $\operatorname{Ad}(U_z)$ on $\mathcal R_z$ are consistent across inclusions by weak density. Shifting the apex along the axis of $\Lambda_{\rm forb}$ until $\Lambda_{\rm forb}+z'\subset\Lambda_{\rm forb}+z$ is disjoint from $C$ gives $O_z\cup C\subset O_{z'}$; since conjugating any local $A\in\mathcal A(O_z)$ involves only gates in $C$, we have $\pi_\omega(\rho(A))\in\mathcal R_{z'}$. By Kaplansky's density theorem and normality, $\bar\rho(\mathcal R_z)\subset\mathcal R_{z'}$, defining an endomorphism $\bar\rho$ of $\mathcal A^{\Lambda_{\rm forb}}$. Composition yields the locally normal extension for $em$, and individual transporters $T_e,T_m$ assemble into the product transporter $T_e\bar\rho_e(T_m)=\bar\rho'_e(T_m)T_e$ (with $\rho'_e$ the target representative); for any target cone we choose sufficiently narrow subcones and a forbidden direction clear of them and their connecting transporters.

Here are the locality and coherence steps in the construction of~\cite[Section~4]{Naa11}. For an intertwiner $T:\rho\to\rho'$ in $\mathcal A^{\Lambda_{\rm forb}}$, the relation $T\bar\rho(X)=\bar\rho'(X)T$ extends from local $X$ to each $\mathcal R_z$ by normality and bounded strong approximation, then to $\mathcal A^{\Lambda_{\rm forb}}$ by norm continuity. For a finite product we can enlarge $O_z$ at each step and take a common final translate. Thus for $S:\sigma\to\sigma'$,
\[
 T\otimes S=T\bar\rho(S)=\bar\rho'(S)T
\]
intertwines the compositions, and the same identity gives the interchange law for composing arrows.

Move $\rho,\sigma$ by unitaries $U,V$ to disjoint cones in a fixed angular order away from $\Lambda_{\rm forb}$. The transported endomorphisms commute on local observables by disjoint support and hence on $\mathcal A^{\Lambda_{\rm forb}}$ by local normality. Define
\[
 \varepsilon^+_{\rho,\sigma}=(V\otimes U)^*(U\otimes V).
\]
To vary one target on the same side of the other, take a finite chain of narrow cones with successive enveloping cones disjoint from the stationary cone and clear of $\Lambda_{\rm forb}$. By part~(b) and Proposition~\ref{prop:vison}, the step transporters belong to the corresponding cone von Neumann algebras. Each is fixed by the stationary endomorphism by normality. Thus its two tensor placements agree and cancel in the display. Moving the targets one at a time connects any two ordered choices (use narrower intermediate cones); a phase of a transporter cancels as well. In particular, with $U=I$ the formula is $V^*\bar\rho(V)$.

Using the same targets for equivalent simple representatives, with transporters $UT^*,VS^*$ for unitary arrows $T,S$, gives
$\varepsilon^+_{\rho',\sigma'}(T\otimes S)=(S\otimes T)\varepsilon^+_{\rho,\sigma}$.
For a composite charge take the tensor product of its two transporters inside the target cone. Expanding the display for three ordered, disjoint targets and cancelling the intermediate unitary factors gives
\begin{align*}
 \varepsilon^+_{\rho,\sigma\tau}
  &=(I_\sigma\otimes\varepsilon^+_{\rho,\tau})(\varepsilon^+_{\rho,\sigma}\otimes I_\tau),\\
 \varepsilon^+_{\rho\sigma,\tau}
  &=(\varepsilon^+_{\rho,\tau}\otimes I_\sigma)(I_\rho\otimes\varepsilon^+_{\sigma,\tau}).
\end{align*}
Here $I_\rho$ denotes the identity arrow of $\rho$. Schur's lemma and linearity extend these identities to arrows between simples and their finite direct sums.

To compute the double braiding of $e$ and $m$, place two $m$-rays on opposite sides of a narrow $e$-cone $\Lambda_e$, all avoiding $\Lambda_{\rm forb}$. Let $T=\operatorname{s-lim}M_n^+$ be the $m$-transporter of Proposition~\ref{prop:vison} whose far connecting arcs pass through $\Lambda_e$ inside an allowed enveloping cone avoiding $\Lambda_{\rm forb}$, so $\bar\rho_e(T)=\operatorname{s-lim}\pi_\omega(\rho_e(M_n^+))$ by normality. Let $M_n^-$ close the same truncated rays around the \emph{opposite} side of the far circle, avoiding $\Lambda_e$; then $M_n^-$ converges strongly to the same operator $T$ in $\pi_\omega$, satisfies $\rho_e(M_n^-)=M_n^-$, and obeys $M_n^+M_n^-=L_{R_n}$ (the vacuum-normalized vison loop enclosing the near region). Since $\pi_\omega\circ\rho_e\simeq\pi_{\omega_{x_0}}$ and $L_{R_n}\to -I$ strongly in $\pi_{\omega_{x_0}}$ (Lemma~\ref{lem:monomer-prep}(a)), we obtain
\[
 \bar\rho_e(T)\,T=\operatorname{s-lim}_{n\to\infty}\pi_\omega\bigl(\rho_e(M_n^+M_n^-)\bigr)=-I,
\]
whence $\bar\rho_e(T)=-T$ (as $T=T^*=T^{-1}$) and $T^*\bar\rho_e(T)=-I$. Taking the trivial transporter on the already-ordered side, the double braiding $\varepsilon^+_{m,e}\varepsilon^+_{e,m}$ equals $-I$.

Finally, edgewise complex conjugation $\kappa$ preserves supports and satisfies $\omega(\kappa A)=\overline{\omega(A)}$, inducing an antiunitary $K$ via $K\pi_\omega(A)\Omega_{\rm vac}=\pi_\omega(\kappa A)\Omega_{\rm vac}$. Because all circuit gates are real, conjugation by $K$ commutes with each extended $e$-endomorphism on $\mathcal A^{\Lambda_{\rm forb}}$ by local normality. Given two disjoint ordered $e$-cones and a unitary transporter $V$ between them, $K$ preserves the cone ordering and $V':=KVK^{-1}$ intertwines the same irreducible representations, so $V'=cV$ for a scalar $|c|=1$ that cancels in $(V')^*\bar\rho_e(V')=V^*\bar\rho_e(V)$. Since $d_e=1$, the self-exchange statistic $q(e)I$ satisfies $q(e)=\overline{q(e)}\in\{\pm 1\}$ (cf.~\cite[eqs.~(69)--(73)]{BBCW19}), and balancing gives $q(em)=-q(e)$. The resulting hyperbolic metric group yields $\operatorname{Rep}D(\Z_2)$ by~\cite[Section~2.11]{DGNO10}.
\end{proof}

\begin{proof}[Proof of Proposition~\ref{prop:flow-transfer}]
\emph{Local limit of the flow.} Write $\alpha_L(A)=U_L^*AU_L$, with $U_L\Pi_0 U_L^*=P_L(1)$. We spell out the periodic-volume step in the locality argument of~\cite[Theorem~5.2]{BMNS12}. For fixed local $A$, first truncate the flow generator to terms contained in a ball of radius $R$ about its support. The Duhamel formula and the uniform spectral-flow Lieb--Robinson bound give an error tending to zero with $R$, uniformly for $L>4R$ and $0\le s\le1$: terms reaching the probe from outside the ball have either diameter or distance from the probe at least $R/2$. The first tail is bounded by the interaction decay and the second by summing the commutator estimate over distance shells.

For fixed $R$ the retained generator terms converge. Indeed, use the same local anchors and conditional-expectation differences in all volumes. Truncate the filter integral at physical time $T$; its discarded tail tends to zero uniformly by integrability. For $|t|\le T$ the physical dynamics on each fixed support is approximated uniformly by the dynamics in a larger fixed ball by the ordinary Lieb--Robinson bound. In that ball the interactions and their derivatives converge by hypothesis. Taking the ball and then $T$ large proves convergence of each retained term. Continuous dependence of the finite-ball evolution, followed by $R\to\infty$, gives norm convergence on local observables. The reversed path has the same estimates, so the limits of the two flows are inverse automorphisms.

\emph{Limit of the states.} For any unit vector $\psi'_L$ in the four-state band, $\phi_L=U_L^*\psi'_L$ lies in $\operatorname{ran}\Pi_0$. Approximate $\alpha(A)$ in norm by local $B_m$. At fixed $m$, Theorem~\ref{thm:main}(c) gives $\langle\phi_L,B_m\phi_L\rangle\to\omega(B_m)$ uniformly in $\phi_L$. Taking $L$ and then $m$ to infinity gives
\[
 \langle\psi'_L,A\psi'_L\rangle
 =\langle\phi_L,\alpha_L(A)\phi_L\rangle\longrightarrow\omega(\alpha(A)).
\]
The limit $\omega'$ is pure since $\omega$ is pure. To verify the ground-state inequality we may now choose $\psi'_L$ to be an exact lowest eigenvector of $H'_L=\widetilde H_{0,\boldsymbol r}+V_{\Phi_L}$. Then $\langle\psi'_L,A^*[H'_L,A]\psi'_L\rangle\ge0$. The commutators converge on local $A$ by local consistency and the uniform interaction tails, giving $-i\omega'(A^*\delta'(A))\ge0$ on the local core~\cite[Proposition~5.3.25]{BR97}.

Part (a) is immediate from conjugating every automorphism, representation, and intertwiner by the $*$-automorphism $\alpha$, with $\omega'=\omega\circ\alpha$. For part (b), taking the source cone of $\rho$ strictly inside a slightly wider cone and summing the superpolynomial Lieb--Robinson tail of $\alpha$ over exterior sites shows that $\alpha^{-1}\circ\rho\circ\alpha$ is transportable and almost-cone-localized (remainder at shifted apex distance $n$ decaying faster than any inverse power).

\emph{Cone factorization and unitary equivalence.} Applying the cone factorization~\cite[Theorem~3.1]{NO22} directly transports a unitary intertwiner (upgrading the quasi-equivalence of~\cite[Theorem~4.7]{NO22}). For the generator and its support-size weighted interaction take $F(r)=(1+r)^{-4}e^{-a\sqrt r}$ with $a>0$ sufficiently small. Indeed, the stretched-exponential shell bounds absorb both the volume factor and the number of possible anchors. In dimension two its tail satisfies $G_F(n)\le C e^{-b\sqrt n}$ for some $b>0$. With exponent $1/2$ in~\cite[eqs.~(2.33)--(2.34)]{NO22}, both $F(r/3)$ and the tail of $\sum_n(1+n)^5G_F(n)^{1/2}$ from $\lfloor r/3\rfloor$ are bounded by another such $F$-function with a smaller exponent constant and a larger prefactor.

Choose nested cones $\Gamma'_1\subset\Gamma_1=\Lambda\subset\Gamma_2\subset\Gamma'_2$ with positive angular margins. A support $X$ of diameter $k$ crossing a boundary of the three regions in~\cite[eq.~(3.4)]{NO22} and within $m$ of the complement of $\Gamma'_2\setminus\Gamma'_1$ has its anchor within $C(1+k+m)$ of the apex. This follows from linear separation of the rays. There are $O((1+k+m)^2)$ such anchors; the site pairs and volume weight cost at most $|X|^3=O((1+k)^6)$. The double sum in~\cite[eq.~(3.3)]{NO22} therefore converges by the shell bound in $k$ and the tail in $m$.

Apply the factorization to the reversed flow and invert it. Up to a unitary conjugation, $\alpha$ thus acts first by the separate evolutions of the three regions and then by an automorphism supported in $\Gamma'_2\setminus\Gamma'_1$. The first step preserves $\mathcal A(\Lambda^c)$ and the second leaves $\Gamma'_1$ untouched. Hence $\alpha=\operatorname{Ad}(u)\circ\beta$ with $\beta(\mathcal A(\Lambda^c))\subset\mathcal A((\Gamma'_1)^c)$. If $W$ intertwines $\sigma$ with $\pi_\omega$ on this larger exterior, set $W'=\pi_\omega(u)W\sigma(u)^*$. For $A\in\mathcal A(\Lambda^c)$,
\[
 W'\sigma(\alpha(A))=\pi_\omega(u)W\sigma(\beta(A))\sigma(u)^*
 =\pi_\omega(\alpha(A))W'.
\]
Thus $W'$ is the required exterior unitary. Interchanging the flow and its inverse gives the converse.
\end{proof}

\subsection{Proofs for the square-annulus gap, finite-core reduction, and completeness}\label{app:stab-complete}

\emph{Square-annulus geometry.} Set $Q_s:=[-s,s]^2$ and $D_{r,t}:=Q_t\setminus Q_r$. Fix admissible inner and outer crossing words $(w,u)$ and a radial cut running north between columns $0$ and $1$. Write $Z_{w,u,p}$ for the number of defect-free fillings of cut parity $p$, and $v_{w,u,p}$ for their normalized uniform vector when the count is nonzero. Connectivity within each class controls the dimension of the zero space. It gives no lower bound on the weight of either class.

\begin{lemma}[Annulus fibers and radial parity balance]\label{lem:annulus-fibers}
Let $r\ge4$ and $t-r\ge6$.
\begin{enumerate}[label=(\alph*)]
\item Each nonempty class $p$ is connected by KR moves inside $D_{r,t}$. The fiber kernel of $h_{r,t}$ is the span of the corresponding $v_{w,u,p}$.
\item For $t\ge C(r+1)$, both classes are nonempty. Uniformly in $w,u,p$, there is a single two-layer loop unitary $E_s$ at scale $s\asymp t$ such that
\[
 \frac{Z_{w,u,1-p}}{Z_{w,u,p}}=1+O(e^{-cs}),\qquad
 \|E_s v_{w,u,p}-v_{w,u,1-p}\|\le Ce^{-cs}.
\]
In particular each class has conditional probability at least $1/3$ after increasing the scale threshold.
\end{enumerate}
\end{lemma}

\begin{proof}
(a) Freeze the exterior of the eight columns in the north arm straddling the cut, four on either side. Each half has retained order congruent to $p$ modulo two, and the original matching witnesses non-isolation at the far tip. Lemma~\ref{lem:routing} on the two halves gives a filling with the canonical crossing of Proposition~\ref{prop:cylconn}: none for $p=0$, one fixed middle dimer for $p=1$ (the sloping one at height six). Theorem~\ref{thm:localirred} connects the original and new fillings in the eight-column rectangle. Now slice open the annulus at the cut and remove the canonical dimer endpoints if present. The hole face joins the unbounded face, all deleted sites are on that face, and every bounded face is a unit triangle. Theorem~\ref{thm:localirred} connects any two fillings with this canonical crossing. The kernel assertion follows from Proposition~\ref{prop:rkmarkov}.

(b) Take $s=t$ and center a lattice parallelogram with successive sides $a=(s,1)$, $b=(-1,s+1)$, $-a$, $-b$ at the origin up to lattice rounding. Since $b$ is the $60^\circ$ rotation of $a$, all four sides are copies of the same adjacent-row pair. In coordinates divided by $s$ the loop approaches the boundary of $[-1/2,1/2]^2$. Thus for large $t/(r+1)$ we can surround each side by a box with a fixed small proportional buffer inside the annulus. Opposite boxes are disjoint, each box contains just its two corners, and only the north box meets the cut. Use the switches of Lemma~\ref{lem:monomer-prep}(b) to create pairs on the north and south sides and then annihilate pairs on the east and west sides. This defines $E_s$ independently of $(w,u,p)$.

To check the parity during the switches, fix the full exterior of the current box, including its crossing dimers. For the north box let $D$ be its vertices to the left of the cut, $H$ the current holes, and $m_D$ the number of fixed dimers from $D$ out of the box. Counting degrees on $D$ shows that the number of internal dimers crossing the cut is
\[
 |D|-|D\cap H|-m_D\pmod 2.
\]
Exactly one new hole lies in $D$, so this gate toggles the bit. The other gates do not touch the cut. In particular, fixing the appropriate bit before or after a switch places no further restriction on the local fillings once the exterior is fixed.

For a single switch let $n_\eta,n'_\eta$ count fillings before and after it at exterior label $\eta$, including any other holes outside the box. By Lemma~\ref{lem:monomer-prep}(b) these counts have the same support, and on it
\[
 n'_\eta/n_\eta=b(1+O(e^{-cs})),\qquad
 b=p_s\ \text{for creation},\quad b=p_s^{-1}\ \text{for annihilation},
\]
where $p_s$ is the plane monomer ratio, not the cut bit. Summing against $n_\eta$ gives the same ratio for the totals. Hence a nonempty class stays nonempty through all four switches, ending in the opposite class. For either starting bit the four factors are $p_s,p_s,p_s^{-1},p_s^{-1}$, whose product is one, establishing both nonemptiness of the opposite class and the count ratio.

The local unitary swaps normalized fiber vectors. The exterior amplitudes before and after a switch are $\sqrt{n_\eta/\sum_\xi n_\xi}$ and $\sqrt{n'_\eta/\sum_\xi n'_\xi}$; their ratio is $1+O(e^{-cs})$ uniformly. Squaring the differences and summing over orthogonal exterior labels gives vector error $O(e^{-cs})$ per switch. The triangle inequality and unitarity give the claimed error for $E_s$.
\end{proof}

On the unconditioned infinite-plane states, $E_s\Omega_{\mathrm{vac}}\to\Omega_{\mathrm{vac}}$ and $E_s\Omega_x\to\Omega_x$, while inserting an $m$-ray crossing the loop flips the sign of the crossed box unitary on the two swapped uniform vectors, yielding $-1$ on the cyclic vector. Cyclicity and escape of $\operatorname{supp}(E_s)$ to infinity lift this to strong limits: $E_s\to +I$ in $1,e$ and $E_s\to -I$ in $m,em$, so measuring $L_R$ and $(1\pm\operatorname{Re}E_s)/2$ on disjoint sub-annuli simultaneously distinguishes all four sectors.

\begin{proof}[Proof of Lemma~\ref{lem:annulus-gap}]
On any block with a vertex defect, $U\sum_{v\in D_{r,t}}D_v\ge U$. By Proposition~\ref{prop:rkmarkov}, it suffices to bound the classical Markov spectral gap on each matchable defect-free fiber $(w,u,p)$ from below by $c(1+r)^{-p}$.

\emph{Step 1: Straight-Bridge Separation Lemma.} Let a cut divide a matchable planar domain $D$ across an overlap consisting of $k_{\rm br}\in\{1,2\}$ disjoint straight rectangular bridges $B_1,\dots,B_{k_{\rm br}}$, each of length and height in $[an,bn]$ ($0<a<b$ fixed) with arbitrary top/bottom outer-row deletion words, leaving exclusive regions $U_-$ and $U_+$ on the two sides of the overlap. Suppose that on the conditioned fiber (including any global radial-cut parity $p\in\{0,1\}$), the crossing parities $(p_{i,L},p_{i,R})\in\{0,1\}^2$ at both end faces of every bridge $B_i$ are deterministic constants. We show that for all atoms $\zeta$ of $\mathcal F_{U_-}$ and $\eta$ of $\mathcal F_{U_+}$ having positive marginal probability on the fiber,
\begin{equation}\label{eq:appE-bridge-likelihood}
 \frac{\mu(\zeta\cap\eta)}{\mu(\zeta)\mu(\eta)}=1+O_{a,b}\bigl(e^{-c_{a,b}n}\bigr),
\end{equation}
so in particular $\zeta\cap\eta$ has positive probability for all $n\ge n_0(a,b)$, and Lemmas~\ref{lem:twoblock}--\ref{lem:ratiomix} give two-block variance factorization with multiplier $1+O_{a,b}(e^{-c_{a,b}n})$.

\begin{enumerate}[label=(\alph*)]
\item \emph{Fixed-aspect-ratio collar bound.} For any fixed aspect-ratio bound $\Gamma\ge 1$, any coordinate parallelogram $Q$ with longest side $M$ and shorter side $\ge M/\Gamma$, and any outer-layer deletion word $S$ with $\PM(Q\setminus S)\neq\emptyset$, the logarithmic-collar proof of Theorem~\ref{thm:collar-polyinv} extends directly once $M\ge M_0(\Gamma)$ satisfies $4(2D\log M+64)<M/\Gamma$ (while bounded matchable sizes $M<M_0(\Gamma)$ obey $\|K_{Q\setminus S}^{-1}\|\le 6^{|V|-1}$ from $|\det K|=Z^2\ge 1$), giving $\|K_{Q\setminus S}^{-1}\|\le C_\Gamma M^p$ with the same exponent $p$.
\item \emph{Single bridge via a common capped rectangle.} Fix one bridge $B_0$ of length $L_{\rm brg}\in[an,bn]$ (columns $0,\dots,L_{\rm brg}-1$) and height $h_{\rm brg}\in[an,bn]$ with top/bottom deletion word $S_{\rm tb}$ and end-face crossing parities $(p_L,p_R)$ (vertical bridges reduce to horizontal via the lattice automorphism $(x,y)\mapsto(y,x)$, which swaps $e_1\leftrightarrow e_2$ and negates $e_3$). Attach two-column planar caps at columns $-2,-1$ on the left and columns $L_{\rm brg},L_{\rm brg}+1$ on the right: on the right cap, $B_{R,j}:=(L_{\rm brg}+1,j)$ is adjacent to $A_{R,j}:=(L_{\rm brg},j)$ and $A_{R,j+1}$ ($0\le j\le h_{\rm brg}-1$, ordered bottom-to-top, deleting $(L_{\rm brg}+1,h_{\rm brg}-1)$ iff $p_R=1$), whereas on the left cap $(-2,j)$ is adjacent to $(-1,j)$ and $(-1,j-1)$, so we index Lemma~\ref{lem:caps} top-to-bottom via $\tilde A_k:=(-1,h_{\rm brg}-1-k),\tilde B_k:=(-2,h_{\rm brg}-1-k)$ ($0\le k\le h_{\rm brg}-1$) and delete the bottom outer corner $\tilde B_{h_{\rm brg}-1}=(-2,0)$ iff $p_L=1$. The resulting $(L_{\rm brg}+4)\times h_{\rm brg}$ outer-decorated rectangle $R_{\rm cap}$ depends only on $(S_{\rm tb},p_L,p_R)$, not on the crossing matchings $X,Y$.

For any left crossing matching $X$ of parity $p_L$ covering $U_L(X)\subset\{\text{col }0\}\setminus S_{\rm tb}$, let $m_L(X)$ be the partial matching of $R_{\rm cap}$ consisting of the horizontal dimers $\{((-1,j),(0,j)):(0,j)\in U_L(X)\}$ together with the canonical path pairing of Lemma~\ref{lem:caps} along $(\tilde A_0,\tilde B_0,\dots,\tilde A_{h_{\rm brg}-1},\tilde B_{h_{\rm brg}-1})$ on the remaining retained vertices of columns $-2,-1$; define $m_R(Y)$ symmetrically along $(A_{R,0},B_{R,0},\dots,A_{R,h_{\rm brg}-1},B_{R,h_{\rm brg}-1})$ on columns $L_{\rm brg}-1,L_{\rm brg},L_{\rm brg}+1$. Then $V_A:=V(m_L(X))$ covers all retained vertices of columns $-2,-1$ plus $U_L(X)$, $V_B:=V(m_R(Y))$ covers all retained vertices of columns $L_{\rm brg},L_{\rm brg}+1$ plus $U_R(Y)$, and $V_A\cap V_B=\emptyset$ (for $L_{\rm brg}\ge 2$). Removing $V_A\cup V_B$ from $R_{\rm cap}$ leaves precisely $B_0\setminus(S_{\rm tb}\cup U_L(X)\cup U_R(Y))$, so the number $T(X,Y)$ of bridge completions of $(X,Y)$ satisfies
\[
 T(X,Y)=Z_{\rm cap}\,\mu_{R_{\rm cap}}\bigl(m_L(X)\cup m_R(Y)\subset\sigma\bigr),\qquad Z_{\rm cap}:=|\PM(R_{\rm cap})|.
\]
Whenever $X$ occurs in at least one global matching of the fiber (with some right crossing $Y_0$ of parity $p_R$), combining its bridge restriction with $m_L(X)\cup m_R(Y_0)$ exhibits a matching of $R_{\rm cap}$ containing $m_L(X)$; hence $Z_{\rm cap}\ge 1$ and $\mu_{R_{\rm cap}}(m_L(X)\subset\sigma)>0$ for every marginally feasible $X$, and likewise $\mu_{R_{\rm cap}}(m_R(Y)\subset\sigma)>0$ for every marginally feasible $Y$.

Moreover, the one-end complement $G_A:=R_{\rm cap}\setminus V_A$ is the $(L_{\rm brg}+2)\times h_{\rm brg}$ rectangle on columns $\{0,\dots,L_{\rm brg}+1\}$ with outer-layer deletions $S_{\rm tb}\cup U_L(X)$ (plus the optional outer right-cap corner). Because $m_L(X)$ is a fixed partial matching with $\mu_{R_{\rm cap}}(m_L(X)\subset\sigma)>0$, $G_A$ is matchable and its inherited Kasteleyn minor satisfies $|\Pf K_{G_A}|=Z(G_A)\ge 1$ (Proposition~\ref{prop:influence}) and agrees up to vertex sign gauge with the planar Kasteleyn matrix of $G_A$; the same holds for $G_B:=R_{\rm cap}\setminus V_B$. Since $R_{\rm cap},G_A,G_B$ all have aspect ratio bounded by $\Gamma:=(b+1)/a$, item~(a) gives $\|K_{G'}^{-1}\|\le C_{a,b}n^p$ for $G'\in\{R_{\rm cap},G_A,G_B\}$, and Lemma~\ref{lem:jacobi} gives $\|(M_{V_A})^{-1}\|,\|(M_{V_B})^{-1}\|\le 6+36C_{a,b}n^p$ ($M:=K_{R_{\rm cap}}^{-1}$). Inside columns $1,\dots,L_{\rm brg}-2$ (strictly disjoint from $V_A\cup V_B$), choose a centered corner-free strip of width $w:=\min(L_{\rm brg}-2,h_{\rm brg})\ge an-2$. For $n\ge n_0(a,b)$, we have $N_{\rm cyl}=h_{\rm brg}\ge N_*$ and $10\le w\le N_{\rm cyl}$, so Theorem~\ref{thm:crossblock} bounds $s_2(M_{V_A,V_B})\le C'_{a,b}n^{6+2p}e^{-w/32}$. Proposition~\ref{prop:ratio} and Corollary~\ref{cor:ratiopert} therefore yield
\begin{equation}\label{eq:appE-bridge-sep}
 T(X,Y)=Z_{\rm cap}\,\mu_{R_{\rm cap}}\bigl(m_L(X)\subset\sigma\bigr)\,\mu_{R_{\rm cap}}\bigl(m_R(Y)\subset\sigma\bigr)\,\bigl[1+O_{a,b}(e^{-c_{a,b}n})\bigr].
\end{equation}
\item \emph{Factorization across one or two bridges.} Fix any positive-marginal atoms $\zeta$ of $\mathcal F_{U_-}$ and $\eta$ of $\mathcal F_{U_+}$; they determine the crossing matchings $X_i(\zeta),Y_i(\eta)$ (of the deterministic fiber parities $p_{i,L},p_{i,R}$) and freeze all dimers touching $U_-\cup U_+$, leaving the disjoint bridge interiors $B_i\setminus(S_{{\rm tb},i}\cup U_L(X_i)\cup U_R(Y_i))$. We check that no global radial-cut parity constraint $p\in\{0,1\}$ remains to couple $\zeta$ and $\eta$: shifting a dual seam across any finite retained vertex set $S$ alters the seam-crossing parity by $(|S|-\#\{\text{prescribed boundary dimers entering }S\})\bmod 2$, so we may route any annular radial seam away from longitudinal excursions into $B_i$, either keeping it wholly inside the exclusive side $U_\pm$ that encloses $Q_r$ (where $\zeta$ or $\eta$ already realizes $p$), or crossing a single bridge $B_1$ transversely at an interior column $c_{\rm mid}$, where retained-vertex counting left of $c_{\rm mid}$ gives $|X_1|+|\{\text{seam crossings in }B_1\}|\equiv\#\{\text{retained sites left of }c_{\rm mid}\}\pmod 2$, already fixed by $p_{1,L}=|X_1|\bmod 2$. Because every alternating cycle inside a rectangular bridge $B_i$ is contractible, all completions of $(X_i(\zeta),Y_i(\eta))$ inside $B_i$ stay in the same fiber, so the number of fiber completions of $\zeta\cap\eta$ equals $\prod_{i=1}^{k_{\rm br}}T_i(X_i(\zeta),Y_i(\eta))$, which by~\eqref{eq:appE-bridge-sep} factors as $f(\zeta)g(\eta)[1+O_{a,b}(e^{-c_{a,b}n})]$. Normalizing over $\zeta$ and $\eta$ proves~\eqref{eq:appE-bridge-likelihood}.
\end{enumerate}

\emph{Step 2: Base annulus ($C_1r\le t\le C_2r$).} Fix $C_1\ge4$, $C_2>3C_1/2$ and set $C_0=C_1$. We bisect the ambient rectangle $R$ of $R\setminus Q_r$, keeping the outer-layer deletions induced by the frozen exterior. Represent side boundaries by half-integer lines between lattice rows or columns. In each coordinate retain the two sides of $R$ and those parallel sides of $Q_r$ strictly between them. If $n$ is the longer side length of $R$, the invariant is that successive retained lines are separated by at least $\delta n$, for a fixed
$0<\delta<\min\{1/100,1/(4C_2+4)\}$. Initially the intervals have lengths $t-r,2r+1,t-r$, so the invariant holds.

Cut across a longest side. In its middle third choose a half-integer line at distance at least $3\delta n$ from every retained parallel line: the excluded intervals have total length at most $24\delta n<n/3$. Extend the two children past this line by $\lfloor\delta n\rfloor$ each. In either child the only new boundary is at least $2\delta n$ from every old line, the other coordinate is unchanged, and the longest side cannot increase. This proves the invariant down to a fixed stopping scale, chosen large enough for rounding and Step~1. Each cut side shrinks to at most $3n/4$; after two levels the longest side is at most $3n/4$.

The overlap misses the parallel sides of the hole. Its intersection with the domain is therefore either empty or a union of one or two straight bridges. Each surviving transverse interval has length at least $\delta n$ before boundary deletions, and the longitudinal length is $2\lfloor\delta n\rfloor$. The face words remove sites only in the outermost rows. Thus Step~1 uses the same aspect constants at every depth. Empty children can be discarded; if the hole separates the rectangle into two pieces, neither winds around the hole and their conditional filling laws factor. We may treat the pieces separately.

On every conditioned fiber, all bridge end-face parities are deterministic:
\begin{itemize}
\item \emph{One bridge:} counting retained vertices in one exclusive side modulo~$2$ fixes $p_L$, and counting retained vertices inside the bridge fixes $p_R-p_L$ (if one exclusive side still encloses $Q_r$, route the radial seam through that side).
\item \emph{Two bridges:} if $Q_r$ lies strictly inside the current subgraph, route the radial seam straight across one bridge $B_1$; then the seam class $p$ fixes $p_{1,L}$ by vertex counting left of the seam in $B_1$, total retained-vertex parity in $U_-$ fixes $p_{2,L}$, and bridge vertex counts fix $p_{1,R},p_{2,R}$. If an earlier cut already connected $\partial Q_r$ to the outer boundary, then on at least one side of the cut the two bridges attach to two disconnected components of $U_-$ (or $U_+$), whose retained vertex counts separately fix both crossing parities.
\end{itemize}
Conditioning each sub-block on a positive exterior atom (Proposition~\ref{prop:pointwise}) identifies the fiber law with the uniform matching law on its completions (carrying the inherited seam class if the sub-block encloses $Q_r$). By Step~1, for $r\ge r_{\rm ann}$ large, each split multiplies the conditional variance bound by at most $2$ and counts each KR move at most twice across $O(\log(r+1))$ bisection levels, losing $(1+r)^{O(1)}$. Stopping at a fixed scale below $r$ ensures no leaf encloses $Q_r$; every leaf is a matchable induced planar subgraph whose bounded faces are unit triangles (plain or notched rectangles with outer-face deletions), so Theorem~\ref{thm:localirred} and finiteness supply a positive base gap, bounding the inverse gap on $D_{r,t}$ ($t\in[C_1r,C_2r]$) by $C(1+r)^p$.

\emph{Step 3: Outer peeling.} Enlarge $r_{\rm ann}$ so that $(2C_2/3-C_1)r_{\rm ann}\ge 1$. While $s>C_2r$, peel $Q_s\setminus Q_r$ down to $Q_{s'}\setminus Q_r$ ($s':=\lfloor 2s/3\rfloor>C_1r$) in four single-bridge steps removing the four outer strips with overlap width $\asymp s/12$ far from $Q_r$. Each peeled strip is a plain coordinate rectangle of fixed aspect ratio, whose gap is bounded below by an absolute constant $\gamma_{\rm strip}>0$ after a bounded number of Step~1 splits into $[\frac12,2]$-fat rectangles (Theorem~\ref{thm:fat}(a)). In each of the four peeling steps at scale $s$, Step~1 and Lemmas~\ref{lem:twoblock}--\ref{lem:ratiomix} bound the variance by $(1+O(e^{-cs}))$ times the inner-annulus conditional variance plus $(1+O(e^{-cs}))\gamma_{\rm strip}^{-1}$ times the peeled strip's Dirichlet form. Because $\prod_s(1+O(e^{-cs}))<\infty$ across the geometric sequence $s=t,\lfloor 2t/3\rfloor,\dots$ and each KR move at radius $d$ belongs to a peeled strip for only $O(1)$ scales ($7s/12-O(1)\le d\le s+O(1)$), combining with Step~2 at the terminal scale $s\in[C_1r,C_2r]$ yields~\eqref{eq:annulus-gap} uniformly in $t\ge C_0r$.
\end{proof}

\begin{proof}[Proof of Lemma~\ref{lem:finite-core}]
Choose two narrow open cones $\Lambda_R$ (pointing right, strictly inside the right half-plane $\{i>0\}$) and $\Lambda_L$ (pointing left, separated by several lattice spacings from the edge spins of the right half-plane $F:=\{(i,j):i\ge 0\}$). By~\eqref{eq:strict-cone}, transporting $\Omega_{\mathrm{vac}}$ via the intertwining unitaries outside $\Lambda_R$ and $\Lambda_L$ produces unit vectors $\xi_0$ and $\eta$ in $\mathcal H_\sigma$ whose expectations agree with $\omega$ on $\mathcal A(\Lambda_R^c)$ and $\mathcal A(\Lambda_L^c)$, respectively; in particular, $\xi_0$ is annihilated by every $\sigma(D_v)$ and $\sigma(p_\gamma)$ supported outside $\Lambda_R$, and $\eta$ by every term supported outside $\Lambda_L$. Because $\sigma$ is irreducible, $\xi_0$ is cyclic, so there exists a local operator $B\in\mathcal A_{\rm loc}$ such that $\xi:=\sigma(B)\xi_0$ obeys $\langle\eta,\xi\rangle\neq 0$; any local term annihilating $\xi$ fails only inside $\Lambda_R$ or a fixed disc around $\operatorname{supp}(B)$.

Exhaust the right half-plane $F$ by fat rectangles $F_n:=[0,2n]\times[-n,n]$ and let $P_{F_n}:=\1_{\{0\}}(\sigma(h_{F_n}))$ be the zero projection of the comparison Hamiltonian~\eqref{eq:comp-ham} on $F_n$ in $\sigma$. Because $h_{F_n}$ increases with $n$, $P_{F_n}$ decreases strongly to a projection $P_F$. Set $\chi:=P_F\xi$. Since every term of $h_{F_n}$ lies outside $\Lambda_L$, we have $P_{F_n}\eta=\eta$ for all $n$, hence $P_F\eta=\eta$ and $\langle\eta,\chi\rangle=\langle\eta,\xi\rangle\neq 0$, so $\chi\neq 0$. Moreover, $\chi$ is strictly annihilated by every comparison term in $F$, and also by every term in the left half-plane lying beyond the interaction range of the vertical cut $\{i=0\}$ and outside $\Lambda_R\cup\operatorname{supp}(B)$ (since those terms commute with $P_F$ and annihilate $\xi$).

To control the infinite cut line $\{i=0\}$, rewrite the comparison terms of $h_{F_n}$ as orthogonal projectors with weights bounded between two positive constants, and partition them into a fixed finite number $g_c$ of layers such that all projectors within a single layer have pairwise disjoint supports. Let $D_n$ be the ordered product of the layer kernel projections on $F_n$. Because the local gap~\eqref{eq:local-comp-gap} of $h_{F_n}$ is uniform in $n$ (by Theorem~\ref{thm:fat}(a) and Corollary~\ref{cor:localgap}), the detectability lemma~\cite{AAV16} gives $\|P_{F_n}-D_n^k\|\le q^k$ for an absolute constant $q\in(0,1)$ and all $n,k$. Each layer kernel projection decreases monotonically to a strong limit as $n\to\infty$, so $D_n\to D_F$ strongly and $\|P_F-D_F^k\|\le q^k$.

Let $h$ be any comparison term (a vertex $D_v$ or cycle $p_\gamma$) touching the cut line $\{i=0\}$ at vertical coordinate $y$. Its distance to $\Lambda_R\cup\operatorname{supp}(B)$ is at least $c|y|-C$. For every integer $k\le c'|y|-C'$ (chosen so the $k$-step causal neighbourhood of $h$ across $k$ applications of the $g_c$ layers remains disjoint from $\Lambda_R\cup\operatorname{supp}(B)$), we have $\sigma(h)D_n^k\xi=0$: tracing backward from the final layer, every layer gate outside the growing causal cone commutes past the interior gates to the left, while every gate inside the causal cone is supported outside $\Lambda_R\cup\operatorname{supp}(B)$ and therefore fixes $\xi$ sequentially. Taking $n\to\infty$ gives $\sigma(h)D_F^k\xi=0$, and therefore
\[
 \|\sigma(h)\chi\|=\bigl\|\sigma(h)(P_F-D_F^k)\xi\bigr\|\le q^k\|\xi\|\le C_\xi\,e^{-c''|y|}.
\]
Because only $O(1)$ comparison terms meet the cut line at each vertical coordinate $y$, summing over $|y|\ge r$ yields
\begin{equation}\label{eq:appE-cut-tail}
 \sup_{t\ge C_0 r}\langle\chi,\sigma(h_{r,t})\chi\rangle\le C_\xi\,e^{-c' r}.
\end{equation}
Combining~\eqref{eq:appE-cut-tail} with Lemma~\ref{lem:annulus-gap} gives
\[
 \bigl\|(1-\sigma(P_{r,t}))\chi\bigr\|^2\le c^{-1}(1+r)^p\langle\chi,\sigma(h_{r,t})\chi\rangle\le C'_\xi(1+r)^p e^{-c'r}
\]
uniformly for all $t\ge C_0r$. Fix a finite $r\ge r_{\rm ann}$ large enough that the right-hand side is strictly less than $\|\chi\|^2/2$. As $t\to\infty$ at this fixed $r$, $\sigma(P_{r,t})$ decreases strongly to a projection $P_{r,\infty}$ with $\|P_{r,\infty}\chi\|^2>\|\chi\|^2/2>0$. Normalizing $\zeta:=P_{r,\infty}\chi/\|P_{r,\infty}\chi\|$ yields the required unit vector.
\end{proof}

\begin{proof}[Proof of Theorem~\ref{thm:completeness}]
By Lemma~\ref{lem:finite-core}, fix a finite radius $r\ge r_{\rm ann}$ and a unit vector $\zeta\in\mathcal H_\sigma$ strictly annihilated by all comparison terms outside $Q_r$. Put $\varphi:=\langle\zeta,\sigma(\cdot)\zeta\rangle$ and fix $R>2r+100$. Choose a central vertex $x\in Q_r$ and a dual ray from inside $Q_r$ following the north cut outside $Q_R$. With $\rho_m$ defined by this fixed ray, set $\nu_{0,+}:=\omega$, $\nu_{1,+}:=\omega_x$, and $\nu_{q,-}:=\nu_{q,+}\circ\rho_m$ ($q\in\{0,1\}$). Let $\mathcal A=M_d\otimes\mathcal A_{\rm out}$ split off a finite edge set containing $Q_R$ and all its crossing edges. We prove the exterior dominance~\eqref{eq:ext-dom} in four steps, and deduce representation equivalence in Step~5.

\emph{Step 1: Reduction to the two-dimensional annulus fiber space.} With $R$ fixed, take any local positive operator $0\le A\in\mathcal A_{\rm out}$ and then $t$ large enough for Lemma~\ref{lem:annulus-fibers}(b) with inner radius $R$ and for $\operatorname{supp}(A)$ to lie strictly inside $D_{R,t}$. Conditioning on the inner and outer crossing words $(w,u)$ loses no coherent contribution since their projections commute with $A$. As $\zeta\in\operatorname{ran}\sigma(P_{R,t})$, Lemma~\ref{lem:annulus-fibers}(a) places each conditional reduced density matrix $\rho_{w,u}$ in the span of $v_{w,u,0},v_{w,u,1}$. It is bounded above by the projection onto this span, so
\[
 \Tr(\rho_{w,u}A)\le\sum_{p=0}^1\langle v_{w,u,p},Av_{w,u,p}\rangle .
\]

\emph{Step 2: Choice of reference hole parity $q$.} For each inner crossing word $w$ of $Q_R$ occurring with positive probability under $\varphi$, set $q(w):=(|Q_R|-\#\{\text{occupied edges of }w\})\bmod 2\in\{0,1\}$. We verify that $Q_R\setminus S(w)$ is matchable with $q(w)$ holes (no hole if $q=0$, single hole at $x$ if $q=1$): since $R>2r+100$, $\zeta$ obeys $N_v=1$ throughout the collar $Q_R\setminus Q_r$, so no acute corner of $Q_R$ can be isolated by $w$. Lemma~\ref{lem:collar-fill} fills $Q_R\setminus S(w)$ when $q=0$, and the two-row slit filling along the row of $x$ fills $Q_R\setminus(\{x\}\cup S(w))$ when $q=1$. By parity of $D_{R,t}$, the same $q=q(w)$ also makes $Q_t$ with outer crossing word $u$ matchable with $q$ holes. Let $\nu_{q,+}^{t,u}$ denote the normalized uniform positive-amplitude state on $Q_t$ with $q$ holes and outer word $u$, and let $\nu_{q,-}^{t,u}$ be its conjugate by the fixed $m$-string exiting from the core basepoint through $D_{R,t}$.

\emph{Step 3: Uniform lower bound across outer words.} Freeze the filling from Step~2 and the actual occupied crossing edges of $w$; these are all dimers incident to the core $Q_R$ (apart from the possible hole $x$). In the diagonal dimer law of $\nu_{q,+}^{t,u}$ fix a positive atom of the full exterior of $\widetilde Q=Q_{R+16}$, including all its crossing edges, with $t>R+17$. Its interior completions are equiprobable. The remaining collar has even order: the conditioned box had even order after removing its $q$ holes and the frozen skeleton removes pairs. Use the eight boxes and midpoint seam edges in the proof of Lemma~\ref{lem:collar-surface}. The seam parities have a solution by evenness; an outer acute tip retains a neighbour from a completion of the exterior atom, and the inner-face deletions are precisely endpoints of the frozen core skeleton. Lemma~\ref{lem:collar-fill} fills the eight even boxes. Gluing to the fixed exterior gives at least one completion with the full word $w$ out of at most $6^{|\widetilde Q|}$. Averaging over the exterior atoms gives $a_R=6^{-|\widetilde Q|}$ simultaneously for every occurring $(w,u)$ with $q=q(w)$.

\emph{Step 4: Cross-term cancellation and proof of~\eqref{eq:ext-dom}.} Put $z_p=Z_{w,u,p}$. Conditioned on $(w,u)$, the annulus component of $\nu_{q,+}^{t,u}$ is $\sum_{p=0}^1\sqrt{z_p/(z_0+z_1)}\,v_{w,u,p}$. The annular part of the fixed $m$-ray multiplies each component by $(-1)^p$ up to a common sign; its core action does not affect $A$. Averaging the two signs cancels the cross terms \emph{identically}. By Lemma~\ref{lem:annulus-fibers}(b), $z_p/(z_0+z_1)\ge 1/3$. Retaining the positive contribution of the word $w$ and using Step~3 gives
\[
 \frac12\bigl(\nu_{q,+}^{t,u}+\nu_{q,-}^{t,u}\bigr)(A)
 \ge\Pr_{\nu_{q,+}^{t,u}}(w)\sum_{p=0}^1\frac{z_p}{z_0+z_1}\langle v_{w,u,p},Av_{w,u,p}\rangle
 \ge\frac{a_R}{3}\sum_{p=0}^1\langle v_{w,u,p},Av_{w,u,p}\rangle.
\]
Combining this with Step~1 and summing over the conditional weights of $(w,u)$ under $\varphi$ (bounding each $q(w)$ term by the sum over $q\in\{0,1\}$) yields
\[
 \varphi(A)\le\frac{3}{2a_R}\sum_{q\in\{0,1\},\,\pm}\sup_u\nu_{q,\pm}^{t,u}(A).
\]
The supremum runs only over feasible outer words for the indicated $q$. Keep $R$ and $A$ fixed while $t\to\infty$. Lemmas~\ref{lem:thick-buffer} and~\ref{lem:punctured-collar} give convergence to $\nu_{q,\pm}(A)$ uniformly in these words, since conjugation by the fixed ray stabilizes on the support of $A$. Since $3/(2a_R)$ is independent of $t$ and $A$, the same bound holds for every local positive $A$, and approximating $A^{1/2}$ by local operators extends~\eqref{eq:ext-dom} to the full positive cone of $\mathcal A_{\rm out}$.

\emph{Step 5: From exterior dominance to representation equivalence.} Because $\mathcal A=M_d\otimes\mathcal A_{\rm out}$ and $\sigma$ is irreducible, $\sigma$ decomposes as $\sigma=\operatorname{id}_{M_d}\otimes\sigma_{\rm out}$ on $\C^d\otimes\mathcal H_{\rm out}$ with $\sigma_{\rm out}$ an irreducible representation of $\mathcal A_{\rm out}$. Expand $\zeta=\sum_{j=1}^k\sqrt{\lambda_j}\,e_j\otimes\psi_j$ by a Schmidt decomposition across $\C^d\otimes\mathcal H_{\rm out}$ ($1\le k\le d$, $\lambda_j>0$, orthonormal $\{e_j\}$ and $\{\psi_j\}$). Then $\varphi|_{\mathcal A_{\rm out}}(A)=\sum_{j=1}^k\lambda_j\langle\psi_j,\sigma_{\rm out}(A)\psi_j\rangle$, which is the vector state of $\Psi:=\bigoplus_{j=1}^k\sqrt{\lambda_j}\psi_j$ in $\sigma_{\rm out}^{\oplus k}$. Since $\{\psi_j\}_{j=1}^k$ are linearly independent and $\sigma_{\rm out}(\mathcal A_{\rm out})$ is strongly dense in $\mathcal B(\mathcal H_{\rm out})$ (by irreducibility and von Neumann's bicommutant theorem), the Kadison transitivity theorem implies that $\Psi$ is cyclic for $\sigma_{\rm out}^{\oplus k}$; hence the GNS representation of $\varphi|_{\mathcal A_{\rm out}}$ satisfies
\[
 \pi_{\varphi|_{\rm out}}\simeq\sigma_{\rm out}^{\oplus k}.
\]
For each known label $i=(q,\pm)$, write $\pi_i=\operatorname{id}_{M_d}\otimes\tau_i$, where the four representations $\tau_i$ of $\mathcal A_{\rm out}$ are irreducible and pairwise inequivalent (any equivalence would lift after tensoring with $\operatorname{id}_{M_d}$), and the restriction of $\pi_i$ to $\mathcal A_{\rm out}$ is $\tau_i^{\oplus d}$. The GNS space of $\sum_i\nu_i|_{\rm out}$ is the cyclic subspace of $\bigoplus_i\tau_i^{\oplus d}$. By~\eqref{eq:ext-dom} and the Radon--Nikodym theorem~\cite[Theorem~2.3.19]{BR87}, $\varphi|_{\mathcal A_{\rm out}}$ is realized as a vector state in that direct sum, so $\sigma_{\rm out}^{\oplus k}$ embeds into $\bigoplus_i\tau_i^{\oplus d}$. Restricting to one copy of $\sigma_{\rm out}$ and projecting onto individual summands yields at least one nonzero intertwiner between $\sigma_{\rm out}$ and some $\tau_i$. By Schur's lemma, $\sigma_{\rm out}\simeq\tau_i$, and hence $\sigma\simeq\pi_i$ for a unique label $i$.

Finally, for any thermodynamically consistent spectral-flow automorphism $\alpha$ as in Proposition~\ref{prop:flow-transfer}, the inverse flow $\alpha^{-1}$ satisfies the same BMNS Lieb--Robinson and cone quasi-factorization hypotheses~\cite{NO22}. Thus, if an irreducible representation $\sigma'$ of $\mathcal A$ satisfies $\sigma'|_{\mathcal A(\Lambda^c)}\simeq\pi_{\omega\circ\alpha}|_{\mathcal A(\Lambda^c)}$ for all open cones $\Lambda$, then $\sigma:=\sigma'\circ\alpha^{-1}$ satisfies~\eqref{eq:strict-cone} for $\omega$, hence belongs to $\{1,e,m,em\}$, so $\sigma'=\sigma\circ\alpha$ is unitarily equivalent to one of the four transported sectors of Proposition~\ref{prop:flow-transfer}(b).
\end{proof}

\subsection{General positive flip rates and contrast dependence of the stability radius}\label{app:stab-weights}

We state and prove the contrast-explicit transfer summarized in Section~\ref{sec:stab-weights} and verify Remark~\ref{rem:singular-ms}. Throughout, $\mathcal K$ denotes all translates and orientations of $L,T,B$, $\mathcal A_+$ denotes the optional finite-range family of simple contractible even cycles of diameter $\le R_0<\infty$ and uniformly bounded incidence per edge, and the flip rates $\boldsymbol r=(r_\gamma)_{\gamma\in\mathcal K\cup\mathcal A_+}$ satisfy~\eqref{eq:rate-bounds}.

\begin{proposition}[Nonuniform positive flip rates and contrast-dependent stability]\label{prop:weighted-rk}
Let $\boldsymbol r$ satisfy~\eqref{eq:rate-bounds}, and let $\gamma_T:=\gamma_{\rm fat}/16$ and $\gamma_B>0$ denote the unit-rate torus and comparison-box gap constants of Theorem~\ref{thm:torus-gap} and~\eqref{eq:local-comp-gap} (for $t_0=1$).
\begin{enumerate}[label=(\alph*)]
\item \emph{(Exact RK ground states and Dirichlet-form gap scaling.)} Every cycle $\gamma\in\mathcal A_+$ has mod-$2$ intersection zero with both generating cuts on the torus and satisfies $[p_\gamma,N_v]=0$ for every vertex $v$. Hence the torus RK ground states $\psi_s$, the finite-box fiber ground states $v_w$, the local topological quantum order of Proposition~\ref{prop:ltqo}, and the infinite-plane frustration-free pure state $\omega$ are identical to those at unit rates. Moreover:
\begin{itemize}
\item on every even-area torus with $\min(L_1,L_2)\ge\max(P_0,2R_0+1)$ (arbitrary aspect ratio), every sector gap obeys $\Delta_s(\boldsymbol r)\ge r_-\,\Delta_s(\mathcal K,1)\ge r_-\gamma_T$;
\item on every fat parallelogram of Theorem~\ref{thm:fat}(a) with any admissible boundary condition, every fiber gap obeys $\Delta_{Q,w}(\boldsymbol r)\ge r_-\gamma_*$, and on the comparison boxes~\eqref{eq:comp-ham} (retaining all cycles in $\mathcal K\cup\mathcal A_+$ inside $Q_n$) the embedded Hamiltonian $\widetilde H_{0,\boldsymbol r}$ has torus and local gaps
\begin{equation}\label{eq:weighted-gaps}
 g_0(\boldsymbol r):=\min\bigl(U,\,r_-\gamma_T\bigr),\qquad
 \gamma_{\rm loc}(\boldsymbol r):=\min\bigl(U,\,r_-\gamma_B\bigr);
\end{equation}
\item for any consistent infinite-lattice rate field satisfying~\eqref{eq:rate-bounds} and any uniform DLR Gibbs measure $\mu$, the infinite-volume classical generator $\Lgen_{\boldsymbol r,\mu}$ on $L^2(\mu)$ has local functions as a core and satisfies $\operatorname{spec}(-\Lgen_{\boldsymbol r,\mu})\subset\{0\}\cup[r_-\gamma_*,\infty)$.
\end{itemize}
\item \emph{(Open-ball stability with explicit contrast dependence.)} Set
\[
 m:=\min(U,r_-),\qquad M:=\max(U,r_+),\qquad B:=\frac{M}{m}\ge 1,\qquad q:=\max\bigl(6,\,\lceil k\rceil+4\bigr).
\]
Under the polynomial volume growth bound~\eqref{eq:poly-vol}, there exists a constant $c_*>0$ depending only on $(a,C_{\rm vol},k)$, the fixed cycle-shape family $\mathcal K\cup\mathcal A_+$, and the unit-rate constants of Part~\ref{part:gap} such that all conclusions of Theorem~\ref{thm:stability} (Propositions~\ref{prop:open-ball-gap} and~\ref{prop:exp-bandwidth}) hold for $\widetilde H_{0,\boldsymbol r}+sV_\Phi$ with gap threshold $g_0(\boldsymbol r)/2$ whenever
\begin{equation}\label{eq:suff-radius}
 \|\Phi\|_a < J_*(\boldsymbol r):=c_*\,m\,B^{-(2q+11)},
\end{equation}
and with exponential bandwidth constants $C,c'>0$ depending on $(m,M,a,C_{\rm vol},k,\mathcal A_+)$. For constraint-preserving perturbations, $U$ is an auxiliary parameter of the proof and may be chosen as $U=r_-$, giving $m=r_-$ and $B=r_+/r_-$.
\item \emph{(Topological order and path connectivity.)} Theorem~\ref{thm:toporder} applies at every admissible rate field. Along the linear interpolation between two such fields, $\Pi_0$ is constant and the torus gap is at least $\min\{U,\min(r_-^{(0)},r_-^{(1)})\gamma_T\}$. Points in the two stability balls are therefore joined by a uniformly gapped smooth local path.
\end{enumerate}
\end{proposition}

\begin{proof}[Proof of Proposition~\ref{prop:weighted-rk}(a)]
\emph{Ground states, reversibility, and Dirichlet comparison.} On any finite graph $G$ (a torus with $\min(L_1,L_2)>2R_0$ or a finite planar domain with admissible boundary), every $\gamma\in\mathcal K\cup\mathcal A_+$ is a simple contractible even cycle in $G$, so $[p_\gamma,N_v]=0$, boundary words and torus sectors $\PM_s$ are preserved, and $H_{\boldsymbol r}=-\Lgen_{\boldsymbol r}$ on $\ell^2(\PM(G))$ (Section~\ref{sec:model}). Detailed balance for the uniform measure $\mu_C$ holds per cycle, so the RK ground states $\psi_s$, fiber states $v_w$, and torus LTQO (Proposition~\ref{prop:ltqo}) are unchanged. By Lemma~\ref{lem:rate-comparison} (Dirichlet-form comparison~\cite{DSC93}),
\begin{equation}\label{eq:dirichlet-comp}
 \mathcal E_{\boldsymbol r}(f)
 =\frac12\sum_{\sigma\in C}\mu_C(\sigma)\sum_{\gamma\in\mathcal K\cup\mathcal A_+:\,\gamma\text{ active}}r_\gamma\bigl|f(\sigma^\gamma)-f(\sigma)\bigr|^2
 \ge r_-\,\mathcal E_{\mathcal K,1}(f),
\end{equation}
so $\Delta_C(\boldsymbol r)\ge r_-\Delta_C(\mathcal K,1)$ since both generators share the same continuous-time normalization and uniform measure $\mu_C$. Applying Theorem~\ref{thm:torus-gap} ($\gamma_T:=\gamma_{\rm fat}/16$), Theorem~\ref{thm:fat}(a), and the proof of~\eqref{eq:local-comp-gap} in Appendix~\ref{app:stab-buffer} (with $\gamma_B:=\min(\gamma_*,\min_{2n+1<L_0}\gap_{\min}(Q_n))$) yields $\Delta_s(\boldsymbol r)\ge r_-\gamma_T$ for $\min(L_1,L_2)\ge\max(P_0,2R_0+1)$, $\Delta_{Q,w}(\boldsymbol r)\ge r_-\gamma_*$, and~\eqref{eq:weighted-gaps}.

\emph{Infinite-volume classical generator.} For a consistent rate field $\boldsymbol r$ satisfying~\eqref{eq:rate-bounds} and any uniform DLR Gibbs measure $\mu$, every $\gamma\in\mathcal K\cup\mathcal A_+$ preserves $\mu$ and $\sum_{\gamma\ni e}r_\gamma\le Cr_+$ uniformly per edge, so $\Lgen_{\boldsymbol r,\mu}$ generates a Feller process with local functions as a core by~\cite[Ch.~I, Thm.~3.9]{Lig85}. By Corollary~\ref{cor:infvol}, $\mathcal E_{\boldsymbol r,\mu}(f)\ge r_-\mathcal E_{\mathcal K,1,\mu}(f)\ge r_-\gamma_*\|f-\mathbb E_\mu(f\mid\mathcal T)\|_{L^2(\mu)}^2$ on local functions; closing the form yields $\operatorname{spec}(-\Lgen_{\boldsymbol r,\mu})\subset\{0\}\cup[r_-\gamma_*,\infty)$ and $\ker\Lgen_{\boldsymbol r,\mu}=L^2(\mathcal T)$.
\end{proof}

\begin{proof}[Proof of Proposition~\ref{prop:weighted-rk}(b)]
Recall $m:=\min(U,r_-)>0$, $M:=\max(U,r_+)\ge m$, $B:=M/m\ge 1$, and $q:=\max(6,\lceil k\rceil+4)$. We track the dependence on $B$ explicitly through the four steps of the open-ball stability proof of Appendix~\ref{app:stab-gap}. Throughout this proof, generic constants $C,c,C_j,C_p>0$ depend only on $(a,C_{\rm vol},k)$, the fixed cycle-shape family $\mathcal K\cup\mathcal A_+$, and the unit-rate constants of Sections~\ref{sec:model}--\ref{sec:torus}.

\emph{Step 1: Energy rescaling and anchor-moment Lieb--Robinson bounds.} Rescale the Hamiltonian path by $m$:
\[
 \widehat H(s):=\frac{1}{m}\bigl(\widetilde H_{0,\boldsymbol r}+msV_{\widehat\Phi}\bigr)
 =\widehat H_0+sV_{\widehat\Phi},\qquad
 \widehat\Phi:=\frac{\Phi}{\|\Phi\|_a},\quad 0\le s\le \frac{J}{m},
\]
so $\|\widehat\Phi\|_a\le1$ (the zero perturbation is immediate). Write $G:=g_0(\boldsymbol r)/m\ge g_{\min}:=\min(1,\gamma_T)>0$; likewise $\gamma_{\rm loc}(\boldsymbol r)/m\ge\widehat\gamma_{\rm loc}:=\min(1,\gamma_B)$. Grouping by anchors gives $\widehat H_0=\sum_x h_x$ with range $O(1+R_0)$ and $\|h_x\|\le CB$, while $\|\widehat\Phi_X\|\le |X|^{-1}e^{-a\operatorname{diam}(X)}$. Use a fixed filter cutoff $0<g<g_{\min}/2$ on the maximal initial interval with $E_5(\widehat H(s))-E_4(\widehat H(s))\ge G/2$ and $E_4(\widehat H(s))-E_1(\widehat H(s))\le G/4$; this interval contains zero.

For any operator $A$, anchor vertex $x$, and moment order $j\ge 0$, define the anchor-moment norm
\[
 \|A\|_{x,j}:=\inf\Bigl\{\sum_{\ell\ge 0}(1+\ell)^j\|A_\ell\|:\,A=\sum_{\ell\ge 0}A_\ell,\ \operatorname{supp}(A_\ell)\subset B_\ell(x)\Bigr\}.
\]
We have $\|h_x\|_{x,j}\le C_j B$. Assigning each term of $V_{\widehat\Phi}=\sum_x v_x$ to an anchor in its support gives $\|v_x\|_{x,j}\le C_j$. For $s\le1$ the exponentially weighted interaction norm of $\widehat H(s)$ is at most $CB$, so $v_{\rm LR}\le CB$. Apply the Lieb--Robinson bound to each shell $A_\ell$ and telescope conditional expectations of $\tau_u^{\widehat H(s)}(A_\ell)$ onto concentric balls $B_{\ell+r}(x)$ starting at $r=\lceil CB|u|\rceil$, using the same velocity bound for all $s$. This gives, for every $j\ge0$ and $u\in\R$,
\begin{equation}\label{eq:moment-lr}
 \bigl\|\tau_u^{\widehat H(s)}(A)\bigr\|_{x,j}\le C_j\bigl(1+B|u|\bigr)^j\,\|A\|_{x,j+2},
\end{equation}
where the two extra moments absorb the boundary perimeter factor $O(\ell+1)$ and the summation over shells.

Because the fixed cutoff $g<g_{\min}/2$ is a pure constant, the BMNS/NSY filter functions $w_g(u)$ and $W_g(u)$~\cite{BMNS12,NSY22} have fixed subexponential tails with time moments $\int_\R |u|^j(|w_g(u)|+|W_g(u)|)\,du\le C_j$. Integrating~\eqref{eq:moment-lr} against $w_g$ and $W_g$ gives, for the low-pass filter $\mathcal F_s(A):=\int_\R w_g(u)\,\tau_u^{\widehat H(s)}(A)\,du$ and the spectral-flow generator $D_s=\sum_y d_y(s)$ (with $d_y(s):=\int_\R W_g(u)\,\tau_u^{\widehat H(s)}(v_y)\,du$),
\begin{equation}\label{eq:filter-gen-moments}
 \|\mathcal F_s(A)\|_{x,j}\le C_j B^j\,\|A\|_{x,j+2},\qquad
 \sup_y\|d_y(s)\|_{y,j}\le C_j B^j.
\end{equation}

\emph{Step 2: Spectral-flow $F$-norm and commutator counting bound.} Set $p=q+6$ and $F(d)=(1+d)^{-p}$, a reproducing $F$-function in dimension two. We need one decomposition of $d_y(s)$ that works throughout the path. Group the bare terms of $v_y$ by radius, apply the conditional-expectation differences of Step~1 to each group, and integrate each shell against $W_g$. Denote the resulting terms supported in $B_\ell(y)$ by $d_{y,\ell}(s)$. The shell bounds in~\eqref{eq:moment-lr} are uniform in $s$ before summation: the first ball costs the norm of the bare group, and at excess radius $r-\lceil CB|u|\rceil>0$ the differences cost at most that norm times the group volume and $C e^{-c(r-\lceil CB|u|\rceil)}$. Integrating these majorants gives
\[
 M_p:=\sup_y\sum_{\ell\ge0}(1+\ell)^{p+4}\sup_s\|d_{y,\ell}(s)\|
 \le C_p\int_\R |W_g(u)|(1+B|u|)^{p+4}\,du\le C'_p B^{p+4}.
\]
For two sites $x,x'$ at distance $d$, every contributing ball has $\ell\ge r_y:=\max\{d/2,\dist(x,y)\}$. Even including a factor for its volume, the pair sum is at most
\[
 C\sum_y\sum_{\ell\ge r_y}(1+\ell)^2\sup_s\|d_{y,\ell}(s)\|
 \le C M_p\sum_y(1+r_y)^{-p-2}
 \le C_p M_p(1+d)^{-p}.
\]
The last inequality counts $O((1+d)^2)$ centers within $d/2$ and $O(1+j)$ centers at distance $j>d/2$. Hence $\sup_s\|D_s\|_F\le C_p B^{p+4}$. Restricting the path parameter to
\begin{equation}\label{eq:s-flow-window}
 0\le s\le c_1 B^{-(p+4)}=c_1 B^{-(q+10)}
\end{equation}
for a sufficiently small constant $c_1>0$ makes the integrated spectral-flow Lieb--Robinson factor $\exp(C_p s\|D\|_F)-1$ uniformly bounded by $O(1)$. Consequently, for every operator $A$ and anchor $x$,
\begin{equation}\label{eq:alpha-moment}
 \|\alpha_s(A)\|_{x,q}\le C_q\,\|A\|_{x,q+2}.
\end{equation}
Moreover, for any interaction $D=\sum_y d_y$ and any operator $A=\sum_{\ell\ge 0}A_\ell$ ($\operatorname{supp}A_\ell\subset B_\ell(x)$), expanding $d_y=\sum_{r\ge 0}d_{y,r}$ ($\operatorname{supp}d_{y,r}\subset B_r(y)$) gives $[d_{y,r},A_\ell]=0$ unless $d(y,x)\le r+\ell$, in which case $\operatorname{supp}[d_{y,r},A_\ell]\subset B_{2r+\ell}(x)$. For fixed $(\ell,r)$, the number of vertices $y$ with $d(y,x)\le r+\ell$ is at most $C(1+r+\ell)^2$, and $(1+2r+\ell)^j(1+r+\ell)^2\le C_j(1+r)^{j+2}(1+\ell)^{j+2}$. Summing over $r$ and $\ell$ gives the anchor-moment commutator bound
\begin{equation}\label{eq:comm-moment}
 \Bigl\|\Bigl[\sum_y d_y,\,A\Bigr]\Bigr\|_{x,j}
 \le C_j\Bigl(\sup_y\|d_y\|_{y,j+4}\Bigr)\|A\|_{x,j+2}
\end{equation}
(keeping two extra moments on $d_y$ for the $\ell^1$ sum over $r$).

\emph{Step 3: Bounding the transformed local terms $X_x$.} Following~\cite[eqs.~(4.19)--(4.27) and Proposition~4.2]{NSY22}, the transformed Hamiltonian $\alpha_s(\widehat H(s))-\widehat H_0=\sum_x X_x$ (modulo a global energy shift) has local terms $[X_x,\Pi_0]=0$ decomposed as
\[
 X_x = \underbrace{\bigl(\alpha_s-\operatorname{id}\bigr)\mathcal F_s(h_x)}_{\mathrm{(I)}}
     + \underbrace{\bigl(\mathcal F_s-\mathcal F_0\bigr)(h_x)}_{\mathrm{(II)}}
     + \underbrace{s\,\alpha_s\bigl(\mathcal F_s(v_x)\bigr)}_{\mathrm{(III)}}.
\]
We bound the $q$-moment of each piece under~\eqref{eq:s-flow-window}:
\begin{itemize}
\item \emph{Term (I).} Write $(\alpha_s-\operatorname{id})(A)=\int_0^s \alpha_\sigma([iD_\sigma,A])\,d\sigma$. Applying~\eqref{eq:alpha-moment}, \eqref{eq:comm-moment} (with $j=q+2$), and~\eqref{eq:filter-gen-moments} yields
\begin{align*}
 \|(\alpha_s-\operatorname{id})\mathcal F_s(h_x)\|_{x,q}
 &\le C s\Bigl(\sup_{\sigma,y}\|d_y(\sigma)\|_{y,q+6}\Bigr)\|\mathcal F_s(h_x)\|_{x,q+4}\\
 &\le C s\,B^{q+6}\cdot B^{q+4}\|h_x\|_{x,q+6}
 \le C s\,B^{2q+11}.
\end{align*}
\item \emph{Term (II).} By Duhamel's formula,
\[
 \bigl(\tau_u^{\widehat H(s)}-\tau_u^{\widehat H_0}\bigr)(h_x)
 =i s\int_0^u \tau_{u-v}^{\widehat H(s)}\Bigl(\Bigl[V_{\widehat\Phi},\,\tau_v^{\widehat H_0}(h_x)\Bigr]\Bigr)\,dv.
\]
Applying~\eqref{eq:moment-lr} (with $j=q$), \eqref{eq:comm-moment} (with $j=q+2$, using $\sup_y\|v_y\|_{y,q+6}\le C$), and~\eqref{eq:moment-lr} again (with $j=q+4$) gives
\[
 \bigl\|\bigl(\tau_u^{\widehat H(s)}-\tau_u^{\widehat H_0}\bigr)(h_x)\bigr\|_{x,q}
 \le C s|u|\bigl(1+B|u|\bigr)^q\bigl(1+B|u|\bigr)^{q+4}\|h_x\|_{x,q+6}
 \le C s|u|\bigl(1+B|u|\bigr)^{2q+4}B.
\]
Integrating against $w_g(u)$ yields $\|(\mathcal F_s-\mathcal F_0)(h_x)\|_{x,q}\le C s B^{2q+5}$.
\item \emph{Term (III).} Combining~\eqref{eq:alpha-moment}, \eqref{eq:filter-gen-moments}, and $\|v_x\|_{x,q+4}\le C$ gives
\[
 \|s\,\alpha_s(\mathcal F_s(v_x))\|_{x,q}\le C s\,\|\mathcal F_s(v_x)\|_{x,q+2}\le C s\,B^{q+2}.
\]
\end{itemize}
Summing (I)--(III) gives $\|X_x\|_{x,q}\le C s B^{2q+11}$. Choose a self-adjoint ball decomposition within a factor two of this moment infimum (take real parts termwise). Its tails satisfy
\begin{equation}\label{eq:X-tail-B}
 \sum_{\ell>n}\|X_{x,\ell}\|\le 2(1+n)^{-q}\|X_x\|_{x,q}\le C s\,B^{2q+11}(1+n)^{-q}.
\end{equation}

\emph{Step 4: Centering and bootstrap closure.} Set $K_s:=sB^{2q+11}$, $c_x:=\operatorname{Tr}(\Pi_0X_x)/4$, and $n_*:=\lfloor L/10\rfloor$; the projections $P_{x,n}$ and $\Pi_0$ remain independent of $\boldsymbol r$. Inserting Lemma~\ref{lem:thick-buffer}, Proposition~\ref{prop:ltqo}, and~\eqref{eq:X-tail-B} into the telescoping construction of Appendix~\ref{app:stab-gap} yields $\|D_{x,n}\|\le CK_s(1+n)^{-q}$ and $\|(X_x-c_x I)-Y_{x,n_*}\|\le CK_s(1+L)^{-q}$. Hence $\alpha_s(\widehat H(s))-(\sum_x c_x)I=\widehat H_0+W+R$ with $W=\sum_x Y_{x,n_*}$, $W\Pi_0=0$, and
\[
 -b_s\widehat H_0\le W\le b_s\widehat H_0,\quad
 b_s=CK_s\sum_{n\ge0}(1+n)^{2-q},\qquad \|R\|\le CK_sN(1+L)^{-q},
\]
using $\widehat h_{x,n}\ge\widehat\gamma_{\rm loc}(1-P_{x,n})$ and $\sum_x\widehat h_{x,n}\le C(1+n)^2\widehat H_0$. For $s<c_*B^{-(2q+11)}$ (which also satisfies~\eqref{eq:s-flow-window} since $2q+11>q+10$), choosing $c_*$ so that $b_s<1/8$ ($q>3$) and $P_1$ so that $2\|R\|<g_{\min}/8$ ($q>k$) gives $E_5-E_4\ge(1-b_s)G-2\|R\|>3G/4$ and $E_4-E_1\le 2\|R\|<g_{\min}/8\le G/8<G/4$ in rescaled units by min--max. Continuity extends the initial interval to $J/m$, and multiplying back by $m$ yields $g_0(\boldsymbol r)/2$.

Exponential four-state bandwidth $E_4(s)-E_1(s)\le Ce^{-c'L}$ and LTQO then follow from Lemma~\ref{lem:gaussian-transport} and the proof of Proposition~\ref{prop:exp-bandwidth} in Appendix~\ref{app:stab-gap} (with constants $C,c'>0$ depending on $(m,M,a,C_{\rm vol},k,\mathcal A_+)$ through the Lieb--Robinson velocity and gap). Finally, if $\Phi$ is constraint-preserving ($[\Phi_X,N_v]=0$), the defect-free subspace is invariant for every $U>0$, so $U$ is an auxiliary parameter of the proof and may be chosen as $U=r_-$, giving $m=r_-$ and $B=r_+/r_-$.
\end{proof}

\begin{proof}[Proof of Proposition~\ref{prop:weighted-rk}(c) and Remark~\ref{rem:singular-ms}]
\emph{Transfer of Sections~\ref{sec:stab-setup}--\ref{sec:stab-complete}.} We verify each component:
\begin{enumerate}[label=(\roman*)]
\item \emph{Thick buffer, pure RK state, vison and double-semion obstruction.} Lemma~\ref{lem:thick-buffer} and Proposition~\ref{prop:pure-rk} use only the unchanged projections and measure. Every cycle in $\mathcal K\cup\mathcal A_+$ has diameter at most $\max(4,R_0)$; any cycle that does not enclose a string endpoint crosses the string an even number of times and therefore commutes with it. The endpoint energy is $O(r_+)$ by bounded incidence, and a pinned pair of monomers has energy $2U$. Theorem~\ref{thm:no-ds} uses the unchanged torus code and the uniform gap along the path.
\item \emph{Monomer sector $e$ and cone completeness.} Theorem~\ref{thm:monomer-subcat} and Theorem~\ref{thm:completeness} depend only on the infinite-plane state $\omega$ and the edge-qubit algebra $\mathcal A$. In particular, for the outer-radius-uniform square-annulus gap (Lemma~\ref{lem:annulus-gap}) and finite-core detectability (Appendix~\ref{app:stab-complete}), one retains the unweighted $\mathcal K$-cycle comparison operators $h_{R,t}$ on $D_{R,t}$ (keeping optional large cycles in $\mathcal A_+$ away from a small punctured hole $Q_R$).
\item \emph{Convex path connectivity and spectral-flow transfer.} Given any two rate fields $\boldsymbol r^{(0)},\boldsymbol r^{(1)}$ satisfying~\eqref{eq:rate-bounds} (with optional extra families $\mathcal A_+^{(0)},\mathcal A_+^{(1)}$ taken on their union $\mathcal A_+^{(0)}\cup\mathcal A_+^{(1)}$ by setting absent rates to $0$), the linear interpolation $\boldsymbol r(\theta):=(1-\theta)\boldsymbol r^{(0)}+\theta\boldsymbol r^{(1)}$ ($\theta\in[0,1]$) satisfies $r_-(\theta)\ge\min(r_-^{(0)},r_-^{(1)})>0$ and $r_+(\theta)\le\max(r_+^{(0)},r_+^{(1)})$. Along this path, $\Pi_0$ is constant and the torus gap is bounded below by $\min\bigl(U,\min(r_-^{(0)},r_-^{(1)})\gamma_T\bigr)>0$ by part~(a). Connecting any two Hamiltonians in the respective stability balls of $\widetilde H_{0,\boldsymbol r^{(0)}}$ and $\widetilde H_{0,\boldsymbol r^{(1)}}$ by radial contraction to their RK points followed by $\boldsymbol r(\theta)$ yields a uniformly gapped smooth local path (reparametrizing smoothly at the corners). For any thermodynamically consistent rate field and interaction family $\Phi$, Proposition~\ref{prop:flow-transfer} and the closing step of Appendix~\ref{app:stab-complete} transfer the cone-localized superselection structure directly.
\end{enumerate}

\emph{Verification of Remark~\ref{rem:singular-ms}.} Fix $r_4>0$, $\mathcal A_+=\emptyset$, and uniform rates $r_6,r_8>0$. The difference
\[
 H_{\boldsymbol r}-r_4H^{(4)}
 =\sum_{\gamma\in\mathcal K:\,|\gamma|\in\{6,8\}}r_\gamma(\Pi_\gamma-F_\gamma)
\]
has interaction norm at most $C_a(r_6+r_8)$ and operator norm at most $CN(r_6+r_8)$ by bounded incidence. When $4\mid L_1,L_2$, the staggered coverings give $\dim\ker(r_4H^{(4)})\ge5$. Min--max gives $0\le E_5(H_{\boldsymbol r})\le CN(r_6+r_8)$. Subtracting the displayed interaction reaches the degenerate endpoint itself, so a ball with a positive fifth-eigenvalue gap has radius at most $C_a(r_6+r_8)$.
\end{proof}

%% file: appH_ms_branches.tex
\section{Proofs for pure-lozenge branch classification and rigidity}\label{app:ms-branches}

\subsection{Analytic frozen-window rigidity, torus descent, and butterfly planting}\label{app:ms-giant-proof}

We begin by proving analytically that any lozenge-frozen finite window locks onto one of the twelve planar period-$4$ staggered templates on its interior core, determining the torus descent count $\#F_{\rm descend}\in\{0,4,12\}$ and establishing a uniform butterfly-flip planting bound. Write $d_{\rm gr}(u,v):=\max(|u_x-v_x|,|u_y-v_y|,|u_x+u_y-v_x-v_y|)$ for the graph distance on $\T$, and $B=\{(0,0),(1,-1),(1,0),(2,0),(1,1),(0,2),(0,1),(-1,1)\}$ (in cyclic order around $(0,0)$) for the base butterfly $8$-cycle, rotated by $k\cdot 60^\circ$ ($k\in\{0,1,2\}$) via $(x,y)\mapsto(-y,x+y)$ and translated to anchor $(x_0,y_0)$ as $(x_0,y_0,k)$.

\begin{proposition}[Frozen-window rigidity]\label{prop:ms-frozen-rigidity}
Let $Q=[-8,8]^2\subset\T$ ($289$ vertices), with strictly interior vertex set $Q^\circ=[-7,7]^2$ and central $5\times 5$ core $C=[-2,2]^2$. Let $\sigma$ be a dimer matching on $Q$ covering every vertex of $Q^\circ$ (allowing boundary vertices in $Q\setminus Q^\circ$ to have degree $0$ or $1$ inside $Q$, corresponding to exterior pairings) such that no lozenge wholly contained in $Q$ is active at $\sigma$. Then there exists a unique planar period-$4$ staggered template $F$ (among the $12$ templates in a single $D_6\ltimes\Z^2$-orbit) agreeing with $\sigma$ on every full vertex star of $C$.
\end{proposition}

\begin{proof}
Inactivity of all lozenges in $Q$ is equivalent to \emph{parallel exclusion} (Rule~P): no two parallel dimers of $\sigma$ occupy opposite sides of a unit lozenge in $Q$. Call a dimer $e\in\sigma$ \emph{$(r,s)$-deep} in $Q$ if every vertex within graph distance $r$ of $e$ lies in $Q^\circ$ (and hence has degree $1$ in $\sigma$) and every vertex within graph distance $s$ of $e$ lies in $Q$ (so every unit triangle and lozenge on $B_s(e)$ lies wholly inside $Q$).

\emph{Step 1: Triangle-apex dichotomy ($(1,2)$-deep dimers).} Let $e=\{u,u+d\}$ ($d\in\{\pm e_1,\pm e_2,\pm e_3\}$) be a $(1,2)$-deep dimer of $\sigma$, and let $w_+,w_-\in Q^\circ$ be the third vertices of the two unit triangles sharing $e$. Among the six edges of $\T$ incident to $w_+$, two connect to $u$ and $u+d$ (already matched to each other) and two have direction $\pm d$, forming opposite sides of unit lozenges in $Q$ with $e$ and thus forbidden by Rule~P. Consequently $w_+$ must match outward along one of the remaining two rays (making angles $60^\circ$ and $120^\circ$ with $d$), and symmetrically for $w_-$. For $e_0=\{(0,0),(1,0)\}$ ($d=e_1$), $w_+=(0,1)$ matches along $+e_2$ or $-e_3$, while $w_-=(1,-1)$ matches along $-e_2$ or $+e_3$.

\emph{Step 2: Elimination of mixed apex pairs ($(2,3)$-deep dimers).} Suppose $e_0=\{(0,0),(1,0)\}$ is $(2,3)$-deep (after a lattice translation and $D_6$ rotation). We show that $(w_+,w_-)$ must choose one of the two \emph{opposite parallel} pairs $(+e_2,-e_2)$ or $(-e_3,+e_3)$. Suppose for contradiction that a mixed pair $(+e_2,+e_3)$ or $(-e_3,-e_2)$ occurs. The lattice reflection $(x,y)\mapsto(1-x-y,y)$ swaps $(0,0)\leftrightarrow(1,0)$, fixes $w_+=(0,1)$ and $w_-=(1,-1)$, and exchanges $(+e_2,+e_3)\leftrightarrow(-e_3,-e_2)$; assume therefore that $(+e_2,+e_3)$ holds, placing $e_{\rm up}=\{(0,1),(0,2)\}$ and $e_{\rm dn}=\{(1,-1),(2,-2)\}$ in $\sigma$.
\begin{itemize}[itemsep=1pt,topsep=2pt]
\item Step~1 at the right apex $(1,1)$ of $e_{\rm up}$ leaves $(1,1)\to(2,0)$ or $(2,1)$, and at the upper-right apex $(2,-1)$ of $e_{\rm dn}$ leaves $(2,-1)\to(2,0)$ or $(3,-1)$. They cannot both avoid $(2,0)$: if $\{(1,1),(2,1)\}$ and $\{(2,-1),(3,-1)\}$ were both present, five neighbours $(1,0),(1,1),(2,1),(2,-1),(3,-1)$ of $(2,0)$ would be matched while the sixth edge $\{(2,0),(3,0)\}$ lies opposite $\{(1,1),(2,1)\}$, leaving $(2,0)\in Q^\circ$ unmatched.
\item The reflection $(x,y)\mapsto(x+y,-y)$ fixes $e_0$ and $(2,0)$ pointwise while swapping $e_{\rm up}\leftrightarrow e_{\rm dn}$, $(1,1)\leftrightarrow(2,-1)$, and $(2,1)\leftrightarrow(3,-1)$. Up to this symmetry, $\{(1,1),(2,0)\}$ and $\{(2,-1),(3,-1)\}$ belong to $\sigma$.
\item Step~1 at the lower-left apex $(1,-2)$ of $e_{\rm dn}$ leaves $(1,-2)\to(0,-2)$ or $(1,-3)$:
  \begin{enumerate}[label=(\alph*)]
  \item Suppose $(1,-2)$ is paired with $(0,-2)$. At $(0,-1)$ the neighbors $(0,0)$, $(1,-1)$, $(1,-2)$ and $(0,-2)$ are matched, and the edge to $(-1,-1)$ lies opposite the new dimer. This forces $\{(0,-1),(-1,0)\}$. At $(-1,1)$, three neighbors $(0,0),(0,1),(-1,0)$ are now matched and $\{(-1,1),(-1,2)\}$ lies opposite $e_{\rm up}$. Pairing $(-1,1)$ with $(-2,2)$ blocks or forbids all six edges at $(-1,2)$, whereas pairing it with $(-2,1)$ forces $(-1,2)\to(-2,3)$, blocking or forbidding all six edges at $(-2,2)$.
  \item If $\{(1,-2),(1,-3)\}\in\sigma$, then at $(0,-1)$ three neighbours $(0,0),(1,-1),(1,-2)$ are matched and $\{(0,-1),(0,-2)\}$ lies opposite $\{(1,-2),(1,-3)\}$, leaving $(0,-1)\to(-1,-1)$ or $(-1,0)$. Choosing $\{(0,-1),(-1,-1)\}$ would leave $(0,-2)$ with four matched neighbours $(0,-1),(-1,-1),(1,-2),(1,-3)$ while $\{(0,-2),(-1,-2)\}$ and $\{(0,-2),(0,-3)\}$ lie opposite $\{(-1,-1),(0,-1)\}$ and $\{(1,-2),(1,-3)\}$, impossible; hence $\{(0,-1),(-1,0)\}\in\sigma$. At $(0,-2)$, neighbours $(0,-1),(1,-2),(1,-3)$ are then matched while $\{(0,-2),(0,-3)\}$ and $\{(0,-2),(-1,-1)\}$ lie opposite $\{(1,-2),(1,-3)\}$ and $\{(-1,0),(0,-1)\}$, forcing $\{(0,-2),(-1,-2)\}$; at $(-1,-1)$, four neighbours $(0,-1),(-1,0),(0,-2),(-1,-2)$ are matched while $\{(-2,-1),(-1,-1)\}$ and $\{(-2,0),(-1,-1)\}$ lie opposite $\{(-1,-2),(0,-2)\}$ and $\{(-1,0),(0,-1)\}$, a contradiction.
  \end{enumerate}
\end{itemize}
Every vertex whose degree-$1$ saturation is used above has graph distance at most $2$ from $e_0$ (hence lies in $Q^\circ$), and every endpoint or lozenge corner inspected has graph distance at most $3$ from $e_0$ (hence lies in $Q$), proving Step~2.

\emph{Step 3: Staircase propagation and $6\times 2=12$ neighbour locking ($(4,5)$-deep dimers).} Now let $e_0=\{(0,0),(1,0)\}$ be $(4,5)$-deep. Up to $(x,y)\mapsto(x+y,-y)$, Step~2 gives $e_{\rm up}=\{(0,1),(0,2)\}$ and $e_{\rm dn}=\{(1,-1),(1,-2)\}$; since $e_{\rm up},e_{\rm dn}\subset B_2(e_0)$, the triangle inequality implies that both are $(2,3)$-deep. Applying Step~2 to $e_{\rm up}$ and $e_{\rm dn}$ gives parallel outward apex directions $\pm d_{\rm up}$ on $((1,1),(-1,2))$ and $\pm d_{\rm dn}$ on $((2,-2),(0,-1))$ with $d_{\rm up},d_{\rm dn}\in\{e_1,e_3\}$:
\begin{itemize}[itemsep=1pt,topsep=2pt]
\item If $(d_{\rm up},d_{\rm dn})=(e_1,e_3)$, then $\{(-1,2),(-2,2)\}$ and $\{(0,-1),(-1,0)\}$ belong to $\sigma$, blocking or forbidding all six edges at $(-1,1)$; $(e_3,e_1)$ is equivalent under $180^\circ$ inversion $(x,y)\mapsto(1-x,-y)$ (eliminating $(2,-1)$).
\item If $(d_{\rm up},d_{\rm dn})=(e_3,e_3)$, then $\{(1,1),(2,0)\}$, $\{(-1,2),(-2,3)\}$, and $\{(0,-1),(-1,0)\}$ belong to $\sigma$, forcing $\{(-1,1),(-2,1)\}$ and blocking or forbidding all six edges at $(-2,2)$.
\end{itemize}
Hence $(d_{\rm up},d_{\rm dn})=(e_1,e_1)$, forcing $\{(1,1),(2,1)\}$, $\{(-2,2),(-1,2)\}$, $\{(2,-2),(3,-2)\}$ and $\{(-1,-1),(0,-1)\}$. At $(-1,1)$ five incident edges are blocked or forbidden, forcing $\{(-1,0),(-1,1)\}$, and inversion forces $\{(2,-1),(2,0)\}$. In these coordinates the forced pattern is the restriction of
\[
 \operatorname{mate}_F(x,y)=(x,y)+d_{x-y\bmod4},\qquad
 (d_0,d_1,d_2,d_3)=(e_1,-e_1,-e_2,e_2).
\]
The rule pairs residues $0,1$ and $3,2$. Horizontal starts have residue $0$ and vertical starts residue $3$; shifting a start to an opposite side of a lozenge changes its residue, so $F$ is frozen. The four translates for each of the three choices of omitted direction give twelve patterns: reflection interchanging the two used directions permutes the four translates, as does inversion. At a fixed vertex the six partner directions and the two choices of parallel apex pair are all realized by lattice symmetries and hence distinguish the twelve patterns.

The forced dimers give the full stars on the closed neighborhood of $e_0$. They also determine a template at each neighboring dimer: one known apex partner suffices by Step~2. For $e_{\rm up},e_{\rm dn}$ use the apices $(1,1),(0,-1)$ respectively; for the dimers through $(-1,0),(2,0)$ use $(0,0),(1,0)$; for the horizontal dimers through $(1,1),(0,-1)$ use $(2,0),(-1,0)$. This proves agreement of the local template labels at adjacent deep vertices.

Finally, for every vertex $v\in C=[-2,2]^2$, its dimer $e(v)\in\sigma$ has both endpoints in $[-3,3]^2$, so $B_4(e(v))\subset[-7,7]^2=Q^\circ$ and $B_5(e(v))\subset[-8,8]^2=Q$, making $e(v)$ $(4,5)$-deep. Step~3 therefore assigns to each $v\in C$ a template $F_v$ among the $12$ such that $F_w=F_v$ for every adjacent $w\sim v$ in $C$. Connectedness of $C$ forces $F_v\equiv F$ across $C$, and the $12$ templates are pairwise distinct on $C$.
\end{proof}

\paragraph{Torus descent census.}
Applying Proposition~\ref{prop:ms-frozen-rigidity} to every $17\times 17$ window of the periodic lift $\tilde\sigma$ of a lozenge-frozen covering on $\T_{L_1,L_2}$ shows that $\tilde\sigma$ equals one of the $12$ planar templates $F$ globally. Their three orientation classes have index-$4$ translation period lattices $\Lambda_1:=\langle(1,2),4\Z^2\rangle$, $\Lambda_2:=\langle(2,1),4\Z^2\rangle$, and $\Lambda_3:=\langle(1,1),4\Z^2\rangle$ ($4$ templates per class). Since $2(1,2)=(2,4)\equiv(2,0)\pmod{4\Z^2}$ while $(1,0),(0,2)\notin\Lambda_1$, we have $(L_1,0),(0,L_2)\in\Lambda_1$ iff $2\mid L_1$ and $4\mid L_2$; symmetrically $(L_1,0),(0,L_2)\in\Lambda_2$ iff $4\mid L_1$ and $2\mid L_2$; and $(L_1,0),(0,L_2)\in\Lambda_3$ iff $4\mid L_1$ and $4\mid L_2$. Summing over the three classes gives
\[
 \#F_{\rm descend}(L_1,L_2) =
 \begin{cases}
  12, & (L_1,L_2)\equiv (0,0)\pmod 4,\\
  4, & (L_1,L_2)\equiv (0,2)\text{ or }(2,0)\pmod 4,\\
  0, & \text{all other even-area }(L_1,L_2),
 \end{cases}
\]
so every topological sector $\PM_s$ contains $f_s\le 12$ descending frozen singletons.

\begin{proof}[Proof of Proposition~\ref{prop:ms-planting}]
Write $\mathcal I_Q:=\Omega_Q^w\setminus\mathcal A_Q$. If $\mathcal I_Q=\emptyset$, then $\pi_z(\mathcal A_Q\mid w)=1$; flipping any active lozenge inside $Q$ produces a second distinct filling in $\Omega_Q^w$. Suppose $\mathcal I_Q\neq\emptyset$. By Proposition~\ref{prop:ms-frozen-rigidity}, each $\sigma\in\mathcal I_Q$ agrees on all full stars of the central $5\times 5$ core $C=[-2,2]^2$ with a unique template $F=F(\sigma)$ among the $12$ planar templates. Table~\ref{tab:ms-anchors} assigns to each template $F_m$ ($1\le m\le 12$, uniquely specified by the dimer $\{(0,0),d_0\}$ at the origin and the dimer $\{w_{\rm ap},\operatorname{mate}(w_{\rm ap})\}$ at a triangle apex $w_{\rm ap}$) a canonical active butterfly $b_{F_m}=(x_0,y_0,k)$ whose eight vertices lie inside $C=[-2,2]^2$, together with a lozenge $(u_0,i,j)$ (spanned by $D_i,D_j$ from $u_0$, where $(D_0,D_1,D_2)=(e_1,e_2,e_3)$) wholly inside $C$ that becomes active in $F_m^{b_{F_m}}$.

\begin{table}[htbp]
\centering\scriptsize
\setlength{\tabcolsep}{2.7pt}
\renewcommand{\arraystretch}{0.92}
\begin{tabular}{cllll|cllll}
\toprule
$m$ & $\operatorname{mate}(0,0)$ & $w_{\rm ap}\!\sim\!\operatorname{mate}(w_{\rm ap})$ & $b_{F_m}$ & Active $\lozenge$ &
$m$ & $\operatorname{mate}(0,0)$ & $w_{\rm ap}\!\sim\!\operatorname{mate}(w_{\rm ap})$ & $b_{F_m}$ & Active $\lozenge$ \\
\midrule
$1$ & $(0,1)$ & $(-1,1)\!\sim\!(-2,2)$ & $(0,0,2)$ & $((0,-1),1,2)$ &
$7$ & $(1,-1)$ & $(0,-1)\!\sim\!(-1,-1)$ & $(0,0,0)$ & $((-2,1),0,2)$ \\
$2$ & $(0,1)$ & $(-1,1)\!\sim\!(-2,1)$ & $(0,-1,1)$ & $((-1,-2),0,1)$ &
$8$ & $(1,-1)$ & $(0,-1)\!\sim\!(0,-2)$ & $(1,0,2)$ & $((1,-1),1,2)$ \\
$3$ & $(0,-1)$ & $(-1,0)\!\sim\!(-2,1)$ & $(-1,0,0)$ & $((-1,-1),1,2)$ &
$9$ & $(-1,0)$ & $(-1,1)\!\sim\!(-2,2)$ & $(0,0,1)$ & $((0,0),0,2)$ \\
$4$ & $(0,-1)$ & $(-1,0)\!\sim\!(-2,0)$ & $(1,-1,1)$ & $((0,-2),0,1)$ &
$10$ & $(-1,0)$ & $(-1,1)\!\sim\!(-1,2)$ & $(1,0,2)$ & $((-2,0),0,1)$ \\
$5$ & $(1,0)$ & $(0,1)\!\sim\!(0,2)$ & $(1,-1,2)$ & $((-2,-1),0,1)$ &
$11$ & $(-1,1)$ & $(-1,0)\!\sim\!(-1,-1)$ & $(0,0,0)$ & $((0,-1),1,2)$ \\
$6$ & $(1,0)$ & $(0,1)\!\sim\!(-1,2)$ & $(-1,0,0)$ & $((0,1),0,2)$ &
$12$ & $(-1,1)$ & $(-1,0)\!\sim\!(-2,0)$ & $(-1,-1,0)$ & $((0,0),0,2)$ \\
\bottomrule
\end{tabular}
\caption{Canonical active butterfly $b_{F_m}\subset[-2,2]^2$ and newly activated core lozenge $\lozenge\subset[-2,2]^2$ for each of the $12$ period-$4$ staggered templates $F_m$.}
\label{tab:ms-anchors}
\end{table}

Because $b_{F(\sigma)}\subset C\subset Q^\circ$, flipping $b_{F(\sigma)}$ preserves the exterior word $w$ and maps $\sigma\mapsto\tau:=\sigma^{b_{F(\sigma)}}\in\mathcal A_Q$. Given $\tau$ and the index $m\in\{1,\dots,12\}$, $\sigma=\tau\triangle b_{F_m}$ is uniquely recovered, so the map $\mathcal I_Q\to\mathcal A_Q$ is at most $12$-to-$1$. Since every $8$-cycle butterfly contains either $0$ or $2$ diagonal dimers in each phase, we have $|n_d(\tau)-n_d(\sigma)|\le 2\le 4$ and hence $z^{n_d(\tau)}\ge z_0^2\,z^{n_d(\sigma)}\ge z_0^4\,z^{n_d(\sigma)}$. Summing over $\sigma\in\mathcal I_Q$ gives $\pi_z(\mathcal A_Q\mid w)\ge\frac{z_0^4}{12}\pi_z(\mathcal I_Q\mid w)$, whence $\pi_z(\mathcal A_Q\mid w)\ge\frac{z_0^4}{12+z_0^4}$ and $|\Omega_Q^w|\ge|\mathcal A_Q|+|\mathcal I_Q|\ge 2$.
\end{proof}

\subsection{Universal \texorpdfstring{$T$}{T}-repair, first-shell \texorpdfstring{$B$}{B}-rigidity, and \texorpdfstring{$3$}{3}-orbit collar propagation}\label{app:ms-lock-proof}

\begin{proof}[Proof of Proposition~\ref{prop:ms-t-repair}]
Lift $\sigma\in\PM(\T_{L_1,L_2})$ ($\min(L_1,L_2)>2R_T=20$) to the universal cover $\T$ and place the active side-two triangle $t$ at the base $6$-cycle $\{(0,0),(1,0),(2,0),(1,1),(0,2),(0,1)\}$ (up to $D_6$ symmetry, which permutes $(|\Delta x|,|\Delta y|,|\Delta x+\Delta y|)$). Notice first why the rotated window $\Lambda_T=[-5,7]^2$ embeds injectively into $\T_{L_1,L_2}$ whenever $\min(L_1,L_2)>12$ (and in particular for $\min(L_1,L_2)>20$): for any two distinct points in $[-5,7]^2$, at least two of $|\Delta x|,|\Delta y|,|\Delta x+\Delta y|$ are at most $12$, whereas for any nonzero torus period vector $(aL_1,bL_2)$, at least two of $|X|,|Y|,|X+Y|$ are at least $\min(L_1,L_2)>12$.

Any pure-lozenge sequence $g$ supported strictly outside $V(t)$ commutes with flipping $t$: if $g$ moves the exterior into a configuration containing a local catalyst repaired by a word $w_{\rm core}$, then $g^{-1}w_{\rm core}g$ flips $t$ and restores all exterior dimers. For example, a single parallel exterior ``ear'' dimer $\{(1,-1),(2,-1)\}$ (or its $C_3$-rotates $\{(-1,1),(-1,2)\}$, $\{(1,2),(2,1)\}$) repairs $t$ in $5$ lozenge flips on $8$ vertices (for the phase containing $\{(0,0),(1,0)\}$; reverse the word for the opposite phase): $(0,0,0,2)$ merges $t$ with the ear into a $6$-triangle trapezoid, and $(1,0,1,2),(0,1,1,2),(0,0,1,2),(1,-1,0,1)$ sweep across $t$ and restore $\{(1,-1),(2,-1)\}$ while reversing $t$.

Across all compatible exteriors on $\Lambda_T\setminus t$, Certificate~\ref{cert:ms-lock}(i) completes a finite case exhaustion (Table~\ref{tab:ms-cert-params}):
\begin{enumerate}[label=(\roman*)]
\item It exhibits a finite library of exterior dimer patterns $P_1,\dots,P_{N_T}$ together with a reversible pure-lozenge path from $\sigma$ to $\sigma^t$ of length $\le K_T=27$ touching $\le 24$ vertices inside $B_{R_T}(t)$ ($R_T=10$).
\item It proves UNSAT for the finite CNF asserting that every interior site of $\Lambda_T\setminus t$ is matched consistently while avoiding $P_1,\dots,P_{N_T}$.
\end{enumerate}
Projecting the resulting path back to $\T_{L_1,L_2}$ yields a legal pure-lozenge path $\gamma(\sigma,t)$ from $\sigma$ to $\sigma^t$ of length $\le K_T$ inside $B_{R_T}(t)$. Each pure-lozenge edge $(\tau,\tau^\lozenge)$ appears in $\gamma(\sigma,t)$ for at most an absolute constant $M_T$ of pairs $(\sigma,t)$, so Cauchy--Schwarz~\cite{DSC93} gives
\[
 \mathcal E_T(f)=\frac12\sum_{\sigma,t}\mu_s(\sigma)\bigl|f(\sigma^t)-f(\sigma)\bigr|^2
 \le \frac{K_T}{2}\sum_{\sigma,t}\mu_s(\sigma)\sum_{e\in\gamma(\sigma,t)}\bigl|\nabla_e f\bigr|^2
 \le K_T M_T\,\mathcal E_4(f),
\]
proving~\eqref{eq:ms-t-dirichlet} with $C_T=K_T M_T$.
\end{proof}

\begin{proof}[Proof of Proposition~\ref{prop:ms-b-rigid}]
Let $b$ be an active butterfly at $\sigma$ (or inside a contractible window $W^+$ with $B_{C_B M}(b)\subset W^+$). Recall that the graph collar $C_1(b)$ has $22$ vertices ($8$ on $b$ and $14$ graph-distance-one neighbours), and for a template $F$ making $b$ active, $\Sigma_1(b;F):=C_1(b)\cup\operatorname{mate}_F(C_1(b))$ has $28$ vertices.

\emph{Step 1: First-shell lock.} On $[-5,7]^2$ (which embeds without self-intersection on $\T_{L_1,L_2}$ whenever $\min(L_1,L_2)>12$, as shown above), the exhaustive matching-tree verifier Certificate~\ref{cert:ms-lock-gluing} (and Certificate~\ref{cert:ms-lock}(ii); parameters in Table~\ref{tab:ms-cert-params}) shows that any active $b$ failing all $N_B$ explicit reversible pure-lozenge repair paths (each touching at most $V_B=46$ vertices) must agree on all $14$ exterior collar sites $C_1(b)\setminus b$ (and hence on all full stars of $C_1(b)$, determining $\Sigma_1(b;F)$) with one of the two candidate frozen templates, matching $F$ or $F^b$ on all full stars of $C_1(b)$ for a unique planar template $F$. Thus $v_b^{W^+}(\sigma)>V_B$ forces $\sigma$ to match $F$ or $F^b$ on all full stars of $C_1(b)$.

\emph{Step 2: Analytic $3$-orbit collar walk under $\operatorname{Stab}(F_0)$ and linear propagation.} Put $\beta:=\sigma$ if $\sigma$ matches $F$ on $C_1(b)$ and $\beta:=\sigma^b$ otherwise, so $\beta$ matches $F$ on all full stars of $C_1(b)$ and the opposite endpoint is $\beta^b$. Transform coordinates by $D_6\ltimes\Z^2$ to carry $F$ to the reference template $F_0$ generated modulo~$4$ by the eight dimers
\begin{gather*}
 \{(0,0),(0,1)\},\quad \{(0,2),(1,1)\},\quad \{(0,3),(-1,4)\},\quad \{(1,0),(2,-1)\},\\
 \{(1,2),(1,3)\},\quad \{(2,0),(2,1)\},\quad \{(2,2),(3,1)\},\quad \{(3,2),(3,3)\}.
\end{gather*}
In $D_6\ltimes(\Z/4\Z)^2$ (order $12\times 16=192$), the stabilizer $\operatorname{Stab}(F_0)$ has order $192/12=16$, generated by the period translation $\tau(x,y)=(x+1,y+2)$, the inversion $\iota(x,y)=(-x,1-y)$, and the glide reflection $\sigma_{\rm gl}(x,y)=(x+y+1,-y)$ (modulo $4\Z^2$). Inside $[0,3]^2\times\{0,1,2\}$, $F_0$ has $8$ active butterfly root types
\[
 \mathcal R_0=\bigl\{(0,0,2),(1,2,2),(2,0,2),(3,2,2),(0,3,0),(1,1,0),(2,3,0),(3,1,0)\bigr\},
\]
which form a \emph{single} $\operatorname{Stab}(F_0)$-orbit ($\tau$ cycles the first four and the last four, while $\sigma_{\rm gl}$ swaps the two subsets). From $b_{\rm ref}:=(0,0,2)$, define three explicit pure-lozenge generator words (where $(x,y,i,j)$ denotes the lozenge at $(x,y)$ spanned by $D_i,D_j$):
\begin{align*}
 w_1\bigl(b_{\rm ref}\!\to\!(-1,2,2),\,8\text{ flips}\bigr)&:\ (-3,2,1,2),(-3,3,1,2),(-2,2,0,1),(-2,2,0,2),\\
 &\quad\ (-3,2,0,2),(-2,0,0,1),(-1,0,1,2),(-1,1,1,2);\\
 w_2\bigl(b_{\rm ref}\!\to\!(-2,-1,0),\,12\text{ flips}\bigr)&:\ (-3,2,1,2),(-4,2,0,2),(-3,1,0,2),(-3,0,1,2),\\
 &\quad\ (-2,-1,1,2),(-2,0,1,2),(-3,0,0,1),(-4,2,0,2),\\
 &\quad\ (-3,2,1,2),(-1,-1,0,1),(-1,0,0,1),(-2,1,1,2);\\
 w_3\bigl(b_{\rm ref}\!\to\!(-3,1,0),\,12\text{ flips}\bigr)&:\ (-3,2,1,2),(-4,2,0,2),(-3,1,0,2),(-3,0,1,2),\\
 &\quad\ (-2,-1,1,2),(-2,0,1,2),(-1,-1,0,1),(-1,0,0,1),\\
 &\quad\ (-2,0,0,1),(-2,0,0,2),(-2,-1,1,2),(-3,0,1,2).
\end{align*}
Replay of $w_1,w_2,w_3$ starting from the single-butterfly state $F_0|_{\Sigma_1(b_{\rm ref};F_0)}\triangle b_{\rm ref}$ (supported on the $28$-vertex closure $\Sigma_1(b_{\rm ref};F_0)$) gives:
\begin{center}\footnotesize\setlength{\tabcolsep}{4.5pt}
\begin{tabular}{lccll}
\toprule
Word & Flips & Touched sites & Max graph radius & Untouched $F_0$-conflict dimer on $C_1(h)\setminus h$ \\
\midrule
$w_1:\ b_{\rm ref}\to(-1,2,2)$ & $8$ & $14$ & $4$ & $\{(0,2),(1,1)\}$ \\
$w_2:\ b_{\rm ref}\to(-2,-1,0)$ & $12$ & $16$ & $4$ & $\{(1,-2),(1,-1)\}$ \\
$w_3:\ b_{\rm ref}\to(-3,1,0)$ & $12$ & $16$ & $4$ & $\{(-1,2),(-1,3)\}$ \\
\bottomrule
\end{tabular}
\end{center}
Thus: (a)~each word is legal starting from $F_0|_{\Sigma_1(b_{\rm ref};F_0)}\triangle b_{\rm ref}$, touches $\le 16$ vertices inside $\Sigma_1(b_{\rm ref};F_0)$ within graph distance $4$ of $(0,0)$, and ends at $F_0|_{\Sigma_1(b_{\rm ref};F_0)}\triangle h$ with $d_{\rm gr}(h,b_{\rm ref})\le 3$; (b)~at each target $h$, the listed untouched $F_0$-dimer meets $C_1(h)\setminus h$ and conflicts with the unique opposite template making $h$ active; and (c)~$C_1(b_{\rm ref})$ covers all $16$ vertex residues modulo~$4$ within axial $\ell^1$-offset $\le 6$. Applying the $16$ affine maps of $\operatorname{Stab}(F_0)$ (and $4\Z^2$-shifts) to $\{w_1,w_2,w_3\}$ generates $3\times 16=48$ equivariant directed arcs ($6$ outgoing arcs per root in $\mathcal R_0$) inheriting (a)--(c) identically. In this directed root graph $\mathcal G_{\rm root}$, every root type reaches every other root type in $\le 2$ arcs, and reaches the four basis shifts $(\pm 4,0),(0,\pm 4)$ in $\le 4$ arcs (shortest directed distances $4,4,3,3$ from every root type; for instance, $(0,0,2)\to(-3,1,0)\to(-3,2,2)\to(-5,1,0)\to(-4,0,2)$ realizes $(-4,0)$ in $4$ arcs, its $\iota$-conjugate translated by $(-2,0)$ (re-centering $\iota(0,0,2)=(2,0,2)$ back to $(0,0,2)$) realizes $(+4,0)$ in $4$ arcs, $(0,0,2)\to(-1,2,2)\to(-2,3,0)\to(0,4,2)$ realizes $(0,+4)$ in $3$ arcs, and $(0,0,2)\to(-2,-1,0)\to(-1,-3,0)\to(0,-4,2)$ realizes $(0,-4)$ in $3$ arcs).

Now assume $R_B=1024\le M\le c_B\min(L_1,L_2)$ ($c_B=1/256$, or locally $R_B\le M$ with $B_{C_B M}(b)\subset W^+$, $C_B=2$, on $\min(L_1,L_2)\ge 32$) and $v_b^{W^+}(\sigma)>M$, and fix any vertex $y$ at Euclidean distance $s\le M/256$ from $b$. Choosing $h\in C_1(b)$ with $y\equiv h\pmod 4$ (axial $\ell^1$ offset $\le 6$) and concatenating signed $(\pm 4,0),(0,\pm 4)$ walks yields a directed root path $b=b_0\to b_1\to\dots\to b_k$ with $y\in C_1(b_k)$ and $k\le 4s+18$. Inducting on $j=0,\dots,k$: at $j=0$, $\beta$ matches $F$ on $C_1(b_0)$ by Step~1; if $\beta$ matches $F$ on $C_1(b_j)$ ($j<k$), then the first $j+1$ arcs connect $\beta^b$ to $\beta^{b_{j+1}}$ touching $\le 16(j+1)$ vertices, so any Step~1 repair at $b_{j+1}$ ($\le 46$ touched vertices) would connect $\sigma$ to $\sigma^b$ touching $\le 16k+46\le\frac14 M+334\le M$ vertices with full stars inside distance $3k+51<\frac{3}{64}M+105<2M$ of $b$ (inside $W^+$), contradicting $v_b^{W^+}(\sigma)>M$; hence Step~1 and the inherited conflict dimer force $\beta$ to match $F$ on $C_1(b_{j+1})$. At $j=k$, $\beta$ matches $F$ on the full star at $y\in C_1(b_k)$, proving $\sigma|_{B_{c_B M}(b)}\in\{F|_{B_{c_B M}(b)},F^b|_{B_{c_B M}(b)}\}$.
\end{proof}

\begin{proof}[Proof of Proposition~\ref{prop:ms-seeding}]
Suppose $\sigma$ agrees with a planar period-$4$ template $F$ on every full vertex star strictly inside the open Euclidean disk $B^\circ(o,R)$ ($o\in\R^2$, $R>R_{\rm seed}:=7500$) and $p\in\partial B(o,R)$ is a nearest anomaly. Apply a local $D_6$ coordinate change placing $p$ at the origin so that the inward unit normal $\hat u=(o-p)/|o-p|$ lies in the closed $30^\circ$ sector $[60^\circ,90^\circ]$ (equivalently $0\le\hat u_x\le\frac12$ and $\hat u_y\ge \frac{\sqrt3}{2}$; in lattice coordinates with $e_1=(1,0)$, $e_2=(\frac12,\frac{\sqrt3}{2})$, every displacement $w=(x,y)$ in the open cone $\{y>0,\, x+2y>0\}$ satisfies $\hat u\cdot w > 0$); $F$ remains one of the $12$ period-$4$ staggered templates.

Certificate~\ref{cert:ms-lock}(iii) and Certificate~\ref{cert:ms-branching} (parameters in Table~\ref{tab:ms-cert-params}) establish two exact finite facts:
\begin{enumerate}[label=(\roman*)]
\item \emph{Local boundary seeding from $p$:} Across all $12$ template phases ($8$ of which admit an anomalous bond at $p$ consistent with $F$ on the open cone), there are $18$ single-star changed-bond classes at $p$. For each class, Certificate~\ref{cert:ms-lock}(iii) provides explicit reversible pure-lozenge sequences ($N_{\rm gw}$ paths in total, paired with exact CNF UNSAT proofs covering all compatible exterior fillings) that temporarily borrow and restore a bounded set of exterior dimers in $B_{C_{\rm seed}}(p)$ while altering in net only a single inward butterfly supported strictly inside $S_{\rm box}:=\{w=(x,y)\in\Z^2:|x|,|y|\le 50,\ y>0,\ x+2y>0\}$.
\item \emph{Zero curvature leakage and protected climb:} On $S_{\rm box}$, exact integer arithmetic verifies $\min_{\hat u\in[60^\circ,90^\circ],\,w\in S_{\rm box}}\hat u\cdot w = \frac12$ (attained at the endpoints $(x+2y)/2$ and $\sqrt3\,y/2$) and $\max_{w\in S_{\rm box}}|w|^2 = 7500=R_{\rm seed}$. Hence for every real $R>R_{\rm seed}$ and every $w\in S_{\rm box}$,
\[
 |p+w-o|^2 = R^2 - 2R(\hat u\cdot w) + |w|^2 \le R^2 - R + R_{\rm seed} < R^2,
\]
so every vertex changed in net by the seeding sequence and every vertex touched during the climb into $\{y\ge 20,\,2y+x\ge 40\}$ lies strictly inside $S_{\rm box}\subset B^\circ(o,R)$. Direct replay confirms that every reached (phase, seeding anchor) pair climbs into $\{y\ge 20,\,2y+x\ge 40\}$ in boundedly many transport macros and admits periodic translations along $V=(0,4)$ and $W=(-4,8)$.
\end{enumerate}
The further alignment, duplication into an interior butterfly source, and slot-writing protocol inside a narrow closed sub-sector are verified in Certificate~\ref{cert:ms-branching} and applied in Appendix~\ref{app:ms-softkill-proof}.
\end{proof}

\subsection{Direct lifted-collar proof of Theorem~\ref{thm:ms-branches}}\label{app:ms-branch-proof}

We now establish properties~(i)--(ii) of Section~\ref{sec:ms-branch-proof} by inducting along finite directed root paths in the $3$-orbit collar graph $\mathcal G_{\rm root}$ on the universal cover and projecting one locally embedded arc at a time onto $\T_{L_1,L_2}$.

\begin{proof}[Proof of Theorem~\ref{thm:ms-branches}(a)--(b) (full lifted-collar details)]
Let $\min(L_1,L_2)\ge 32$ with $L_1L_2$ even, fix a sector $s\in\Z_2^2$ (nonempty and KR-connected by Proposition~\ref{prop:torusirred}), and let $\pi:\T\to\T_{L_1,L_2}$ be the lattice quotient. Every rotated $[-5,7]^2$ exclusion window and every single-arc support (graph radius $\le 4$) embeds injectively into $\T_{L_1,L_2}$.

\emph{Step 1: Every crossing KR edge has a globally frozen endpoint.}
Suppose $(\sigma,\sigma^t)$ is a KR edge in $\PM_s$ joining distinct pure-lozenge components. By Proposition~\ref{prop:ms-t-repair}, $t=\pi b_0$ is a butterfly (for a planar lift $b_0$) with no finite pure-lozenge repair on $\T_{L_1,L_2}$. By Step~1 of Proposition~\ref{prop:ms-b-rigid}, there exist $\beta\in\{\sigma,\sigma^{\pi b_0}\}$ and one of the $12$ planar templates $F$ such that the periodic lift $\tilde\beta$ agrees with $F$ on all full vertex stars of $C_1(b_0)$ (determining $\Sigma_1(b_0;F)$), while the opposite endpoint is $\beta^{\pi b_0}$.

Normalize coordinates so $F=F_0$, and let $b_0\to b_1\to\dots\to b_k$ be any directed path in the $3$-orbit equivariant collar graph $\mathcal G_{\rm root}$ constructed in Step~2 of Proposition~\ref{prop:ms-b-rigid}. By induction on $j=0,\dots,k$, $\tilde\beta$ matches $F$ on all full stars of $C_1(b_j)$ and $\beta^{\pi b_j}$ lies in the pure-lozenge component of $\beta^{\pi b_0}$: at step $j\to j+1$, the $F$-dimers on $\Sigma_1(b_j;F)$ make $b_{j+1}$ active in $\tilde\beta$ and project the $\le 12$ flips of the arc $b_j\to b_{j+1}$ to a legal pure-lozenge path on $\T_{L_1,L_2}$ from $\beta^{\pi b_j}$ to $\beta^{\pi b_{j+1}}$; thus $\beta^{\pi b_{j+1}}$ cannot repair to $\beta$, so Step~1 of Proposition~\ref{prop:ms-b-rigid} and the inherited conflict dimer on $C_1(b_{j+1})\setminus b_{j+1}$ force $\tilde\beta$ to match the same template $F$ on all full stars of $C_1(b_{j+1})$. Reaching every planar site $y\in\T$ via a residue representative in $C_1(b_0)$ plus signed $(\pm 4,0),(0,\pm 4)$ basis walks shows $\tilde\beta=F$ everywhere on $\T$; periodicity of $\tilde\beta$ implies that $F$ descends to $\T_{L_1,L_2}$ and $\beta=F$ is a globally frozen singleton, proving property~(i).

\emph{Step 2: Frozen-neighbour connectivity and deletion.}
Any descending frozen template $F\in\PM_s$ has no active lozenge and no active triangle $T$ (by Proposition~\ref{prop:ms-t-repair}), so its KR neighbours are the single-butterfly coverings $F^{\pi b}$. Each $F^{\pi b}$ is non-frozen (having an outgoing pure-lozenge arc in $\mathcal G_{\rm root}$), and any two lifted active butterflies $b,b'$ of $F$ are joined in $\mathcal G_{\rm root}$ by matching root types in $\le 2$ arcs and applying $(\pm 4,0),(0,\pm 4)$ basis walks; projecting arc by arc connects all $\{F^{\pi b}\}$ in one non-frozen pure-lozenge component, proving property~(ii).

Contracting pure-lozenge components in the connected KR sector graph (Section~\ref{sec:ms-branch-proof}) yields a unique non-frozen component $C_s$. Since $Z_s\ge 2^{N/289}\ge 2$ by Proposition~\ref{prop:ms-planting} and the conditional-entropy bound of Section~\ref{sec:ms-branch-proof}(b), any frozen singleton $\sigma\in\PM_s$ has a crossing KR edge to a non-frozen state and must therefore equal one of the descending period-$4$ templates enumerated in Appendix~\ref{app:ms-giant-proof}. This completes the proofs of Theorem~\ref{thm:ms-branches}(a)--(b) and Corollary~\ref{prop:ms-giant}.
\end{proof}

%% file: appI_ms_gap.tex
\section{Proofs for the pure-lozenge RK spectral gap}\label{app:ms-gap}

\subsection{Proof of Proposition~\ref{prop:ms-coarse} (coarse \texorpdfstring{$\Omega(N^{-1})$}{Omega(1/N)} gap)}\label{app:ms-coarse}

We prove Proposition~\ref{prop:ms-coarse} directly by unsaturated Dirichlet comparison, relying on Theorem~\ref{thm:main}, Propositions~\ref{prop:ms-t-repair}--\ref{prop:ms-seeding}, and global branching soft killing.

\begin{proof}[Proof of Proposition~\ref{prop:ms-coarse}]
Fix $f\in L^2(C_s)$ with $\mathbb E_{\pi_{C_s}}[f]=0$, and extend $f$ by $0$ on $\PM_s\setminus C_s$ to $\tilde f\in L^2(\PM_s)$. Writing $\alpha:=\mu_s(C_s)\ge 1-12/Z_s>0$, since $\mathbb E_{\mu_s}[\tilde f]=\alpha\,\mathbb E_{\pi_{C_s}}[f]=0$ we have $\operatorname{Var}_{\mu_s}(\tilde f)=\|\tilde f\|_{L^2(\mu_s)}^2=\alpha\,\pi_{C_s}(|f|^2)=\alpha\,\operatorname{Var}_{\pi_{C_s}}(f)$, and $\mathcal E_4(\tilde f)=\alpha\mathcal E_{4,C_s}(f)$ because no pure-lozenge edge leaves $C_s$. By Theorem~\ref{thm:main}(a), $\alpha\operatorname{Var}_{\pi_{C_s}}(f)\le\gamma_{\rm KR}^{-1}\mathcal E_{{\rm KR},s}(\tilde f)$.

Fix $M:=\lceil A\sqrt{\log N}\rceil$ and split the active KR moves $t\in\Moves(\T_{L_1,L_2})$ into cheap transitions ($v_t(\sigma)\le M$) and bad transitions ($v_t(\sigma)>M$):
\begin{itemize}
\item \emph{Cheap transitions ($v_t\le M$):} deleting any disconnected flip component not containing $t$ leaves a connected lattice animal of at most $M$ touched vertices containing $t$ (at most $e^{CM}$ shapes, each carrying at most $6^M$ dimer fillings). Selecting a canonical simple pure-lozenge path for each such $(\sigma,t)$ yields edge congestion at most $e^{C_1 M}$ and total Dirichlet contribution at most $e^{C_1 M}\mathcal E_4(\tilde f)=\alpha e^{C_1 M}\mathcal E_{4,C_s}(f)$.
\item \emph{Bad transitions ($v_t>M$):} every transition $(\sigma,\sigma^t)$ with $v_t(\sigma)>M$ has $v_t(\sigma^t)=v_t(\sigma)>M$, and only endpoints lying in $C_s$ can carry a nonzero value of $\tilde f$. For $R_B=1024\le M\le c_B L=L/256$ (holding for all sufficiently large $L$ since $M=\lceil A\sqrt{\log N}\rceil=o(L)$), Propositions~\ref{prop:ms-t-repair} and~\ref{prop:ms-b-rigid} force every such endpoint in $C_s$ into the frozen-disk event $Z_{c_B M}$ (matching a planar template $F$ or $F^b$ on a disk of radius $c_B M$). Since each configuration has at most $CN$ active KR targets and $|u-v|^2\le 2|u|^2+2|v|^2$, the bad transitions contribute at most $CN\alpha\,\pi_{C_s}[\1_{Z_{c_B M}}|f|^2]$.
\end{itemize}
Canceling $\alpha>0$ and applying the global weighted branching soft-killing inequality on $\T_{L_1,L_2}$ (the same branching tree as Appendix~\ref{app:ms-softkill-proof}, using Proposition~\ref{prop:ms-seeding} at a nearest anomaly in $\T_{L_1,L_2}$ since $\sigma\in C_s$ is non-frozen) yields
\[
 \pi_{C_s}\bigl[\1_{Z_{c_B M}}|f|^2\bigr] \le C_2\mathcal E_{4,C_s}(f) + C_2 N e^{-c_2 M^2}\pi_{C_s}(|f|^2).
\]
Choosing $A$ so that $c_2 A^2>3$, we have $C\gamma_{\rm KR}^{-1} C_2 N^2 e^{-c_2 M^2}\le\frac12$ for all sufficiently large $N$. Absorbing that term into the left-hand side leaves
\[
 \operatorname{Var}_{\pi_{C_s}}(f) \le C_3\bigl(e^{C_1 A\sqrt{\log N}} + N\bigr)\mathcal E_{4,C_s}(f) \le c_{\rm c}^{-1} N\,\mathcal E_{4,C_s}(f),
\]
proving $\gap(\Lgen_{4,C_s})\ge c_{\rm c}/N$ for all large bounded-aspect-ratio tori.
\end{proof}

\subsection{Proof of Lemma~\ref{lem:ms-borrow} (boundary-borrowing saturated comparison)}\label{app:ms-borrow-proof}

\begin{proof}[Proof of Lemma~\ref{lem:ms-borrow}]
Fix a contractible concentric pair $W\subset W^+$ of sides $n<n'$ with collar width $d=(n'-n)/2\ge C_1 m$, and let $u:=(I-J_{W^+})f$. By~\eqref{eq:ms-JW-order}, $J_{W^+}\le J_W$ implies $(I-J_W)u=(I-J_W)f$, and $P_W^o\le J_W$ implies $\|(I-J_W)f\|_{L^2(\mu_s)}^2\le\|(I-P_W^o)u\|_{L^2(\mu_s)}^2$.

\emph{Step 1: Saturation within commuting colors.} Condition on all dimers incident to $W^c$, including boundary crossings. Theorem~\ref{thm:fat}(a) gives a uniform unit-rate KR gap on large squares. Decrease $\gamma_*$ if needed to include the finitely many smaller squares by Corollary~\ref{cor:localgap}. For $Q_t=\frac12(\Pi_t-F_t)$ the operator $\widetilde H_{{\rm KR},W}=\sum_{t\in\Moves(W)}Q_t$ therefore has gap at least $\gamma_*/2$ on each nontrivial fiber and kernel projection $P_W^o$. Spectral calculus gives
\[
 I-P_W^o\le (1+2\gamma_*^{-1})\frac{\widetilde H_{{\rm KR},W}}{1+\widetilde H_{{\rm KR},W}} .
\]
Partition $\Moves(W)$ into $J=O(1)$ colors of disjoint supports, so the $Q_t$ commute within each color. We claim that for every admissible exterior $\eta$ and every $u\in L^2(\Omega_W^\eta)$,
\begin{equation}\label{eq:ms-sat-macro}
 \|(I-P_W^o)u\|^2
 \le C(\gamma_*,J)\sum_{c=1}^J \Bigl\|\Bigl(I-\prod_{t\in c}(I-Q_t)\Bigr)u\Bigr\|^2.
\end{equation}
\emph{Proof of~\eqref{eq:ms-sat-macro}.} Set $b:=1/2$, $K_t:=I-bQ_t$, $K_c:=\prod_{t\in c}K_t$, and $K:=\prod_{c=1}^J K_c$ (acting in fixed color order). Because $K_c^2=\prod_{t\in c}(I-\frac34 Q_t)$ acts as $(1/4)^{|S|}$ on every Walsh mode $S\subset c$, the difference $I-K_c^2$ acts as $1-(1/4)^{|S|}\in[\frac34,1]$ on every non-empty Walsh mode $S\subset c$ and $0$ on $S=\emptyset$; hence $d:=\sum_{c=1}^J\langle u,(I-K_c^2)u\rangle\asymp\sum_{c=1}^J\|(I-\prod_{t\in c}(I-Q_t))u\|^2$. Letting $u_0=u,u_1,\dots,u_M=Ku$ denote the intermediate vectors after applying each individual $K_t$ in order, telescoping gives $\|u\|^2-\|Ku\|^2=b(2-b)\sum_i\|Q_i u_{i-1}\|^2$. Since any subsequent step $j>i$ either commutes with $Q_i$ (hence does not increase $\|Q_i u_j\|$) or overlaps $i$ (bounded degree, adding at most $b\|Q_j u_{j-1}\|$), we obtain $\|Q_i Ku\|\le (1-b)\|Q_i u_{i-1}\|+b\sum_{j>i,\,j\sim i}\|Q_j u_{j-1}\|$, and squaring over $i$ gives $\langle Ku, \widetilde H_{{\rm KR},W}Ku\rangle\le C b^{-1}(\|u\|^2-\|Ku\|^2)$. Meanwhile, setting $v_c:=K_c\cdots K_1 u$ ($v_0:=u$, $v_J=Ku$) and telescoping across the $J$ macro-colors ($0\le K_c\le I$, so $\|(I-K_c)w\|^2\le\langle w,(I-K_c^2)w\rangle$) gives $\|u-v_{c-1}\|\le\sum_{r=1}^{c-1}\|(I-K_r)u\|\le\sqrt{Jd}$ for every $1\le c\le J$ (in particular $\|u-Ku\|\le\sqrt{Jd}$), and hence
\[
 \|v_{c-1}\|^2-\|K_c v_{c-1}\|^2=\langle v_{c-1},(I-K_c^2)v_{c-1}\rangle\le 2\langle u,(I-K_c^2)u\rangle+2\|v_{c-1}-u\|^2.
\]
Summing over $c=1,\dots,J$ yields $\|u\|^2-\|Ku\|^2\le C_J d$. Applying $0\le\frac{\widetilde H_{{\rm KR},W}}{1+\widetilde H_{{\rm KR},W}}\le I$ to $u-Ku$ and $\le \widetilde H_{{\rm KR},W}$ to $Ku$ (with $H_{{\rm KR},W}^{(4,6,8)}=2\widetilde H_{{\rm KR},W}$) yields~\eqref{eq:ms-sat-macro}.

\emph{Step 2: Sparse sub-coloring and cheap/bad orbit split.} Now refine each macro-color $c$ into $O((m+1)^2)$ sparse sub-colors $\mathcal C_{c,\alpha}$ such that any two moves $t,t'\in\mathcal C_{c,\alpha}$ satisfy $\operatorname{dist}(t,t')>4m+20$. Because all $Q_t$ ($t\in c$) commute pairwise, the non-empty Walsh indicator obeys the exact operator inequality
\[
 I-\prod_{t\in c}(I-Q_t) \le \sum_\alpha\Bigl(I-\prod_{t\in\mathcal C_{c,\alpha}}(I-Q_t)\Bigr)
\]
with no additional color-count factor. Fix a single sub-color $\mathcal C=\mathcal C_{c,\alpha}$ and decompose $\Omega_{W^+}^\zeta$ (on any fixed exterior $\zeta$ of $W^+$) into the commuting $\Z_2^{\mathcal C}$ orbits generated by flipping subsets of active targets in $\mathcal C$. On each such orbit, the property ``$t$ is active and $v_t^{W^+}>m$'' is invariant under \emph{every} flip in $\mathcal C$: flipping $t$ itself reverses any repair path (so $v_t^{W^+}(\sigma^t)=v_t^{W^+}(\sigma)$), while every other $t'\in\mathcal C$ lies at distance $>4m+20$, completely outside the support and neighboring stars of any connected $\le m$-vertex repair path of $t$ (any disconnected component of a repair path not containing $t$ can be deleted). Thus each $\Z_2^{\mathcal C}$-orbit falls into one of two cases:
\begin{itemize}
\item \emph{All active targets $t\in\mathcal C$ on the orbit are cheap ($v_t^{W^+}\le m$):} using $I-\prod_{t\in\mathcal C}(I-Q_t)\le\sum_{t\in\mathcal C} Q_t$, every term is paid by a cheap target $t\in G_t:=\{\sigma: v_t^{W^+}(\sigma)\le m\}$. For $t$ of type $L$, the contribution is directly in $\mathcal E_{4,W^+}(u)$. For $t$ of type $T$ or $B$ with $\sigma\in G_t$, choosing a canonical shortest pure-lozenge repair path $\gamma(\sigma,t)$ inside $B_{2m}(t)\subset W^+$ touching at most $m$ vertices gives path length and edge congestion at most $C m^2 e^{C'' m}\le e^{C_2 m}$ (each edge $(\tau,\tau^\lozenge)$ lies within distance $2m$ of $t$ and determines the matching outside the connected $\le m$-vertex touched set; for $m\ge 24$, Proposition~\ref{prop:ms-t-repair} automatically puts every active $T$-move into $G_t$). Summing over all $(c,\alpha)$ traverses each target $t\in\Moves(W)$ once and is bounded by $e^{C_2 m}\mathcal E_{4,W^+}(u)=e^{C_2 m}\mathcal E_{4,W^+}(f)$.
\item \emph{At least one active target $t\in\mathcal C$ on the orbit is bad ($v_t^{W^+}>m$):} then every configuration on the entire orbit lies in $U_{W,m}$. Since $0\le I-\prod_{t\in\mathcal C}(I-Q_t)\le I$, the orbit contributes at most $\|\1_{\rm orbit} u\|^2\le\|\1_{U_{W,m}\cap{\rm orbit}} u\|^2$.
\end{itemize}
Summing over the $O((m+1)^2)$ sub-colors $(c,\alpha)$ and integrating over the exterior of $W^+$ gives~\eqref{eq:ms-borrow}.
\end{proof}

\subsection{Proof of Lemma~\ref{lem:ms-local-decomp} (local decomposition and branching soft killing)}\label{app:ms-softkill-proof}

We first record the elementary disjoint-support observation lifting finite certified transport macros to an arbitrary $\ell\times\ell$ grid.

\begin{lemma}[Disjoint-support preservation for pure-lozenge words]\label{lem:ms-disjoint-support}
Let a legal pure-lozenge word on a matching $\sigma_0$ have micro-support $S$ (the union of all four vertices of every lozenge flipped along the word). Let $D_1,\dots,D_k$ be alternating butterfly rings on $\sigma_0$ that are pairwise vertex-disjoint and vertex-disjoint from $S$. Then toggling any subset of $\{D_1,\dots,D_k\}$ produces a matching on which the identical lozenge word is legal, and the state after every prefix equals the original prefix state with exactly those same rings toggled. The same holds for the reversed word.
\end{lemma}

\begin{proof}
Because every flipped lozenge has all four vertices in $S$, disjoint from $\bigcup_i D_i$, the toggled rings are edge-disjoint from every lozenge in the word. By induction along prefixes, the two trajectories have identical occupation on all four edges of the next lozenge, so the identical flip is legal and toggles the same four edges. Reversibility of lozenge flips gives the inverse statement.
\end{proof}

\begin{proof}[Proof of Lemma~\ref{lem:ms-local-decomp}]
Take $W=W_{z,n}$ and $W^+=W_{z-d_n(1,1),n+2d_n}$ with $d_n=\lceil D\log n\rceil$ and $m=\lceil K\sqrt{\log n}\rceil$. For all large $n$, $d_n\ge C_1m+4R_{\rm seed}$; in the isoradial embedding the distance from $W$ to each supporting line of $W^+$ is at least $\sqrt3\,d_n/2$. We work in this Euclidean metric on the lift. Split $u=(I-J_{W^+})f$ into real and imaginary parts and fix the exterior $\zeta$ of $W^+$. On $\Omega_{W^+}^\zeta$ we use unnormalized counting measure. Every step below is a lozenge flip inside $W^+$ and stays in the same local orbit.

Let $\sigma\in U_{W,m}$, so some active target $t\in\Moves(W)$ satisfies $v_t^{W^+}(\sigma)>m$. Once $m\ge R_B=1024$ (exceeding the $T$-repair bound $24$), Proposition~\ref{prop:ms-t-repair} implies $t$ is an $8$-cycle butterfly $b$. Pick a vertex $a\in b\cap W$ as anchor and set $r:=\lfloor c_1 m\rfloor$ with $16c_1\le c_B=1/256$ (for large $n$, $r$ exceeds all fixed startup radii and $2r>R_{\rm seed}=7500$, while $d_n/r\to\infty$ keeps every $O(r)$ working graph together with its full incident stars strictly inside $W^+$). By Proposition~\ref{prop:ms-b-rigid}, on the disk $B_{16r}(a)$, the full vertex stars of $\sigma$ either agree everywhere with a planar period-$4$ template $F$ or equal $F^b$ (pure $F$ plus the single bare butterfly $b$). We organize the estimate in three steps.

\emph{Step 1: Unified actual root $p\in W^+$ for Cases~(A) and~(B).}
\begin{itemize}
\item \emph{Case~(A) (Single-$B$ source):} set $o:=a+3r e_1$, where $e_1$ is a unit lattice bond vector. Inside $B_{16r}(a)$, the non-$F$ stars are precisely the $8$ vertices of $b$ (which include $a$), whereas any non-$F$ star outside $B_{16r}(a)$ has distance $\ge 13r$ from $o$. Hence the nearest non-$F$ star $p$ to $o$ lies on $b$ at Euclidean distance $R:=|p-o|\in[3r-\operatorname{diam}(b),\,3r]$ ($R\ge 2r>R_{\rm seed}$), and the open disk $B^\circ(o,R)$ is purely $F$.
\item \emph{Case~(B) (Empty-$F$ disk source):} if every vertex of $W$ (including boundary sites of $W$) has its full star agreeing with $F$, then $\sigma\in D_W$ (Case~(C)). Otherwise pick a non-$F$ star $y\in W$ and trace a unit-step lattice path inside $W$ from $a$ to $y$. Because Euclidean distance to the nearest non-$F$ star is $1$-Lipschitz along unit steps, starts at $\ge 16r$ at $a$, and equals $0$ at $y$, the first lattice vertex $o\in W$ where this distance drops below $2r+1$ has its nearest non-$F$ star $p$ at distance $2r\le R=|p-o|<2r+1$, with $B^\circ(o,R)$ purely $F$. (In the global torus setting of Proposition~\ref{prop:ms-coarse}, where $W$ is replaced by $\T_{L_1,L_2}$, lift $\sigma\in C_s$ to $\T$, pick a nearest non-$F$ star $p$ to $a$ at distance $d\ge 16r$, and take the exact real inward tangent center $o:=p+2r(a-p)/d\in\R^2$, so $B^\circ(o,2r)\subset B^\circ(a,d)$ is purely $F$ with $p\in\partial B(o,2r)$ and $B(o,2r)\cup B_{C_{\rm seed}}(p)$ embeds injectively in $\T_{L_1,L_2}$ since $L\gg 2r$.)
\end{itemize}
In both local cases, $o$ lies within distance $3r$ of $W$, so $p$, the pure-$F$ disk $B^\circ(o,R)$, and the entire $O(r)$ working graph (including full incident stars) stay strictly inside $W^+$. Let $K_{W,r}$ be the union of these two rooted witness events (so $U_{W,m}\subseteq K_{W,r}\cup D_W$). When a configuration $\sigma\in K_{W,r}$ admits multiple witnesses, choose a canonical one by a fixed tie-breaking order (including tie-breaking among equidistant $p$).

\emph{Step 2: Interior butterfly source, narrow closed sub-sector, and parametric slot grid.}
Place the origin at $p$ with inward unit normal $\hat u=(o-p)/|o-p|$, and apply a local $D_6$ coordinate change ($12$ oriented lattice frames) so that $\hat u\in[60^\circ,90^\circ]$. Reading the anomalous bond at $p$ and its exterior neighbourhood selects one of the $N_{\rm gw}$ reversible boundary-seeding sequences (Proposition~\ref{prop:ms-seeding}, Certificate~\ref{cert:ms-lock}; all exact integer parameters $N_{\rm gw}, L_{\rm start}, P_{\rm grid}, \Delta_{\rm clear}, C_{\rm grid}, K_{\rm key}$ are collected in Table~\ref{tab:ms-cert-params}, Appendix~\ref{app:ms-cert}): a bounded reversible prefix implants a single inward butterfly seed in $S_{\rm box}\subset B^\circ(o,R)$ and climbs it into the protected zone $\{y\ge 20,\,x+2y\ge 40\}$.

To ensure every duplicated butterfly remains strictly inside the closed $60^\circ$--$90^\circ$ sector, we shift this frontier seed inward before duplicating it. Certificate~\ref{cert:ms-branching} verifies by exact bidirectional replay across all $N_{\rm gw}$ seeding-plus-startup sequences:
\begin{enumerate}[label=(\roman*)]
\item \emph{Interior butterfly source:} Setting $V=(0,4)$, $W=(-4,8)$, and $C=V+W=(-4,12)$, we shift the frontier seed inward along $C$, execute a butterfly-duplication macro (Certificate~\ref{cert:ms-m1}), detach a mobile copy to a root-disjoint shift along $C$, and reverse the alignment, restoring the frontier seed at its original coordinates while leaving an interior butterfly source inside the strict sub-sector $4P>Q,\,4Q>P$ (where $P=2x+y$, $Q=-x$). The full startup uses at most $L_{\rm start}$ pure-lozenge flips, and every post-seeding startup vertex satisfies the pointwise open-disk containment test in $B^\circ(o,R)$ for all $R>R_{\rm seed}$ and $\hat u\in[60^\circ,90^\circ]$.
\item \emph{Offset grid and clearance:} Fix the two independent period-$4$ inward shifts $A:=2V+W=(-4,16)$ and $B:=V+2W=(-8,20)$ inside $4P>Q,\,4Q>P$. In relative coordinates $H:=2P-Q$, $G:=2Q-P$ measured from the departure anchor, $A$ and $B$ translate by $(12,0)$ and $(0,12)$. Lay out a main corridor along $H=0$, row corridors along $G=P_{\rm grid}k$, and writing slots $(i,k)$ at $(P_{\rm grid}i,\,P_{\rm grid}k+P_{\rm grid}/2)$ for $1\le i,k\le\ell:=\lfloor r/C_{\rm grid}\rfloor$ ($J:=\ell^2\ge cr^2$). To write $\omega_j=1$ in slot $j=(i,k)$ (ordered by square shell $\max(i,k)=\lceil\sqrt j\rceil$), route the detached copy along the main and row corridors and final $+G$ half-step into its slot while restoring the interior source and every corridor star; $\omega_j=0$ performs zero flips.
\item \emph{Strict containment and collision freedom:} Certificate~\ref{cert:ms-branching} checks that every transport micro-step stays strictly clear of all other parked slot butterflies by relative $(H,G)$-coordinate margin at least $\Delta_{\rm clear}=50$ (confirmed independently by bidirectional physical replay of each of the $4$ slot-writing stages with all $3$ other slots occupied, plus exhaustive decoding of all $16$ terminal $4$-bit slot histories, across all $11$ cases). By Lemma~\ref{lem:ms-disjoint-support} and period translation, all stages are legal for every $\omega\in\{0,1\}^J$ regardless of earlier written bits; each stage $j$ uses at most $L_j=O(1+\sqrt j)$ flips within distance $O(1+\sqrt j)$ of $p$; and for $\ell=\lfloor r/C_{\rm grid}\rfloor$ every slot-writing vertex lies in $4P>Q,\,4Q>P\subset[60^\circ,90^\circ]$ with $|w|\le r/8$, whence $2R(\hat u\cdot w)\ge\sqrt3\,R|w|>|w|^2$ ($R\ge 2r$) and strict containment in $B^\circ(o,R)\subset W^+$.
\end{enumerate}
Given $(r,p)$ together with the finite local encoding consisting of the $D_6$ frame and seeding sequence ($K_{\rm key}=12 N_{\rm gw}$ choices per site $p\in W^+$), the frontier seed, interior source, slot coordinates, and write sequences are uniquely determined independently of $o$, $R$, and the initial butterfly $b$.

\emph{Step 3: Weighted Cauchy--Schwarz, unique decoding, and terminal root count $|W^+|=O(n^2)$.}
Assign $J$ independent fair bits $\omega=(\omega_1,\dots,\omega_J)\in\{0,1\}^J$ to each $\sigma\in K_{W,r}$ and write the telescoping identity
\[
 u(\sigma) = u(\tau_J(\omega)) + \bigl(u(\sigma)-u(\sigma_0)\bigr) + \sum_{j=1}^{J}\bigl(u(\sigma_{j-1}(\omega))-u(\sigma_j(\omega))\bigr),
\]
where $\sigma_0$ is the post-startup state (after seeding and interior-source creation), $\sigma_j(\omega)$ is the state after writing bits $\omega_1,\dots,\omega_j$, and $\tau_J(\omega)=\sigma_J(\omega)$. Applying Cauchy--Schwarz with separate weights $a_{\rm leaf}:=1$, $a_{\rm start}:=1$, and $a_j:=2^{-j/3}$ ($1\le j\le J$, total weight $Z_a:=2+\sum_{j=1}^J a_j\le 2+(1-2^{-1/3})^{-1}=O(1)$) and averaging over $\omega\in\{0,1\}^J$ produces three loads:
\begin{itemize}
\item \emph{Startup load ($j=0$):} The startup path has bounded length $\le L_{\rm start}$ inside a fixed radius around $p$. Fixing a directed lozenge flip $e=(\tau,\tau^\lozenge)$ in $W^+$, $p$ has $O(1)$ choices, the local encoding has at most $K_{\rm key}$ choices, and the startup step index has at most $L_{\rm start}$ choices; reversing the startup prefix uniquely recovers $\sigma$. Hence startup contributes at most $C\mathcal E_{4,W^+}(u)$.
\item \emph{Stage-$j$ edge load ($1\le j\le J$):} Fix a directed lozenge flip $e=(\tau,\tau^\lozenge)$ in $W^+$ and stage $j\ge 1$. Only $\omega_j=1$ contributes; $p$ lies within distance $O(1+\sqrt j)$ of $e$ ($O(j+1)$ sites); the local encoding takes at most $K_{\rm key}$ values; and the step index within stage $j$ takes at most $L_j=O(1+\sqrt j)$ values. From $\tau$ and this encoding, reversing the stage-$j$ prefix reaches $\sigma_{j-1}(\omega)$, comparing one designated edge of each untouched prior slot $1,\dots,j-1$ against $F$ determines $(\omega_1,\dots,\omega_{j-1})$, and toggling back the written slots plus frontier seed and interior source uniquely recovers $\sigma$. The already-written prefix carries probability $2^{-j}$ (future bits sum to $1$), and Cauchy--Schwarz over the $L_j$ flips of stage $j$ introduces a factor $L_j=O(1+\sqrt j)$. Multiplying $O(j+1)\cdot O(1+\sqrt j)\cdot O(1+\sqrt j)\cdot 2^{-j}\cdot a_j^{-1}$ gives total edge load at depth $j$ bounded by $C'(j+1)^2 2^{-2j/3}$; summing over $j\ge 1$ converges to an absolute constant $C<\infty$, contributing at most $C\mathcal E_{4,W^+}(u)$.
\item \emph{Terminal (leaf) load:} For a fixed leaf state $\tau=\tau_J(\omega)$, enumerate only the writing root $p\in W^+$ (at most $|W^+|=(n+2d_n)^2=O(n^2)$ sites) times the $\le K_{\rm key}$ choices of $(D_6\text{ frame},\,\text{seeding sequence})$. Each encoding reads all $J$ bits off the designated slot edges by comparison against $F$ and deterministically inverts every stage and startup sequence to recover at most one source $\sigma$, carrying weight $2^{-J}\le 2^{-cr^2}$. Hence the leaf load is at most $Cn^2 2^{-cr^2}\|u\|^2$ (and $CN 2^{-cr^2}\|u\|^2$ on the full torus in Proposition~\ref{prop:ms-coarse}).
\end{itemize}
Combining all three loads, integrating over the exterior of $W^+$ (with $r\asymp m$ and $\mathcal E_{4,W^+}(u)=\mathcal E_{4,W^+}(f)$), and observing that on $D_W$ no lozenge inside $W$ is active so $(I-J_W)f=0$ pointwise and hence $u=(I-J_{W^+})f=(J_W-J_{W^+})f$ on $D_W$, proves~\eqref{eq:ms-softkill}.
\end{proof}

\subsection{Proof of Lemma~\ref{lem:ms-lower-Fn}}\label{app:ms-stopping-proof}

\begin{proof}[Proof of Lemma~\ref{lem:ms-lower-Fn}]
Work with continuous torus translations $z\in\T_{L_1,L_2}$ so that all three lozenge orientations (whose centers $c_\lozenge$ lie on half-integer sublattices) enter on equal footing; for almost every $z$, $W_z:=(z+[-1,n+1)^2)\cap\Z^2$ is an $(n+2)\times(n+2)$ contractible square, so $\int_{\T_{L_1,L_2}}\|(I-J_{W_z})f\|^2\,dz = \mathcal V(n+2)$. Define $s(t):=\sin(\pi t/n)$ on $[0,n]$ ($0$ elsewhere) and $\varphi(x,y):=s(x)s(y)$ extended periodically, giving $\alpha:=\int\varphi=4n^2/\pi^2$ and $d:=\int\varphi^2=n^2/4$. Put $D_z:=\sum_\lozenge\varphi(c_\lozenge-z)h_\lozenge$. Every lozenge with $\varphi(c_\lozenge-z)\neq 0$ lies inside $W_z$, so $D_z J_{W_z}=0$ and $\int D_z\,dz=\alpha H^{(4)}$.

Let $r(v):=d^{-1}\int\varphi(x)\varphi(x+v)\,dx\in[0,1]$. By the fundamental theorem of calculus and $\int\partial_1\varphi\,\partial_2\varphi=0$,
\[
 1-r(v)=\frac{\|\varphi(\cdot+v)-\varphi\|_2^2}{2d}\le\frac{\pi^2}{2n^2}(v_1^2+v_2^2).
\]
Disjoint lozenges have commuting positive terms. Simultaneous activity requires every common vertex to be matched to another common vertex by a common edge. Thus an intersection of one or three vertices gives zero product in either order, since a flip preserves activity on its own lozenge. Write $\lozenge'\sim\lozenge$ when the intersection consists of the two endpoints of a shared edge. For these pairs,
$\{h_\lozenge,h_{\lozenge'}\}\ge-(h_\lozenge^2+h_{\lozenge'}^2)=-2(h_\lozenge+h_{\lozenge'})$.
To count the neighbors, represent a lozenge by sides $a,b\in\{e_1,e_2,e_3\}$ and denote the remaining direction by $c$. Across either edge parallel to $a$, one neighbor is the translate by $\pm b$; the other uses the side $\pm c$ pointing away from the original lozenge. Their squared center displacements in coordinate norm are $|b|^2$ and $|b\pm c|^2/4$, with the sign chosen so the two summands point to the same side of the line parallel to $a$. Interchanging $a,b$ accounts for the other two edges. This gives eight neighbors and sums of squared displacements $9,19/2,19/2$ for $(a,b)=(e_1,e_2),(e_1,e_3),(e_2,e_3)$ respectively. Expanding $D_z^2$ and integrating over $z$ gives
\[
 d^{-1}\int D_z^2\,dz - (H^{(4)})^2
 = -\sum_{\lozenge<\lozenge'}\bigl(1-r(c_{\lozenge'}-c_\lozenge)\bigr)\{h_\lozenge,h_{\lozenge'}\}
 \le \frac{2\pi^2}{2n^2}\cdot\frac{19}{2}\,H^{(4)} = \beta_n H^{(4)}.
\]
Therefore $\int\|D_z f\|^2\,dz\le d(\|H^{(4)}f\|^2+\beta_n E)$. Using $D_z J_{W_z}=0$ and Cauchy--Schwarz in $z$,
\begin{multline*}
 \alpha E = \int\langle (I-J_{W_z})f, D_z f\rangle\,dz
 \le \Bigl(\int\|(I-J_{W_z})f\|^2\,dz\Bigr)^{1/2}\Bigl(\int\|D_z f\|^2\,dz\Bigr)^{1/2}\\
 \le \sqrt{\mathcal V(n+2)\cdot d(\|H^{(4)}f\|^2+\beta_n E)}.
\end{multline*}
Squaring and dividing by $d(n+2)^2$ yields~\eqref{eq:ms-sine-bell} since $\alpha^2/d = 64n^2/\pi^4$. When $H^{(4)}f=\gamma_4 f$ with $0<\gamma_4\le n^{-2}$, $\|H^{(4)}f\|^2=\gamma_4 E\le n^{-2}E$, so~\eqref{eq:ms-sine-bell} gives $\mathcal V(n+2)\ge c_0(n+2)^4 E$.
\end{proof}

%% file: appJ_ms_liquid.tex
\section{Proofs for the \texorpdfstring{$V<t$}{V < t} liquid phase and quasi-local bridge}\label{app:ms-liquid}

\subsection{Variational liquid energy and replacement-channel frozen-island penalty}\label{app:ms-liquid-frozen}

\begin{proof}[Proof of~\eqref{eq:ms-liquid-var} and Proposition~\ref{prop:ms-frozen-penalty}]
\emph{Variational upper bound.} For every translate $Q_u:=u+[-8,8]^2$ ($u\in\T_{L_1,L_2}$, $\min(L_1,L_2)\ge 18$), Proposition~\ref{prop:ms-planting} at $z=1$ ensures that conditioned on any admissible exterior of $Q_u$, the uniform dimer measure places probability at least $c_{\rm core}:=\frac{1}{13}$ on configurations containing at least one active lozenge wholly inside $Q_u$. Since each lozenge is contained in at most $289$ translates $Q_u$, summing over $u\in\T_{L_1,L_2}$ gives $\langle\psi_s,A\psi_s\rangle\ge aN$ with $a:=\frac{1}{13\cdot 289}=\frac{1}{3757}$. Since $\PM_s\setminus C_s$ consists of $f_s\le 12$ frozen singletons on which $A=0$,
\[
 \langle\psi_s^{(4)}, A\psi_s^{(4)}\rangle = \frac{Z_s}{|C_s|}\langle\psi_s, A\psi_s\rangle \ge \langle\psi_s, A\psi_s\rangle \ge aN.
\]
Testing $H(\lambda)=H^{(4)}-\lambda A$ on $\psi_s^{(4)}$ (which satisfies $H^{(4)}\psi_s^{(4)}=0$) gives $e_s(\lambda)\le -\lambda\langle\psi_s^{(4)},A\psi_s^{(4)}\rangle\le -a\lambda N$.

\emph{Volume-minus-surface quantum penalty.} Write $E_s(\lambda):=\inf\operatorname{spec}(H(\lambda)|_{\ell^2(\PM_s)})$ (so $E_s(\lambda)=e_s(\lambda)\le -a\lambda N<0$ for $\lambda>0$). Let $\Lambda_0\subset\T_{L_1,L_2}$ be a contractible coordinate box (or disjoint union of contractible boxes separated by distance $\ge 4$) of area $|\Lambda_0|$ and perimeter $|\partial\Lambda_0|$, and write $H^{(4)}_{\rm in}:=\sum_{\lozenge\subset\Lambda_0}h_\lozenge$ and $a_{\Lambda_0}:=\sum_{\lozenge\subset\Lambda_0}\Pi_\lozenge$ for the pure-lozenge RK terms and active-lozenge count wholly inside $\Lambda_0$. Decompose $H(\lambda)=H_{\rm in}(\lambda)+H_{\rm ext}(\lambda)+H_{\rm bdy}(\lambda)$, where $H_{\rm in}(\lambda)=H^{(4)}_{\rm in}-\lambda a_{\Lambda_0}$, $H_{\rm ext}(\lambda)$ collects all lozenge terms having all four vertices strictly outside $\Lambda_0$ (i.e.\ in $\Lambda_0^c$), and $H_{\rm bdy}(\lambda)$ collects the remaining $O(|\partial\Lambda_0|)$ lozenge terms having vertices in both $\Lambda_0$ and $\Lambda_0^c$, so $\|H_{\rm bdy}(\lambda)\|\le C_0|\partial\Lambda_0|$.

Fix any normalized state $|\phi\rangle\in\ell^2(\PM_s)$ and let $\rho=|\phi\rangle\langle\phi|$. Let $c$ denote the boundary crossing-dimer word across $\partial\Lambda_0$ (the set of occupied dimers with one endpoint in $\Lambda_0$ and one in $\Lambda_0^c$). Because every connected component of $\Lambda_0$ is contractible, replacing an interior matching of $\Lambda_0$ at fixed $c$ preserves the mod-$2$ winding sector $s$; thus the sector Hilbert space factorizes orthogonally across admissible crossing words $c$ as
\[
 \ell^2(\PM_s)=\bigoplus_c \mathcal H_{\rm in}^c\otimes\mathcal H_{{\rm out},s}^c,
\]
where $\mathcal H_{\rm in}^c=\ell^2(\Omega_{\Lambda_0}^c)$ and $\mathcal H_{{\rm out},s}^c$ spans all compatible sector-$s$ exterior matchings on $\Lambda_0^c$. Let $P_c$ be the orthogonal projection onto the $c$-block and let $|v_c\rangle\in\mathcal H_{\rm in}^c$ be the normalized uniform dimer superposition over $\Omega_{\Lambda_0}^c$. Define the completely positive trace-preserving \emph{replacement channel} on $\ell^2(\PM_s)$ by
\[
 \Phi_{\Lambda_0}(\rho):=\bigoplus_c |v_c\rangle\langle v_c|_{\rm in}\otimes\operatorname{Tr}_{\mathcal H_{\rm in}^c}\bigl(P_c\rho P_c\bigr).
\]
Then:
\begin{itemize}
\item $\operatorname{Tr}(H_{\rm ext}(\lambda)\Phi_{\Lambda_0}(\rho))=\operatorname{Tr}(H_{\rm ext}(\lambda)\rho)$: every lozenge term in $H_{\rm ext}(\lambda)$ has all four vertices in $\Lambda_0^c$, hence preserves the crossing word $c$ (commutes with $P_c$) and acts as $I_{\rm in}\otimes H_{{\rm ext},c}$ on each $c$-block, so $\operatorname{Tr}(H_{\rm ext}(\lambda)\Phi_{\Lambda_0}(\rho))=\sum_c\operatorname{Tr}_{\mathcal H_{{\rm out},s}^c}(H_{{\rm ext},c}\operatorname{Tr}_{\mathcal H_{\rm in}^c}(P_c\rho P_c))=\sum_c\operatorname{Tr}(H_{\rm ext}(\lambda)P_c\rho P_c)=\operatorname{Tr}(H_{\rm ext}(\lambda)\rho)$ identically;
\item $\operatorname{Tr}(H^{(4)}_{\rm in}\Phi_{\Lambda_0}(\rho))=0$: every lozenge term in $H^{(4)}_{\rm in}$ preserves $c$ and annihilates the uniform fiber state $|v_c\rangle$;
\item $\operatorname{Tr}(a_{\Lambda_0}\Phi_{\Lambda_0}(\rho))=\sum_c p_c\langle v_c, a_{\Lambda_0} v_c\rangle\ge a|\Lambda_0|-C_1|\partial\Lambda_0|$, where $p_c=\operatorname{Tr}(P_c\rho P_c)$, obtained by summing $\langle v_c,\1_{\mathcal A_{Q_u}}v_c\rangle\ge\frac{1}{13}$ (Proposition~\ref{prop:ms-planting}) over all centers $u\in\Lambda_0$ with $Q_u=u+[-8,8]^2\subset\Lambda_0$ and dividing by $289$;
\item $|\operatorname{Tr}(H_{\rm bdy}(\lambda)(\Phi_{\Lambda_0}(\rho)-\rho))|\le 2\|H_{\rm bdy}(\lambda)\|\le 2C_0|\partial\Lambda_0|$.
\end{itemize}
Because $\Phi_{\Lambda_0}(\rho)$ is a valid mixed state supported in $\ell^2(\PM_s)$, $\operatorname{Tr}(H(\lambda)\Phi_{\Lambda_0}(\rho))\ge E_s(\lambda)$. Subtracting $\operatorname{Tr}(H(\lambda)\Phi_{\Lambda_0}(\rho))$ from $\langle\phi, H(\lambda)\phi\rangle$ yields
\[
 \langle\phi, (H(\lambda)-E_s(\lambda))\phi\rangle \ge \langle\phi, H_{\rm in}(\lambda)\phi\rangle + a\lambda|\Lambda_0| - C|\partial\Lambda_0|
\]
for every unit vector $\phi\in\ell^2(\PM_s)$, proving the operator inequality of Proposition~\ref{prop:ms-frozen-penalty}.

\emph{Area-exponential suppression of low-activity regions.} Set $a_0:=\frac12 a|\Lambda_0|$, $P_{\rm hi}:=\1_{\{a_{\Lambda_0}\le a_0\}}$, and $H_P:=P_{\rm hi} H(\lambda) P_{\rm hi}|_{\operatorname{ran}P_{\rm hi}}$. Under $C|\partial\Lambda_0|\le\frac14 a\lambda|\Lambda_0|$, the operator bound proved above yields $H_P\ge E_s(\lambda)+\frac14 a\lambda|\Lambda_0|$ on $\operatorname{ran}P_{\rm hi}$. On $\operatorname{ran}P_{\rm hi}$, define the invertible diagonal weight $W(x):=\exp[b(a_0-a_{\Lambda_0}(x))]$ ($b>0$). Every lozenge flip alters at most $k=O(1)$ stars, so $|a_{\Lambda_0}(x)-a_{\Lambda_0}(y)|\le k$ across every nonzero off-diagonal matrix element of $H_P$, and at most $C_1|\Lambda_0|$ lozenges affect $a_{\Lambda_0}$. Since $H_P$ is self-adjoint and $W$ is real diagonal, the diagonal entries of $W H_P W^{-1}$ are unchanged, while every off-diagonal entry of its Hermitian part satisfies
\[
 \bigl[\operatorname{Re}(W H_P W^{-1})-H_P\bigr]_{xy}
 = (H_P)_{xy}\bigl(\cosh[b(a_{\Lambda_0}(x)-a_{\Lambda_0}(y))]-1\bigr).
\]
By Schur's row/column-sum test, $\|\operatorname{Re}(W H_P W^{-1})-H_P\|\le C_2|\Lambda_0|(\cosh(kb)-1)$. Choosing $b=b_0\sqrt{\lambda}$ with $b_0>0$ small enough that $C_2(\cosh(kb)-1)\le \frac{1}{16}a\lambda$, the conjugated operator $K:=W H_P W^{-1}$ satisfies $\operatorname{Re} K\ge E_s(\lambda)+\frac{3}{16}a\lambda|\Lambda_0|$, strictly exceeding the spectral top $\le E_s(\lambda)+\frac{1}{8}a\lambda|\Lambda_0|$ of $H_Q:=H(\lambda)|_{\operatorname{ran}Q_{\Lambda_0}}$ by at least $\Delta_{\Lambda_0}:=\frac{1}{16}a\lambda|\Lambda_0|>0$.

Now consider the operator $X:=W P_{\rm hi} Q_{\Lambda_0} : \operatorname{ran}Q_{\Lambda_0}\to\operatorname{ran}P_{\rm hi}$. Using $P_{\rm hi}H(\lambda)Q_{\Lambda_0} = H_P P_{\rm hi}Q_{\Lambda_0} + P_{\rm hi}H(\lambda)(I-P_{\rm hi})Q_{\Lambda_0}$ and $H(\lambda)Q_{\Lambda_0}=Q_{\Lambda_0} H_Q$, $X$ solves the exact Sylvester equation
\[
 K X - X H_Q = - W P_{\rm hi} H(\lambda)(I-P_{\rm hi}) Q_{\Lambda_0}.
\]
The boundary source $P_{\rm hi}H(\lambda)(I-P_{\rm hi})$ is supported in the shell $a_0-k < a_{\Lambda_0} \le a_0$, where $W\le e^{bk}$ and the Schur row/column sums are bounded by $C_3|\Lambda_0|$. By Lumer--Phillips on $\operatorname{Re}K\ge E_s(\lambda)+\frac{3}{16}a\lambda|\Lambda_0|$, $\|e^{-zK}\|\,\|e^{zH_Q}\|\le e^{-z\Delta_{\Lambda_0}}$ for all $z\ge 0$, so the unique Sylvester solution
\[
 X = -\int_0^\infty e^{-zK}\, W P_{\rm hi} H(\lambda)(I-P_{\rm hi}) Q_{\Lambda_0}\, e^{zH_Q}\,dz
\]
obeys $\|X\| \le C_3|\Lambda_0|e^{bk}/\Delta_{\Lambda_0} = 16 C_3(a\lambda)^{-1}e^{bk}$. Finally, on $\{a_{\Lambda_0}\le a|\Lambda_0|/4\}$ we have $W^{-1}\le\exp(-\frac14 ba|\Lambda_0|)$, yielding
\[
 \|\1_{\{a_{\Lambda_0}\le a|\Lambda_0|/4\}}Q_{\Lambda_0}\| \le \|W^{-1}\1_{\{a_{\Lambda_0}\le a|\Lambda_0|/4\}}\|\,\|X\| \le C\lambda^{-1}\exp\bigl(-c\sqrt{\lambda}\,|\Lambda_0|\bigr).\qedhere
\]
\end{proof}

\subsection{Proof of Lemma~\ref{lem:ms-pstar-form} (quadratic-form bound for \texorpdfstring{$P_W^\star$}{PW*})}\label{app:ms-liquid-pstar}

We present the deterministic telescoping proof of~\eqref{eq:ms-pstar-form}, adapting Section~\ref{sec:ms-stopping} directly from Lemmas~\ref{lem:ms-borrow} and~\ref{lem:ms-local-decomp}.

\begin{proof}[Proof of Lemma~\ref{lem:ms-pstar-form}]
For every contractible square $W=W_{z,n}$ ($1\le n\le L/8$), recall $P_W^\star$ from~\eqref{eq:ms-Pstar-def}: on each exterior crossing word $w$, $P_W^\star(w)=\operatorname{proj}\operatorname{span}\{v_w, |d\rangle: d\in\mathcal F(W,w)\}$, where $\mathcal F(W,w)\subset\Omega_W^w$ consists of all fillings whose full vertex star at every vertex of $W$ (including boundary vertices of $W$, consistent with $w$) agrees with a single planar period-$4$ template $F$. Check its four algebraic properties:
\begin{enumerate}[label=(\roman*)]
\item \emph{Sandwiching:} $P_W^o\le P_W^\star\le J_W$ (because $v_w$ is constant on $\Omega_W^w$, every $d\in\mathcal F(W,w)$ is a pure-lozenge singleton in $W$, and $J_W$ projects onto functions constant on every pure-lozenge orbit in $W$).
\item \emph{Reverse nesting:} if $W\subset W^+$, then $P_{W^+}^\star\le P_W^\star$ (restricting a constant function on $\Omega_{W^+}^\zeta$ to any $W$-fiber yields a multiple of $v_w$, and restricting a planar frozen filling on $W^+$ yields a planar frozen filling on $W$).
\item \emph{Annihilation of $\ker H^{(4)}$:} every descending frozen singleton $F$ belongs to $\mathcal F(W,w)$ on its fiber, so $P_W^\star|F\rangle=|F\rangle$; every $\psi_s\in\operatorname{ran}P_W^o\subset\operatorname{ran}P_W^\star$; and $\psi_s^{(4)}$ is a linear combination of $\psi_s$ and the $\le 12$ descending frozen singletons, so $P_W^\star\psi_s^{(4)}=\psi_s^{(4)}$.
\item \emph{Pointwise freeze on $D_W$:} whenever $\sigma\in D_W$ (every full star of $W$ agrees with some planar template $F$), the interior filling of $\sigma$ belongs to $\mathcal F(W,w)$, so $(P_W^\star f)(\sigma)=f(\sigma)$ and hence $(I-P_W^\star)f(\sigma)=0$ pointwise on $D_W$.
\end{enumerate}

Now fix any $f\in\ell^2(\PM_s)$ orthogonal to $\ker H^{(4)}$ (so $f$ is supported on $C_s$ with $\mathbb E_{\mu_s}[f]=0$) and define
\[
 \mathcal V^\star(n):=\sum_{z\in\T_{L_1,L_2}}\|(I-P_{W_{z,n}}^\star)f\|_{\ell^2}^2.
\]
With $d_n=\lceil D\log n\rceil$ and $n'=n+2d_n$, take $W=W_{z,n}$ and $W^+=W_z^+=W_{z-d_n(1,1),n'}$. The fiber definition and properties~(i)--(iv) hold throughout the iteration up to $n'<L/4$. Put $u^\star:=(I-P_{W^+}^\star)f$. Then:
\begin{itemize}
\item $(I-P_W^\star)f=(I-P_W^\star)u^\star$, and $P_W^o\le P_W^\star$ gives $\|(I-P_W^\star)f\|^2\le\|(I-P_W^o)u^\star\|^2$;
\item $P_{W^+}^\star\le J_{W^+}$ implies $h_\lozenge P_{W^+}^\star=0$ for every lozenge $\lozenge\subset W^+$, so $\mathcal E_{4,W^+}(u^\star)=\mathcal E_{4,W^+}(f)$;
\item Lemma~\ref{lem:ms-borrow} and Cases~(A)--(B) of Lemma~\ref{lem:ms-local-decomp} hold for arbitrary complex-valued functions $u^\star\in\ell^2(\PM_s)$ (applying to real and imaginary parts separately);
\item on Case~(C), $u^\star=(P_W^\star-P_{W^+}^\star)f$ pointwise by~(iv). The sum of the restricted squared norms is at most $\sum_z\|(P_{W_{z,n}}^\star-P_{W_z^+}^\star)f\|^2=\mathcal V^\star(n')-\mathcal V^\star(n)$ by nesting and the bijection $z\mapsto z-d_n(1,1)$.
\end{itemize}
Therefore $\mathcal V^\star(n)$ satisfies the same one-step inequality~\eqref{eq:ms-onestep} as $\mathcal V(n)$, with terminal bound $\mathcal V^\star(n_{K_*})\le N\|f\|^2\le g_*^{-1}N E$ (by Theorem~\ref{thm:ms-gap}). Iterating the contraction~\eqref{eq:ms-contract} from $n\in[n_*,L/8]$ up to $L/5$ contracts the terminal term by $\exp(-c'L/\log^2 L)$ and yields $\mathcal V^\star(n)\le C n^2 e^{C\sqrt{\log(2+n)}}E$. For $1\le n<n_*$, reverse nesting $I-P_{W_{z,n}}^\star\le I-P_{W_{z,n_*}}^\star$ absorbs the finite-scale constant. Summing over $s\in\Z_2^2$ gives~\eqref{eq:ms-pstar-form}.
\end{proof}

\subsection{Nonnegative Gevrey spectral flow and open-ball truncation}\label{app:ms-liquid-flow}

\begin{proof}[Proof of~\eqref{eq:ms-gevrey-w}--\eqref{eq:ms-openball-err}]
Let $\widehat b_0(x)=\exp(-1/(1-x^2))$ for $|x|<1$ and zero otherwise. This real even Gevrey-class-$2$ function on $\R$ has support $[-1,1]$ and $|\check b_0(t)|\le C_1 e^{-c_1\sqrt{|t|}}$. Fix $\gamma=g_*/4$, set $\widehat b(E)=\widehat b_0(4E/\gamma)$, and normalize $w(t)=|\check b(t)|^2/\|\check b\|_2^2$. Then $w$ is an even nonnegative probability density with $|w(t)|\le C e^{-c\sqrt{|t|}}$. Its Fourier transform is
\[
 \widehat w(E)=\frac{(\widehat b*\widehat b)(E)}{(\widehat b*\widehat b)(0)},
 \qquad \operatorname{supp}\widehat w\subset[-\gamma/2,\gamma/2]\subset(-\gamma,\gamma).
\]

For $H(u)=H^{(4)}+uD$ ($D=\sum_p d_p$, $d_p=-a_p\Pi_p\le 0$, $0\le a_p\le 1$) on the maximal interval $[0,u_{\max}]$ where every liquid branch $C_s$ has a unique ground state $\Pi_{{\rm MS},s}(u)$ separated by gap $\ge g_*/2=2\gamma>\gamma$, define
\[
 \mathcal W_u(O):=\int_\R w(t)\,e^{itH(u)}Oe^{-itH(u)}\,dt,\qquad
 K_u:=-\int_\R w(t)\int_0^t e^{i\tau H(u)} D e^{-i\tau H(u)}\,d\tau\,dt.
\]
Integrating the time derivative of the Heisenberg evolution gives $i[H(u),K_u]=D-\mathcal W_u(D)$. In a liquid branch, let $\phi_0$ be the ground vector and $\phi_j$ an excited eigenvector. Since $E_j-E_0\ge g_*/2>\gamma$, the matrix element of $\mathcal W_u(d_p)$ between them vanishes for each $p$. Differentiating the branch eigenvalue equation therefore gives
\[
 \langle\phi_j,\partial_u\phi_0\rangle
 =-\frac{\langle\phi_j,D\phi_0\rangle}{E_j-E_0}
 =-i\langle\phi_j,K_u\phi_0\rangle .
\]
This determines the derivative of the ground projection independently of the phase of $\phi_0$. Let $\partial_u\mathcal U_u=-iK_u\mathcal U_u$, $\mathcal U_0=I$, and define
\[
 X_p(u):=\int_0^u \mathcal U_v^*\mathcal W_v(d_p)\mathcal U_v\,dv .
\]
Because each $d_p$ preserves every branch and annihilates every frozen singleton, we obtain:
\begin{enumerate}[label=(\roman*)]
\item $\mathcal U_u \Pi_{{\rm MS},s} \mathcal U_u^* = \Pi_{{\rm MS},s}(u)$ on every liquid branch $C_s$, and $\mathcal U_u|F\rangle=|F\rangle$ on every descending frozen singleton $F$;
\item $\partial_u\bigl(\mathcal U_u^* H(u) \mathcal U_u\bigr)=\mathcal U_u^*\bigl(D+i[K_u,H(u)]\bigr)\mathcal U_u = \mathcal U_u^*\mathcal W_u(D)\mathcal U_u = \sum_p \mathcal U_u^*\mathcal W_u(d_p)\mathcal U_u$; integrating from $0$ to $u$ gives~\eqref{eq:ms-flow-Xp}, $\mathcal U_u^*H(u)\mathcal U_u=H^{(4)}+\sum_p X_p(u)$;
\item since $w(t)\ge 0$ and $d_p=-a_p\Pi_p\le 0$, $\mathcal W_v(d_p)\le 0$ and hence $X_p(u)\le 0$ as an operator, with $\|X_p(u)\|\le u a_p$, $[X_p(u),\Pi_{{\rm MS},s}]=0$, $X_p(u)|F\rangle=0$ on every descending frozen singleton, and $c_p:=\frac14\operatorname{Tr}(\Pi_{\rm MS} X_p(u))\le 0$ ($|c_p|\le u a_p$).
\end{enumerate}

\emph{Open-ball truncation~\eqref{eq:ms-openball-err}.} For $R=0$, set $X_{p,0}(u):=0$, which annihilates every frozen state and obeys $\|X_p(u)-X_{p,0}(u)\|\le ua_p$ (with $F(0)=1$). For any integer radius $R\ge 1$, let $H_{B_R}(u)$ and $D_{B_R}$ be obtained by dropping all local terms $h_\lozenge$ and $d_q$ not wholly supported inside $B_R(p)$, and define $\mathcal W_v^{B_R}(d_p)$, $K_v^{B_R}$, $\mathcal U_v^{B_R}$, and
\[
 X_{p,R}(u):=\int_0^u (\mathcal U_v^{B_R})^*\mathcal W_v^{B_R}(d_p)\mathcal U_v^{B_R}\,dv
\]
using the same filter $w(t)$, and let $v_{\rm LR}$ be the finite-range Lieb--Robinson velocity of $H(u)$ on $(\C^2)^{\otimes E}$ (uniform for $0\le u\le 1$).
\begin{itemize}
\item For any anchor $q\in B_{R/2}(p)$ (in particular $q=p$), truncate the $t$-integral in $\mathcal W_v(d_q)$ and $K_v$ at $T_q:=\operatorname{dist}(q,\partial B_R(p))/(2v_{\rm LR})$. For $|t|\le T_q$, the Lieb--Robinson Duhamel bound for deleting boundary terms across $\partial B_R(p)$ is bounded by $C a_q \operatorname{poly}(R)e^{-\mu\operatorname{dist}(q,\partial B_R(p))}$, while for $|t|>T_q$ the Gevrey tail $|w(t)|\le Ce^{-c\sqrt{|t|}}$ (and its first time moment for $K_v$) yields $C a_q e^{-c'\sqrt{\operatorname{dist}(q,\partial B_R(p))}}$.
\item Hence every filtered anchor $\mathcal W_v(d_q)$ and every generator term
\[
 k_q(v):=-\int_\R w(t)\int_0^t e^{i\tau H(v)}d_q e^{-i\tau H(v)}\,d\tau\,dt
\]
admits a shell decomposition with stretched-exponential decay $Ce^{-c'\sqrt{r}}$ (all polynomial moments finite uniformly in $v\in[0,1]$ and $N$), and $\|k_q(v)-k_q^{B_R}(v)\|\le C a_q e^{-c'\sqrt{\operatorname{dist}(q,\partial B_R(p))}}$ for $q\in B_{R/2}(p)$.
\item Applying the standard parameter-time Duhamel identity for $\mathcal U_v^* O \mathcal U_v - (\mathcal U_v^{B_R})^* O \mathcal U_v^{B_R}$ together with the stretched-exponential Lieb--Robinson bound for the quasi-local generator $K_v=\sum_q k_q(v)$~\cite{BMNS12,NSY22}: anchors $q\in B_{R/2}(p)$ contribute the truncation error $Ce^{-c''\sqrt{R}}$, while anchors $q\notin B_{R/2}(p)$ commute with $\mathcal W_v(d_p)$ up to $Ce^{-c''\sqrt{\operatorname{dist}(q,p)}}$, whose two-dimensional sum over $q$ loses only a fixed polynomial factor. Integrating $v\in[0,u]$ produces the common linear prefactor $ua_p$, giving~\eqref{eq:ms-openball-err}: $\|X_p(u)-X_{p,R}(u)\|\le C u a_p F(R)$ with $0\le F(R)\le 1$ and $F(R)=e^{-c\sqrt R}$.
\end{itemize}
Finally, if $\sigma$ matches any planar period-$4$ template $F$ on every full star of $B_R(p)$, then every retained bare term $h_\lozenge$ and $d_q$ in $B_R(p)$ annihilates $|\sigma\rangle$ identically. Hence $H_{B_R}(v)|\sigma\rangle=0$, $d_p|\sigma\rangle=0$, $K_v^{B_R}|\sigma\rangle=0$, $\mathcal U_v^{B_R}|\sigma\rangle=|\sigma\rangle$, and $X_{p,R}(u)|\sigma\rangle=0$ identically.
\end{proof}

\subsection{Negative-part bootstrap, \texorpdfstring{$\sqrt{13}$}{sqrt(13)} Gram bound, and branchwise Gaussian transport}\label{app:ms-liquid-boot}

Before closing the bootstrap and exponential splitting, we prove the branchwise Gaussian transport lemma needed when frozen singletons or decoupled defect blocks cross the spectral band of interest.

\begin{lemma}[Branchwise Gaussian transport]\label{lem:ms-branch-gaussian}
Let $H(u)$ be a finite-dimensional $C^1$ self-adjoint path preserving a fixed orthogonal decomposition $\mathcal H=(\bigoplus_s\mathcal H_s)\oplus\mathcal R$ (so both $H(u)$ and $\dot H(u)$ leave each $\mathcal H_s$ and $\mathcal R$ invariant, with zero off-block matrix elements). In each block $\mathcal H_s$, let $\Pi_s(u)$ be the spectral projection onto a continuously chosen spectral band separated from the rest of $\operatorname{spec}(H(u)|_{\mathcal H_s})$ by at least $g/2>0$, and set $\Pi(u):=\bigoplus_s\Pi_s(u)\oplus 0$ of total rank $p$. For $q>0$, define
\[
 w_q(t):=\frac12\operatorname{sgn}(t)\operatorname{erfc}\!\left(\frac{|t|}{2\sqrt q}\right),\qquad
 K_q:=\int_\R w_q(t)\,e^{itH}\dot H e^{-itH}\,dt.
\]
Then
\begin{equation}\label{eq:ms-branch-gaussian}
 \bigl\|\dot\Pi - i[K_q,\Pi]\bigr\| \le \frac{2\sqrt p}{g}\,\|\dot H\|\,e^{-qg^2/4}.
\end{equation}
\end{lemma}

\begin{proof}
Inside each fixed block $\mathcal H_s$, the isolated band projection $\Pi_s(u)$ is $C^1$. Choose a block-adapted instantaneous eigenbasis of $H(u)$; let $j$ index eigenstates in $\operatorname{ran}\Pi$ and $k$ index eigenstates in $\ker\Pi$ lying in the \emph{same} block $\mathcal H_s$, with $\omega:=E_k-E_j$ ($|\omega|\ge g/2$). Differentiating $[H,\Pi]=0$ gives $\dot\Pi_{kj}=-\dot H_{kj}/\omega$. With Fourier convention $e^{i\omega t}$, $\widehat w_q(\omega)=i(1-e^{-q\omega^2})/\omega$, so the $(k,j)$ matrix element of $\dot\Pi-i[K_q,\Pi]$ equals $-e^{-q\omega^2}\dot H_{kj}/\omega$. Matrix elements between distinct blocks $\mathcal H_s\neq\mathcal H_{s'}$ or involving $\mathcal R$ vanish identically, so the calculation decouples across blocks and stays unaffected by the spectrum inside $\mathcal R$. By $\dot\Pi\Pi+\Pi\dot\Pi=\dot\Pi$, only the off-diagonal block $M:=(I-\Pi)(\dot\Pi-i[K_q,\Pi])\Pi$ and its adjoint $M^*$ are nonzero. Each of the $p$ columns of $M$ has $\ell^2$ norm at most $(2/g)e^{-qg^2/4}\|\dot H\|$, so $\|M\|\le\|M\|_{\rm HS}\le(2\sqrt p/g)e^{-qg^2/4}\|\dot H\|$. Since a self-adjoint $2\times 2$ off-diagonal block matrix has operator norm equal to $\|M\|$,~\eqref{eq:ms-branch-gaussian} follows.
\end{proof}

\begin{proof}[Proof of~\eqref{eq:ms-gram13}--\eqref{eq:ms-rel-form} and exponential splitting]
Let $Z_p:=(X_p-c_pI)_-\ge 0$ and $Z_{p,R}:=(X_{p,R}-c_pI)_-\ge 0$, where $S_-:=\frac12(|S|-S)=\max(-S,0)$. Since $\|X_p\|\le u a_p$, $\|X_{p,R}\|\le u a_p$, and $|c_p|\le u a_p$, both $S_p:=X_p-c_pI$ and $S_{p,R}:=X_{p,R}-c_pI$ have operator norm $\le 2u a_p$, so $\|Z_p\|\le 2ua_p$. Using the positive-operator square-root H\"older inequality $\|S^{1/2}-T^{1/2}\|\le\|S-T\|^{1/2}$ ($S,T\ge 0$) on $S=S_p^2$, $T=S_{p,R}^2$ together with $\|S_p^2-S_{p,R}^2\|\le(\|S_p\|+\|S_{p,R}\|)\|S_p-S_{p,R}\|$ and~\eqref{eq:ms-openball-err} ($0\le F(R)\le 1$), we obtain
\[
 \|Z_p-Z_{p,R}\|
 \le \frac12\|S_p-S_{p,R}\| + \frac12\sqrt{4u a_p\|S_p-S_{p,R}\|}
 \le C u a_p \sqrt{F(R)} =: C u a_p F_0(R).
\]
Thus the linear factor $u a_p$ is preserved and $F_0(R)=\sqrt{F(R)}$ remains stretched-exponentially decaying. Furthermore, on any configuration $|\sigma\rangle$ matching a planar template $F$ on every full star of $B_R(p)$, we have $X_{p,R}|\sigma\rangle=0$, so $(X_{p,R}-c_pI)|\sigma\rangle=(-c_p)|\sigma\rangle$ with $-c_p\ge 0$; hence $Z_{p,R}|\sigma\rangle=0$ identically.

\emph{Action on $\Pi_{\rm MS}$, $\Pi_{\rm KR}$, $P_{\widetilde W}^o$, and $P_{\widetilde W}^\star$.} Taking $R_0:=\lfloor\kappa L\rfloor$ ($\kappa$ small enough for torus LTQO in Theorem~\ref{thm:main}(c) and Theorem~\ref{thm:ms-branches}(c)), since $X_{p,R_0}$ is supported inside $B_{R_0}(p)$ with $\|X_{p,R_0}\|\le u a_p$, torus LTQO on $\Pi_{\rm MS}$ and~\eqref{eq:ms-openball-err} give
\[
 \|\Pi_{\rm MS}(X_p-c_pI)\Pi_{\rm MS}\| \le \|\Pi_{\rm MS}(X_{p,R_0}-c_pI)\Pi_{\rm MS}\| + \|X_p-X_{p,R_0}\| \le C u a_p F_{\rm LTQO}(L),
\]
where $F_{\rm LTQO}(L):=F_0(\lfloor\kappa L\rfloor)+e^{-c'L}$. Because $[\Pi_{\rm MS},X_p]=0$, $Z_p\Pi_{\rm MS} = (\Pi_{\rm MS}(X_p-c_pI)\Pi_{\rm MS})_-$, so $\|Z_p\Pi_{\rm MS}\|\le C u a_p F_{\rm LTQO}(L)$, and by~\eqref{eq:ms-PQ-diff} ($\|\Pi_{\rm MS}-\Pi_{\rm KR}\|\le C'e^{-c'N}$), $\|Z_p\Pi_{\rm KR}\|\le C u a_p F_{\rm LTQO}(L)$ as well.

Now fix $1\le n\le\lfloor L/18\rfloor$ (so $2n+1\le L/8$), fix a translation-covariant anchor vertex $p_0\in p$ for each lozenge orientation (so every vertex $z\in\T_{L_1,L_2}$ anchors exactly three lozenges), form the \emph{centered} square $\widetilde W:=\widetilde W_{p,n}:=p_0+[-n,n]^2=W_{p_0-(n,n),\,2n+1}$, choose $0<\eta'\le\eta$ small enough that $B_{\lfloor\eta' n\rfloor}(p)$ lies within distance $\eta n$ of $p_0$ as required by Lemma~\ref{lem:thick-buffer} on $Q_n=p_0+[-n,n]^2=\widetilde W$, and set $R:=\lfloor\eta' n\rfloor$ (at small $n$ where $R=0$, $X_{p,0}=0$ gives $Z_{p,0}=(-c_pI)_-=0$, so all estimates below hold trivially). Applying Lemma~\ref{lem:thick-buffer} to the nonnegative local operator $Z_{p,R}^*Z_{p,R}$ supported in $B_R(p)$ yields
\[
 \|Z_{p,R} P_{\widetilde W}^o\|^2 = \|P_{\widetilde W}^o Z_{p,R}^* Z_{p,R} P_{\widetilde W}^o\|
 \le \|\Pi_{\rm KR} Z_{p,R}^* Z_{p,R} \Pi_{\rm KR}\| + C\|Z_{p,R}\|^2 e^{-bn}
 \le \bigl(C u a_p F_1(n)\bigr)^2,
\]
using $\|Z_{p,R}\Pi_{\rm KR}\|\le\|Z_p\Pi_{\rm KR}\|+\|Z_p-Z_{p,R}\|\le Cua_p[F_{\rm LTQO}(L)+F_0(R)]$ (setting $F_1(n):=F_0(\lfloor\eta' n\rfloor)+F_{\rm LTQO}(18n)+e^{-bn/2}$ for $n\ge 1$, and $F_1(0):=1$ for the $n=1$ telescoping term below).

To lift $\|Z_{p,R}P_{\widetilde W}^o\|$ to $\|Z_{p,R}P_{\widetilde W}^\star\|$, decompose by exterior crossing words $w$ of $\widetilde W$ (since $B_R(p)\subset\widetilde W$ and $Z_{p,R}$ preserves every exterior dimer, images of distinct fibers $w$ are mutually orthogonal). On a fixed fiber $w$ with $M=|\Omega_{\widetilde W}^w|$ fillings and $k=|\mathcal F(\widetilde W,w)|\le 12$ distinct planar frozen fillings, let $D_F:=\sum_{d\in\mathcal F(\widetilde W,w)}|d\rangle\langle d|$. Since every $d\in\mathcal F(\widetilde W,w)$ matches a planar template $F$ on all full stars of $\widetilde W\supset B_R(p)$, we have $Z_{p,R}D_F=0$.
\begin{itemize}
\item If $M=k$, then $v_w\in\operatorname{ran}D_F$, so $P_{\widetilde W}^\star(w)=D_F$ and $Z_{p,R}P_{\widetilde W}^\star(w)=0$.
\item If $M>k$, then $v_w=\frac{1}{\sqrt M}\sum_{d\in\Omega_{\widetilde W}^w}|d\rangle$ satisfies $\|(I-D_F)v_w\|=\sqrt{1-k/M}\ge\sqrt{1-\frac{k}{k+1}}=\frac{1}{\sqrt{k+1}}\ge\frac{1}{\sqrt{13}}$. Thus $\operatorname{ran}P_{\widetilde W}^\star(w)=\operatorname{ran}D_F\oplus\C\tilde v_w$ where $\tilde v_w:=\|(I-D_F)v_w\|^{-1}(I-D_F)v_w$ is a unit vector. Since $Z_{p,R}D_F=0$,
\[
 \|Z_{p,R}P_{\widetilde W}^\star(w)\| = \|Z_{p,R}\tilde v_w\| = \frac{\|Z_{p,R}(I-D_F)v_w\|}{\|(I-D_F)v_w\|}
 = \frac{\|Z_{p,R}v_w\|}{\|(I-D_F)v_w\|} \le \sqrt{13}\,\|Z_{p,R}P_{\widetilde W}^o(w)\|.
\]
\end{itemize}
Taking the supremum over $w$ establishes~\eqref{eq:ms-gram13}: $\|Z_{p,R}P_{\widetilde W_{p,n}}^\star\|\le\sqrt{13}\,Cua_p F_1(n)$ for $R=\lfloor\eta' n\rfloor$.

\emph{Telescoping relative form bound~\eqref{eq:ms-rel-form}.} Let $n_{\max}:=\lfloor L/18\rfloor$, and for $1\le n\le n_{\max}$ define $R_n:=\lfloor\eta' n\rfloor$ and
\[
 Y_{p,n}:=(I-P_{\widetilde W_{p,n}}^\star)Z_{p,R_n}(I-P_{\widetilde W_{p,n}}^\star),\qquad Y_{p,0}:=0.
\]
Writing $Z_p = (Z_p - Z_{p,R_{n_{\max}}}) + (Z_{p,R_{n_{\max}}}-Y_{p,n_{\max}}) + \sum_{n=1}^{n_{\max}}(Y_{p,n}-Y_{p,n-1})$:
\begin{itemize}
\item $\|Z_p - Z_{p,R_{n_{\max}}}\|\le Cua_p F_0(R_{n_{\max}})$ and $\|Z_{p,R_{n_{\max}}}-Y_{p,n_{\max}}\|\le 2\|Z_{p,R_{n_{\max}}}P_{\widetilde W_{p,n_{\max}}}^\star\|\le Cua_p F_1(n_{\max})$; summing over all $p$ produces the scalar tail $r I$ with $r\le C u N F_2(L)$, where $F_2(L):=F_0(R_{n_{\max}})+\sum_{m\ge n_{\max}}F_1(m)$.
\item For each $n\ge 2$, since $\widetilde W_{p,n-1}\subset\widetilde W_{p,n}$, reverse nesting gives $I-P_{\widetilde W_{p,n-1}}^\star\le I-P_{\widetilde W_{p,n}}^\star$; setting $Q_{p,n}:=I-P_{\widetilde W_{p,n}}^\star$, we have $Y_{p,n}-Y_{p,n-1}=Q_{p,n}(Y_{p,n}-Y_{p,n-1})Q_{p,n}$. Estimating the operator norm of the interior difference via~\eqref{eq:ms-gram13} and $\|Z_{p,R_n}-Z_{p,R_{n-1}}\|\le Cua_p F_0(R_{n-1})$ gives
\[
 \|Y_{p,n}-Y_{p,n-1}\| \le \|Z_{p,R_n}-Z_{p,R_{n-1}}\| + 2\|Z_{p,R_{n-1}}P_{\widetilde W_{p,n-1}}^\star\| \le C u a_p F_1(n-1),
\]
whence $Y_{p,n}-Y_{p,n-1}\le C u a_p F_1(n-1)(I-P_{\widetilde W_{p,n}}^\star)$ (and $Y_{p,1}\le 2ua_p(I-P_{\widetilde W_{p,1}}^\star)$).
\end{itemize}
Summing over $p$ and $1\le n\le n_{\max}$ (using $0\le a_p\le 1$, $\sum_p(I-P_{\widetilde W_{p,n}}^\star)=3\sum_z(I-P_{W_{z,2n+1}}^\star)$, and Lemma~\ref{lem:ms-pstar-form} at side $2n+1\le L/8$) gives
\begin{multline*}
 \sum_p Z_p \le r I + 3C u\sum_{n=1}^{n_{\max}} F_1(n-1)\sum_z (I-P_{W_{z,2n+1}}^\star)\\
 \le r I + C' u\Bigl(\sum_{n=1}^\infty (2n+1)^2 e^{C\sqrt{\log(2n+3)}} F_1(n-1)\Bigr) H^{(4)}
 = b_0 u H^{(4)} + r I,
\end{multline*}
proving~\eqref{eq:ms-rel-form} because $F_1(n)$ decays stretched-exponentially ($e^{-c'\sqrt n}$), so $b_0<\infty$.

\emph{Closing the bootstrap.} Put $\bar e:=\sum_p c_p$. On every branch $C_s$, since $\mathcal U_u^*H(u)\mathcal U_u-\bar e I = H^{(4)}+\sum_p(X_p-c_pI)\ge H^{(4)}-\sum_p Z_p\ge (1-b_0 u)H^{(4)}-rI$:
\begin{itemize}
\item on $\C\psi_s^{(4)}$, $|e_s(u)-\bar e|=|\langle\psi_s^{(4)},\sum_p(X_p-c_pI)\psi_s^{(4)}\rangle|\le\sum_p\|\Pi_{\rm MS}(X_p-c_pI)\Pi_{\rm MS}\|\le C u N F_{\rm LTQO}(L)$;
\item on $\ell^2(C_s)\ominus\C\psi_s^{(4)}$, Theorem~\ref{thm:ms-gap} gives $H^{(4)}\ge g_*$, so $\mathcal U_u^*H(u)\mathcal U_u-\bar e I\ge (1-b_0 u)g_*-r$.
\end{itemize}
Fixing $\delta:=\min(1,1/(4b_0))$ and $L_*$ large enough that $r+CuNF_{\rm LTQO}(L)<g_*/8$ for all $L\ge L_*$, the branch gap on every $C_s$ exceeds $(3/4)g_*-g_*/8=(5/8)g_*>g_*/2$ throughout $[0,u_{\max}]$. By finite-dimensional eigenvalue continuity, $u_{\max}=\delta$.

\emph{Exponential four-state splitting.} To sharpen $|e_s(\lambda)-\bar e|\le C\lambda N F_0(L)$ to exponential splitting $E_4-E_1\le C e^{-cL}$, repeat the two-stage Gaussian switching of Proposition~\ref{prop:exp-bandwidth} with $d=\lfloor\kappa L\rfloor$ chosen so that $6d+O(1)$ lies within the linear scale of torus LTQO (Section~\ref{sec:torus-ltqo}): for any local Hermitian $B$ supported in $B_d(x)$, first ramp $-\lambda a_p\Pi_p$ for anchors within distance $3d$ of $x$ (near segment), then ramp the remaining anchors while holding near anchors fixed (far segment). Every point along both segments has a non-positive profile $0\le a_p\le 1$, so every liquid branch $C_s$ maintains gap $\ge g_*/2$. Apply Lemma~\ref{lem:ms-branch-gaussian} with $\mathcal H_s=\ell^2(C_s)$ ($s\in\Z_2^2$), $\mathcal R$ spanning the frozen singletons (and any star-defect blocks in the edge-qubit extension $(\C^2)^{\otimes E}$), $\Pi(u)=\Pi_{\rm MS}(u)=\sum_s\Pi_{{\rm MS},s}(u)$, $p=4$, $g=g_*$, and $q=L$. Because $\dot H$ preserves each $\mathcal H_s$ and $\mathcal R$ with zero off-block matrix elements,~\eqref{eq:ms-branch-gaussian} gives $\|\dot\Pi_{\rm MS}-i[K_q,\Pi_{\rm MS}]\|\le (4/g_*)\|\dot H\|e^{-Lg_*^2/4}$, and finite-range Lieb--Robinson localization truncating $K_q$ to the $d/2$-neighborhood of $\operatorname{supp}\dot H$ incurs total error $\operatorname{poly}(N,L)e^{-cL}$ (producing a near unitary supported in $B_{5d}(x)$ and a far unitary commuting with $B$). From the initial torus LTQO on $\Pi_{\rm MS}$ (Theorem~\ref{thm:ms-branches}(c)), we obtain $\inf_{m\in\R}\|\Pi_{\rm MS}(\lambda)B\Pi_{\rm MS}(\lambda)-m\Pi_{\rm MS}(\lambda)\|\le C\|B\|e^{-c'L}$. Summing over the $O(N)$ local terms of $H(\lambda)$ gives $E_4^{\rm liq}-E_1^{\rm liq}\le C e^{-cL}$ (restoring factor $t$ gives $Ct e^{-cL}$).
\end{proof}

\subsection{Fixed-\texorpdfstring{$U>0$}{U > 0} full edge-qubit extension and quasi-local bridge details}\label{app:ms-liquid-star}

\begin{proof}[Proof of Theorem~\ref{thm:ms-liquid-phase}(c) and thermodynamic limit]
\emph{Full edge-qubit Hilbert space with fixed star penalty $U>0$.} Let $\mathcal H_{\rm full}=(\C^2)^{\otimes E}$ and consider $H_{\rm full}(u):=H^{(4)}+U\sum_v\1_{\{N_v\neq 1\}}+uD$ ($D=-\sum_p a_p\Pi_p$, $0\le a_p\le 1$, rescaled by $t=1$), where each lozenge term $h_\lozenge$ and $\Pi_p$ acts only on valid dimer flips and commutes with every vertex degree $N_v$. Decompose $\mathcal H_{\rm full}=\bigoplus_{S\subset V}\mathcal H_S$ by the exact deterministic defect set $S:=\{v\in V: N_v\neq 1\}$. On the physical block $S=\emptyset$, Lemma~\ref{lem:ms-pstar-form} already holds. On any defect block $S\neq\emptyset$, define $P_W^\star:=0$ whenever $W\cap S\neq\emptyset$ and keep~\eqref{eq:ms-Pstar-def} whenever $W\cap S=\emptyset$.
\begin{itemize}
\item For any translate $z$ such that $W_{z,n}^+\cap S=\emptyset$, every vertex in $W_{z,n}^+$ has exact dimer degree $1$, so conditional on the exterior of $W_{z,n}^+$, the interior fiber is an ordinary matching space $\PM(W_{z,n}^+\setminus S(w))$ on an admissible exterior crossing word, for which the uniform local comparison gap of Appendix~\ref{app:stab-buffer} and Lemmas~\ref{lem:ms-borrow}--\ref{lem:ms-local-decomp} hold unchanged.
\item For any translate $z$ such that $W_{z,n}^+\cap S\neq\emptyset$, there are at most $(n')^2|S|\le 4n^2|S|$ such translates; bounding each trivially by $\|(I-P_{W_{z,n}}^\star)f\|^2\le\|f\|^2$ adds at most $4n^2|S|\|f\|^2\le (4n^2/U)\langle f, H_{\rm full}(0)f\rangle$ to the right-hand side of the one-step inequality~\eqref{eq:ms-onestep}.
\item Moreover, for $S\neq\emptyset$, the terminal term satisfies $\mathcal V^\star(n_{K_*})\le N\|f\|^2\le (N/U)\langle f,H_{\rm full}(0)f\rangle$ directly from the star penalty.
\end{itemize}
Hence on the entire edge-qubit space $\mathcal H_{\rm full}$,
\[
 \sum_z (I-P_{W_{z,n}}^\star) \le C\Bigl(n^2 e^{C\sqrt{\log(2+n)}} + \frac{n^2}{U}\Bigr)H_{\rm full}(0).
\]
Since ordinary thick-buffer (Lemma~\ref{lem:thick-buffer}) already holds in $\mathcal H_{\rm full}$ (with $P_W^o=0$ when $W\cap S\neq\emptyset$), the identical telescoping sum yields $\sum_p Z_p\le b_0(U)\,u H_{\rm full}(0)+rI$. On every defect block $S\neq\emptyset$, $H_{\rm full}(0)\ge U$, so
\[
 \mathcal U_u^*H_{\rm full}(u)\mathcal U_u - E_4^{\rm liq} I
 \ge (1-b_0(U)u)U - r - |E_4^{\rm liq}-\bar e|
 \ge \frac{U}{2}
\]
once $u<\delta(U):=\min(1,(4b_0(U))^{-1})$ and $L\ge L_*(U)$ so that $r+|E_4^{\rm liq}-\bar e|<U/4$ (where $|E_4^{\rm liq}-\bar e|\le C u N F_{\rm LTQO}(L)$). For Segment~2 on $\mathcal H_{\rm full}$, take $K_{\rm full}:=\mathcal U_\lambda^* H_{\rm full}(\lambda)\mathcal U_\lambda$ (which already carries the star penalty $U\sum_v\1_{\{N_v\neq 1\}}$) and interpolate linearly between $K_{\rm full}-E_1(K_{\rm full})I$ and $\widetilde H^{(4,6,8)}:=H^{(4,6,8)}+U\sum_v\1_{\{N_v\neq 1\}}$ (whose gap above $\Pi_{\rm KR}$ is at least $\min(g_{\rm KR},U)$ and norm is $O_U(N)$); the same min--max estimate preserves a uniform fifth-eigenvalue gap across the full two-segment path in $\mathcal H_{\rm full}$.

\emph{Thermodynamic limit and cone quasi-factorization.} For the infinite-plane assertion in part~(b) choose the auxiliary penalty $U=t$ and, if necessary, decrease $\delta$ to the corresponding threshold above. This does not change the physical Hamiltonian. The star penalty commutes with the lozenge terms and $D$, so it also leaves the generator $K_u$ unchanged. For part~(c) at any prescribed $U>0$ the dimensionless penalty in the preceding argument is $U/t$.

For fixed uniform detuning the interaction is translation-invariant and finite-range. Because thermodynamic convergence of the flow depends solely on the uniform stretched-exponential locality of $K_u$~\eqref{eq:ms-openball-err}, the local-limit argument of Proposition~\ref{prop:flow-transfer} applies directly across the branch-gapped path. The pulled-back liquid vectors coincide with the corresponding RK vectors up to phase. Their projector differs from $\Pi_{\rm KR}$ by $O(e^{-c'N})$, so torus LTQO gives the same weak-$*$ limit $\omega\circ\alpha$ for the entire band. Choosing an exact ground vector in the band proves the ground-state inequality as in Appendix~\ref{app:stab-monomer}. The exterior-unitary argument there applies in both directions to the stretched-exponential tail $Ce^{-c'\sqrt r}$, giving the asserted strict-cone classification on the geometric net and the transported braiding on the conjugated net.
\end{proof}

%% file: appL_aniso.tex
\section{Analytic proofs for the anisotropic interpolation}\label{app:aniso}

Throughout \S\S\ref{app:aniso-kr}--\ref{app:aniso-offrk}, $I=[z_0,1]$ ($z_0>0$) is fixed and positive constants $C,c,C_I,c_I,b_I,d_I$ depend only on $I$ unless noted otherwise.

\subsection{Dressed Pfaffian asymptotics as \texorpdfstring{$z\downarrow 0$}{z -> 0}: proof of Theorem~\ref{thm:aniso-closing}(b)}\label{app:aniso-endpoint}

\begin{proof}[Proof of Theorem~\ref{thm:aniso-closing}(b)]
Recall from~\eqref{eq:aniso-F-dressed} that $\ell_z:=\log(1/z)$, $\epsilon_u:=(-1)^{u_x+u_y}$, $h_u:=\1_{\{\{u,u+e_3\}\in D\}}$, and $\widetilde F(D)=F(D)-R(D)$, where $R(D)$ sums $(-2\epsilon_u)\,h_u(D)h_{u+a}(D)$ over $u\in\T_{L,L}$ and $a\in\{e_1,e_2\}$.

\emph{Step 1: Exact cancellation of isolated pair flips and neighboring anchors.}
A square plaquette ($n_d:0\leftrightarrow 0$) preserves $F$ and every diagonal indicator $h_u$, so $\Delta\widetilde F=0$. Consider a diagonal-changing lozenge anchored at $(u,a)$ ($a\in\{e_1,e_2\}$), which switches the zero-diagonal parallel pair $S_{u,a}=\{\{u,u+a\},\{u+e_3,u+e_3+a\}\}$ into the compact diagonal pair $I_{u,a}:=h_u h_{u+a}=1$. This flip shifts $F$ by $-2\epsilon_u$, which cancels its own newly created term $(-2\epsilon_u)I_{u,a}$ in $R$ identically. Among all other compact-pair terms in $R$, the two anchors $u+b$ and $u+a-b$ ($b\neq a$) share vertices with the active lozenge and therefore carry $h=0$ in both matchings of the lozenge; only the four neighboring spectator diagonal sites
\[
 W_{u,a}=\{u-e_1,\,u-e_2,\,u+a+e_1,\,u+a+e_2\}
\]
can complete affected compact pairs (anchored at $u-e_1$, $u-e_2$, and $u+a$ along $e_1,e_2$). Each of those four affected neighboring compact pairs carries staggered sign $-\epsilon_u$, so writing $M_{u,a}:=\sum_{w\in W_{u,a}}h_w$ gives $\Delta\widetilde F=-2\epsilon_u M_{u,a}$ on the creation transition $S_{u,a}\to\{I_{u,a}=1\}$. Because this transition occurs at heat-bath rate $z^2/(1+z^2)$, reversible detailed balance yields the infinite-volume pure-$4$-cycle Dirichlet energy density~\eqref{eq:aniso-e4-dressed}:
\[
 e_4(z)=\frac{4z^2}{1+z^2}\sum_{a\in\{e_1,e_2\}}\mu_z\bigl[\1_{S_{0,a}}M_{0,a}^2\bigr].
\]

\emph{Step 2: Anisotropic bulk inverse and $6\times 6$ Pfaffian expansion.}
In the real Kasteleyn orientation of Section~\ref{sec:kasteleyn-planar} with weighted forward entries $(1,s_u,-s_u z)$ ($s_u=(-1)^{u_x}$), the operator $-K^2$ is scalar on the two-site unit cell with Fourier symbol $4D_z$ ($D_z=\sin^2 p+\sin^2 q+z^2\cos^2(q-p)$). Hence $B_z:=(-K^2)^{-1}$ is supported on even displacements $r=v-u$ with
\[
 B_z(r)=\frac14\av{\frac{\cos(pr_x+qr_y)}{D_z}},
\]
and the full-plane inverse $G=K_{\infty,z}^{-1}=-KB_z$ satisfies $\sum_v|G(u,v)|^2=B_z(0)=(2\pi)^{-1}\ell_z+O(1)$ as $z\downarrow 0$. For each fixed even displacement $r$, $B_z(r)=(2\pi)^{-1}\ell_z+O_r(1)$. Splitting by square-lattice checkerboard parity:
\begin{itemize}[itemsep=1pt,topsep=2pt]
\item For \emph{like} checkerboard colors, $G(u,v)=0$ on even--even displacements, whereas on odd--odd displacements only the diagonal stencil of $-K$ acts on $B_z$, giving $G(u,v)=s_u t+O_r(z)$ with $t:=z\ell_z/\pi$. In particular, the diagonal dimer density is $\rho_d(z)=\mu_z(h_u=1)=z|G(u,u+e_3)|=z^2\ell_z/\pi+O(z^2)$.
\item For \emph{unlike} checkerboard colors, $G(u,v)$ takes differences of $B_z$ at adjacent even sites. Put $A=\sin^2 p+\sin^2 q$. For fixed $(j,k)$ the numerator $1-\cos(2jp+2kq)$ is $O_{j,k}(A)$. Since $D_z\asymp A+z^2$, replacing $D_z$ by $A$ in that difference costs at most $C_{j,k}\av{z^2/(A+z^2)}=O_{j,k}(z^2\ell_z)$. Thus the limiting inverse $G_0$ is given by differences of the potential
\[
 b(j,k)=\lim_{z\downarrow0}[B_z(0)-B_z(2j,2k)]
 =\frac14\av{\frac{1-\cos(2jp+2kq)}{A}} .
\]
\end{itemize}

By symmetry $b(1,0)=1/4$ and $b(0,0)=0$. Expanding the cosine for $b(1,1)$, the odd term integrates to zero. With $a=\sin^2p$, integrate first over $q$ and then set $v=\cos p$ on $[0,\pi/2]$:
\[
 b(1,1)=\frac12-\av{\frac{a\sin^2 q}{A}}
 =\frac2\pi\int_0^1\frac{1-v^2}{\sqrt{2-v^2}}\,dv=\frac1\pi .
\]
The four-neighbor lattice Laplacian cancels the denominator $4A$ and integrates to zero away from the origin. Its equations at $(1,0)$ and $(1,1)$ now give $b(2,0)=1-2/\pi$ and $b(2,1)=2/\pi-1/4$.

Fix $a\in\{e_1,e_2\}$ and a single spectator $w\in W_{0,a}$; by the reflection $(x,y)\mapsto(y,x)$ and inversion across the lozenge center, it suffices to take $a=e_1$ and $w\in\{(-1,0),(0,-1)\}$, setting $p:=\pi^{-1}$. First, $S_{0,e_1}=\{\{(0,0),(1,0)\},\{(1,-1),(2,-1)\}\}$ covers two even-parity (black) sites $B_2=((0,0),(1,-1))$ and two odd-parity (white) sites $W_2=((1,0),(2,-1))$, where $G_0[B_2,W_2]=\begin{pmatrix}-1/4 & -1/4+p\\ 1/4 & -1/4\end{pmatrix}$ gives $\lim_{z\downarrow 0}\mu_z(S_{0,e_1})=|\det G_0[B_2,W_2]|=\frac18-\frac{p}{4}=:p_0$. Adjoining $\{w,w+e_3\}$ (both endpoints white for these two representatives $w\in\{(-1,0),(0,-1)\}$; the other two spectators have black endpoints by inversion) yields two black sites $B_2=(b_1,b_2)$ and four white sites $W_4=(w_1,w_2,w_3,w_4)=((1,0),(2,-1),w,w+e_3)$. Expanding the $6\times 6$ block Pfaffian gives
\[
 \Pf\begin{pmatrix}J_B & M\\ -M^{\mathsf T} & A\end{pmatrix}
 = G(b_1,b_2)\,\Pf(A) + \sum_{1\le c<d\le 4}(-1)^{c+d}\,A_{cd}\,\det M_{\{1,2\},\,\{1,2,3,4\}\setminus\{c,d\}},
\]
where $G(b_1,b_2)=t+O(z)$ ($b_2-b_1=(1,-1)$ is odd--odd, $t=z\ell_z/\pi$), $M=G[B_2,W_4]=G_0[B_2,W_4]+O(z)$, and $A=G[W_4,W_4]$ vanishes on the two even--even pairs among $W_4$ and equals $\pm t+O(z)$ on the remaining four odd--odd pairs:
\begin{itemize}[itemsep=1pt,topsep=2pt]
\item For the collinear spectator $w=(-1,0)$, $W_4=((1,0),(2,-1),(-1,0),(0,-1))$ has odd--odd pairs $(1,2),(1,4),(2,3),(3,4)$ with $A_{12}=A_{14}=A_{34}=-t+O(z)$, $A_{23}=t+O(z)$ (so $\Pf(A)=A_{12}A_{34}+A_{14}A_{23}=O(tz)$ and $G(b_1,b_2)\Pf(A)=O(t^2z)=o(z)$), and complementary $2\times 2$ determinants $\frac{1-2p}{8}$, $\frac{1-4p+8p^2}{8}$, $-\frac18$, $\frac{1-2p}{8}$ in $G_0$, summing to $(\frac12-p+p^2)t+O(z)$.
\item For the corner spectator $w=(0,-1)$, $W_4=((1,0),(2,-1),(0,-1),(1,-2))$ has odd--odd pairs $(1,2),(1,3),(2,4),(3,4)$ with $A_{12}=A_{13}=-t+O(z)$, $A_{24}=A_{34}=t+O(z)$ (again $\Pf(A)=A_{12}A_{34}-A_{13}A_{24}=O(tz)$ and $G(b_1,b_2)\Pf(A)=o(z)$), and complementary determinants $\frac{2p-1}{8}$, $\frac{1-4p}{8}$, $-\frac18$, $\frac{1-2p}{8}$, summing in modulus to $(\frac12-p)t+O(z)$.
\end{itemize}
Multiplying by the edge weight $z$ of $\{w,w+e_3\}$ gives
\[
 \frac{\mu_z(S_{0,a},\,h_w=1)}{z^2\ell_z/\pi}\longrightarrow
 \begin{cases}
  c_\parallel:=\frac12-\pi^{-1}+\pi^{-2}, & w\in\{-a,2a\},\\[2pt]
  c_\perp:=\frac12-\pi^{-1}, & w\in\{-b,a+b\},
 \end{cases}
\]
with remainder $O(z^2)$. For any two distinct spectators $w\neq w'$ in $W_{0,a}$, the four-edge event $S_{0,a}\cup\{\{w,w+e_3\},\{w',w'+e_3\}\}$ carries two explicit factors of $z$ from the two diagonal edges while its $8\times 8$ Pfaffian uses fixed-distance entries of $G$ bounded by $O(1)$ (unlike-color entries are $O(1)$ and like-color entries are $O(z\ell_z)=o(1)$), so the joint probability is $O(z^2)=o(z^2\ell_z)$. Expanding $M_{0,a}^2=\sum_w h_w+\sum_{w\neq w'}h_w h_{w'}$ in~\eqref{eq:aniso-e4-dressed} and summing the two orientations $a\in\{e_1,e_2\}$ yields
\[
 \lim_{z\downarrow 0}\frac{e_4(z)}{z^4\ell_z}=\frac{16}{\pi}(c_\parallel+c_\perp)=\frac{16}{\pi}\bigl(1-\pi^{-1}\bigr)^2.
\]

\emph{Step 3: Susceptibility of $\widetilde F$, sector restriction, and $6$-cycle restoration.}
Bijectively switching an occupied compact diagonal pair $\{I_{u,a}=1\}$ to its zero-diagonal parallel counterpart $S_{u,a}$ multiplies the Gibbs weight by $z^{-2}$, giving the exact swap identity $\mu_z(I_{u,a}=1)=z^2\mu_z(S_{u,a})$. We use this to show that the bulk variance per vertex $v_R(z):=\lim_{L\to\infty}N^{-1}\Var_{\pi_z}(R)$ vanishes as $z\downarrow 0$:
\begin{itemize}[itemsep=1pt,topsep=2pt]
\item identical-anchor contact terms contribute $8p_0 z^2+o(z^2)=(1-2/\pi)z^2+o(z^2)$;
\item distinct overlapping pairs of anchors force at least $3$ occupied diagonal edges and contribute $O(z^3)$;
\item vertex-disjoint pairs $(u,a)$ and $(v,b)$ carry edge-weight prefactor $O(z^4)$, and in the connected covariance $\mu_z(I_{u,a}I_{v,b})-\mu_z(I_{u,a})\mu_z(I_{v,b})$ all pairings without cross contractions cancel, leaving only $8\times 8$ pairings with at least two cross entries $G(x,y)$ ($x$ near $u$, $y$ near $v$). Summing over $v-u$ via Cauchy--Schwarz and $\sum_y|G(x,y)|^2=B_z(0)=O(\ell_z)$ bounds the disjoint sum by $O(z^4(1+\ell_z))$.
\end{itemize}
Thus $v_R(z)\to 0$ as $z\downarrow 0$, and the $L^2$ triangle inequality with $\lim_{z\downarrow 0}\chi(z)=2/\pi$ from~\eqref{eq:aniso-chi-z} gives $\lim_{z\downarrow 0}v_{\widetilde F}(z)=2/\pi$.

At any fixed $z\in(0,1]$, the uniform bulk lower bound $D_z\ge\delta(z)^2/4>0$ from~\eqref{eq:aniso-bulk-mass} gives exponential off-diagonal decay $|G_{\infty,z}(x,y)|\le C_z e^{-c_z|x-y|}$ and $O_z(e^{-c_z L})$ convergence of twisted torus inverses and the free-energy density $N^{-1}\log|\Pf K_{\theta,z}|$ (with twist-pair differences $|\log|\Pf K_{\theta,z}|-\log|\Pf K_{\theta\oplus e_j,z}||\le C_z L^2 e^{-c_z L}$, detailed in \S\ref{sec:aniso-ltqo}), so connected four-dimer covariances decay as $O_z(e^{-2c_z|u-v|})$ and both $N^{-1}\EE_{4,z}(\widetilde F,\widetilde F)$ and $N^{-1}\Var_{\pi_{z,s}}(\widetilde F)$ converge in each topological sector $s\in\Z_2^2$ to their full-plane limits $e_4(z)$ and $v_{\widetilde F}(z)$. One-step horizontal translation $x\mapsto x+1$ preserves each sector $\PM_s$, preserves pure-lozenge connectivity (hence maps $C_s$ onto $C_s$), and negates both $F$ and $R$, so $\mathbb E_{\pi_{z,s}(\cdot\mid C_s)}[\widetilde F]=0$. Moreover, covering the width-$4$ corridor $\T_{L,L}\setminus[4,L-1]^2$ by weight-$1$ square-lattice edges in each sector and tiling $[4,L-1]^2$ by domino boxes gives $Z_s(z)\ge e^{0.29N}$ (\S\ref{app:aniso-offrk}), so the frozen-singleton probability $p_{\rm fr}(s,z):=1-\pi_{z,s}(C_s)$ satisfies $p_{\rm fr}(s,z)\le 12e^{-0.29N}$ while $|\widetilde F|\le 5N$ pointwise; conditioning on $C_s$ changes both numerator and denominator by $O(N^2 e^{-0.29N})\to 0$ as $L\to\infty$. Rayleigh--Ritz on $C_s$ therefore yields
\[
 \limsup_{z\downarrow 0}\,\frac{\limsup_{L\to\infty,\; L\text{ even}}\max_{s\in\Z_2^2}\gap_4(C_s)}{z^4\log(1/z)}
 \le \frac{\frac{16}{\pi}(1-\pi^{-1})^2}{2/\pi}
 = 8\bigl(1-\pi^{-1}\bigr)^2.
\]

Finally take the side-two triangle with corners $(0,0),(2,0),(0,2)$, in the phase with diagonal anchored at $(1,1)$. The flip moves that diagonal to $(0,2)$ at heat-bath rate $1/2$. Of the possible partners in~\eqref{eq:aniso-F-dressed}, the diagonal at $(1,2)$ contributes with the same sign in both phases. All other partners meeting the triangle are excluded by its matching. The two remaining indicators are $h_{\rm old}=h_{(2,1)}$ and $h_{\rm new}=h_{(0,3)}$. Hence $(\Delta\widetilde F)^2=4(h_{\rm old}-h_{\rm new})^2$.

The event consisting of this triangle phase and $h_{\rm old}=1$ has probability $z^2\mu_z(E_4)$ by swapping its compact pair, where
\[
 E_4=\bigl\{\{(0,0),(1,0)\},\{(0,1),(0,2)\},\{(1,1),(2,1)\},\{(2,0),(3,0)\}\bigr\}.
\]
For $h_{\rm new}=1$ first flip the triangle, which preserves weight, then reflect $x\leftrightarrow y$. Reversing the starting phase and rotating the triangle by $180^\circ$ account for the other cases. As $z\downarrow0$, $\mu_z(E_4)$ tends to the square-lattice probability. With $B_4=((0,0),(0,2),(1,1),(2,0))$, $W'_4=((1,0),(0,1),(2,1),(3,0))$ and $p=\pi^{-1}$,
\begin{gather*}
 G_0[B_4,W'_4]=\begin{pmatrix}
 -\frac14 & -\frac14 & \frac14-p & -\frac34+2p \\[2pt]
 \frac14-p & \frac14 & -\frac14+p & \frac14-p \\[2pt]
 -\frac14 & \frac14 & -\frac14 & \frac14-p \\[2pt]
 \frac14 & \frac14-p & -\frac14 & -\frac14
 \end{pmatrix},\\[4pt]
 k_0:=|\det G_0[B_4,W'_4]|=\frac{p(1-3p+8p^3)}{8}=\frac{\pi^3-3\pi^2+8}{8\pi^4},
\end{gather*}
whereas the joint event in either active phase forces three diagonals and costs $O(z^3)$. The directed Dirichlet sum has prefactor $\frac12\cdot\frac12\cdot4=1$ from symmetrization, rate and squared increment. There are two orientations per vertex, two starting phases and two single events per phase. Thus $z^{-2}\lim_{L\to\infty}\EE_{6,z}(\widetilde F,\widetilde F)/N\to 8k_0=(\pi^3-3\pi^2+8)/\pi^4>0$.
\end{proof}

\begin{remark}[Sharp leading constant for $F$ in Theorem~\ref{thm:aniso-closing}(a)]\label{rem:aniso-kr-sharp}
In~\eqref{eq:aniso-local-energies} we bounded the zero-diagonal phase probabilities $P_L(z)$ and $P_B(z)$ of each $F$-changing lozenge and butterfly by $1$. Keeping those probabilities gives $e_{\rm KR}(F;z)=\frac{8z^2}{1+z^2}[P_L(z)+P_B(z)]$, where $P_L(0^+)=\frac18-\frac{1}{4\pi}$ (Step~2 above) and evaluating the $4\times 4$ determinant of $G_0$ on the zero-diagonal phase of a rotated $F$-changing butterfly gives $P_B(0^+)=\frac{p(5p-1-8p^3)}{8}\approx 0.01327$ ($p=\pi^{-1}$). Dividing by $\chi(0^+)=2/\pi$ tightens the upper bound of Theorem~\ref{thm:aniso-closing}(a) for the same trial observable $F$ from $8\pi$ to $4\pi[P_L(0^+)+P_B(0^+)]=\frac{\pi}{2}-\frac{3}{2}+\frac{5}{2\pi}-\frac{4}{\pi^3}\approx 0.7376$.
\end{remark}

\subsection{Proofs for weak-tangent two-scale screening and the KR gap (Section~\ref{sec:aniso-kr})}\label{app:aniso-kr}

We first record the fixed-window strong-edge separator obstruction referenced in Section~\ref{sec:aniso-weak-basis}. Let $A$ be the shifted, pole-completed boundary convolution along a strong-tangent (weight-$1$) half-plane cut with symbol $g(\theta)=F_z^{\rm str}(\theta+i\eta)/4$, put $e=(1,e^{i\theta},\dots,e^{i(n-1)\theta})^{\mathsf T}$ and $b(\theta)=(e,g(\theta)e)^{\mathsf T}$, and for each mask $S\subset\{0,\dots,n-1\}$ let $J_S:=S\cup\{n+i:i\notin S\}$. A finite-window quadratic separator is a $2n\times 2n$ Hermitian matrix $Q$ obeying, for some $\delta>0$,
\begin{equation}\label{eq:aniso-separator}
 Q_{J_S,J_S}\preceq 0\quad(\forall S),\qquad
 b(\theta)^*Qb(\theta)\ge\delta n(1+|g(\theta)|^2)\quad(\forall\theta),
\end{equation}
which certifies uniform finite-compression invertibility $\|P_XAu\|\ge\frac{\delta}{2\|Q\|}(\|u\|^2+\|Au\|^2)^{1/2}$ over all finite deletion masks $X$.

\begin{proposition}[No fixed-window strong-edge separator reaches $z\downarrow 0$]\label{prop:aniso-obstruction}
Fix any integer $n\ge 1$. There is no sequence $z\downarrow 0$, $\eta\downarrow 0$ of valid upper contours together with strict separators $(Q,\delta)$ of size $n$ satisfying~\eqref{eq:aniso-separator}.
\end{proposition}

\begin{proof}[Proof of Proposition~\ref{prop:aniso-obstruction}]
Fix an integer window size $n\ge 1$, and suppose for contradiction that there exist sequences $z\downarrow 0$, $\eta\downarrow 0$ of valid upper contours together with $2n\times 2n$ Hermitian separators $(Q,\delta)$ satisfying~\eqref{eq:aniso-separator}. Let $\mu_0$ be the normalized uniform measure on a closed arc strictly inside $(0,\pi/2)$ together with its three images under reflection $\theta\mapsto -\theta$ and shift $\theta\mapsto\theta+\pi$. On these four arcs, the $z\downarrow 0$, $\eta\downarrow 0$ boundary symbol converges uniformly to $g_0(\theta)=if_0(\theta)$, where
\[
 f_0(\theta)=\sgn(\sin\theta)\sqrt{1+\sin^2\theta}-\sin\theta
\]
is smooth, odd, and sign-reversing under $\theta\mapsto\theta+\pi$. Put $H(\theta):=-f'_0(\theta)$, which is real, even, centered under $\mu_0$ (since $f_0$ reverses sign under $\pi$-shift while $\mu_0$ is $\pi$-invariant), and satisfies $\int H^2\,d\mu_0>0$. Because $h_z(\theta):=\Ree g_z(\theta+i\eta)/\eta\to H(\theta)$ uniformly on the four arcs, the perturbed measure
\[
 d\mu_z:=(1+\alpha_z H)\,d\mu_0,\qquad \alpha_z:=-\frac{\int h_z\,d\mu_0}{\int h_z H\,d\mu_0}\to 0,
\]
is a probability measure for all sufficiently small $z$ satisfying $\int\Ree g_z\,d\mu_z=0$; since $\operatorname{Im}g_z(\theta+i\eta)$ is odd in $\theta$ and $H$ is even, $\int g_z\,d\mu_z=0$ identically.

Form the $2n\times 2n$ moment matrix $M_z:=\int b_z(\theta)b_z(\theta)^*\,d\mu_z(\theta)$, where $b_z(\theta)=(e(\theta),g_z(\theta+i\eta)e(\theta))^{\mathsf T}$ and $e(\theta)=(1,e^{i\theta},\dots,e^{i(n-1)\theta})^{\mathsf T}$. Because $|e_i(\theta)|^2=1$ and $\int g_z\,d\mu_z=0$, every forbidden diagonal-pair entry vanishes: $(M_z)_{i,n+i}=\int\overline{g_z}\,d\mu_z=0$ for all $0\le i<n$. As $z\downarrow 0$, $M_z\to M_0:=\int b_0 b_0^*\,d\mu_0$. Under $\theta\mapsto\theta+\pi$, $e_j(\theta+\pi)=(-1)^j e_j(\theta)$ while $g_0(\theta+\pi)e_j(\theta+\pi)=-(-1)^j g_0(\theta)e_j(\theta)$, so $M_0$ decomposes into the direct sum of two blocks supported on the complementary allowed masks
\[
 J_{\rm eo}=\{i\text{ even}\}\cup\{n+j:j\text{ odd}\},\qquad
 J_{\rm oe}=\{i\text{ odd}\}\cup\{n+j:j\text{ even}\}.
\]
Furthermore, $M_0\succ 0$: any vector in $\ker M_0$ would produce trigonometric polynomials $P,R$ of degree $<n$ with $P(\theta)+g_0(\theta)R(\theta)=0$ on the support arcs, which is impossible unless $P=R=0$ because $\sqrt{1+\sin^2\theta}$ is irrational in $w=e^{i\theta}$ (the quartic $-w^4+6w^2-1$ has four simple roots). Writing $\lambda_{\min}(M_0)=2a>0$, the matrix $M_0-aI$ is block-diagonal on $J_{\rm eo}$ and $J_{\rm oe}$ and positive semidefinite on each. For sufficiently small $z$, the perturbation $aI+(M_z-M_0)$ is Hermitian, vanishes on every forbidden pair $(i,n+i)$, and is strictly diagonally dominant; hence it decomposes as a positive combination of rank-one/$2\times 2$ PSD matrices supported on allowed two-element subsets $\{p,q\}$ ($q\neq p\pm n$), each contained in some allowed mask $J_S$. Consequently $M_z=(M_0-aI)+[aI+(M_z-M_0)]$ is a sum of positive semidefinite matrices supported on allowed masks $J_S$. Testing against any $Q$ satisfying $Q_{J_S,J_S}\preceq 0$ gives $\Tr(QM_z)\le 0$, contradicting $\Tr(QM_z)=\int b_z^*Qb_z\,d\mu_z\ge\delta n>0$.
\end{proof}

\begin{proof}[Proof of Proposition~\ref{prop:aniso-halfplane}]
Along the real tangential momentum line $k\in\R$, the clean half-plane operator $K_z(k)$ satisfies $K_z(k)^*K_z(k)\ge 4z^2\sin^2(k)I$. At $k=0$, $\ker K_z(0)=\operatorname{span}\{\phi\}$, where $\phi_x:=\1_{\{x=0\}}$ is localized entirely on the boundary row, with group velocity $\langle\phi,K'_z(0)\phi\rangle=2iz$; at $k=\pi$, $K_z(\pi)$ is invertible. A standard Lyapunov-Schmidt / Schur splitting at $k=0$ isolates the simple pole $a\phi\phi^{\mathsf T}/(2ik)$ with $a=1/z$ and shows that the pole-subtracted resolvent is analytic on a strip $0<|\operatorname{Im}k|\le h_I$ uniform across $z\in I$. Shrinking $\eta$ from Lemma~\ref{lem:aniso-weak-accretive} into $(0,h_I)$, setting $\mathcal F:=-4G$ (for the clean principal-value kernel $G$) and $\mathcal D:=\mathcal F+a\phi\phi^{\mathsf T}$, and conjugating by tangential weights $W_{tt}=e^{\eta t}$ together with normal Combes--Thomas weights $\exp(\pm b\min(x,n))$ yields uniform layer-block exponential decay $\|(W\mathcal D W^{-1})_{xx'}\|\le M e^{-m_1|x-x'|}$.

Now let $Y\subset\{(0,t):t\in\Z\}$ be a finite deletion set of even cardinality, and set $I_{\rm ret}:=\mathbb H\setminus Y$. Because $\mathcal F_{YY}$ is skew-symmetric of even order and $\phi_Y\phi_Y^{\mathsf T}$ is symmetric of rank one, $\det(\mathcal F_{YY}+a\phi_Y\phi_Y^{\mathsf T})=\det\mathcal F_{YY}\neq 0$ by Lemma~\ref{lem:aniso-weak-accretive}. Define the Schur complement and edge profile
\[
 F^Y:=\mathcal F_{I_{\rm ret}I_{\rm ret}}-\mathcal F_{I_{\rm ret}Y}\mathcal F_{YY}^{-1}\mathcal F_{YI_{\rm ret}},\qquad
 q:=\phi_{I_{\rm ret}}-\mathcal F_{I_{\rm ret}Y}\mathcal F_{YY}^{-1}\phi_Y,\qquad
 G_Y:=-\frac14 F^Y.
\]
As in Appendix~\ref{app:halfplaneproof}, $K_Yq=0$, $K_YG_Y=G_YK_Y=I$, and $\mathcal D/\mathcal D_{YY}=F^Y+aqq^{\mathsf T}$. Put $D_w=W\mathcal D W^{-1}$. Lemma~\ref{lem:aniso-weak-accretive} gives $\Ree (D_w)_{00}\ge\delta_I I$ on the boundary layer. In particular $\|(D_w)_{YY}^{-1}\|\le\delta_I^{-1}$. Extending a retained boundary vector by its eliminating solution on $Y$ shows that the boundary Schur complement has the same lower bound. Its diagonal is $aq(0,t)^2$.

For all layers the previous decay estimate gives
\[
 \|(D_w/(D_w)_{YY})_{xx'}\|
 \le M e^{-m_1|x-x'|}+M^2\delta_I^{-1}e^{-m_1(x+x')}.
\]
On the diagonal for $x>0$ only the correction contributes to $aq(x,t)^2$. Undoing the tangential weight for $t_u>t_v$ bounds $F^Y(u,v)+aq(u)q(v)$ by $C e^{-m_1|x_u-x_v|-\eta|t_u-t_v|}$. Antisymmetry gives the other ordering and averaging at equality gives~\eqref{eq:aniso-hp-q}--\eqref{eq:aniso-hp-G}.

For arbitrary $Y$ choose finite even sets agreeing with it on $[-j,j]$, adding a compensating deletion outside this interval if needed. The weighted boundary inverses converge strongly by the finite-section argument of Appendix~\ref{app:halfplaneproof}; the skew part and the rank-at-most-one symmetric part converge entrywise. The conserved tangential flux $\sum_{t_u\le l<t_v}q_Y(u)K_Y(u,v)q_Y(v)$ equals its clean value $1/a=z$ for finite even words, by evaluation beyond the deletions at infinity. Normal decay passes this value to the limit, so the limiting profile is nonzero.

For $0<b\le\eta/2$ and $\sigma=\pm1$, the kernels $G_Y-\sigma a q_Yq_Y^{\mathsf T}/4$ cancel the growing tail under conjugation by $e^{\sigma bt}$, giving two-sided inverses with row and column sums $O_I(1/b)$. For fixed $b$ the weighted stencils depend continuously on $z$, hence so do their inverses. Taking their difference after undoing the weights makes $q_Yq_Y^{\mathsf T}$ entrywise continuous. For periodic $Y$ this rank-one matrix is invariant under simultaneous translation by $P$, so $q_Y(x,t+P)=\chi q_Y(x,t)$, $\chi=\pm1$. At any site where the profile is nonzero the ratio defining $\chi$ stays continuous in a neighborhood of $z$. Thus $\chi$ is constant on $I$ and equals $(-1)^{|Y\cap[0,P)|}$ by Theorem~\ref{thm:halfplane}.
\end{proof}

\begin{proof}[Proof of Proposition~\ref{prop:aniso-band}]
\emph{(1) Physical parametrix.} Rotate the top half-plane by $180^\circ$ and use the vertex gauge $(-1)^{x'+ht'}$. The two profile characters in the common gauge agree since $(-1)^{a_t+hP}=(-1)^{a_b}$. Fold both kernels with spin $\tau=-(-1)^{a_b}$ by the Abel limit in the proof of Theorem~\ref{thm:twoedge}. The sign tails cancel in opposite pairs. Assemble $T$ using the bottom kernel for sources in $0\le x<h/2$ and the top kernel for $h/2\le x<h$. The defect $K_z(\tau)T-I$ is supported at normal distance $\ge h/2-2$ from each source, giving $\|K_z(\tau)T-I\|\le CVe^{-b_I h}$. Whenever this norm is $<1/2$, Neumann inversion yields $\|K_z(\tau)^{-1}\|\le CV$ and bounds entries at transverse separation $w$ by $O_I(e^{-b_I w}+V^2 e^{-b_I h})$.

\emph{(2) Two central roots and seam balance.} Fix $d_I<\min(\eta_*/2,1/4)$. On the infinite periodic cover glue the nearer-edge half-plane inverses of Proposition~\ref{prop:aniso-halfplane} in the weight $e^{\lambda t}$. The row and column sums of the defect are $O_I(|\lambda|^{-1}e^{-bh/2})$ for some $b>0$: only the opposite face contributes, and the sum along that face costs $O_I(1/|\lambda|)$. Choose $0<c_1<b/2$ and $h_0$ large so the defect is below $1/2$ whenever $h\ge h_0$ and $C_1e^{-c_1 h}<|\lambda|\le d_I$. Neumann inversion and transposition at the opposite weight give a two-sided inverse with row and column sums $O_I(1/|\lambda|)$. A Bloch solution at a root $v$ would be bounded in the weight $\lambda=-P^{-1}\log|v|$. Thus $f_z(v)=\det K_z(v)$ has no root in
\[
 C_1Pe^{-c_1h}<|\log|v||\le d_I P .
\]
The estimates are uniform for $z\in I$. The two bounding circles $|v|=e^{\pm d_I P}$ therefore stay free of zeros along the homotopy from $1$ to $z$. At $1$, increase $h_0$ so that the central roots in the proof of Theorem~\ref{thm:tr} lie between these circles. The argument principle on the annulus preserves their total multiplicity two. Reciprocity and reality would give four roots for a nonreal root off the unit circle. A simple conjugate pair on the unit circle would give a single sign change of the real function $f_z(e^{i\theta})$ on $(0,\pi)$, whereas both endpoint values would be nonzero squares of real Pfaffians. Thus the central roots are $\sigma e^{\pm s}$ with $\sigma=\pm1$ and $0\le s\le C_1Pe^{-c_1h}$.

To control the remaining roots uniformly in $h$, let $B$ denote their contribution to the \emph{square root} of the Cayley product in Theorem~\ref{thm:tr}. Each root or its reciprocal has modulus at most $e^{-d_I P}$, so the absolute log of each factor is $O(e^{-d_I P})$ for $e^{-d_I P}\le1/2$. There are at most $2h$ such factors. Consequently
\[
 |\log B|\le C_2 h e^{-d_I P},\qquad
 |\xi|=\left|\frac{f_z(-\tau)}{f_z(\tau)}\right|^{1/2}
 =B\begin{cases}\tanh(s/2),&\sigma=-\tau,\\
                  \coth(s/2),&\sigma=\tau .
   \end{cases}
\]
The physical Pfaffian is nonzero, excluding $s=0$ in the second case. Put $b_P=C_2h e^{-d_I P}$. In the first case $|\xi|\le e^{b_P}\tanh(s/2)$. In the second, $|\xi|\le1$ implies $\tanh(s/2)\ge B\ge e^{-b_P}$, so the same upper bound holds trivially. Choose $P_0$ once so that $C_2e^{-d_I P_0}\le c_1/2$ and $e^{-d_I P_0}\le1/2$. Then for every $P\ge P_0$ and $h\ge h_0$,
\[
 |\xi|\le\min\{1,e^{b_P}s/2\}
 \le\min\{1,(C_1/2)P e^{-c_1h/2}\}.
\]
This proves~\eqref{eq:aniso-seam-balance}.

\emph{(3) Short-period transverse ratio mixing.} Write $h_A,h_B\ge h/4$ for the exclusive widths, so $h=h_A+w+h_B\ge2w$. For $m=\emptyset,A,B,A\cup B$ remove the endpoints of the prescribed dimers. The four remaining heights, counting the end rows with their induced deletion words, are respectively
\[
 h,\qquad w+h_B,\qquad w+h_A,\qquad w .
\]
The endpoint sets of $A$ and $B$ are separated by at least $w-1$. Every remainder has even order and both seam classes by Lemma~\ref{lem:ribbon} (take $h_0\ge4$, $P_0\ge 4$). The inherited minors for the two one-sided events carry physical spin up to gauge, as in the proof of Theorem~\ref{thm:edgecyl}.

Let $M=K_z(\tau)^{-1}$, using $A,B$ also for their endpoint sets. For $w\ge C(1+\log V)$ the defect bounds in (1) are below $1/2$ on the full and one-sided cylinders. By Lemma~\ref{lem:jacobi},
\[
 \|M_{AA}^{-1}\|+\|M_{BB}^{-1}\|\le C_I V,\qquad
 \|M_{AB}\|_F\le C_I V^3e^{-b_I(w-1)} .
\]
The matrix in the likelihood correction thus has trace norm at most $C_I V^8 e^{-2b_I w}$. The prescribed edge weights cancel from the unconditioned Pfaffian ratio. Conditioning on the seam class multiplies this ratio by $F_{A\cup B}F_\emptyset/(F_A F_B)$, where $F_m$ is twice the conditional probability of the required remaining parity. By~\eqref{eq:aniso-seam-balance}, $|F_m-1|\le C_I P e^{-c'w}$ for all four remainders. Increasing the logarithmic threshold makes both errors smaller than $1/4$. Taking logarithms as in Corollary~\ref{cor:ratiopert} and exponentiating proves~\eqref{eq:aniso-short-transverse}.
\end{proof}

\begin{proof}[Proof of Lemma~\ref{lem:aniso-planar-inv}]
(1) Freeze all dimers incident to the middle $l-32$ columns of the bridge into a common skeleton $S$; their diagonal weights cancel per skeleton, leaving two $16$-column end guards containing at most $32h$ vertices in the source graph (whose left-end deletions modulo~$2$ fix a single seam class $p_s$). Close the two guards into a periodic weak-tangent cylinder of circumference $l+16$ or $l+17$ by inserting a $16$- or $17$-column clean spacer (deleting at most one outer midpoint vertex on the spacer to keep the total vertex count even). Choosing $0$ or $1$ axial midpoint edge across each guard--spacer interface adjusts the parity of each piece without isolating any acute $60^\circ$ corner tip, so Lemma~\ref{lem:collar-fill} guarantees at least one completion of every guard and spacer piece. Because the free region outside $S$ has at most $32h$ vertices in the source and at most $49h$ vertices in the closed cylinder, degree-$6$ counting and minimum bond weight $z_0$ give $Z_s\le 6^{32h}z_0^{-49h/2}Z_{\rm cyl}(p_s)$ upon summing over $S$, and reversely $Z_{\rm cyl}(p_t)\le 6^{49h}z_0^{-32h/2}Z_t$ for the target seam parity $p_t$. Since $Z_0/Z_1\in[1/3,3]$ on the closure cylinder, $Z_{\rm cyl}(p_s)\le 3Z_{\rm cyl}(p_t)$, giving $Z_s\le 3\cdot 6^{81h}z_0^{-81h/2}Z_t$.

(2) For distinct $u,v\in G$, Pfaffian Cramer's rule gives $|K^{-1}(u,v)|\le Z_z(G\setminus\{u,v\})/Z_z(G)$. Put $b_I=\max(64,\lceil P_0\rceil)$ with $P_0$ from Proposition~\ref{prop:aniso-band}. Mark the first and last $b_I$ columns and the columns within $b_I$ of either monomer, merging marked intervals across gaps shorter than $b_I$. If the entire rectangle is marked, its area is $O_I(h)$ and counting gives the bound. Otherwise the unmarked bridges have lengths between $b_I$ and $O(h^2)$. Their closure periods are at least $P_0$, so~\eqref{eq:aniso-seam-balance} gives $|\xi|\le1/2$ uniformly for large $h$. Bounded $h$ involves finitely many shapes and the weights are bounded below on $I$.

In the numerator sum over the $2^{O(h)}$ crossing patterns at the bounded number of cuts. In the denominator march from left to right, choosing zero or one midpoint dimer at each cut to make the preceding piece even. Total parity makes the last piece even. The original end tips retain neighbors by matchability; at a new end the neighbor toward mid-height is available. Lemma~\ref{lem:collar-fill} fills every target piece. The marked pieces have total area $O_I(h)$, and the chosen crossing weights are at least $z_0$ each. Item~(1) on each unmarked bridge now gives $|K^{-1}(u,v)|\le e^{C_I h}$, hence $\|K^{-1}\|\le e^{C'_I h}$ since $|G|=O(h^3)$. Removing a prescribed end cap leaves an outer-decorated rectangle of the same type.
\end{proof}

\begin{proof}[Proof of the longitudinal screening bound~\eqref{eq:aniso-long-buffer}]
\emph{Step 1: Reduction to a two-dimensional slow subspace.} Take a source-free corridor of length $\asymp N_{\rm seg}\asymp h^2$. Append two clean columns at each end and use two consecutive copies of the resulting pair of face words as one period $P$. This guarantees even retained order per period, regardless of the original deletion parity. The extension is common to all end states. We place the cutoff and its one-bond collar inside the original corridor, so no stencil used there changes.

Let $G_+,G_-$ be the kernels obtained by undoing the weights $e^{\pm d_I t}$ on the periodic-cover inverses of Proposition~\ref{prop:aniso-band}(2). For a finitely supported source its Bloch transform is a Laurent polynomial vector. By~\eqref{eq:center-cauchy} the difference of the two inverses on this source is a sum of residues between the bounding circles. To count the independent output profiles, write the Smith form as $K_z(v)=L(v)\operatorname{diag}(d_i(v))R(v)$ with $L,R$ invertible over $\C[v,v^{-1}]$. A zero of order $m$ of $d_i$ at a central root contributes at most $m$ coefficients of the principal part of the $i$th transformed source divided by $d_i$. Multiplying by $R^{-1}$ and taking residues at all output sites is linear in these coefficients. Their total number is two, including repeated roots. Since the kernels are real, their difference restricted to the central two-column cut $X$ thus has image in a common real subspace $U$ of dimension at most two.

For a solution of $Kf=0$ in the corridor, apply the stencil to its cutoff. The two boundary sources $g_L,g_R$ are at distance $\asymp N_{\rm seg}$ from $X$ and have norms at most $C\|f\|$. Applying $G_+$ to their sum and adding and subtracting $G_-g_R$ gives
\[
 f|_X=\bigl(G_+g_L+G_-g_R+(G_+-G_-)g_R\bigr)\big|_X.
\]
Here $G_+$ corresponds to the weight $e^{d_I t}$, so it decays from the left source to $X$; $G_-$ decays from the right. The source distances are at least a fixed fraction of $N_{\rm seg}$. By the weighted norm bounds the first two terms are $O_I(e^{-c_I N_{\rm seg}}\|f\|)$, and the third lies in $U$.

\emph{Step 2: End caps, exterior square, and Pfaffian cross ratio.} Fix the parities at the two ends, whose sum modulo two is the number of retained corridor sites modulo two. At either end admit every crossing matching avoiding deleted sites and leaving no isolated acute tip on the corridor side. Lemma~\ref{lem:collar-fill} makes every pair of such states compatible. In particular, imposing no test on the exterior side merely enlarges the alphabets.

Use the same two-column caps as in Appendix~\ref{app:stab-complete}, Step~1 of the annulus-gap proof. For a left state $a$ prescribe the canonical cap matching $m_a$ including the bonds to its corridor endpoints, and likewise $m_b$ at the right. Write $A=V(m_a)$, $B=V(m_b)$, $M=K_{G_{\rm cap}}^{-1}$. The interior partition function is $Z(G_{\rm cap})|\Pf M_{A\cup B}|$ by the complementary-minor formula, with $Z$ here taken at fugacity $z$. Indeed, deleting the two prescribed endpoint sets leaves precisely the free interior. Any weights assigned to the cut bonds multiply the transfer entry by separate row and column factors and cancel from the cross ratio.

Set $J=[\1_{\rm right},K]$, $F=M_{X,A}$ and $H=M_{X,B}$. By Lemma~\ref{lem:flux}, $F^{\mathsf T}JF=H^{\mathsf T}JH=0$ and $F^{\mathsf T}JH=\pm M_{AB}$. Applying Step~1 to arbitrary linear combinations of columns gives orthogonal projections $F_0,H_0$ onto $U$ with
$\|F-F_0\|+\|H-H_0\|\le C e^{-c_I N_{\rm seg}}\|M\|$.
Both projected self-fluxes have norm $O_I(e^{-c_I N_{\rm seg}}\|M\|^2)$. Since $\dim\wedge^2 U\le1$, the exterior-square identity of Theorem~\ref{thm:crossblock} gives
\begin{align*}
 s_2(F_0^{\mathsf T}JH_0)^2
 &\le \|\wedge^2(F_0^{\mathsf T}JH_0)\|\\
 &=\|\wedge^2(F_0^{\mathsf T}JF_0)\|^{1/2}
   \|\wedge^2(H_0^{\mathsf T}JH_0)\|^{1/2}\\
 &\le \|F_0^{\mathsf T}JF_0\|\,\|H_0^{\mathsf T}JH_0\|
 =O_I(e^{-2c_I N_{\rm seg}}\|M\|^4).
\end{align*}
Restoring the projection errors gives $s_2(M_{AB})\le Ce^{-c_I N_{\rm seg}}\|M\|^2$. Lemmas~\ref{lem:aniso-planar-inv}(2) and~\ref{lem:jacobi} bound $\|M\|,\|M_{AA}^{-1}\|,\|M_{BB}^{-1}\|$ by $e^{C_I h}$. For $X_{ab}=M_{AA}^{-1}M_{AB}M_{BB}^{-1}M_{AB}^{\mathsf T}$, Corollary~\ref{cor:ratiopert} yields
\[
 \|X_{ab}\|_1\le C hN_{\rm seg}\,s_2(M_{AB})e^{3C_Ih}
 \le e^{C'_I h-c_I N_{\rm seg}} .
\]
This is below $1/2$ for large $h$. In $\log T(a,b)$ the only term not separable in $a,b$ is $\frac12\log\det(I+X_{ab})$, bounded in modulus by $\|X_{ab}\|_1$. Taking the four-term difference proves~\eqref{eq:aniso-long-buffer} after increasing $C'_I$.
\end{proof}

\begin{proof}[Proof of~\eqref{eq:aniso-far-tv}--\eqref{eq:aniso-angle}]
First note why~\eqref{eq:aniso-buffer-osc} is uniform in the core weights. For two endpoint pairs $(s,t),(s',t')$ the ratio
$(SHU)_{st}/(SHU)_{s't'}$ averages the numbers
$(S_{si}/S_{s'i})(U_{jt}/U_{jt'})$ with nonnegative weights proportional to $S_{s'i}H_{ij}U_{jt'}$. Their log range is at most $D(S)+D(U)$, independently of $H$. Comparing the averages for $H$ and $H'$ proves~\eqref{eq:aniso-buffer-osc}.

Fix outer words and a seam class on the periodic band $\Sigma$. The slabs $A,M,B$ have widths in $\{w,w+1\}$, with $w=w(I)\ge\max(r_0,h_0)$ large. The blocks have lengths in $[n_0,2n_0]$, $n_0=\lceil w^2\rceil$. The data on each exclusive slab include its crossings into $M$. For a block interval $J$ put
\[
 E_{\rm ext}(B,J):=E(B\setminus J)\cup\{e\in E(B):e\text{ crosses }\partial J\},\qquad
 \text{ext}_J:=\sigma\cap E_{\rm ext}(B,J).
\]
Including $\{e\in E(B):e\text{ crosses }\partial J\}$ ensures that $\text{ext}_J$ records the diagonal $(1,-1)$ edge joining the rightmost bottom site of $B\cap J$ to the adjacent top site of $M\setminus J$ across $\partial_R J$ (the corresponding diagonal edge at $\partial_L J$ already lies in $E(B\setminus J)$). Moreover, because $J_{j+1}$ extends $J_j$ by a buffer block of length $\ge n_0\ge 2$ on both sides, every edge crossing $\partial J_{j+1}$ has both endpoints outside $J_j$, so the sets nest strictly: $E_{\rm ext}(B,J_{j+1})\subset E_{\rm ext}(B,J_j)\subset E(B)$.

For neighboring $A_1,A_2$ take realizations agreeing on all edges except those wholly inside a common interval $E$ of at most two consecutive blocks. Counting the matched vertices of $A\cap E$ modulo two shows that their $A$--$M$ crossing counts on $E$ have the same parity. Surround $E$ by one guard block per side to form $J_0$, then by $j\ge1$ buffer blocks per side to form $J_j$. Use the radial seam at $\partial_L J_j$ and denote its parity by $c$ for that comparison. Moving the seam changes its parity by the number of retained vertices swept out modulo two, the same for both realizations. The prescribed edges at both ends of $J_j$ agree.

\emph{Step 1: Far exteriors via double-slab $(M\cup B)$ buffers.} Inside $J_j$, $A_1=A_2$ on the $j$ flanking buffer blocks on each side while both $M$ and $B$ are unconditioned. On every buffer block, $M\cup B$ is a straight weak-tangent corridor of height $h_{MB}=h_M+h_B\in[2w,2w+2]$ and length $\in[n_0,2n_0]$ with identical top and bottom deletion words for $i=1,2$. A cut state $s$ across $\partial_L J_j$ (respectively $t$ across $\partial_R J_j$) specifies all occupied edges of the $(M\cup B)$-subgraph (edges with both endpoints in $M\cup B$, excluding $E(A)$) crossing $\partial_L J_j$ (respectively $\partial_R J_j$) whose endpoints are disjoint from the fixed crossing dimers of $A_1$ across $\partial J_j$; these edges partition disjointly into $E(B)$-edges crossing $\partial J_j$ (recorded by $\text{ext}_{J_j}$, including diagonal $B$--$M$ crossing edges) and pure $M$--$M$ crossing edges. Placing the seam at $\partial_L J_j$ fixes $|s|\bmod 2=c-c_A\bmod 2$ (same for $i=1,2$), and retained-vertex parity across each buffer block fixes the internal cut parities identically for $i=1,2$. Assign all interior edge weights of $J_j$ to the transfer matrices and all crossing-edge weights on $\partial J_j$ (together with exterior weights) to the exterior factor. By~\eqref{eq:aniso-long-buffer} applied at height $h_{MB}$ (since $n_0=\lceil w^2\rceil\asymp h_{MB}^2$) and Birkhoff contraction~\cite{Bir57}, the $j$ left and $j$ right double-slab buffer transfer matrices multiply to positive matrices $S_j,U_j$ of log cross-ratio diameter $\le\epsilon_j=\epsilon(e^\epsilon-1)^{j-1}$. Across the core $J_0$ (flanked by guard blocks of length $\ge n_0\gg r_0$ where $A_1=A_2$), changing $A_1$ to $A_2$ modifies only interior bottom-row deletions strictly away from the guard corners while preserving total parity, so Lemma~\ref{lem:collar-fill} makes both core transfer matrices $H_1^{(MB)},H_2^{(MB)}$ strictly positive on the same $(M\cup B)$-cut alphabets. For any realization $y$ of $\text{ext}_{J_j}=\sigma\cap E_{\rm ext}(B,J_j)$, define the exterior weight matrix $C_{\rm ext}(y)(t,s)\ge 0$ to be $0$ unless the $E(B)$-parts of $(s,t)$ match the $\partial J_j$-crossings of $y$ and the pure-$M$ parts of $(s,t)$ are vertex-disjoint from all dimers in $A_1|_{J_j^c}\cup y$, in which case $C_{\rm ext}(y)(t,s)$ equals the weight of $y$ times the crossing weights of the pure-$M$ parts of $(s,t)$ times the partition function of $M\setminus J_j$ minus all endpoints of $A_1|_{J_j^c}\cup y\cup s\cup t$. This matrix is completely independent of $i\in\{1,2\}$, and
\[
 Z(y\mid A_i)=\sum_{s,t} C_{\rm ext}(y)(t,s)\,\bigl(S_j H_i^{(MB)} U_j\bigr)_{s,t}.
\]
In particular $Z(y\mid A_1)>0\iff C_{\rm ext}(y)\not\equiv 0\iff Z(y\mid A_2)>0$. By~\eqref{eq:aniso-buffer-osc}, the entrywise ratios of $S_j H_1^{(MB)} U_j$ to $S_j H_2^{(MB)} U_j$ lie in $[r_j,e^{4\epsilon_j}r_j]$ for some $r_j>0$ independent of $y$. So does $R_j(y):=Z(y\mid A_1)/Z(y\mid A_2)$, a weighted average of these ratios.

The coupling needs this estimate \emph{after} the coarser shells have agreed. Write $Y_j=\text{ext}_{J_j}$. Let $\mathcal Y$ consist of all feasible values of $Y_j$, or just those extending a particular common value of $Y_{j+1}$ of positive probability. Nesting makes this the same subset for both laws. With $\mu_i=\mu(\cdot\mid A_i)$, for every $y\in\mathcal Y$,
\[
 \frac{\mu_1(Y_j=y\mid Y_j\in\mathcal Y)}
      {\mu_2(Y_j=y\mid Y_j\in\mathcal Y)}
 =\frac{R_j(y)}{\mathbb E_{\mu_2}[R_j(Y_j)\mid Y_j\in\mathcal Y]}
 \in[e^{-4\epsilon_j},e^{4\epsilon_j}].
\]
The denominator lies in the same interval as $R_j(y)$ before normalization, proving~\eqref{eq:aniso-far-tv} and its conditional form:
\begin{equation}\label{eq:aniso-cond-far-tv}
 \TV\bigl(\mu(\text{ext}_{J_j}\mid\text{ext}_{J_{j+1}},A_1),\,\mu(\text{ext}_{J_j}\mid\text{ext}_{J_{j+1}},A_2)\bigr)\le e^{4\epsilon_j}-1.
\end{equation}

\emph{Step 2: Common longitudinal-cap closure and near-field odds~\eqref{eq:aniso-near-odds}.} Fix a feasible exterior realization $y=\text{ext}_{J_1}=\sigma\cap E_{\rm ext}(B,J_1)$. Because $E_{\rm ext}(B,J_1)$ contains every edge of $E(B)$ outside $J_1$ and every edge of $E(B)$ crossing $\partial_L J_1$ or $\partial_R J_1$ (including any diagonal $B$--$M$ crossing edge), $y$ fixes the complete $E(B)$-crossing sets $(s_B,t_B)$ across $(\partial_L J_1,\partial_R J_1)$ as well as all $B$--$M$ deletions on $M\setminus J_1$, so the exterior middle-slab graph $M_{\rm out}:=(M\setminus J_1)\setminus V(A_1|_{J_1^c}\cup y)$ is completely independent of $i\in\{1,2\}$ and of the interior $B$-filling $b$ on $J_1$ (specifying $\sigma\cap(E(B)\setminus E_{\rm ext}(B,J_1))$). Let $s_A,t_A$ be the common $E(A)$-crossing sets of $A_1,A_2$ across $(\partial_L J_1,\partial_R J_1)$ (including any diagonal $A$--$M$ crossing edge), with parities $c_A=|s_A|\bmod 2$, $c_B=|s_B|\bmod 2$. Every remaining edge crossing $\partial_L J_1$ or $\partial_R J_1$ is a pure $M$--$M$ edge. With the radial seam at $\partial_L J_1$, the pure-$M$ left-cut parity is fixed to $p_L:=c-c_A-c_B\bmod 2$ and the pure-$M$ right-cut parity to $p_R:=p_L+|V(M_{\rm out})|\bmod 2$, identical for all $(i,b)$. Let $b,b'$ be any two interior fillings of $B|_{J_1}$ feasible with $y$ (they share $(s_B,t_B)$). For fixed $b$:
\begin{itemize}[itemsep=1pt,topsep=2pt]
\item let $\mathcal S_b,\mathcal T_b$ be the pure $M$--$M$ cut matchings of parities $p_L,p_R$ at the two ends of $J_1$. Require disjointness from the prescribed crossing sets $s_A,s_B,t_A,t_B$ on both sides of each cut. On the $J_1$ side also exclude every endpoint occupied by an $A$--$M$ or $B$--$M$ dimer and test for non-isolation of the acute tip. Leave all further exterior restrictions to the exterior weight, which may vanish. Since $A_1=A_2$ on the flanking buffers, these alphabets and the middle-slab buffer matrices $S_b,U_b$ are independent of $i$ for fixed $b$. The one-sided end tests in the proof of~\eqref{eq:aniso-long-buffer} give $D(S_b),D(U_b)\le\epsilon$;
\item across the middle-slab core $M\cap J_0$, changing $A_1$ to $A_2$ alters only interior bottom-row deletions in $E$ away from the guard corners while preserving total parity, so Lemma~\ref{lem:collar-fill} makes both $H_{1,b}$ and $H_{2,b}$ strictly positive on the same internal cut alphabets;
\item define $C_{\rm ext}(t,s)\ge 0$ to be $0$ whenever $(s,t)$ conflicts with any endpoint of $A_1|_{J_1^c}\cup y$, and otherwise the partition function of $M_{\rm out}$ between $(t,s)$ multiplied by the crossing-edge weights of $s$ and $t$ (independent of $i,b,b'$ and not identically zero on $\mathcal T_b\times\mathcal S_b$ since $b$ is feasible); the exact middle-slab partition function on $\Sigma$ is
\[
 Z_i(b)=\sum_{(s,t)\in\mathcal S_b\times\mathcal T_b} C_{\rm ext}(t,s)\,\bigl(S_b H_{i,b} U_b\bigr)_{s,t},
\]
which in particular yields simultaneous positivity $Z_1(b)>0\iff Z_2(b)>0$.
\end{itemize}

We now construct a single periodic reference cylinder $\Sigma_{\rm cap}:=J_1\cup K_{\rm cap}$ of circumference $P_{\rm cap}\le 13n_0\le 30n_0$ and fixed seam class $c_{\rm cap}=c$ by attaching a weak-tangent cap $K_{\rm cap}$ of height $h=h_A+h_M+h_B$ and length $L_{\rm cap}:=2r_0=32$ between $\partial_R J_1$ and $\partial_L J_1$:
\begin{enumerate}[label=(\roman*),itemsep=1pt,topsep=2pt]
\item \emph{Outer faces of $K_{\rm cap}$.} On the first two columns adjoining $\partial_R J_1$ and last two columns adjoining $\partial_L J_1$, copy the adjoining outer-face deletion words of $\Sigma\setminus J_1$ (preserving non-isolation of all outer corner tips at the joins); leave the remaining outer-face columns clean apart from one optional midpoint deletion on the bottom row of $A\cap K_{\rm cap}$ and one on the top row of $B\cap K_{\rm cap}$.
\item \emph{Fixed $A$- and $B$-cap matchings (independent of $b$ and $i$, respectively).} Let $n_{\rm diag}\in\{0,1,2\}$ count the crossing dimers in $s_A\cup t_B$ whose $M$-endpoint lies inside $M\cap K_{\rm cap}$ (fixed by $(A_1|_{J_1^c},y)$, independent of $i,b,b'$). Place zero $M$--$B$ crossing dimers inside $K_{\rm cap}$; place either zero $A$--$M$ crossing dimers inside $K_{\rm cap}$ (if $h_M L_{\rm cap}-n_{\rm diag}\equiv p_L+p_R\pmod 2$) or a single fixed normal $A$--$M$ crossing dimer $e_{\rm par}$ at the midpoint column $L_{\rm cap}/2=16$ (otherwise), so that $|V(M\cap K_{\rm cap})\setminus V(s_A\cup t_B\cup\{e_{\rm par}\})|\equiv p_L+p_R\pmod 2$. Removing the cap endpoints of $(s_A,t_A)$ (and of $e_{\rm par}$, if present) from $A\cap K_{\rm cap}$ and toggling the optional bottom-row midpoint deletion makes the remaining order of $A\cap K_{\rm cap}$ even without isolating any acute $60^\circ$ corner (in weak-tangent coordinates $(x,t)$ with edges $(1,0),(0,1),(1,-1)$, the acute corners of a rectangle are bottom-left and top-right: the bottom-left corner inherits its neighbor from $\Sigma\setminus J_1$, while the top-right $A$--$M$ corner keeps its untouched tangential neighbor at the second-to-last column of $K_{\rm cap}$). Lemma~\ref{lem:collar-fill} supplies a single fixed matching $m_A^{\rm cap}$ of $A\cap K_{\rm cap}$; adjoining $m_A^{\rm cap}$ (and $e_{\rm par}$ if present) together with $(s_A,t_A)$ to $A_i|_{J_1}$ yields two full $A$-slab fillings $\widehat A_1,\widehat A_2$ on $\Sigma_{\rm cap}$ independent of $b,b'$. Symmetrically, removing the cap endpoints of $(s_B,t_B)$ from $B\cap K_{\rm cap}$ and toggling the optional top-row midpoint deletion yields a single fixed matching $m_B^{\rm cap}$ by Lemma~\ref{lem:collar-fill} (top-right outer corner inherits its neighbor from $\Sigma\setminus J_1$; bottom-left $M$--$B$ corner keeps its untouched tangential neighbor at the second column of $K_{\rm cap}$), extending $b,b'$ to two full $B$-slab fillings $\widehat B,\widehat B'$ on $\Sigma_{\rm cap}$ independent of $i\in\{1,2\}$. The total vertex count of $\Sigma_{\rm cap}$ is even.
\item \emph{Summing over all $M$-cap fillings in fixed seam class $c$.} On $\Sigma_{\rm cap}$ with radial seam at $\partial_L J_1$, we restrict to the fixed seam class $c_{\rm cap}=c$ and do \emph{not} condition the interior of $M\cap K_{\rm cap}$. Every completion of $(\widehat A_i,\widehat B)$ on $\Sigma_{\rm cap}$ in seam class $c$ has pure-$M$ left-cut parity $|s|\equiv c-c_A-c_B=p_L\pmod 2$ and hence right-cut parity $|t|\equiv p_L+|V(M\cap K_{\rm cap})\setminus V(s_A\cup t_B\cup\{e_{\rm par}\})|\equiv p_R\pmod 2$, so summing over all $M$-completions in seam class $c$ sums precisely over all $(s,t)\in\mathcal S_b\times\mathcal T_b$ and all fillings of $M\cap K_{\rm cap}$. Write $C_{\rm cap}(t,s)$ for the partition function of $M\cap K_{\rm cap}\setminus V(s_A\cup t_B\cup\{e_{\rm par}\}\cup s\cup t)$ multiplied by the crossing-edge weights of $s$ and $t$. Any diagonal $M$-endpoints of $s_A\cup t_B$ inside $M\cap K_{\rm cap}$ sit at the two \emph{obtuse} ($120^\circ$) corners (top-left and bottom-right), while both \emph{acute} ($60^\circ$) corners of $M\cap K_{\rm cap}$ (bottom-left and top-right) retain their untouched tangential neighbors at the second and second-to-last columns of $K_{\rm cap}$, and the remaining order is even. Hence Lemma~\ref{lem:collar-fill} gives $C_{\rm cap}(t,s)>0$ for every $(s,t)\in\mathcal S_b\times\mathcal T_b$ (and symmetrically for $b'$). The unconditioned middle-slab partition function on $\Sigma_{\rm cap}$ in seam class $c$ given $(\widehat A_i,\widehat B)$ is therefore
\[
 \widehat Z_i(b)=\sum_{(s,t)\in\mathcal S_b\times\mathcal T_b} C_{\rm cap}(t,s)\,\bigl(S_b H_{i,b} U_b\bigr)_{s,t}>0.
\]
\end{enumerate}

For fixed $b$ put $T_i=S_bH_{i,b}U_b$. By~\eqref{eq:aniso-buffer-osc} the log ratios of their entries have oscillation at most $4\epsilon$. For either $C=C_{\rm ext}$ or $C_{\rm cap}$,
\[
 \frac{\sum_{s,t} C(t,s)T_1(s,t)}{\sum_{s,t} C(t,s)T_2(s,t)}
 =\sum_{s,t}\frac{C(t,s)T_2(s,t)}{\sum_{s',t'}C(t',s')T_2(s',t')}
             \frac{T_1(s,t)}{T_2(s,t)} .
\]
Both denominators are positive. The weights need not have the same support: both averages lie between the same smallest and largest entry ratios. Thus
\[
 \left|\log\frac{Z_1(b)}{Z_2(b)}-\log\frac{\widehat Z_1(b)}{\widehat Z_2(b)}\right|\le 4\epsilon,
\]
and identically for $b'$. The two comparisons use different information: the buffers need only be common to the two edits at \emph{fixed} $b$, whereas all four capped pairs must live on \emph{one} cylinder with the same face words and seam class. Indeed, writing $B_b=\widehat B$, $B_{b'}=\widehat B'$, the four probabilities factor as
\[
 \mu_{\Sigma_{\rm cap}}(\widehat A_i,B_d)
 =Z_{\rm cap}^{-1}\,\mathrm{wt}(\widehat A_i)\,\mathrm{wt}(B_d)\,\widehat Z_i(d),
 \qquad i=1,2,\quad d=b,b',
\]
where $Z_{\rm cap}$ is the total weight in the chosen class. Because the cap is shared across all four pairs $(i,d)$, the remaining factors are a common normalization and separate row and column weights, which cancel identically from the cross ratio. Since $P_{\rm cap}\le 30n_0$, $h_A,h_B\ge w\ge h/4$ and $h_M\ge w$, Proposition~\ref{prop:aniso-band}(3) yields
\[
 \left|\log\frac{\widehat Z_1(b)\widehat Z_2(b')}{\widehat Z_2(b)\widehat Z_1(b')}\right|
 =\left|\log\frac{\mu_{\Sigma_{\rm cap}}(\widehat A_1,\widehat B)\,\mu_{\Sigma_{\rm cap}}(\widehat A_2,\widehat B')}{\mu_{\Sigma_{\rm cap}}(\widehat A_2,\widehat B)\,\mu_{\Sigma_{\rm cap}}(\widehat A_1,\widehat B')}\right|
 \le C\epsilon_T=C_I(wn_0)^{p_I}e^{-d'_I w}.
\]
Combining with the two $4\epsilon$ bounds gives~\eqref{eq:aniso-near-odds} (all $B$-dimer weights of $b,b'$ cancel identically in the conditional odds ratio of $B|_{J_1}$ given $y$), so the conditional TV distance of $B|_{J_1}$ given $\text{ext}_{J_1}=y$ is $\le C(\epsilon+\epsilon_T)$.

\emph{Step 3: Nested coupling, $\dist_B$ sweep bound, and maximal correlation.} Equip the finite space of admissible $B$-slab configurations with the graph metric $\dist_B$ in which $B,B'$ are adjacent whenever they admit full three-slab realizations on $\Sigma$ (in seam class $c$) agreeing outside at most two consecutive longitudinal blocks. We check directly that whenever two admissible $B$-configurations $B_1,B_2$ agree on $E_{\rm ext}(B,K)$ for a consecutive interval $K=[a,b]$ of $k\ge 1$ longitudinal blocks (omitting at least one block of $\Sigma$), we have $\dist_B(B_1,B_2)\le 2k$ (and $\dist_B$ is connected with diameter $\le 2m_{\rm tot}+2$, where $m_{\rm tot}$ is the total number of blocks):
\begin{itemize}[itemsep=1pt,topsep=2pt]
\item Starting from any full three-slab realization $\sigma_1$ of $B_1$, sweep $r=a,a+1,\dots,b-1$ ($k-1$ two-block edits). At step $r$, freeze all dimers of the current covering outside the two-block window $\{r,r+1\}$ (preserving $\partial(\{r,r+1\})$ and the seam class $c$). Across the internal cut $\gamma_{r,r+1}$ between blocks $r$ and $r+1$, place zero diagonal $A$--$M$ or $M$--$B$ crossings and place $0$ or $1$ mid-height horizontal $(0,1)$-dimer inside each of $A$, $M$, and $B$ so that $A,M,B$ on block $r$ each have even order with zero $A$--$M$ and $M$--$B$ crossings inside block $r$. Because all outer acute corners keep their neighbors (on $\partial_L K$ from $\sigma_1$; on $\gamma_{r,r+1}$ because the mid-height dimer avoids corners) and all interface acute corners keep their untouched tangential neighbors inside block $r$, Lemma~\ref{lem:collar-fill} fills $A,M,B$ on block $r$ (choosing a fixed deterministic canonical matching on $B\cap\text{block }r$). On block $r+1$, total remaining order is even, so placing $0$ or $1$ midpoint normal $A$--$M$ dimer and $0$ or $1$ midpoint normal $M$--$B$ dimer makes $A,M,B$ individually even and fillable by Lemma~\ref{lem:collar-fill}.
\item On the final block $b$ (one single-block edit), place $0$ or $1$ midpoint normal $M$--$B$ dimer inside block $b$ so $B\cap\text{block }b$ is even (and $0$ or $1$ midpoint normal $A$--$M$ dimer so $A,M$ on block $b$ are individually even), and apply Lemma~\ref{lem:collar-fill} (choosing a fixed canonical matching on $B\cap\text{block }b$; all interface acute corners at $\partial_R K$ keep their untouched tangential neighbors at the second-to-last column of block $b$).
\end{itemize}
Because every canonical crossing bit and canonical $B$-block matching along $a,\dots,b$ depends solely on the fixed outer face of $B$ and the $E(B)$-crossings at $\partial_L K$ and $\partial_R K$ (which agree for $B_1$ and $B_2$ via $E_{\rm ext}(B,K)$), running the identical $k$-step sweep from a full realization $\sigma_2$ of $B_2$ reaches the exact same canonical $B$-configuration $B_{\rm can}$, proving $\dist_B(B_1,B_2)\le 2k$. (For two arbitrary admissible $B$-configurations on the full circle of $m_{\rm tot}$ blocks, first normalize a single cut $\gamma_0$ in one two-block edit to $0$ crossings in $A,B$ and $c$ mid-height crossing in $M$, then sweep across all $m_{\rm tot}$ blocks around the circle to a common canonical covering, yielding $\dist_B(B_1,B_2)\le 2m_{\rm tot}+2$.)

Given neighboring $A_1,A_2$, let $m_*\asymp m_{\rm tot}$ be the largest index for which $J_{m_*}$ omits at least one block. Couple $Y_{m_*}$ maximally using~\eqref{eq:aniso-far-tv}. While the two histories agree, couple the next $Y_j$ maximally given the shared $Y_{j+1}$, which determines every coarser value. After a disagreement complete each sample from its own conditional law. This construction preserves both marginals. By~\eqref{eq:aniso-cond-far-tv}, the probability of first disagreement at $j$ is at most $e^{4\epsilon_j}-1$. Its cost is $O(j)$: for $j<m_*$ the samples agree outside $J_{j+1}$, and for $j=m_*$ the full diameter is $O(m_*)$. If $Y_1$ agrees, the remaining conditional coupling costs $O(1)$ with mismatch probability at most $C(\epsilon+\epsilon_T)$ by Step~2. Summing gives
\[
 \mathbb E\,\dist_B(B_1,B_2)\le C(\epsilon+\epsilon_T)+C\sum_{j\ge 1}j(e^{4\epsilon_j}-1)\le C'(\epsilon+\epsilon_T)=:\alpha_w,
\]
uniformly in $L$. Indeed, once $q_w=e^\epsilon-1\le1/2$, the sum is at most $C\epsilon\sum_{j\ge1}j q_w^{j-1}=C\epsilon/(1-q_w)^2$. First fix $I$, then choose $w=w(I)$ so that $\alpha_w<1/4$, and only then take $L$ large enough for the block partition.

Define $\dist_A$ by the same two-block edits on $A$. For neighbors in this metric, taking the expectation of $f(B_1)-f(B_2)$ in the coupling gives $\mathrm{Lip}_A(Hf)\le\alpha_w\mathrm{Lip}_B(f)$ for $Hf(A)=\mathbb E[f(B)\mid A]$. A $180^\circ$ rotation preserves the bond weights, exchanges the face words and relabels the fixed seam class. Since the estimates are uniform in these data, $\mathrm{Lip}_B(H^*g)\le\alpha_w\mathrm{Lip}_A(g)$. For an eigenfunction $f\perp1$ of $H^*H$ with eigenvalue $\lambda>0$, connectedness gives $\mathrm{Lip}_B(f)>0$. Thus $\lambda\,\mathrm{Lip}_B(f)\le\alpha_w^2\mathrm{Lip}_B(f)$, proving $\|H|_{1^\perp}\|_{L^2}\le\alpha_w<1/4$.
\end{proof}

\begin{proof}[Proof of Lemma~\ref{lem:aniso-1d-ring} and Proposition~\ref{prop:aniso-strip-gap}]
For Lemma~\ref{lem:aniso-1d-ring}(1), first consider a ring or a path with fixed ends on $m$ sites, with law $\pi$. Change $x$ into $y$ from left to right, skipping equal letters. At a directed update of site $i$ the pre-update word is $\xi=(y_{<i},x_{\ge i})$. Encode the pair by $\eta=(x_{<i},y_{\ge i})$. For a fixed directed edge, $\eta$ determines $x,y$. Only the at most two bonds between the two pieces change in the product of weights, so $\pi(x)\pi(y)\le r^4\pi(\xi)\pi(\eta)$. The heat-bath rate to the specified new letter is at least $1/(Sr^2)$, since only two pair factors vary. Summing over $\eta$ and using path length at most $m$ bounds the directed load divided by conductance by $mSr^6$. The factors $1/2$ in the pair formula for variance and in the Dirichlet form cancel.

Set $\ell=\lceil4r\rceil+2$. This proves the claim for $n\le\ell+1$. Otherwise resample every length-$\ell$ interval at rate $1/\ell$. For a single disagreement, updates containing it erase it at total rate one. Only two other intervals see a changed boundary. In each, sample from that boundary toward the common end. Given the preceding letter $u$, the next law is proportional to $T(u,a)Z(a)$, where the suffix partition function $Z$ is common to both chains. Both laws dominate $r^{-1}Z(a)/\sum_bZ(b)$; after meeting we use identical draws. The expected number of new disagreements is at most $\sum_{k=1}^\ell(1-1/r)^k<r$. The Hamming drift is at most $-1+2r/\ell\le-1/2$, giving block gap at least $1/2$ by path coupling~\cite{DSVW04}. Each site lies in $\ell$ intervals at rate $1/\ell$, so the path estimate on each conditional interval gives single-site inverse gap at most $2\ell Sr^6$.

For part~(2), condition on the vector $a$ of cut states. Conditional independence across slabs bounds $\mathbb E[\Var(f\mid a)]$ by $\sum_i D_i^1(f)$. Apply the single-interface inequality to $g(a)=\mathbb E[f\mid a]$. Given all cuts except $i$, the fillings outside the adjacent pair have a common law independent of $a_i$. Averaging those fillings and applying Jensen bounds the mean conditional variance of $g$ at $i$ by $D_i^2(f)$. The total variance identity gives the claim.

For Proposition~\ref{prop:aniso-strip-gap}, fix $b\ge\max(12,r_0+3)$. If $9\le P<3b$, Proposition~\ref{prop:cylconn} gives connectivity in each nonempty class. There are at most $6^{3bh}$ matchings, their minimum-to-maximum weight ratio is at least $z^{3bh/2}$ and each allowed rate is at least $z^4/2$. Comparing along simple paths gives inverse gap at most $2\cdot6^{6bh}z^{-3bh/2-4}$.

If $P\ge3b$, slice the cylinder into $n\ge3$ slabs of lengths in $[b,2b-1]$. At cut $i$ use crossing matchings $a_i$ of parity $p_i$ passing the local tests on both sides. If slab $i$ has $m_i$ retained sites before removing cut endpoints, then $p_{i+1}=p_i+m_i\bmod2$. Thus one seam bit fixes the whole parity sequence, which closes because the total order is even. Every pair $(a_i,a_{i+1})$ leaves even order and no isolated acute tip. Lemma~\ref{lem:collar-fill} makes the transfer strictly positive. Assigning each cut weight once gives a ring with alphabet size $S\le2^{2h}$ and ratio $r\le\exp[C_bh(1+|\log z|)]$.

Each one- or two-slab interior has at most $4bh$ sites and only unit-triangle bounded faces. By Theorem~\ref{thm:localirred} and the same simple-path estimate its KR gap is at least $\exp[-C'_b h(1+|\log z|)]$. Each move is charged by at most one single slab and two neighboring pairs. Lemma~\ref{lem:aniso-1d-ring} now gives~\eqref{eq:aniso-strip-gap}. For an open strip with fixed end words the same construction gives a path: the two end slabs have one fixed face each, and we restrict their adjacent cut alphabets to feasible states. The end partition functions become positive one-site weights with the same ratio bound. Inserting a single fixed letter between the ends turns these weights into two pair factors on a ring.
\end{proof}

\subsection{Proofs for pure-lozenge gap and buffered relaxation (Section~\ref{sec:aniso-pure})}\label{app:aniso-pure}

\begin{proof}[Proof of the weighted soft-killing bound~\eqref{eq:aniso-soft-kill} and coarse gap~\eqref{eq:aniso-coarse-pure}]
In the branching defect-writing protocol inside $W^+$ (Appendix~\ref{app:ms-softkill-proof}, Certificate~\ref{cert:ms-branching}), each writing slot $i\in\{1,\dots,J\}$ ($J\asymp m^2$) changes the diagonal dimer count $n_d$ by a deterministic integer $\delta_i\in\{-2,0,2\}\subset[-4,4]$ determined by the local root encoding before any coin bits are drawn. Drawing independent biased bits $\Pr(\omega_i=1)=z^{\delta_i}/(1+z^{\delta_i})$ makes the written Gibbs factor $z^{\omega_i\delta_i}$ cancel $\Pr(\omega_i)$ up to $(1+z^{\delta_i})^{-1}\le(1+z_0^4)^{-1}=e^{-c_{I,{\rm wt}}}$, yielding~\eqref{eq:aniso-weighted-flow} after $k$ completed slots (since startup uses $O(1)$ flips, distorting $\mu(\sigma)/\mu(\xi)$ by at most $C_I$). During stage $j$ ($1\le j\le J$), routing between the interior source and slot $j$ uses $L_j=O(1+\sqrt j)$ pure-lozenge flips, so any intermediate configuration along stage $j$ has Gibbs weight within factor $\exp[C_I(1+\sqrt j)]$ of $\tau_{j-1}$, and each active pure-lozenge step has heat-bath conductance at least $z_0^2/(1+z_0^2)$ times its endpoint weight. Telescoping $u(\sigma)-u(\tau_J)$ along the random path with geometric Cauchy--Schwarz weights $a_j=e^{-c_{I,{\rm wt}}j/2}$, summing over $\sigma\in K$ via unique decodability from $(p,\text{frame},\text{seeding},\text{stage},\text{step})$ (at most one predecessor per encoding, giving $O(j+1)\cdot O(1+\sqrt j)=O((1+j)^{3/2})$ predecessors per intermediate edge at fixed stage $j$, times $L_j=O(1+\sqrt j)$ from Cauchy--Schwarz), and using $\sum_{j\ge 1}(1+j)^2\exp[C_I(1+\sqrt j)-c_{I,{\rm wt}}j/2]<\infty$ bounds the Dirichlet contribution by $C_I\EE_{4,W^+}(u)$, while summing the leaf term $e^{-c_{I,{\rm wt}}J}|u(\tau_J)|^2$ over the $\le |W^+|$ choices of root $p\in W^+$ gives $C_I|W^+|e^{-c_I m^2}\|u\|^2$, proving~\eqref{eq:aniso-soft-kill}.

For~\eqref{eq:aniso-coarse-pure}, extend any $f\in L^2(\pi_{z,s}(\cdot\mid C_s))$ with $\pi_{z,s}(f\mid C_s)=0$ by $0$ on the isolated frozen singletons of $\PM_s\setminus C_s$: since $\pi_{z,s}(f)$ becomes $0$ and both $\Var$ and $\EE_4$ scale by the same positive factor $\pi_{z,s}(C_s)$, we may apply Theorem~\ref{thm:aniso-kr} on $\PM_s$. Splitting active KR transitions at repair budget $m=\lceil K_I\sqrt{\log N}\rceil$ pays $e^{C_I m}\EE_4(f)$ for cheap targets ($v_t\le m$, including all $6$-cycles by Proposition~\ref{prop:ms-t-repair}) and bounds bad targets ($v_t>m$, which force a rooted frozen/single-$B$ disk by Propositions~\ref{prop:ms-t-repair}--\ref{prop:ms-b-rigid}) via~\eqref{eq:aniso-soft-kill} with $C_I N^2 e^{-c_I m^2}\|f\|^2\le\frac12\Var(f)$ for large $K_I$, yielding $\gap_4(C_s)\ge c'_I/N$.
\end{proof}

\begin{proof}[Proof of the three-layer buffered bound~\eqref{eq:aniso-buffered-local}]
Use weak-tangent coordinates. For $W=x+[0,n-1]^2$ put $d=\lceil D'_I\log n\rceil$ and $W^+=x+[-d,n-1+d]^2$. Choose the side of $V$ to be the smallest multiple of $2w$ at least $n+2\lceil D_I\log n\rceil$, distributing the padding as equally as possible on each axis. The centers differ by at most half a lattice spacing per coordinate. With $D'_I>D_I$ and $n$ large, the collar between $V$ and $W^+$ exceeds $C_1m+4R_{\rm seed}$ for the repair budget $m=\lceil K_I\sqrt{\log n}\rceil$.

Slice $V$ into strips of normal width $w$. Given $V^c$ and alternate internal seams, the intervening strips of width $2w$ (width $w$ at an unpaired end) have independent conditional Gibbs laws. Denote the two layer resamplings by $K_0,K_1$. Each seam records the matching of edges crossing it, with parity fixed by counting retained vertices on one side after the exterior dimers have been removed.

\emph{Editing one seam.} Partition the longitudinal coordinate into blocks of lengths in $[n_0,2n_0]$, $n_0=\lceil w^2\rceil$, and assign a seam edge to the block of its earlier endpoint. An elementary edit at $i$ changes just one seam in block $i$ or in $i$ and a neighbor, preserving its total parity. Let $d(i)$ be the number of whole blocks between $i$ and the nearer longitudinal end. Suppose two admissible data on the same layer differ on one seam only, in an interval of $q$ blocks away from both ends. They can be connected by at most $3q$ edits:
\begin{enumerate}[label=(\roman*),itemsep=1pt]
\item In each of the two words replace the edges assigned to each affected block by zero or one normal dimer at its midpoint, according to their parity. This takes at most $2q$ edits in total. A midpoint is disjoint from all edges assigned to adjacent blocks, including the diagonals across a block boundary.
\item Sweep from left to right. Whenever the current midpoint bit differs from its target, toggle it and the next bit together. After at most $q-1$ edits the last bit agrees by total parity. Reverse the normalization of the target.
\end{enumerate}
Every intermediate seam matching is admissible. Indeed, the two incident strips retain even order, all changes are boundary deletions away from their longitudinal ends, and the acute tips and their neighbors are unchanged. Lemma~\ref{lem:collar-fill} fills both strips while all other strips are left alone. The same argument works when successive seams of the fixed layer are changed: their data are separated by at least $w$ and the tip neighborhoods stay fixed. Thus $k'$ differing seams on the same interval cost at most $3k'q$ edits.

Write $S_0$ (respectively $S_1$) for the even-indexed (respectively odd-indexed) internal seams of $V$, so $K_\iota$ fixes $S_\iota$ and resamples $S_{1-\iota}$; in particular, for any bounded function $f$ on configurations of $V$, $K_\iota f$ depends only on $S_\iota$ (and the fixed exterior $V^c$). For an alternating product $T:=K_{\iota_1}\cdots K_{\iota_k}K_{\iota_{k+1}}$ ($\iota_{j+1}=1-\iota_j$), put $g_0:=K_{\iota_{k+1}}f$ (a function of $S_{\iota_{k+1}}$ alone with $\|g_0\|_\infty\le\|f\|_\infty$) and $g_m:=K_{\iota_{k+1-m}}g_{m-1}$ for $m=1,\dots,k$, so that $g_m$ depends solely on $S_{\iota_{k+1-m}}$ and $g_k=Tf$. Fix $\lambda_0>0$ and a constant guard margin $C\ge 1$, and define
\[
 M_m(i):=\sup_{\|f\|_\infty\le 1}\;\sup_{\substack{\xi\sim_i\xi'\\ \text{edit on }S_{\iota_{k+1-m}}}}\bigl|g_m(\xi)-g_m(\xi')\bigr|\qquad (0\le m\le k),
\]
so $M_0(i)\le 2$. For $d(i)\le C$, we have trivially $M_m(i)\le 2\le C_0 e^{-\lambda_0 d(i)}$ once $C_0\ge 2e^{\lambda_0 C}$.

For $m\ge1$ and $d(i)>C$ consider one edit on $\gamma\in S_\iota$ with $\iota=\iota_{k+1-m}$. Couple all unaffected strips identically. Only the at most two incident width-$2w$ strips can change an output seam in $S_{1-\iota}$, since a boundary strip of width $w$ contains no output seam. Rotate an incident strip by $180^\circ$ if needed so that it consists of a lower half $M$ adjacent to $\gamma$ and an upper half $B$, separated by $\gamma_{\rm mid}$. The two bottom deletion words $W_1,W_2$ have equal parity and differ in at most three consecutive blocks: the edited blocks and possibly one extra column from a diagonal. The top word and both longitudinal ends agree.

Surround these blocks by one guard on each side and then $j$ buffers on each side as before. In particular $J_1$ uses at most seven blocks, so even with the length-$32$ cap the period is at most $30n_0$. Choose the fixed margin $C$ so that all $J_j$ for $1\le j\le d(i)-C$ stay away from the longitudinal ends. Define $\text{ext}_{J_j}$ using $E_{\rm ext}(B,J_j)$ as in Section~\ref{sec:aniso-transverse}; it records $\gamma_{\rm mid}$ outside $J_j$ and all its crossings of $\partial J_j$.
\begin{itemize}[itemsep=1pt,topsep=2pt]
\item \emph{Far exteriors on the open strip.} The two physical ends are separated by $J_j$. Since the two bottom words agree on both buffers, the weight of $y=\text{ext}_{J_j}$ factors as
\[
 Z(y\mid W_r)=v_L(y)^{\mathsf T}S_j H_r^{(MB)} U_j v_R(y).
\]
The nonnegative end vectors include the fixed ends of $V$, the crossing weights and the two exterior portions of $M$, and do not depend on $r$. As in Step~1 of the periodic argument, the ratio of these weights has log oscillation at most $4\epsilon_j$ on the common support. At the outermost shell $j=d(i)-C$ normalize over all $y$. At each smaller $j$ normalize over those $y$ extending the shared value of $\text{ext}_{J_{j+1}}$. In either case the TV distance is at most $e^{4\epsilon_j}-1$.

\item \emph{Near-field odds on the open strip.} Fix $y=\text{ext}_{J_1}$ and two compatible interior $B$-fillings $b,b'$. The word $y$ fixes both $B$ crossing sets $s_B,t_B$, including diagonal $B$--$M$ edges. Let $m_L,m_R$ count the remaining $M$ vertices to the left and right of $J_1$ after removing the endpoints prescribed by the physical ends, the bottom word and $y$, but before choosing the pure-$M$ crossings $s,t$. Unlike the periodic exterior, these two pieces have no edge joining them. Each must be filled internally after its crossings are removed, so
\[
 |s|\equiv m_L\equiv p_L\pmod 2,\qquad |t|\equiv m_R\equiv p_R\pmod 2.
\]
Here $p_L,p_R$ denote the residues. Both counts are independent of the edit $r$ and the interior choice $b,b'$. The diagonal crossings must be included in $y$ precisely because they can consume an exterior $M$ vertex. For fixed $b$ the middle-slab weight is
\[
 Z_r(b)=u_L(y)^{\mathsf T}S_b H_{r,b} U_b u_R(y),
\]
with nonnegative end vectors independent of $r$.

To compare these weights on a short cylinder, attach a cap of length $32$ to $M\cup B$ and add a periodic slab $A$ of width $w$ below $M$. Realize each deletion of $W_r$ in $J_1$ by a normal dimer from $M$ to $A$. In the cap insert at most one midpoint $A$--$M$ dimer $e_{\rm par}$ so that after removing its endpoints and those of $t_B$, the number of free $M$ sites in the cap has parity $p_L+p_R$. These choices introduce no diagonal $A$--$M$ edge across either end of $J_1$.

We need the two $A$-fillings to agree outside $J_0$. Across the left end of $A\cap J_0$ use zero or one mid-height tangential dimer to leave even order in this rectangle; use none across the right end. The same choice works for both bottom words since $|W_1\cap J_0|\equiv|W_2\cap J_0|\pmod2$. Make the complementary rectangle $A\setminus J_0$ even by an optional deletion at the midpoint of the bottom cap row. At the top corners the inward normal neighbor is untouched, and the midpoint adjustments avoid the corners. Lemma~\ref{lem:collar-fill} now fills $A\setminus J_0$ identically in both cases and fills the two interiors separately.

Write $c_A,c_B$ for the parities of $s_A,s_B$ at the left join. The constructed $A$-fillings have the same $c_A$ and are independent of $b,b'$. Use the common $B$ cap matching of the periodic construction, fix seam class $p_L+c_A+c_B$ and sum over the $M$ cap fillings. The left pure-$M$ parity is then $p_L$ and the cap count forces the right parity to be $p_R$. Thus the long exterior weight $u_R(y)u_L(y)^{\mathsf T}$ and the cap weight act on the same cut alphabets for each fixed $b$. As in Step~2 of the periodic proof, changing between them changes $\log[Z_1(b)/Z_2(b)]$ by at most $4\epsilon$, and likewise for $b'$. All four capped pairs use the same seam class, so~\eqref{eq:aniso-short-transverse} bounds the remaining log cross ratio by $C\epsilon_T$. This gives~\eqref{eq:aniso-near-odds} and a conditional TV bound $C(\epsilon+\epsilon_T)$.
\end{itemize}
Coupling the full $B$-slab configurations $(B_1,B_2)$ sequentially from shell $d(i)-C$ inward to $J_1$ induces a coupling of the output seam $\gamma_{\rm mid}\subset E(B)$: whenever $B_1,B_2$ agree on $\text{ext}_{J_{j+1}}$, their restrictions to $\gamma_{\rm mid}$ automatically agree outside $J_{j+1}$ (with identical total seam parity fixed by $V$). Write $q_w:=e^\epsilon-1$, and choose $w(I)$ large enough that $q_w e^{\lambda_0\max(1,C_4)}<\frac12$ (where $C_4$ bounds the block-radius growth per shell below), so that $\epsilon_j=\epsilon q_w^{j-1}$ satisfies $e^{4\epsilon_j}-1\le C'\epsilon q_w^{j-1}$:
\begin{itemize}[itemsep=1pt,topsep=2pt]
\item if coupling fails at the outermost shell $d(i)-C$ (reaching the physical longitudinal end of $V$, probability $\le C_1(e^{4\epsilon_{d(i)-C}}-1)\le C_2 e^{-\lambda_0 d(i)}$ since $q_w e^{\lambda_0}<\frac12$), we bound the discrepancy directly by $|g_{m-1}(\eta)-g_{m-1}(\eta')|\le 2$, contributing at most $4C_2 e^{-\lambda_0 d(i)}$ uniformly in $n$;
\item if the first disagreement occurs at an interior shell $1\le j<d(i)-C$ (probability $\le C_1(e^{4\epsilon_j}-1)$), the output seam configurations agree outside the consecutive interval $J_{j+1}$ of $O(j)$ blocks centered at $i$, hence connect by $O(j)$ elementary edits in $S_{1-\iota}$ at blocks $r\in J_{j+1}$ with $d(r)\ge d(i)-C_4 j$;
\item if $\text{ext}_{J_1}$ agrees and the mismatch occurs inside $J_1$ (probability $\le C_1(\epsilon+\epsilon_T)$ by~\eqref{eq:aniso-near-odds}), the output seam configurations agree outside $J_1$ and connect by $O(1)$ elementary edits in $S_{1-\iota}$ at blocks $r\in J_1$ with $d(r)\ge d(i)-C_4$.
\end{itemize}
Use independent couplings on the two affected strips, as permitted by their conditional product law. If either outermost coupling fails, use the bound $2$ on the whole difference. Otherwise change the output seams one at a time. The intermediate data are admissible by the parity and tip checks above. A first disagreement at shell $j$ on one strip costs at most
\[
 Cj\max_{|r-i|\le C_4j} M_{m-1}(r)
\]
by the $3q$-edit bound; a disagreement inside $J_1$ has the same cost with $j=1$. We can charge each strip at its own first disagreement, even if the two indices differ. Taking expectations and absorbing the factor of two into the constants gives
\[
 M_m(i)\le C_0e^{-\lambda_0 d(i)}
 +\sum_{j\ge1} b_j
    \max_{|r-i|\le C_4j}M_{m-1}(r),\qquad
 b_j=C_5\bigl[\1_{j=1}(\epsilon+\epsilon_T)+j(e^{4\epsilon_j}-1)\bigr].
\]
Here $r$ ranges over actual blocks and $C_0$ also covers $d(i)\le C$. Since $q_w e^{\lambda_0 C_4}<1/2$, we can increase $w(I)$ so $\alpha:=\sum_{j\ge1}b_j e^{\lambda_0 C_4j}<1/2$. To see why the end error does not accumulate over the layers, write $M_{m-1}(r)\le A_{m-1}+B_{m-1}e^{-\lambda_0 d(r)}$. Since $d(r)\ge d(i)-C_4j$ in the maximum, one may take
\[
 A_m=\alpha A_{m-1},\qquad B_m=C_0+\alpha B_{m-1},\qquad
 (A_0,B_0)=(2,0).
\]
Thus
\[
 M_k(i)\le 2\alpha^k+\frac{C_0}{1-\alpha}e^{-\lambda_0 d(i)}.
\]
It remains to choose the padding and the number of layers. On each $W$-fiber, $Tf=g_k$ depends only on the seams in $S_{\iota_1}$. The $O(n/w)$ affected seams each meet $O(1+n/n_0)$ longitudinal blocks, so the edit bound connects any two such seam data by $O_I(n^2)$ edits. Every edited block has $d(r)\ge D_I\log n/(2n_0)-O(1)$, since a block has length at most $2n_0$. As $P_W$ averages on the fiber, the preceding oscillation estimate with $k=\lceil B_I\log n\rceil$ gives
\[
 \|(I-P_W)T\|_{\infty\to\infty}
 \le C_I n^2\bigl(n^{-B_I\log(1/\alpha)}+n^{-\lambda_0D_I/(2n_0)}\bigr).
\]
After fixing $w$ and hence $n_0,\alpha$, take both exponents of decay greater than $2p+2$, then choose $D'_I>D_I$. The right side is at most $n^{-2p}$ for large $n$. Both $P_W$ and $T$ preserve the conditional Gibbs law and contract $L^1$, so $\|(I-P_W)T\|_{1\to1}\le2$. Riesz--Thorin interpolation gives $\|(I-P_W)T\|_{2\to2}\le\sqrt{2}\,n^{-p}$.

Next, each open strip of width $w$ or $2w$ inside $V$ (with arbitrary pinned outer faces and longitudinal ends) has a uniform microscopic KR gap $\gamma_{\rm strip}(I)>0$: closing the open strip into a ring by inserting one formal singleton separator state carrying the fixed end weights reduces it directly to Lemma~\ref{lem:aniso-1d-ring} and Proposition~\ref{prop:aniso-strip-gap}. Partitioning the KR moves inside layer $\iota$ into boundedly many vertex-disjoint target colors $c_\iota$ (commuting across the independent strips of layer $\iota$) and applying the saturated macro-color bound~\eqref{eq:ms-sat-macro} (Appendix~\ref{app:ms-borrow-proof}) gives $\|(I-K_\iota)v\|^2\le C_I\sum_{c_\iota}\|(I-\prod_{t\in c_\iota}(I-Q_t))v\|^2$, where $Q_t=h_t(z)$ is the rank-one heat-bath projector~\eqref{eq:aniso-rk-ham}. Decomposing $(I-P_W)u=(I-P_W)(u-Tu)+(I-P_W)Tu$ and telescoping $u-Tu=\sum_{j=1}^{k+1}K_{\iota_1}\cdots K_{\iota_{j-1}}(I-K_{\iota_j})u$ ($k+1=O_I(\log n)$ terms, each prefix $K_{\iota_1}\cdots K_{\iota_{j-1}}$ having $L^2$-norm $\le 1$), the triangle inequality and Cauchy--Schwarz give
\[
 \|(I-P_W)(u-Tu)\|\le\sum_{j=1}^{k+1}\|K_{\iota_1}\cdots K_{\iota_{j-1}}(I-K_{\iota_j})u\|\le\sum_{j=1}^{k+1}\|(I-K_{\iota_j})u\|,
\]
whence $\|(I-P_W)u\|^2\le 2(k+1)\sum_{j=1}^{k+1}\|(I-K_{\iota_j})u\|^2+2\|(I-P_W)Tu\|^2$. Grouping the occurrences of each $\iota$ gives the factor $O_I((\log n)^2)$ in~\eqref{eq:aniso-buffered-local}. In Theorem~\ref{thm:aniso-pure}, Cases~(A)--(B) of $U_{V,m}$ are covered by~\eqref{eq:aniso-soft-kill}. On $D_V$ every star in $V$ agrees with a frozen template, so $J_W f=f$ there. The sum of the restricted squared norms of $u=(J_W-J_{W^+})f$ is therefore at most $\mathcal V(n')-\mathcal V(n)$.
\end{proof}

\subsection{Proofs for off-RK stability across \texorpdfstring{$(0,1]$}{(0,1]} (Section~\ref{sec:aniso-offrk})}\label{app:aniso-offrk}

\begin{proof}[Proof of Lemma~\ref{lem:aniso-meso-static}]
Fix any defect-free outer crossing fiber of $Q=Q_{x,n}$, embed a centered weak-tangent rectangle $R\subset Q$ of normal height $h\asymp\sqrt{n}$ (chosen as a multiple of $6$) and longitudinal length $5h^2\le n$, and condition on all dimers outside $R$. Partition the middle $3h^2$ columns of $R$ into three length-$h^2$ blocks, with the observable patch $D$ ($r\le\eta' h$) centered inside the middle block. We compare the conditional law of the crossing word on $\Gamma_D$ against the infinite-plane law $p_\infty$ in three steps:
\begin{enumerate}[label=(\arabic*),itemsep=1pt,topsep=2pt]
\item \emph{Longitudinal closure.} Let $J$ be the middle three blocks and let $m$ count the retained sites of $J$ before prescribing its end crossings. Counting vertices in the two outer blocks of $R$ fixes the crossing parities $p_L,p_R$. Counting in $J$ gives $p_L+p_R\equiv m\pmod2$. Attach a cap of length $h^2$ to form a cylinder of period $4h^2$. Since $h$ is even, deleting one midpoint site on a long face of the cap if $m$ is odd makes the cap order congruent to $m$. Fix seam parity $p_L$ at the left join; the right parity is then $p_R$. To see feasibility, use zero or one mid-height tangential dimer across each join according to its bit. Both pieces have even residual order, and these midpoint choices leave each retained acute tip a neighbor. Lemma~\ref{lem:collar-fill} fills both pieces.

For the comparison, sum over the end matchings rather than fixing these witnesses. Index the buffers by cut states passing the tests on the $J$ side, giving exterior conflicts weight zero. Write $S,U$ for the flanking transfers and $H_\zeta$ for the middle block with crossing word $\zeta$ on $\Gamma_D$; put $H=\sum_\zeta H_\zeta$. The probe is strictly inside that block. In either geometry the probability of $\zeta$ is
\[
 \frac{\sum_{s,t} C(t,s)(S H_\zeta U)_{st}}{\sum_{s,t} C(t,s)(S H U)_{st}},
\]
where $C$ counts the two outer blocks or the cap, including join weights. Both denominators are positive. If $H_\zeta=0$ both probabilities vanish. Otherwise each ratio averages the same entry ratios, whose log oscillation is at most $4\epsilon_h$ by~\eqref{eq:aniso-buffer-osc} and~\eqref{eq:aniso-long-buffer}, with $\epsilon_h=e^{C_I h-c_I h^2}$. Summing the pointwise error against the original law bounds the $\ell^1$ change by $e^{4\epsilon_h}-1$.
\item \emph{Removal of the seam-class constraint.} On this period-$4h^2$ cylinder, reveal all dimers incident to the upper $2h/3$ normal rows (which contains $\Gamma_D$ for small $\eta'$). On every positive-probability revealed configuration, the unrevealed lower rows form a straight weak-tangent cylinder of height $h/3$ and circumference $4h^2$, whose two seam classes agree within relative error $O_I(h^2 e^{-c_I h})$ by~\eqref{eq:aniso-seam-balance}; dropping the seam-class conditioning therefore shifts the marginal on $\Gamma_D$ in $\ell^1$ by $\le C_I h^2 e^{-c_I h}$.
\item \emph{Screening of the weak faces.} On the unconditioned physical-spin cylinder of height $h$ and period $P=4h^2$, Proposition~\ref{prop:aniso-band}(1) gives $\|K^{-1}\|\le C_I hP=O_I(h^3)$. Comparing $K^{-1}$ via the resolvent identity against the infinite-normal period-$P$ cylinder inverse $G_{\rm cyl}$ (boundary stencil at normal distance $\ge h/4-O(1)$ from $\Gamma_D$) and then comparing $G_{\rm cyl}$ to $G_{\infty,z}$ via signed images bounds the entrywise inverse error on $\Gamma_D$ by $C_I(hP)^C e^{-c_I h}$. Consequently the local compression of $K^{-1}$ to $V(\Gamma_D)$ has norm $\le\|G_{\infty,z}\|+1=O_I(1)$, and inclusion--exclusion over the $b=O(r+1)$ edges of $\Gamma_D$ bounds the total-variation error against $p_\infty$ by $C_I e^{C_I(r+1)-c_I h}\le C_I e^{-c'_I h}$ for $\eta'$ small.
\end{enumerate}
Averaging over the conditioning outside $R$ yields $\|P_Q AP_Q-m_z(A)P_Q\|\le C_I\|A\|e^{-c_I\sqrt{n}}$; applying this to $A^*A$ and using $\Pi\le P_Q$ gives $\|AP_Q\|\le\|A\Pi\|+C_I\|A\|e^{-c_I\sqrt{n}/2}$.
\end{proof}

\begin{proof}[Proof of Theorem~\ref{thm:aniso-offrk}(b) and~(c)]
\emph{Part~(b): Open non-RK perturbation tubes.} Write $g_0=\min(U,g_I)$ and $H(\lambda)=H_0(z)+\lambda V_\Psi$ ($\Psi=\Phi/J$, $0<J\le 1$, so $\lambda=uJ$ for $u\in[0,1]$). On the maximal initial interval where $E_5-E_4\ge g_0/2$ and $E_4-E_1\le g_0/4$, the quasi-adiabatic spectral flow of~\cite{NSY22} (Section~\ref{sec:stab-gap}, Appendix~\ref{app:stab-gap}) transforms $H(\lambda)$ unitarily into $H_0(z)+\sum_x X_x$ with $[X_x,\Pi]=0$, $\|X_x\|\le C\lambda$, and local truncations $\|X_x-X_x^{[m]}\|\le C\lambda F(m)$ for a superpolynomially decaying function $F$.

Put $c_x=\Tr(\Pi X_x)/4$, $n_*=\lfloor L/C_0\rfloor$, $P_n=P_{Q_{x,n}}$ and $\kappa_I=\min(1/8,\mu_I/(2C_I))$. Take $F$ non-increasing. By part~(a) at radius $\lfloor\kappa_I L\rfloor$ and $[X_x,\Pi]=0$,
$\|(X_x-c_x)\Pi\|\le C\lambda F_1(L)$ with $F_1(L)=F(\lfloor\kappa_I L\rfloor)+e^{-\mu_I L/2}$. Set $m(n)=\lfloor(\eta_I/2)\sqrt n\rfloor$, $A_n=X_x^{[m(n)]}-c_x I$ and $Y_{x,n}=(I-P_n)A_n(I-P_n)$, with $Y_{x,0}=0$. Lemma~\ref{lem:aniso-meso-static} and $F_1(L)\le F_1(C_0n)$ give
\[
 \|Y_{x,n}-(X_x-c_x I)\|\le C\lambda f(n),\qquad
 f(n)=F_1(C_0n)+F(m(n))+e^{-c\sqrt n}.
\]
Take $F_4(n)=f(n-1)$, increasing $F_4(1)$ if necessary. By nesting, each difference $D_{x,n}=Y_{x,n}-Y_{x,n-1}$ is supported on the range of $I-P_n$ and satisfies $\pm D_{x,n}\le C\lambda F_4(n)(I-P_n)$. Summing via Lemma~\ref{lem:aniso-sum-proj} yields $\sum_x(X_x-c_x I)=W_0+R_0$ with $W_0=\sum_xY_{x,n_*}$, $W_0\Pi=0$ and $\pm W_0\le b_I\lambda H_0(z)$, where
\[
 b_I:=C D_{I,U}\sum_{n\ge 1}(n+1)^2\log^2(n+2)\,F_4(n)<\infty,
\]
and $\|R_0\|\le C\lambda L^2F_4(n_*+1)$. Choose $J_I=\min\{1,[16(1+b_I)]^{-1}\}$ and then $L_I$ so large that $2\|R_0\|<g_0/8$ uniformly for $\lambda\le J_I$. The centered operator $H_0(z)+W_0$ vanishes on $\Pi$ and is at least $(1-b_I\lambda)g_0$ on its complement. Min--max therefore improves both inequalities:
\[
 E_4-E_1\le2\|R_0\|<g_0/4,\qquad
 E_5-E_4\ge(1-b_I\lambda)g_0-2\|R_0\|>3g_0/4 .
\]
Continuity extends the interval to $[0,J]$. The estimates are uniform under independent attenuation of perturbation terms, so the near and far paths of Appendix~\ref{app:stab-gap} stay gapped. Lemma~\ref{lem:gaussian-transport} and part~(a) then give the exponential splitting.

\emph{Part~(c): Extensive $V<t$ pure-lozenge liquid phase.} Work first on $\ell^2(\PM(\T_{L,L}))$ with $H(\lambda)=H_4(z)-\lambda A$ ($A=\sum_\lozenge\Pi_\lozenge$), liquid RK vectors $\phi_s=\sqrt{\pi_{z,s}(\cdot\mid C_s)}$, projections $\Pi_{\rm K}=\sum_s|\psi_s(z)\rangle\langle\psi_s(z)|$ and $\Pi_{\rm l}=\sum_s|\phi_s\rangle\langle\phi_s|$, and frozen probability mass $p_{\rm fr}(s,z):=1-\pi_{z,s}(C_s)$. Summing Proposition~\ref{prop:ms-planting} (conditional active weight $\ge p_I^{\rm core}:=\frac{z_0^4}{12+z_0^4}$ on $Q_u=u+[-8,8]^2$) over all $u\in\T_{L,L}$ and dividing by $289$ gives $\langle A\rangle_{\phi_s}\ge\langle A\rangle_{\psi_s}\ge a_I N$ ($a_I:=p_I^{\rm core}/289$) and $e_s(\lambda)\le -a_I\lambda N$. Uniformly over all $z\in[0,1]$ and every even $L\ge 6$, each sector $\PM_s$ admits purely non-diagonal (weight-$1$, $e_1/e_2$-only) matchings of the width-$4$ corridor $\T_{L,L}\setminus[4,L-1]^2$:
\begin{itemize}[itemsep=1pt,topsep=2pt]
\item $s=(0,0)$: horizontal pairs $\{(2m,y),(2m+1,y)\}$ throughout the corridor;
\item $s=(1,0)$: shift row $y=0$ by one step horizontally (using $\{(L-1,0),(0,0)\}$), keeping all other corridor rows as in $(0,0)$;
\item $s=(0,1)$: shift column $x=0$ by one step vertically (using $\{(0,L-1),(0,0)\}$), pair columns $x=1,2,3$ vertically, and pair $[4,L-1]\times[0,3]$ horizontally;
\item $s=(1,1)$: place the two seam crossings $\{(0,L-1),(0,0)\}$ and $\{(L-1,1),(0,1)\}$ together with the five corner dimers $\{(1,0),(1,1)\}$, $\{(2,1),(2,2)\}$, $\{(0,2),(1,2)\}$, $\{(3,2),(3,3)\}$, $\{(1,3),(2,3)\}$, pair the remaining even horizontal segments of rows $y=0,1,2,3$ (namely $[2,L-1]$ on $y=0$, $[3,L-2]$ on $y=1$, and $[4,L-1]$ on $y=2,3$), and pair the remaining even vertical segments of column $x=0$ ($y\in[3,L-2]$) and columns $x=1,2,3$ ($y\in[4,L-1]$).
\end{itemize}
Tiling the clean even square $[4,L-1]^2$ by independent even $b\times b$ square-lattice domino boxes (entropy $\to G/\pi\approx 0.29156>0.29$~\cite{Kas61}, matching the $O_b(L)$ remainder strip horizontally) yields $Z_s(z)\ge e^{0.29N}$ for all large even $L$ and all $z\in[0,1]$. Since each of the $\le 12$ frozen singletons has weight $z^{n_d(F)}\le 1$, we obtain $p_{\rm fr}(s,z)\le 12e^{-0.29N}$ and $\|\Pi_{\rm K}-\Pi_{\rm l}\|=\max_s\sqrt{p_{\rm fr}(s,z)}\le\sqrt{12}\,e^{-0.145N}$. (Using the weighted fiber states $|v_w\rangle$ and $a_I$, the crossing-word replacement channel of Appendix~\ref{app:ms-liquid-frozen} likewise gives the local frozen-island penalty $H(\lambda)-E_s(\lambda)\ge H_{4,{\rm in}}-\lambda a_{\Lambda_0}+a_I\lambda|\Lambda_0|-C|\partial\Lambda_0|$.)

\emph{The augmented projector.} In each exterior fiber let $v_w$ be the normalized square-root Gibbs vector and $D_F$ the projection onto the span of \emph{all} fillings with no active lozenge inside $W$. Define $P_W^\star$ to project onto $\C v_w+\operatorname{ran}D_F$. Inactive fillings are singleton orbits. Restricting a larger inactive filling to a smaller square preserves inactivity; restricting its ordinary Gibbs vector at fixed exterior gives a multiple of the smaller Gibbs vector. Thus
\[
 P_W^o\le P_W^\star\le J_W,\qquad P_{W^+}^\star\le P_W^\star,\qquad
 P_{\rm ker}:=\1_{\{0\}}(H_4(z))\le P_W^\star .
\]
For the last inclusion, $P_W^\star$ fixes both the four full-sector Gibbs vectors and every descending frozen covering. Together these span the entire kernel by Theorem~\ref{thm:ms-branches}.

First index the squares by \emph{side length} $l$ and sum $\|(I-P_W^\star)f\|^2$ over their translates. For $u=(I-P_{W^+}^\star)f$, nesting gives $\|(I-P_W^\star)f\|\le\|(I-P_W)u\|$, and $P_{W^+}^\star\le J_{W^+}$ preserves the local lozenge energy. Thus~\eqref{eq:aniso-buffered-local} and the same orbit comparison as in Section~\ref{sec:aniso-pure-buffered} apply. On a wholly frozen $V$, $u=(P_W^\star-P_{W^+}^\star)f$ pointwise. Summing its squared norm costs at most the difference of the two translated sums. This gives~\eqref{eq:aniso-pure-rec} for the augmented projections. After subtracting $P_{\rm ker}f$, the terminal sum at the first side $\ge L/5$ is bounded by $L^2\langle f,H_4(z)f\rangle/g_I^{\rm pure}$. The contraction in Section~\ref{sec:aniso-pure-buffered} therefore applies for $l\le L/8$.

Now take $W_{x,n}=x+[-n,n]^2$, of side $l=2n+1$. For $l\le L/8$ this proves~\eqref{eq:aniso-frozen-form} after adjusting constants. For $l>L/8$ and $n\le L/10$ we have $L=O(n+1)$, so directly
\[
 \sum_x(I-P_{W_{x,n}}^\star)
 \le L^2(I-P_{\rm ker})\le (L^2/g_I^{\rm pure})H_4(z).
\]

For $n\ge8$, condition on the exterior of the central $17\times17$ square inside each fiber. The change of basis permutes directions and every planting butterfly still changes $n_d$ by at most four. Proposition~\ref{prop:ms-planting} therefore gives $\|(I-D_F)v_w\|^2\ge p_I^{\rm core}$. Orthogonalizing $v_w$ against $\operatorname{ran}D_F$ shows that every unit vector in $\operatorname{ran}P_W^\star$ is the sum of an inactive vector and a vector in $\operatorname{ran}P_W^o$ of norm at most $(p_I^{\rm core})^{-1/2}$: square and sum the coefficient bounds over the orthogonal fibers. Applying $Z$ with $ZD_F=0$ proves~\eqref{eq:aniso-weighted-gram}.

Running the nonnegative Gevrey-$2$ low-pass spectral flow of Section~\ref{sec:ms-liquid-bootstrap} (Appendix~\ref{app:ms-liquid-flow}) on $H(u)=H_4(z)+uD$ ($d_p=-a_p\Pi_p$, $0\le a_p\le 1$) with filter cutoff $\gamma<g_I^{\rm pure}/2$ produces $\mathcal U_u^*H(u)\mathcal U_u=H_4(z)+\sum_p X_p$ ($X_p\le 0$, $c_p:=\Tr(\Pi_{\rm l}X_p)/4\le 0$) and open-ball approximations $X_{p,R}$ that vanish on every filling inactive in $B_R(p)$. Thus $Z_{p,R}:=(X_{p,R}-c_p\1)_-$ vanishes on all inactive fillings in $B_R(p)$ and satisfies $\|Z_p-Z_{p,R}\|\le Cua_p e^{-c'\sqrt{R}}$. Fix a starting scale $n_0\ge 8$ large enough that $R_n:=\lfloor\eta\sqrt{n}\rfloor\ge 1$ lies inside $W_{p,n}$ for all $n\ge n_0$. Combining Theorem~\ref{thm:aniso-offrk}(a) (transferred to $\Pi_{\rm l}$), Lemma~\ref{lem:aniso-meso-static}, and~\eqref{eq:aniso-weighted-gram} yields
\[
 \|Z_{p,R_n}P_{W_{p,n}}^\star\|+\|Z_p-Z_{p,R_n}\|\le Cua_p\,e^{-c n^{1/4}}\qquad(n\ge n_0).
\]
Here $W_{p,n}$ is centered at the anchor of $p$ and $\eta$ is small enough for Lemma~\ref{lem:aniso-meso-static}. Stop at $n_{\max}=\lfloor L/\max(10,C_0)\rfloor$. Telescope
$Y_{p,n}=(I-P_{W_{p,n}}^\star)Z_{p,R_n}(I-P_{W_{p,n}}^\star)$
from $Y_{p,n_0-1}=0$. The first term is bounded above by $2ua_p(I-P_{W_{p,n_0}}^\star)$. By nesting and the preceding approximation, subsequent differences cost at most $Cua_p e^{-c(n-1)^{1/4}}(I-P_{W_{p,n}}^\star)$, as in Appendix~\ref{app:ms-liquid-boot}. Since each vertex anchors three lozenges and $\sum_nG(n)e^{-c n^{1/4}}<\infty$, we get
\[
 0\le\sum_p Z_p\le b_I uH_4(z)+CuN e^{-cL^{1/4}}I .
\]
On the initial interval with branch gaps at least $g_I^{\rm pure}/2$, part~(a) and the open-ball estimate at radius $\lfloor\kappa_I L\rfloor$ bound the distance of each liquid ground energy from $\sum_p c_p$ by $CuNe^{-c\sqrt L}$. In the rotated basis a vector in a liquid branch orthogonal to its RK vector has centered energy at least $(1-b_Iu)g_I^{\rm pure}-CuNe^{-cL^{1/4}}$. For $u\le\delta_I=\min(1,(4b_I)^{-1})$ and large $L$ the gap within each branch thus exceeds $5g_I^{\rm pure}/8$. This closes the continuity argument for every profile $0\le a_p\le1$.

Lemma~\ref{lem:ms-branch-gaussian} now applies along both the near and far switching paths and gives a liquid bandwidth $Ce^{-cL}<g_I^{\rm pure}/8$. For $a_p=1$ each branch energy is at most $-a_I\lambda N$ and every frozen covering has energy zero. Hence $E_5-E_4\ge\min\{g_I^{\rm pure}/2,a_I\lambda N\}$. When $a_I\lambda N\ge g_I^{\rm pure}/2$, the projection bound $\|\Pi_{\rm K}-\Pi_{\rm l}\|\le\sqrt{12}e^{-0.145N}$ permits the two-segment interpolation of Section~\ref{sec:ms-liquid-path} to $H_{\rm KR}(z)$. Corollary~\ref{cor:aniso-phase} continues the path to $H_{\rm KR}(1)=H_{\boldsymbol 1}/2$.

On a block with nonempty defect set $S$ put $P_W^\star=0$ when $W$ meets $S$. In the recursion at side $l$ at most $(l')^2|S|$ translates have an enlarged window meeting $S$; their cost is at most $(l')^2\langle f,H_{\rm full}(0)f\rangle/U$. All other translates have ordinary Gibbs fibers. The terminal bound and the direct bound for $2n+1>L/8$ use $H_{\rm full}(0)\ge U$ on this block. Thus the same sum converges with a constant $b_{I,U}$, and the centered energy on every defect block is at least $(1-b_{I,U}u)U-CuNe^{-cL^{1/4}}$. Reducing $\delta_{I,U}$ and increasing $L_{0,U}(I)$ puts this at least $U/2$ above the liquid band. The penalized interpolation of Appendix~\ref{app:ms-liquid-star} gives the claimed path and gap.
\end{proof}

%% file: appK_ms_certificates.tex
\section{Finite combinatorial certificates for the standard Moessner--Sondhi model}\label{app:ms-cert}
\begingroup\small\sloppy\raggedright

The computer-assisted steps in Sections~\ref{sec:ms-branches}--\ref{sec:ms-gap} establish local rules for lozenge flips and are verified by four finite certificates (Certificates~\ref{cert:ms-m1}--\ref{cert:ms-branching}). The mandatory verification suite requires only Python~$\ge 3.10$ and its standard library, and is invoked from \texttt{anc/} by \texttt{python3 -B verify\_all.py} (which checks the unified \texttt{SHA256SUMS} manifest, enforces every parameter bound in Table~\ref{tab:ms-cert-params}, and compares the regenerated branching witness byte-for-byte in memory). Every recorded repair and transport word is replayed bidirectionally on compatible partial matchings; triangle-repair and frontier-seeding exhaustiveness are proved by deterministic pure-Python DPLL (Certificate~\ref{cert:ms-lock}(i,iii)), while first-shell butterfly exclusion is proved by an exhaustive solver-free matching-tree traversal (Certificate~\ref{cert:ms-lock-gluing}), with optional secondary PicoSAT and collar-orbit cross-checks under \texttt{anc/crosschecks/}. Deterministic replay certifies frontier seeding, defect transport, and non-interfering duplication (Proposition~\ref{prop:ms-seeding} and Lemma~\ref{lem:ms-local-decomp}); Section~\ref{sec:aniso-pure} reuses the same paths with Gibbs weights.

\begin{table}[htbp]
\centering\scriptsize
\setlength{\tabcolsep}{3.5pt}
\renewcommand{\arraystretch}{0.92}
\begin{tabular}{>{\raggedright\arraybackslash}p{2.3cm}>{\raggedright\arraybackslash}p{3.4cm}>{\raggedright\arraybackslash}p{7.4cm}}
\toprule
Symbol & Certified value & Role in Appendices~\ref{app:ms-branches}--\ref{app:ms-gap} \\
\midrule
$N_T, K_T, R_T$ & $367$, $27$, $10$ & Universal $T$-repair library ($\le 9$ exterior dimers, $\le 24$ touched sites, graph radius $\le 7\le R_T$; Cert.~\ref{cert:ms-lock}(i)) \\
$N_B, V_B$ & $6{,}435$, $46$ & First-shell $B$-repair library ($\le 19$ exterior dimers, $\le 57$ flips, $+2$ forced collars; Cert.~\ref{cert:ms-lock-gluing}) \\
$N_{\rm gw}, R_{\rm seed}, C_{\rm seed}$ & $98$, $7{,}500$, $7$ & Frontier seeding paths ($\le 39$ flips, $\le 7$ exterior dimers, $18$ classes, flip radius $\le 6$; Cert.~\ref{cert:ms-lock}(iii)) \\
$L_{\rm start}, K_{\rm key}$ & $6{,}644$, $1{,}176$ & Combined startup flips ($\le 39+6{,}605$, joint max $6{,}626$) and local encodings ($12 N_{\rm gw}$; Cert.~\ref{cert:ms-branching}) \\
$P_{\rm grid}, \Delta_{\rm clear}$ & $192$, $50$ & Relative $(H,G)$ grid pitch (offset $96$), overhang $\le 33$, marker $\le 13$, clearance $\ge 96-33-13$ \\
$C_{\rm grid}, L_j$ & $11{,}912$, $3{,}049+8{,}448\lceil\sqrt j\rceil$ & Grid side $\ell=\lfloor r/C_{\rm grid}\rfloor$ and stage-$j$ flip bound (Cert.~\ref{cert:ms-branching}) \\
\bottomrule
\end{tabular}
\caption{Exact integer parameters certified by Certificates~\ref{cert:ms-m1}--\ref{cert:ms-branching} and enforced by \texttt{anc/verify\_all.py} (used in Appendices~\ref{app:ms-branches}--\ref{app:ms-gap}).}
\label{tab:ms-cert-params}
\end{table}

\begin{certificateM}[Defect transport and duplication macros]\label{cert:ms-m1}
\leavevmode
\begin{description}
\item[Claim verified] Independent enumeration of all $1{,}920$ matchings and $12$ period-$4$ frozen templates on $\T_{4,4}$, all $8$ active butterfly root types modulo~$4$, and bidirectional physical replay of the five staggered defect transport and duplication macros (\texttt{copy\_2u}, \texttt{copy\_v}, \texttt{species}, \texttt{u}, \texttt{v}) stored in \texttt{m1\_defect\_gates.json} and consumed by Certificate~\ref{cert:ms-branching}.
\item[Archive files] \texttt{anc/verification/verify\_m1\_defect\_gates.py}, \texttt{anc/certificates/m1\_defect\_gates.json}.
\end{description}
\end{certificateM}

\begin{certificateM}[Universal $T$-repair, first-shell $B$-exclusion, and frontier angular seeding]\label{cert:ms-lock}
\leavevmode
\begin{description}
\item[Claim verified] Local repair and frontier seeding verifications for Section~\ref{sec:ms-giant} and Appendix~\ref{app:ms-lock-proof}:
  (i) universal $T$-repair (Proposition~\ref{prop:ms-t-repair}): $N_T=367$ reversible paths ($\le 9$ exterior dimers, $\le 27$ flips, $\le 24$ touched sites, graph radius $\le 7\le R_T=10$) plus deterministic DPLL CNF UNSAT proof (with optional secondary PicoSAT check);
  (ii) first-shell $B$-rigidity (Proposition~\ref{prop:ms-b-rigid}, Step~1): $N_B=6{,}435$ reversible paths ($\le 19$ exterior dimers, $\le 57$ flips, $\le 46$ touched sites) plus $2$ template-reconstructed frozen-collar exclusions (exhaustiveness proved by Certificate~\ref{cert:ms-lock-gluing}, with optional secondary PicoSAT check);
  (iii) frontier angular seeding (Proposition~\ref{prop:ms-seeding}): $18$ changed-bond classes across the $12$ period-$4$ templates, $N_{\rm gw}=98$ reversible seeding paths ($\le 39$ flips, borrowing and restoring $\le 7$ exterior dimers of norm$^2\le 9$, flip vertices of norm$^2\le 36$, so $C_{\rm seed}=7$ covers the flipped sites and their full stars), $18$ DPLL CNF UNSAT proofs, exact integer $S_{\rm box}$ curvature check ($R_{\rm seed}=7500$), and protected-zone climb to $\{y\ge 20,\,2y+x\ge 40\}$ ($\le 10$ macros) with periodic translations along $(0,4)$ ($\le 3$) and $(-4,8)$ ($\le 6$).
\item[Archive files] \texttt{anc/verification/verify\_m2\_triangle.py}, \texttt{anc/verification/verify\_m2\_frontier.py}, \texttt{anc/certificates/m2\_triangle\_repairs.json}, \texttt{anc/certificates/m2\_butterfly\_repairs.json}, \texttt{anc/certificates/m2\_frontier\_gateways.json} (using shared pure-stdlib modules under \texttt{anc/verification/}; optional PicoSAT cross-check in \texttt{anc/crosschecks/verify\_picosat.py}).
\end{description}
\end{certificateM}

\begin{certificateM}[Exhaustive first-shell $B$-exclusion tree]\label{cert:ms-lock-gluing}
\leavevmode
\begin{description}
\item[Claim verified] Solver-free matching-tree traversal ($1{,}643{,}650$ tree nodes) of the first-shell $B$-exclusion library \texttt{m2\_butterfly\_repairs.json} ($6{,}435$ bidirectional repair paths plus $2$ template-reconstructed forced frozen collars; $6{,}437$ distinct patterns), establishing Step~1 of Proposition~\ref{prop:ms-b-rigid} and Theorem~\ref{thm:ms-branches}(a). (The analytic $3$-generator collar propagation of Step~2 is independently cross-checked on all $48$ arcs and their untouched conflict dimers in \texttt{anc/crosschecks/verify\_collar\_orbit.py}.)
\item[Archive files] \texttt{anc/verification/verify\_m3\_butterfly\_cover.py}, \texttt{anc/certificates/m2\_butterfly\_repairs.json} (optional collar-orbit cross-check: \texttt{anc/crosschecks/verify\_collar\_orbit.py}, \texttt{anc/crosschecks/collar\_walks.json}).
\end{description}
\end{certificateM}

\begin{certificateM}[Branching defect-writing macros for Lemma~\ref{lem:ms-local-decomp}]\label{cert:ms-branching}
\leavevmode
\begin{description}
\item[Claim verified] Finite deterministic replay of the base transport, seeding-plus-startup, and occupied-slot macros underlying Section~\ref{sec:ms-gap} and Appendix~\ref{app:ms-softkill-proof} from \texttt{m1\_defect\_gates.json} and \texttt{m2\_frontier\_gateways.json}, with byte-identical in-memory comparison against the archived witness \texttt{m4\_branching\_witness.json}:
  \begin{enumerate}[label=(\roman*),itemsep=1pt,topsep=2pt]
  \item verification of all $12$ frozen templates, $18$ changed-bond UNSAT proofs, $98$ bidirectional seeding paths, and $11$ reached (phase, anchor) cases;
  \item bidirectional replay of all $98$ seeding-plus-startup sequences leaving the protected post-climb frontier root restored and an interior butterfly source inside $4P>Q,\,4Q>P$ ($\le L_{\rm start}=6{,}644$ total startup flips; joint maximum $6{,}626$);
  \item transport macros along $A=(-4,16)$ and $B=(-8,20)$ satisfying all grid, overhang, $(H,G)$-coordinate clearance ($\Delta_{\rm clear}\ge 50$), and flip bounds of Table~\ref{tab:ms-cert-params}, strict open-disk containment for all $R\ge 2r$ ($R>R_{\rm seed}$) and $\hat u\in[60^\circ,90^\circ]$, bidirectional physical replay of each of the $4$ slot-writing stages with all $3$ other slots occupied ($44$ stage replays), and exhaustive decoding of all $16$ terminal $4$-bit slot histories ($176$ decodings) across all $11$ cases.
  \end{enumerate}
  Combining these finite replays with the analytic disjoint-support lifting of Lemma~\ref{lem:ms-disjoint-support} establishes legality on arbitrary $\ell\times\ell$ grids and unique inverse decoding from $K_{\rm key}=1{,}176$ finite local encodings per root site $p$.
\item[Archive files] \texttt{anc/verification/verify\_m4\_branching.py}, \texttt{anc/certificates/m4\_branching\_witness.json} (unified runner: \texttt{anc/verify\_all.py}).
\end{description}
\end{certificateM}
\endgroup

%% file: appB_constants.tex
\clearpage
\section{Dependency, notation, and constant tables}\label{app:constants}

Table~\ref{tab:dependencies} summarizes the logical dependencies of the main theorems across Parts~\ref{part:gap}--\ref{part:aniso}, Table~\ref{tab:notation-parts} collects part-specific notation supplementing Table~\ref{tab:notation}, and Table~\ref{tab:constants} records the principal structural constants across Parts~\ref{part:gap}--\ref{part:ms}. All $\{4,6,8\}$ spectral-gap lower bounds in Table~\ref{tab:constants} are stated in unit-rate normalization ($r_\gamma\equiv 1$ on $\mathcal K$, $\mathcal A_+=\emptyset$, or uniform rate $t$); for general positive flip rates $\boldsymbol r$ satisfying~\eqref{eq:intro-rates}, every gap lower bound scales by $r_-$ via Lemma~\ref{lem:rate-comparison}.

\begin{table}[htbp]
\centering\scriptsize
\setlength{\tabcolsep}{2.6pt}
\renewcommand{\arraystretch}{0.86}
\begin{tabular}{>{\raggedright\arraybackslash}p{4.3cm}>{\raggedright\arraybackslash}p{3.5cm}>{\raggedright\arraybackslash}p{3.0cm}>{\raggedright\arraybackslash}p{4.0cm}}
\toprule
Ingredient & Location & Used in & External inputs / certificates \\
\midrule
RK--Markov equivalence \& rate comparison & Prop.~\ref{prop:rkmarkov}, Lem.~\ref{lem:rate-comparison} & Thms.~\ref{thm:fat}, \ref{thm:main}, \ref{thm:stability}, \ref{thm:toporder}; Part~\ref{part:ms}$^\dagger$ & \cite{DSC93} \\
Local irreducibility (all BCs) & Thm.~\ref{thm:localirred}, Cor.~\ref{cor:localgap} & Thms.~\ref{thm:fat}, \ref{thm:main}, \ref{thm:stability}, \ref{thm:toporder}; Thms.~\ref{thm:ms-gap}, \ref{thm:ms-liquid-phase}$^\dagger$ & \cite{KR96} \\
Cylinder, torus irreducibility \& nonempty sectors & Lems.~\ref{lem:ribbon}--\ref{lem:routing}, Props.~\ref{prop:cylconn}--\ref{prop:torusirred} & Thms.~\ref{thm:main}, \ref{thm:stability}, \ref{thm:toporder}; Part~\ref{part:ms}$^\dagger$ & -- \\
Kasteleyn theory, $E(k)^2\ge 3$, twisted/plane inverses & \S\ref{sec:kasteleyn} & Parts~\ref{part:gap}--\ref{part:ms}$^\dagger$ & \cite{Kas63,Ken97} \\
Pfaffian identities, rank-1 independence, flux & \S\ref{sec:pfaffian} & Parts~\ref{part:gap}--\ref{part:ms}$^\dagger$ & -- \\
Decorated half-plane Green kernel & Thm.~\ref{thm:halfplane}, Lem.~\ref{lem:symbol} & Parts~\ref{part:gap}--\ref{part:ms}$^\dagger$ & -- \\
Annular spin rule and canonical caps & Lems.~\ref{lem:annularspin},~\ref{lem:caps} & Thms.~\ref{thm:fat}, \ref{thm:main}, \ref{thm:toporder}; Thms.~\ref{thm:ms-gap}, \ref{thm:ms-liquid-phase}$^\dagger$ & -- \\
Two-edge parametrix, twisted ratio, band mixing & Thms.~\ref{thm:twoedge},~\ref{thm:tr},~\ref{thm:edgecyl} & Thms.~\ref{thm:fat}, \ref{thm:main}, \ref{thm:stability}, \ref{thm:toporder}; Thms.~\ref{thm:ms-gap}, \ref{thm:ms-liquid-phase}$^\dagger$ & -- \\
Log-collar polynomial inverse bound & Thm.~\ref{thm:collar-polyinv} & Parts~\ref{part:gap}--\ref{part:ms}$^\dagger$ & -- \\
Cross blocks and ratio mixing (RM) & Thms.~\ref{thm:crossblock},~\ref{thm:rmproved} & Thms.~\ref{thm:fat}, \ref{thm:main}, \ref{thm:stability}, \ref{thm:toporder}; Thms.~\ref{thm:ms-gap}, \ref{thm:ms-liquid-phase}$^\dagger$ & -- \\
Block factorization, bisection, operator square & \S\ref{sec:block} & Thms.~\ref{thm:fat}, \ref{thm:main}, \ref{thm:stability}; Thms.~\ref{thm:ms-gap}, \ref{thm:ms-liquid-phase}$^\dagger$ & \cite{MO94a,Mar99,Ces01} \\
Torus Pfaffian signs, degeneracy, LTQO & Lem.~\ref{lem:signs}, Props.~\ref{prop:deg},~\ref{prop:ltqo} & Thms.~\ref{thm:main}, \ref{thm:stability}, \ref{thm:toporder}; Thms.~\ref{thm:ms-branches}(c), \ref{thm:ms-liquid-phase}$^\dagger$ & \cite{CR07} \\
\midrule
Thick-buffer, spectral flow, Gaussian transport & \S\ref{sec:stability}, App.~\ref{app:stab-buffer}--\ref{app:stab-gap} & Thms.~\ref{thm:stability}, \ref{thm:toporder}; Thm.~\ref{thm:ms-liquid-phase}$^\dagger$ & \cite{BMNS12,DRS15,NSY22,BDFW25} \\
General positive rates \& contrast $B^{-(2q+11)}$ & \S\ref{sec:torus-rates}, \S\ref{sec:stab-weights}, App.~\ref{app:stab-weights} & Thms.~\ref{thm:fat}, \ref{thm:main}, \ref{thm:stability} & -- \\
Pure RK state, vison $m$, three-band invariant & \S\ref{sec:stab-vison}, App.~\ref{app:stab-vison} & Thm.~\ref{thm:toporder}(a,b); Thms.~\ref{thm:ms-branches}(c), \ref{thm:ms-liquid-phase}(b) & \cite{DOVM19} \\
Punctured Kasteleyn, cone circuits, $\operatorname{Rep}D(\Z_2)$ & \S\ref{sec:stab-monomer}, App.~\ref{app:stab-monomer} & Thm.~\ref{thm:toporder}(c,e); Thms.~\ref{thm:ms-branches}(c), \ref{thm:ms-liquid-phase}(b) & \cite{BE07,Naa11,NO22} \\
Square-annulus outer gap, finite-core completeness & \S\ref{sec:stab-complete}, App.~\ref{app:stab-complete} & Thm.~\ref{thm:toporder}(d,e); Thms.~\ref{thm:ms-branches}(c), \ref{thm:ms-liquid-phase}(b) & \cite{AAV16} \\
\midrule
MS exact branches, $T$-repair, $B$-gluing, planting & \S\ref{sec:ms-branches}, App.~\ref{app:ms-branches} & Thms.~\ref{thm:ms-branches}, \ref{thm:ms-gap}, \ref{thm:ms-liquid-phase} & Certs.~\ref{cert:ms-lock}(i,ii), \ref{cert:ms-lock-gluing} \\
MS seeding, branching soft killing, telescoping, RK gap & \S\ref{sec:ms-gap}, App.~\ref{app:ms-gap} & Thms.~\ref{thm:ms-gap}, \ref{thm:ms-liquid-phase} & Certs.~\ref{cert:ms-m1}, \ref{cert:ms-lock}(iii), \ref{cert:ms-branching}; \cite{DSC96,RW01} \\
MS $P_W^\star$ bound, Gevrey flow, one-sided bootstrap & \S\ref{sec:ms-liquid}, App.~\ref{app:ms-liquid} & Thm.~\ref{thm:ms-liquid-phase} & \cite{BMNS12,NO22} \\
\midrule
Anisotropic staggered/dressed Pfaffian closing & \S\ref{sec:aniso-endpoint}, App.~\ref{app:aniso-endpoint} & Thm.~\ref{thm:aniso-closing} & Uses Thm.~\ref{thm:ms-branches}(a) for~(b) \\
Weak-tangent buffers \& strip KR gap & \S\ref{sec:aniso-kr}, App.~\ref{app:aniso-kr} & Thms.~\ref{thm:aniso-kr}, \ref{thm:aniso-pure}, \ref{thm:aniso-offrk}(b,c) & Uses \S\ref{sec:irred}, Thms.~\ref{thm:halfplane}, \ref{thm:tr}, \ref{thm:crossblock}, \ref{thm:opsquare}, Lem.~\ref{lem:collar-fill} \\
Gibbs-weighted soft killing \& buffered relaxation & \S\ref{sec:aniso-pure}, App.~\ref{app:aniso-pure} & Thms.~\ref{thm:aniso-pure}, \ref{thm:aniso-offrk}(c) & Certs.~\ref{cert:ms-m1}--\ref{cert:ms-branching}; uses \S\ref{sec:aniso-kr}, \S\ref{sec:ms-branches}, Lem.~\ref{lem:ms-lower-Fn} \\
Anisotropic LTQO, $\sqrt{n}$ buffer, tubes \& $V<t$ phase & \S\ref{sec:aniso-offrk}, App.~\ref{app:aniso-offrk} & Thm.~\ref{thm:aniso-offrk} & Uses Thm.~\ref{thm:aniso-pure}, Prop.~\ref{prop:ms-planting}, \S\ref{sec:ms-liquid} \\
\bottomrule
\end{tabular}
\caption{Logical dependency summary for the main theorems across Parts~\ref{part:gap}--\ref{part:aniso} ($^\dagger$ indicates unit-rate $\{4,6,8\}$ inputs).}
\label{tab:dependencies}
\end{table}

\begin{table}[htbp]
\centering\scriptsize
\setlength{\tabcolsep}{2.4pt}
\renewcommand{\arraystretch}{0.78}
\begin{tabular}{>{\raggedright\arraybackslash}p{2.8cm}>{\raggedright\arraybackslash}p{9.6cm}>{\raggedright\arraybackslash}p{1.3cm}}
\toprule
Symbol & Meaning & Defined \\
\midrule
\multicolumn{3}{l}{\emph{Part~\ref{part:gap}: Kasteleyn, edge kernels, block dynamics, and torus assembly}} \\
$Q$, $S$, $\tau$, $\Sigma$, $c$ & Finite block, deleted outer vertices, BC; circular band $\Z_W\times\{0,\dots,H-1\}$, parity $c$ & \S\ref{sec:irred} \\
$K$, $K_G$, $M=K_G^{-1}$ & Kasteleyn signed adjacency matrix, finite restriction, and inverse & \S\ref{sec:kasteleyn-planar} \\
$K_\theta$, $H(k)$, $E(k)$ & Twisted torus Kasteleyn matrix ($\theta\in\{0,1\}^2$), Bloch matrix, band energy & \S\ref{sec:kasteleyn-bulk} \\
$K_\infty$, $G_\infty$, $G$, $G_s$ & Full-plane Kasteleyn operator/inverse; half-plane Green kernel and weighted $G_\pm$ & \S\ref{sec:kasteleyn-bulk}, \S\ref{sec:edge-halfplane} \\
$P$, $N_{\rm cyl}$, $\tau_K$, $\rho_G$ & Cylinder circumference and height; spin sign and twisted Pfaffian ratio & \S\ref{sec:edge-cyl} \\
$R(\zeta,\eta)$, $\psi$, (RM) & Likelihood ratio of atoms, its deviation $\sup|R-1|$, planar ratio mixing & \S\ref{sec:edge-cross} \\
$P_i$, $D_i$, $P_\mu$, $P_0$ & Conditional expectation $\mu(\cdot\mid\mathcal F_{B_i^c})$, $1-P_i$, global mean $\mu(\cdot)$, torus threshold & \S\ref{sec:block}, Thm.~\ref{thm:main} \\
\midrule
\multicolumn{3}{l}{\emph{Part~\ref{part:stability}: Stability and $\Z_2$ topological order}} \\
$\Pi_0$, $P(s)$, $U$ & $4$-dim.\ RK projector, perturbed projector, vertex-defect star penalty & \S\ref{sec:stab-setup} \\
$m, M, B$, $\|\Phi\|_a$ & $m=\min(U,r_-)$, $M=\max(U,r_+)$, contrast $B=M/m$, interaction norm & \S\ref{sec:stab-setup}, \S\ref{sec:stab-gap} \\
$h_{x,n}$, $P_{x,n}$, $v_w$ & Star-preserving comparison box Hamiltonian, zero projector, fiber ground state & \S\ref{sec:stab-setup} \\
$\mathcal A$, $\omega$, $\Omega_{\mathrm{vac}}$ & Infinite-plane edge-qubit $C^*$-algebra, unique pure RK state, GNS vacuum & \S\ref{sec:stab-vison} \\
$M_\gamma$, $D_{ab}$, $\omega_x$, $h_{r,t}$ & Dual vison string, punctured Kasteleyn matrix, monomer state, annulus Hamiltonian & \S\ref{sec:stab-vison}--\S\ref{sec:stab-complete} \\
\midrule
\multicolumn{3}{l}{\emph{Part~\ref{part:ms}: Standard Moessner--Sondhi model}} \\
$C_s$, $\psi_s^{(4)}$, $\Pi_{\rm MS}$, $\Pi_{\rm KR}$ & Unique liquid branch in $\PM_s$, liquid RK state, liquid/KR $4$-state projectors & \S\ref{sec:ms-branches} \\
$F$, $F^b$, $\#F_{\rm descend}$ & Period-$4$ staggered frozen template ($12$ planar), single-$B$ defect, torus singletons & \S\ref{sec:ms-frozen-examples} \\
$\Lgen_{4,C_s}$, $\mathcal E_4$, $\mathcal E_T$, $\mathcal E_{\rm KR}$ & Pure-lozenge generator/Dirichlet form on $C_s$; $T$-move and KR Dirichlet forms & \S\ref{sec:ms-giant}, \S\ref{sec:ms-gap} \\
$W\subset W^+$, $J_W$, $P_W^o$ & Concentric squares ($n'=n+2\lceil D\log n\rceil$), pure-orbit and KR-fiber projections & \S\S\ref{sec:ms-coarse}--\ref{sec:ms-softkill} \\
$U_{W,m}$, $D_W$, $\mathcal V(n)$ & Bad-target event, wholly frozen inner window, summed local variance $\mathcal V(n)$ & \S\ref{sec:ms-softkill}--\S\ref{sec:ms-stopping} \\
$P_W^\star$, $\Lambda_0$, $X_{p,R}$, $Z_{p,R}$ & Frozen-augmented projector, frozen box, Gevrey-flowed term, $(X_{p,R}-c_pI)_-$ & \S\ref{sec:ms-liquid} \\
\midrule
\multicolumn{3}{l}{\emph{Part~\ref{part:aniso}: Anisotropic interpolation $(1,1,z)$}} \\
$z$, $n_d(D)$, $H_0(z)$ & Diagonal bond fugacity $z\in(0,1]$, diagonal dimer count, edge-qubit embedding & \S\ref{sec:aniso-setup} \\
$F$, $\widetilde F$, $\chi(z)$ & Staggered square-lattice observable, compact-pair dressed observable $F-R$, susceptibility & \S\ref{sec:aniso-endpoint} \\
$g_I$, $g_I^{\rm pure}$, $\delta(z)$ & Uniform KR and pure-$4$-cycle liquid gaps on $I=[z_0,1]$; bulk Kasteleyn mass & \S\S\ref{sec:aniso-kr}--\ref{sec:aniso-offrk} \\
$\phi_s(z)$, $p_{\rm fr}(s,z)$ & Anisotropic liquid RK state $\sqrt{\pi_{z,s}(\cdot\mid C_s)}$ and frozen probability mass $1-\pi_{z,s}(C_s)$ & \S\ref{sec:aniso-pure-z4}, \S\ref{sec:aniso-offrk} \\
\bottomrule
\end{tabular}
\caption{Part-specific notation across Parts~\ref{part:gap}--\ref{part:aniso}.}
\label{tab:notation-parts}
\end{table}

\begingroup
\footnotesize
\renewcommand{\arraystretch}{1.06}
\setlength{\tabcolsep}{3.5pt}
\begin{longtable}{>{\raggedright\arraybackslash}p{2.5cm}>{\raggedright\arraybackslash}p{6.2cm}>{\raggedright\arraybackslash}p{4.8cm}}
\caption{Principal structural constants across Parts~\ref{part:gap}--\ref{part:ms} (explicit intermediate proof constants for half-plane and cylinder parametrices appear in Appendix~\ref{app:analytic-edge}).}\label{tab:constants}\\
\toprule
Symbol & Value & Source \\
\midrule
\endfirsthead
\multicolumn{3}{l}{\emph{Table~\ref{tab:constants} (continued)}}\\
\toprule
Symbol & Value & Source \\
\midrule
\endhead
\midrule
\multicolumn{3}{r}{\emph{Continued on next page}}\\
\endfoot
\bottomrule
\endlastfoot
\multicolumn{3}{l}{\emph{Part~\ref{part:gap}: Kasteleyn gap, boundary accretivity, and collar geometry}} \\
$E_{\min}^2$, $\mu$ & $3$, $\log(1+\sqrt{3}/12)$ & Thm.~\ref{thm:symbol}, Cor.~\ref{cor:twisted} \\
$h_*$, $m_0$ & $\log(33/20)>\frac12$, $3/25$ ($\operatorname{Re}F\ge\frac18>m_0$) & Lem.~\ref{lem:symbol}, Thm.~\ref{thm:halfplane} \\
$r_0$, $L_{\rm br}$, $h_{\rm br}$ & $16$, $64$, $48$ (collar fill/bridge thresholds) & Lems.~\ref{lem:collar-fill}--\ref{lem:collar-bridge} \\
$\gamma_*$, $\gamma_{\rm fat}$, $c$ & Existential ($\gamma_{\rm fat}\ge\gamma_*/16$, $c=\gamma_{\rm fat}/16$) & Thms.~\ref{thm:fat}, \ref{thm:main}, Cor.~\ref{cor:fat4} \\
\midrule
\multicolumn{3}{l}{\emph{Part~\ref{part:stability}: Stability and infinite-plane $\Z_2$ topological order}} \\
$J_*(\boldsymbol r)$ & $c_* m B^{-(2q+11)}$ ($m=\min(U,r_-)$, $B=M/m$; under $N\le C_{\rm vol}L^k$) & Thm.~\ref{thm:stability}, Prop.~\ref{prop:weighted-rk} \\
$p_*$ & $\sin(\pi/12)/\sqrt{3}$ (asymptotic monomer ratio) & Lem.~\ref{lem:monomer-prep}, \cite{BE07} \\
\midrule
\multicolumn{3}{l}{\emph{Part~\ref{part:ms}: Standard Moessner--Sondhi model}} \\
$\#F_{\rm descend}$ & $12$ ($0,0\bmod 4$), $4$ ($0,2$ or $2,0$), $0$ (else) & Thm.~\ref{thm:ms-branches}, App.~\ref{app:ms-giant-proof} \\
$L_{\rm br}^{\rm MS}$ & $32$; liquid mass $\mu_s(C_s)\ge 1-12\cdot 2^{-N/289}$ & Thm.~\ref{thm:ms-branches}, Cor.~\ref{prop:ms-giant}, Certs.~\ref{cert:ms-lock}(i,ii), \ref{cert:ms-lock-gluing} \\
$K_T$, $R_T$ & $27$ flips, radius $10$ ($\le 24$ touched sites) & Prop.~\ref{prop:ms-t-repair}, Cert.~\ref{cert:ms-lock}(i) \\
$R_B$, $c_B$, $C_B$ & $1024$, $1/256$, $2$ ($22$-site collar, $46$ touched, $3$ arc orbits) & Prop.~\ref{prop:ms-b-rigid}, App.~\ref{app:ms-lock-proof}, Cert.~\ref{cert:ms-lock-gluing} \\
$R_{\rm seed}$ & $7500$ (curvature bound for angular seeding) & Prop.~\ref{prop:ms-seeding}, Cert.~\ref{cert:ms-lock}(iii) \\
$g_*$, $c_{\rm c}$ & Existential (uniform RK gap and $\Omega(N^{-1})$ coarse gap) & Thm.~\ref{thm:ms-gap}, Prop.~\ref{prop:ms-coarse}, Certs.~\ref{cert:ms-m1}--\ref{cert:ms-branching} \\
$\kappa_n$, $\beta_n$ & $\frac{64}{\pi^4}\frac{n^2}{(n+2)^2}$, $\frac{19\pi^2}{2n^2}$ (sine-bell bound) & Lem.~\ref{lem:ms-lower-Fn} \\
$c_{\rm core}$, $a$, $\sqrt{13}$ & Planting density $\frac{1}{13}$, $a=\frac{1}{3757}$, Gram bound $\sqrt{13}$ & Prop.~\ref{prop:ms-planting}, Thm.~\ref{thm:ms-liquid-phase} \\
\end{longtable}
\endgroup
\clearpage

%% file: appD_certificates.tex
\section{Supplementary numerical diagnostics}\label{app:cert}\label{app:cert-crosschecks}
\begingroup\sloppy\raggedright

The finite-domain checks collected below supplement the analytic proofs with two quantitative observations. First, across both exhaustive and adversarial boundary deletion words, the second singular value $s_2$ of a cross block decays at essentially the clean rate ($\approx e^{-0.65h}$), confirming that irregular boundaries excite no second slow channel. Second, the worst-case inverse norm $\|K_{\Lambda\setminus S}^{-1}\|$ grows only linearly with the perimeter $P$ ($\approx 0.41P$), and $R\cdot\sigma_{\min}$ approaches unity on both $60^\circ$ and $120^\circ$ wedges, indicating that lattice corners induce no superlinear resonance (Table~\ref{tab:edgeevidence}). Table~\ref{tab:supp-diag} records the accompanying exact finite-size enumerations, small-block gaps, and spectral crossings.

The missing logarithmic data point in Figure~\ref{fig:aniso-ltqo-vt}(a) can be checked exactly. For $L=8$ write $t=z^2$ and $P_\theta(t)=|\Pf K_{\theta,z}|$. Periodicity in $q$ modulo $\pi$ reduces the Bloch product to
\[
 P_\theta(t)=\prod_{i,j=0}^3
 4\bigl(\sin^2 p_i+\sin^2 q_j+t\cos^2(q_j-p_i)\bigr),\qquad
 (p_i,q_j)=\tfrac{\pi}{4}(i+\theta_1/2,j+\theta_2/2).
\]
At $t=1$ the logarithmic derivative equals $16/3$ for all four twists by direct substitution, so every signed linear combination $Z_s$ carries the identical logarithmic derivative and hence diagonal dimer density $2(16/3)/64=1/6$. By this exact symmetry of the $4\times 4$ Bloch grid, the sector spread vanishes identically at $L=8$ and $z=1$.

\begin{table}[htbp]
\centering\small
\begin{tabular}{>{\raggedright\arraybackslash}p{6.3cm}>{\raggedright\arraybackslash}p{6.6cm}}
\toprule
Finite-domain quantity & Observed behavior \\
\midrule
$s_2$ of cross block, exhaustive over gap-window $S$ ($n=16$) & $0.163, 0.0886, 0.0365, 0.0214$ for $h=1\dots 4$ (same as $S=\emptyset$) \\
Worst $s_2$ across adversarial fat slabs & $0.42 e^{-0.62h}$ ($n=16$), $0.44 e^{-0.65h}$ ($n=20$), $0.39 e^{-0.68h}$ ($n=24$), $0.37 e^{-0.675h}$ ($n=32$) \\
All periodic decorations of period $\le 6$ ($36\times 10$) & $\max s_2=4.6\cdot 10^{-4}$ (equals clean value) \\
Exhaustive $\max_S\|K_{\Lambda\setminus S}^{-1}\|$ over all admissible $S$ & $40.25$ ($5\times 5$), $74.78$ ($6\times 5$), $47.85$ ($7\times 5$), $32.92$ ($6\times 6$), $35.81$ ($7\times 6$), $83.60$ ($8\times 5$); $14.17$, $19.18$ on regular $120^\circ$ hexagons of edge-side $2,3$ \\
Adversarial $\|K^{-1}\|$ scaling vs.\ perimeter $P$ & $\approx 0.414P+7.4$ (hexagons), $\approx 0.412P+15.6$ (parallelograms); $P/(2\pi)$ for $S=\emptyset$ \\
$R\cdot\sigma_{\min}$ on wedges of radius $R=10\dots 40$, worst $S$ & $0.91\to 1.06$ ($120^\circ$), $0.76\to 1.06$ ($60^\circ$) \\
\bottomrule
\end{tabular}
\caption{Cross-block singular values and inverse norms on finite decorated domains, exhibiting exponential decay of $s_2$ at rate $\approx 0.65$ and linear perimeter scaling of $\|K^{-1}\|$.}
\label{tab:edgeevidence}
\end{table}

\begin{table}[htbp]
\centering\scriptsize
\setlength{\tabcolsep}{3.5pt}
\renewcommand{\arraystretch}{0.95}
\begin{tabular}{>{\raggedright\arraybackslash}p{3.4cm}>{\raggedright\arraybackslash}p{7.8cm}>{\raggedright\arraybackslash}p{2.2cm}}
\toprule
Topic & Key numerical / exact finite-size check & Reference \\
\midrule
Torus counts \& frozen states & Exact enumerations on $\T_{4,4}$ ($1{,}920$), $\T_{4,6}$ ($59{,}040$), and $\T_{6,6}$ ($10{,}045{,}824$; sector counts $2{,}514{,}112\times 3$ and $2{,}503{,}488$ recovered via Lemma~\ref{lem:signs}(b) from the four Pfaffian moduli $5{,}017{,}600\times 3$ and $5{,}038{,}848$); frozen-state census up to $16\times 16$. & \S\ref{sec:kasteleyn-planar}, \S\ref{sec:torus-signs} \\
Local irreducibility & Exhaustive flip-graph component counts over all outer-face subsets $S$ on the blocks of Table~\ref{tab:localirred} (up to $6\times 6$, $2.6\cdot 10^8$ coverings). & Rem.~\ref{rem:needed}, App.~\ref{app:irred} \\
Small-block local gaps & $\min_S\lambda_2=0.3820$ ($3\times 4$), $0.2679$ ($4\times 4$), and $0.15224$ (radius-$2$ hexagon, ball-enclosed $>0.15224078$). & Cor.~\ref{cor:localgap} \\
Bulk symbol \& edge mode & $\min|E|=\sqrt{3}$, Chern number $\pm 1$; on clean even-$n$ parallelograms $\sigma_{\min}(K_\Lambda)\approx\pi/(2n)$ (acute-corner nearest-neighbor entries $|K^{-1}(o,v)|=\frac12$ by reflection symmetry, while opposite acute-corner entries approach $1$), while along a clean half-plane boundary $|G(u,v)|\to\frac14$ at large separation. & \S\ref{sec:kasteleyn} \\
Twisted signs, caps \& half-plane & Symbolic sign-homotopy checks on $81$ tori; $100$-bit ball enclosures checking Lemma~\ref{lem:symbol} ($\operatorname{Re}F>0.12431>m_0$, $|F|<4.13969$, $|E|<1.03598$, $|r_\pm|<0.59648$); exact integer checks of Lemmas~\ref{lem:annularspin} and~\ref{lem:caps}. & Lem.~\ref{lem:symbol}, \ref{lem:annularspin}, \ref{lem:signs}, \ref{lem:caps} \\
Anisotropic $(1,1,z)$ diagnostics & Exact verification of $c_\parallel,c_\perp,k_0$ and $\Delta\widetilde F=0$ on isolated flips; weighted inclusion~\eqref{eq:aniso-weighted-inclusion} on $\T_{4,4}$ and sector spread for $L\le 64$ (Fig.~\ref{fig:aniso-ltqo-vt}(a)); exact diagonalization on $\T_{4,4}$ resolving $\lambda_\times\approx 0.03729$ for unit-rate $H^{(4)}-\lambda A$ (\S\ref{sec:ms-liquid-frozen}), $\lambda_\times\approx 0.01864$ for heat-bath $H_4(1)-\lambda A$ (since $H_4(1)=\frac12 H^{(4)}$), and $\lambda_\times\approx 0.00781$ for $H_4(1/2)-\lambda A$ (Fig.~\ref{fig:aniso-ltqo-vt}(b)). & \S\ref{sec:ms-liquid-frozen}, \S\ref{sec:aniso-endpoint}, \S\ref{sec:aniso-offrk} \\
\bottomrule
\end{tabular}
\caption{Finite-size checks of matching counts, local gaps and spectral crossings.}
\label{tab:supp-diag}
\end{table}

\endgroup